\documentclass[letterpaper,journal]{IEEEtran}
\makeatletter
\def\LARGE{\@setfontsize{\LARGE}{17}{20pt}}
\def\huge{\@setfontsize{\huge}{20}{24pt}}
\def\Huge{\@setfontsize{\Huge}{24}{28pt}}
\makeatother
\usepackage{amsmath}
\usepackage{amssymb}
\usepackage{graphicx}
\usepackage{booktabs}
\usepackage{array}
\usepackage{longtable}
\usepackage[table]{xcolor}
\IfFormatAtLeastTF{2026-06-01}{\usepackage{sublettables}}{}
\usepackage{url}
\usepackage{placeins}
\usepackage{amsthm}
\usepackage{orcidlink}
\hypersetup{hidelinks,bookmarksnumbered=true,pdftitle={Sublet: Online LLM Replica Placement over Revocable GPU Leases},pdfauthor={Yebo Feng, Yuqiang Sun, Xiaojun Jia, Konglin Zhu, Lei Jiao, and Yang Liu}}
\newcommand{\authororcid}[1]{\,\raisebox{0.45ex}{\scalebox{0.9}{\orcidlink{#1}}}}
\usepackage{cite}

\newtheoremstyle{article}{0pt}{0pt}{\normalfont}{\parindent}{\itshape}{:}{.33em}{}
\theoremstyle{article}
\newtheorem{theorem}{Theorem}
\newtheorem{lemma}[theorem]{Lemma}
\newtheorem{proposition}[theorem]{Proposition}
\newtheorem{corollary}[theorem]{Corollary}

\makeatletter
\newcommand{\subletdefval}[2]{%
  \@ifundefined{sublval@#1}{}{\PackageError{sublet}{Value `#1' is defined twice}{Run tools/values.py.}}%
  \expandafter\gdef\csname sublval@#1\endcsname{#2}}
\DeclareRobustCommand{\val}[1]{%
  \@ifundefined{sublval@#1}%
    {\PackageError{sublet}{Unknown value name `#1'}{Add it to paper/values/<section>.json and run tools/values.py.}%
     \textbf{??}}%
    {\csname sublval@#1\endcsname}}
\makeatother

\newcommand{\OPT}{\mathrm{OPT}}                       %
\newcommand{\OPTeager}{\mathrm{OPT}_{\mathrm{eager}}}  %
\newcommand{\OPTsw}{\mathrm{OPT}(\sigma,\omega)}       %
\newcommand{\OPTmin}{\mathrm{OPT}_{\min}}             %
\newcommand{\ALG}{\mathrm{ALG}}
\newcommand{\ALGstar}{\ALG^{\ast}}                  %
\newcommand{\LB}{\mathrm{LB}}                         %
\newcommand{\LBprime}{\mathrm{LB}'}                   %
\newcommand{\LBreact}{\mathrm{LB}_{\mathrm{react}}}   %
\newcommand{\CR}{\mathrm{CR}}                         %
\newcommand{\CRins}{\mathrm{CR}_{\mathrm{ins}}}
\newcommand{\CRreact}{\mathrm{CR}_{\mathrm{react}}}
\newcommand{\PoR}{\mathrm{PoR}}                       %
\newcommand{\Exp}{\mathbb{E}}                         %

\newcommand{\Lset}{\mathcal{L}}                       %
\newcommand{\Jset}{\mathcal{J}}                       %
\newcommand{\taupay}{\tau^{\mathrm{pay}}}             %
\newcommand{\eL}{e_L}                                 %
\newcommand{\btilde}{\tilde\beta}                     %
\newcommand{\dmv}{d^{\mathrm{mv}}}                    %

\newcommand{\Hstarbeta}[1][]{H^\star_{\beta\ifx\relax#1\relax\else,#1\fi}}
\newcommand{\Hstarmu}{H^\star_{\mu}}

\newcommand{\ewait}{e_{\mathrm{wait}}}
\newcommand{\ecold}{e_{\mathrm{cold}}}
\newcommand{\ewarm}{e_{\mathrm{warm}}}
\newcommand{\Hbar}{\bar H}

\newcommand{\Fam}{\mathfrak{F}}
\newcommand{\alphaN}{\alpha_N}
\newcommand{\hm}{h_m}
\newcommand{\Mmp}{M_{m,p}}

\newcommand{\PD}{\mathrm{PD}}                         %
\newcommand{\FB}{\mathrm{FB}}                         %
\newcommand{\Comb}{\mathrm{Comb}}                     %
\newcommand{\cgp}{c(\gamma')}                         %
\newcommand{\Proj}{\mathrm{Proj}}                     %
\newcommand{\rent}{\mathrm{rent}}
\newcommand{\CS}{C_S}                                 %
\newcommand{\Bon}{B_{\mathrm{on}}}                    %
\newcommand{\Wk}{B_{\mathrm{peak}}}                   %

\newcommand{\Wzero}{W_0}                              %
\newcommand{\rzero}{r_0}

\newcommand{\NExtra}{N_{\mathrm{Extra}}}

\subletdefval{ev.bl0a.usd}{35{,}010}
\subletdefval{ev.ci.level}{95\%}
\subletdefval{ev.d.bl1.w0}{1.565}
\subletdefval{ev.d.bl1n.r0}{0.616}
\subletdefval{ev.d.bl1n.w0}{0.929}
\subletdefval{ev.d.bl5.w0}{1.138}
\subletdefval{ev.d.bl5n.r0}{0.596}
\subletdefval{ev.d.bl5n.w0}{0.899}
\subletdefval{ev.d.gp.w0.max}{1.0162}
\subletdefval{ev.d.kstar.w0}{1.357}
\subletdefval{ev.d.nocommit.dr}{0.0009}
\subletdefval{ev.d.nocommit.w0}{0.728}
\subletdefval{ev.d.nombb.w0}{0.886}
\subletdefval{ev.d.static.dr}{0.0014}
\subletdefval{ev.d.static.w0}{0.727}
\subletdefval{ev.dec.best.r0}{0.606}
\subletdefval{ev.dec.cr.r0}{0.567}
\subletdefval{ev.dec.cr.w0}{1.390}
\subletdefval{ev.dec.kstar.r0}{0.539}
\subletdefval{ev.dec.rc.max}{0.030}
\subletdefval{ev.dec.rc.sublet}{0.003}
\subletdefval{ev.e2e.bl0b}{24.3}
\subletdefval{ev.e2e.fallback}{0.063}
\subletdefval{ev.e2e.gap}{1.33}
\subletdefval{ev.e2e.gap.days}{4}
\subletdefval{ev.e2e.gap.fb}{2.19}
\subletdefval{ev.e2e.gap.oth.hi}{1.99}
\subletdefval{ev.e2e.gap.oth.lo}{1.37}
\subletdefval{ev.e2e.lease}{0.449}
\subletdefval{ev.e2e.r0}{0.538}
\subletdefval{ev.e2e.r0.hi}{0.547}
\subletdefval{ev.e2e.r0.lo}{0.531}
\subletdefval{ev.e2e.r0.max}{0.578}
\subletdefval{ev.e2e.r0.min}{0.488}
\subletdefval{ev.e2e.saving}{46.2}
\subletdefval{ev.e3.b2}{2}
\subletdefval{ev.e3.bmax}{32}
\subletdefval{ev.e3.opt.b2}{1.04}
\subletdefval{ev.e3.opt.bmax}{1.50}
\subletdefval{ev.econ.margin.pos}{16}
\subletdefval{ev.econ.pct.margin}{0.7}
\subletdefval{ev.econ.total.saving}{5.3}
\subletdefval{ev.econ.usd.margin}{1{,}860}
\subletdefval{ev.econ.usd.saving}{16{,}513}
\subletdefval{ev.fam.a9}{1.000}
\subletdefval{ev.fam.a9.n}{10}
\subletdefval{ev.fam.f3.runs}{100}
\subletdefval{ev.fam.runs}{2{,}840}
\subletdefval{ev.fam.slot0}{39}
\subletdefval{ev.fam.sublet}{1.623}
\subletdefval{ev.fam.sublet.aborts}{39}
\subletdefval{ev.fam.sublet.n}{100}
\subletdefval{ev.g.a7.y}{1.238}
\subletdefval{ev.g.a7g.x}{1.419}
\subletdefval{ev.g.b.a6.hi}{1.875}
\subletdefval{ev.g.b.a6.lo}{1.630}
\subletdefval{ev.g.b.agree}{1\%}
\subletdefval{ev.g.b.bl1.hi}{1.507}
\subletdefval{ev.g.b.bl1.lo}{1.212}
\subletdefval{ev.g.b.bl5g.hi}{1.018}
\subletdefval{ev.g.b.bl5g.lo}{0.926}
\subletdefval{ev.g.bl1.y}{1.507}
\subletdefval{ev.g.bl1g.x}{1.412}
\subletdefval{ev.g.bl5.y}{1.082}
\subletdefval{ev.g.bl5g.x}{1.065}
\subletdefval{ev.g.bl5g.y}{1.018}
\subletdefval{ev.g.c.bl5.hi}{3{,}816}
\subletdefval{ev.g.c.bl5.lo}{3{,}439}
\subletdefval{ev.g.c.bl5g.hi}{2.717}
\subletdefval{ev.g.c.bl5g.lo}{2.431}
\subletdefval{ev.g.cert.core}{2{,}120}
\subletdefval{ev.g.cert.full}{4{,}020}
\subletdefval{ev.g.crit.x}{1.10}
\subletdefval{ev.g.crit.y}{1.05}
\subletdefval{ev.g.f3.T}{192}
\subletdefval{ev.g.gp.fb}{112}
\subletdefval{ev.g.gp.w0}{1.009}
\subletdefval{ev.g.guarded.y}{1.024}
\subletdefval{ev.g.int.hi}{288}
\subletdefval{ev.g.int.lo}{3.3}
\subletdefval{ev.g.price}{1.000}
\subletdefval{ev.h1.hi}{0.080}
\subletdefval{ev.h1.lo}{0.038}
\subletdefval{ev.h1.margin}{0.052}
\subletdefval{ev.h1.max}{0.109}
\subletdefval{ev.h1.min}{0.030}
\subletdefval{ev.h1.p}{\ensuremath{1.5\times10^{-5}}}
\subletdefval{ev.h1.thr.margin}{0.02}
\subletdefval{ev.h1.thr.wins}{12}
\subletdefval{ev.h1.wins}{16}
\subletdefval{ev.h1set.w0.min}{1.022}
\subletdefval{ev.h2.hi}{0.776}
\subletdefval{ev.h2.lo}{0.733}
\subletdefval{ev.h2.w0}{0.770}
\subletdefval{ev.h2.w0.max}{0.786}
\subletdefval{ev.h2.w0.min}{0.708}
\subletdefval{ev.h2.weeks}{16}
\subletdefval{ev.h2b.fail}{3}
\subletdefval{ev.h2b.w1}{302}
\subletdefval{ev.h2b.w2}{307}
\subletdefval{ev.h2b.w3}{309}
\subletdefval{ev.h3.aborts}{578}
\subletdefval{ev.h3.oneway}{471}
\subletdefval{ev.h3.runs}{4{,}962}
\subletdefval{ev.h4.pairs}{328}
\subletdefval{ev.h5.b}{1}
\subletdefval{ev.h5.ms4}{1.6672}
\subletdefval{ev.h5.sublet}{1.6710}
\subletdefval{ev.h6.n}{96}
\subletdefval{ev.h6.price}{0}
\subletdefval{ev.hlp.a2r1.0}{1.854}
\subletdefval{ev.hlp.a2r1.1}{2.021}
\subletdefval{ev.hlp.a2r1.2}{2.519}
\subletdefval{ev.hlp.a2r1.3}{3.649}
\subletdefval{ev.hlp.a2r1.4}{4.228}
\subletdefval{ev.hlp.a7g.y}{1.024}
\subletdefval{ev.hlp.bl5g.max16}{1.000}
\subletdefval{ev.hlp.bl6.gap}{0.0087}
\subletdefval{ev.hlp.gap.BL1}{1.47}
\subletdefval{ev.hlp.gap.BL1-BO}{1.45}
\subletdefval{ev.hlp.gap.BL1-GP}{1.48}
\subletdefval{ev.hlp.gap.BL1N}{1.49}
\subletdefval{ev.hlp.gap.BL3-0}{1.54}
\subletdefval{ev.hlp.gap.BL4}{1.99}
\subletdefval{ev.hlp.gap.BL5-cur}{1.37}
\subletdefval{ev.hlp.gap.BL5-tau60}{1.53}
\subletdefval{ev.hlp.gap.BL5N}{1.41}
\subletdefval{ev.hlp.prem.tau5}{0.0042}
\subletdefval{ev.hlp.price.I1}{1.000}
\subletdefval{ev.hlp.price.I2}{1.000}
\subletdefval{ev.hlp.price.I3}{1.000}
\subletdefval{ev.hlp.price.I4}{1.000}
\subletdefval{ev.hlp.r0med.BL1}{0.6172}
\subletdefval{ev.hlp.r0med.BL1-BO}{0.6056}
\subletdefval{ev.hlp.r0med.BL2}{0.6458}
\subletdefval{ev.hlp.r0med.BL3-0}{0.6570}
\subletdefval{ev.hlp.r0med.BL4}{0.8879}
\subletdefval{ev.hlp.r0med.BL5}{0.7089}
\subletdefval{ev.hlp.r0med.BL5-cur}{0.6288}
\subletdefval{ev.hlp.rc.A9-P}{0.0000}
\subletdefval{ev.hlp.rc.BL1}{0.0220}
\subletdefval{ev.hlp.rc.BL1-BO}{0.0066}
\subletdefval{ev.hlp.rc.BL1-GP}{0.0194}
\subletdefval{ev.hlp.rc.BL1N}{0.0030}
\subletdefval{ev.hlp.rc.BL2}{0.0296}
\subletdefval{ev.hlp.rc.BL3-0}{0.0088}
\subletdefval{ev.hlp.rc.BL4}{0.0001}
\subletdefval{ev.hlp.rc.BL5-cur}{0.0192}
\subletdefval{ev.hlp.rc.BL5-tau60}{0.0019}
\subletdefval{ev.hlp.rc.BL5N}{0.0077}
\subletdefval{ev.hlp.rc.MPC-T}{0.0039}
\subletdefval{ev.hlp.rc.Sublet}{0.0028}
\subletdefval{ev.hlp.w0min.BL1-BO}{1.0452}
\subletdefval{ev.hlp.w0min.BL2}{1.3834}
\subletdefval{ev.hlp.w0min.BL3-0}{1.4106}
\subletdefval{ev.hlp.w0min.BL4}{1.0226}
\subletdefval{ev.hlp.w0min.BL5}{1.0694}
\subletdefval{ev.hlp.w0min.BL5-cur}{1.0971}
\subletdefval{ev.iid.hi}{0.2}
\subletdefval{ev.iid.lo}{0.05}
\subletdefval{ev.l.a.rho}{16}
\subletdefval{ev.l.a2.ss.m64}{131.8}
\subletdefval{ev.l.a2r1.lo}{1.85}
\subletdefval{ev.l.a2th.hi}{22.2}
\subletdefval{ev.l.a2th.m64}{131.7}
\subletdefval{ev.l.a3.a2r1}{4.3\%}
\subletdefval{ev.l.a3.hi}{4.41}
\subletdefval{ev.l.bl5g.hi}{1.000}
\subletdefval{ev.l.bl5g.lo}{1.359}
\subletdefval{ev.l.cT}{16}
\subletdefval{ev.l.cert}{216}
\subletdefval{ev.l.cert.b}{36}
\subletdefval{ev.l.core}{1.514}
\subletdefval{ev.l.lba.m64}{8.23}
\subletdefval{ev.l.lbt.min}{1.003}
\subletdefval{ev.l.lbt.n}{1{,}638}
\subletdefval{ev.l.lim.m}{8}
\subletdefval{ev.l.mark.lim}{0.42\%}
\subletdefval{ev.l.mark.m64}{2.81}
\subletdefval{ev.l.mmax}{64}
\subletdefval{ev.l.o1b.max}{0.955}
\subletdefval{ev.l.o1b.n}{1{,}098}
\subletdefval{ev.l.rho}{16}
\subletdefval{ev.l.rho.8}{8}
\subletdefval{ev.l.rho.lo}{1.5}
\subletdefval{ev.l.rr.m64}{8.57}
\subletdefval{ev.l.seeds}{30}
\subletdefval{ev.l.small}{1.959}
\subletdefval{ev.l.t3000}{3{,}000}
\subletdefval{ev.l.t60}{60}
\subletdefval{ev.l.tight.16}{15.76}
\subletdefval{ev.l.tiid}{3{,}000}
\subletdefval{ev.l.trace}{1.253}
\subletdefval{ev.l.vpi.iid}{1.00}
\subletdefval{ev.l.vpi.ss}{6.54}
\subletdefval{ev.lenders.maas}{20}
\subletdefval{ev.lenders.spot}{4}
\subletdefval{ev.llm.l}{359}
\subletdefval{ev.llm.m}{30}
\subletdefval{ev.llm.s}{4}
\subletdefval{ev.menu.hmax}{240}
\subletdefval{ev.menu.prem}{0.42\%}
\subletdefval{ev.menu.prem.prot}{109\%}
\subletdefval{ev.ms4.share}{10\%}
\subletdefval{ev.o.e9.cap}{3}
\subletdefval{ev.o.e9.pairs}{3{,}855}
\subletdefval{ev.o.e9.speed}{34}
\subletdefval{ev.o.lag.bl1}{0.081}
\subletdefval{ev.o.lag.n}{4}
\subletdefval{ev.o.lag.r0}{0.632}
\subletdefval{ev.o.lag.sublet}{0.090}
\subletdefval{ev.o.pred.hi}{1.47}
\subletdefval{ev.o.pred.lo}{0.59}
\subletdefval{ev.o.pred.max}{2.564}
\subletdefval{ev.o.pred.n}{64}
\subletdefval{ev.o.s1.def}{28.4}
\subletdefval{ev.o.s1.hi}{51.7}
\subletdefval{ev.o.s1.lo}{\ensuremath{-}1.4}
\subletdefval{ev.o.s1.n}{51}
\subletdefval{ev.own.usd}{265{,}418}
\subletdefval{ev.pf.w1}{309}
\subletdefval{ev.pf.w2}{311}
\subletdefval{ev.pf.w3}{316}
\subletdefval{ev.pj.hi}{0.0054}
\subletdefval{ev.pj.lo}{\ensuremath{-}0.0030}
\subletdefval{ev.pj.n}{112}
\subletdefval{ev.pj.runs}{42}
\subletdefval{ev.pj.slots}{137}
\subletdefval{ev.regions}{5}
\subletdefval{ev.s.a.h0}{1.129}
\subletdefval{ev.s.a.h240}{2.839}
\subletdefval{ev.s.a.min}{1.103}
\subletdefval{ev.s.b.h0}{0.532}
\subletdefval{ev.s.b.h120}{0.988}
\subletdefval{ev.s.b.h240}{1.285}
\subletdefval{ev.s.b.h5}{0.541}
\subletdefval{ev.s.c.long}{2.209}
\subletdefval{ev.s.c.r.long}{1.1}
\subletdefval{ev.s.c.r.short}{1.5}
\subletdefval{ev.s.c.short}{0.731}
\subletdefval{ev.s.cells}{1{,}008}
\subletdefval{ev.s.dis}{275}
\subletdefval{ev.s.h120}{120}
\subletdefval{ev.s.h15}{15}
\subletdefval{ev.s.h240}{240}
\subletdefval{ev.s.h5}{5}
\subletdefval{ev.s.hbeta}{15}
\subletdefval{ev.s.hmu}{105}
\subletdefval{ev.s.overlap}{0.9\%}
\subletdefval{ev.s.r.h0}{1.765}
\subletdefval{ev.s.r.h240}{1.589}
\subletdefval{ev.s.tol}{0.5\%}
\subletdefval{ev.tau60.r0}{0.755}
\subletdefval{ev.weeks}{16}
\subletdefval{ev7.bl.all.r0.min}{0.008}
\subletdefval{ev7.bl.c2.r0}{0.048}
\subletdefval{ev7.bl.c2.w0}{0.131}
\subletdefval{ev7.bl.c2.w0.min}{0.064}
\subletdefval{ev7.bl.grid}{68}
\subletdefval{ev7.bl.mpc.r0}{0.022}
\subletdefval{ev7.bl.mpc.w0}{0.745}
\subletdefval{ev7.bl.oracle.wins}{15}
\subletdefval{ev7.bl.sp.llm1}{0.733}
\subletdefval{ev7.bl.sp.llm2}{0.819}
\subletdefval{ev7.e5.all1}{0.329}
\subletdefval{ev7.e5.cells}{13}
\subletdefval{ev7.e5.hold}{7}
\subletdefval{ev7.e5.long.hi}{0.015}
\subletdefval{ev7.e5.long.lo}{0.012}
\subletdefval{ev7.e5.short}{8}
\subletdefval{ev7.e8.cells}{36}
\subletdefval{ev7.e8.fl.sublet}{0.569}
\subletdefval{ev7.e8.fluid}{29}
\subletdefval{ev7.e8.growth}{20}
\subletdefval{ev7.e8.hi}{55\%}
\subletdefval{ev7.e8.lo}{21\%}
\subletdefval{ev7.e8.mc.n}{3}
\subletdefval{ev7.e8.rep.rr}{0.775}
\subletdefval{ev7.e8.rep.sublet}{0.772}
\subletdefval{ev7.e8.replay}{23}
\subletdefval{ev7.e8.rr.hi}{55\%}
\subletdefval{ev7.e8.rr.lo}{24\%}
\subletdefval{ev7.e8.save.fluid}{43.1}
\subletdefval{ev7.e8.save.replay}{22.8}
\subletdefval{ev7.e9.over}{7.9}
\subletdefval{ev7.e9.own}{10}
\subletdefval{ev7.e9.pairs}{3{,}855}
\subletdefval{ev7.e9.share}{3.3\%}
\subletdefval{ev7.fb.sens}{338}
\subletdefval{ev7.hlp.oos.rev.w0.max}{1.139}
\subletdefval{ev7.lag.id.pairs}{72}
\subletdefval{ev7.lag.margin}{0.047}
\subletdefval{ev7.lag.max}{0.104}
\subletdefval{ev7.lag.min}{0.020}
\subletdefval{ev7.lag.na.min}{0.015}
\subletdefval{ev7.lag.na.w0.wins}{8}
\subletdefval{ev7.lag.pj.runs}{40}
\subletdefval{ev7.lag.pj.slots}{979}
\subletdefval{ev7.lag.r0}{0.627}
\subletdefval{ev7.lag.runs}{112}
\subletdefval{ev7.lag.t60.r0}{0.819}
\subletdefval{ev7.lag.t60.w0}{0.852}
\subletdefval{ev7.lag.t60.w0.max}{1.175}
\subletdefval{ev7.lag.w0}{0.862}
\subletdefval{ev7.lag.w0.max}{0.932}
\subletdefval{ev7.lag.w0.min}{0.094}
\subletdefval{ev7.lag.wins}{16}
\subletdefval{ev7.oos.bt.hi}{34.7\%}
\subletdefval{ev7.oos.bt.lo}{9.2\%}
\subletdefval{ev7.oos.cells}{16}
\subletdefval{ev7.oos.fwd.below1}{14}
\subletdefval{ev7.oos.fwd.margin}{0.052}
\subletdefval{ev7.oos.fwd.shift}{0.014}
\subletdefval{ev7.oos.fwd.shift.max}{0.085}
\subletdefval{ev7.oos.fwd.vr.wins}{16}
\subletdefval{ev7.oos.fwd.vs.maas}{19}
\subletdefval{ev7.oos.fwd.vs.spot}{980}
\subletdefval{ev7.oos.fwd.w0}{15}
\subletdefval{ev7.oos.fwd.wins}{16}
\subletdefval{ev7.oos.rev.below1}{14}
\subletdefval{ev7.oos.rev.margin}{0.058}
\subletdefval{ev7.oos.rev.shift}{0.008}
\subletdefval{ev7.oos.rev.shift.max}{0.182}
\subletdefval{ev7.oos.rev.vr.wins}{15}
\subletdefval{ev7.oos.rev.vs.maas}{4}
\subletdefval{ev7.oos.rev.vs.spot}{980}
\subletdefval{ev7.oos.rev.w0}{15}
\subletdefval{ev7.oos.rev.wins}{15}
\subletdefval{ev7.oos.runs}{32}
\subletdefval{ev7.oos.w0.max}{1.141}
\subletdefval{ev7.oos.wins}{31}
\subletdefval{ev7.sens.alpha}{0.6}
\subletdefval{ev7.sens.alpha.m}{\ensuremath{-}0.175}
\subletdefval{ev7.sens.alphap}{0.6}
\subletdefval{ev7.sens.alphap.m}{\ensuremath{-}0.176}
\subletdefval{ev7.sens.fee.lo}{8}
\subletdefval{ev7.sens.fee.m}{\ensuremath{-}0.094}
\subletdefval{ev7.sens.fee.rho}{16}
\subletdefval{ev7.sens.fee16.w0}{1.060}
\subletdefval{ev7.sens.fee16.w0a9}{2.916}
\subletdefval{ev7.sens.gp.max}{0.027}
\subletdefval{ev7.sens.hi}{67}
\subletdefval{ev7.sens.hold}{49}
\subletdefval{ev7.sens.lo}{\ensuremath{-}11}
\subletdefval{ev7.sens.none}{4}
\subletdefval{ev7.sens.points}{58}
\subletdefval{ev7.sens.pw}{232}
\subletdefval{ev7.sens.pw.hold}{210}
\subletdefval{ev7.sens.some}{5}
\subletdefval{ev7.sens.wan}{1}
\subletdefval{ev7.sens.wan.hi}{10}
\subletdefval{ev7.sens.wan.hi.gbyte}{1.25}
\subletdefval{ev7.sens.wan.hi.save}{42}
\subletdefval{ev7.sens.wan.m}{\ensuremath{-}0.156}
\subletdefval{ev7.sens.weeks}{4}
\subletdefval{ev7.st.ad.pairs}{48}
\subletdefval{ev7.st.p.hi}{0.0124}
\subletdefval{ev7.st.p.lo}{0.0005}
\subletdefval{ev7.st.p.mid}{0.002}
\subletdefval{ev7.st.pj.runs}{6}
\subletdefval{ev7.st.pj.slots.hi}{17}
\subletdefval{ev7.st.pj.slots.lo}{16}
\subletdefval{ev7.st.pk.r0}{0.540}
\subletdefval{ev7.st.r0.p0}{0.535}
\subletdefval{ev7.st.r0.phi}{0.597}
\subletdefval{ev7.st.reg.lo}{0.5}
\subletdefval{ev7.st.reg.r0.hi}{0.578}
\subletdefval{ev7.st.reg.r0.lo}{0.558}
\subletdefval{ev8.cap.r1.final}{4.0\%}
\subletdefval{ev8.cap.r1.final.frac}{0.040}
\subletdefval{ev8.cap.r1.n}{88}
\subletdefval{ev8.cap.r1.scope}{760}
\subletdefval{ev8.cap.r2.cap}{0.734}
\subletdefval{ev8.cap.r2.sublet}{0.720}
\subletdefval{ev8.cap.r2.thr}{0.95}
\subletdefval{ev8.cap.r2.thr.sublet}{0.79}
\subletdefval{ev8.cap.r3.max}{0.460}
\subletdefval{ev8.cap.r3.n}{502}
\subletdefval{ev8.cap.r3w.max}{0.0072}
\subletdefval{ev8.cap.runs}{1{,}946}
\subletdefval{ev8.cap.sublet.runs}{278}
\subletdefval{ev8.q.att.s.w0}{98.5\%}
\subletdefval{ev8.q.att.s.ws}{77.4\%}
\subletdefval{ev8.q.e.w0}{37.0\%}
\subletdefval{ev8.q.e.ws}{24.0\%}
\subletdefval{ev8.q.slo.s}{0.25}
\subletdefval{ev8.q.wins.ws}{24}
\subletdefval{ev8.q.wstar}{2.5}
\subletdefval{ev9.bound.logfrom}{0.01}
\subletdefval{ev9.bound.runs}{190}
\subletdefval{ev9.loss.rho}{16}
\subletdefval{ev9.sens.rows}{10}
\subletdefval{intro.sublet.runs}{112}
\subletdefval{intro.used.ptt}{2.09}
\subletdefval{lend.alloc.ptt}{1.03}
\subletdefval{lend.buf.maas.a}{1.3\%}
\subletdefval{lend.buf.maas.b}{3.1\%}
\subletdefval{lend.buf.maas.c}{4.1\%}
\subletdefval{lend.buf.spot.a.hi}{83\%}
\subletdefval{lend.buf.spot.a.lo}{33\%}
\subletdefval{lend.corr.burst.hi}{0.24}
\subletdefval{lend.corr.burst.lo}{\ensuremath{-}0.01}
\subletdefval{lend.corr.code}{0.87}
\subletdefval{lend.corr.conv}{0.72}
\subletdefval{lend.drain.max}{49}
\subletdefval{lend.load.max}{240}
\subletdefval{lend.load.min}{61}
\subletdefval{lend.maas.clusters}{20}
\subletdefval{lend.offer.maas.c}{20}
\subletdefval{lend.offer.spot.b}{1}
\subletdefval{lend.offline.share}{60\%}
\subletdefval{lend.pool.gain}{1.44}
\subletdefval{lend.pred.lead.hi}{120}
\subletdefval{lend.pred.lead.lo}{15}
\subletdefval{lend.pred.prec.hi}{0.28}
\subletdefval{lend.pred.prec.lo}{0.11}
\subletdefval{lend.pred.recall.hi}{0.48}
\subletdefval{lend.pred.recall.lo}{0.27}
\subletdefval{lend.reclaims.maas.hi}{3.6}
\subletdefval{lend.reclaims.maas.lo}{2.1}
\subletdefval{lend.reclaims.spot.hi}{3.5}
\subletdefval{lend.reclaims.spot.lo}{1.2}
\subletdefval{lend.regions}{12}
\subletdefval{lend.rho.n}{10{,}968}
\subletdefval{lend.rho.share.all}{90.7\%}
\subletdefval{lend.rho.share.def}{92.1\%}
\subletdefval{lend.sm.clusters}{19}
\subletdefval{lend.sm.util}{20.6\%}
\subletdefval{lend.spot.days}{177}
\subletdefval{lend.spot.pools}{4}
\subletdefval{lend.win.a}{30}
\subletdefval{lend.win.b}{240}
\subletdefval{lend.win.c.h}{24}
\subletdefval{model.alpha.default}{0.399}
\subletdefval{model.hstarbeta.over.lambda}{3.51}
\subletdefval{model.route.min}{1}
\subletdefval{model.slot.min}{5}
\subletdefval{sa.a0}{2.85}
\subletdefval{sa.a5.405b.drain}{48.8}
\subletdefval{sa.a5.405b.g}{16}
\subletdefval{sa.a5.405b.kappa}{128{,}000}
\subletdefval{sa.a5.405b.kvgb}{188}
\subletdefval{sa.a5.405b.mig10}{150}
\subletdefval{sa.a5.405b.mig25}{60}
\subletdefval{sa.a5.405b.munn}{0.20}
\subletdefval{sa.a5.405b.prefill}{4{,}000}
\subletdefval{sa.a5.405b.recomp}{91}
\subletdefval{sa.a5.405b.setup2}{465}
\subletdefval{sa.a5.405b.tpot}{60}
\subletdefval{sa.a5.405b.w}{810}
\subletdefval{sa.a5.405b.win}{0.5333}
\subletdefval{sa.a5.70b.drain}{28.5}
\subletdefval{sa.a5.70b.g}{8}
\subletdefval{sa.a5.70b.kappa}{219{,}429}
\subletdefval{sa.a5.70b.kvgb}{119}
\subletdefval{sa.a5.70b.mig10}{95}
\subletdefval{sa.a5.70b.mig25}{38}
\subletdefval{sa.a5.70b.munn}{0.23}
\subletdefval{sa.a5.70b.prefill}{12{,}000}
\subletdefval{sa.a5.70b.recomp}{30}
\subletdefval{sa.a5.70b.setup2}{130}
\subletdefval{sa.a5.70b.tpot}{35}
\subletdefval{sa.a5.70b.w}{140}
\subletdefval{sa.a5.70b.win}{0.3048}
\subletdefval{sa.a5.8b.drain}{12.2}
\subletdefval{sa.a5.8b.g}{1}
\subletdefval{sa.a5.8b.kappa}{512{,}000}
\subletdefval{sa.a5.8b.kvgb}{48}
\subletdefval{sa.a5.8b.mig10}{38}
\subletdefval{sa.a5.8b.mig25}{15}
\subletdefval{sa.a5.8b.munn}{0.13}
\subletdefval{sa.a5.8b.prefill}{40{,}000}
\subletdefval{sa.a5.8b.recomp}{9}
\subletdefval{sa.a5.8b.setup2}{68}
\subletdefval{sa.a5.8b.tpot}{15}
\subletdefval{sa.a5.8b.w}{16}
\subletdefval{sa.a5.8b.win}{0.2133}
\subletdefval{sa.a5.bw.hi}{10}
\subletdefval{sa.a5.bw.lo}{2}
\subletdefval{sa.a5.conc}{128}
\subletdefval{sa.a5.init}{60}
\subletdefval{sa.alpha}{0.399}
\subletdefval{sa.alpha.raw}{0.3986}
\subletdefval{sa.alphap}{0.835}
\subletdefval{sa.ap}{5.97}
\subletdefval{sa.cat.L.g}{8}
\subletdefval{sa.cat.L.kv}{217}
\subletdefval{sa.cat.L.lam10}{96}
\subletdefval{sa.cat.L.lam2}{240}
\subletdefval{sa.cat.L.moe}{86.6\%}
\subletdefval{sa.cat.L.params}{359}
\subletdefval{sa.cat.L.prec}{8-bit}
\subletdefval{sa.cat.L.sh.gh}{0.176}
\subletdefval{sa.cat.L.sh.ih}{0.042}
\subletdefval{sa.cat.L.w}{359}
\subletdefval{sa.cat.L16.g}{16}
\subletdefval{sa.cat.L16.kv}{434}
\subletdefval{sa.cat.L16.lam10}{132}
\subletdefval{sa.cat.L16.lam2}{419}
\subletdefval{sa.cat.L16.params}{359}
\subletdefval{sa.cat.L16.prec}{16-bit}
\subletdefval{sa.cat.L16.w}{718}
\subletdefval{sa.cat.Lg4.g}{4}
\subletdefval{sa.cat.Lg4.kv}{53}
\subletdefval{sa.cat.Lg4.lam10}{84}
\subletdefval{sa.cat.Lg4.lam2}{178}
\subletdefval{sa.cat.Lg4.params}{235}
\subletdefval{sa.cat.Lg4.prec}{8-bit}
\subletdefval{sa.cat.Lg4.w}{235}
\subletdefval{sa.cat.M.g}{1}
\subletdefval{sa.cat.M.kv}{12}
\subletdefval{sa.cat.M.lam10}{66}
\subletdefval{sa.cat.M.lam2}{90}
\subletdefval{sa.cat.M.moe}{21.0\%}
\subletdefval{sa.cat.M.params}{30}
\subletdefval{sa.cat.M.prec}{16-bit}
\subletdefval{sa.cat.M.sh.gh}{0.406}
\subletdefval{sa.cat.M.sh.ih}{0.376}
\subletdefval{sa.cat.M.w}{60}
\subletdefval{sa.cat.Mg2.g}{2}
\subletdefval{sa.cat.Mg2.kv}{84}
\subletdefval{sa.cat.Mg2.lam10}{66}
\subletdefval{sa.cat.Mg2.lam2}{90}
\subletdefval{sa.cat.Mg2.params}{30}
\subletdefval{sa.cat.Mg2.prec}{16-bit}
\subletdefval{sa.cat.Mg2.w}{60}
\subletdefval{sa.cat.S.g}{1}
\subletdefval{sa.cat.S.kv}{64}
\subletdefval{sa.cat.S.lam10}{61}
\subletdefval{sa.cat.S.lam2}{64}
\subletdefval{sa.cat.S.moe}{6.5\%}
\subletdefval{sa.cat.S.params}{4}
\subletdefval{sa.cat.S.prec}{16-bit}
\subletdefval{sa.cat.S.sh.gh}{0.418}
\subletdefval{sa.cat.S.sh.ih}{0.582}
\subletdefval{sa.cat.S.w}{8}
\subletdefval{sa.cfg.c0q}{75}
\subletdefval{sa.cfg.delta1}{0.05}
\subletdefval{sa.cfg.kv}{0}
\subletdefval{sa.cfg.laygpus}{8}
\subletdefval{sa.cfg.leaseq}{25}
\subletdefval{sa.cfg.mu}{1}
\subletdefval{sa.cfg.nlayers}{8}
\subletdefval{sa.cfg.phi}{1}
\subletdefval{sa.cfg.sS}{0.25}
\subletdefval{sa.cfg.smooth}{15}
\subletdefval{sa.cfg.tight}{0.50}
\subletdefval{sa.cfg.tlimit}{300}
\subletdefval{sa.cfg.u}{8}
\subletdefval{sa.cross.02}{18.3}
\subletdefval{sa.cross.05}{20.5}
\subletdefval{sa.cross.1}{25.6}
\subletdefval{sa.cross5.02}{91.6}
\subletdefval{sa.cross5.05}{102.5}
\subletdefval{sa.cross5.1}{127.9}
\subletdefval{sa.gmem.141}{0.2033}
\subletdefval{sa.gmem.179}{0.1780}
\subletdefval{sa.gmem.80}{3.4\%}
\subletdefval{sa.gmem.96up}{74\%}
\subletdefval{sa.hmu.over.lam}{6.81}
\subletdefval{sa.hmu.over.lam.1}{1.16}
\subletdefval{sa.ir.mult.5}{1.004}
\subletdefval{sa.lit.gbps1}{1}
\subletdefval{sa.munn.bt.hi}{0.17}
\subletdefval{sa.munn.bt.lo}{0.10}
\subletdefval{sa.peer.gbps}{100}
\subletdefval{sa.peer.init}{0.5}
\subletdefval{sa.prewarm}{0.597}
\subletdefval{sa.q.gpu}{7.15}
\subletdefval{sa.rho2.1h.1min}{17.4}
\subletdefval{sa.rho2.1h.5min}{18.5}
\subletdefval{sa.rho2.spot.1min}{51.3}
\subletdefval{sa.rho2.spot.5min}{85.5}
\subletdefval{sa.rho2.spot.ir}{85.8}
\subletdefval{sa.t38.r0.hmu.02}{0.28}
\subletdefval{sa.t38.r0.hmu.10}{1.4}
\subletdefval{sa.t38.r0.hmu.20}{8.2}
\subletdefval{sa.t38.r0.lam}{1.2}
\subletdefval{sa.t38.r0.rho.aep82}{1.00}
\subletdefval{sa.t38.r0.rho.h}{1.00}
\subletdefval{sa.t38.r0.rho.spot}{1.02}
\subletdefval{sa.t38.r1.hmu.02}{2.4}
\subletdefval{sa.t38.r1.hmu.10}{12}
\subletdefval{sa.t38.r1.hmu.20}{70}
\subletdefval{sa.t38.r1.lam}{10.3}
\subletdefval{sa.t38.r1.rho.aep82}{1.01}
\subletdefval{sa.t38.r1.rho.h}{1.00}
\subletdefval{sa.t38.r1.rho.spot}{1.20}
\subletdefval{sa.t38.r2.hb}{2.6}
\subletdefval{sa.t38.r2.hmu.02}{14}
\subletdefval{sa.t38.r2.hmu.10}{72}
\subletdefval{sa.t38.r2.hmu.20}{7.0}
\subletdefval{sa.t38.r2.lam}{61.6}
\subletdefval{sa.t38.r2.rho.aep82}{1.06}
\subletdefval{sa.t38.r2.rho.h}{1.01}
\subletdefval{sa.t38.r2.rho.spot}{2.20}
\subletdefval{sa.t38.r3.hb}{6.5}
\subletdefval{sa.t38.r3.hmu.02}{30}
\subletdefval{sa.t38.r3.hmu.10}{2.5}
\subletdefval{sa.t38.r3.hmu.20}{15}
\subletdefval{sa.t38.r3.lam}{128}
\subletdefval{sa.t38.r3.rho.aep82}{1.12}
\subletdefval{sa.t38.r3.rho.h}{1.03}
\subletdefval{sa.t38.r3.rho.spot}{3.50}
\subletdefval{sa.t38.r4.hb}{26}
\subletdefval{sa.t38.r4.hmu.02}{1.8}
\subletdefval{sa.t38.r4.hmu.10}{9.0}
\subletdefval{sa.t38.r4.hmu.20}{53}
\subletdefval{sa.t38.r4.lam}{465}
\subletdefval{sa.t38.r4.rho.aep82}{1.45}
\subletdefval{sa.t38.r4.rho.h}{1.11}
\subletdefval{sa.t38.r4.rho.spot}{10.1}
\subletdefval{sa.t38.r5.hb}{62}
\subletdefval{sa.t38.r5.hmu.02}{4.2}
\subletdefval{sa.t38.r5.hmu.10}{21}
\subletdefval{sa.t38.r5.hmu.20}{123}
\subletdefval{sa.t38.r5.lam}{18}
\subletdefval{sa.t38.r5.rho.aep82}{2.04}
\subletdefval{sa.t38.r5.rho.h}{1.26}
\subletdefval{sa.t38.r5.rho.spot}{22.1}
\subletdefval{sa.t39.L.a510GBps.hb}{35}
\subletdefval{sa.t39.L.a510GBps.hmin}{5}
\subletdefval{sa.t39.L.a510GBps.hmu.02}{22}
\subletdefval{sa.t39.L.a510GBps.hmu.10}{1.9}
\subletdefval{sa.t39.L.a510GBps.hmu.20}{11}
\subletdefval{sa.t39.L.a510GBps.lam}{96}
\subletdefval{sa.t39.L.a510GBps.rho.1h}{1.09}
\subletdefval{sa.t39.L.a510GBps.rho.spot}{2.12}
\subletdefval{sa.t39.L.a52GBps.hb}{9.0}
\subletdefval{sa.t39.L.a52GBps.hmin}{10}
\subletdefval{sa.t39.L.a52GBps.hmu.02}{56}
\subletdefval{sa.t39.L.a52GBps.hmu.10}{4.7}
\subletdefval{sa.t39.L.a52GBps.hmu.20}{27}
\subletdefval{sa.t39.L.a52GBps.lam}{240}
\subletdefval{sa.t39.L.a52GBps.rho.1h}{1.21}
\subletdefval{sa.t39.L.a52GBps.rho.spot}{3.79}
\subletdefval{sa.t39.L.coldwan1gbps.hb}{162}
\subletdefval{sa.t39.L.coldwan1gbps.hmin}{240}
\subletdefval{sa.t39.L.coldwan1gbps.hmu.02}{11}
\subletdefval{sa.t39.L.coldwan1gbps.hmu.10}{56}
\subletdefval{sa.t39.L.coldwan1gbps.hmu.20}{326}
\subletdefval{sa.t39.L.coldwan1gbps.lam}{48}
\subletdefval{sa.t39.L.coldwan1gbps.rho.1h}{3.55}
\subletdefval{sa.t39.L.coldwan1gbps.rho.spot}{34.5}
\subletdefval{sa.t39.L.warmpeerrdma.hmin}{0}
\subletdefval{sa.t39.L.warmpeerrdma.hmu.02}{0.95}
\subletdefval{sa.t39.L.warmpeerrdma.hmu.10}{4.8}
\subletdefval{sa.t39.L.warmpeerrdma.hmu.20}{28}
\subletdefval{sa.t39.L.warmpeerrdma.lam}{4.1}
\subletdefval{sa.t39.L.warmpeerrdma.rho.1h}{1.00}
\subletdefval{sa.t39.L.warmpeerrdma.rho.spot}{1.05}
\subletdefval{sa.t39.M.a510GBps.hmin}{0}
\subletdefval{sa.t39.M.a510GBps.hmu.02}{15}
\subletdefval{sa.t39.M.a510GBps.hmu.10}{77}
\subletdefval{sa.t39.M.a510GBps.hmu.20}{7.5}
\subletdefval{sa.t39.M.a510GBps.lam}{66}
\subletdefval{sa.t39.M.a510GBps.rho.1h}{1.06}
\subletdefval{sa.t39.M.a510GBps.rho.spot}{1.77}
\subletdefval{sa.t39.M.a52GBps.hb}{15}
\subletdefval{sa.t39.M.a52GBps.hmin}{5}
\subletdefval{sa.t39.M.a52GBps.hmu.02}{21}
\subletdefval{sa.t39.M.a52GBps.hmu.10}{1.8}
\subletdefval{sa.t39.M.a52GBps.hmu.20}{10}
\subletdefval{sa.t39.M.a52GBps.lam}{90}
\subletdefval{sa.t39.M.a52GBps.rho.1h}{1.08}
\subletdefval{sa.t39.M.a52GBps.rho.spot}{2.05}
\subletdefval{sa.t39.M.coldwan1gbps.hb}{23}
\subletdefval{sa.t39.M.coldwan1gbps.hmin}{30}
\subletdefval{sa.t39.M.coldwan1gbps.hmu.02}{1.9}
\subletdefval{sa.t39.M.coldwan1gbps.hmu.10}{9.3}
\subletdefval{sa.t39.M.coldwan1gbps.hmu.20}{55}
\subletdefval{sa.t39.M.coldwan1gbps.lam}{480}
\subletdefval{sa.t39.M.coldwan1gbps.rho.1h}{1.43}
\subletdefval{sa.t39.M.coldwan1gbps.rho.spot}{6.60}
\subletdefval{sa.t39.M.warmpeerrdma.hmin}{0}
\subletdefval{sa.t39.M.warmpeerrdma.hmu.02}{1.2}
\subletdefval{sa.t39.M.warmpeerrdma.hmu.10}{6.2}
\subletdefval{sa.t39.M.warmpeerrdma.hmu.20}{36}
\subletdefval{sa.t39.M.warmpeerrdma.lam}{5.3}
\subletdefval{sa.t39.M.warmpeerrdma.rho.1h}{1.00}
\subletdefval{sa.t39.M.warmpeerrdma.rho.spot}{1.06}
\subletdefval{sa.t39.S.a510GBps.hmin}{0}
\subletdefval{sa.t39.S.a510GBps.hmu.02}{14}
\subletdefval{sa.t39.S.a510GBps.hmu.10}{71}
\subletdefval{sa.t39.S.a510GBps.hmu.20}{6.9}
\subletdefval{sa.t39.S.a510GBps.lam}{61}
\subletdefval{sa.t39.S.a510GBps.rho.1h}{1.05}
\subletdefval{sa.t39.S.a510GBps.rho.spot}{1.71}
\subletdefval{sa.t39.S.a52GBps.hmin}{0}
\subletdefval{sa.t39.S.a52GBps.hmu.02}{15}
\subletdefval{sa.t39.S.a52GBps.hmu.10}{75}
\subletdefval{sa.t39.S.a52GBps.hmu.20}{7.3}
\subletdefval{sa.t39.S.a52GBps.lam}{64}
\subletdefval{sa.t39.S.a52GBps.rho.1h}{1.06}
\subletdefval{sa.t39.S.a52GBps.rho.spot}{1.75}
\subletdefval{sa.t39.S.warmpeerrdma.hmin}{0}
\subletdefval{sa.t39.S.warmpeerrdma.hmu.02}{0.27}
\subletdefval{sa.t39.S.warmpeerrdma.hmu.10}{1.3}
\subletdefval{sa.t39.S.warmpeerrdma.hmu.20}{7.8}
\subletdefval{sa.t39.S.warmpeerrdma.lam}{1.1}
\subletdefval{sa.t39.S.warmpeerrdma.rho.1h}{1.00}
\subletdefval{sa.t39.S.warmpeerrdma.rho.spot}{1.01}
\subletdefval{sb.coa.exh.T}{9}
\subletdefval{sb.coa.exh.excess}{11\%}
\subletdefval{sb.coa.exh.t4}{1.2000}
\subletdefval{sb.coa.local.T}{24}
\subletdefval{sb.coa.local.excess}{2.1\%}
\subletdefval{sb.coa.local.t4}{2.2857}
\subletdefval{sb.o1g.det.hi}{1.4444}
\subletdefval{sb.o1g.det.lo}{2.7778}
\subletdefval{sb.o1g.ratio.hi}{0.85}
\subletdefval{sb.o1g.ratio.lo}{0.63}
\subletdefval{sbadd.aud.inst}{3{,}000}
\subletdefval{sbadd.chk.inst}{722}
\subletdefval{sbadd.chk.pairs}{5{,}776}
\subletdefval{sbadd.k2.det.r16.d1024}{16.7500}
\subletdefval{sbadd.k2.det.r16.d256}{16.0000}
\subletdefval{sbadd.k2.det.r16.d4096}{16.9375}
\subletdefval{sbadd.k2.det.r2.d16}{2.7500}
\subletdefval{sbadd.k2.det.r2.d4}{2.0000}
\subletdefval{sbadd.k2.det.r2.d64}{2.9375}
\subletdefval{sbadd.k2.det.r4.d16}{4.0000}
\subletdefval{sbadd.k2.det.r4.d256}{4.9375}
\subletdefval{sbadd.k2.det.r4.d64}{4.7500}
\subletdefval{sbadd.k2.det.r8.d1024}{8.9375}
\subletdefval{sbadd.k2.det.r8.d256}{8.7500}
\subletdefval{sbadd.k2.det.r8.d64}{8.0000}
\subletdefval{sbadd.k2.points}{21}
\subletdefval{sbadd.k2.rhi.r16.d1024}{12.9620}
\subletdefval{sbadd.k2.rhi.r16.d256}{8.2581}
\subletdefval{sbadd.k2.rhi.r16.d4096}{15.1144}
\subletdefval{sbadd.k2.rhi.r2.d16}{2.0164}
\subletdefval{sbadd.k2.rhi.r2.d4}{2.0000}
\subletdefval{sbadd.k2.rhi.r2.d64}{2.1696}
\subletdefval{sbadd.k2.rhi.r4.d16}{2.3366}
\subletdefval{sbadd.k2.rhi.r4.d256}{3.8630}
\subletdefval{sbadd.k2.rhi.r4.d64}{3.4134}
\subletdefval{sbadd.k2.rhi.r8.d1024}{7.5866}
\subletdefval{sbadd.k2.rhi.r8.d256}{6.5657}
\subletdefval{sbadd.k2.rhi.r8.d64}{4.2684}
\subletdefval{sbadd.k2.rlo.r16.d1024}{12.9620}
\subletdefval{sbadd.k2.rlo.r16.d256}{8.2581}
\subletdefval{sbadd.k2.rlo.r16.d4096}{15.1141}
\subletdefval{sbadd.k2.rlo.r2.d16}{2.0163}
\subletdefval{sbadd.k2.rlo.r2.d4}{2.0000}
\subletdefval{sbadd.k2.rlo.r2.d64}{2.1696}
\subletdefval{sbadd.k2.rlo.r4.d16}{2.3366}
\subletdefval{sbadd.k2.rlo.r4.d256}{3.8630}
\subletdefval{sbadd.k2.rlo.r4.d64}{3.4134}
\subletdefval{sbadd.k2.rlo.r8.d1024}{7.5866}
\subletdefval{sbadd.k2.rlo.r8.d256}{6.5657}
\subletdefval{sbadd.k2.rlo.r8.d64}{4.2684}
\subletdefval{sbadd.k2.rr.r16.d1024}{16.0000}
\subletdefval{sbadd.k2.rr.r16.d256}{16.0000}
\subletdefval{sbadd.k2.rr.r16.d4096}{16.0000}
\subletdefval{sbadd.k2.rr.r4.d16}{4.0000}
\subletdefval{sbadd.k2.rr.r4.d256}{4.0000}
\subletdefval{sbadd.k2.rr.r4.d64}{4.0000}
\subletdefval{sbadd.k2.rr.r8.d1024}{8.0000}
\subletdefval{sbadd.k2.rr.r8.d256}{8.0000}
\subletdefval{sbadd.k2.rr.r8.d64}{8.0000}
\subletdefval{sbadd.k2.rrlo.r16.d1024}{16.0000}
\subletdefval{sbadd.k2.rrlo.r16.d256}{16.0000}
\subletdefval{sbadd.k2.rrlo.r16.d4096}{16.0000}
\subletdefval{sbadd.k2.rrlo.r4.d16}{4.0000}
\subletdefval{sbadd.k2.rrlo.r4.d256}{4.0000}
\subletdefval{sbadd.k2.rrlo.r4.d64}{4.0000}
\subletdefval{sbadd.k2.rrlo.r8.d1024}{8.0000}
\subletdefval{sbadd.k2.rrlo.r8.d256}{8.0000}
\subletdefval{sbadd.k2.rrlo.r8.d64}{8.0000}
\subletdefval{sc.c7.ex.exact}{1.7763}
\subletdefval{sc.c7.ex.exact2}{1.6775}
\subletdefval{sc.c7.ex.rig}{1.7762}
\subletdefval{sc.c7.proviso}{0.6993}
\subletdefval{sc.l1.n}{400}
\subletdefval{sc.p10.h0}{2.2222}
\subletdefval{sc.p10.h075}{2.0464}
\subletdefval{sc.p10.h15}{1.8335}
\subletdefval{sc.p10.mu1.h15}{2.0256}
\subletdefval{sc.p7.cert.menu}{3.4999}
\subletdefval{sc.p7.cert.rrl}{3.2360}
\subletdefval{sc.p7.ex.menu}{3.5000}
\subletdefval{sc.p7.ex.rrl}{3.2727}
\subletdefval{sc.p8.a3.ex.a}{1.8328}
\subletdefval{sc.p8.a3.ex.c}{1.9277}
\subletdefval{sc.p8.a3.ex.d}{2.0714}
\subletdefval{sc.p8.a3.por.a}{1.072}
\subletdefval{sc.p8.a3.por.c}{1.129}
\subletdefval{sc.p8.a3.por.d}{1.216}
\subletdefval{sc.p8.a3.rig.a}{1.8240}
\subletdefval{sc.p8.a3.rig.c}{1.9205}
\subletdefval{sc.p8.a3.rig.d}{2.0673}
\subletdefval{sc.p8.cross.cert}{2.641}
\subletdefval{sc.p8.cross.hi}{2.641}
\subletdefval{sc.p8.cross.lo}{2.632}
\subletdefval{sc.p8.def.gap}{0.0297}
\subletdefval{sc.p8.def.ngap}{12}
\subletdefval{sc.p8.def.plans}{3.326}
\subletdefval{sc.p8.f3.b12}{1.9999}
\subletdefval{sc.p8.f3.b123}{2.3900}
\subletdefval{sc.p8.f3.exact}{2.4000}
\subletdefval{sc.p8.ins.max}{0.0143}
\subletdefval{sc.p8.ins.min}{\ensuremath{-}0.0005}
\subletdefval{sc.p8.ma.quad}{2.8396}
\subletdefval{sc.p8.ma.warm}{2.80}
\subletdefval{sc.p8.scan.rows}{1{,}120}
\subletdefval{sc.p8.tau0.median}{0.0138}
\subletdefval{sc.p8.tau0.min}{\ensuremath{-}0.0001}
\subletdefval{sc.p8.tau0.nontight}{11}
\subletdefval{sc.p8.tau0.rows}{580}
\subletdefval{sc.p8.tau0.tight}{569}
\subletdefval{sc.p8.tol}{0.035}
\subletdefval{sc.p8.upgrade}{0}
\subletdefval{sc.p9.c11}{2.1724}
\subletdefval{sc.p9.eq}{101}
\subletdefval{sc.p9.ex.h}{2.1724}
\subletdefval{sc.p9.ex.tau}{2.5087}
\subletdefval{sc.p9.exc}{7}
\subletdefval{sc.p9.lease.a}{20}
\subletdefval{sc.p9.lease.b}{36}
\subletdefval{sc.p9.n}{108}
\subletdefval{sc.p9.nac}{1.9944}
\subletdefval{sc.p9.pl.menu.sw}{1.7692}
\subletdefval{sc.p9.pl.rrl}{2.5385}
\subletdefval{sc.p9.pl.sw}{2.0000}
\subletdefval{sc.r11.det}{1.9277}
\subletdefval{sc.r11.f05}{1.6208}
\subletdefval{sc.r11.f06}{1.6058}
\subletdefval{sc.r11.f075}{1.6049}
\subletdefval{sc.r11.mix.p1}{0.82}
\subletdefval{sc.r11.mix.p2}{0.67}
\subletdefval{sc.r11.mix.v1}{1.4342}
\subletdefval{sc.r11.mix.v2}{1.5115}
\subletdefval{sc.r11.pl0}{1.6275}
\subletdefval{sc.r11.pl3}{1.3631}
\subletdefval{sc.r11.rand}{1.4934}
\subletdefval{sc.sw.agree}{16}
\subletdefval{sc.sw.agree.n}{16}
\subletdefval{sc.sw.algfail}{1.7107}
\subletdefval{sc.sw.cross.cert}{1.908}
\subletdefval{sc.sw.cross.hi}{1.907}
\subletdefval{sc.sw.cross.lo}{1.898}
\subletdefval{sc.sw.ex08}{4.50}
\subletdefval{sc.sw.hmu}{4.868}
\subletdefval{sc.sw.hmu.l}{6.81}
\subletdefval{sc.sw.ins.ex}{0.1512}
\subletdefval{sc.sw.ins.h}{0.1543}
\subletdefval{sc.sw.ins.hl}{0.215}
\subletdefval{sc.sw.ins.re}{0.2016}
\subletdefval{sc.sw.lam}{0.715}
\subletdefval{sc.sw.por0}{1.308}
\subletdefval{sc.t6.draws}{200{,}000}
\subletdefval{sc.t6.draws.alpha}{0.97}
\subletdefval{sc.t6.draws.viol}{0}
\subletdefval{sc.t6.exact.excess}{\ensuremath{2.2\times10^{-16}}}
\subletdefval{sc.t6.exact.menu}{654}
\subletdefval{sc.t6.exact.rrl}{84}
\subletdefval{sc.t6.fail.k}{46}
\subletdefval{sc.t6.fail.n}{46}
\subletdefval{sc.t6.inf.lb}{2.366}
\subletdefval{sc.t6.lb.at}{\ensuremath{3\times10^{-5}}}
\subletdefval{sc.t6.sim.a}{120}
\subletdefval{sc.t6.sim.b}{120}
\subletdefval{sc.t6.sim.c}{60}
\subletdefval{sc.t6.sim.exa}{\ensuremath{-2.9\times10^{-9}}}
\subletdefval{sc.t6.sim.exb}{\ensuremath{-3.4\times10^{-9}}}
\subletdefval{sc.t6.sim.exc}{\ensuremath{-3.9\times10^{-9}}}
\subletdefval{sc.t6.sim.excess}{\ensuremath{-2.9\times10^{-9}}}
\subletdefval{sc.t6.sim.total}{300}
\subletdefval{sd.cap.checks}{424}
\subletdefval{se.boot.b}{2{,}000}
\subletdefval{se.conf.e3.runs}{240}
\subletdefval{se.conf.fam.runs}{4{,}517}
\subletdefval{se.conf.grid.runs}{1{,}619}
\subletdefval{se.conf.main.runs}{2{,}464}
\subletdefval{se.conf.notok}{0}
\subletdefval{se.conf.runs}{9{,}596}
\subletdefval{se.conf.second.runs}{588}
\subletdefval{se.conf.seeds.runs}{168}
\subletdefval{se.e1.dual}{337.9}
\subletdefval{se.e1.inc}{344.9}
\subletdefval{se.e1.lp}{252.2}
\subletdefval{se.e11.fam.ps.hi}{9}
\subletdefval{se.e11.fam.ps.lo}{0}
\subletdefval{se.e11.ps.hi}{2}
\subletdefval{se.e11.ps.lo}{0}
\subletdefval{se.e11.runs}{15{,}743}
\subletdefval{se.e2.below}{0}
\subletdefval{se.e2.episodes}{1{,}534{,}113}
\subletdefval{se.e7a.al}{1}
\subletdefval{se.e7a.caps}{7}
\subletdefval{se.e7a.modes}{6}
\subletdefval{se.e7m.al.hi}{4}
\subletdefval{se.e7m.al.lo}{1}
\subletdefval{se.e7m.ps.hi}{2}
\subletdefval{se.e7m.ps.lo}{0}
\subletdefval{se.e7s.al}{1}
\subletdefval{se.e7s.modes}{5}
\subletdefval{se.gap.hi}{0.0253}
\subletdefval{se.gap.lo}{0.0136}
\subletdefval{se.maxvars}{200{,}000}
\subletdefval{se.tests.quick}{2{,}367}
\subletdefval{se.tests.repro}{9}
\subletdefval{sf.ci}{95\%}
\subletdefval{sf.e1.a2th.tr16}{22.2}
\subletdefval{sf.e1.bl5g.tr16}{1.000}
\subletdefval{sf.e10.mark.lim}{1.9\%}
\subletdefval{sf.e10.seeds}{30}
\subletdefval{sf.e10.vpi.iid.m16}{1.00}
\subletdefval{sf.e10.vpi.iid.m2}{1.00}
\subletdefval{sf.e10.vpi.iid.m32}{1.01}
\subletdefval{sf.e10.vpi.iid.m4}{1.00}
\subletdefval{sf.e10.vpi.iid.m64}{1.00}
\subletdefval{sf.e10.vpi.iid.m8}{1.01}
\subletdefval{sf.e10.vpi.ss.m16}{3.09}
\subletdefval{sf.e10.vpi.ss.m2}{0.69}
\subletdefval{sf.e10.vpi.ss.m32}{4.74}
\subletdefval{sf.e10.vpi.ss.m4}{1.14}
\subletdefval{sf.e10.vpi.ss.m64}{6.54}
\subletdefval{sf.e10.vpi.ss.m8}{1.90}
\subletdefval{sf.e10b.a3.m2}{1.87}
\subletdefval{sf.e10b.a4.m2}{2.45}
\subletdefval{sf.e10b.agree}{1.3\%}
\subletdefval{sf.e10b.empty}{2}
\subletdefval{sf.e10b.runs}{10}
\subletdefval{sf.e11.abort.bl5g.eg}{62\%}
\subletdefval{sf.e11.abort.bl5g.tr}{19\%}
\subletdefval{sf.e11.at.a7g}{41\%}
\subletdefval{sf.e11.at.bl1g}{44\%}
\subletdefval{sf.e11.at.bl5g}{28\%}
\subletdefval{sf.e11.bl5g.rbest.max}{1.07}
\subletdefval{sf.e11.cert.max}{1.0000}
\subletdefval{sf.e11.cert.n}{1{,}394}
\subletdefval{sf.e11.cert.ncore}{530}
\subletdefval{sf.e11.cert.nfull}{864}
\subletdefval{sf.e11.cert.runs}{6{,}140}
\subletdefval{sf.e11.fam.bl5g.f1}{15.2}
\subletdefval{sf.e11.fam.env.f1}{55.7}
\subletdefval{sf.e11.fam.f3.hi}{3{,}727}
\subletdefval{sf.e11.fam.f3.lo}{2{,}602}
\subletdefval{sf.e11.price.max}{1.41}
\subletdefval{sf.e11.price.min}{0.84}
\subletdefval{sf.e11.w0.a6.max}{1.88}
\subletdefval{sf.e11.w0.bl1.max}{1.51}
\subletdefval{sf.e11.w0g.a7g}{1.024}
\subletdefval{sf.e11.w0g.bl1g}{1.024}
\subletdefval{sf.e11.w0g.bl5g}{1.018}
\subletdefval{sf.e11.w0g.max}{1.02}
\subletdefval{sf.e1rot.a3.m4}{6.71}
\subletdefval{sf.e1rot.a3.m64}{20.7}
\subletdefval{sf.e1rot.rot.m4}{4.87}
\subletdefval{sf.e1rot.rot.m64}{19.6}
\subletdefval{sf.e2.cost.h0}{0.53}
\subletdefval{sf.e2.hmu.02}{0.35}
\subletdefval{sf.e2.hmu.05}{0.87}
\subletdefval{sf.e2.hmu.2}{3.49}
\subletdefval{sf.e2.hmu.full2}{10.2}
\subletdefval{sf.e2.lam}{0.715}
\subletdefval{sf.e2.pool.max}{1.08}
\subletdefval{sf.e2.pool.whole.max}{1.80}
\subletdefval{sf.e2.por.mu02}{1.026}
\subletdefval{sf.e2.por.mu2}{1.188}
\subletdefval{sf.e2.por.sw2}{1.308}
\subletdefval{sf.e3.a6.loads.sh}{31.5}
\subletdefval{sf.e3.a6.loads.si}{279}
\subletdefval{sf.e3.a6.util.sh}{0.83}
\subletdefval{sf.e3.a6.util.si}{0.31}
\subletdefval{sf.e3.opt.hi}{1.21}
\subletdefval{sf.e4.a2.a}{2.70}
\subletdefval{sf.e4.a2.b}{2.63}
\subletdefval{sf.e4.a5.a.hi}{2.02}
\subletdefval{sf.e4.a5.a.lo}{1.03}
\subletdefval{sf.e4.wk.azure.0.2.prev.a5}{1.04}
\subletdefval{sf.e4.wk.azure.0.2.prev.pd}{1.04}
\subletdefval{sf.e4.wk.azure.0.5.prev.a5}{1.05}
\subletdefval{sf.e4.wk.azure.0.5.prev.pd}{1.03}
\subletdefval{sf.e4.wk.azure.1.amp0.5.a5}{0.99}
\subletdefval{sf.e4.wk.azure.1.amp0.5.pd}{1.02}
\subletdefval{sf.e4.wk.azure.1.amp0.75.a5}{1.00}
\subletdefval{sf.e4.wk.azure.1.amp0.75.pd}{1.00}
\subletdefval{sf.e4.wk.azure.1.amp1.25.a5}{1.11}
\subletdefval{sf.e4.wk.azure.1.amp1.25.pd}{1.07}
\subletdefval{sf.e4.wk.azure.1.amp1.5.a5}{1.21}
\subletdefval{sf.e4.wk.azure.1.amp1.5.pd}{1.15}
\subletdefval{sf.e4.wk.azure.1.del_p90.a5}{1.03}
\subletdefval{sf.e4.wk.azure.1.del_p90.pd}{1.04}
\subletdefval{sf.e4.wk.azure.1.empty.a5}{1.13}
\subletdefval{sf.e4.wk.azure.1.empty.pd}{1.13}
\subletdefval{sf.e4.wk.azure.1.exact.a5}{0.59}
\subletdefval{sf.e4.wk.azure.1.exact.pd}{0.80}
\subletdefval{sf.e4.wk.azure.1.inj3x30.a5}{1.31}
\subletdefval{sf.e4.wk.azure.1.inj3x30.pd}{1.33}
\subletdefval{sf.e4.wk.azure.1.phase120.a5}{1.34}
\subletdefval{sf.e4.wk.azure.1.phase120.pd}{1.25}
\subletdefval{sf.e4.wk.azure.1.phase15.a5}{1.06}
\subletdefval{sf.e4.wk.azure.1.phase15.pd}{1.06}
\subletdefval{sf.e4.wk.azure.1.phase30.a5}{1.09}
\subletdefval{sf.e4.wk.azure.1.phase30.pd}{1.08}
\subletdefval{sf.e4.wk.azure.1.phase60.a5}{1.16}
\subletdefval{sf.e4.wk.azure.1.phase60.pd}{1.16}
\subletdefval{sf.e4.wk.azure.1.prev.a5}{1.05}
\subletdefval{sf.e4.wk.azure.1.prev.pd}{1.04}
\subletdefval{sf.e4.wk.azure.2.prev.a5}{1.05}
\subletdefval{sf.e4.wk.azure.2.prev.pd}{1.04}
\subletdefval{sf.e4.wk.burstgpt.0.2.prev.a5}{1.28}
\subletdefval{sf.e4.wk.burstgpt.0.2.prev.pd}{1.22}
\subletdefval{sf.e4.wk.burstgpt.0.5.prev.a5}{1.28}
\subletdefval{sf.e4.wk.burstgpt.0.5.prev.pd}{1.22}
\subletdefval{sf.e4.wk.burstgpt.1.amp0.5.a5}{1.12}
\subletdefval{sf.e4.wk.burstgpt.1.amp0.5.pd}{1.08}
\subletdefval{sf.e4.wk.burstgpt.1.amp0.75.a5}{1.19}
\subletdefval{sf.e4.wk.burstgpt.1.amp0.75.pd}{1.12}
\subletdefval{sf.e4.wk.burstgpt.1.amp1.25.a5}{1.37}
\subletdefval{sf.e4.wk.burstgpt.1.amp1.25.pd}{1.31}
\subletdefval{sf.e4.wk.burstgpt.1.amp1.5.a5}{1.47}
\subletdefval{sf.e4.wk.burstgpt.1.amp1.5.pd}{1.38}
\subletdefval{sf.e4.wk.burstgpt.1.del_p90.a5}{1.23}
\subletdefval{sf.e4.wk.burstgpt.1.del_p90.pd}{1.17}
\subletdefval{sf.e4.wk.burstgpt.1.empty.a5}{1.05}
\subletdefval{sf.e4.wk.burstgpt.1.empty.pd}{1.05}
\subletdefval{sf.e4.wk.burstgpt.1.exact.a5}{0.63}
\subletdefval{sf.e4.wk.burstgpt.1.exact.pd}{0.75}
\subletdefval{sf.e4.wk.burstgpt.1.inj3x30.a5}{1.42}
\subletdefval{sf.e4.wk.burstgpt.1.inj3x30.pd}{1.38}
\subletdefval{sf.e4.wk.burstgpt.1.phase120.a5}{1.29}
\subletdefval{sf.e4.wk.burstgpt.1.phase120.pd}{1.23}
\subletdefval{sf.e4.wk.burstgpt.1.phase15.a5}{1.25}
\subletdefval{sf.e4.wk.burstgpt.1.phase15.pd}{1.18}
\subletdefval{sf.e4.wk.burstgpt.1.phase30.a5}{1.24}
\subletdefval{sf.e4.wk.burstgpt.1.phase30.pd}{1.19}
\subletdefval{sf.e4.wk.burstgpt.1.phase60.a5}{1.25}
\subletdefval{sf.e4.wk.burstgpt.1.phase60.pd}{1.19}
\subletdefval{sf.e4.wk.burstgpt.1.prev.a5}{1.28}
\subletdefval{sf.e4.wk.burstgpt.1.prev.pd}{1.22}
\subletdefval{sf.e4.wk.burstgpt.2.prev.a5}{1.29}
\subletdefval{sf.e4.wk.burstgpt.2.prev.pd}{1.21}
\subletdefval{sf.e4.wk.n}{6}
\subletdefval{sf.e5.bl3.all1.long}{13.9}
\subletdefval{sf.e6b.cost.hi}{0.97}
\subletdefval{sf.e6b.cost.lo}{0.94}
\subletdefval{sf.e6b.prot.max}{0.6\%}
\subletdefval{sf.e7.allow.bl0a}{20{,}388}
\subletdefval{sf.e7.allow.cap}{23.77}
\subletdefval{sf.e7.allow.cost}{0.683}
\subletdefval{sf.e7.allow.def.share}{0.12}
\subletdefval{sf.e7.allow.w0.10}{1.10}
\subletdefval{sf.e7.allow.w0.bl5}{1.213}
\subletdefval{sf.e7.allow.w0.hi}{1.200}
\subletdefval{sf.e7.allow.w0.lo}{1.004}
\subletdefval{sf.e7.mix.a6.gen}{81\%}
\subletdefval{sf.e7.mix.a6.gen.iid}{93\%}
\subletdefval{sf.e7.mix.a6.prot.iid}{0.2\%}
\subletdefval{sf.e7.mu.a7.hi}{0.81}
\subletdefval{sf.e7.mu.a7.lo}{0.69}
\subletdefval{sf.e7.mu.bl5g.hi}{0.73}
\subletdefval{sf.e7.mu.bl5g.lo}{0.70}
\subletdefval{sf.e7.mu.mv.a6}{0.002}
\subletdefval{sf.e7.mu.mv.bl1}{0.021}
\subletdefval{sf.e7.mu.mv.bl2}{0.031}
\subletdefval{sf.e7.mu.mv.bl4}{0.029}
\subletdefval{sf.e7.mu.mv.bl5lag}{0.027}
\subletdefval{sf.e7.mu.mv.blg}{0.027}
\subletdefval{sf.e7.mu.mv.max}{0.04}
\subletdefval{sf.e8.L.lo}{0.09}
\subletdefval{sf.e8.S.hi}{0.31}
\subletdefval{sf.e8.hit}{0.366}
\subletdefval{sf.e8.mc.max}{0.22}
\subletdefval{sf.e8.mc.on.hi}{9.4}
\subletdefval{sf.e8.mc.on.lo}{5.7}
\subletdefval{sf.e9.lp.gb}{4.8}
\subletdefval{sf.e9.p99.max}{61}
\subletdefval{sf.e9.slow.max}{105}
\subletdefval{sf.g.a7.y}{1.238}
\subletdefval{sf.g.a7g.x}{1.419}
\subletdefval{sf.g.b.agree}{1\%}
\subletdefval{sf.g.bl1.y}{1.507}
\subletdefval{sf.g.bl1g.x}{1.412}
\subletdefval{sf.g.bl5.y}{1.082}
\subletdefval{sf.g.bl5g.x}{1.065}
\subletdefval{sf.g.bl5g.y}{1.018}
\subletdefval{sf.g.c.bl5.hi}{3{,}816}
\subletdefval{sf.g.c.bl5.lo}{3{,}439}
\subletdefval{sf.g.c.bl5g.hi}{2.717}
\subletdefval{sf.g.c.bl5g.lo}{2.431}
\subletdefval{sf.g.cert.core}{2{,}120}
\subletdefval{sf.g.cert.full}{4{,}020}
\subletdefval{sf.g.crit.x}{1.10}
\subletdefval{sf.g.crit.y}{1.05}
\subletdefval{sf.g.f3.T}{192}
\subletdefval{sf.g.fam.runs}{2{,}840}
\subletdefval{sf.g.guarded.y}{1.024}
\subletdefval{sf.g.hlp.a7g.y}{1.024}
\subletdefval{sf.g.hlp.price.I1}{1.000}
\subletdefval{sf.g.hlp.price.I2}{1.000}
\subletdefval{sf.g.hlp.price.I3}{1.000}
\subletdefval{sf.g.hlp.price.I4}{1.000}
\subletdefval{sf.g.price}{1.000}
\subletdefval{sf.o.pred.hi}{1.47}
\subletdefval{sf.o.pred.lo}{0.59}
\subletdefval{sf.o.pred.max}{2.564}
\subletdefval{sf.o.pred.n}{64}
\subletdefval{sf.s1.default}{28.4}
\subletdefval{sf.slack.a10.zero}{94.0\%}
\subletdefval{sf.slack.days}{177}
\subletdefval{sf2.bnd.ad.bl1}{1.552}
\subletdefval{sf2.bnd.ad.sublet}{0.773}
\subletdefval{sf2.bnd.vr.count}{0}
\subletdefval{sf2.bnd.vr.runs}{48}
\subletdefval{sf2.bnd.weeks}{4}
\subletdefval{sf2.boot.B}{10{,}000}
\subletdefval{sf2.boot.seed}{20261031}
\subletdefval{sf2.bpeak.main.hi}{324}
\subletdefval{sf2.bpeak.main.lo}{312}
\subletdefval{sf2.bpeak.runs}{231}
\subletdefval{sf2.dec.nocommit.dr}{0.0009}
\subletdefval{sf2.dec.nocommit.dw}{\ensuremath{-}0.012}
\subletdefval{sf2.dec.ow.aborted}{42}
\subletdefval{sf2.dec.ow.clip}{0.45}
\subletdefval{sf2.dec.ow.dr.hi}{0.51}
\subletdefval{sf2.dec.ow.dr.lo}{0.44}
\subletdefval{sf2.dec.ow.dw.hi}{0.29}
\subletdefval{sf2.dec.ow.dw.lo}{0.21}
\subletdefval{sf2.dec.ow.nweeks}{6}
\subletdefval{sf2.dec.ow.rest}{10}
\subletdefval{sf2.dec.ow.runs}{112}
\subletdefval{sf2.dec.static.dr}{0.0014}
\subletdefval{sf2.dec.static.dw}{\ensuremath{-}0.018}
\subletdefval{sf2.e3.b2}{2}
\subletdefval{sf2.e3.bmax}{32}
\subletdefval{sf2.e3.mu}{1}
\subletdefval{sf2.e3.nseeds}{4}
\subletdefval{sf2.e3.opt.b2}{1.04}
\subletdefval{sf2.e3.opt.bmax}{1.50}
\subletdefval{sf2.e3.u}{8}
\subletdefval{sf2.econ.cheap.bo}{8}
\subletdefval{sf2.econ.cheap.rr}{8}
\subletdefval{sf2.econ.margin.pct.max}{1.4}
\subletdefval{sf2.econ.margin.pct.min}{0.3}
\subletdefval{sf2.econ.margin.usd.max}{2{,}687}
\subletdefval{sf2.econ.margin.usd.min}{905}
\subletdefval{sf2.econ.own.max}{511{,}247}
\subletdefval{sf2.econ.own.min}{133{,}631}
\subletdefval{sf2.econ.total.max}{7.6}
\subletdefval{sf2.econ.total.min}{4.0}
\subletdefval{sf2.econ.usd.max}{27{,}384}
\subletdefval{sf2.econ.usd.min}{8{,}574}
\subletdefval{sf2.fam.f3.a9}{1.000}
\subletdefval{sf2.fam.f3.ab.bl5g}{100}
\subletdefval{sf2.fam.f3.ab.g1}{68}
\subletdefval{sf2.fam.f3.ab.gp}{68}
\subletdefval{sf2.fam.f3.ab.propp}{0}
\subletdefval{sf2.fam.f3.ab.sublet}{39}
\subletdefval{sf2.fam.f3.runs}{100}
\subletdefval{sf2.fam.f3.sublet}{1.623}
\subletdefval{sf2.fam.pairs}{328}
\subletdefval{sf2.fam.seed.hi}{22}
\subletdefval{sf2.fam.seed.lo}{13}
\subletdefval{sf2.fb.f1.off}{7}
\subletdefval{sf2.fb.f1.pd}{3}
\subletdefval{sf2.fb.f1.runs}{130}
\subletdefval{sf2.fb.f1.sw}{4}
\subletdefval{sf2.fb.f2.runs}{480}
\subletdefval{sf2.fb.f3.pd}{100}
\subletdefval{sf2.grid.S}{1.05}
\subletdefval{sf2.grid.a9.w0}{1.141}
\subletdefval{sf2.grid.maxrange}{0.017}
\subletdefval{sf2.grid.nalign}{4}
\subletdefval{sf2.grid.ninst}{4}
\subletdefval{sf2.grid.ow.aborted}{39}
\subletdefval{sf2.grid.ow.runs}{39}
\subletdefval{sf2.grid.ow.slot0}{33}
\subletdefval{sf2.grid.seedrange}{0.049}
\subletdefval{sf2.grid.sublet.w0}{1.034}
\subletdefval{sf2.h2b.below}{13}
\subletdefval{sf2.h2b.n}{16}
\subletdefval{sf2.h2b.w1}{302}
\subletdefval{sf2.h2b.w2}{307}
\subletdefval{sf2.h2b.w3}{309}
\subletdefval{sf2.h3.aborts}{578}
\subletdefval{sf2.h3.oneway}{471}
\subletdefval{sf2.h3.runs}{4{,}962}
\subletdefval{sf2.h5.b}{1}
\subletdefval{sf2.h5.ms4}{1.6672}
\subletdefval{sf2.h5.sublet}{1.6710}
\subletdefval{sf2.int.a9gap}{0.0001}
\subletdefval{sf2.int.eq}{0.632}
\subletdefval{sf2.int.n}{12}
\subletdefval{sf2.int.sublet.p1}{0.773}
\subletdefval{sf2.int.tail.d}{0.03}
\subletdefval{sf2.int.tail.p}{0.5}
\subletdefval{sf2.int.weeks}{4}
\subletdefval{sf2.links.hi}{28.4}
\subletdefval{sf2.links.lo}{25.1}
\subletdefval{sf2.links.nmax}{5}
\subletdefval{sf2.pf.dr0}{0.004}
\subletdefval{sf2.pf.dr0.309}{0.00023}
\subletdefval{sf2.pf.dr0.311}{0.0010}
\subletdefval{sf2.pf.dw0}{0.003}
\subletdefval{sf2.pf.dw0.309}{0.000010}
\subletdefval{sf2.pf.dw0.311}{0.0013}
\subletdefval{sf2.pf.w1}{309}
\subletdefval{sf2.pf.w2}{311}
\subletdefval{sf2.pf.w3}{316}
\subletdefval{sf2.pop.lag}{224}
\subletdefval{sf2.pop.main}{448}
\subletdefval{sf2.pop.oos}{1{,}024}
\subletdefval{sf2.pop.oos.rev}{512}
\subletdefval{sf2.pop.second}{112}
\subletdefval{sf2.pop.seeds}{56}
\subletdefval{sf2.pop.sens.sweep}{228}
\subletdefval{sf2.pop.sens.w0}{110}
\subletdefval{sf2.rc.rows}{2{,}688}
\subletdefval{sf2.seeds.bl1.diff}{0.0096}
\subletdefval{sf2.weeks}{16}
\subletdefval{sf3.bl.a9p.marg}{0.457}
\subletdefval{sf3.bl.a9p.r0}{1.000}
\subletdefval{sf3.bl.a9p.r0.hi}{1.052}
\subletdefval{sf3.bl.a9p.r0.lo}{0.935}
\subletdefval{sf3.bl.a9p.w0.med}{0.238}
\subletdefval{sf3.bl.all.r0.max}{0.045}
\subletdefval{sf3.bl.all.r0.med}{0.022}
\subletdefval{sf3.bl.all.r0.min}{0.008}
\subletdefval{sf3.bl.all.w0.med}{\ensuremath{-}0.017}
\subletdefval{sf3.bl.all.w0.min}{\ensuremath{-}0.057}
\subletdefval{sf3.bl.bl1.w0}{1.565}
\subletdefval{sf3.bl.bl1c2.w0}{0.893}
\subletdefval{sf3.bl.bl2.w0}{1.518}
\subletdefval{sf3.bl.bl2c2.w0}{0.928}
\subletdefval{sf3.bl.c2.r0.med}{0.048}
\subletdefval{sf3.bl.c2.w0.med}{0.131}
\subletdefval{sf3.bl.c2.w0.min}{0.064}
\subletdefval{sf3.bl.id.cells}{576}
\subletdefval{sf3.bl.id.eq}{18}
\subletdefval{sf3.bl.id.pairs}{18}
\subletdefval{sf3.bl.kstar.r0}{0.539}
\subletdefval{sf3.bl.kstar.w0}{1.357}
\subletdefval{sf3.bl.mpc.r0.med}{0.022}
\subletdefval{sf3.bl.mpc.w0}{0.745}
\subletdefval{sf3.bl.mpc.w0.max}{0.039}
\subletdefval{sf3.bl.mpc.w0.min}{\ensuremath{-}0.057}
\subletdefval{sf3.bl.mpc.w0.wins}{6}
\subletdefval{sf3.bl.oracle.med}{0.023}
\subletdefval{sf3.bl.oracle.wins}{15}
\subletdefval{sf3.bl.rr.elig}{14}
\subletdefval{sf3.bl.sh0.r0}{0.657}
\subletdefval{sf3.bl.shllm1.r0}{0.733}
\subletdefval{sf3.bl.shllm2.r0}{0.819}
\subletdefval{sf3.bl.shpool1.r0}{1.276}
\subletdefval{sf3.bl.shpool2.r0}{1.947}
\subletdefval{sf3.bl.sublet.r0}{0.538}
\subletdefval{sf3.bl.sublet.w0}{0.770}
\subletdefval{sf3.bl.tau60.r0.med}{0.226}
\subletdefval{sf3.bl.weeks}{16}
\subletdefval{sf3.cap.b.crb}{49}
\subletdefval{sf3.cap.b.grb}{188}
\subletdefval{sf3.cap.b.latch}{49}
\subletdefval{sf3.cap.b.n}{278}
\subletdefval{sf3.cap.b.slot}{45}
\subletdefval{sf3.cap.capruns}{1{,}946}
\subletdefval{sf3.cap.capruns.sens}{490}
\subletdefval{sf3.cap.capruns.week}{1{,}456}
\subletdefval{sf3.cap.cold.B}{3927.75}
\subletdefval{sf3.cap.cold.FB}{19458.04}
\subletdefval{sf3.cap.cold.a9}{1.117}
\subletdefval{sf3.cap.cold.cr0}{1.001}
\subletdefval{sf3.cap.cold.latch}{1.075}
\subletdefval{sf3.cap.cold.share}{20\%}
\subletdefval{sf3.cap.cold.sublet}{1.109}
\subletdefval{sf3.cap.cr0.kept}{99.8\%}
\subletdefval{sf3.cap.cr0.tr.losses}{2}
\subletdefval{sf3.cap.cr0.tr.max}{0.459}
\subletdefval{sf3.cap.cr0.tr.ties}{7}
\subletdefval{sf3.cap.cr0.tr.wins}{7}
\subletdefval{sf3.cap.cr0.w0.losses}{2}
\subletdefval{sf3.cap.cr0.w0.med}{0.113}
\subletdefval{sf3.cap.cr0.w0.ties}{2}
\subletdefval{sf3.cap.cr0.w0.wins}{12}
\subletdefval{sf3.cap.crb.max}{0.0001}
\subletdefval{sf3.cap.crb.min}{\ensuremath{-}0.0037}
\subletdefval{sf3.cap.crb.min.abs}{0.0037}
\subletdefval{sf3.cap.crb.w0.losses}{4}
\subletdefval{sf3.cap.crb.w0.max}{0.0001}
\subletdefval{sf3.cap.crb.w0.min}{\ensuremath{-}0.0024}
\subletdefval{sf3.cap.crb.w0.ties}{10}
\subletdefval{sf3.cap.crb.w0.wins}{2}
\subletdefval{sf3.cap.eg.bl1}{1.565}
\subletdefval{sf3.cap.eg.gp}{1.009}
\subletdefval{sf3.cap.eg.grb}{1.015}
\subletdefval{sf3.cap.eg.grb.above}{16}
\subletdefval{sf3.cap.eg.sublet}{0.770}
\subletdefval{sf3.cap.f16.a9}{1.290}
\subletdefval{sf3.cap.f16.cr0}{1.003}
\subletdefval{sf3.cap.f16.latch}{1.006}
\subletdefval{sf3.cap.f16.sublet}{1.084}
\subletdefval{sf3.cap.f4.B}{437.44}
\subletdefval{sf3.cap.f4.FB}{40936.15}
\subletdefval{sf3.cap.f4.bound}{1.0107}
\subletdefval{sf3.cap.f4.crb}{0.857}
\subletdefval{sf3.cap.f4.sublet}{1.0107}
\subletdefval{sf3.cap.gp.w0.wins}{16}
\subletdefval{sf3.cap.gr.above}{52}
\subletdefval{sf3.cap.gr.runs}{208}
\subletdefval{sf3.cap.gr.w0.med}{0.259}
\subletdefval{sf3.cap.gr.w0.wins}{16}
\subletdefval{sf3.cap.gr0.gp.w0.losses}{16}
\subletdefval{sf3.cap.gr0.gp.w0.med}{0.0078}
\subletdefval{sf3.cap.grb.gp.tr.losses}{12}
\subletdefval{sf3.cap.grb.gp.tr.med}{0.0055}
\subletdefval{sf3.cap.grb.gp.tr.ties}{4}
\subletdefval{sf3.cap.id.eq}{38}
\subletdefval{sf3.cap.id.n}{38}
\subletdefval{sf3.cap.r1.crb}{14}
\subletdefval{sf3.cap.r1.final}{4.0\%}
\subletdefval{sf3.cap.r1.gr}{66}
\subletdefval{sf3.cap.r1.latch.runtime}{2.1\%}
\subletdefval{sf3.cap.r1.n}{88}
\subletdefval{sf3.cap.r1.runtime}{4.0\%}
\subletdefval{sf3.cap.r1.scope}{190}
\subletdefval{sf3.cap.r1.scope.all}{760}
\subletdefval{sf3.cap.r1.scope.crb}{190}
\subletdefval{sf3.cap.r1.scope.latch}{190}
\subletdefval{sf3.cap.r1.scope.slot}{190}
\subletdefval{sf3.cap.r1.slot}{8}
\subletdefval{sf3.cap.r2.cap}{0.734}
\subletdefval{sf3.cap.r2.co.cap}{0.774}
\subletdefval{sf3.cap.r2.co.sublet}{0.729}
\subletdefval{sf3.cap.r2.eg.cap}{0.893}
\subletdefval{sf3.cap.r2.eg.sublet}{0.770}
\subletdefval{sf3.cap.r2.i05.cap}{0.556}
\subletdefval{sf3.cap.r2.i05.sublet}{0.557}
\subletdefval{sf3.cap.r2.i2.cap}{0.600}
\subletdefval{sf3.cap.r2.i2.sublet}{0.597}
\subletdefval{sf3.cap.r2.n}{80}
\subletdefval{sf3.cap.r2.ss.cap}{0.890}
\subletdefval{sf3.cap.r2.ss.sublet}{0.750}
\subletdefval{sf3.cap.r2.sublet}{0.720}
\subletdefval{sf3.cap.r2.thr.cap}{0.95}
\subletdefval{sf3.cap.r2.thr.sublet}{0.79}
\subletdefval{sf3.cap.r3.cr0}{100}
\subletdefval{sf3.cap.r3.cr0.max}{0.159}
\subletdefval{sf3.cap.r3.cr5}{99}
\subletdefval{sf3.cap.r3.cr5.max}{0.459}
\subletdefval{sf3.cap.r3.crb}{75}
\subletdefval{sf3.cap.r3.crb.max}{0.460}
\subletdefval{sf3.cap.r3.gr0}{46}
\subletdefval{sf3.cap.r3.gr0.max}{0.159}
\subletdefval{sf3.cap.r3.grb}{2}
\subletdefval{sf3.cap.r3.grb.max}{0.420}
\subletdefval{sf3.cap.r3.latch}{101}
\subletdefval{sf3.cap.r3.latch.max}{0.158}
\subletdefval{sf3.cap.r3.n}{502}
\subletdefval{sf3.cap.r3.slot}{79}
\subletdefval{sf3.cap.r3.slot.max}{0.460}
\subletdefval{sf3.cap.r3s}{264}
\subletdefval{sf3.cap.r3w}{238}
\subletdefval{sf3.cap.r3w.cr0}{43}
\subletdefval{sf3.cap.r3w.cr5}{51}
\subletdefval{sf3.cap.r3w.crb}{48}
\subletdefval{sf3.cap.r3w.latch}{48}
\subletdefval{sf3.cap.r3w.max}{0.0072}
\subletdefval{sf3.cap.r3w.slot}{48}
\subletdefval{sf3.cap.runs.sens}{656}
\subletdefval{sf3.cap.runs.week}{1{,}488}
\subletdefval{sf3.cap.s1.B}{190.86}
\subletdefval{sf3.cap.s1.FB}{40936.15}
\subletdefval{sf3.cap.s1.a9}{0.545}
\subletdefval{sf3.cap.s1.bound}{1.0047}
\subletdefval{sf3.cap.s1.crb}{0.545}
\subletdefval{sf3.cap.s1.crb.rt}{1.10}
\subletdefval{sf3.cap.s1.sublet}{1.0047}
\subletdefval{sf3.cap.sublet.runs}{278}
\subletdefval{sf3.cap.sublet.sens}{70}
\subletdefval{sf3.cap.sublet.week}{208}
\subletdefval{sf3.cap.weeks}{16}
\subletdefval{sf3.cap.x5}{5\%}
\subletdefval{sf3.cert.e7r}{224}
\subletdefval{sf3.cert.lag}{224}
\subletdefval{sf3.cert.oos}{1{,}024}
\subletdefval{sf3.cert.oos.rev}{512}
\subletdefval{sf3.cert.sens}{338}
\subletdefval{sf3.cert.sens.w0}{110}
\subletdefval{sf3.e5.cells}{13}
\subletdefval{sf3.e5.hold}{7}
\subletdefval{sf3.e5.pair}{7}
\subletdefval{sf3.e8.cells}{36}
\subletdefval{sf3.e8.fl.sublet}{0.569}
\subletdefval{sf3.e8.flip.a9}{10}
\subletdefval{sf3.e8.flip.bo}{2}
\subletdefval{sf3.e8.flip.pd}{3}
\subletdefval{sf3.e8.flip.rr}{4}
\subletdefval{sf3.e8.fluid}{29}
\subletdefval{sf3.e8.growth.hi}{1.30}
\subletdefval{sf3.e8.growth.lo}{1.16}
\subletdefval{sf3.e8.mc.n}{3}
\subletdefval{sf3.e8.rep.bo}{0.802}
\subletdefval{sf3.e8.rep.hi}{0.810}
\subletdefval{sf3.e8.rep.lo}{0.728}
\subletdefval{sf3.e8.rep.rr}{0.775}
\subletdefval{sf3.e8.rep.sublet}{0.772}
\subletdefval{sf3.e8.replay}{23}
\subletdefval{sf3.e8.same}{18}
\subletdefval{sf3.e9.align}{4}
\subletdefval{sf3.e9.guard}{3.57}
\subletdefval{sf3.e9.max}{10.0}
\subletdefval{sf3.e9.mem}{453}
\subletdefval{sf3.e9.over}{7.95}
\subletdefval{sf3.e9.over.r}{1.35}
\subletdefval{sf3.e9.own}{10.2}
\subletdefval{sf3.e9.pairs.full}{3{,}855}
\subletdefval{sf3.e9.pairs.hi}{3{,}885}
\subletdefval{sf3.e9.pairs.lo}{84}
\subletdefval{sf3.e9.runs}{128}
\subletdefval{sf3.e9.safe.share}{99.7\%}
\subletdefval{sf3.e9.share}{3.3\%}
\subletdefval{sf3.e9.split}{16}
\subletdefval{sf3.fb.e7r}{224}
\subletdefval{sf3.lag.gate.eq}{96}
\subletdefval{sf3.lag.gate.n}{96}
\subletdefval{sf3.lag.na.wins.r0}{16}
\subletdefval{sf3.lag.na.wins.w0}{8}
\subletdefval{sf3.lag.weeks}{16}
\subletdefval{sf3.lag.wins.r0}{16}
\subletdefval{sf3.lag.wins.w0}{16}
\subletdefval{sf3.oos.cells}{16}
\subletdefval{sf3.oos.fwd.below1}{14}
\subletdefval{sf3.oos.fwd.na}{14}
\subletdefval{sf3.oos.fwd.w0}{15}
\subletdefval{sf3.oos.fwd.wins}{16}
\subletdefval{sf3.oos.rev.below1}{14}
\subletdefval{sf3.oos.rev.na}{13}
\subletdefval{sf3.oos.rev.w0}{15}
\subletdefval{sf3.oos.rev.wins}{15}
\subletdefval{sf3.q.att.l.w0}{100.0\%}
\subletdefval{sf3.q.att.l.ws}{99.7\%}
\subletdefval{sf3.q.att.m.w0}{100.0\%}
\subletdefval{sf3.q.att.m.ws}{98.1\%}
\subletdefval{sf3.q.att.s.w0}{98.5\%}
\subletdefval{sf3.q.att.s.ws}{77.4\%}
\subletdefval{sf3.q.bill.neg.w10}{15}
\subletdefval{sf3.q.bill.w0}{16.9\%}
\subletdefval{sf3.q.bill.w10}{1.8\%}
\subletdefval{sf3.q.bill.ws}{7.0\%}
\subletdefval{sf3.q.billatt.l.w0}{100.0\%}
\subletdefval{sf3.q.billatt.l.ws}{98.8\%}
\subletdefval{sf3.q.billatt.m.w0}{100.0\%}
\subletdefval{sf3.q.billatt.m.ws}{93.3\%}
\subletdefval{sf3.q.billatt.s.w0}{96.0\%}
\subletdefval{sf3.q.billatt.s.ws}{63.7\%}
\subletdefval{sf3.q.cells}{36}
\subletdefval{sf3.q.cls.base.w0}{0.6}
\subletdefval{sf3.q.cls.base.ws}{0.2}
\subletdefval{sf3.q.cls.bill.w0}{10.4}
\subletdefval{sf3.q.cls.bill.ws}{9.6}
\subletdefval{sf3.q.cls.load.w0}{6.2}
\subletdefval{sf3.q.cls.load.ws}{4.8}
\subletdefval{sf3.q.cls.overflow.w0}{2.6}
\subletdefval{sf3.q.cls.overflow.ws}{1.4}
\subletdefval{sf3.q.cls.reclaim.w0}{4.0}
\subletdefval{sf3.q.cls.reclaim.ws}{2.4}
\subletdefval{sf3.q.d.gap.w0}{857}
\subletdefval{sf3.q.d.gap.ws}{459}
\subletdefval{sf3.q.d.over.w0}{641}
\subletdefval{sf3.q.d.over.ws}{363}
\subletdefval{sf3.q.d.strand.w0}{5.0}
\subletdefval{sf3.q.d.strand.ws}{7.6}
\subletdefval{sf3.q.d.zero.w0}{212}
\subletdefval{sf3.q.d.zero.ws}{91}
\subletdefval{sf3.q.delta.w0}{0.31}
\subletdefval{sf3.q.delta.w10}{0.49}
\subletdefval{sf3.q.delta.ws}{0.41}
\subletdefval{sf3.q.delta.ws.max}{4.26}
\subletdefval{sf3.q.delta.ws.min}{\ensuremath{-}4.92}
\subletdefval{sf3.q.dfb}{1}
\subletdefval{sf3.q.dfb.hi}{2}
\subletdefval{sf3.q.dfb.lo}{0.5}
\subletdefval{sf3.q.e.a9.w0}{37.0\%}
\subletdefval{sf3.q.e.a9.ws}{24.1\%}
\subletdefval{sf3.q.e.bo.w0}{32.5\%}
\subletdefval{sf3.q.e.bo.ws}{20.1\%}
\subletdefval{sf3.q.e.rr.w0}{35.7\%}
\subletdefval{sf3.q.e.rr.ws}{22.2\%}
\subletdefval{sf3.q.e.w0}{37.0\%}
\subletdefval{sf3.q.e.w1}{29.8\%}
\subletdefval{sf3.q.e.w10}{12.9\%}
\subletdefval{sf3.q.e.ws}{24.0\%}
\subletdefval{sf3.q.fb.l.w0}{1.19\%}
\subletdefval{sf3.q.fb.l.ws}{0.84\%}
\subletdefval{sf3.q.fb.m.w0}{1.23\%}
\subletdefval{sf3.q.fb.m.ws}{0.76\%}
\subletdefval{sf3.q.fb.s.w0}{1.47\%}
\subletdefval{sf3.q.fb.s.ws}{0.75\%}
\subletdefval{sf3.q.head.bo}{30.6\%}
\subletdefval{sf3.q.head.rr}{14.3\%}
\subletdefval{sf3.q.head.sublet}{18.8\%}
\subletdefval{sf3.q.lease.bo}{1{,}676}
\subletdefval{sf3.q.lease.rr}{1{,}326}
\subletdefval{sf3.q.lease.sublet}{1{,}384}
\subletdefval{sf3.q.neg.w10}{6}
\subletdefval{sf3.q.p99.l.w0}{1.72}
\subletdefval{sf3.q.p99.l.ws}{3.54}
\subletdefval{sf3.q.p99.m.w0}{1.04}
\subletdefval{sf3.q.p99.m.ws}{2.71}
\subletdefval{sf3.q.p99.s.w0}{1.02}
\subletdefval{sf3.q.p99.s.ws}{2.51}
\subletdefval{sf3.q.q0.eq}{144}
\subletdefval{sf3.q.q0.n}{144}
\subletdefval{sf3.q.r.a9.w0}{0.771}
\subletdefval{sf3.q.r.a9.ws}{0.723}
\subletdefval{sf3.q.r.bo.w0}{0.802}
\subletdefval{sf3.q.r.bo.ws}{0.757}
\subletdefval{sf3.q.r.rr.w0}{0.775}
\subletdefval{sf3.q.r.rr.ws}{0.719}
\subletdefval{sf3.q.r.sublet.w0}{0.772}
\subletdefval{sf3.q.r.sublet.ws}{0.724}
\subletdefval{sf3.q.same.w0}{18}
\subletdefval{sf3.q.same.w1}{22}
\subletdefval{sf3.q.same.w10}{26}
\subletdefval{sf3.q.same.ws}{22}
\subletdefval{sf3.q.slo.l}{4}
\subletdefval{sf3.q.slo.m}{2.5}
\subletdefval{sf3.q.slo.s}{0.25}
\subletdefval{sf3.q.tier.n}{12}
\subletdefval{sf3.q.w1}{1}
\subletdefval{sf3.q.w10}{10}
\subletdefval{sf3.q.wins.l.w0}{4}
\subletdefval{sf3.q.wins.l.ws}{4}
\subletdefval{sf3.q.wins.w0}{23}
\subletdefval{sf3.q.wins.w1}{24}
\subletdefval{sf3.q.wins.w10}{26}
\subletdefval{sf3.q.wins.ws}{24}
\subletdefval{sf3.q.wstar}{2.5}
\subletdefval{sf3.s1.default}{45.8}
\subletdefval{sf3.s1.fb}{338}
\subletdefval{sf3.s1.fee4.w0}{1.011}
\subletdefval{sf3.s1.fee4.w0a9}{0.964}
\subletdefval{sf3.s1.hold}{50}
\subletdefval{sf3.s1.points}{59}
\subletdefval{sf3.s1.reg}{58}
\subletdefval{sf3.s1.reg.hold}{49}
\subletdefval{sf3.s1.w0.hold}{8}
\subletdefval{sf3.s1.w0.points}{12}
\subletdefval{sf3.st.ad.pairs}{48}
\subletdefval{sf3.st.bo.pk}{0.608}
\subletdefval{sf3.st.bo.reg05}{0.668}
\subletdefval{sf3.st.bo.reg1}{0.743}
\subletdefval{sf3.st.hon}{0.535}
\subletdefval{sf3.st.p0124}{0.542}
\subletdefval{sf3.st.p2}{0.597}
\subletdefval{sf3.st.p2.max}{0.639}
\subletdefval{sf3.st.pk}{0.540}
\subletdefval{sf3.st.reg05}{0.558}
\subletdefval{sf3.st.reg1}{0.578}
\subletdefval{sf3.st.w0plus.max}{0.786}
\subletdefval{spr.freeze}{eb76b160}
\subletdefval{spr.sha}{dde0835e12643e95d17f103843f0e8418acf2042ed921dbd9720ddcb7b46992e}
\subletdefval{ss.alphap}{0.835}
\subletdefval{ss.bw}{0.597}
\subletdefval{ss.cprime.alpha.max}{0.594}
\subletdefval{ss.crins}{2.0947}
\subletdefval{ss.hmu.coef}{1.16}
\subletdefval{ss.max.crreact}{1.9021}
\subletdefval{ss.mu.a}{0.2}
\subletdefval{ss.mu.b}{0.5}
\subletdefval{ss.mu.c}{1}
\subletdefval{ss.ncells}{128}
\subletdefval{ss.ninsure}{0}
\subletdefval{ss.por.h0.mua}{1.026}
\subletdefval{ss.por.h0.mub}{1.059}
\subletdefval{ss.por.h0.muc}{1.104}
\subletdefval{ss.por.h0.mud}{1.187}
\subletdefval{ss.scan.excess.mua}{1.60}
\subletdefval{ss.scan.excess.mub}{1.61}
\subletdefval{ss.scan.mu.hi}{2.00}
\subletdefval{ss.scan.mu.lo}{1.10}
\subletdefval{ss.scan.worst.a}{1.6058}
\subletdefval{ss.scan.worst.b}{1.6103}
\subletdefval{ss.sw.boundary}{1.19}
\subletdefval{ss.sw.mud.hi}{6.84}
\subletdefval{ss.sw.mud.lo}{6.77}
\subletdefval{ss.sw.npoints}{58}
\subletdefval{ss.two.minus.alpha}{1.6014}
\subletdefval{sublet.alphaN.K}{21}
\subletdefval{sublet.alphaN.hi}{1{,}047}
\subletdefval{sublet.alphaN.lo}{1{,}015}
\subletdefval{sublet.alphaN.m}{169}
\subletdefval{sublet.alphaN.slots}{2{,}016}
\subletdefval{sublet.bpeak.hi}{324}
\subletdefval{sublet.bpeak.lo}{306}
\subletdefval{sublet.bpeak.share}{1.63\%}
\subletdefval{sublet.fb.further}{1{,}248}
\subletdefval{sublet.fb.further.all}{1{,}472}
\subletdefval{sublet.fb.runs}{616}
\subletdefval{sublet.oneway.aborts}{42}
\subletdefval{sublet.oneway.runs}{112}
\subletdefval{sublet.ratio.optsw}{\ensuremath{5.0\times10^{4}}}
\subletdefval{sublet.rho}{3.80}
\subletdefval{sublet.sublet.aborts}{0}

\theoremstyle{plain}
\newtheorem{supptheorem}{Theorem}
\newtheorem{supplemma}[supptheorem]{Lemma}
\newtheorem{suppproposition}[supptheorem]{Proposition}
\newtheorem{suppcorollary}[supptheorem]{Corollary}
\newtheorem{suppconjecture}[supptheorem]{Conjecture}
\theoremstyle{definition}
\newtheorem{suppdefinition}[supptheorem]{Definition}
\theoremstyle{plain}

\makeatletter
\newcommand{\subletrestatedname}{}
\newtheorem*{subletrestatedthm}{\subletrestatedname}
\newenvironment{restated}[3][]{%
  \renewcommand{\subletrestatedname}{#2~\ref{#3}}%
  \def\sublet@note{#1}%
  \ifx\sublet@note\@empty\def\sublet@next{\begin{subletrestatedthm}}%
  \else\def\sublet@next{\begin{subletrestatedthm}[#1]}\fi
  \sublet@next}%
  {\end{subletrestatedthm}}
\def\LT@makecaption#1#2#3{\LT@mcol\LT@cols c{\hbox to\z@{\hss\parbox[t]\LTcapwidth{\centering\footnotesize
  #1{\MakeUppercase{#2}\\[2pt]}{\scshape #3}\endgraf\vskip\baselineskip}\hss}}}
\makeatother

\newcommand{\dst}{d^{\mathrm{st}}}
\newcommand{\devcode}[1]{{\fontfamily{cmtt}\selectfont #1}}
\makeatletter
\newcommand{\subletfloatpage}{\def\@dblfloat##1[##2]{\@xfloat{##1}[p]}%
  \def\@float##1[##2]{\@xfloat{##1}[p]}}
\makeatother

\begin{document}

\title{Sublet: Online LLM Replica Placement\\ over Revocable GPU Leases}

\author{Yebo~Feng\authororcid{0000-0002-7235-2377}, Yuqiang~Sun\authororcid{0000-0003-4340-3371},
Xiaojun~Jia\authororcid{0000-0002-2018-9344}, Konglin~Zhu\authororcid{0000-0001-7671-311X},
Lei~Jiao\authororcid{0000-0002-3964-3172}, and Yang~Liu\authororcid{0000-0001-7300-9215}%
\thanks{Yebo Feng, Yuqiang Sun, Xiaojun Jia and Yang Liu are with the College of Computing and Data Science, Nanyang
Technological University, Singapore 639798 (e-mail: yebo.feng@ntu.edu.sg; yuqiang.sun@ntu.edu.sg;
jiaxiaojunqaq@gmail.com; yangliu@ntu.edu.sg).}%
\thanks{Konglin Zhu is with the School of Artificial Intelligence, Beijing University of Posts and Telecommunications,
Beijing 100876, China, and also with the Beijing Key Laboratory of Multimodal Data Intelligent Perception and
Governance, Beijing 100876, China (e-mail: klzhu@bupt.edu.cn).}%
\thanks{Lei Jiao is with the Center for Cyber Security and Privacy, University of Oregon, Eugene, OR 97403 USA
(e-mail: ljiao2@uoregon.edu).}}

\markboth{}{}

\maketitle

\begin{abstract}
We study revocable leasing for networked serving: a platform for many borrowers leases accelerators across sites,
hosts replicas of large language models, and routes requests within latency budgets or to on-demand fallback;
lenders reclaim adversarially after a guaranteed period, with notice. On a multi-site core, counting on leases only inside their
guaranteed windows reduces revocable to non-revocable leasing at a factor, tight in the
limit, of the larger of two and the revocation exposure. With many sites, adaptive lenders make this order
unavoidable; under our assumptions, public reclaim information cuts it against oblivious lenders on one language model
from linear to logarithmic in the site count, capped by the exposure. On a single-site core with site windows and no
guaranteed periods, at our calibrated prices, notice restores a never-reclaimed lease's optimal deterministic ratio
exactly when it reaches a threshold. Sublet, notice-aware critical-ratio renting inside a projected guard, costs in
the exact-arithmetic full model at most the all-fallback bill plus the least optimum over lenders whenever its
safe expert stays on all-fallback; on the multi-site core, with contract-independent loading costs and lenders that
sell and honor guaranteed windows, its ratio to the lender-robust optimum is polylogarithmic. In all \val{ev.weeks} pre-registered trace weeks, it
costs less than every primary, tuned, forecast-based or transplanted online baseline. At the default
settings, its worst cost under stress lenders stays below the all-fallback bill every week, while each primary baseline's exceeds it. It saves a median \val{ev.e2e.saving}\% of that bill.

\end{abstract}

\begin{IEEEkeywords}
Cloud computing, competitive analysis, large language models, request routing.
\end{IEEEkeywords}

\section{Introduction}
\label{sec:intro}

\IEEEPARstart{L}{LM} inference providers provision GPUs for peak demand, and much of that capacity sits idle. In one week of Alibaba's
Model-as-a-Service (MaaS) fleet~\cite{zheng2026model}, online GPU allocation is flat over the day in the
\val{lend.maas.clusters} clusters with the most online GPUs (median peak-to-trough ratio \val{lend.alloc.ptt}). In the
\val{lend.sm.clusters} with streaming-multiprocessor (SM) data, the GPUs in use swing by a median daily factor of
\val{intro.used.ptt}, and allocated GPUs have a median SM utilization of \val{lend.sm.util}.

\begin{figure*}[t]
\centering
\includegraphics{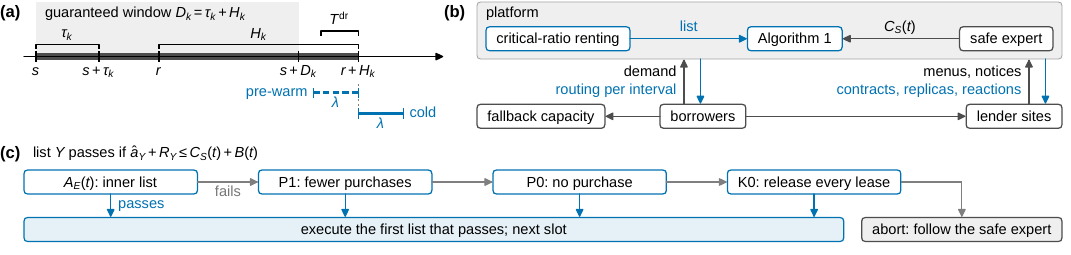}
\caption{(a)~Contract $k$: purchase $s$, announcement $r\ge s+\tau_k$, end $r+H_k$, guaranteed window
$D_k=\tau_k+H_k$, drain time $T^{\mathrm{dr}}$, and load time $\lambda$ of a replacement started by $r+H_k-\lambda$
(pre-warm) or after $r+H_k$ (cold). (b)~The platform's control plane: Sublet, critical-ratio renting inside
Algorithm~1, reads demand, menus and notices and decides contracts, replica placement, routing per interval and
reactions to notices. (c)~One slot of Algorithm~1 ($\gamma=1$; $C_S$: the safe expert's cost, $B$: the allowance): the
inner list or the first trimmed list that passes the test is executed, else Algorithm~1 aborts to the safe expert.}
\label{fig:lease}
\end{figure*}

Idle capacity is already lent revocably: to training jobs~\cite{li2023lyra}, preemptible jobs inside
Alibaba~\cite{li2026heterogeneity,duan2026gfs}, Akash tenants under negotiated notice~\cite{akash2026aep82} and
decentralized LLM serving on GPUs that may leave without notice~\cite{fang2026planetserve,wang2026www}. One warm
replica of an open-weight LLM serves all its borrowers, and pooling regions pays: at equal mean load, the peaks of
the \val{lend.regions} WildChat regions with the most requests sum to \val{lend.pool.gain} times their pooled peak.

We study online revocable LLM leasing, a networked serving problem (Fig.~\ref{fig:lease}(b)). A platform acting for
many borrowers decides which contracts to buy at which sites, where to place warm replicas of each LLM,
how to route requests in each interval to replicas within latency budgets or to on-demand fallback, and how to react
to notices. A contract $k$ guarantees its GPUs for $\tau_k$, after which the lender may reclaim them with notice
$H_k$; the guaranteed window is $D_k=\tau_k+H_k$ (Fig.~\ref{fig:lease}(a)). Lenders, possibly adaptive, reclaim
adversarially within their contracts. The platform minimizes its cost of rent, loading, routing, fallback and
stranding, compared with the best offline plan for the same demand $\sigma$ and reclaims $\omega$, $\OPTsw$.

Three properties set the problem apart. Leases are revocable: a typically sized lease is reclaimed
\val{lend.reclaims.maas.lo}--\val{lend.reclaims.maas.hi} times per day in MaaS and
\val{lend.reclaims.spot.lo}--\val{lend.reclaims.spot.hi} times in spot pools shared with training
(Section~\ref{sec:lending}), whereas online
leasing~\cite{meyerson2005parking,nagarajan2013offline,markarian2019online,markarian2015online} assumes full-term
leases, edge caching~\cite{xu2018joint,qiu2025cocar} owned servers, and spot LLM serving~\cite{miao2024spotserve,%
mao2025skyserve,jeong2027shuntserve} no guaranteed period, one tenant and no worst-case guarantee. Notice is cheap
to promise in MaaS: a P99 buffer of \val{lend.buf.maas.a} of mean lendable capacity honors a \val{lend.win.a}-min
window (median over clusters; Fig.~\ref{fig:notice}(a)), against \val{lend.buf.spot.a.lo}--\val{lend.buf.spot.a.hi}
in the spot pools. Loading is the expensive part: in our model, in-flight requests drain within
\val{lend.drain.max}~s at the P99, but a replacement replica loads in \val{lend.load.min}--\val{lend.load.max}~s.
The revocation exposure $\rho$ is one plus loading cost over window rent.

Our approach rests on one fact: whatever the lender does, a lease is certain inside its guaranteed window.
Counting on leases only there reduces revocable to non-revocable leasing on guaranteed windows, with known
algorithms~\cite{abshoff2014randomized,markarian2019online}, and yields a safe expert whose cost is known online
(Lemma~\ref{lem:safe}). Our guard, Algorithm~1, follows an inner policy while a sound bound on the platform's cost
stays within the safe expert's cost plus an allowance, and otherwise trims the inner policy's actions or aborts to the
safe expert (Fig.~\ref{fig:lease}(c)); Sublet is critical-ratio renting inside it. Our contributions are:
\begin{itemize}
\item \textit{A networked model grounded in traces} (Sections~\ref{sec:lending} and~\ref{sec:model}). We model
sites, regions, latency-bounded routing and private or public reclaim information, calibrated on traces.
\item \textit{Revocation costs a factor $\max(2,\rho)$, and more sites do not remove it} (Section~\ref{sec:revocation}).
On the multi-site core, which drops replica capacity, load time and stranding, revocable leasing reduces to
non-revocable leasing on guaranteed windows at a factor $\max(2,\rho)$, pathwise against the same lender's optimum,
adaptive or not; the factor, attained in the limit, is $2$ once window rents cover the loading cost. The leasing
primal-dual has ratio $\max(2,\rho)\alphaN$, $\alphaN=O(\log N\log mK)$ for $N$ requests, $m$ sites and $K$
contracts (Theorem~\ref{thm:reduction}). With at least $\rho$ sites no algorithm has ratio $o(\rho)$ against adaptive
lenders or, under private information and our assumptions, oblivious ones (Theorem~\ref{thm:lower}). Observing
every site's reclaims helps: on a single-LLM family it cuts the order against oblivious lenders from $\Theta(\min(\rho,m))$ to $\Theta(\min(\rho, 1+\log m))$ (Theorem~\ref{thm:public}).
\item \textit{Notice has a threshold} (Section~\ref{sec:singlesite}). On the single-site core with load time,
stranding and site windows, without guaranteed periods and at our calibrated prices, notice restores a never-reclaimed lease's optimal deterministic ratio exactly when it reaches an explicit threshold
(Theorem~\ref{thm:notice}); its design rule buys notice until a lease's saving over fallback in the notice covers half the
stranding cost (Corollary~\ref{cor:rule}).
\item \textit{Sublet bounds a practical policy's worst case} (Section~\ref{sec:sublet}). Critical-ratio renting
(Algorithm~2) buys notice reaching the thresholds of Sections~\ref{sec:model} and~\ref{sec:singlesite} and keeps a
replica while the fallback it saves covers its rent. Algorithm~1 adapts black-box
combination~\cite{lykouris2021competitive,fotakis2025improved} and projection with a reserve~\cite{li2023robustified}
to revocation and caps its allowance by an online lower bound on the optimum. In the full
model, whenever the safe expert stays on all-fallback, as in every guarded week run counted in Section~\ref{sec:sublet},
Sublet costs at most the all-fallback bill plus the smaller of a peak-demand cap and the least optimum over
lenders, for every lender (Theorem~\ref{thm:additive}); it assumes exact arithmetic, an inner policy that,
like Algorithm~2, acts only at slot starts, and a guard that knows the lender's sale rule. On the multi-site core with contract-independent loading costs, under lenders that sell and honor guaranteed windows, the
guard around any inner policy keeps the expected cost within about $12.66$ times the smaller of the all-fallback bill and
$\alphaN$ times the lender-robust optimum (Corollary~\ref{cor:ratio}).
\item \textit{Sublet beats every online baseline on the trace weeks and, at the default settings, stays below all-fallback
under stress}
(Section~\ref{sec:evaluation}). On \val{ev.weeks} pre-registered week-long rotations of production traces under the
trace lender, Sublet costs less than every primary, tuned, forecast-based or transplanted online baseline in every week. The
primary baselines include adaptations of RetroRenting~\cite{narayana2020retrorenting},
SpotHedge~\cite{mao2025skyserve} and CoCaR~\cite{qiu2026joint}; Sublet's margin over the cheapest of them is
\val{ev.h1.min}--\val{ev.h1.max} of the all-fallback bill (median \val{ev.h1.margin}; \val{ev7.lag.margin} with
demand one slot late). At the default
settings its worst cost under five stress lenders stays below the bill every week, while
each primary baseline's, buying the cheapest contract, is at least \val{ev.h1set.w0.min} times the bill. With
held-out lender calibration it beats the cheapest primary baseline in \val{ev7.oos.wins} of
\val{ev7.oos.runs} three-day cells. It saves a median \val{ev.e2e.saving}\% of the bill
and, replayed request by request without a queue on one
borrower's week, \val{ev7.e8.save.replay}\% of the replayed bill.
\end{itemize}
The supplement has the proofs and further results; the code and further data are at
\url{https://github.com/yebof/sublet}.

\section{Revocable Lending and Trace Evidence}
\label{sec:lending}

\begin{figure}[t]
\centering
\includegraphics{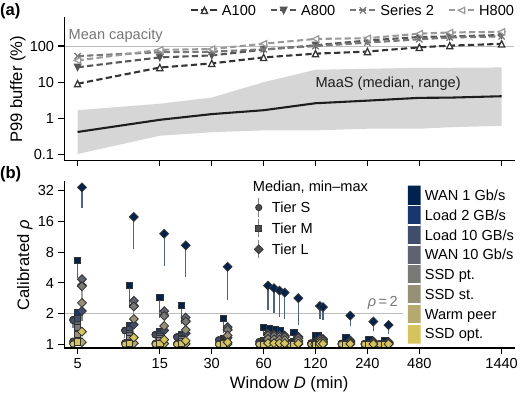}
\caption{What notice costs a lender and buys the platform. (a)~P99 buffer that honors a window $D$, over mean lendable
capacity. MaaS: median and range of \val{lend.maas.clusters} clusters; dashed: the \val{lend.spot.pools} spot pools,
by GPU (Series 2: unnamed in the trace). (b)~Calibrated $\rho$, median and range over lenders and
contracts, per LLM size tier (S, M, L: \val{ev.llm.s}, \val{ev.llm.m} and \val{ev.llm.l} billion parameters) and load
scenario (darker: slower; Load: the default rates; SSD opt., st., pt.: optimized, Safetensors, PyTorch loaders~\cite{fu2024serverlessllm}).
Below the threshold $\rho=2$, $\max(2,\rho)$ of Theorem~\ref{thm:reduction} is $2$.}
\label{fig:notice}
\end{figure}

Public clouds reclaim spot instances after best-effort 30~s (Azure) or 2~min (AWS)
warnings~\cite{mao2025skyserve,jeong2027shuntserve}; inside Alibaba, idle reserved GPUs serve preemptible jobs that are
evicted within a 60~s bound~\cite{li2026heterogeneity} or guaranteed for 1, 2 or 4~h with target probability
0.9~\cite{duan2026gfs}; and on the Akash compute marketplace, tenant and provider negotiate a notice of 1 to 720~h per
lease, with no guaranteed period~\cite{akash2026aep82}. None of them sells both a guaranteed period and a notice
between independent parties.

We use one week of Alibaba's MaaS inference fleet~\cite{zheng2026model}, \val{lend.spot.days}
days of Alibaba's spot GPU pools shared with training~\cite{duan2026gfs}, and the demand traces of
Azure~\cite{stojkovic2025dynamollm}, BurstGPT~\cite{wang2025burstgpt} and WildChat~\cite{zhao2024wildchat}. The idle
capacity of Section~\ref{sec:intro} is measured on MaaS (SM utilization over GPU-slots with SM data). MaaS lendable capacity is derived as what online allocation leaves free, without the allocated-but-idle GPUs,
assuming that offline batch work (\val{lend.offline.share} of GPU-hours) never blocks lending. Reclaims are routine:
with a reclaim counted whenever lendable capacity falls below the lease's size, a lease sized between the P10 and the
median of a lender's lendable capacity is reclaimed \val{lend.reclaims.maas.lo} to
\val{lend.reclaims.maas.hi} times per day in MaaS (cluster medians) and \val{lend.reclaims.spot.lo} to
\val{lend.reclaims.spot.hi} times in the \val{lend.spot.pools} spot pools. Reclaims are hard to forecast: a predictor that forecasts lendable capacity $H$
minutes ahead as its value a day earlier plus its change over the past day, and announces a reclaim when the forecast
falls below the lease size, has median recall \val{lend.pred.recall.lo} to \val{lend.pred.recall.hi} and precision
\val{lend.pred.prec.lo} to \val{lend.pred.prec.hi} over MaaS clusters at leads of \val{lend.pred.lead.lo} to
\val{lend.pred.lead.hi}~min. Notice thus rests on the lender's buffer, not a forecast.

In MaaS, notice is cheap. A lender that promises a window $D$ holds back a P99 buffer against the drop of its lendable
capacity within $D$ (Fig.~\ref{fig:notice}(a)); the median buffer is \val{lend.buf.maas.a} of mean lendable
capacity for \val{lend.win.a}~min, \val{lend.buf.maas.b} for \val{lend.win.b}~min and \val{lend.buf.maas.c} for
\val{lend.win.c.h}~h, which all \val{lend.offer.maas.c} clusters can honor. The spot pools need \val{lend.buf.spot.a.lo} to \val{lend.buf.spot.a.hi} for
\val{lend.win.a}~min, and for \val{lend.win.b}~min only \val{lend.offer.spot.b} of the \val{lend.spot.pools} keeps its
buffer below its mean lendable capacity.

In our calibration, draining in-flight requests takes at most \val{lend.drain.max}~s at the P99, but
loading a replacement replica takes \val{lend.load.min} to \val{lend.load.max}~s, so Azure's 30~s notice allows no
pre-warm. At our default prices, for a fully used replica without one-off load charges, the revocation exposure
(Section~\ref{sec:model}) satisfies $\rho\le2$ if and only if the guaranteed window
$D_k\ge\val{model.hstarbeta.over.lambda}\lambda$ for load time $\lambda$. Of \val{lend.rho.n} calibrated (LLM size
tier, load-time scenario, lender, contract) points, \val{lend.rho.share.all} have $\rho\le2$, and \val{lend.rho.share.def} at the
default load times (Fig.~\ref{fig:notice}(b)).

Demand predictability differs: the day-to-day correlation of the token-rate profile is \val{lend.corr.code} and
\val{lend.corr.conv} for Azure's code and conversation services but \val{lend.corr.burst.lo} to
\val{lend.corr.burst.hi} for BurstGPT. On WildChat's hour-of-week profiles, each scaled to equal mean, the peaks of
the \val{lend.regions} regions (by IP address) with the most requests sum to \val{lend.pool.gain} times the pooled
peak.

These facts shape the model of Section~\ref{sec:model}: contracts that price a guaranteed period and a notice per
lender, repeated reclaims per site, predictions of uneven quality, and replicas shared across regions.

\textit{Deployment.} The platform is a control plane between borrowers and lenders (Fig.~\ref{fig:lease}(b)), and a
lender prices each contract to cover the buffer its window needs; Supplement~\ref{sec:s-deploy} gives the
operation, pricing and deployment assumptions.

\section{System Model and Benchmarks}
\label{sec:model}

\begin{table}[t]
\providecommand{\OPT}{\mathrm{OPT}}%
\providecommand{\OPTsw}{\mathrm{OPT}(\sigma,\omega)}%
\providecommand{\OPTeager}{\mathrm{OPT}_{\mathrm{eager}}}%
\providecommand{\OPTmin}{\mathrm{OPT}_{\min}}%
\providecommand{\LBprime}{\mathrm{LB}'}%
\providecommand{\eL}{e_L}%
\providecommand{\btilde}{\tilde\beta}%
\providecommand{\Hstarbeta}{H^\star_{\beta}}%
\providecommand{\Hstarmu}{H^\star_{\mu}}%
\providecommand{\alphaN}{\alpha_N}%
\providecommand{\PD}{\mathrm{PD}}%
\providecommand{\FB}{\mathrm{FB}}%
\providecommand{\Comb}{\mathrm{Comb}}%
\providecommand{\CS}{C_S}%
\providecommand{\Wk}{B_{\mathrm{peak}}}%
\caption{Notation.}
\label{tab:notation}
\centering\footnotesize
\begin{tabular}{@{}l@{\hspace{4pt}}l@{\hspace{9pt}}l@{\hspace{4pt}}l@{}}
\toprule
$t,T$ & slot, horizon & $\ell,m$ & site, number of sites\\
$k\in[K]$ & contract type & $a_{\ell k}$ & price per GPU-slot\\
$\tau_k,H_k$ & guaranteed period, notice & $D_k$ & guaranteed window\\
$L,\eL$ & lease, its end & $j,g_j,\kappa_j$ & LLM, GPUs, goodput\\
$\lambda_{j\ell},\btilde_{j\ell k}$ & load time, loading cost & $c,d_c,\delta_{c\ell}$ & client, rate, routing cost\\
$\mu$ & stranding cost & $q,q_j$ & fallback prices\\
$\sigma,\omega$ & demand, lender behavior & $\alpha$ & lease-to-fallback ratio\\
$N,\alphaN$ & request bound, A2's ratio & $\rho$ & revocation exposure\\
$E,S$ & inner policy, safe expert & $\Hstarbeta,\Hstarmu$ & notice thresholds\\
$\FB,\PD$ & all-fallback, primal-dual & $\OPTsw$ & optimum facing $\omega$\\
$\Comb_{\gamma'}$ & doubling combination & $\OPTeager$ & optimum, eager lender\\
$\CS$ & safe expert's cost & $\OPTmin$ & least optimum over $\omega$\\
$\gamma,B$ & test factor, allowance & $\LBprime,\Wk$ & lower bound, cap of $B$\\
\bottomrule
\end{tabular}
\end{table}

We state the full model of revocable LLM leasing, its benchmarks and the cores we analyze;
Table~\ref{tab:notation} lists the notation.

\subsection{Entities and Decisions}
\label{sec:model-entities}

\textit{Time.} Time is slotted, $t\in[T]:=\{0,\dots,T-1\}$, and durations are in slots. Every revocable contract has
$\tau_k$ of at least one \val{model.slot.min}-min slot, so no lease is announced in its purchase slot. In a slot,
announcements come first, then demand, then the platform acts; requests are routed in
\val{model.route.min}-min routing intervals.

\textit{Sites, contracts and leases.} A site $\ell\in\Lset$, $m=\lvert\Lset\rvert$, is a pool of GPUs that its
lender reclaims as a unit, such as a cluster or an access-switch domain. Site $\ell$ offers contract types
$k=(\tau_k,H_k)$, $k\in[K]$, at price $a_{\ell k}\in(0,\infty]$ per GPU-slot ($\infty$: not offered), from fixed
public menus. A lease $L=(\ell,k,u_L,s_L)$ holds $u_L$ GPUs of site $\ell$ under contract $k$ from
slot $s_L$. Under the reclaim rule (notice after commitment), the lender may announce $L$ at any slot $r\ge
s_L+\tau_k$, and $L$ then ends at $\eL=r+H_k$. A lease may also end by release at any slot $\eL$; otherwise it lives at least
its guaranteed window $D_k=\tau_k+H_k$ (Fig.~\ref{fig:lease}(a)). A protected contract
is never announced. The platform pays $u_La_{\ell k}$ per slot from $s_L$ to $\max(\eL,s_L+\taupay_k)$, notice
included; the minimum billed term $\taupay_k$ is the prepaid window $D_k$ by default and in the analysis. Sites sell only spare GPUs; the platform learns their supply only from accepted and refused
purchases. A lender's sale rule fixes whether a site sells in a slot in which it announces; by default
and in the analysis it does (the lender sells).

\textit{LLMs and replicas.} LLM $j\in\Jset$ needs $g_j$ GPUs per replica, and a replica serves up to $\kappa_j$
requests per slot within the latency budget (its goodput). Replicas are packed per lease, $\sum_jg_jn_{jL}(t)\le
u_L$ for the $n_{jL}(t)$ replicas of $j$ on lease $L$. A replica of $j$ at site $\ell$ is warm $\lambda_{j\ell}$
after its load starts. A load costs one-off charges $\beta_{j\ell}$ (zero by default); the rent during the load is
paid through the lease, and the demand that waits goes to fallback. $Y_{j\ell}(t)$ counts the warm replicas of $j$
at $\ell$.

\textit{Demand and routing.} Borrowers serve their own demand and send only the overflow, split into clients $c$:
client $c$ requests LLM $j_c$, originates in region $o_c$ and has rate $d_c(t)$ requests per slot. Serving $c$ at
$\ell$ costs $\delta_{c\ell}\ge0$ per request (egress, added delay), and $\delta_{c\ell}=\infty$ if the network delay
from $o_c$ to $\ell$ violates the borrower's latency budget. Clients and sites thus form a serving network whose
links are the pairs within budget. The platform routes a fraction $z_{c\ell}(t)$ of $c$'s demand to warm replicas at $\ell$ and a fraction
$f_c(t)$ to fallback, subject to
\begin{equation}\label{eq:routing}
\sum_{\ell}z_{c\ell}(t)+f_c(t)=1,\quad \sum_{c:\,j_c=j}d_c(t)z_{c\ell}(t)\le\kappa_jY_{j\ell}(t),
\end{equation}
and $z_{c\ell}(t)=0$ if $\delta_{c\ell}=\infty$. One replica thus serves every borrower of its LLM. Fallback costs
$q$ per request, the smaller of the on-demand price and the penalty for missing the budget; $q_j=q\kappa_j$
prices a replica's full load per slot on fallback.

\textit{Reactions.} At an announcement every replica on $L$ dies at $\eL$. The platform drains it, pre-warms a
replacement, migrates or recomputes its in-flight state on another replica, or falls back and re-buys
later (cold).

\subsection{Cost and Information}
\label{sec:model-cost}

The platform minimizes, online, the total cost
\begin{multline}\label{eq:cost}
\mathrm{cost}=\sum_{L}u_La_{\ell_Lk_L}\bigl(\max(\eL,s_L+\taupay_{k_L})-s_L\bigr)+\sum_{\text{loads}}\beta_{j\ell}\\
+\sum_{t,c}d_c(t)\Bigl(\sum_{\ell}\delta_{c\ell}z_{c\ell}(t)+qf_c(t)\Bigr)
+\sum_{\text{moves}}\mu_j\,\dmv .
\end{multline}
Whenever live demand of LLM $j$ leaves a replica, the platform pays a stranding cost $\mu_j(h,\mathrm{dest})$ per
unit of moved demand $\dmv$: charges for lost KV-cache state and for in-flight work lost when the lead time $h$ of
the move is below the drain time $T^{\mathrm{dr}}_j$, and, for moves to fallback, a constant charge plus a penalty that
falls with $h$; an optimum that knows the reclaim times pays only the KV-cache and constant charges
(Supplement~\ref{sec:s-stranding}). By default $\mu_j$ is the constant charge $\mu$ alone.

\textit{Demand.} The demand $\sigma$ is oblivious: fixed in advance, independent of the platform's coins,
and revealed slot by slot. The platform may receive demand predictions (Section~\ref{sec:sublet}) but no reclaim
predictions; notice is its supply signal.

\textit{Lenders.} A lender behavior $\omega$ is any announcement behavior obeying the reclaim rule
(contract-compliant). It is oblivious if fixed in advance and adaptive if it may depend on the platform's
actions. In the analysis, $\omega=(R_\ell)_\ell$ with $R_\ell\subseteq[T]$, and a lease of
contract $k$ bought at slot $s$ at site $\ell$ is announced at the first $r\in R_\ell$ with $r\ge s+\tau_k$. One
announcement hits every lease at $\ell$ past its guaranteed period (per-site coupling). By default the simulated
lender has this form, with nested layers of its lendable capacity as sites (Supplement~\ref{sec:s-lender}).

\textit{Reclaim information.} Under private reclaim information, the default, each lease still held at its
announcement reports that announcement in its slot $r$, and the platform observes nothing else about $\omega$; under
public reclaim information it observes every site's announcements in every slot, including sites where it holds
nothing. Public observations determine private ones, so public information is never worse.

\subsection{Benchmarks}
\label{sec:model-benchmarks}

The benchmark $\OPTsw$ is the offline optimum that knows $\sigma$ and $\omega$, buys from the same menus, pays the
same costs and faces the same reclaims. A randomized online algorithm is $c$-competitive against oblivious lenders if
$\Exp[\ALG(\sigma,\omega)]\le c\cdot\OPTsw$ for every $\sigma$ and oblivious $\omega$, and against adaptive lenders if
$\Exp[\ALG(\sigma,\omega)-c\cdot\OPTsw]\le0$ for every $\sigma$ and adaptive lender, with $\omega$ the schedule it
realizes. In the terms of~\cite{bendavid1994power}, an oblivious lender is an oblivious adversary and an adaptive
lender an adaptive offline adversary; only the lender adapts. Our ratio bounds against
adaptive lenders hold on every run or bound $\Exp[\ALG]$ by a quantity free of $\omega$ that is at most $c\cdot\OPTsw$
for every $\omega$; either implies the definition. Theorem~\ref{thm:lower}(b) holds even against the weaker adaptive
online adversary~\cite{bendavid1994power}. The analysis also uses $\OPTeager(\sigma)=\OPT(\sigma,\omega_{\mathrm{all}})$,
where the eager lender $\omega_{\mathrm{all}}$ announces every lease as early as its contract allows, so every lease
lives exactly $D_k$, and $\OPTmin(\sigma):=\min_\omega\OPTsw$. On the multi-site core,
Theorem~\ref{thm:reduction}(a) shows $\OPTeager(\sigma)=\max_\omega\OPTsw$, the lender-robust optimum: the cost of the best offline plan that
stays feasible under every contract-compliant lender. Per-lease announcements, as in Akash's
proposal~\cite{akash2026aep82}, keep $\OPTeager$ but leave $\OPTsw$ undefined, as they do not say which of the optimum's leases are announced;
Supplement~\ref{sec:s-lender} lists the results that hold verbatim under them.

\textit{Revocation exposure.} The analysis folds a load into the core loading cost
$\btilde_{j\ell k}=\beta_{j\ell}+\lambda_{j\ell}(g_ja_{\ell k}+\varphi q_j)$, where $0\le\varphi\le1$ is the share
of a replica's full load that waits on fallback during the load ($\varphi=1$ by default). For a usable triple
$(\ell,j,k)$, one with $a_{\ell k}<\infty$ and $\delta_{c\ell}<\infty$ for some client $c$ of $j$, the revocation
exposure is
\begin{equation}\label{eq:rho}
\rho_{\ell jk}=1+\frac{\btilde_{j\ell k}}{g_ja_{\ell k}D_k},\qquad \rho=\max_{(\ell,j,k)}\rho_{\ell jk},
\end{equation}
and notice lowers it:
\begin{equation}\label{eq:hstar}
\rho_{\ell jk}\le2\iff H_k\ge\Hstarbeta[\ell jk]:=\frac{\btilde_{j\ell k}}{g_ja_{\ell k}}-\tau_k ,
\end{equation}
that is, when the rent of the guaranteed window covers the loading cost. With $\beta_{j\ell}=0$ and $\varphi=1$,
$\Hstarbeta=\lambda_{j\ell}(1+1/\alpha)-\tau_k$, where $\alpha=g_ja_{\ell k}/q_j$ is the lease-to-fallback price
ratio.

\textit{Example.} Fig.~\ref{fig:lease}(a) follows a lease of contract $k$ bought at slot $s$. Announced at $r\ge
s+\tau_k$, it ends at $\eL=r+H_k\ge s+D_k$ and is billed from $s$ to $\eL$. Draining its replicas needs $H_k\ge
T^{\mathrm{dr}}_j$. A pre-warm starts the replacement's load by $\eL-\lambda$, which needs $H_k\ge\lambda$ if the load
waits for the notice, and keeps the demand on warm replicas (make-before-break); going cold moves the demand to
fallback at $\eL$, at stranding cost $\mu$ per unit, until a new replica is warm. Only $[s,s+D_k)$ is certain.

\textit{Cores of the analysis.} The multi-site core keeps $m$ sites, many LLMs, $K$
contracts with prices $a_{\ell k}\ge0$, routing within latency budgets, shared replicas, repeated reclaims and
adaptive lenders. Its unit clients $c\in[n]$ have activity sets $A_c\subseteq[T]$ revealed online; a request is a
pair $(c,t)$ with $t\in A_c$, and $N\ge2$ bounds their number. A lease $(\ell,j,k)$ bought at slot
$s$ carries one replica, costs $C_{\ell jk}=\btilde_{j\ell k}+g_ja_{\ell k}D_k$ up front, serves on $[s,s+D_k)$
with certainty, and can then be kept at rent $g_ja_{\ell k}$ per slot until released or revoked. The core drops
replica capacity, packing and supply limits, load time and stranding. Core instances are the instances of the
multi-site core whose loading cost does not depend on the contract, run in the full model
(Supplement~\ref{sec:s-fm}). The single-site core of
Section~\ref{sec:singlesite} instead keeps load time and stranding on one site. With fallback priced high enough to
be dominated, the multi-site core under the eager lender contains parking permit, online facility location and online
set cover (Supplement~\ref{sec:s-b-embeddings}), so their lower bounds apply, among them $\Omega(\log K)$ for randomized parking
permit~\cite{meyerson2005parking}, $\Omega(\log n/\log\log n)$ for randomized online facility
location~\cite{fotakis2008competitive}, and the set cover bounds collected in~\cite{markarian2023online}.

\section{The Revocation Layer}
\label{sec:revocation}

This section prices revocation on the multi-site core of Section~\ref{sec:model}; Supplement~\ref{sec:s-proofs-rev}
has the full proofs.

\subsection{Benchmarks and the Reduction}
\label{sec:revocation-reduction}

Under the eager lender $\omega_{\mathrm{all}}$ revocation disappears: the multi-site core becomes non-metric facility
leasing on windows of length $D_k$, plus fallback at price $q$. Its truncated-column LP counts a lease
bought at $s$ only on $[s,s+D_k)$; it lower-bounds the lender-robust optimum $\OPTeager$ but not
$\OPTsw$.

On these windows we adapt the leasing algorithms of~\cite{abshoff2014randomized,markarian2015online,%
markarian2019online} in the online primal-dual framework~\cite{buchbinder2009design}: a multiplicative
update over aligned lease windows, then threshold rounding with the minimum of $\bar r=\lceil2\ln N\rceil$ uniform
thresholds, correlated across a column and its routing edges. We call it A2. It relies on a lease only inside its
guaranteed window.

\begin{theorem}[Reduction to guaranteed windows]
\label{thm:reduction}
On the multi-site core, for every demand $\sigma$ and every lender $\omega$, adaptive included:
\textup{(a)} $\OPTsw\le\OPTeager(\sigma)$, hence $\OPTeager(\sigma)=\max_\omega\OPTsw$, attained by the oblivious
lender $\omega_{\mathrm{all}}$.
\textup{(b)} The conversion
\[
\OPTeager(\sigma)\le\max(2,\rho)\,\OPTsw
\]
holds pathwise and is tight in the limit, on one site with one contract of window $D$, as $T\to\infty$ if
$\rho\ge2$ and as $D\to\infty$ if $\rho<2$.
\textup{(c)} An online algorithm that relies only on coverage guaranteed through $D_k$ and is $c$-competitive against
$\OPTeager$ is $\max(2,\rho)\,c$-competitive against $\OPTsw$.
\textup{(d)} The fractional solution of A2 costs at most $4\ln(mK+2)\,\OPTeager(\sigma)$. If the demand is oblivious
and an upper bound $N\ge2$ on the number of requests is known in advance, A2 satisfies
\[
\Exp[\ALG]\le\alphaN\OPTeager(\sigma)\le\max(2,\rho)\,\alphaN\OPTsw,
\]
where $\alphaN:=4\lceil2\ln N\rceil\ln(mK+2)+1=O(\log N\log mK)$.
If every usable triple $(\ell,j,k)$ has $H_k\ge\Hstarbeta[\ell jk]$, the factor $\max(2,\rho)$ is $2$.
\end{theorem}

Part (d) carries the cited bounds for set cover and non-metric facility leasing over to per-site prices, the fallback
$q$ and repeated requests per client ($\log N$ in place of $\log n$). It holds for a class of
multiplicative updates containing A2's; in that class one such update, the tied raise, processes a request with $O((mK)^2)$ operations
and one root of an increasing convex function, so A2 with it has a polynomial fractional step in a
real-number model with $\exp$, $\ln$ and exact roots, and a doubling rounding needs no $N$ in advance (Supplement
Propositions~\ref{prop:s-alg-admissible}--\ref{prop:s-alg-requests}). Our additions are (a)--(c) and the
lower bounds below: the reduction takes any non-revocable algorithm and covers adaptive lenders, as (b) holds
pathwise and A2's cost is free of $\omega$.

\begin{IEEEproof}[Proof sketch of (b)]
Replace each lease of type $(\ell,j,k)$ of an optimal plan for $(\sigma,\omega)$, held for $D'\ge D_k$ slots, by
$n=\lceil D'/D_k\rceil$ back-to-back eager leases at the same site; they cover the same slots, so routing costs do not
change. With $a=g_ja_{\ell k}$ the cost ratio is $1$ for $n=1$, and since $D'>(n-1)D_k$, for $n\ge2$
\[
\frac{n(\btilde_{j\ell k}+aD_k)}{\btilde_{j\ell k}+aD'}\le\frac{n\rho_{\ell jk}}{\rho_{\ell jk}+n-2}=:f(n).
\]
As $f(2)=2$, $f(n)\to\rho_{\ell jk}$ and $f$ is monotone in $n$, the ratio is at most $\max(2,\rho_{\ell jk})$, so
$\rho$ in (b) and (c) may be the largest $\rho_{\ell jk}$ over the types that the optimal plan uses. Tightness for
$\rho\ge2$: on one site with an always-active client, $q\ge\btilde+aD$ and no reclaims, the eager optimum pays at least
$(T/D)(\btilde+aD)$ while one lease held throughout costs $\btilde+aT$, a ratio $\to\rho$ as $T\to\infty$. For
$\rho<2$: $H=0$, no reclaims, a client active for $D+1$ slots and large $q$ give $\OPT=\btilde+a(D+1)$ against
$\OPTeager=2(\btilde+aD)$, a ratio $2\rho/(\rho+1/D)\to2$ as $D\to\infty$.
\end{IEEEproof}

\subsection{Lower Bounds and the Value of Public Reclaim Information}
\label{sec:revocation-lower}

\begin{table}[t]
\caption{Competitive ratio on the single-LLM family, by lender and reclaim information, against
$\mathrm{OPT}(\sigma,\omega)$.}
\label{tab:price-of-revocation}
\centering\footnotesize
\setlength{\tabcolsep}{4pt}
\begin{tabular}{@{}lll@{}}
\toprule
Lender & \shortstack[l]{Private reclaim\\information} & \shortstack[l]{Public reclaim\\information} \\
\midrule
Adaptive & $\Theta(\min(\rho,m))$ & $\Theta(\min(\rho,m))$ \\
 & lower $\rho m/(m+\rho-1)$ & the same bounds \\
 & upper $\min(\rho,2m)$ & \\
\addlinespace
Oblivious, & $\Theta(\min(\rho,m))$ & $\Theta(\min(\rho,1+\log m))$ \\
randomized & lower $\min(\rho,m)/4$ & lower $\min(\rho+1,0.63\log_2m)/4$ \\
algorithms & upper $\min(\rho,2m)$ & upper $\min(\rho,2h_m+1)$ \\
\bottomrule
\end{tabular}\par\vspace{2pt}
\parbox{\columnwidth}{\footnotesize $m$ sites; $h_m$: the $m$-th harmonic number. Lower bounds:
Theorem~\ref{thm:lower}(a), (b) (adaptive) and (c) (oblivious, $m\ge3$, under per-site coupling, one notice
per lease, no cheap probes and lenders that always sell), Theorem~\ref{thm:public}(b) ($\tau\ge1$); upper bounds:
Theorem~\ref{thm:public}(a), and (c) for public information, asymptotic in $T$.}
\end{table}

The bounds below, collected in Table~\ref{tab:price-of-revocation}, use the single-LLM family
$\Fam(m,\rho,\tau,H)$: $m$ sites, one LLM, one always-active client with zero routing cost, one contract $(\tau,H,a)$
with $D=\tau+H\ge1$ slots and rent $a$ per replica-slot, loading cost $\btilde=(\rho-1)aD$ and fallback price
$q\ge\btilde+a$. It is a special case of the multi-site core. The
private-information lower bound assumes that a lease reports only its own notice; no cheap probes (a site is observed only through a
loaded lease, at cost at least $\btilde+aD$); lenders that always sell (a refusal is a public signal); and
per-site coupling of the algorithm's and the optimum's leases.

\begin{theorem}[Lower bounds on the revocation loss]
\label{thm:lower}
On $\Fam(m,\rho,\tau,H)$, let $Z_0=\lceil T/D\rceil$ and
\[
\LB_T:=\frac{Z_0\btilde+aT}{(Z_0/m+1)\btilde+a(T+D)}\ \xrightarrow{T\to\infty}\ \frac{\rho m}{m+\rho-1}.
\]
\textup{(a)} Let $m\ge2$ and $q\ge\btilde+aD$, and let an adaptive lender announce at a site whenever a lease of the
algorithm there reaches age $\tau$. Every algorithm has $\ALG/\OPTsw\ge\LB_T$ on every realized run. The limit is at
least $\rho/2$ for $m\ge\rho-1$ and at least $m/2$ for $m<\rho$.
\textup{(b)} Under the lender of (a), for every randomized algorithm there is an online adversary, which holds its
own leases, decides online and is never observed by the algorithm, with $\Exp[\ALG]/\Exp[\mathrm{ADV}]\ge\LB_T$.
\textup{(c)} Let $m\ge3$ and the reclaim information be private, under the assumptions above. For every phase length
$v\ge2$ and every horizon $T$ that is a multiple of $vD$, every randomized algorithm faces an oblivious schedule
$\omega$ with
\[
\frac{\Exp[\ALG(\omega)]}{\OPTsw}\ge\LB_A(v):=\frac{(\rho-1)\Psi_m(v)+v}{\rho-1+v},
\]
where $\Psi_m(v):=\sum_{i=1}^{v-1}\max(0, 1-(i-1)/(m-1))$. In particular
$\LB_A(m)\ge m(\rho+1)/(2(\rho+m-1))$, at least half the limit in (a); $\max_v\LB_A(v)\ge\min(\rho,m)/4$; and
$\sup_v\LB_A(v)\to\rho$ as $m\to\infty$.
\end{theorem}

\begin{IEEEproof}[Proof sketch of (a) and (b)]
Every lease of the algorithm that reaches age $\tau$ dies at age $D$, so with $Z'$ leases and $T_f$ fallback slots,
$Z:=Z'+T_f\ge T/D$ and $\ALG\ge Z\btilde+aT$. Each announcement is triggered by one of its leases, so some
site $\ell^\ast$ receives at most $Z/m$ announcements. The optimum holds one lease at $\ell^\ast$ and re-buys at each
death. Under per-site coupling each death uses a distinct announcement at $\ell^\ast$, and lifetimes of at least $D$
sum to at most $T+D$, so $\OPTsw\le(Z/m+1)\btilde+a(T+D)$. The ratio increases in $Z$ and equals $\LB_T$ at $Z=Z_0$.
For (b), the unobserved adversary fixes in advance a site with the fewest expected announcements.
\end{IEEEproof}

As (c) holds at every horizon, no additive term can replace the factor. For a serving network that spans $m\ge\rho$
sites, Theorem~\ref{thm:lower} matches $\max(2,\rho)$ up to a factor $4$ against adaptive lenders and, under private
information, against oblivious lenders: site diversity cannot remove the revocation loss.

RR-renew holds one lease past $D$ while it survives and, when it dies, buys at the next site in cyclic order.
Marking, adapted from paging's marking algorithm~\cite{fiat1991competitive}, works in phases that end $H$
after every site has been marked by an announcement at least $\tau$ after the phase start: it starts each phase at a
uniformly random site and moves to a uniformly random unmarked site when its own is marked
(Supplement~\ref{sec:s-b-public}).

\begin{theorem}[Value of public reclaim information]
\label{thm:public}
On the family $\Fam(m,\rho,\tau,H)$:
\textup{(a)} For every schedule $\omega$, adaptive included, RR-renew has $\ALG\le\rho(1+D/T)\OPTsw$ and
$\ALG\le2m\,\OPTsw+aD$; it is deterministic and uses private reclaim information only.
\textup{(b)} Let $\tau\ge1$. Under any reclaim information, public included, and for every $p\in(0, 1)$,
\[
\begin{aligned}
&\liminf_{T\to\infty}\,\sup_{\omega\text{ oblivious}}\frac{\Exp[\ALG(\omega)]}{\OPTsw}\ge\LB_C(p),\\
&\LB_C(p):=\frac{(\rho-1)p+1}{(\rho-1)/\Mmp+1},
\end{aligned}
\]
where $\Mmp$ is the mean of the maximum of $m$ i.i.d.\ geometric variables with parameter $p$.
Hence the ratio is at least $\min(\rho+1, 0.63\log_2 m)/4$, and $\LB_C(p)\to(\rho-1)p+1$ as $m\to\infty$.
\textup{(c)} With public reclaim information, for every oblivious $\omega$ and $T\ge D$, Marking has
$\Exp[\ALG(\omega)]\le(2\hm+1)\OPTsw$, where $\hm$ is the $m$-th harmonic number.
With Theorem~\ref{thm:lower}, the best competitive ratio on the family is $\Theta(\min(\rho,m))$ against adaptive
lenders under either reclaim information and against oblivious lenders under private reclaim information and the
assumptions of Theorem~\ref{thm:lower}(c), and, for
$\tau\ge1$, $\Theta(\min(\rho, 1+\log m))$ against oblivious lenders under public reclaim information.
\end{theorem}

With private information, finding a site that will not
reclaim is a search in which each probe costs a loaded lease ($\Theta(m)$ probes); with public information it is a
marking problem with at most $\hm=\Theta(1+\log m)$ expected leases per phase. Reclaim
observability is thus worth a factor $\Theta(\min(\rho,m)/\min(\rho, 1+\log m))$ to a
networked platform against an oblivious lender and nothing against an adaptive one, whose announcements in
Theorem~\ref{thm:lower}(a) follow the algorithm's own leases.

The matching bounds hold on the single-LLM family. On the multi-site core, Theorem~\ref{thm:reduction}(d) is the upper bound
proven in every cell of Table~\ref{tab:price-of-revocation}; we conjecture that Theorem~\ref{thm:public}(a) and (c)
extend to the core up to a polylogarithmic covering factor (Supplement Conjecture~\ref{conj:s-core-upper}), and
whether $\rho$ must multiply $\alphaN$ there is open (Section~\ref{sec:conclusion}). Demand is phase-predictable if in
each phase the requests after the first window follow from those through it. On such demand with phases of at
least $\rho\max_kD_k$ slots, which include Theorem~\ref{thm:lower}'s instances and set-cover instances, the losses
add: a learn-then-replay algorithm is $O(\alphaN+\rho)$-competitive against every lender (Supplement
Propositions~\ref{prop:s-add-upper}, \ref{prop:s-add-lower}), so a product needs other demand or shorter phases. Section~\ref{sec:eval-loss} measures these bounds.

Even offline, a revocable-only plan can pay a factor growing with $\rho$ over the optimum, and $b$
siloed borrowers can pay $b$ times the shared optimum, which a shared platform avoids
(Supplement Propositions~\ref{prop:insurance}, \ref{prop:sharing}).

\section{Single-Site Analysis}
\label{sec:singlesite}\label{sec:singlesite-notice}\label{sec:singlesite-por}

On one site, where a reclaim strands live demand, we derive two rules: how much notice to buy, and when to insure.

\emph{The single-site core.} One site serves one LLM to a demand of rate one on $[0,x)$, with $x$ never announced, in
continuous time. Prices are in units of the fallback cost $q_j$ per unit time: a revocable lease costs
$\alpha=g_ja_{\ell k}/q_j<1$, a protected lease $\alpha_p\in(\alpha, 1]$, and each load commit $\btilde$. The revocable supply ends at a window end $e\ge H$, announced at $r=e-H$; with $\tau=0$ a
lease ends at $e$, and no revocable supply follows. At a reclaim the platform goes cold, paying $\mu$ and moving the
demand to fallback, or pre-warms, committing a protected replica at $e-\lambda$ for $\btilde$, which needs $H\ge\lambda$; it may also
insure up front. Purchases from fallback serve at once. The adversary fixes $(x,e)$ in advance, which loses nothing
against deterministic algorithms; $\OPT$ knows both, and if its lease started at least $\lambda$ before $e$,
its reclaim costs $\min(\mu,\btilde)$ plus protected rent. Five
conventions hold: one revocable lease per episode; site-window semantics, by which the announced end binds every
lease on the site, so one bought after the announcement lives less than $H$ (in the full model it lives at least $D_k$); a switch into protection costs
$\btilde$; insurance is held until the demand ends; and the announcement is observed even
without a lease (public reclaim information). $\CR^*(H)$ is the optimal deterministic ratio. With
\begin{equation}
s_0=\frac{\btilde}{1-\alpha},\quad \chi=(2-\alpha)\alpha_p-\alpha,\quad \ewait=\frac{(2-\alpha)\btilde}{(1-\alpha)^2},
\end{equation}
let $\Hbar(e)=e-s_0$ for $e\le\ewait$ and $\Hbar(e)=e$ otherwise; $s_0$ is the break-even time of a lease, and
$\ewait$ the longest announced window that can be sat out on fallback. Condition (C$'$) is $\tau=0$,
$(2-\alpha)\alpha_p\ge1$, $\alpha_p>\alpha(2-\alpha)$ and $\lambda\le s_0$; (C) adds $\alpha\le\frac{1}{2}$. Both hold
at the default prices, $\alpha=\val{model.alpha.default}$ and $\alpha_p=\val{ss.alphap}$; with this $\alpha_p$, (C$'$) fails for
$\alpha\ge\val{ss.cprime.alpha.max}$, where insuring up front attains $2-\alpha$ at every $H$. Sublet uses
$\Hstarmu$ below (proven for $\tau=0$ under these conventions) and $\Hstarbeta$ of~\eqref{eq:hstar} as full-model
design rules. At fixed $\mu/\btilde$ both grow with load time, and slow loading
pushes $\rho$ above $2$ at short notice (Fig.~\ref{fig:notice}(b)).

With $e=\infty$ a lease acts as a Bahncard~\cite{fleischer2001bahncard} that costs $\btilde$, never expires and
discounts service from $1$ to $\alpha$; the argument of the deterministic Bahncard lower bound gives every
deterministic algorithm ratio at least $2-\alpha$, that of a lease never reclaimed, for every $H$.

\begin{theorem}[Notice phase transition]
\label{thm:notice}
In the single-site core under (C$'$), with switch cost $\btilde$ and site-window semantics, $\CR^*(H)=2-\alpha$ if
and only if $H\ge\Hstarmu$, where
\begin{equation}\label{eq:singlesite-thresholds}
\begin{aligned}
\Hstarmu&=\min\bigl\{\Hbar(\ecold),\ \max\{\lambda,\Hbar(\ewarm)\}\bigr\},\\
\ecold&=\max\Bigl\{s_0+\tfrac{\mu}{2(1-\alpha)},\ \tfrac{\mu-2(1-\alpha)\btilde}{\alpha(1-\alpha)},\
  \tfrac{\mu+\alpha\btilde}{\chi}\Bigr\},\\
\ewarm&=\max\Bigl\{s_0+\tfrac{\btilde}{2(1-\alpha)},\ \tfrac{(1+\alpha)\btilde}{\chi},\\
&\qquad\qquad\mathbf{1}[\lambda>0]\Bigl(\lambda+\tfrac{(1+\alpha)\btilde}{\alpha(1-\alpha)}\Bigr)\Bigr\},
\end{aligned}
\end{equation}
with $y/0=+\infty$ for $y>0$ and $-\infty$ for $y\le0$. $\Hstarmu=\infty$ is possible.
\end{theorem}

If the better of $\ecold$ (cold reaction) and $\ewarm$ (pre-warm) is at most $\ewait$, a window announced early can
be sat out on fallback, and $\Hstarmu$ is that end minus $s_0$ (sit-out regime); otherwise the notice must cover a window too long to sit out and
too short to recover from (known-window regime, created by site-window semantics).

\begin{IEEEproof}[Proof sketch]
Adversary~I never reclaims and ends the demand just after the first purchase at $s$, with ratio
$(s+\btilde)/\min(s,\btilde+\alpha s)\ge2-\alpha$, equal at $s=s_0$. As
$\alpha_p/\alpha>2-\alpha$, it forces a revocable purchase at $s_0$. Adversary~II announces right after it, with window
end $s_0+H$, and ends the demand just after $e$ or a pre-warm commit; the ratio stays at $2-\alpha$ only
after a cold reaction with $e\ge\ecold$ or a pre-warm with $H\ge\lambda$ and $e\ge\ewarm$. Adversary~III announces before $s_0$
a window end in $(\ewait,s_0+H)$ and forces the same purchase: the known-window regime. For $H\ge\Hstarmu$, $\ALGstar$ attains $2-\alpha$: it buys
revocable at $s_0$ and, if $e$ reaches
the better reaction's threshold, goes cold at $e$ or commits a pre-warm at $e-\lambda$; otherwise it waits on
fallback until $\max(e,s_0)$ and insures.
\end{IEEEproof}

\begin{corollary}[Design rule]
\label{cor:rule}
In the single-site core under (C), with switch cost $\btilde$ and site-window semantics: (a) if $\mu\le\btilde$,
$\Hstarmu=\mu/(2(1-\alpha))$ for every $\lambda$; (b) if $\lambda=0$, $\Hstarmu=\min(\mu,\btilde)/(2(1-\alpha))$; (c)
if $\lambda>0$ and $\mu\le2\btilde$, $\Hstarmu=\mu/(2(1-\alpha))$ provided $(\mu+\alpha\btilde)/\chi\le
s_0+\mu/(2(1-\alpha))$, which holds for $\mu\le2(1-\alpha)\btilde$ and at $\mu=2\btilde$ reads
$\alpha_p\ge(2+\alpha-\alpha^2)/(2(2-\alpha))$. In physical units, with $\mu$, $\btilde$ in currency per replica,
$q_j$, $g_ja_{\ell k}$ the fallback cost and the rent of a fully used replica per unit time, and the proviso of (c)
for $\lambda>0$,
\begin{equation}\label{eq:singlesite-rule}
\Hstarmu=\frac{1}{2(q_j-g_ja_{\ell k})}\cdot\begin{cases}\mu, & \lambda>0,\ \mu\le2\btilde,\\
\min(\mu,\btilde), & \lambda=0.\end{cases}
\end{equation}
\end{corollary}

As a design rule, Theorem~\ref{thm:notice} and Corollary~\ref{cor:rule} say how much notice to buy: at least
$\Hstarmu$, the notice in which the saving of a lease over fallback, $q_j-g_ja_{\ell k}$ per unit time, accumulates to
half the stranding cost; with less, the deterministic worst case exceeds $2-\alpha$, and more does not lower it. The
rule is the same for every $\lambda>0$: for $\mu\le2\btilde$, covering a pre-warm commit needs more notice than a cold
reaction (Supplement~\ref{sec:s-site-rule}). With switch cost $\btilde$ and no one-off load charges,
$\Hstarmu\approx\val{ss.hmu.coef}\,(\mu/\btilde)\,\lambda$ for $\mu\le2\btilde$ at the default prices, so the rule
binds for LLMs that load slowly or strand costly state; for the LLM of Section~\ref{sec:eval-site} at $\mu=\btilde$ it
lies below one slot. Against an oblivious
adversary, randomization lowers the ratio by about a fifth on a time grid; we conjecture that it raises the notice
threshold (Supplement~\ref{sec:s-site-numerical}).

\emph{When to insure.} A deterministic algorithm that buys protection before its first notice has ratio at least
$\CRins=\max\{2-\alpha,\alpha_p/\alpha\}$, attained by buying at $s_0$, so $\CR^*(H)=\min\{\CRins,\CRreact(H)\}$,
where $\CRreact(H)$ is the best ratio of deterministic algorithms that never insure before a notice; adversaries~I and~II
bound it below by $\LBreact(H)$ (Supplement Proposition~\ref{prop:por}). Critical-ratio renting insures a
client when $\CRins\le2-\alpha$ or $\CRins<\LBreact$ (Section~\ref{sec:sublet-renting}). Section~\ref{sec:eval-site}
tests the rules on the traces' reclaim episodes.

\section{Sublet: Critical-Ratio Renting Inside the Projected Guard}
\label{sec:sublet}

\begin{figure}[t]
\footnotesize
\providecommand{\Wk}{B_{\mathrm{peak}}}%
\newcommand{\algl}[3]{\par\noindent\hangindent=\dimexpr2.1em+#2em\relax\hangafter=1%
\makebox[1.6em][r]{#1:}\hspace{0.5em}\hspace*{#2em}#3\par}
\hrule\vspace{2pt}
{\raggedright\noindent\textbf{Algorithm 1} The projected guard on the multi-site core. Sublet: $E$ is Algorithm~2,
$\gamma=1$, $\gamma'=1+1/\sqrt{2}$, $B=\min\{\Wk,\mathrm{LB}'\}$.\par}
\vspace{2pt}\hrule\vspace{2pt}
{\raggedright\noindent\textbf{Input:} inner policy $E$, eager safe expert $S=\mathrm{Comb}_{\gamma'}(\mathrm{FB},
\mathrm{PD})$, $\gamma>0$, nondecreasing online allowance $B(t)$.\par}
\algl{1}{0}{mode $\leftarrow$ E}
\algl{2}{0}{\textbf{for} each slot $t=0,1,\dots,T-1$ \textbf{do}}
\algl{3}{1}{$S$ steps, giving $C_S(t)$; $B(t)\leftarrow$ the allowance of slot $t$}
\algl{4}{1}{\textbf{if} mode $=$ E \textbf{then}}
\algl{5}{2}{$A_E(t)\leftarrow$ $E$'s list on its own observations}
\algl{6}{2}{\textbf{for} $Y$ in $A_E(t)$, P1, P0, K0 \textbf{do} \hfill(projection)}
\algl{7}{3}{\textbf{if} $\hat a_Y(t)+R_Y(t)\le\gamma C_S(t)+B(t)$ \textbf{then} execute $Y$; \textbf{next} $t$}
\algl{8}{2}{$t_a\leftarrow t$; mode $\leftarrow$ S \hfill(abort)}
\algl{9}{1}{{\raggedright\textbf{if} mode $=$ S \textbf{then} copy $S$'s live leases at $t_a$, buy $S$'s purchases
after $t_a$; release leases past their guaranteed window\par}}
\algl{10}{0}{\textbf{end for}}
\vspace{1pt}
{\raggedright\noindent P1: $A_E(t)$ with only its first $n'$ of $n_b$ purchases, $n'=n_b-1$, $\lfloor
n_b/2\rfloor$, $\lfloor n_b/4\rfloor$, 1 in turn ($0<n'<n_b$); P0: $A_E(t)$ without purchases; K0: release every
held lease. Without projection, line~6 tries $A_E(t)$ alone. $\hat a_Y$, $R_Y$: T0g's value and reserve ($R_Y=0$ on
the core). In the full model $E$'s leases are wound down after an abort (Supplement
Definition~\ref{def:s-fm-guard}; Theorem~\ref{thm:additive}).\par}
\vspace{2pt}\hrule
\end{figure}

\begin{figure}[t]
\footnotesize
\newcommand{\algl}[3]{\par\noindent\hangindent=\dimexpr2.1em+#2em\relax\hangafter=1%
\makebox[1.6em][r]{#1:}\hspace{0.5em}\hspace*{#2em}#3\par}
\hrule\vspace{2pt}
\noindent\textbf{Algorithm 2} Critical-ratio renting, the inner policy $E$ of Sublet.\par
\vspace{2pt}\hrule\vspace{2pt}
\algl{1}{0}{{\raggedright at reset: per site $\ell$, LLM $j$ and guaranteed period, keep the undominated revocable
contracts of shortest notice reaching $\max\{H^\star_\mu,H^\star_\beta\}$ (else of longest notice); $\bar
k(\ell,j)\leftarrow$ the cheapest kept\par}}
\algl{2}{0}{{\raggedright at reset: $c$ rents only protected if $\mathrm{CR}_{\mathrm{ins}}\le2-\alpha$ or
$\mathrm{CR}_{\mathrm{ins}}<\mathrm{LB}_{\mathrm{react}}$\par}}
\algl{3}{0}{\textbf{for} each slot $t$ \textbf{do}}
\algl{4}{1}{mark the sites of own notices and ends without notice; expire marks}
\algl{5}{1}{\textbf{for} each client $c$, of LLM $j$, \textbf{do}}
\algl{6}{2}{$y^\star_c\leftarrow|\{i\ge1:x_{c,i}(t)\ge\theta_c\}|$ \hfill(target)}
\algl{7}{2}{$h_c\leftarrow$ $c$'s leases, a noticed one only before its pre-warm slot}
\algl{8}{2}{{\raggedright\textbf{if} $h_c\le y^\star_c$ \textbf{then} clear all $w_{c,i}$; buy $y^\star_c-h_c$ one-replica
leases at usable sites of least rent, routing and amortized loading ($+\upsilon_{\ell j}$ if marked), under the
cheapest kept contract billed $\le\mathrm{age}$ slots over the shortest\par}}
\algl{9}{2}{{\raggedright\textbf{else for} $i=y^\star_c+1,\dots,h_c$: add $(\theta_c-x_{c,i}(t))^+\kappa_j(q-
\delta_{c\ell_c})$ to $w_{c,i}$; keep layer $i$ while $w_{c,i}$ is below the stranding charge of its release;
release the rest, highest rent first\par}}
\algl{10}{0}{\textbf{end for}}
\vspace{1pt}
{\raggedright\noindent $x_{c,i}(t)$: utilization of $c$'s $i$-th demand layer in slot $t$; $\theta_c$, $\ell_c$:
break-even utilization, cheapest usable site; $\upsilon_{\ell j}$: one revocation loss of $j$ at $\ell$; a mark
of $\ell$ has budget $\max_j\upsilon_{\ell j}$ and expires when the extra rent paid to avoid $\ell$ reaches it;
$w_{c,i}$: rent of surplus layer $i$ not covered by the fallback it saves; $\mathrm{age}$: slots the layer has been
kept.\par}
\vspace{2pt}\hrule
\end{figure}

\subsection{Critical-Ratio Renting}
\label{sec:sublet-renting}

Critical-ratio renting (Algorithm~2), Sublet's inner policy, decides per slot and client $c$ of LLM $j$ from public
data, the slot's demand and its own notices, and fits no parameter (Supplement~\ref{sec:s-guard-a9}). Its
base contract $\bar k$ per site and LLM is the cheapest revocable contract of shortest notice reaching $\max\{\Hstarmu,\Hstarbeta\}$
(line~1); insured clients (Section~\ref{sec:singlesite}) rent only protected leases (line~2). With $\ell_c$ the
cheapest site where a full replica's rent and routing cost less than fallback, and $x_{c,i}(t)$ the mean utilization
in slot $t$ of $c$'s $i$-th demand layer (demand between $(i-1)\kappa_j$ and $i\kappa_j$), $c$ keeps
\begin{equation}\label{eq:sublet-target}
y^\star_c(t)=\bigl|\{i\ge1:x_{c,i}(t)\ge\theta_c\}\bigr|,\quad
\theta_c=\frac{g_ja_{\ell_c\bar k}}{\kappa_j(q-\delta_{c\ell_c})}
\end{equation}
replicas (line~6): at $\theta_c$ a replica's rent equals the fallback it saves net of routing. Lines~4 and~7--9
add site marking, make-before-break replacement, the commitment rule and the release of surplus replicas. A min-cost
flow, outside Algorithm~2, routes each interval's demand; critical-ratio renting needs no ratio of its own, as
Algorithm~1 gives Sublet its bounds.

\subsection{Algorithm~1 on the Multi-Site Core}
\label{sec:sublet-guard}

\textit{Eager experts.} An online algorithm $X$ is eager if it counts on a lease only inside its guaranteed window,
charges itself no rent, and decides from the demand so far, public data, advice fixed in advance and its own
coins; its curve $C_X(t)$, purchase prices plus a bound on service, is known online for every lender, followed
or not. All-fallback $\FB$, with $C_{\FB}(T)=q|\sigma|$ for the $|\sigma|$ requests, is eager, as is A2 of
Theorem~\ref{thm:reduction}, written $\PD$, with a request bound $N\ge2$ known in advance or doubling rounding
(then the factor of Supplement Proposition~\ref{prop:s-alg-requests} replaces $\alphaN$).

\begin{lemma}[Eager experts are safe]\label{lem:safe}
Let $X$ be eager. On the multi-site core, for every lender, under private or public reclaim information, at every slot
$t$ and whatever the platform holds: (a) $X$'s live leases bought before $t$ cost at most $C_X(t-1)$; (b) if the
platform buys at $t$ a copy of each live lease of $X$ and from then on $X$'s purchases, and releases every lease once
its guaranteed window has passed, it pays no rent, always holds a live lease of each type that $X$ holds, and pays at most the price in (a) plus
$C_X(T)-C_X(t-1)$ over slots $t,\dots,T-1$.
\end{lemma}

\textit{Safe expert and test.} For eager $X$ and $Y$, the doubling combination $\Comb_{\gamma'}(X,Y)$ follows the one
of lower curve at slot~$0$ ($X$ on a tie) and, when its curve exceeds $\gamma'$ times the other's, buys copies of the
other's live leases and switches; it is eager, with curve at most $\cgp\min\{C_X,C_Y\}$, where
$\cgp=\gamma'+\gamma'^2/(\gamma'-1)$ is about $5.83$ at $\gamma'=1+1/\sqrt2$. Algorithm~1 takes $S=\Comb_{\gamma'}(\FB,\PD)$ and any online inner policy $E$, proposing a list $A_E(t)$ of
purchases and releases per slot. A list $Y$ passes T0g at $t$ if $\hat
a_Y(t)+R_Y(t)\le\gamma\CS(t)+B(t)$, with $\hat a_Y(t)=\ALG(t-1)+p_Y+\rent_Y+G_Y+\Sigma_Y$: $p_Y$ prices $Y$'s purchases,
$\rent_Y$ is the slot's rent of leases held after $Y$ past their prepaid window, and
$G_Y=\sum_{c:\,t\in A_c}\min\{q,\min_{L'}\delta_{c\ell_{L'}}\}$ over the slot's requests and the leases $L'$ of LLM
$j_c$ held after $Y$ inside their guaranteed window; on the core $\Sigma_Y=R_Y=0$. A test is sound if, when $Y$
is executed, its value bounds the cost through $t$ under every lender: T0g is, as every lease $G_Y$ counts
is alive at $t$; the purchase-only test T1, $\hat a_Y(t)=\ALG(t-1)+p_Y$, is not. Algorithm~1 executes the first
passing list of the ladder $A_E(t)$, P1, P0, K0 (Fig.~\ref{fig:lease}(c)); the one-way guard, Algorithm~1 without projection, tests $A_E(t)$
alone; after an abort both follow $S$.

\textit{The allowance.} An allowance $B(t)$ is nonnegative, nondecreasing and online. The per-client constant allowance
$B_0$ is by default one fresh replica's price per client, and the per-LLM allowance is $\min\{B_0,\kappa\Bon(t)\}$, with
$\kappa=10$ and $\Bon(t)$ charging each LLM the cheaper of its fallback so far and its cheapest lease. The online lower bound $\LBprime$
charges groups, the connected components $\Gamma$ of the graph joining each LLM's clients to the sites where their
routing costs less than fallback. On the multi-site core, with $r_\Gamma$ and $\btilde_\Gamma$ the cheapest rent per
slot and loading cost serving $\Gamma$, $n_\Gamma(u)$ and $n_\Gamma[0,t]$ its requests at slot $u$ and through $t$,
\begin{equation}\label{eq:sublet-lb}
\LBprime(t)=\sum\nolimits_\Gamma\min\{qn_\Gamma[0,t],\btilde_\Gamma+\sum\nolimits_{u\le t}\min\{r_\Gamma,
qn_\Gamma(u)\}\}.
\end{equation}
Sublet uses $B=\min\{\Wk,\LBprime\}$, whose cap $\Wk(t)$ prices one replica per unit of each group's peak
demand so far at the minimum over its sites of the loading cost plus one minimum billed term of the site's cheapest
revocable contract.

\begin{lemma}[Per-group online lower bound]\label{lem:onlinelb}
Let the clients be known in advance and loading costs be nonnegative. (a) $\LBprime$ is nonnegative, nondecreasing,
zero before slot $0$, and known at slot $t$ under private or public information, so $\min\{U,\LBprime\}$ is an
allowance for every nondecreasing online $U\ge0$. (b) On the multi-site core, $\LBprime(T)\le\min\{q|\sigma|,\OPTsw\}\le
\min\{q|\sigma|,\OPTeager(\sigma)\}$ for every $\omega$. (c) In the full model in exact arithmetic (Supplement
Definition~\ref{def:s-fm-model}), with $\LBprime$ in its full-model form (Supplement~\ref{sec:s-guard-lb}),
$\ALG(t)\ge\LBprime(t)$ at every slot of every run, whatever the policy and the lender, and every plan for $\omega$
costs at least $\LBprime(T)$; hence $\LBprime(T)\le\OPTmin(\sigma)\le\OPTsw$ for every $\omega$.
\end{lemma}

\textit{Projection.} At every slot Algorithm~1 around $E$ executes the list of the one-way guard around the online
policy $\Proj(E)$, which proposes the first list of the ladder passing T0g on its own copies of $S$ and the
allowance, else $A_E(t)$; the two abort at the same slot or never (Supplement Lemma~\ref{lem:s-fm-proj}). So
Theorem~\ref{thm:envelope} and Corollary~\ref{cor:ratio} hold for Algorithm~1
($\Proj(E)$ replacing $E$ in Theorem~\ref{thm:envelope}(a)) on core instances under a lender that sells and honors guaranteed windows. Section~\ref{sec:eval-guard} measures the price of the guard, a run's cost minus $E$'s.

\subsection{Guarantees}
\label{sec:sublet-guarantees}
\label{sec:sublet-learning}

\begin{theorem}[Envelope]\label{thm:envelope}
On the multi-site core, for the one-way guard around every inner policy $E$, every eager $S$, $\gamma>0$, allowance and
sound test, for every lender,
oblivious or adaptive, under private or public information, pathwise: (a) without an abort the run is $E$'s alone and
$\ALG\le\gamma\CS(T)+B(T)$; (b) in every case
\begin{equation}\label{eq:sublet-envelope}
\ALG\le(1+\gamma)\,\CS(T)+B(T),
\end{equation}
and this bound is attained.
\end{theorem}

\begin{IEEEproof}[Proof sketch]
Before an abort the platform executes $E$'s passing lists, so $\ALG(t)\le\gamma\CS(t)+B(t)$ at each executed slot;
after it, Lemma~\ref{lem:safe} with $X=S$ adds at most $\CS(T)$.
\end{IEEEproof}

\begin{corollary}[Ratio]\label{cor:ratio}
On the multi-site core with oblivious demand, a sound test and $S=\Comb_{\gamma'}(\FB,\PD)$, for the one-way guard
around every inner policy, $\gamma>0$ and lender: (a) if $B\le\kappa\Bon$, then
\begin{equation}\label{eq:sublet-ratio}
\Exp[\ALG]\le\bigl((1+\gamma)\cgp+\kappa\bigr)\min\{q|\sigma|,\alphaN\OPTeager\},
\end{equation}
about $21.66$ times the minimum at $\gamma=1$, $\kappa=10$, $\gamma'=1+1/\sqrt2$; (b) if $B\le\LBprime$, as for
Sublet, (a) holds with $1$ for $\kappa$: about $12.66$ times the minimum.
\end{corollary}

\begin{IEEEproof}[Proof sketch]
Pathwise, $\ALG\le(1+\gamma)\cgp\min\{q|\sigma|,C_{\PD}(T)\}+B(T)$; Theorem~\ref{thm:reduction}(d) bounds the
concave minimum's mean, and Lemma~\ref{lem:onlinelb}(b) (for $\Bon$, Supplement Lemma~\ref{lem:s-guard-bon}) bounds $B(T)$.
\end{IEEEproof}

The week instances of Section~\ref{sec:evaluation} are not core instances (they have load times, capacity,
stranding), so Corollary~\ref{cor:ratio} does not apply; at their parameters
($m=\val{sublet.alphaN.m}$ sites, $K=\val{sublet.alphaN.K}$, $\rho=\val{sublet.rho}$, $N$ the client units, sized by
peak demand, times \val{sublet.alphaN.slots} slots, known in advance), $\alphaN$ would be
\val{sublet.alphaN.lo}--\val{sublet.alphaN.hi}; Theorem~\ref{thm:additive} is
the operative guarantee.

\begin{proposition}[A lower-bound cap and a sound test are needed]\label{prop:needed}
On the multi-site core there are instances $I_n$ with one site, $n\ge2$ co-located clients and two slots, with
$\OPTeager=3$, on which for every eager $S$ and $\gamma>0$: (a) under the per-client constant allowance and T0g or T1,
an inner policy makes $\ALG\ge3n$; (b) under T1 and any allowance, one makes $\ALG\ge2n$.
\end{proposition}
On $I_n$, Corollary~\ref{cor:ratio}'s bound is $O(\log n)$, against $3n$ and $2n$. Sublet's allowance, zero
before the first request, makes the one-way guard abort an inner policy buying before demand. Four naive spend caps,
each lacking a term of Algorithm~1's test or the release K0, exceed the all-fallback bill plus their allowance without bound (Supplement
Proposition~\ref{prop:s-naive-caps}). On the ski-rental family $J$ of
Supplement~\ref{sec:s-tradeoff} (not the insurance family of Section~\ref{sec:eval-guard}), no online algorithm with
cost pathwise at most $q|\sigma|+\OPTsw$, the form of Theorem~\ref{thm:additive}, stays within a factor below $2$ of
insuring up front; an allowance $B+A_f$ funded in advance adds $A_f$ to Theorem~\ref{thm:envelope} and
Corollary~\ref{cor:ratio}, and on $J$ the one-way guard then insures up front once $A_f$ covers it (Supplement
Propositions~\ref{prop:s-tradeoff-bound}, \ref{prop:s-tradeoff-funded}).

\textit{The full model.} In the full model (Supplement~\ref{sec:s-fm}), $G_Y$ counts only replicas that are surely warm and
admit requests, $\Sigma_Y$ bounds the slot's stranding and the reserve $R_Y$ that of releasing every replica at $t+1$, and an abort starts
a release or adaptive wind-down of $E$'s leases. Two conditions enter: C1, $E$ acts only at slot starts, as
Algorithm~2 does; C2, the guard applies the lender's sale rule to purchases at sites under reclaim.

\begin{theorem}[Sublet in the full model]\label{thm:additive}
In the full model in exact arithmetic (Supplement Definition~\ref{def:s-fm-model}), let Algorithm~1, with or without
projection, use T0g with the reserve and the adaptive or the release wind-down, $\gamma=1$, $S=\Comb_{\gamma'}(\FB,\PD)$
and $B=\min\{U,\LBprime\}$, with $\LBprime$ in its full-model form and $U\ge0$ nondecreasing and known online (Sublet:
$U=\Wk$). Under C1 and C2, for every lender, oblivious or adaptive, even one that ends leases without notice: (a) if the
guard does not abort, or aborts and $S$ follows $\FB$ at every slot from then on,
\begin{equation}\label{eq:sublet-additive}
\ALG(T)\le\CS(T)+\min\{U(T),\OPTmin(\sigma)\};
\end{equation}
(b) if $S$ follows $\FB$ at every slot, $\CS(T)$ is the all-fallback bill, and with projection the guard never aborts.
\end{theorem}

\begin{IEEEproof}[Proof sketch]
Under C1 and C2, T0g is sound, so $\ALG(t)+R(t)\le\CS(t)+B(t)$ at executed slots, $R(t)$ the executed list's
reserve $R_Y(t)$; after an abort with $S$ on $\FB$ the wind-down adds at most the last reserve;
Lemma~\ref{lem:onlinelb}(c) gives $B(T)\le\OPTmin(\sigma)$; with $S$ on $\FB$, K0 always passes.
\end{IEEEproof}

$S$ follows $\FB$ at every slot exactly when $C_{\FB}(0)\le C_{\PD}(0)$ and $C_{\FB}(t)\le\gamma'C_{\PD}(t)$ at every
slot $t$, checked online. It held in all \val{sublet.fb.runs} guarded week runs of the
pre-registered confirmation (Section~\ref{sec:evaluation}) and all \val{sublet.fb.further.all} of the lagged-demand,
held-out-calibration and stronger-baseline runs (Supplement~\ref{sec:s-runpop}, \ref{sec:s-x4}). On the pre-registered weeks Sublet's cap $\Wk(T)$ was
\val{sublet.bpeak.lo}--\val{sublet.bpeak.hi} USD, at most \val{sublet.bpeak.share} of the bill, so
Theorem~\ref{thm:additive} bounds Sublet's cost by that bill plus $\Wk(T)$. Supplement~\ref{sec:s-v} checks
the simulator against the model.

\textit{Predictions.} On the multi-site core, an expert following advice fixed in advance from predicted demand is
eager; under every lender its combination with $\PD$ has expected cost at most $\cgp$ times the smaller of $\PD$'s
bound and one growing with the plan's predicted cost and its error (Supplement~\ref{sec:s-alg-advice}).

\section{Evaluation}
\label{sec:evaluation}

\subsection{Setup}
\label{sec:eval-setup}

\begin{table}[t]
\caption{Policies of the evaluation: rule and contract.}
\label{tab:policies}
\centering\footnotesize
\setlength{\tabcolsep}{2pt}
\newcommand{\gr}[1]{\multicolumn{2}{@{}>{\raggedright\arraybackslash\hangindent=0.8em\hangafter=1}p{\columnwidth}@{}}{#1}}%
\begin{tabular}{@{}>{\raggedright\arraybackslash\hangindent=0.8em\hangafter=1}p{0.8\columnwidth}%
>{\raggedright\arraybackslash}p{\dimexpr0.2\columnwidth-4pt\relax}@{}}
\toprule
Policy: rule & Contract \\
\midrule
Sublet: Algorithm~1 around critical-ratio renting & $\bar k$ \\
Critical-ratio renting: Algorithm~2 & $\bar k$ \\
Critical-ratio planning: Algorithm~2's target and release only & $k^\ast$ \\
Critical-ratio renting, $k^{\ast}$ contract / no make-before-break / no commitment rule / no site marking: one rule
changed & $k^\ast$; $\bar k$ \\
Protected-only renting: Algorithm~2, protected leases only & protected \\
Greedy + guard: Algorithm~1 around greedy renting & $k^\ast$ \\
Greedy + notice layer: + Algorithm~2's other rules & $\bar k$ \\
RetroRenting + notice layer: + make-before-break & $\bar k$ \\
RetroRenting, $\tau\geq1$ h: RetroRenting-style & $k^\ast$, $\tau\ge1$ h \\
\midrule
Greedy renting: a lease per unit of the slot's peak demand & $k^\ast$ \\
Greedy, back-off: + back-off from reclaimed sites & $k^\ast$ \\
RetroRenting-style; RetroRenting-style, lagged: rent rule~\cite[Alg.~1]{narayana2020retrorenting}; previous slot
& $k^\ast$ \\
Per-borrower ski rental: ski rental per layer and borrower & $k^\ast$ \\
SpotHedge-style, $N_{\mathrm{Extra}}=0$: spread over lenders~\cite{mao2025skyserve}; spares: one or two per pool or
per LLM & $k^\ast$; per LLM $\bar k$ \\
CoCaR-style: window LP~\cite{qiu2026joint}, previous window & $k^\ast$, protected \\
\midrule
Transplants: five primary baselines with $\bar k$ for $k^\ast$ & $\bar k$ \\
Tuned settings: rule T or W on development weeks & per setting \\
MPC: LP over the next hour on forecast demand, replanned each slot, tuned; oracle: realized demand, untuned
& $\bar k$ (oracle $k^\ast$), protected \\
\midrule
RR-renew; Marking: round-robin re-buy; random marking & one \\
ALG$^\ast$; Pre-warm; Notice-oblivious; Revocable-only: notice rule; pre-warm if $H\ge\lambda$;
ALG$^\ast$ as if $H=0$; unprotected & one, protected \\
\midrule
All-fallback; Provision for peak: no lease; peak in hindsight & --; protected \\
OPT; OPT$_{\mathrm{eager}}$; Lower bound: optima; LP bound, on the sharing instances $\max$(LP, MILP dual)
& all \\
\bottomrule
\end{tabular}\par\vspace{2pt}
\parbox{\columnwidth}{\footnotesize\raggedright Full specifications: Supplement~\ref{sec:s-baselines}.}
\end{table}

\textit{Instance.} Sublet runs as the control plane of a multi-region network. A trace-driven simulator implements the full model of Section~\ref{sec:model} with
\val{model.slot.min}-min slots and \val{model.route.min}-min routing intervals. The lenders are the
\val{ev.lenders.maas} MaaS clusters and \val{ev.lenders.spot} spot GPU pools of Section~\ref{sec:lending}, which lend
for one week under revocable contracts with notice from $0$ to \val{ev.menu.hmax}~min, priced to cover their notice
buffers, and a protected contract. Notice is nearly free: each revocable contract's cheapest offer is within
\val{ev.menu.prem} of the cheapest revocable one, the protected contract's \val{ev.menu.prem.prot} above it. Borrowers
in \val{ev.regions} regions use three open-weight LLMs of \val{ev.llm.s}, \val{ev.llm.m} and \val{ev.llm.l} billion
parameters (all prices per H100 GPU-hour); demand follows WildChat's hour-of-week profiles with minute-level
fluctuation from the Azure and BurstGPT traces; the platform routes the overflow within latency budgets. The stranding
cost is $\mu=\btilde$ (catalog, calibration, seeds, validity rules: Supplements~\ref{sec:s-catalog},
\ref{sec:s-calib}, \ref{sec:s-grids}, \ref{sec:s-rules}).

\textit{Lenders and metrics.} Revocable sites are nested layers of a lender's lendable capacity; the trace lender
reclaims a site when the capacity falls below it. Five stress lenders are worst-case probes: the eager lender; the
safe-site schedule of Theorem~\ref{thm:lower}(c), which in each phase spares a random site and announces the others;
i.i.d.\ announcements per site and slot with probability \val{ev.iid.lo} or \val{ev.iid.hi}; and shocks to all lenders
at once. Six further ones are i.i.d.\ at $p=\val{ev7.st.p.lo}$ and
\val{ev7.st.p.mid}~\cite{lee2022spotlake} and at \val{ev7.st.p.hi} (the MaaS reclaim rate), regional (a reclaim onset spreads within the region with probability
\val{ev7.st.reg.lo} or~$1$) and peak-aligned (daily slack minima move to the region's borrower peak). Costs are
fractions of the overflow's all-fallback bill: a run's cost is $\rzero$; $\Wzero$ is a week's largest $\rzero$ under
the five stress lenders, $\Wzero^{+}$ under all eleven, and RC, the revocation cost, the cost under a lender minus
that under the honoring lender, which never announces. LB is the merged LP bound on $\OPTsw$ (Supplement
Proposition~\ref{prop:s-merged}), on the sharing instances the larger of it and the MILP dual bound. We report weekly medians, bounds rounded outward.

\textit{Policies.} Table~\ref{tab:policies} gives each policy's rule and contract. The primary baselines,
the second block of Table~\ref{tab:policies}, buy $k^\ast$, the cheapest revocable contract of a
site. Critical-ratio renting buys $\bar k$, Algorithm~2's base contract. The notice-aware policies add to a baseline
our guard or a notice layer (Table~\ref{tab:policies}), or restrict it to
guaranteed periods of at least one hour. SpotHedge-style~\cite{mao2025skyserve} runs without spares, its cheapest
setting. The stronger baselines are transplants (five of the primary baselines with $\bar k$ for $k^\ast$), MPC, a receding-horizon LP (with an oracle forecast,
a labeled reference), and settings tuned for least median trace cost (rule T) or $\Wzero$ (rule W) on development
weeks (Supplements~\ref{sec:s-baselines}, \ref{sec:s-x4}). The \val{ev.weeks} confirmation weeks, fresh rotations of
one availability and demand series unused in development, ran once, after hypotheses H1--H6 (Supplement~\ref{sec:s-prereg-hyp}) and their analysis were
registered;
the further runs (Supplement~\ref{sec:s-further-runs}) are exploratory, with analyses fixed in advance, and references
computed afterwards are marked. Each slot's demand is revealed before the platform acts, except
in the lagged-demand runs, where policies read the previous slot's demand and the guard's test the realized one (details:
Supplements~\ref{sec:s-baselines}, \ref{sec:s-causal}).

\subsection{End-to-End Savings}
\label{sec:eval-e2e}

\begin{figure*}[t]
\centering
\includegraphics{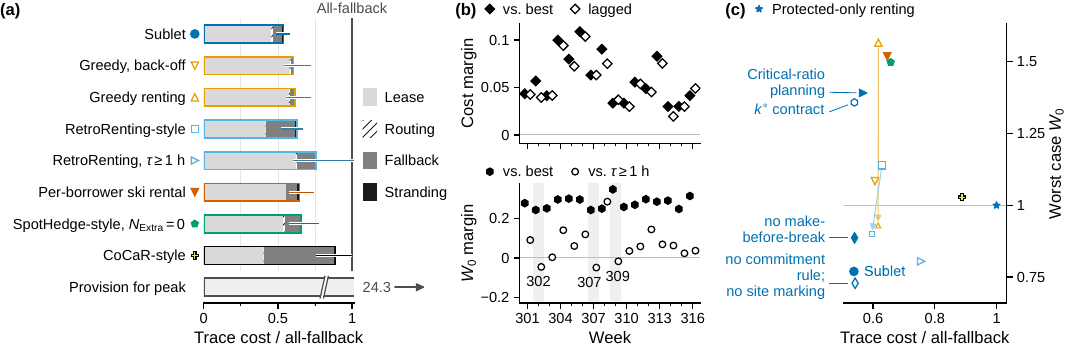}
\caption{End-to-end cost on \val{ev.weeks} confirmation weeks under the trace lender (all-fallback bill: median
\val{ev.bl0a.usd}~USD/week). (a)~Medians, whiskers: weekly min--max; segments: component medians, scaled;
provision for peak: \val{ev.e2e.bl0b} times the bill. (b)~Per week, best primary baseline minus Sublet:
trace cost (H1), also lagged, and $\Wzero$ (H2); RetroRenting, $\tau\geq1$~h, minus Sublet: $\Wzero$; shaded:
negative. (c)~Medians; named: Sublet, critical-ratio planning and renting with one rule changed; arrows: notice layer
added; grey: all-fallback. Per-week values, with RetroRenting-style, lagged (a primary baseline): Supplement~\ref{sec:s-confirmation}.}
\label{fig:savings}
\end{figure*}

\begin{table}[t]
\providecommand{\TableIVcell}[2]{\begin{tabular}[t]{@{}c@{}}#1\\[-2.5pt]{\scriptsize #2}\end{tabular}}%
\caption{End-to-end cost per policy, medians of 16 confirmation weeks (301--316; trace lender except $W_0$, the worst stress lender; full menu, $\mu/\tilde\beta=1$).}
\label{tab:e7}
\centering\footnotesize
\setlength{\tabcolsep}{1.6pt}
\begin{tabular*}{\columnwidth}{@{\extracolsep{\fill}}>{\raggedright\arraybackslash\hangindent=0.6em\hangafter=1}p{0.243\columnwidth}rccccc@{}}
\toprule
 & \multicolumn{1}{r}{\makebox[0pt][r]{USD/week (k)}} &  & $r_0$, &  &  & $W_0$, \\
Policy & \multicolumn{1}{r}{\makebox[0pt][r]{overflow (total)}} & $r_0$ & lagged & RC & $W_0$ & $\bar k$ \\
\midrule
Sublet & 18.5 (284.6) & \TableIVcell{0.538}{0.488--0.578} & 0.627 & 0.003 & \TableIVcell{0.770}{0.708--0.786} & -- \\
Greedy + guard & 22.6 (288.7) & \TableIVcell{0.629}{0.556--0.772} & 0.722 & 0.019 & \TableIVcell{1.009}{1.006--1.016} & -- \\
Greedy + notice layer & 21.2 (287.4) & \TableIVcell{0.616}{0.548--0.726} & 0.693 & 0.003 & \TableIVcell{0.929}{0.828--1.053} & -- \\
RetroRenting + notice layer & 20.6 (286.7) & \TableIVcell{0.596}{0.539--0.642} & 0.701 & 0.008 & \TableIVcell{0.899}{0.824--0.935} & -- \\
Greedy renting & 21.9 (287.7) & \TableIVcell{0.617}{0.556--0.724} & 0.703 & 0.022 & \TableIVcell{1.565}{1.427--2.082} & 0.893 \\
Greedy, back-off & 21.0 (287.1) & \TableIVcell{0.606}{0.538--0.722} & 0.692 & 0.007 & \TableIVcell{1.084}{1.045--1.160} & -- \\
RetroRenting-style & 21.5 (286.7) & \TableIVcell{0.629}{0.521--0.668} & 0.709 & 0.019 & \TableIVcell{1.138}{1.097--1.380} & 0.911 \\
RetroRenting, $\tau\geq1$ h & 26.2 (293.4) & \TableIVcell{0.755}{0.599--1.015} & 0.819 & 0.002 & \TableIVcell{0.805}{0.691--1.061} & -- \\
Per-borrower ski rental & 22.6 (288.2) & \TableIVcell{0.646}{0.574--0.744} & 0.749 & 0.030 & \TableIVcell{1.518}{1.383--2.024} & 0.928 \\
SpotHedge-style, $N_{\mathrm{Extra}}=0$ & 22.6 (289.0) & \TableIVcell{0.657}{0.574--0.775} & 0.736 & 0.009 & \TableIVcell{1.497}{1.411--1.980} & 1.232 \\
CoCaR-style & 29.2 (296.7) & \TableIVcell{0.888}{0.757--0.999} & 0.884 & 0.000 & \TableIVcell{1.028}{1.023--1.058} & 1.013 \\
MPC & 19.6 (285.6) & \TableIVcell{0.557}{0.510--0.612} & -- & 0.004 & \TableIVcell{0.745}{0.715--0.770} & -- \\
Protected-only renting & 34.2 (301.4) & \TableIVcell{1.000}{0.935--1.052} & -- & 0.000 & \TableIVcell{1.000}{0.935--1.052} & -- \\
All-fallback & 35.0 (302.1) & 1.000 & -- & -- & 1.000 & -- \\
\bottomrule
\end{tabular*}\par\vspace{2pt}
\parbox{\columnwidth}{\footnotesize\raggedright Medians of per-week values, min--max below. $r_0$, lagged: demand one slot late (RetroRenting-style's row: RetroRenting-style, lagged, a primary baseline). $W_0$, $\bar k$: with Algorithm~2's base contract. --: not run.}
\end{table}

\begin{figure*}[t]
\centering
\includegraphics{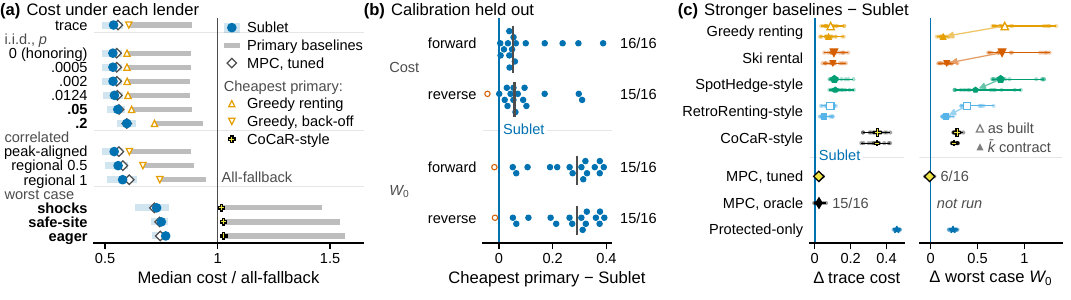}
\caption{Robustness on the \val{ev.weeks} confirmation weeks, as fractions of the all-fallback bill. (a)~Median cost
under each lender (i.i.d.\ at reclaim probability $p$; regional at spread \val{ev7.st.reg.lo} or~$1$; bold: the five
lenders of $\Wzero$). Band: Sublet's weekly min--max; grey bar: the range of the primary baselines' medians.
(b)~Calibration held out, \val{ev7.oos.cells} cells per fold: the cheapest primary baseline minus Sublet; tick:
median; right: cells where Sublet costs less. (c)~Stronger baselines and two references,
MPC with an oracle forecast and protected-only renting, minus Sublet in the same week: median, min--max (bar) and weeks
(dots); small, filled:
the transplant to $\bar k$; fractions: weeks where Sublet costs less, where fewer than all; not run: trace lender
only.}
\label{fig:robust}
\end{figure*}

Under the trace lender Sublet costs less than every online baseline, and under stress its worst cost stays below the
all-fallback bill while each primary baseline's exceeds it (Fig.~\ref{fig:savings}, Table~\ref{tab:e7}). Under H1, a
registered primary hypothesis, Sublet costs less than each week's cheapest primary baseline in \val{ev.h1.wins} of
\val{ev.weeks} weeks, by a median \val{ev.h1.margin} of the bill (Fig.~\ref{fig:savings}(b)), and every online
baseline, tuned, transplanted or forecast-based included, costs more in every week, by at least \val{ev7.bl.all.r0.min}. Under H2,
Sublet's $\Wzero$, median \val{ev.h2.w0}, is below $1$ in every week, and that of every primary baseline is at least
\val{ev.h1set.w0.min}. Against all-fallback Sublet saves a median \val{ev.e2e.saving}\% of the bill. On one-day reruns
of \val{ev.e2e.gap.days} weeks, Sublet's median ALG/LB, an upper bound on its ratio to the offline optimum, is
\val{ev.e2e.gap}, the lowest in Supplement Table~\ref{tab:e7v2-gap}.

\textit{Stronger baselines.} Under the trace lender the closest stronger baseline is MPC, a median \val{ev7.bl.mpc.r0} above Sublet
(Fig.~\ref{fig:robust}(c), Supplement~\ref{sec:s-x4}),
and MPC with an oracle forecast, untuned, costs more in \val{ev7.bl.oracle.wins} of \val{ev.weeks} weeks.
Transplanting $\bar k$ lowers the baselines' $\Wzero$, but the best stays a median \val{ev7.bl.c2.w0} above Sublet's;
only MPC, without a worst-case guarantee, reaches a lower median $\Wzero$.

\textit{Lagged demand.} With demand one slot late, Sublet's median trace cost rises from \val{ev.e2e.r0} to
\val{ev7.lag.r0}, yet it costs less than every lagged primary baseline in \val{ev7.lag.wins} of \val{ev.weeks} weeks, by a median \val{ev7.lag.margin}
(Fig.~\ref{fig:savings}(b)) and in $\Wzero$ in every week (Supplement~\ref{sec:s-causal}).

\textit{Decomposition.} The planning rule carries the trace savings and the notice layer the worst case
(Fig.~\ref{fig:savings}(c); Supplement Fig.~\ref{fig:s-sf_e7_decomp}): critical-ratio planning alone costs less on the
trace than every primary baseline, while $k^\ast$ in place of $\bar k$ lifts critical-ratio renting's $\Wzero$ to
\val{ev.d.kstar.w0} and no make-before-break to \val{ev.d.nombb.w0}. Under the trace lender revocation costs little
(median RC at most \val{ev.dec.rc.max}); the notice of $\bar k$ pays off under stress.

\textit{Economics.} With the borrowers' own capacity (a median \val{ev.own.usd}~USD per week for every policy),
Sublet's weekly cost is a median \val{ev.econ.total.saving}\% (\val{ev.econ.usd.saving}~USD) below all-fallback and
\val{ev.econ.usd.margin}~USD below each week's cheapest primary baseline (Supplement~\ref{sec:s-econ}). On the sharing
instances (one day, $b$ borrowers of one LLM), the siloed optimum is a median \val{ev.e3.opt.bmax} times the shared
one at $b=\val{ev.e3.bmax}$ (Supplement Table~\ref{tab:e3-v2}).

\textit{Pre-registered outcomes.} The registration followed a pilot on separate development weeks and fixed the
analysis program by its SHA-256 (Supplement~\ref{sec:s-prereg}); public copies of this registration and of those of
the further runs are at \url{https://github.com/yebof/sublet}, where the hashes can be checked against the released
analysis programs. H1, H2 and H6
(Section~\ref{sec:eval-guard} for H6) hold, and so do H3, the per-run certificate (Algorithm~1's test rechecked from the ledger at every executed slot), and H4, the identity of critical-ratio
renting and RR-renew on the lower-bound families (Supplement~\ref{sec:s-confirmation}). H2b, that
Sublet's $\Wzero$ is below every notice-aware policy's in every week, fails in \val{ev.h2b.fail} of \val{ev.weeks}
weeks (shaded in Fig.~\ref{fig:savings}(b)), in which RetroRenting, $\tau\geq1$~h, has the lower $\Wzero$; its median
trace cost is \val{ev.tau60.r0} against Sublet's \val{ev.e2e.r0} (lagged:
Supplement~\ref{sec:s-causal}). H5, that on the sharing instances Sublet's ALG/LB is at most a one-way-guard configuration's,
fails at $b=\val{ev.h5.b}$ (Supplement~\ref{sec:s-confirmation}).

\subsection{The Guard}
\label{sec:eval-guard}

\begin{figure}[t]
\centering
\includegraphics{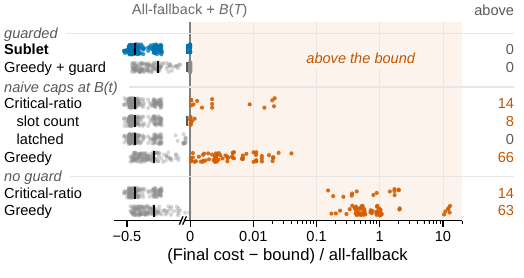}
\caption{Each run's final cost minus Theorem~\ref{thm:additive}'s bound, the all-fallback bill plus Sublet's
allowance $B(T)$, over the bill (compressed left of $0$, logarithmic right of \val{ev9.bound.logfrom}; shaded: above
the bound), on the \val{ev9.bound.runs} runs per policy under the stress and further lenders on the \val{ev.weeks}
confirmation weeks and at $\rho=\val{ev7.sens.fee.rho}$. Bar: median; ticks: runs ending at the bound; right: runs
above. A naive cap stops its inner policy while its cost exceeds the bill plus $B(t)$, both so far.}
\label{fig:bound}
\end{figure}

The guard costs nothing in the median, and projection keeps the inner policy running where the one-way guard would
stop it. Over the \val{ev.h6.n} week runs under the trace and the five stress lenders, Sublet's cost minus critical-ratio
renting's has median \val{ev.h6.price} (H6), between \val{ev.pj.lo} and \val{ev.pj.hi} per run. The one-way guard
aborts critical-ratio renting in \val{sublet.oneway.aborts} of \val{sublet.oneway.runs} week runs, which add the
honoring lender, and the projected guard in none; Sublet
projects only in those \val{ev.pj.runs} runs (\val{ev.pj.slots} slots) and never aborts with demand one slot late or
under the further lenders (Supplements~\ref{sec:s-causal} and~\ref{sec:s-x5}). On Supplement
Proposition~\ref{prop:insurance}'s insurance family, where critical-ratio renting insures up front and is optimal, $S$
starts on the primal-dual, so the guard aborts at the first slot in \val{ev.fam.slot0} of \val{ev.fam.f3.runs} runs,
the open case of Supplement Conjecture~\ref{conj:s-guard-pd}. In all \val{ev.g.gp.fb} week runs of Greedy + guard
(Table~\ref{tab:e7}) and all \val{ev7.fb.sens} of Sublet's sensitivity runs the safe expert followed $\FB$ at every
slot. In Fig.~\ref{fig:bound}, no run of Sublet or of Greedy + guard ends above Theorem~\ref{thm:additive}'s bound,
while critical-ratio and greedy renting without the guard do, as do the four naive caps at $B(t)$, lacking the test's other terms,
in \val{ev8.cap.r1.n} of their \val{ev8.cap.r1.scope} runs, by up to \val{ev8.cap.r1.final.frac}, as
Supplement Proposition~\ref{prop:s-naive-caps} allows. The reading fixed in advance, that a cap with no allowance gives
up most of critical-ratio renting's saving under the stress lenders, fails (median $\rzero$ \val{ev8.cap.r2.cap},
Sublet's \val{ev8.cap.r2.sublet}); the seven caps, the four at $B(t)$ and three with other allowances, undercut Sublet in \val{ev8.cap.r3.n} of their
\val{ev8.cap.runs} runs, by up to
\val{ev8.cap.r3.max}, most where Sublet ends at its bound (Supplement~\ref{sec:s-caps}), and no cap
carries a bound. Every guarded run's certificate held (Supplement~\ref{sec:s-v-checks}).

\subsection{Held-Out Calibration and Stress Regimes}
\label{sec:eval-oos}

Sublet leads the primary baselines out of sample and under every lender.

\textit{Held-out calibration.} Two folds, forward and reverse, of \val{ev7.oos.cells} three-day cells replay lender-trace
windows and demand weeks held out of their calibration (Supplement~\ref{sec:s-oos}). Under the trace
lender, Sublet costs less than the cheapest primary baseline in \val{ev7.oos.wins} of the \val{ev7.oos.runs} cells, by
a median \val{ev7.oos.fwd.margin} (forward) and \val{ev7.oos.rev.margin} (reverse) of the bill, and its $\Wzero$ is
below every primary baseline's in \val{ev7.oos.fwd.w0} forward and \val{ev7.oos.rev.w0} reverse cells
(Fig.~\ref{fig:robust}(b)); where Sublet's $\Wzero$ exceeds the bill, $S$ stayed on $\FB$ and every run's cost within
Theorem~\ref{thm:additive}'s bound (computed afterwards).

\textit{Stress regimes.} Under all thirteen lenders of Fig.~\ref{fig:robust}(a), the stress and further lenders with the
trace and honoring ones, Sublet's median cost is below every
primary baseline's and its cost never exceeds the bill; its median $\rzero$ rises from \val{ev7.st.r0.p0} under the
honoring lender to \val{ev7.st.r0.phi} at $p=\val{ev.iid.hi}$, and $\Wzero^{+}=\Wzero$ for Sublet in every week.
$\Wzero$ covers Theorem~\ref{thm:lower}(a)'s adaptive lender, which costs the same as the eager one in all
\val{ev7.st.ad.pairs} run pairs (Supplement~\ref{sec:s-x5}).

\subsection{The Revocation Loss}
\label{sec:eval-loss}

\begin{figure}[t]
\centering
\includegraphics{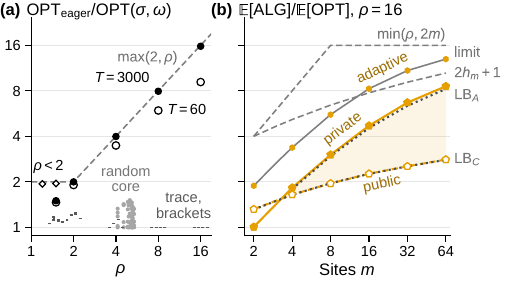}
\caption{Measured revocation loss against Section~\ref{sec:revocation}'s bounds (dashed: upper, dotted: lower,
grey solid: limit). (a)~$\OPTeager/\OPTsw$ on Theorem~\ref{thm:reduction}(b)'s tight instance over $T$ slots, an
instance with $\rho<2$, random core instances and one-day trace instances (grey brackets: the ratio's bounds).
(b)~$\Exp[\ALG]/\Exp[\OPT]$ at
$\rho=\val{ev9.loss.rho}$ on the single-LLM family: RR-renew under Theorem~\ref{thm:lower}(a)'s adaptive lender and,
under the oblivious lower-bound lenders, RR-renew with private and Marking with public reclaim information; shaded:
the gain of public information; in (b) the intervals are smaller than the marks.}
\label{fig:lossbounds}
\end{figure}

\begin{figure*}[t]
\centering
\includegraphics{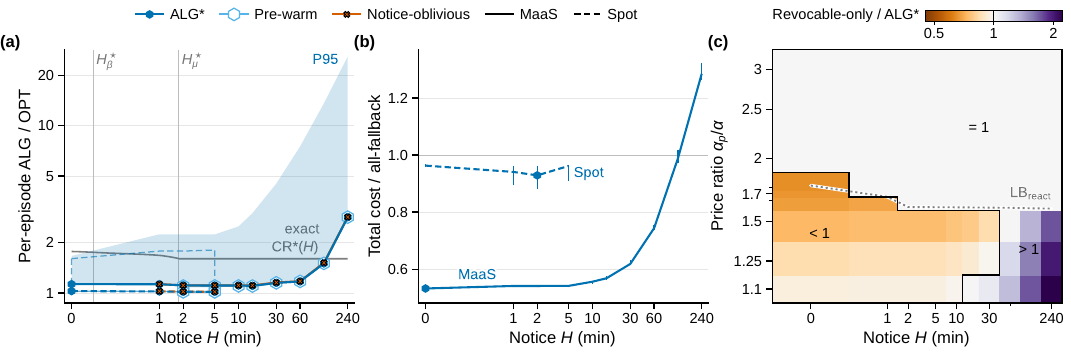}
\caption{One site: the \val{ev.llm.m}-billion-parameter LLM, $\mu=\btilde$, MaaS (solid) and spot (dashed) lenders.
(a)~ALG/OPT per
episode (OPT: its dynamic program), medians and ALG$^\ast$'s band to the P95;
pre-warm and notice-oblivious rules lie within \val{ev.s.overlap} of ALG$^\ast$; grey:
exact $\CR^*(H)$ at default prices, switch cost $\btilde$, $2-\alpha$ from $\Hstarmu$ on
(Theorem~\ref{thm:notice}); verticals: $\Hstarbeta$ (Section~\ref{sec:model}) and $\Hstarmu$
(Corollary~\ref{cor:rule}). (b)~Total cost with notice priced; bars: bootstrap intervals; marker: minimum
over $H$. (c)~Revocable-only over ALG$^\ast$ on MaaS; step line: ratio $1$ (within \val{ev.s.tol} below $1$
counts as $1$); dotted: the boundary $\LBreact$ that Supplement Proposition~\ref{prop:por} certifies.}
\label{fig:site}
\end{figure*}

The revocation loss follows Section~\ref{sec:revocation} (Fig.~\ref{fig:lossbounds}): only
Theorem~\ref{thm:reduction}(b)'s tight instance approaches $\max(2,\rho)$, at \val{ev.l.tight.16} for
$\rho=\val{ev.l.a.rho}$. Under Theorem~\ref{thm:lower}(a)'s adaptive lender each of \val{ev.l.lbt.n} runs costs at
least $\LB_T$ times OPT, and RR-renew attains $\LB_T$'s limit at every $m$ (a numerically verified conjecture). Under
Theorems~\ref{thm:lower}(c) and~\ref{thm:public}(b)'s oblivious lenders, RR-renew with private reclaim information stays just above $\LB_A$ and
Marking with public information near $\LB_C$, far below $\LB_A$, as Theorem~\ref{thm:public}'s orders predict
(Supplement Figs.~\ref{fig:loss} and~\ref{fig:public}).

\subsection{One Site}
\label{sec:eval-site}

On MaaS lenders, the total cost at one site is lowest without notice, and notice up to the thresholds of
Section~\ref{sec:singlesite} costs little (Fig.~\ref{fig:site}). On the lender traces' reclaim episodes, one lender
per run, ALG$^\ast$'s median ALG/OPT on MaaS is \val{ev.s.a.min} to \val{ev.s.a.h0} up to \val{ev.s.h15}~min, within $2-\alpha$, and
\val{ev.s.a.h240} at \val{ev.s.h240}~min, above it: trace episodes leave the single-site core (leases renew,
windows are prepaid, supply returns). The total includes the price of notice, since a lease is billed for at least its
prepaid window $D_k=\tau_k+H_k$ at the price that covers its lender's notice buffer (Supplement~\ref{sec:s-billing}); for the
LLM of Fig.~\ref{fig:site} at the slower default load rate, $\Hstarbeta\approx\val{ev.s.hbeta}$~s and
$\Hstarmu\approx\val{ev.s.hmu}$~s lie in the flat part of Fig.~\ref{fig:site}(b), so Corollary~\ref{cor:rule}'s
worst-case rule costs little here. Below the boundary of $\alpha_p/\alpha$ that Supplement Proposition~\ref{prop:por}
certifies, insuring up front is the worst-case choice; on the traces it costs more than revocable-only leasing at
short notice and pays at long notice (Fig.~\ref{fig:site}(c)).

\subsection{Sensitivity, Fidelity and Scale}
\label{sec:eval-other}

Sublet keeps its lead at most settings; the remote load rate sets where its leases pay.

\begin{figure}[t]
\centering
\includegraphics{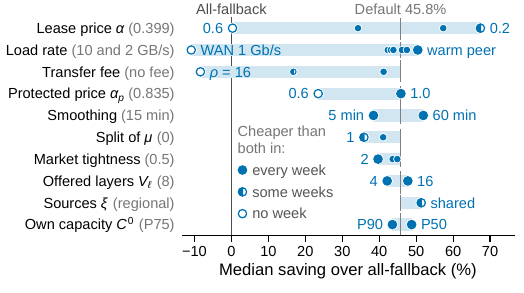}
\caption{Sublet's median saving over all-fallback on \val{ev7.sens.weeks} confirmation weeks as one assumption
varies, for the \val{ev9.sens.rows} assumptions of widest range. Bars: range over the settings; circles: settings (small: interior),
filled, half-filled or open when Sublet costs less than both greedy renting with back-off and RetroRenting-style in every, some or no
week; dashed: the default, its setting in parentheses.}
\label{fig:sens}
\end{figure}

\textit{Sensitivity.} Varying one assumption at a time, at \val{ev7.sens.points} settings with the default
(Fig.~\ref{fig:sens}; Supplement~\ref{sec:s-sens}), against greedy renting with back-off and RetroRenting-style, these
weeks' cheapest primary baselines, Sublet wins every week at \val{ev7.sens.hold} settings, all but one or two at
\val{ev7.sens.some}, and none at \val{ev7.sens.none}: leases at \val{ev7.sens.alpha} or protected leases at
\val{ev7.sens.alphap} of the fallback price, at both of which Algorithm~2 insures every client, a transfer fee that raises $\rho$
to \val{ev7.sens.fee.rho}, and cold loads over a \val{ev7.sens.wan}~Gb/s WAN. At \val{ev7.sens.wan.hi}~Gb/s (\val{ev7.sens.wan.hi.gbyte}~GB/s) Sublet
saves a median \val{ev7.sens.wan.hi.save}\% and wins every week, so remote leases pay at that rate,
below the default load rates of \val{sa.a5.bw.lo}~GB/s (remote store) and \val{sa.a5.bw.hi}~GB/s (local cache).

\textit{Redundancy.} Under correlated reclaims with notice of at most two minutes, in \val{ev7.e5.hold} of
\val{ev7.e5.short} cells Sublet costs less in every seed than greedy renting with back-off, RetroRenting-style and
SpotHedge-style with no or two spares per pool; when all lenders reclaim together, every baseline exceeds the bill, the
best costing a median \val{ev7.e5.all1} of it more than Sublet. With hours of notice, RetroRenting-style costs less than Sublet
(Supplement Fig.~\ref{fig:s-sf_e5_v2}).

\textit{Request-level replay.} Replaying a one-borrower week of the Azure conversation trace request by request, with
an assumed service model, in \val{ev7.e8.cells} cells, Sublet costs less than greedy renting with back-off and
RetroRenting-style in \val{ev7.e8.replay} cells replayed and \val{ev7.e8.fluid} in the fluid model and saves a median
\val{ev7.e8.save.replay}\% of the replayed bill (computed afterwards); with a FIFO queue in which requests wait up to
$W^\ast=\val{ev8.q.wstar}$~s, the fluid model's median cost error for Sublet falls from \val{ev8.q.e.w0} to
\val{ev8.q.e.ws}, and Sublet costs less than both in \val{ev8.q.wins.ws} cells, at a latency cost mainly for the smallest LLM
(Supplements~\ref{sec:s-replay}, \ref{sec:s-replay-queue}). On an hour of the Mooncake trace~\cite{qin2025mooncake}
the order holds (Supplement Fig.~\ref{fig:s-sf_e8_v2}).

\textit{Scale.} On the largest instance, \val{ev7.e9.pairs} sites~$\times$~LLMs, Sublet's mean time per slot is at
most \val{ev7.e9.share} of the slot, the guard's time nearly all in the safe expert's step
(Supplement~\ref{sec:s-scale}).

\section{Related Work}
\label{sec:related}

None of the works below lets a third party end a purchased lease early under contractual notice while its demand
persists and the optimum faces the same reclaims.

\textit{Online leasing.} Online algorithms exist for parking permits~\cite{meyerson2005parking} and for leasing
variants of facility location~\cite{nagarajan2013offline} and set cover~\cite{abshoff2014randomized} (both defined
offline in~\cite{anthony2007infrastructure}), non-metric facility
location~\cite{markarian2019online,markarian2023online}, facility service~\cite{markarian2021online} and requests with
deadlines~\cite{li2018towards}. Every lease lasts its whole length. Under the eager lender our multi-site core is
non-metric facility leasing, handled by this line's primal-dual (Theorem~\ref{thm:reduction}(d)). Deadlines give
demand-side slack; our notice is priced supply-side slack, as is early notification in interruptible electric
service~\cite{strauss1993priority}.

\textit{Buyback and subletting.} With buyback in admission~\cite{babaioff2009selling} and
matching~\cite{ekbatani2023online}, the algorithm itself cancels accepted requests at a price; in subletting
auctions~\cite{zhu2018truthful}, owners lend underused instances to one-shot jobs until a known deadline. Here the lender
reclaims adversarially after a guaranteed period and notice, and the platform may insure up front.

\textit{Deletions, recourse and changing capacity.} Deletions~\cite{cygan2018online} remove a client with its cost;
recourse~\cite{guo2020facility} lets the algorithm choose closures; a reclaim removes a paid site but keeps its
demand. In paging with adversarial
capacity~\cite{peserico2019paging}, the optimum faces the same changes and knowing future capacity helps little, but
changes are free and uniform. Here notice helps: Theorem~\ref{thm:reduction}'s loss is $2$ once $H_k\ge\Hstarbeta$ on
every usable triple.

\textit{Spot procurement and rent-or-buy.} For one deadline job on spot or on-demand
capacity~\cite{wu2024cant,bhuyan2026exploiting}, deterministic lower bounds grow linearly in the price ratio and
randomized gains need deadline slack; revocation comes without notice, while our demand cannot wait. Reserved-instance
procurement~\cite{wang2013reserve}, which generalizes the Bahncard problem~\cite{fleischer2001bahncard} and so
rent-or-buy~\cite{karlin1994competitive}, revokes nothing, nor does rent-or-buy with known duration
statistics~\cite{khanafer2015rent} or a fixed horizon, where notice concerns the demand's end~\cite{epstein2014rent}.
Section~\ref{sec:singlesite} adds reclaims, pre-warming and insurance and recovers the deterministic Bahncard ratio
$2-\alpha$ once notice reaches $\Hstarmu$ (Theorem~\ref{thm:notice}).

\textit{Edge caching.} Edge caching places services or neural networks on owned servers with
Lyapunov~\cite{xu2018joint}, regret~\cite{fan2023dynamic} or offline
rounding~\cite{pasteris2019service,qiu2025cocar,qiu2026joint} guarantees. Competitive ratios exist for
download-or-forward caching~\cite{zhao2018redled}, for GPU-to-expert assignment in mixture-of-experts
serving~\cite{huang2026mixture} and for renting edge capacity for one service~\cite{narayana2020retrorenting}, by a
hindsight test that has a revealed-slot analogue in critical-ratio renting.

\textit{Spot and heterogeneous LLM serving.} SpotServe~\cite{miao2024spotserve} migrates an LLM's state in the grace
period, SkyServe~\cite{mao2025skyserve} spreads replicas over regions and clouds with on-demand fallback, and
ShuntServe~\cite{jeong2027shuntserve} replaces a pipeline within the notice; M\'elange~\cite{griggs2024melange} places
one LLM on heterogeneous GPUs offline, and Helix~\cite{mei2025helix} and HexGen~\cite{jiang2024hexgen} place and route
one over such GPUs and links, Helix by max-flow. Loading takes about a second from a warm peer on
a fast network~\cite{zhang2025blitzscale,yu2025lambdascale}, seconds from local SSDs with an optimized
loader~\cite{fu2024serverlessllm} and minutes over slower links~\cite{yu2025lambdascale}; Llumnix~\cite{sun2024llumnix}
migrates requests with their KV state between loaded replicas, a migration that Section~\ref{sec:model} allows on
notice. DistServe~\cite{zhong2024distserve} and Splitwise~\cite{patel2024splitwise} run prefill and decoding on separate GPUs. These
systems serve one tenant on best-effort notice or one operator on given GPUs; none chooses contracts or bounds the worst
case. Engines such as vLLM~\cite{kwon2023efficient} set a replica's goodput $\kappa_j$, given to Sublet
(Supplement~\ref{sec:s-catalog}).

\textit{Decentralized inference.} Volunteers host Transformer blocks~\cite{borzunov2023petals}, contributed GPUs
serve whole LLMs~\cite{fang2026planetserve}, and LLM services interconnect via credits~\cite{wang2026www};
providers leave without notice or contract, and placement has no guarantee.

\textit{Combining online algorithms.} Combiners simulate every algorithm, followed or not, and switch by cost:
in metrical task systems~\cite{azar1993online}, with cost budgets~\cite{antoniadis2023online}, by cost
doubling~\cite{lykouris2021competitive,fotakis2025improved} or per request~\cite{mahdian2012online}; each bounds a
switch by the simulated costs. With private reclaim information, a
policy keeping leases past their windows has no observable cost unless followed, and switching to it means
buying its leases as the lender changes them. Algorithm~1 switches at most once, to an eager safe expert with a cost
known online for every lender (Lemma~\ref{lem:safe}); its allowance needs an online lower-bound cap
(Proposition~\ref{prop:needed}). The closest precedent,
expert-robustified learning~\cite{li2023robustified}, projects learned actions onto those whose cost plus a
reservation for returning to an expert stays within a factor of the expert's cost plus a constant; Algorithm~1
carries it to revocable leases, where a return is not a metric move.

\textit{Learning-augmented algorithms.} Without revocation, predictions improve
caching~\cite{lykouris2021competitive}, primal-dual covering~\cite{bamas2020primal}, facility
location~\cite{fotakis2025improved}, monotone or laminar covering, parking permits
included~\cite{ameli2026learning,coester2026learning}, and ski rental~\cite{purohit2018improving}, whose
robustness-consistency trade-off is tight~\cite{wei2020optimal}. By Supplement
Proposition~\ref{prop:s-tradeoff-bound}, on ski rental a guarantee $\ALG\le r\,q|\sigma|+r'\,\OPTsw$ on every run with
$r+r'>1$ forces a cost of nearly $1+1/(r+r'-1)$ times that of an inner policy that insures up front, the deterministic bound
of~\cite{wei2020optimal} at $r=0$.

We add the revocation and notice results (Theorems~\ref{thm:reduction}--\ref{thm:notice}) and a guard that, on core instances
with oblivious demand and lenders that sell and honor guaranteed windows, keeps the primal-dual's bound up to a
constant for any inner policy (Theorem~\ref{thm:envelope}, Corollary~\ref{cor:ratio}); in the full model, when
its safe expert stays on all-fallback, Sublet meets Theorem~\ref{thm:additive}'s bound.

\section{Conclusion}
\label{sec:conclusion}

Revocable leases turn LLM serving across sites into online leasing against an adversarial lender. On the multi-site core, revocable leasing reduces to
non-revocable leasing on guaranteed windows at a factor $\max(2,\rho)$, attained in the limit and unavoidable in order
against adaptive lenders with at least $\rho$ sites; under our assumptions, public reclaim information lowers the order against oblivious
lenders on a single-LLM family. On a single-site core with site windows and no guaranteed periods, at our calibrated
prices, a notice threshold restores a never-reclaimed lease's ratio. In the full model in exact arithmetic, Sublet costs at most the
all-fallback bill plus the least optimum over lenders whenever its safe expert stays on all-fallback; on core
instances, under lenders that sell and honor guaranteed windows, its ratio to the lender-robust optimum is
polylogarithmic. Under the trace lender it costs less than every online baseline in all \val{ev.weeks} pre-registered weeks, the cheapest primary
one by a median \val{ev.h1.margin} of the bill; at the default settings its worst case under stress lenders stays
below the bill every week while each primary baseline's exceeds it.

Open problems are whether $\rho$ must multiply $\alphaN$ beyond phase-predictable demand with long phases, the
single-LLM family's orders on the multi-site core
(Supplement Conjecture~\ref{conj:s-core-upper}), Sublet's bound when its safe expert follows the primal-dual after an
abort (Supplement Conjecture~\ref{conj:s-guard-pd}), and load time and stranding on the multi-site core.

\section*{Open Science}
To support research on revocable GPU leasing for LLM serving, we release our code and data at
\url{https://github.com/yebof/sublet} (MIT license): the simulator with Sublet and the baselines, the trace analysis,
the theory checks, the experiment drivers with their registrations, the summary results and the test suite.

\section*{Acknowledgment}
The authors used OpenAI Codex and Anthropic’s Claude Code to support code development and manuscript preparation.
These tools assisted with implementing selected features, reviewing code, and debugging, as well as with revising,
polishing, and proofreading the manuscript. The authors led the research from conception to completion. They formulated
the research questions, developed the central ideas, designed the methodology, and made the scientific decisions that
shaped the study. They exercised their own judgment in reviewing every AI-generated output and deciding what to
incorporate into the code and manuscript. The authors take full responsibility for all aspects of the work.


\onecolumn
\markboth{}{}
\pdfbookmark[0]{Supplementary Material}{supplement}
\makeatletter
\def\@currentlabel{}
\makeatother
\setcounter{section}{0}
\setcounter{figure}{0}
\setcounter{table}{0}
\setcounter{equation}{0}
\renewcommand{\theHsection}{S.\arabic{section}}
\renewcommand{\theHfigure}{S.\arabic{figure}}
\renewcommand{\theHtable}{S.\arabic{table}}
\renewcommand{\theHequation}{S.\arabic{equation}}
\renewcommand{\thesection}{S\mbox{-}\Alph{section}}
\renewcommand{\thesectiondis}{S-\Alph{section}.}
\renewcommand{\thesubsection}{\thesection.\arabic{subsection}}
\renewcommand{\thesubsectiondis}{\thesection.\arabic{subsection}}
\renewcommand{\thesubsubsection}{\thesubsection.\arabic{subsubsection}}
\renewcommand{\thesubsubsectiondis}{\thesubsubsection}
\renewcommand{\thefigure}{S\arabic{figure}}
\renewcommand{\thetable}{S\arabic{table}}
\renewcommand{\theequation}{S\arabic{equation}}

\setlength{\textfloatsep}{10pt plus 2pt minus 2pt}
\setlength{\floatsep}{8pt plus 2pt minus 2pt}
\setlength{\intextsep}{8pt plus 2pt minus 2pt}
\setlength{\abovecaptionskip}{3pt}

\begin{center}
{\Huge Supplementary Material for ``Sublet: Online LLM Replica Placement over Revocable GPU Leases''\par}
\vspace{1em}
{\sublargesize Yebo~Feng, Yuqiang~Sun, Xiaojun~Jia, Konglin~Zhu, Lei~Jiao, and Yang~Liu\par}
\end{center}
\section*{Guide to This Supplement}
\label{sec:s-map}

\textit{Reading guide.} The full proofs are in Supplements~\ref{sec:s-proofs-rev} (the revocation layer),
\ref{sec:s-proofs-site} (one site) and~\ref{sec:s-proofs-guard} (the guard), with Supplement~\ref{sec:s-fm} for the
full model in exact arithmetic, and those of the offline benchmarks in Supplements~\ref{sec:s-milp} to~\ref{sec:s-dp}.
The evaluation of Section~\ref{sec:evaluation} is checked against Supplement~\ref{sec:s-model} (model details,
simulator semantics, assumption register, calibration, LLM catalog) and Supplements~\ref{sec:s-milp}
to~\ref{sec:s-baselines} (benchmarks, reporting rules, validation, seeds and grids, baselines). The records for
reproduction are Supplements~\ref{sec:s-v}, \ref{sec:s-further-runs}, \ref{sec:s-prereg} and~\ref{sec:s-figures}, with
the confirmation in full (Supplement~\ref{sec:s-confirmation}) and the further runs (Supplements~\ref{sec:s-causal}
to~\ref{sec:s-caps}); Supplement~\ref{sec:s-refs} lists the references. A main-text
result is recalled with its main-text number before its proof; a result that appears only here is numbered S1, S2,
\dots{} on one counter, and the supplement's figures, tables and equations are numbered S1, S2, \dots{} each on its
own counter. The code, the summary results, the registrations and the data files of this supplement are public at
\url{https://github.com/yebof/sublet}. Long tables of per-week, per-cell and per-run values are not printed here:
each is a file of comma-separated values in the folder \url{paper_data/} of that repository, named in the text by its
file name, and \url{paper_data/CAPTIONS.md} describes each file's columns and symbols.

Table~\ref{tab:s-map-results} lists every result of the paper, those that the text states only in prose included,
with its status and the part that proves it. The proofs of Supplement~\ref{sec:s-fm} are standalone arguments in the model; their
audit, by three auditors each checking one group of them against the audited proofs of the same results in simulator
form, found no wrong step and no change of any claim. A result stated for the simulator is an implementation statement; its
exact form in the full model is named in its row.

\begingroup
\footnotesize
\setlength{\tabcolsep}{3pt}
\begin{longtable}{@{}>{\raggedright\arraybackslash}p{0.17\textwidth}%
>{\raggedright\arraybackslash}p{0.69\textwidth}%
>{\raggedright\arraybackslash}p{0.1\textwidth}@{}}
\caption{Every result of the paper: its status with its scope, and where it is proved. Proven: a full proof is
written; numerically verified: holds on every tested instance, with no proof; conjecture: no proof is written (it may
be numerically verified on the instances named in its row); numerically checked: a program also checks a proven
statement; tested: the simulator's test suite checks the implementation against the statement; audited: an
independent adversarial review of the proof upholds the result as stated here (see Supplement~\ref{sec:s-v-programs}).}
\label{tab:s-map-results}\\
\toprule
Result & Status & Proof \\
\midrule
\endfirsthead
\toprule
Result & Status & Proof \\
\midrule
\endhead
\midrule
\multicolumn{3}{r@{}}{\textit{continued on the next page}} \\
\endfoot
\bottomrule
\endlastfoot
\multicolumn{3}{@{}l}{\textit{Section~\ref{sec:revocation}: the revocation layer}} \\
Theorem~\ref{thm:reduction} & proven on the multi-site core; audited; (a) and (b) numerically checked, with the
tightness of (b); (c) follows from (a) and (b); (d) applies known leasing machinery, credited, and is numerically
checked (its rounding for oblivious demand and $N\ge2$ known in advance) & \ref{sec:s-b-reduction} \\
Lemmas~\ref{lem:s-lptr}, \ref{lem:s-align} & proven; audited; Lemma~\ref{lem:s-lptr} numerically checked &
\ref{sec:s-b-reduction} \\
Theorem~\ref{thm:lower} & (a) proven; numerically checked, pathwise for every deterministic algorithm; (b) proven for
randomized algorithms against an adaptive online adversary; (c) proven for $m\ge3$ under per-site coupling, one notice
per lease, no cheap probes and lenders that always sell; numerically checked; all parts audited & \ref{sec:s-b-lower} \\
Theorem~\ref{thm:public} & proven on the single-LLM family ((b) for $\tau\ge1$ or decisions before the slot's
announcements); numerically checked; audited; the general-core versions are Conjecture~\ref{conj:s-core-upper} &
\ref{sec:s-b-public} \\
Prose & RR-renew is asymptotically exactly $\rho m/(m+\rho-1)$-competitive on the family: numerically verified;
a conjecture in general & \ref{sec:s-b-public} \\
Prose & public reclaim information is never worse than private: proven (public observations determine private ones); its values on small games numerically
verified by exact solution & \ref{sec:s-b-public} \\
Conjecture~\ref{conj:s-core-upper} & conjecture (on the core only the bound of Theorem~\ref{thm:reduction}(d) is
proven); evidence in Fig.~\ref{fig:s-sf_e10b} & \ref{sec:s-b-public} \\
Proposition~\ref{prop:insurance} & proven; numerically checked; audited & \ref{sec:s-b-necessary} \\
Proposition~\ref{prop:s-notice-oblivious} & proven; numerically checked; audited; a remark on algorithms that ignore
notice, not a lower bound & \ref{sec:s-b-necessary} \\
Proposition~\ref{prop:sharing} & (a) proven (elementary); numerically checked; audited; (b) the elementary copy argument, written out for the multi-site core without site capacities, not
audited & \ref{sec:s-b-necessary} \\
Proposition~\ref{prop:s-embeddings} & proven (fallback dominated, $a=0$ allowed); the parking-permit embedding
numerically checked against an independent dynamic program; audited & \ref{sec:s-b-embeddings} \\
Propositions~\ref{prop:s-alg-admissible}--\ref{prop:s-alg-requests} & proven; audited; Propositions
\ref{prop:s-alg-admissible} and~\ref{prop:s-alg-tied} numerically checked, Proposition~\ref{prop:s-alg-tied} in a
real-number model with exp, ln and an exact root & \ref{sec:s-alg-poly} \\
Lemma~\ref{lem:s-add-lr}, Proposition~\ref{prop:s-add-upper} & proven on phase-predictable demand (oblivious, $N\ge2$
known, $\rho<\infty$), against every lender; numerically checked; audited & \ref{sec:s-add} \\
Proposition~\ref{prop:s-add-lower} & (a) proven from Theorems~\ref{thm:lower} and~\ref{thm:public}(b); (b) proven
by a set-cover reduction; each lower bound for the algorithm class of its source; (b)'s bound on the optimum numerically checked;
audited & \ref{sec:s-add} \\
Prose & whether $\rho$ must multiply $\alphaN$ on the multi-site core: open; a family that forces it is not
phase-predictable with phases of at least $\rho\max_kD_k$ slots & \ref{sec:s-add} \\
\midrule
\multicolumn{3}{@{}l}{\textit{Section~\ref{sec:singlesite}: one site}} \\
Lemma~\ref{lem:s-site-opt} & proven (exact when the window end is at least the load time); checked against a
brute-force optimum; audited & \ref{sec:s-site-lemmas} \\
Lemma~\ref{lem:s-site-dominance} & proven for $\tau=0$, one revocable lease per episode; audited &
\ref{sec:s-site-lemmas} \\
Lemma~\ref{lem:s-site-bahncard} & proven for every $\tau$, by the argument of the Bahncard bound, credited; audited &
\ref{sec:s-site-lemmas} \\
Proposition~\ref{prop:por} & proven for $\tau=0$ ((a) for insurance held to the end of the demand); numerically
verified on the parameter scan; the price-of-revocability values at the default prices certified by interval
arithmetic, their equality with the closed form numerically verified at $\alpha=0.3$ and a conjecture in general;
audited &
\ref{sec:s-site-por} \\
Theorem~\ref{thm:notice} & proven under (C$'$), with switch cost $\btilde$ and site-window semantics; numerically
verified by the exact game, simulated runs of $\ALGstar$ and interval bounds below the threshold; audited &
\ref{sec:s-site-notice} \\
Corollary~\ref{cor:rule} & proven under (C) with switch cost $\btilde$, part (c) only with its proviso; audited &
\ref{sec:s-site-rule} \\
Corollary~\ref{cor:s-site-rrl} & proven (the known-window branch assumes site-window semantics); numerically verified
on exact cases; audited & \ref{sec:s-site-rule} \\
Prose & the protected tier can raise the optimal ratio when loading is slow: lower bounds proven (instances of
Proposition~\ref{prop:por}(c)) and certified by interval arithmetic, their tightness numerically verified &
\ref{sec:s-site-numerical} \\
Prose & in the one-lease model, guaranteed period and notice are interchangeable except where the reaction is a
pre-warm: numerically verified on the scan; that the cold reaction's ratio depends on them only through their maximum
is a conjecture; no statement about the contracts of the multi-site core & \ref{sec:s-site-numerical} \\
Prose & the middle price band: numerically verified example & \ref{sec:s-site-numerical} \\
Prose & randomized algorithms: values numerically verified on a grid; that the randomized threshold exceeds the
deterministic one is a conjecture & \ref{sec:s-site-numerical} \\
Conjecture~\ref{conj:s-site-switch} & conjecture under (C$'$) with site-window semantics and $\beta_w\in(0,\btilde]$;
numerically verified at the tested points ($\alpha=1/3$ and the default prices) & \ref{sec:s-site-switch} \\
\midrule
\multicolumn{3}{@{}l}{\textit{Section~\ref{sec:sublet}: Sublet}} \\
Lemma~\ref{lem:safe} & proven; numerically checked; audited & \ref{sec:s-guard-core} \\
Proposition~\ref{prop:s-guard-comb} & proven (horizon-truncated proof); numerically checked; audited &
\ref{sec:s-guard-core} \\
Lemma~\ref{lem:s-guard-bon} & proven; numerically checked; audited & \ref{sec:s-guard-core} \\
Lemma~\ref{lem:onlinelb} & proven; numerically checked; audited; (c) in the full model in exact arithmetic &
\ref{sec:s-guard-lb}, \ref{sec:s-fm-sound} \\
Theorem~\ref{thm:envelope} & proven; numerically checked; audited; the bound is attained & \ref{sec:s-guard-envelope} \\
Corollary~\ref{cor:ratio} & (a) proven; numerically checked; audited. (b) proven on the multi-site core; audited; for
Algorithm~1 with projection on core instances, under a lender that sells and ends no lease inside its guaranteed
window, through Lemmas~\ref{lem:s-fm-coremode} and~\ref{lem:s-fm-proj} & \ref{sec:s-guard-envelope} \\
Proposition~\ref{prop:needed} & proven by example; numerically checked; audited & \ref{sec:s-guard-envelope} \\
Proposition~\ref{prop:s-naive-caps} & proven by example, in the simulator on exports of core instances, (a), (b) and
(d) also on the multi-site core; numerically checked in exact arithmetic and through the simulator &
\ref{sec:s-naive-caps} \\
Theorem~\ref{thm:additive} & proven in the full model in exact arithmetic under C1 and C2; audited &
\ref{sec:s-fm-bound} \\
Corollary~\ref{cor:learning} & proven as a case of Corollary~\ref{cor:s-alg-learning}; the combination
numerically checked and audited & \ref{sec:s-guard-learning} \\
Lemma~\ref{lem:s-alg-advice}, Proposition~\ref{prop:s-alg-lpplan}, Corollary~\ref{cor:s-alg-learning} & proven
(Proposition~\ref{prop:s-alg-lpplan} polynomial in the encoding length of the data); audited & \ref{sec:s-alg-advice} \\
Propositions~\ref{prop:s-tradeoff-bound}, \ref{prop:s-tradeoff-funded} & proven; audited; numerically checked &
\ref{sec:s-tradeoff} \\
Prose & critical-ratio renting: a heuristic with no ratio guarantee; tested & \ref{sec:s-guard-a9} \\
Prose & deciding an abort from one run: a procedure, with no status label & \ref{sec:s-v-float} \\
Prose & the simulator's conformance to the full model: implementation statements, supported by the per-run
certificate, the tests and the audit programs & \ref{sec:s-v} \\
\midrule
\multicolumn{3}{@{}l}{\textit{Supplement~\ref{sec:s-fm}: the full model in exact arithmetic}} \\
Lemma~\ref{lem:s-fm-t0g} & proven in exact arithmetic; audited & \ref{sec:s-fm-sound} \\
Lemma~\ref{lem:s-fm-lb} & proven in exact arithmetic; audited & \ref{sec:s-fm-sound} \\
Theorem~\ref{thm:s-fm-guard} & proven in exact arithmetic under C1 and C2; audited & \ref{sec:s-fm-bound} \\
Proposition~\ref{prop:s-fm-noabort} & proven in exact arithmetic; audited & \ref{sec:s-fm-noabort} \\
Lemma~\ref{lem:s-fm-coremode} & proven in exact arithmetic, for every inner policy; audited & \ref{sec:s-fm-proj} \\
Lemma~\ref{lem:s-fm-proj} & proven in exact arithmetic; audited & \ref{sec:s-fm-proj} \\
\midrule
\multicolumn{3}{@{}l}{\textit{Supplement~\ref{sec:s-guard-full}: the simulator form of
Theorem~\ref{thm:additive}'s chain}} \\
Lemma~\ref{lem:s-guard-t0g} & in the simulator: proven under C1--C3 through its exact form Lemma~\ref{lem:s-fm-t0g},
up to the routing LP's tolerance (Supplement~\ref{sec:s-v-tol}), and in a robust form without them; numerically
checked & \ref{sec:s-guard-full} \\
Theorem~\ref{thm:fullmodel} & in the simulator: (a), (b) and the additive bound proven through the exact forms
Theorems~\ref{thm:s-fm-guard} and~\ref{thm:additive}, under C1--C3 and up to the routing LP's, the test's and the
wind-down's tolerances (Supplement~\ref{sec:s-v-tol}) and rounding; numerically checked & \ref{sec:s-guard-full} \\
Conjecture~\ref{conj:s-guard-pd} & conjecture; the simulator form of the open case of
Supplement~\ref{sec:s-fm-bound}; checked per run by the certificate & \ref{sec:s-guard-full} \\
Lemma~\ref{lem:s-guard-coremode} & in the simulator: proven on core instances under a lender that sells and ends no
lease inside its guaranteed window through its exact form Lemma~\ref{lem:s-fm-coremode}, up to the wind-down's tie
tolerance and the tolerances of Theorem~\ref{thm:fullmodel} & \ref{sec:s-guard-proj} \\
Lemma~\ref{lem:projection} & in the simulator: (a)--(e) proven at both allowances through Lemma~\ref{lem:s-fm-proj};
(f), the bit-for-bit identity of the code, numerically checked under its floating-point hypothesis &
\ref{sec:s-guard-proj} \\
Proposition~\ref{prop:noabort} & in the simulator: (a)--(c) and its consequence proven for its instance class through
Proposition~\ref{prop:s-fm-noabort}, (d) under its three hypotheses (Supplement~\ref{sec:s-v-float}); numerically
checked & \ref{sec:s-guard-noabort} \\
\midrule
\multicolumn{3}{@{}l}{\textit{Supplement~\ref{sec:s-setup}: benchmarks}} \\
Propositions~\ref{prop:s-lpbound}--\ref{prop:s-coremode}, Corollary~\ref{cor:s-coreeager} & proven; tested &
\ref{sec:s-milp} \\
Prose & the core-mode MILP equals the full model on imported core instances: conjecture; tested & \ref{sec:s-milp} \\
Proposition~\ref{prop:s-eagerbench} & proven when every death under $\omega_{\mathrm{all}}$ falls on a decision slot,
with the same refused starts on both sides; tested & \ref{sec:s-eager} \\
Proposition~\ref{prop:s-merged} & proven; tested & \ref{sec:s-eager} \\
Lemmas~\ref{lem:s-olddeath}, \ref{lem:s-deathstep}, Proposition~\ref{prop:s-dpoutside} & proven & \ref{sec:s-dp} \\
Prose & the dynamic program equals the MILP on its domain: conjecture; tested & \ref{sec:s-dp} \\
Prose & renewal costs at most twice the accounted cost: numerically verified for the reference release rule without
rotation only & \ref{sec:s-validation} \\
\end{longtable}
\endgroup

The supplementary figures and tables label the experiments by short IDs, which Table~\ref{tab:s-map-experiments} maps
to what they measure and where the paper reports them; Table~\ref{tab:s-grids} gives the instance, grid and seeds of
each, and Supplement~\ref{sec:s-baselines} every policy that they run.

\begingroup
\footnotesize
\setlength{\tabcolsep}{3pt}
\begin{longtable}{@{}>{\raggedright\arraybackslash}p{0.06\textwidth}%
>{\raggedright\arraybackslash}p{0.56\textwidth}%
>{\raggedright\arraybackslash}p{0.2\textwidth}%
>{\raggedright\arraybackslash}p{0.12\textwidth}@{}}
\caption{Experiment IDs: what each measures and where the paper reports it.}
\label{tab:s-map-experiments}\\
\toprule
ID & What it measures & Main text & Supplement \\
\midrule
\endfirsthead
\toprule
ID & What it measures & Main text & Supplement \\
\midrule
\endhead
\bottomrule
\endlastfoot
E1 & the revocation loss: $\OPTeager/\OPTsw$ and ALG/LB on core and one-day trace instances; E1(a), the calibration of
$\rho$ & Section~\ref{sec:eval-loss}; Fig.~\ref{fig:notice}(b) & \ref{sec:s-fig-loss} \\
E2 & one site: the single-site rules on reclaim episodes of the lender traces & Section~\ref{sec:eval-site} &
\ref{sec:s-fig-site} \\
E3 & sharing: $b$ borrowers that send overflow of one LLM in one region, shared and siloed &
Section~\ref{sec:eval-e2e} & \ref{sec:s-confirmation} \\
E5 & redundancy under correlated reclaims, with a short-notice and a long-notice menu & Section~\ref{sec:eval-other} &
\ref{sec:s-confirmation}, \ref{sec:s-redundancy} \\
E6 & (a) when insuring pays & Section~\ref{sec:eval-site} &
\ref{sec:s-fig-site} \\
E7 & end-to-end savings on the one-week instance: the confirmation, and the further runs with causal demand,
held-out calibration, stronger baselines, stress lenders and spend caps & Sections~\ref{sec:eval-e2e}, \ref{sec:eval-guard},
\ref{sec:eval-oos} &
\ref{sec:s-confirmation}, \ref{sec:s-further-runs}, \ref{sec:s-causal}, \ref{sec:s-oos},
\ref{sec:s-x4}, \ref{sec:s-x5}, \ref{sec:s-caps} \\
E8 & the fidelity of the fluid routing model: a request-level replay with an assumed service model, without and
with a queue & Section~\ref{sec:eval-other} & \ref{sec:s-replay}, \ref{sec:s-replay-queue} \\
E9 & scaling: the simulator's wall time and the guard's overhead per slot & Section~\ref{sec:eval-other} &
\ref{sec:s-further-runs}, \ref{sec:s-scale} \\
E10 & (a) the lower bounds and the information classes on the single-LLM family; (b) private against public reclaim
information on general core instances & Section~\ref{sec:eval-loss} & \ref{sec:s-fig-loss} \\
E11 & the guard alone: Algorithm~1 without projection around three inner policies, on one-day instances and the exact
core families & Section~\ref{sec:eval-guard} & \ref{sec:s-fig-guard}, \ref{sec:s-confirmation} \\
S1 & sensitivity of Sublet's saving to the assumptions of the register (Table~\ref{tab:s-register}) &
Section~\ref{sec:eval-other} & \ref{sec:s-further-runs}, \ref{sec:s-sens} \\
\end{longtable}
\endgroup

\providecommand{\spare}{\mathrm{sp}}
\section{Model Details and Simulator Semantics}
\label{sec:s-model}

This part completes the full model of Section~\ref{sec:model} with the conventions that the main text states only in
words: the slot rules of our simulator, the lender with its site windows and the reclaim information it gives,
contracts and billing, and loading and stranding with the switch-cost convention. It then lists the assumption register,
the calibration of the revocation exposure and of the notice thresholds at our default prices, and the LLM catalog,
and closes with the deployment assumptions.

\subsection{Time and Slot Rules}
\label{sec:s-time}

Time is counted in integer minutes from the start of the horizon. Two grids share it. A slow slot $t$ covers the
minutes $[t\Delta_s,(t+1)\Delta_s)$; contracts, announcements, purchases, releases and reactions live on it, with
$\Delta_s=\val{model.slot.min}$~min by default, the resolution of the lender traces. A routing interval $f$ covers
$[f\Delta_f,(f+1)\Delta_f)$, with $\Delta_f=\val{model.route.min}$~min by default, the resolution of the demand
traces; $\Delta_s/\Delta_f$ is an integer. A revocable contract has a guaranteed period of $\tau_k\ge1$ slow slots
and a notice of $H_k$ minutes, so its guaranteed window is $D_k=\tau_k\Delta_s+H_k$ minutes. The simulator, the
single-site dynamic program and the cohort MILP of Supplement~\ref{sec:s-setup} share the following rules.
\begin{enumerate}
\item\label{s:rule-boundary} \emph{Effect at slot boundaries.} Purchases, releases, loads, unloads and admission changes issued at slow slot
$t$ take effect at minute $t\Delta_s$. A drain may be scheduled for any later minute and takes effect from the first
routing interval that starts at or after it.
\item \emph{Announcement and death.} A lease of contract $k$ bought at slow slot $s$ on site $\ell$ starts at minute
$s\Delta_s$ and is announced at the slow slot $r=\min\{r'\in R_\ell:\ r'\ge s+\tau_k\}$, or never if no such slot
exists. It dies at minute $r\Delta_s+H_k$ and ends at the earliest of its death, its release and the horizon. Hence
it dies at least $D_k$ minutes after its start, and the notice is kept in minutes, so that public-cloud notices
shorter than one slot stay exact for drains and pre-warms.
\item \emph{Whole routing intervals.} A lease is alive in routing interval $f$ only if the whole interval lies between its start
and its end. A replica whose load starts at minute $m_0$ is warm from the first routing interval that starts at or after
$m_0+\lambda_{j\ell}$, and only while its lease is alive.
\item\label{s:rule-bill} \emph{Billing.} The minimum billed term $\taupay_k$ is kept in exact minutes and charged at purchase, in full even
where it extends past the horizon; every alive routing interval that starts at or after minute $s\Delta_s+\taupay_k$ costs
one routing interval of rent (Section~\ref{sec:s-billing}).
\item\label{s:rule-order} \emph{Order within a slow slot.} The announcements of slot $t$ are made and delivered; the demand of all routing
intervals of slot $t$ is revealed, which gives up to $\Delta_s-\Delta_f$ minutes of lookahead within the slot; the
platform acts; then the routing intervals of $t$ run. Since $\tau_k\ge1$, no lease is announced in its purchase slot.
\item \emph{Benchmark grid.} The offline benchmarks use a grid of slot length $\Delta_b\in\{\Delta_s,\Delta_f\}$ with
rules~\ref{s:rule-boundary}--\ref{s:rule-bill} applied with $\Delta_b$ in place of $\Delta_f$ and decisions only at the grid slots that start a slow slot.
With $\Delta_b=\Delta_f$ the benchmark model is the simulator's model.
\item \emph{Export to the cores.} The multi-site core's slot is the slow slot, and the notice is rounded down to whole
slots, $\lfloor H_k/\Delta_s\rfloor$, as in the primal-dual algorithm's window accounting. The export is exact only if
every $H_k$ is a multiple of $\Delta_s$.
\end{enumerate}

The single-site core of Section~\ref{sec:singlesite} works in continuous time, and its main results
(Theorem~\ref{thm:notice}, Corollary~\ref{cor:rule}, Proposition~\ref{prop:por}) hold for $\tau=0$.
Revocable contracts of the full model have $\tau_k\ge1$ slot, so applying those results to them is an approximation
outside their proofs. Theorem~\ref{thm:public}(b) needs $\tau\ge1$, which the simulator's $\tau_k\ge1$ provides
(rule~\ref{s:rule-order}).

\subsection{Sites, Lenders and Site Windows}
\label{sec:s-lender}

\emph{Per-site announcements.} A site is a pool of GPUs that its lender reclaims as a unit. In the multi-site core and
in the simulator an announcement at site $\ell$ in slot $r$ hits every lease at $\ell$ that is past its guaranteed
period and not yet announced (per-site coupling), and each such lease dies $H_k$ after $r$; a lease bought later is
announced at the next element of $R_\ell$ after its own guaranteed period, so it always gets its full window $D_k$
(notice after commitment). The single-site core instead uses \emph{site windows}: the site's revocable supply ends at a
window end $e\ge H$, announced at $e-H$, and this end binds every lease on the site. A lease bought before any announcement then
lives at least $\max(\tau,H)$, and one bought at $s$ during a running notice ends at $\max(e,s+\tau)$, at $e$ when
$\tau=0$, so it may knowingly live less than $H$. For $\tau=0$ the two semantics coincide on leases bought before the
announcement; the known-window adversary of Theorem~\ref{thm:notice} uses the second kind of lease, which notice after
commitment does not offer.

\emph{Per-lease announcements.} Per-lease announcements~\cite{supp-akash2026aep82} keep $\OPTeager$, since the eager lender announces every lease as
early as its contract allows under either semantics, but leave $\OPTsw$ undefined, since the optimum holds leases
other than the platform's. The following results use the lender at most through the fact that every lease lives through its
guaranteed window, and they hold verbatim under per-lease announcements: Lemma~\ref{lem:safe}; Lemma~\ref{lem:onlinelb}(a),
(b) with $\OPTeager$, and the bound $\ALG(t)\ge\LBprime(t)$ of its part (c); Theorem~\ref{thm:envelope}
and Corollary~\ref{cor:ratio} for the one-way guard; Proposition~\ref{prop:needed}; and the fractional bound and the first inequality of
Theorem~\ref{thm:reduction}(d), since A2 observes nothing about the lender and uses a lease only inside its
guaranteed window. The following are stated for per-site coupling, which defines $\OPTsw$ and $\OPTmin$ and which the
lower bounds use to couple the algorithm and the optimum:
Theorem~\ref{thm:reduction}(a)--(c) and the second inequality of its part (d); Theorems~\ref{thm:lower}
and~\ref{thm:public}; Theorem~\ref{thm:additive} and the forms of Theorem~\ref{thm:envelope} and Corollary~\ref{cor:ratio} for
Algorithm~1, through Lemmas~\ref{lem:s-fm-coremode} and~\ref{lem:s-fm-proj}, whose model
(Definition~\ref{def:s-fm-model}) announces per site; and
every comparison with $\OPTsw$ or $\OPTmin$. Theorem~\ref{thm:notice} and Corollary~\ref{cor:rule} are stated for site
windows.

\emph{Layers.} Here $\ell$ indexes a lender, whose offered layers are its sites. Trace lender $\ell$ has a
first-party spare capacity $\spare_\ell(t)$ in GPUs, a $5$-min series from the MaaS or the spot GPU traces
(Section~\ref{sec:lending}) that the platform does not observe. With longest offered window $D_{\max}$ it holds back
\begin{equation}\label{eq:s-buffer}
b_\ell(D)\,\overline{\spare}_\ell=\mathrm{quantile}_{1-\varepsilon}\Bigl[\spare_\ell(t)-\min_{t\le t'\le t+D}\spare_\ell(t')\Bigr],
\end{equation}
with $\overline{\spare}_\ell$ the mean of the series and $\varepsilon=0.01$ (the P99 buffer of
Section~\ref{sec:lending}), then replaced by its running maximum over the windows $D'\le D$ in $5$-min steps. It lends
at most $\spare^{\mathrm{lend}}_\ell(t)=(\spare_\ell(t)-b_\ell(D_{\max})\overline{\spare}_\ell)^+$, cut into layers
of $g^{\mathrm{lay}}$ GPUs (default \val{sa.cfg.laygpus}, one server). It offers the platform at most $V_\ell$ layers
(default \val{sa.cfg.nlayers}), whose top sits at the P\val{sa.cfg.leaseq} quantile of $\spare^{\mathrm{lend}}_\ell$
over the whole series, rounded down to whole layers; the layers below this block are lent to other borrowers. Each
offered layer is a site of $g^{\mathrm{lay}}$ GPUs, and its announcement set $R_{\ell v}$ is the set of slots in which
$\spare^{\mathrm{lend}}_\ell(t)$ lies below its top. The layers are nested, so the highest are reclaimed first, and
the schedule depends only on the trace, so the trace lender is oblivious. A lender keeps only the contracts with
$b_\ell(D_k)<1$ and drops its longest windows until the offered block holds at least one layer. Every run whose online
costs we report keeps one site per layer, since merging layers with identical announcement sets would reveal the
horizon's announcement structure; benchmarks may merge (Supplement~\ref{sec:s-setup}).

\emph{Purchases.} By default the lender always sells, as the analysis assumes: a lease bought on an unavailable layer is
announced at the first announcement slot at or after $s+\tau_k$ and lives at least $D_k$, served from the buffer. A
purchase that exceeds the site's free GPUs is refused. A stress variant refuses purchases on unavailable layers; it
runs only with the trace and correlated schedules, where $t\in R_{\ell v}$ means that layer $v$ is unavailable.

\emph{Buffer violations.} A layer below the offered block that becomes unavailable is gone at the latest $D_{\max}$
later, so in slow slot $t$ the lender owes those borrowers $g^{\mathrm{lay}}\min\bigl(v_0,\lfloor\max_{t-h_\ell\le t'\le
t}\spare^{\mathrm{lend}}_\ell(t')/g^{\mathrm{lay}}\rfloor\bigr)$ GPUs, with $v_0$ layers below the block and
$h_\ell=\lceil D_{\max}/\Delta_s\rceil$, plus the GPUs of the platform's live leases. A slot in which this exceeds
$\spare_\ell(t)$ is a buffer violation, logged with its deficit. By default the lender absorbs violations. In the
stress variant it ends platform leases without notice, highest layer first and, within a site, the latest start first,
until the requirement is met; these ends depend on the platform's own leases, so such a run reports no ratio to a
benchmark.

\emph{Schedule modes.} Table~\ref{tab:s-modes} lists the announcement sets that the simulated lender can use. The
non-trace modes put the lenders of the analysis into the simulator; protected sites have an empty set in every mode.
The realized schedule, adaptive additions included, is the $\omega$ of $\OPTsw$.

\begin{table}[t]
\centering
\caption{Schedule modes of the simulated lender; parameters in slow slots.}
\label{tab:s-modes}
\footnotesize
\begin{tabular}{@{}>{\raggedright\arraybackslash}p{0.11\textwidth}>{\raggedright\arraybackslash}p{0.6\textwidth}>{\raggedright\arraybackslash}p{0.22\textwidth}@{}}
\toprule
Mode & Announcement sets & Role \\
\midrule
trace & $R_{\ell v}$ from the lendable capacity, as above & default lender \\
eager & $R_\ell$ is every slot: every lease is announced at $s+\tau_k$ and lives exactly $D_k$
& $\omega_{\mathrm{all}}$ of $\OPTeager$ \\
adaptive & starts empty; at the start of slot $t$, before announcements apply, $t$ joins $R_\ell$ at every
site where a live lease of the platform has reached its own age $\tau_k$ & lender of
Theorem~\ref{thm:lower}(a) \\
safe site & phases of $v$ windows of length $D$; in each phase one site, drawn uniformly among the sites
other than the previous phase's, is never announced, and every other site is announced throughout & lender of
Theorem~\ref{thm:lower}(c) \\
i.i.d.\ step & for every site and every step $iD$, $i\ge1$, the slot $iD$ joins $R_\ell$ with probability $p$
& lender of Theorem~\ref{thm:public}(b) \\
correlated & trace sets plus group shocks: each onset of a run of announcements at a lender is copied, with
its length and a delay of up to one slow slot, to each other lender of its group with probability $p_{\mathrm{sh}}$,
on that lender's layers at or above the source layer & correlated stress lender \\
\bottomrule
\end{tabular}
\end{table}

\emph{Reclaim information.} The lower bound for private reclaim information (Theorem~\ref{thm:lower}(c)) rests on the
model assumptions listed in Section~\ref{sec:revocation}; the simulator departs from them as follows. \emph{No cheap
probes:} every purchase loads at least one replica, but a lease whose replicas have all been unloaded keeps its GPUs,
its billing and its notices, which is a GPU-only probe at a cost of about $aD$ per window. The simulator does not
forbid it and counts the slow slots in which a run holds one, so such runs are flagged. \emph{Lenders always sell:}
the default; under the refusal variant a refused purchase is information. \emph{Footprint:} a held, unannounced lease
past its guaranteed period reports its site's next announcement whatever LLM it carries, so a platform with such
leases at most sites approximates public information there. \emph{One notice per lease:} as in
Section~\ref{sec:model}. \emph{Correlated schedule:} the safe-site lender has exactly one idle site per phase, which
is legitimate for a worst-case oblivious lender; its sites are not independent.

\subsection{Contracts, Prices and Billing}
\label{sec:s-billing}

The contract classes of Section~\ref{sec:lending} map to $(\tau_k,H_k)$ as follows: spot-like contracts have
$\tau_k=1$ slot and a notice below one slot, which rounds to $0$ in window accounting; AEP-82-like contracts, which
have no guaranteed period, have $\tau_k=1$ slot and a negotiated notice, and are simulated under per-site coupling;
GFS-like contracts have a guaranteed period of hours and $H_k=0$; a general contract has any $(\tau,H)$. A protected
contract is never announced. In the simulator it has no guaranteed period and a minimum billed term of one slow slot,
then rent while held, as the protected lease of the single-site core; it sits at protected sites, one per region with
unlimited capacity, whose announcement set is empty. In the cores it is the contract with $\tau_k\ge T$, and the
export maps it to $(\tau,H)=(T,0)$, which is exact only if its billed term is the whole horizon.

\emph{Billing.} The platform pays $u_La_{\ell k}$ per slot from $s_L$ to $\max(\eL,s_L+\taupay_k)$, notice included.
The simulator has three modes: the prepaid window $\taupay_k=D_k$ (the default, as in the multi-site core), per-slot
rent with free release ($\taupay_k=0$, as under Akash's reclamation proposal) and a commitment $\taupay_k=\tau_k$;
protected contracts keep their own billed term. Relative to a $\tau_k$ commitment plus per-slot rent, prepaying $D_k$
changes the optimum's rent by at most a factor $D_k/\tau_k$, which is vacuous for hour-long notice when
$\tau_k=1$ slot encodes a missing guaranteed period.

\emph{Prices.} Prices are per GPU-hour of an H100 GPU with $80$~GB: fallback $q^{\mathrm{GPU}}=\val{sa.q.gpu}$, base
revocable price $a^0=\val{sa.a0}$ and protected price $\val{sa.ap}$~USD, hence $\alpha=\val{sa.alpha}$ and
$\alpha_p=\val{sa.alphap}$. Fallback is the hyperscaler segment and $a^0$ the neo-cloud segment of the Silicon Data
H100 Rental Price Index~\cite{supp-silicondata2026h100} as of 14 October 2026, and the protected price is the effective
hourly rate per accelerator of AWS Capacity Blocks for ML~\cite{supp-aws2026capacityblocks}, applied to a protected
contract billed per slot. With fallback on hyperscaler GPUs of equal throughput, $q_j=g_jq^{\mathrm{GPU}}$ and
$\alpha=a_{\ell k}/q^{\mathrm{GPU}}$. A revocable contract $k$ at lender $\ell$ costs the individual-rationality price
\begin{equation}\label{eq:s-ir}
a_{\ell k}=\frac{a^0}{1-b_\ell(D_k)},\qquad\text{offered only if }b_\ell(D_k)<1,
\end{equation}
which leaves the lender as well off as lending without notice and without a guaranteed period; the window is $D_k$, not
$H_k$, because the lender must keep a lease for its whole window. Over the MaaS clusters the median multiplier
$1/(1-b_\ell(D))$ at $D=5$~min is \val{sa.ir.mult.5}. This rule shapes only the menus of the evaluation; the
analysis takes menus as given.

\subsection{Loading, Reactions and Stranding}
\label{sec:s-stranding}

\emph{Load time and loading cost.} A replica of LLM $j$ at site $\ell$ loads in
$\lambda_{j\ell}=w_j/\mathrm{bw}_{j\ell}+t^{\mathrm{init}}$, with $w_j$ the weights, $\mathrm{bw}_{j\ell}$ the
effective bandwidth from the nearest copy of the weights and $t^{\mathrm{init}}$ the engine start. During the load the
lease pays rent and the demand that waits is on fallback; the cores fold both into the core loading cost
$\btilde_{j\ell k}$ of Section~\ref{sec:model}, while the simulator charges them as they occur and keeps
$\beta_{j\ell}$ for one-off fees (default $0$).

\emph{Reactions.} At an announcement at slot $r$ every replica on the lease dies at $\eL=r+H_k$. For each replica the
platform drains it (feasible if $H_k\ge T^{\mathrm{dr}}_j$, the drain time), pre-warms a replacement at a site
$\ell'$ (load started by $\eL-\lambda_{j\ell'}$, so $H_k\ge\lambda_{j\ell'}$ if started after the notice; cost
$\beta_{j\ell'}$ plus rent, without a fallback gap), migrates the in-flight KV state to another warm replica,
recomputes the in-flight requests there, or falls back (fallback until a replacement is warm, plus the stranding cost).
Minute-scale notice absorbs the drain.

\emph{Moved and stranded demand.} Whenever live demand of LLM $j$ leaves a replica, because the replica dies or
because the platform moves it, the platform pays a stranding cost. The simulator serves fluid demand and charges it per routing interval $f$.
Let $z_{c\ell}(f)$ be the fraction of client $c$'s demand served at $\ell$ in interval $f$, $\bar
z_c(f)=\sum_\ell z_{c\ell}(f)$, and $\hat d_c(f)=\min(d_c(f-1),d_c(f))$, with $d_c(-1)=0$, the load that persists
from $f-1$ to $f$. The persisting load is taken to have been served in the fractions of $f-1$, and the load served at
$f$ is credited to persisting load first, since in-flight and session state stay on their replica. The persisting
load that left a site, whatever its destination, and the part of it that went to fallback, the stranded load, are
\begin{equation}\label{eq:s-moved}
\dmv_c(f)=\sum_\ell\bigl(\hat d_c(f)z_{c\ell}(f-1)-d_c(f)z_{c\ell}(f)\bigr)^+,\qquad
\dst_c(f)=\bigl(\hat d_c(f)\bar z_c(f-1)-d_c(f)\bar z_c(f)\bigr)^+\le\dmv_c(f).
\end{equation}
In interval $f$ client $c$, with $j=j_c$, pays
\begin{equation}\label{eq:s-strand-charge}
\mu^{\mathrm{kv}}_j\dmv_c(f)+\mu^{\mathrm{fl}}_j\Bigl(1-\frac{h_j(f)}{T^{\mathrm{dr}}_j}\Bigr)^{+}\dmv_c(f)
+\Bigl(\mu^{\mathrm{fb}}_j+\pi_j\bigl(W^{\mathrm{fb}}-h_j(f)\bigr)^{+}\Bigr)\dst_c(f),
\end{equation}
where the $\mu^{\mathrm{fl}}$ term is $0$ if $T^{\mathrm{dr}}_j=0$; new and ended load is never charged. Here
$\mu^{\mathrm{kv}}_j$ is the prefix and session KV state that is lost; $\mu^{\mathrm{fl}}_j$ the in-flight work lost
when the lead time is too short to drain; $\mu^{\mathrm{fb}}_j$ a constant charge per unit of demand stranded onto
fallback, the $\mu$ of the single-site core; and $\pi_j(W^{\mathrm{fb}}-h)^+$ the penalty for missed latency budgets
while the fallback warms up for $W^{\mathrm{fb}}$ minutes (a constant), with $\pi_j$ per unit of load and minute at
least the fallback price per minute, $q_j/60$ with $q_j$ per hour (Section~\ref{sec:s-billing}). The lead time
$h_j(f)$, the time between the decision to move and the move, is the least lead over the replicas of $j$ whose
admitting capacity drops from $f-1$ to $f$, and $\infty$ if there is none. The lead of a drop on an announced lease is
$H_k$, that of a drop on an unannounced lease the action's own lead, and that of a violation reclaim $0$. An optimum
that knows the reclaim times plans every move in advance ($h=\infty$) and pays only $\mu^{\mathrm{kv}}_j$, plus
$\mu^{\mathrm{fb}}_j$ for a move to fallback. For one client with on/off demand served wholly or not at all,
$\dst_c(f)=\hat d_c(f)$ exactly when service stops while demand persists, which is the stranding of the single-site
core. Summed over clients and intervals, \eqref{eq:s-strand-charge} is the last term of the cost~\eqref{eq:cost}.

\emph{Default stranding cost.} By default, in every experiment, the whole stranding cost is the constant charge:
$\mu^{\mathrm{kv}}_j=\mu^{\mathrm{fl}}_j=\pi_j=0$ and $\mu^{\mathrm{fb}}_j=(\mu/\btilde)\,\btilde^{\mathrm{ref}}_j$,
with $\btilde^{\mathrm{ref}}_j$ the loading cost of $j$ at price $a^0$ and the median load time of $j$ over the
revocable lenders, so that the platform and the optimum pay the same $\mu$ per unit stranded, as in the single-site
core. The headline is $\mu/\btilde=\val{sa.cfg.mu}$, an assumption: in our a5 cost model, whose outputs are public
with the code (Supplement~\ref{sec:s-v-programs}), the in-flight part alone without a latency penalty (the cheaper of migration at $10$~Gb/s and
recomputation) takes \val{sa.a5.8b.munn} to \val{sa.a5.70b.munn} of the start time at
\val{sa.a5.bw.lo}~GB/s, which is \val{sa.munn.bt.lo} to \val{sa.munn.bt.hi} of $\btilde$ when the lost service is
valued at $q_j$ per unit time ($\btilde=\lambda q_j(\alpha+\varphi)$ with $\beta_{j\ell}=0$, $\varphi=1$).

\emph{Switch-cost convention.} The single-site core charges a switch into protection the same $\btilde$ as a fresh
load. That is exact when the loading cost is dominated by one-off fees. In the full model with $\beta_{j\ell}=0$, the
default, $\btilde$ consists of rent and fallback during the load, while a pre-warm, during which the old replica keeps
serving, pays only rent during the load: \val{sa.prewarm} of $\btilde$ for a protected replacement at the default
prices, and less for a revocable one. Theorem~\ref{thm:notice} and Corollary~\ref{cor:rule} are proven with switch
cost $\btilde$; Conjecture~\ref{conj:s-site-switch} states what holds at the cheaper switch, and
Supplement~\ref{sec:s-site-switch} gives its numerical checks. A fresh protected load from fallback costs $\lambda(\alpha_p+\varphi)q_j$ in the full
model, more than $\btilde$; the single-site core does not model this difference.

\subsection{Assumption Register}
\label{sec:s-register}

Table~\ref{tab:s-register} lists every modeling parameter of the evaluation with its default, its sweep and where
it is varied. ``Sensitivity'' refers to the sensitivity study S1 (Supplement~\ref{sec:s-further-runs}), which
varies one row at a time on the end-to-end weeks for Sublet, critical-ratio renting and two primary baselines; ``not
run'' marks rows that no experiment varies.

\emph{Market tightness.} One global demand scale multiplies the overflow of every borrower. It is set so that the peak
over the horizon of the platform's total overflow in GPUs, $\max_t\sum_cg_{j_c}d_c(t)$ with $d_c$ in replica loads (Section~\ref{sec:s-catalog}), equals the market tightness
times the GPUs of all offered layer sites, protected sites excluded. The tightness is therefore the ratio of the
platform's peak overflow to the revocable capacity on offer, \val{sa.cfg.tight} by default; at $1$ the peak would
need every offered layer. The held-out calibration runs take the peak over their fit period
(Supplement~\ref{sec:s-further-runs}).

\begin{footnotesize}
\begin{longtable}{@{}>{\raggedright\arraybackslash}p{0.16\textwidth}>{\raggedright\arraybackslash}p{0.36\textwidth}>{\raggedright\arraybackslash}p{0.21\textwidth}>{\raggedright\arraybackslash}p{0.17\textwidth}@{}}
\caption{Assumption register: defaults, sweeps and use (experiments by their IDs in
Table~\ref{tab:s-map-experiments}). $^\dagger$: measured; with a citation: the cited source; every other default is an
assumption, except the slow-loop slot, a design choice.}\label{tab:s-register}\\
\toprule
Parameter & Default & Sweep & Varied in \\
\midrule
\endfirsthead
\multicolumn{4}{@{}l}{Table~\ref{tab:s-register}, continued.}\\
\toprule
Parameter & Default & Sweep & Varied in \\
\midrule
\endhead
\bottomrule
\endfoot
$\alpha=a^0/q^{\mathrm{GPU}}$ & \val{sa.alpha}~\cite{supp-silicondata2026h100} & $0.2$ to $0.6$ & sensitivity \\
$\alpha_p$ & \val{sa.alphap}~\cite{supp-aws2026capacityblocks,supp-silicondata2026h100} & $0.6$, $1.0$ & sensitivity; E6(a) through $\alpha_p/\alpha$ \\
$\mu/\btilde$ & \val{sa.cfg.mu} (in-flight part about $0.1$--$0.2$) & $0.2$, $0.5$, $2$ & full grids in E2, E6(a); default point in E1(b), E3, E5--E8 \\
split of $\mu$ & all of $\mu$ is $\mu^{\mathrm{fb}}_j$ (share \val{sa.cfg.kv} on $\mu^{\mathrm{kv}}$) & KV share $0.5$, $1$ & sensitivity \\
load-time scenario & half of the lenders at \val{sa.a5.bw.hi}~GB/s, the rest at \val{sa.a5.bw.lo}~GB/s, plus \val{sa.a5.init}~s; warm peer: shards in parallel at \val{sa.peer.gbps}~Gb/s per GPU; SSD rates scaled linearly in size; rates from the literature & the eight scenarios of Section~\ref{sec:s-calib}, one for all sites & sensitivity, warm-peer and SSD scenarios not run; E1(a) (Fig.~\ref{fig:notice}(b)) \\
$\varphi$ & \val{sa.cfg.phi} & $0.5$ & sensitivity \\
$\kappa_j$, $w_{\mathrm{in}}$ & from the a5 tier of the same letter (Table~\ref{tab:s-catalog}) & $\kappa_j\times0.5$, $\times2$ & sensitivity (tiers M and L) \\
LLM catalog & MaaS tiers S, M, L (sizes and $g_j$ measured$^\dagger$, their use on H100 GPUs assumed); precision \val{sa.cat.S.prec} (S, M), \val{sa.cat.L.prec} (L) & a5 tiers; M on $2$ GPUs; L at \val{sa.cat.L16.prec} on \val{sa.cat.L16.g}; L as \val{sa.cat.Lg4.params}B on \val{sa.cat.Lg4.g} & sensitivity \\
request-to-tier map & Azure and BurstGPT ChatGPT to M, GPT-4 to L; WildChat by LLM family, gpt-4o-mini to M & gpt-4o-mini to L & sensitivity (gpt-4o-mini only) \\
tier-S share of demand & \val{sa.cfg.sS} & $0$, $0.5$ & sensitivity \\
tier mix & equal weighted-token rate per unit of conversation share (no traced source) & per-tier factor & not run \\
minute-level fluctuation series & one series per region (Azure conversation and code, BurstGPT) & one series for all regions & sensitivity \\
WildChat window & non-toxic subset of the release \url{https://huggingface.co/datasets/allenai/WildChat-4.8M}, before October 2024, user-hours, separable profile$^\dagger$ & whole trace, conversations & sensitivity \\
own capacity (quantile of the smoothed demand) & P\val{sa.cfg.c0q} & P50, P90 & sensitivity \\
smoothing window & \val{sa.cfg.smooth}~min, trailing mean & $5$, $60$~min & sensitivity \\
lease-size quantile & P\val{sa.cfg.leaseq} & P10, P50 & sensitivity \\
layer width $g^{\mathrm{lay}}$ & \val{sa.cfg.laygpus} GPUs & $16$ & sensitivity \\
offered layers $V_\ell$ & \val{sa.cfg.nlayers} & $4$, $16$ & sensitivity \\
protected billed term & one slow slot & $1$~h, $1$~day, horizon & sensitivity \\
buffer quantile $1-\varepsilon$ & $0.99$ of the measured buffers$^\dagger$ & $0.999$ & sensitivity; E7 (secondary part) \\
market tightness & \val{sa.cfg.tight} & $0.25$, $1$, $2$ & sensitivity \\
client unit & $1/\val{sa.cfg.u}$ replica & -- & not run \\
routing cost to a neighboring region, over $q$ & \val{sa.cfg.delta1} (no verified latency source) & $0$, $0.2$ & sensitivity \\
adjacency and SLO class & five neighboring-region links; every client relaxed & all strict; per tier & sensitivity; E7 (routing graphs) \\
transfer fee $\beta_{j\ell}$ & $0$ & the fee that sets $\rho$ & sensitivity ($\rho\in\{4,8,16\}$); E1(b) ($\rho$ from $1.5$ to $16$) \\
clock alignment & random offset & local midnight & not run \\
slow-loop slot & \val{model.slot.min}~min & $1$~min & sensitivity \\
\end{longtable}
\end{footnotesize}

\subsection{Calibration at the Default Prices}
\label{sec:s-calib}

With $\varphi=1$, $\beta_{j\ell}=0$ and price $a^0$ (a contract premium only lowers $\rho$), $1+\varphi/\alpha=
\val{model.hstarbeta.over.lambda}$, so
\begin{equation}\label{eq:s-rho-default}
\rho_{\ell jk}=1+\val{model.hstarbeta.over.lambda}\,\frac{\lambda_{j\ell}}{D_k},\qquad
\Hstarbeta=\val{model.hstarbeta.over.lambda}\,\lambda_{j\ell}-\tau_k,\qquad
\Hstarmu=\frac{\mu}{2(q_j-g_ja^0)}=\frac{1+\alpha}{2(1-\alpha)}\,\frac{\mu}{\btilde}\,\lambda_{j\ell},
\end{equation}
where the last form holds with switch cost $\btilde$ under the conditions of Corollary~\ref{cor:rule}, with
$(1+\alpha)/(2(1-\alpha))\approx\val{sa.hmu.over.lam.1}$. The tables use the default switch, the pre-warm cost
\val{sa.prewarm}$\,\btilde$ (Section~\ref{sec:s-stranding}): there $\Hstarmu$ follows the single-site formula with a
cheaper switch (Conjecture~\ref{conj:s-site-switch}), and the exact single-site game reproduces its values at the
default prices (Supplement~\ref{sec:s-site-switch});
at $\mu=2\btilde$ it gives $\Hstarmu=\val{sa.hmu.over.lam}\,\lambda$. All $\Hstarmu$ values are values of the
single-site core for $\tau=0$, used as an approximation at $\tau_k=1$ slot.

At the default $5$-min slot, spot-like notice gives $\rho\le2$ only for loads up to \val{sa.rho2.spot.5min}~s, and
one hour of notice for loads up to \val{sa.rho2.1h.5min}~min. At $\mu/\btilde\in\{0.2,0.5,1\}$, $\Hstarmu<\Hstarbeta$
for loads above \val{sa.cross5.02}, \val{sa.cross5.05} and \val{sa.cross5.1}~s, so above these loads $\Hstarbeta$ is
the binding threshold; at $\mu=2\btilde$, $\Hstarmu$ exceeds $\Hstarbeta$ at every load.

Table~\ref{tab:s-calib-tier} evaluates these quantities for the MaaS tiers of our LLM catalog
(Section~\ref{sec:s-catalog}) at the default $5$-min slot and the median individual-rationality price of each contract
over the MaaS clusters. A spot-like contract's $2$-min notice rounds down, so its window counts as one slot. $\rho$ does
not depend on $g_j$, because rent and loading cost both scale with it. At the median price the spot-like contract has
$\rho\le2$ for loads up to \val{sa.rho2.spot.ir}~s, against \val{sa.rho2.spot.5min}~s at $a^0$. In the table, tier S
needs no notice; M needs \val{sa.t39.M.a52GBps.hmin}~min at the slower a5 rate and \val{sa.t39.M.coldwan1gbps.hmin}~min
over the cold WAN; L needs none from a warm peer, \val{sa.t39.L.a510GBps.hmin} and \val{sa.t39.L.a52GBps.hmin}~min at
the a5 rates, and \val{sa.t39.L.coldwan1gbps.hmin}~min over the cold WAN.

\begin{table}[t]
\centering
\caption[Revocation exposure and notice thresholds per MaaS tier]{Revocation exposure and notice thresholds per MaaS tier (S: \val{sa.cat.S.params}B on \val{sa.cat.S.g} GPU,
M: \val{sa.cat.M.params}B on \val{sa.cat.M.g} GPU, L: \val{sa.cat.L.params}B at \val{sa.cat.L.prec} on
\val{sa.cat.L.g} GPUs), $\tau_k=5$~min, median individual-rationality price. ``Smallest $H$'' is the shortest notice of
the menu with $\rho\le2$. $\Hstarmu$ with the default switch at the contract's own price ratio: values of the
single-site formula with a cheaper switch (a conjecture).}
\label{tab:s-calib-tier}
\footnotesize
\begin{tabular}{@{}llrrrrrl@{}}
\toprule
Tier & Load-time scenario & $\lambda_{j\ell}$ & $\Hstarbeta$ & $\rho$, spot-like & $\rho$, $1$~h & Smallest $H$ &
$\Hstarmu$ at $\mu/\btilde=0.2$ / $1$ / $2$ \\
\midrule
S & warm peer & \val{sa.t39.S.warmpeerrdma.lam}~s & $\le0$ & \val{sa.t39.S.warmpeerrdma.rho.spot} & \val{sa.t39.S.warmpeerrdma.rho.1h} & \val{sa.t39.S.warmpeerrdma.hmin}~min & \val{sa.t39.S.warmpeerrdma.hmu.02}~s / \val{sa.t39.S.warmpeerrdma.hmu.10}~s / \val{sa.t39.S.warmpeerrdma.hmu.20}~s \\
S & a5, \val{sa.a5.bw.hi}~GB/s & \val{sa.t39.S.a510GBps.lam}~s & $\le0$ & \val{sa.t39.S.a510GBps.rho.spot} & \val{sa.t39.S.a510GBps.rho.1h} & \val{sa.t39.S.a510GBps.hmin}~min & \val{sa.t39.S.a510GBps.hmu.02}~s / \val{sa.t39.S.a510GBps.hmu.10}~s / \val{sa.t39.S.a510GBps.hmu.20}~min \\
S & a5, \val{sa.a5.bw.lo}~GB/s & \val{sa.t39.S.a52GBps.lam}~s & $\le0$ & \val{sa.t39.S.a52GBps.rho.spot} & \val{sa.t39.S.a52GBps.rho.1h} & \val{sa.t39.S.a52GBps.hmin}~min & \val{sa.t39.S.a52GBps.hmu.02}~s / \val{sa.t39.S.a52GBps.hmu.10}~s / \val{sa.t39.S.a52GBps.hmu.20}~min \\
M & warm peer & \val{sa.t39.M.warmpeerrdma.lam}~s & $\le0$ & \val{sa.t39.M.warmpeerrdma.rho.spot} & \val{sa.t39.M.warmpeerrdma.rho.1h} & \val{sa.t39.M.warmpeerrdma.hmin}~min & \val{sa.t39.M.warmpeerrdma.hmu.02}~s / \val{sa.t39.M.warmpeerrdma.hmu.10}~s / \val{sa.t39.M.warmpeerrdma.hmu.20}~s \\
M & a5, \val{sa.a5.bw.hi}~GB/s & \val{sa.t39.M.a510GBps.lam}~s & $\le0$ & \val{sa.t39.M.a510GBps.rho.spot} & \val{sa.t39.M.a510GBps.rho.1h} & \val{sa.t39.M.a510GBps.hmin}~min & \val{sa.t39.M.a510GBps.hmu.02}~s / \val{sa.t39.M.a510GBps.hmu.10}~s / \val{sa.t39.M.a510GBps.hmu.20}~min \\
M & a5, \val{sa.a5.bw.lo}~GB/s & \val{sa.t39.M.a52GBps.lam}~s & \val{sa.t39.M.a52GBps.hb}~s & \val{sa.t39.M.a52GBps.rho.spot} & \val{sa.t39.M.a52GBps.rho.1h} & \val{sa.t39.M.a52GBps.hmin}~min & \val{sa.t39.M.a52GBps.hmu.02}~s / \val{sa.t39.M.a52GBps.hmu.10}~min / \val{sa.t39.M.a52GBps.hmu.20}~min \\
M & cold WAN, \val{sa.lit.gbps1}~Gb/s & \val{sa.t39.M.coldwan1gbps.lam}~s & \val{sa.t39.M.coldwan1gbps.hb}~min & \val{sa.t39.M.coldwan1gbps.rho.spot} & \val{sa.t39.M.coldwan1gbps.rho.1h} & \val{sa.t39.M.coldwan1gbps.hmin}~min & \val{sa.t39.M.coldwan1gbps.hmu.02}~min / \val{sa.t39.M.coldwan1gbps.hmu.10}~min / \val{sa.t39.M.coldwan1gbps.hmu.20}~min \\
L & warm peer & \val{sa.t39.L.warmpeerrdma.lam}~s & $\le0$ & \val{sa.t39.L.warmpeerrdma.rho.spot} & \val{sa.t39.L.warmpeerrdma.rho.1h} & \val{sa.t39.L.warmpeerrdma.hmin}~min & \val{sa.t39.L.warmpeerrdma.hmu.02}~s / \val{sa.t39.L.warmpeerrdma.hmu.10}~s / \val{sa.t39.L.warmpeerrdma.hmu.20}~s \\
L & a5, \val{sa.a5.bw.hi}~GB/s & \val{sa.t39.L.a510GBps.lam}~s & \val{sa.t39.L.a510GBps.hb}~s & \val{sa.t39.L.a510GBps.rho.spot} & \val{sa.t39.L.a510GBps.rho.1h} & \val{sa.t39.L.a510GBps.hmin}~min & \val{sa.t39.L.a510GBps.hmu.02}~s / \val{sa.t39.L.a510GBps.hmu.10}~min / \val{sa.t39.L.a510GBps.hmu.20}~min \\
L & a5, \val{sa.a5.bw.lo}~GB/s & \val{sa.t39.L.a52GBps.lam}~s & \val{sa.t39.L.a52GBps.hb}~min & \val{sa.t39.L.a52GBps.rho.spot} & \val{sa.t39.L.a52GBps.rho.1h} & \val{sa.t39.L.a52GBps.hmin}~min & \val{sa.t39.L.a52GBps.hmu.02}~s / \val{sa.t39.L.a52GBps.hmu.10}~min / \val{sa.t39.L.a52GBps.hmu.20}~min \\
L & cold WAN, \val{sa.lit.gbps1}~Gb/s & \val{sa.t39.L.coldwan1gbps.lam}~min & \val{sa.t39.L.coldwan1gbps.hb}~min & \val{sa.t39.L.coldwan1gbps.rho.spot} & \val{sa.t39.L.coldwan1gbps.rho.1h} & \val{sa.t39.L.coldwan1gbps.hmin}~min & \val{sa.t39.L.coldwan1gbps.hmu.02}~min / \val{sa.t39.L.coldwan1gbps.hmu.10}~min / \val{sa.t39.L.coldwan1gbps.hmu.20}~min \\
\bottomrule
\end{tabular}
\end{table}

The eight load-time scenarios are: a warm peer over RDMA at \val{sa.peer.gbps}~Gb/s per GPU with shards loaded in
parallel, plus a \val{sa.peer.init}~s CUDA context (the low end of the fabric speeds
of~\cite{supp-zhang2025blitzscale}); local SSD with an optimized loader, Safetensors or PyTorch, at the rates measured for
LLaMA-2-70B~\cite{supp-fu2024serverlessllm}, scaled linearly in weight size; the a5 pair, \val{sa.a5.bw.hi} and
\val{sa.a5.bw.lo}~GB/s plus a \val{sa.a5.init}~s engine start (the default, half of the lenders each); and a cold WAN
at $10$ and \val{sa.lit.gbps1}~Gb/s line rate, which are lower bounds.

\subsection{LLM Catalog}
\label{sec:s-catalog}

The borrower traces come from services of proprietary LLMs or do not name their LLMs, so the map to open-weight LLMs
is an assumption. The default catalog is measured on the MaaS trace~\cite{supp-zheng2026model} (Table~\ref{tab:s-catalog}),
with tiers cut by total parameters: S below $10$B, M from $10$B to below $100$B, L from $100$B. A tier's size is the
instance-hour median of its total parameters over all online instances, and its $g_j$ the instance-hour median GPU
count of its fused (prefill and decode collocated) online instances, the only whole replicas. Both are measured on the
trace's own GPU mix, \val{sa.gmem.96up} of whose online GPU-hours are on GPUs of $96$~GiB or more and
\val{sa.gmem.80} on the $80$~GiB class; using $g_j$ GPUs of $80$~GB, the price unit, is an assumption, as is the
weight precision. An entry must fit its weights into $0.9\times80$~GB per GPU, the rest left for KV cache; L fits on
its \val{sa.cat.L.g} GPUs only at \val{sa.cat.L.prec}. The tiers hold \val{sa.cat.S.sh.gh}, \val{sa.cat.M.sh.gh} and
\val{sa.cat.L.sh.gh} of the allocated online GPU-hours with a known parameter count and \val{sa.cat.S.sh.ih},
\val{sa.cat.M.sh.ih} and \val{sa.cat.L.sh.ih} of the instance-hours; neither is a request share. The replica goodput
$\kappa_j$ has no verified source: a tier takes the assumed TPOT of the a5 tier of the same letter, with
$\kappa_j=60\cdot\val{sa.a5.conc}/\mathrm{TPOT}_j$ weighted tokens per minute ($\mathrm{TPOT}_j$ in seconds), and
demand is weighted as output tokens plus $w_{\mathrm{in}}$ times input tokens, with $w_{\mathrm{in}}$ the ratio of the
assumed decode and prefill rates. The simulator divides this weighted demand by $\kappa_j$, so $d_c$ is in replica
loads. The M entry on one GPU keeps only \val{sa.cat.M.kv}~GB for KV cache, so its carried-over $\kappa_j$ is likely
too high, which the $\kappa_j$ sweep and the M-on-two-GPUs entry only partly cover.

\begin{table}[t]
\centering
\caption[LLM catalog]{LLM catalog. MaaS rows: sizes and $g_j$ measured on the MaaS trace, precision assumed. a5
rows: the sensitivity catalog, every entry an assumption of our cost model. Load times at the a5 pair,
\val{sa.a5.bw.hi} / \val{sa.a5.bw.lo}~GB/s plus \val{sa.a5.init}~s.}
\label{tab:s-catalog}
\footnotesize
\begin{tabular}{@{}llrrrrrrr@{}}
\toprule
Catalog & Entry & Parameters & Weights (GB) & $g_j$ & KV room (GB) & Load time (s) & TPOT (ms) & $\kappa_j$ (tokens/min) \\
\midrule
MaaS & S & \val{sa.cat.S.params}B & \val{sa.cat.S.w} (\val{sa.cat.S.prec}) & \val{sa.cat.S.g} & \val{sa.cat.S.kv} & \val{sa.cat.S.lam10} / \val{sa.cat.S.lam2} & \val{sa.a5.8b.tpot} & \val{sa.a5.8b.kappa} \\
MaaS & M & \val{sa.cat.M.params}B & \val{sa.cat.M.w} (\val{sa.cat.M.prec}) & \val{sa.cat.M.g} & \val{sa.cat.M.kv} & \val{sa.cat.M.lam10} / \val{sa.cat.M.lam2} & \val{sa.a5.70b.tpot} & \val{sa.a5.70b.kappa} \\
MaaS & L & \val{sa.cat.L.params}B & \val{sa.cat.L.w} (\val{sa.cat.L.prec}) & \val{sa.cat.L.g} & \val{sa.cat.L.kv} & \val{sa.cat.L.lam10} / \val{sa.cat.L.lam2} & \val{sa.a5.405b.tpot} & \val{sa.a5.405b.kappa} \\
MaaS, sweep & M on more GPUs & \val{sa.cat.Mg2.params}B & \val{sa.cat.Mg2.w} (\val{sa.cat.Mg2.prec}) & \val{sa.cat.Mg2.g} & \val{sa.cat.Mg2.kv} & \val{sa.cat.Mg2.lam10} / \val{sa.cat.Mg2.lam2} & \val{sa.a5.70b.tpot} & \val{sa.a5.70b.kappa} \\
MaaS, sweep & L, wider weights & \val{sa.cat.L16.params}B & \val{sa.cat.L16.w} (\val{sa.cat.L16.prec}) & \val{sa.cat.L16.g} & \val{sa.cat.L16.kv} & \val{sa.cat.L16.lam10} / \val{sa.cat.L16.lam2} & \val{sa.a5.405b.tpot} & \val{sa.a5.405b.kappa} \\
MaaS, sweep & L, mass point & \val{sa.cat.Lg4.params}B & \val{sa.cat.Lg4.w} (\val{sa.cat.Lg4.prec}) & \val{sa.cat.Lg4.g} & \val{sa.cat.Lg4.kv} & \val{sa.cat.Lg4.lam10} / \val{sa.cat.Lg4.lam2} & \val{sa.a5.405b.tpot} & \val{sa.a5.405b.kappa} \\
a5 & Llama-3-8B & -- & \val{sa.a5.8b.w} & \val{sa.a5.8b.g} & -- & -- & \val{sa.a5.8b.tpot} & \val{sa.a5.8b.kappa} \\
a5 & Llama-3-70B & -- & \val{sa.a5.70b.w} & \val{sa.a5.70b.g} & -- & -- & \val{sa.a5.70b.tpot} & \val{sa.a5.70b.kappa} \\
a5 & Llama-3.1-405B & -- & \val{sa.a5.405b.w} & \val{sa.a5.405b.g} & -- & -- & \val{sa.a5.405b.tpot} & \val{sa.a5.405b.kappa} \\
\bottomrule
\end{tabular}
\end{table}

The L entry combines the tier's typical size with the GPU count of its typical fused replica: the
\val{sa.cat.L.params}B median runs almost only disaggregated~\cite{supp-zhong2024distserve,supp-patel2024splitwise}, and the
median over fused L instances, a \val{sa.cat.Lg4.params}B mass point on \val{sa.cat.Lg4.g} GPUs, is the L sweep entry.
The input-token weights of S, M and L are \val{sa.a5.8b.win}, \val{sa.a5.70b.win} and \val{sa.a5.405b.win}. MoE LLMs
hold \val{sa.cat.S.moe}, \val{sa.cat.M.moe} and \val{sa.cat.L.moe} of the tiers' GPU-hours; total parameters set the
weights and the load time, and the active parameters are not in the trace.

\subsection{Deployment Assumptions}
\label{sec:s-deploy}

\emph{Lendable capacity.} MaaS lendable capacity counts the GPUs that online allocation leaves free
(Section~\ref{sec:lending}), so the lender's offline batch work yields to a lease. The individual-rationality price of
Section~\ref{sec:s-billing} covers the notice buffer; the batch work that a lease defers is an opportunity cost that a
lender would add to it. If batch work did not yield, lendable capacity would be lower at every time and would fall below
a given lease size for more of the time, so the reclaim rates of Section~\ref{sec:lending} are those of a lender that
lends ahead of its batch work.

\emph{Operation.} Borrowers' requests run on lenders' GPUs, so the platform needs isolation that the lender cannot
inspect, by confidential computing or by contract; replicas load open weights, which the platform stores and ships to
the lender's sites, under each LLM's license terms. A lender carries the risk of a buffer violation, which ends leases
without notice (the lender L-vr of the confirmation and the held-out runs turns them into reclaims without notice;
Supplement~\ref{sec:s-prereg}). Fallback is an on-demand service that serves at once, and we report cost only: the
latency budget enters through the routing costs $\delta_{c\ell}$ and the fallback price $q$, and latency percentiles are
not modeled.

\providecommand{\LPtr}{\mathrm{LP}_{\mathrm{tr}}}
\providecommand{\LPal}{\mathrm{LP}_{\mathrm{al}}}
\providecommand{\NL}{N_{\mathrm{L}}}
\providecommand{\NF}{N_{\mathrm{F}}}
\providecommand{\ADV}{\mathrm{ADV}}
\providecommand{\Fct}{\mathcal F_{ct}}

\section{Proofs for Section~\ref{sec:revocation}}
\label{sec:s-proofs-rev}

This part proves the results of Section~\ref{sec:revocation}, Theorems~\ref{thm:reduction}, \ref{thm:lower}
and~\ref{thm:public}. It also states and proves the results that Section~\ref{sec:revocation} cites from here: the
truncated-column LP and its alignment, Proposition~\ref{prop:insurance} (insurance is necessary),
Proposition~\ref{prop:sharing} (sharing is necessary), the remark on algorithms that ignore notice and the embeddings of
parking permit, online facility location and online set cover that Section~\ref{sec:model} cites; it reports the
numerical results and the conjecture on the single-LLM family; it shows that Theorem~\ref{thm:reduction}(d) holds for a
class of raises that contains one with a polynomial fractional step, and that a doubling rounding needs no $N$ in
advance (Section~\ref{sec:s-alg-poly}); and it shows that on phase-predictable demand the revocation loss and the covering
loss add (Section~\ref{sec:s-add}). Supplement~\ref{sec:s-v-programs} lists the programs of
its numerical checks.

\subsection{Setting and Two Elementary Facts}
\label{sec:s-b-setting}

\textit{The multi-site core} (Section~\ref{sec:model-benchmarks}). Slots are $t\in[T]=\{0,\dots,T-1\}$. A site
$\ell\in\Lset$, $m=\lvert\Lset\rvert$, offers contracts $k\in[K]$ with guaranteed period $\tau_k$, notice $H_k$ and
guaranteed window $D_k=\tau_k+H_k\ge1$ at price $a_{\ell k}$ per GPU-slot. LLM $j$ needs $g_j$ GPUs per replica. A lease
$(\ell,j,k)$ bought at slot $s$ carries one replica of $j$, costs $C_{\ell jk}=\btilde_{j\ell k}+g_ja_{\ell k}D_k$ up
front, serves on $[s,s+D_k)$ with certainty and can then be kept at rent $g_ja_{\ell k}$ per slot until the platform
releases it or the lender revokes it. A lease that the platform holds for $D'$ slots therefore costs
$\btilde_{j\ell k}+g_ja_{\ell k}\max(D_k,D')$. Unit clients $c$ have an LLM $j_c$, routing costs
$\delta_{c\ell}\in[0,\infty]$ and activity sets $A_c\subseteq[T]$ revealed online; a request is a pair $(c,t)$ with
$t\in A_c$, and an upper bound $N$ on the number of requests is known. Every request is routed to a live replica of
$j_c$ at some site $\ell$, at cost $\delta_{c\ell}$, or falls back, at cost $q\ge0$. Replicas serve any number of
clients, and supply is unlimited. Prices, loading costs and $q$ may be $0$. Where $a_{\ell k}=0$, we read the
quotients $\btilde_{j\ell k}/(g_ja_{\ell k}D_k)$ in~\eqref{eq:rho} and $\btilde_{j\ell k}/(g_ja_{\ell k})$
in~\eqref{eq:hstar} as $0$ if $\btilde_{j\ell k}=0$ and as $\infty$ otherwise, which keeps the
equivalence~\eqref{eq:hstar}.

\textit{Lenders and lifetimes.} A lender schedule is $\omega=(R_\ell)_{\ell\in\Lset}$ with $R_\ell\subseteq[T]$; for
an adaptive lender, $\omega$ is the realized schedule. A lease of contract $k$ bought at slot $s$ at site $\ell$ is
announced at the first $r\in R_\ell$ with $r\ge s+\tau_k$ and dies at $r+H_k$; if there is no such $r$, it lives until
the platform releases it or the horizon ends. One announcement thus ends every lease at $\ell$ past its guaranteed
period (per-site coupling). Two facts follow at once. First, whatever $\omega$, every lease lives at least $D_k$ slots
unless the platform releases it, because $r\ge s+\tau_k$ gives $r+H_k\ge s+D_k$. Second, under the eager lender
$\omega_{\mathrm{all}}$ ($R_\ell=[T]$ for every $\ell$) every lease is announced at $s+\tau_k$ and lives exactly $D_k$
slots unless released earlier. Within a slot, the announcements of the slot are revealed first and the platform acts
next; an adaptive lender may also announce in reaction to the purchases of the slot, and the platform observes such an
announcement after it has acted. Private and public reclaim information are as defined in
Section~\ref{sec:model-cost}: under private information each lease still held at its announcement reports exactly one
event, its announcement, and nothing else is observed about $\omega$.

\textit{The single-LLM family} $\Fam(m,\rho,\tau,H)$ of Section~\ref{sec:revocation-lower} has $m$ sites, one LLM, one
always-active client with zero routing cost, one contract $(\tau,H,a)$ with $D=\tau+H\ge1$ and rent $a$ per
replica-slot, loading cost $\btilde=(\rho-1)aD$ and fallback price $q\ge\btilde+a$. A lease bought at $s$ costs
$\btilde+a\max(D,D')$ if held for $D'$ slots. Every plan, online or offline and under any $\omega$, that buys $\NL$
leases and falls back in $\NF$ slots satisfies
\begin{equation}\label{eq:s-b-family}
\mathrm{cost}\ \ge\ \btilde\,(\NL+\NF)+aT .
\end{equation}
Indeed, each slot of $[0,T)$ is held by some lease or is a fallback slot; a lease costs at least $\btilde$ plus $a$
per slot it is held, and a fallback slot costs $q\ge\btilde+a$. The inequality holds for plans that hold several leases
at once. In particular $\OPTsw\ge aT$. Moreover, on every run the plan that an algorithm executes is feasible for the
realized schedule, so $\ALG\ge\OPTsw$ run by run.

\textit{Randomized algorithms and averaging.} A randomized algorithm is a probability distribution over deterministic
algorithms, drawn independently of an oblivious schedule. The lower bounds against oblivious lenders use the following
averaging argument. Let $\nu$ be a distribution on a finite set of schedules and $c_0\ge0$, and suppose that every
deterministic algorithm $\ALG'$ satisfies $\Exp_{\omega\sim\nu}[\ALG'(\omega)]\ge c_0\,\Exp_{\omega\sim\nu}[\OPTsw]$.
Then every randomized algorithm $\ALG$, a distribution over deterministic $\ALG'$, has
\[
\Exp_{\omega\sim\nu}\bigl[\Exp[\ALG(\omega)]-c_0\,\OPTsw\bigr]
=\Exp_{\ALG'}\bigl[\Exp_{\omega\sim\nu}[\ALG'(\omega)]\bigr]-c_0\,\Exp_{\omega\sim\nu}[\OPTsw]\ \ge\ 0,
\]
so some schedule $\omega$ in the support of $\nu$ has
\begin{equation}\label{eq:s-b-averaging}
\Exp[\ALG(\omega)]\ \ge\ c_0\,\OPTsw .
\end{equation}

\subsection{Proof of Theorem~\ref{thm:reduction}}
\label{sec:s-b-reduction}

\begin{restated}{Theorem}{thm:reduction}[Reduction to guaranteed windows]
On the multi-site core, for every demand $\sigma$ and every lender $\omega$, adaptive included:
\textup{(a)} $\OPTsw\le\OPTeager(\sigma)$, hence $\OPTeager(\sigma)=\max_\omega\OPTsw$, attained by the oblivious
lender $\omega_{\mathrm{all}}$.
\textup{(b)} The conversion
\[
\OPTeager(\sigma)\le\max(2,\rho)\,\OPTsw
\]
holds pathwise and is tight in the limit, on one site with one contract of window $D$, as $T\to\infty$ if
$\rho\ge2$ and as $D\to\infty$ if $\rho<2$.
\textup{(c)} An online algorithm that relies only on coverage guaranteed through $D_k$ and is $c$-competitive against
$\OPTeager$ is $\max(2,\rho)\,c$-competitive against $\OPTsw$.
\textup{(d)} The fractional solution of A2 costs at most $4\ln(mK+2)\,\OPTeager(\sigma)$. If the demand is oblivious
and an upper bound $N\ge2$ on the number of requests is known in advance, A2 satisfies
\[
\Exp[\ALG]\le\alphaN\OPTeager(\sigma)\le\max(2,\rho)\,\alphaN\OPTsw,
\]
where $\alphaN:=4\lceil2\ln N\rceil\ln(mK+2)+1=O(\log N\log mK)$.
If every usable triple $(\ell,j,k)$ has $H_k\ge\Hstarbeta[\ell jk]$, the factor $\max(2,\rho)$ is $2$.
\end{restated}

Parts (a) to (c) are the revocation layer's own results; part (d) adapts the multiplicative-update and
threshold-rounding algorithms for set multicover leasing~\cite{supp-abshoff2014randomized},\cite[Ch.~3, Thm.~3.3]{supp-markarian2015online}
and for leasing non-metric facility location~\cite[Alg.~2, Thm.~2]{supp-markarian2019online}, written in the online
primal-dual framework of~\cite{supp-buchbinder2009design} on the aligned windows of the truncated-column LP. Their analysis
carries over, and we record it with the constants of our setting (per-site prices, the fallback $q$ and repeated
requests per client, $\log N$ in place of their $\log n$).

\textit{The truncated-column LP.} A column $F=(\ell,j,k,s)$ costs $C_F:=C_{\ell jk}$ and covers $(\ell,j,t)$ if and only
if $t\in[s,s+D_k)$; renewal is a new column. With column variables $x_F$, routing variables $z_{ct\ell}$ and fallback
variables $f_{ct}$,
\begin{equation}\label{eq:s-b-lptr}
\begin{aligned}
\LPtr:\ \min\ &\sum_FC_Fx_F+\sum_{(c,t)}\Bigl(\sum_\ell\delta_{c\ell}z_{ct\ell}+qf_{ct}\Bigr)\\
\text{s.t.}\ &\sum_\ell z_{ct\ell}+f_{ct}\ge1,\quad z_{ct\ell}\le\sum_{F\text{ covers }(\ell,j_c,t)}x_F\quad
\text{for every request }(c,t)\text{ and site }\ell,\\
&x,z,f\ge0 .
\end{aligned}
\end{equation}
$\LPal$ is the same LP restricted to aligned columns, those with $s\in D_k\mathbb Z$, in the spirit of Meyerson's
interval model~\cite{supp-meyerson2005parking}.

\begin{supplemma}[Truncated-column LP]\label{lem:s-lptr}
On the multi-site core, for every demand $\sigma$:
\textup{(i)} $\LPtr(\sigma)\le\OPTeager(\sigma)$.
\textup{(ii)} $\LPtr$ is not a lower bound on $\OPTsw$: on one site with one always-active client, $\delta=0$, one
contract with $C=\btilde+aD$ (where $a$ is its rent per replica-slot) and $q\ge C/D$, and the lender that never
announces, $\LPtr\ge(T/D)C$ while $\OPTsw\le\btilde+aT$ for $T\ge D$; the ratio of the two bounds tends to $C/(aD)=\rho$
as $T\to\infty$.
\end{supplemma}

\begin{IEEEproof}
(i) Under $\omega_{\mathrm{all}}$ a lease bought at $s$ lives at most until $s+D_k$ and costs exactly $C_{\ell jk}$. An
optimal plan for $(\sigma,\omega_{\mathrm{all}})$ therefore gives a feasible solution of~\eqref{eq:s-b-lptr} at the
same cost: $x_F=1$ for each of its leases, $z_{ct\ell}=1$ where it routes $(c,t)$ to $\ell$, $f_{ct}=1$ where it falls
back.
(ii) With $x_s$ the value of the column that starts at $s$, slot $t$ needs $\sum_{s\in(t-D,t]}x_s+f_t\ge1$, since
routing is free and bounded by the coverage. Summing over $t$, each $x_s$ appears at most $D$ times, so
$D\sum_sx_s+\sum_tf_t\ge T$, and the cost is $\sum_sCx_s+\sum_tqf_t\ge(C/D)\bigl(D\sum_sx_s+\sum_tf_t\bigr)\ge(C/D)T$.
Without announcements one lease bought at slot $0$ and held throughout costs $\btilde+aT$. The ratio
$(T/D)(\btilde+aD)/(\btilde+aT)$ tends to $(\btilde+aD)/(aD)=\rho$.
\end{IEEEproof}

\begin{supplemma}[Alignment]\label{lem:s-align}
$\LPal\le2\,\LPtr$.
\end{supplemma}

\begin{IEEEproof}
A window $[s,s+D_k)$ meets at most two aligned windows of contract $k$, and they cover it. Given a solution of $\LPtr$,
add the value $x_F$ of each column $F$ to each aligned column of the same site, LLM and contract that $F$ meets. Every
slot that $F$ covers lies in one of these aligned columns, so the coverage of every $(\ell,j,t)$ does not decrease and
the routing and fallback variables stay feasible; the column cost at most doubles, since aligned columns of the same
type cost the same.
\end{IEEEproof}

\begin{IEEEproof}[Proof of Theorem~\ref{thm:reduction}]
\textit{(a)} Take a plan that is feasible under $\omega_{\mathrm{all}}$ and modify it only to release every lease at
$s+D_k$ at the latest, which changes nothing under $\omega_{\mathrm{all}}$. Under any other schedule $\omega$ each of
its leases lives at least $D_k$ slots (Section~\ref{sec:s-b-setting}), so every request is still routed to a live
replica, and every lease costs $C_{\ell jk}$ as before. The plan is therefore feasible for $(\sigma,\omega)$ at the
same cost, and $\OPTsw\le\OPTeager(\sigma)$. For an adaptive lender this holds for every realized schedule. Since
$\omega_{\mathrm{all}}$ is itself an oblivious schedule, $\OPTeager(\sigma)=\max_\omega\OPTsw$. The same argument shows
that $\OPTeager(\sigma)$ is the cost of the best offline plan that stays feasible under every contract-compliant
lender: the plans above are such plans, and every such plan is feasible under $\omega_{\mathrm{all}}$.

\textit{(b)} Fix $\sigma$ and a schedule $\omega$, and take an optimal plan for $(\sigma,\omega)$; it buys no lease
that it never uses, so all its leases are of usable triples. Consider one of its leases, of type $(\ell,j,k)$, bought
at $s$ and held for $D'$ slots, and write $a=g_ja_{\ell k}$. Since the window $D_k$ is prepaid, we may take
$D'\ge D_k$; the lease costs $\btilde_{j\ell k}+aD'$. Replace it by $n=\lceil D'/D_k\rceil$ back-to-back leases of the
same type at the same site, bought at $s,s+D_k,\dots,s+(n-1)D_k$. Under $\omega_{\mathrm{all}}$ they cover
$[s,s+nD_k)\supseteq[s,s+D')$, so every request routed to the old lease can be routed to one of them at the same
routing cost, and they cost $n(\btilde_{j\ell k}+aD_k)$. For $n=1$ the cost is unchanged, and so it is if
$\btilde_{j\ell k}=a=0$. If $a=0<\btilde_{j\ell k}$, then $\rho=\infty$, and (b) holds trivially because
$\OPTsw\ge\btilde_{j\ell k}>0$. Otherwise $a>0$, and for $n\ge2$, $D'>(n-1)D_k$ and
\[
\frac{n(\btilde_{j\ell k}+aD_k)}{\btilde_{j\ell k}+aD'}\ \le\ \frac{n(\btilde_{j\ell k}+aD_k)}
{\btilde_{j\ell k}+a(n-1)D_k}=\frac{n\rho_{\ell jk}}{\rho_{\ell jk}+n-2}=:f(n).
\]
The derivative of $f$ in $n$ has the sign of $\rho_{\ell jk}(\rho_{\ell jk}-2)$, so on $n\ge2$ the function is monotone,
with $f(2)=2$ and $f(n)\to\rho_{\ell jk}$; hence $f(n)\le\max(2,\rho_{\ell jk})\le\max(2,\rho)$. Applying the
replacement to every lease gives a plan feasible under $\omega_{\mathrm{all}}$ whose lease cost is at most
$\max(2,\rho)$ times the old one and whose routing and fallback costs are unchanged, so
$\OPTeager(\sigma)\le\max(2,\rho)\OPTsw$. The argument uses only the realized schedule, so it holds pathwise, for
adaptive lenders too.

\textit{Tightness.} For $\rho\ge2$, take the instance of Lemma~\ref{lem:s-lptr}(ii) with $q\ge C$ and loading cost
$\btilde=(\rho-1)aD$: by Lemma~\ref{lem:s-lptr}, $\OPTeager\ge\LPtr\ge(T/D)(\btilde+aD)$, while
$\OPTsw\le\btilde+aT$ without announcements, a ratio that tends to $\rho$. For $\rho<2$, take one site, one contract
with $\tau=D$ and $H=0$, loading cost $\btilde=(\rho-1)aD$, one client active on $[0,D+1)$, $q\ge\btilde+aD$ and no
announcements. One lease held for $D+1$ slots serves the client at cost $\btilde+a(D+1)$; a plan with a lease pays at
least $\btilde$, plus $a$ per covered slot and $q\ge a$ per fallback slot, and a plan without one pays
$q(D+1)\ge\btilde+a(D+1)$, so $\OPTsw=\btilde+a(D+1)$. Under
$\omega_{\mathrm{all}}$ a lease lives exactly $D$ slots, so covering $D+1$ slots takes two leases or one lease and a
fallback slot, and $\OPTeager=2(\btilde+aD)$. The ratio is $2\rho D/(\rho D+1)=2\rho/(\rho+1/D)$, which tends to $2$ as
$D\to\infty$. So the factor $\max(2,\rho)$ is attained in the limit for every $\rho$.

\textit{(c)} Here an algorithm relies only on coverage guaranteed through $D_k$ if it routes a request to a lease only
inside the lease's guaranteed window $[s,s+D_k)$, so its plan is feasible under every lender, and it is $c$-competitive
against $\OPTeager$ if $\Exp[\ALG(\sigma,\omega)]\le c\,\OPTeager(\sigma)$ for all $\sigma$ and every lender; an
algorithm that, like A2, never uses an observation of $\omega$ has the same cost under every lender, so one lender
suffices. By (b), applied to every realized schedule,
$\Exp[\ALG(\sigma,\omega)]\le c\,\OPTeager(\sigma)\le\max(2,\rho)\,c\,\OPTsw$ for every lender, adaptive included.

\textit{(d), the algorithm.} For a request $(c,t)$ let $\Fct$ be the set of aligned columns
$F=(\ell,j_c,k,\lfloor t/D_k\rfloor D_k)$ with $\delta_{c\ell}<\infty$ and $a_{\ell k}<\infty$, the columns that can
serve it; $\lvert\Fct\rvert\le mK$. Write $\ell_F$ for the site of $F$, $y_{ctF}$ for the share of $(c,t)$ routed to
$F$, at cost $\delta_{c\ell_F}$, and $d:=mK+1$, a bound on the number of variables of a constraint. The exponential covering form of $\LPal$ is
\begin{equation}\label{eq:s-b-P}
(\mathrm P):\ \min\ \sum_FC_Fx_F+\sum_{(c,t)}\Bigl(\sum_{F\in\Fct}\delta_{c\ell_F}y_{ctF}+qf_{ct}\Bigr)\ \ \text{s.t.}\
\sum_{F\in A}x_F+\sum_{F\in\Fct\setminus A}y_{ctF}+f_{ct}\ge1\quad\text{for every }(c,t)\text{ and }A\subseteq\Fct,
\end{equation}
with $x,y,f\ge0$. Its optimum equals $\LPal$. Given a solution $(x,z,f)$ of $\LPal$, split each $z_{ct\ell}$ into
$y_{ctF}\le x_F$ over the columns $F\in\Fct$ at $\ell$ with $\sum_Fy_{ctF}=z_{ct\ell}$, which the coverage constraint
allows and which keeps the routing cost; then for every $A$,
$\sum_{F\in A}x_F+\sum_{F\notin A}y_{ctF}+f_{ct}\ge\sum_Fy_{ctF}+f_{ct}=\sum_\ell z_{ct\ell}+f_{ct}\ge1$. Conversely,
given a solution of $(\mathrm P)$, set $y'_{ctF}=\min(x_F,y_{ctF})$; the constraint with $A=\{F:x_F<y_{ctF}\}$ gives
$\sum_Fy'_{ctF}+f_{ct}\ge1$, so $z_{ct\ell}=\sum_{F\text{ at }\ell}y'_{ctF}$ is feasible for $\LPal$ at no higher cost.
The dual of $(\mathrm P)$ maximizes $\sum_{(c,t),A}Y_{ct,A}$ subject to $\sum_{(ct,A)\ni v}Y_{ct,A}\le c_v$ for every
primal variable $v$, where $(ct,A)\ni v$ means that $v$ appears in that constraint and $c_v$ is the cost coefficient
of $v$ ($C_F$, $\delta_{c\ell_F}$ or $q$). The update below divides by $c_v$, so A2 sets every variable of cost $0$
to $1$ before an update can reach it.

A2 processes the requests online. On request $(c,t)$ it first sets $y_{ctF}=1$ for the columns with
$\delta_{c\ell_F}=0$ and $y_{ctF}=0$ for the others, $f_{ct}=1$ if $q=0$ and $f_{ct}=0$ otherwise, and $x_F=1$ for
every $F\in\Fct$ with $C_F=0$, at no cost. While $\sum_{F\in\Fct}\min(x_F,y_{ctF})+f_{ct}<1$, it sets
$A=\{F\in\Fct:x_F\le y_{ctF}\}$ and $V=\{x_F:F\in A\}\cup\{y_{ctF}:F\in\Fct\setminus A\}\cup\{f_{ct}\}$ and raises
$Y_{ct,A}$ continuously while every $v\in V$ follows $dv/dY=(v+1/d)/c_v$, that is,
$v(Y)=(v_0+1/d)e^{Y/c_v}-1/d$, until $\sum_{v\in V}v=1$. By the choice of $A$, $\sum_{v\in V}v$ is the left side of the
$A$-constraint of $(c,t)$ and equals $\sum_F\min(x_F,y_{ctF})+f_{ct}$, so each raise acts on a violated constraint and
ends when it holds with equality. Every variable stays at most $1$, because it is set to $1$ at the start or changes
only inside a raise, which ends with $\sum_{v\in V}v=1$ and nonnegative terms. While a raise runs,
$\sum_{v\in V}v<1$, so no variable equal to $1$ is in $V$. Hence a variable of cost $0$ never enters $V$: a routing
variable with $\delta_{c\ell_F}=0$ equals $1$ throughout its request, and a column with $C_F=0$ has $x_F=1$ from the
start of the first request whose constraints contain $x_F$, that is, the first with $F\in\Fct$. Every variable in $V$
thus has $c_v>0$, and a variable of cost $0$ lies in no raised constraint. If $q=0$, then $f_{ct}=1$ for every request
and no dual is ever raised; the fractional cost is $0$, and the rounding below falls back on every request at cost $0$
and buys only leases of cost $0$, so (d) holds with $\Exp[\ALG]=0$.

\textit{(d), the fractional bound.} Let $P$ be the final cost of the fractional solution. (i) While $Y_{ct,A}$ rises, $P$
grows at rate $\sum_{v\in V}c_v\,dv/dY=\sum_{v\in V}(v+1/d)<1+\lvert V\rvert/d\le2$, because the constraint is
violated and $\lvert V\rvert\le\lvert\Fct\rvert+1\le d$; the variables set to $1$ at the start cost nothing. So
$P\le2\sum Y$. (ii) Each variable with $c_v>0$ starts at $0$ and moves only by the update, under which
$\ln(v+1/d)$ grows at rate $1/c_v$ while $v\in V$. Hence $v+1/d=\frac1d\exp(Y_v/c_v)$, where $Y_v$ is the total dual
raised on constraints that contain $v$, the left side of $v$'s dual constraint. (iii) Since $v\le1$,
$Y_v\le c_v\ln(1+d)$; a variable of cost $0$ has $Y_v=0$. So $Y/\ln(1+d)$ is dual feasible. (iv) By weak duality,
$\sum Y\le\ln(1+d)\,\LPal$. With Lemmas~\ref{lem:s-align} and~\ref{lem:s-lptr}(i),
\[
P\ \le\ 2\ln(1+d)\,\LPal\ \le\ 4\ln(mK+2)\,\LPtr\ \le\ 4\ln(mK+2)\,\OPTeager(\sigma).
\]
The loop for one request ends: each iteration raises a currently violated $A$-constraint until it holds, variables
only increase, so a raised constraint stays satisfied, and the sets $A$ raised for one request are distinct; there are
at most $2^{\lvert\Fct\rvert}\le2^{mK}$ iterations. For the loop as written only this bound is proven; the tied raise of
Section~\ref{sec:s-alg-poly} processes a request with $O((mK)^2)$ operations and one root of a convex function of one
variable (Proposition~\ref{prop:s-alg-tied}).

\textit{(d), the rounding.} Let $\bar r=\lceil2\ln N\rceil$, which is at least $2$ since $N\ge2$, and draw
independently, for every aligned column $F$, a threshold $\vartheta_F$, the minimum of $\bar r$ independent uniform
variables on $[0,1]$. A2 buys a lease of the type of $F$ at the current slot as soon as $x_F>\vartheta_F$; since $x_F$
rises only while a request in $F$'s window is processed, this lease is bought inside the window and covers it to its
end. After the fractional step of $(c,t)$, with $w_F:=\min(x_F,y_{ctF})$, A2 serves $(c,t)$ as follows: if
$f_{ct}\ge\frac12$, by fallback; otherwise, if some $F\in\Fct$ has $w_F>\vartheta_F$, by routing to the one with the
smallest $\delta_{c\ell_F}$ among them, whose lease is open because $x_F\ge w_F>\vartheta_F$; otherwise by a fix-up at
cost $\min\{q,\min_{F\in\Fct}(C_F+\delta_{c\ell_F})\}$, falling back or buying a fresh lease. The threshold of a
column also decides its routing variables, which correlates the rounding across a column and its routing edges.

\textit{(d), the integral bound.} The demand is oblivious, so the fractional run is a function of $\sigma$ alone and
is independent of the thresholds. Opening: $\Pr[\vartheta_F<x_F]=1-(1-x_F)^{\bar r}\le\bar rx_F$ for the final $x_F$,
so the expected cost of the leases opened by thresholds is at most $\bar r\sum_FC_Fx_F$. Fallback: if
$f_{ct}\ge\frac12$, the cost is $q\le2qf_{ct}\le\bar rqf_{ct}$. Routing: otherwise $\sum_Fw_F>\frac12$, because the
fractional step ended with $\sum_Fw_F+f_{ct}\ge1$, and the expected routing cost is at most
$\sum_F\delta_{c\ell_F}\Pr[\vartheta_F<w_F]\le\bar r\sum_F\delta_{c\ell_F}y_{ctF}$. Fix-up: by the independence of the
thresholds, a fix-up happens with probability at most $\prod_F(1-w_F)^{\bar r}\le\exp(-\bar r\sum_Fw_F)\le
e^{-\bar r/2}\le1/N$. Its cost is at most $\OPTeager(\sigma)$, since the eager optimum serves $(c,t)$ by fallback or by
a lease of some type $(\ell,j_c,k)$, whose cost equals that of the aligned column of the same type in $\Fct$. Over at
most $N$ requests the expected fix-up cost is at most $\OPTeager(\sigma)$. Adding the four parts,
\[
\Exp[\ALG]\ \le\ \bar r\,P+\OPTeager(\sigma)\ \le\ \bigl(4\lceil2\ln N\rceil\ln(mK+2)+1\bigr)\OPTeager(\sigma)
=\alphaN\,\OPTeager(\sigma).
\]

\textit{(d), any lender.} A2 observes nothing about $\omega$, and every lease it buys is used only inside its aligned
window, which ends no later than the lease's guaranteed window; each lease costs $C_F$. Its cost is therefore the same
under every lender, adaptive included, and only the demand needs to be oblivious, for the rounding. A2 relies only on
guaranteed coverage, so (c) with $c=\alphaN$ gives $\Exp[\ALG]\le\max(2,\rho)\,\alphaN\,\OPTsw$.

\textit{The factor $2$.} By~\eqref{eq:hstar}, $H_k\ge\Hstarbeta[\ell jk]$ is equivalent to $\rho_{\ell jk}\le2$. If
it holds for every usable triple, then $\rho\le2$ and $\max(2,\rho)=2$.
\end{IEEEproof}

\subsection{Proof of Theorem~\ref{thm:lower}}
\label{sec:s-b-lower}

\begin{restated}{Theorem}{thm:lower}[Lower bounds on the revocation loss]
On $\Fam(m,\rho,\tau,H)$, let $Z_0=\lceil T/D\rceil$ and
\[
\LB_T:=\frac{Z_0\btilde+aT}{(Z_0/m+1)\btilde+a(T+D)}\ \xrightarrow{T\to\infty}\ \frac{\rho m}{m+\rho-1}.
\]
\textup{(a)} Let $m\ge2$ and $q\ge\btilde+aD$, and let an adaptive lender announce at a site whenever a lease of the
algorithm there reaches age $\tau$. Every algorithm has $\ALG/\OPTsw\ge\LB_T$ on every realized run. The limit is at
least $\rho/2$ for $m\ge\rho-1$ and at least $m/2$ for $m<\rho$.
\textup{(b)} Under the lender of (a), for every randomized algorithm there is an online adversary, which holds its
own leases, decides online and is never observed by the algorithm, with $\Exp[\ALG]/\Exp[\mathrm{ADV}]\ge\LB_T$.
\textup{(c)} Let $m\ge3$ and the reclaim information be private, under the assumptions above. For every phase length
$v\ge2$ and every horizon $T$ that is a multiple of $vD$, every randomized algorithm faces an oblivious schedule
$\omega$ with
\[
\frac{\Exp[\ALG(\omega)]}{\OPTsw}\ge\LB_A(v):=\frac{(\rho-1)\Psi_m(v)+v}{\rho-1+v},
\]
where $\Psi_m(v):=\sum_{i=1}^{v-1}\max(0, 1-(i-1)/(m-1))$. In particular
$\LB_A(m)\ge m(\rho+1)/(2(\rho+m-1))$, at least half the limit in (a); $\max_v\LB_A(v)\ge\min(\rho,m)/4$; and
$\sup_v\LB_A(v)\to\rho$ as $m\to\infty$.
\end{restated}

\begin{IEEEproof}[Proof of (a)]
Fix an algorithm and a run. Let $Z'$ be the number of leases that the algorithm buys and $T_f$ the number of its
fallback slots, and set $Z:=Z'+T_f$. Each of its leases that reaches age $\tau$ is announced at that slot, by the
lender's rule, and dies at age $D$; a lease released earlier lives less. So the leases cover at most $Z'D$ slots, and
$T-T_f\le Z'D$, which gives $T\le ZD$ and, since $Z$ is an integer, $Z\ge Z_0=\lceil T/D\rceil$. Each lease costs at
least $\btilde+aD$, since the window is prepaid, and each fallback slot costs $q\ge\btilde+a$, so
\[
\ALG\ \ge\ Z'(\btilde+aD)+qT_f\ \ge\ Z'\btilde+a(T-T_f)+(\btilde+a)T_f\ =\ Z\btilde+aT .
\]
Each announcement is triggered by a lease of the algorithm that reaches age $\tau$, and each lease triggers at most
one, so the numbers $n_\ell$ of announcements at the sites satisfy $\sum_\ell n_\ell\le Z'\le Z$, and some site
$\ell^\ast$ has $n_{\ell^\ast}\le Z/m$. Now consider the plan that holds one lease at $\ell^\ast$ from slot $0$ and
buys a new one at $\ell^\ast$ whenever its lease dies. Under per-site coupling, a lease of this plan bought at $s$ is
announced at the first announcement at $\ell^\ast$ at or after $s+\tau$; if it is announced at $r$, it dies at $r+H$,
and its successor's first eligible announcement is at or after $r+H+\tau=r+D>r$. So the deaths use distinct
announcements, the plan buys at most $n_{\ell^\ast}+1$ leases, every lease but the last lives at least $D$ slots, and
the holding times sum to $T$, with at most $D$ slots prepaid beyond the horizon. Hence
\[
\OPTsw\ \le\ (Z/m+1)\btilde+a(T+D).
\]
The function $x\mapsto(x\btilde+aT)/((x/m+1)\btilde+a(T+D))$ is nondecreasing on $x\ge0$, since its derivative has
the sign of $\btilde\bigl(\btilde+a(T+D)-aT/m\bigr)\ge0$. With $Z\ge Z_0$ this gives $\ALG/\OPTsw\ge\LB_T$ on every run.
The bound uses no property of what the algorithm observes, so it holds under private and public reclaim information;
announcements are triggered by the algorithm's own leases, so public information reveals nothing that the algorithm
does not know. For a randomized algorithm it holds on every run, hence also in expectation over its random choices.

\textit{The limit.} As $T\to\infty$, $Z_0/T\to1/D$, so with $\btilde=(\rho-1)aD$,
\[
\LB_T\ \to\ \frac{\btilde/D+a}{\btilde/(mD)+a}=\frac{\rho}{(\rho-1)/m+1}=\frac{\rho m}{m+\rho-1}.
\]
If $m\ge\rho-1$, the denominator $m+\rho-1$ is at most $2m$ and the limit is at least $\rho/2$. If $m<\rho$, it is less
than $2\rho$ and the limit is at least $m/2$.

The argument uses only $q\ge\btilde+a$, and it holds for every $m\ge1$; for $m=1$ the limit is $1$.
\end{IEEEproof}

\begin{IEEEproof}[Proof of (b)]
The adversary $\ADV$ holds its own leases and is never observed by the algorithm, and the lender's rule depends only on
the algorithm's leases. So the law of the algorithm's run, and with it the expected number $\Exp[n_\ell]$ of
announcements at each site, depends on the algorithm alone. An adaptive-online adversary knows the algorithm but not
its random choices, so $\ADV$ may fix in advance a site $\ell_0$ that minimizes $\Exp[n_\ell]$; then
$\Exp[n_{\ell_0}]\le\Exp[Z]/m$. $\ADV$ holds a lease at $\ell_0$ and buys a new one there, online, whenever its lease
dies. As in the proof of (a), it buys at most $n_{\ell_0}+1$ leases and pays rent for at most $T+D$ slots, so
$\Exp[\ADV]\le(\Exp[Z]/m+1)\btilde+a(T+D)$, while $\Exp[\ALG]\ge\Exp[Z]\btilde+aT$ by the pathwise bound of (a). The
monotone function of (a), evaluated at $\Exp[Z]\ge Z_0$, gives $\Exp[\ALG]/\Exp[\ADV]\ge\LB_T$. As in (a), only
$q\ge\btilde+a$ is used.
\end{IEEEproof}

\begin{IEEEproof}[Proof of (c)]
Let $p_i:=ivD$ for $i=0,\dots,\Phi$, so that $T=\Phi vD$ with $\Phi\ge1$; phase $i$ is the interval
$[p_i,p_{i+1})$, of $vD$ slots. Draw the idle site $\ell^\circ_0$ uniformly from $\Lset$ and, for $i\ge1$, $\ell^\circ_i$ uniformly
from $\Lset\setminus\{\ell^\circ_{i-1}\}$. In phase $i$ every site other than $\ell^\circ_i$ announces in every slot,
and $\ell^\circ_i$ announces in none. Each $R_\ell$ is a set of slots, so this is a distribution over oblivious
schedules. It is correlated across sites: exactly one lender is idle in each phase.

\textit{Claim (i): $\OPTsw\le\Phi\btilde+aT$ for every schedule in the support.} The plan buys lease $0$ at
$\ell^\circ_0$ at slot $0$ and, for $i\ge1$, lease $i$ at $\ell^\circ_i$ at slot $p_i-\tau$; it holds lease $i$ until
$p_{i+1}-\tau$, and the last lease until $T$. Lease $i\ge1$ ends its guaranteed period at $p_i$, and lease $0$ at
$\tau<vD$. Site $\ell^\circ_i$ is silent in phase $i$ and, since $\ell^\circ_{i+1}\ne\ell^\circ_i$, announces at
$p_{i+1}$ if $i+1<\Phi$; so lease $i$ lives until $p_{i+1}+H>p_{i+1}-\tau$. The holding intervals partition $[0,T)$,
and each has length at least $vD-\tau\ge D$ because $v\ge2$, so no prepaid slot is wasted. The plan costs
$\Phi\btilde+aT$.

\textit{Attribution.} Attribute each lease of the algorithm to the phase that contains its commitment end
$\bar s:=s+\tau$, and call a phase-$i$ lease lucky if its site is $\ell^\circ_i$. Leases with $\bar s\ge T$ are bought
at or after $T-\tau$, after the last of the slots defined next.

\textit{Claim (ii): the core slots $\mathcal K_i:=[p_i+H,p_{i+1}-\tau)$, of which there are $(v-1)D$, are covered only
by phase-$i$ leases or by fallback, and a phase-$i$ lease that is not lucky covers at most $D$ slots.} A lease
attributed to a phase $j<i$ dies by $p_{j+1}+H\le p_i+H$: if its site announces throughout phase $j$, it is announced
at $\bar s$ itself and dies at $\bar s+H<p_{j+1}+H$; if its site is $\ell^\circ_j$, it is announced at $p_{j+1}$,
because $\ell^\circ_{j+1}\ne\ell^\circ_j$ announces throughout phase $j+1$. A lease attributed to a phase $j>i$ is
bought at $\bar s-\tau\ge p_{i+1}-\tau$. A phase-$i$ lease that is not lucky is announced at $\bar s$ and lives at most
on $[\bar s-\tau,\bar s+H)$, which has $D$ slots.

Let $Y_i$ be the number of phase-$i$ leases and $F_i$ the number of fallback slots in $\mathcal K_i$. Order the
phase-$i$ leases by $\bar s$, breaking ties by a rule that is a function of the algorithm's history (for example, by
site index), and let $J_i$ be the index of the first lucky one, with $J_i=\infty$ if there is none. Then
\begin{equation}\label{eq:s-b-search}
Y_i+F_i\ \ge\ \min(J_i,\,v-1).
\end{equation}
If there is no lucky lease, the $(v-1)D$ slots of $\mathcal K_i$ need $Y_iD+F_i\ge(v-1)D$, hence $Y_i+F_i\ge v-1$;
otherwise $Y_i\ge J_i$.

\textit{Claim (iii): for a deterministic algorithm and every $j\ge1$, $\Pr[J_i\ge j]\ge1-(j-1)/(m-1)$.} Here the private
information, one notice per lease, is used. The site of the $n$-th phase-$i$ lease is chosen at its purchase slot
$\bar s_n-\tau$. With $\tau\ge1$ this slot precedes $\bar s_n$, and what the algorithm has observed by then about phase
$i$ is the outcome of the earlier phase-$i$ leases with commitment end at most $\bar s_n-\tau$ (such a lease is
announced at its commitment end if and only if it is not lucky) and, possibly, the announcement at $p_i$ of a lucky
phase-$(i-1)$ lease at $\ell^\circ_{i-1}$, which only says that $\ell^\circ_i\ne\ell^\circ_{i-1}$. No other lease
reveals anything about phase $i$ before $\bar s_n$: leases of phases up to $i-2$ are dead by $p_{i-1}+H<p_i$; leases of
later phases have $\bar s\ge p_{i+1}$; and a phase-$(i-1)$ lease that is not lucky was announced in phase $i-1$ and,
holding one notice, reports nothing in its notice period. (With $\tau=0$ the claim still holds under one notice per
lease: a lease's outcome is not observed before it is bought, and a held lease that is past its guaranteed period and
still unannounced at a slot of phase $i$ already sits at $\ell^\circ_i$, so it reveals nothing new.) Now run the
deterministic algorithm on the hypothetical observations in which every phase-$i$ lease misses. That run is a function
of $(\ell^\circ_0,\dots,\ell^\circ_{i-1})$; let $Q$ be the set of the sites of its first $j-1$ phase-$i$ leases, so
$\lvert Q\rvert\le j-1$. The real run coincides with it until a lucky outcome is observed, and the outcome of a lease is
observed only after the lease is bought, so $J_i\le j-1$ implies $\ell^\circ_i\in Q$. Conditionally on
$(\ell^\circ_0,\dots,\ell^\circ_{i-1})$, $\ell^\circ_i$ is uniform on $m-1$ sites ($m$ for $i=0$), hence
$\Pr[J_i\le j-1]\le(j-1)/(m-1)$.

\textit{Conclusion.} Since $\min(J_i,v-1)=\sum_{j=1}^{v-1}\mathbf 1\{J_i\ge j\}$, \eqref{eq:s-b-search} and
Claim~(iii) give $\Exp[Y_i+F_i]\ge\sum_{j=1}^{v-1}\max\bigl(0,1-(j-1)/(m-1)\bigr)=\Psi_m(v)$. The sets
$\mathcal K_i$ are disjoint, so by~\eqref{eq:s-b-family} every deterministic algorithm has
$\Exp[\ALG]\ge\Phi\btilde\Psi_m(v)+aT$. With Claim~(i), $T=\Phi vD$ and $\btilde=(\rho-1)aD$,
\[
\frac{\Exp[\ALG]}{\max_\omega\OPTsw}\ \ge\ \frac{\Phi\btilde\Psi_m(v)+a\Phi vD}{\Phi\btilde+a\Phi vD}
=\frac{(\rho-1)\Psi_m(v)+v}{\rho-1+v}=\LB_A(v),
\]
and the averaging argument~\eqref{eq:s-b-averaging} gives the oblivious schedule of (c) for every randomized
algorithm.
\end{IEEEproof}

\textit{Consequences of (c).} For $v\le m$, $\Psi_m(v)=(v-1)-(v-1)(v-2)/(2(m-1))$. At $v=m$, $\Psi_m(m)=m/2$ and
\[
\LB_A(m)=\frac{m(\rho+1)}{2(\rho+m-1)}=\frac{\rho+1}{2\rho}\cdot\frac{\rho m}{m+\rho-1},
\]
at least half the limit in (a). If $\rho\ge m$, then $\rho+m-1<2\rho$ and $\LB_A(m)\ge m/4$. If $\rho<m$, take
$v=\lfloor\rho\rfloor+1$, which lies in $[2,m]$; then $\Psi_m(v)\ge(v-1)/2$ because $v-2<m-1$, and $v-1\in(\rho-1,\rho]$,
so the numerator of $\LB_A(v)$ is at least $(\rho-1)^2/2+\rho$ and the denominator at most $2\rho$, which gives
$\LB_A(v)\ge(\rho^2+1)/(4\rho)\ge\rho/4$. Hence $\max_v\LB_A(v)\ge\min(\rho,m)/4$. For fixed $v$, $\Psi_m(v)\to v-1$ as
$m\to\infty$, so $\LB_A(v)\to(\rho(v-1)+1)/(\rho+v-1)$, which tends to $\rho$ as $v\to\infty$; and
$\LB_A(v)\le\rho$ always, since $\Psi_m(v)\le v-1$ and $\rho(\rho-1+v)-(\rho-1)(v-1)-v=\rho^2-1\ge0$. So
$\sup_v\LB_A(v)\to\rho$ as $m\to\infty$.

Both sides of the bound in (c) are exact for every $\Phi\ge1$, and $\LB_A(v)$ does not depend on $\Phi$. If a randomized
algorithm had $\Exp[\ALG(\omega)]\le c\,\OPTsw+b_0$ for every schedule with $c<\LB_A(v)$ and a constant $b_0$, averaging
over the distribution would give $\LB_A(v)(\Phi\btilde+aT)\le c(\Phi\btilde+aT)+b_0$, which fails for large $\Phi$. So
no additive term can replace the factor. With $m\ge\rho$ and $m\ge3$, (c) gives every randomized algorithm a ratio of at
least $\rho/4$ against oblivious lenders under private information, and (a) gives $\rho/2$ against adaptive lenders;
with $m\ge\rho$, the factor $\max(2,\rho)$ of Theorem~\ref{thm:reduction}(d) cannot be avoided in order on these
instances. Whether the product of $\rho$ and $\alphaN$ is necessary is open; on phase-predictable demand the two losses
add (Section~\ref{sec:s-add}). For $m\le2$ the order $\min(\rho,m)$ is a constant, and every ratio is at least $1$.

\textit{Where the assumptions enter.} Per-site coupling makes the lender's announcements end the leases of the optimum
and of the adversary in (a), (b) and Claim~(i). One notice per lease is used in Claim~(iii); under the broader reading
in which a lease in its notice period keeps reporting its site's announcements, a phase-$(i-1)$ lease bought just
before $p_i-\tau$ probes phase $i$, and Claim~(iii) fails for $H\ge2$. The absence of cheap probes is built into the
family, where every lease carries a replica and costs at least $\btilde+aD$, and lenders that always sell are built into
the model, where every purchase succeeds; a refusal would be a public signal.

\subsection{Proof of Theorem~\ref{thm:public}}
\label{sec:s-b-public}

\begin{restated}{Theorem}{thm:public}[Value of public reclaim information]
On the family $\Fam(m,\rho,\tau,H)$:
\textup{(a)} For every schedule $\omega$, adaptive included, RR-renew has $\ALG\le\rho(1+D/T)\OPTsw$ and
$\ALG\le2m\,\OPTsw+aD$; it is deterministic and uses private reclaim information only.
\textup{(b)} Let $\tau\ge1$. Under any reclaim information, public included, and for every $p\in(0, 1)$,
\[
\begin{aligned}
&\liminf_{T\to\infty}\,\sup_{\omega\text{ oblivious}}\frac{\Exp[\ALG(\omega)]}{\OPTsw}\ge\LB_C(p),\\
&\LB_C(p):=\frac{(\rho-1)p+1}{(\rho-1)/\Mmp+1},
\end{aligned}
\]
where $\Mmp$ is the mean of the maximum of $m$ i.i.d.\ geometric variables with parameter $p$.
Hence the ratio is at least $\min(\rho+1, 0.63\log_2 m)/4$, and $\LB_C(p)\to(\rho-1)p+1$ as $m\to\infty$.
\textup{(c)} With public reclaim information, for every oblivious $\omega$ and $T\ge D$, Marking has
$\Exp[\ALG(\omega)]\le(2\hm+1)\OPTsw$, where $\hm$ is the $m$-th harmonic number.
With Theorem~\ref{thm:lower}, the best competitive ratio on the family is $\Theta(\min(\rho,m))$ against adaptive
lenders under either reclaim information and against oblivious lenders under private reclaim information and the
assumptions of Theorem~\ref{thm:lower}(c), and, for
$\tau\ge1$, $\Theta(\min(\rho, 1+\log m))$ against oblivious lenders under public reclaim information.
\end{restated}

\textit{The two policies.} RR-renew holds one lease at a time. It keeps the lease, paying rent past $D$, while it
survives; when the lease dies, it buys the next lease in that slot at the next site in a fixed cyclic order. It is
deterministic and needs only the death of its own lease, which private information reports. Marking (with public
information) works in phases that are a function of $\omega$ alone. The first phase starts at $\bar t_0=0$. In phase
$j$, site $\ell$ is marked at $r_\ell$, the first $r\in R_\ell$ with $r\ge\bar t_j+\tau$; let $\bar t'_j=\max_\ell
r_\ell$ be the last mark and $\bar t_{j+1}=\bar t'_j+H$ the start of the next phase. Phase $j$ is complete if
$\bar t_{j+1}\le T-1$, and $\Phi$ is the number of complete phases. At each phase start, Marking buys a lease at a
uniformly random site. When its current
site is marked and unmarked sites remain, it buys at that slot a lease at a uniformly random unmarked site and releases
the old lease, whether or not the old lease was hit, since it may still be in its guaranteed period. When the last site
is marked, it keeps its current lease until $\bar t_{j+1}$. With public information the platform sees every
announcement, so it can compute the marks and the phases online.

\begin{IEEEproof}[Proof of (a)]
Index the leases of RR-renew by $i=1,\dots,N_A$. Lease $i$ is bought at $s_i=e_{i-1}$ (with $s_1=0$) at site $\ell_i$,
is announced at $r_i$, the first element of $R_{\ell_i}$ at or after $s_i+\tau$, and dies at its end
$e_i=r_i+H\ge s_i+D$. The argument uses only the realized schedule, so it covers adaptive lenders.

\textit{Cost.} Every lease but the last is held at least $D$ slots, and the holding intervals partition $[0,T)$, so
$\ALG\le N_A\btilde+a(T+D)$. Since $s_{i+1}\ge s_i+D$, $s_{N_A}\ge(N_A-1)D$, and $s_{N_A}<T$ gives
$N_A\le\lceil T/D\rceil$.

\textit{The bound in $\rho$.} With $\OPTsw\ge aT$,
$\ALG\le(T/D+1)(\btilde+aD)=\rho a(T+D)\le\rho(1+D/T)\OPTsw$.

\textit{Rounds.} Group the leases into rounds of $m$ consecutive leases; a round visits every site once. Take any
feasible plan $\mathcal P$ for the realized schedule and a complete round whose first purchase is at $s_{\mathrm{first}}$
and whose last death $e_{\mathrm{last}}$ is before $T$. A lease of $\mathcal P$ bought at $s'\le s_{\mathrm{first}}$ at
site $\ell=\ell_i$, for $i$ in the round, is announced no later than $r_i$, because $r_i\in R_\ell$ and
$r_i\ge s_i+\tau\ge s'+\tau$; so it dies by $e_i\le e_{\mathrm{last}}$. Every site occurs in the round, so slot
$e_{\mathrm{last}}$ is covered by a lease of $\mathcal P$ bought in $(s_{\mathrm{first}},e_{\mathrm{last}}]$ or by
fallback. These intervals are disjoint across rounds, and the rounds $0,\dots,\lceil N_A/m\rceil-2$ qualify, since each
is followed by a lease bought before $T$. With $X$ the number of purchases plus fallback slots of $\mathcal P$, this
gives $X\ge\lceil N_A/m\rceil-1$, that is, $N_A\le m(X+1)$.

\textit{The bound in $m$.} Take $\mathcal P$ optimal. By~\eqref{eq:s-b-family}, $\OPTsw\ge\btilde X+aT$ with
$X\ge1$, so $\ALG\le\btilde m(X+1)+a(T+D)\le2m\btilde X+aT+aD\le2m\,\OPTsw+aD$.
\end{IEEEproof}

\begin{IEEEproof}[Proof of (b)]
Let $\tau\ge1$, $U:=\lfloor T/D\rfloor$ steps, and consider the distribution over oblivious schedules in which, at slot
$uD$ for $u=1,\dots,U-1$, each site announces independently with probability $p$, and there are no other
announcements.

\textit{The algorithm.} Use the checkpoints $t_u=uD+H$, $u=0,\dots,U-1$, which lie in $[0,T)$ because $H<D$, and the
purchase windows $I_u=(uD-\tau,(u+1)D-\tau]$, which partition time. A lease bought at $s\in I_u$ has $s\le t_u$ and
$s>t_{u-1}$, so the first checkpoint it can cover is $t_u$. Its commitment end lies in $(uD,(u+1)D]$, so it can first be
announced at step $u+1$; if its site is first hit at step $u+G$, $G\ge1$, it dies at $t_{u+G}$ and covers at most the
$G$ checkpoints $t_u,\dots,t_{u+G-1}$, fewer if released. Because $\tau\ge1$, $s<(u+1)D$, so the steps from $u+1$ on
are in the future when the lease is bought and are independent of everything observed by then, under any reclaim
information: conditionally on the history at purchase, $G$ is geometric with parameter $p$, of mean $1/p$. A fallback
slot covers at most one checkpoint, and every checkpoint must be covered. With $\NL$ leases, covering $G_1,G_2,\dots$
checkpoints, and $\NF$ fallback slots, $\sum_{i\le\NL}G_i+\NF\ge U$. Since the event $\{\NL\ge i\}$ is known when the
$i$-th lease is bought, $\Exp\bigl[\sum_{i\le\NL}G_i\bigr]\le\sum_i\Pr[\NL\ge i]/p=\Exp[\NL]/p$, so
$\Exp[\NL]/p+\Exp[\NF]\ge U$ and $\Exp[\NL+\NF]\ge pU$. By~\eqref{eq:s-b-family}, every deterministic algorithm has
$\Exp[\ALG]\ge\btilde pU+aT$.

\textit{The optimum.} Consider the plan that buys at slot $0$, and at each death of its lease, which happens at a slot
$uD+H$, buys at the site whose first hit after step $u$ is the latest. The new lease has commitment end $(u+1)D$ and
lives until that hit plus $H$. The step of each purchase is a stopping time for the steps, and the hits after it are
fresh, so the numbers of steps between purchases are independent copies of the maximum of $m$ independent geometric
variables with parameter $p$, whose mean is $\Mmp\ge1$. Each lease is held at least $D$ slots, so
$\OPTsw\le\btilde N_O(U)+a(T+D)$, where $N_O(U)$ is the number of purchases, and by the elementary renewal theorem
$\Exp[N_O(U)]/U\to1/\Mmp$.

\textit{Conclusion.} By the averaging argument~\eqref{eq:s-b-averaging}, every randomized algorithm faces a schedule in
the support with
\[
\frac{\Exp[\ALG(\omega)]}{\OPTsw}\ \ge\ \frac{\btilde pU+aT}{\btilde\,\Exp[N_O(U)]+a(T+D)} .
\]
As $T\to\infty$, $U\to\infty$ and $T/U\to D$, and with $\btilde=(\rho-1)aD$ the right side tends to
$((\rho-1)p+1)/((\rho-1)/\Mmp+1)=\LB_C(p)$.

\textit{Consequences.} The maximum $M$ of $m$ geometric variables with parameter $\frac12$ has
$\Pr[M>g]=1-(1-2^{-g})^m\ge1-e^{-m2^{-g}}\ge1-1/e$ for $g\le\log_2m$, so
$M_{m,1/2}=\sum_{g\ge0}\Pr[M>g]\ge(1-1/e)(\lfloor\log_2m\rfloor+1)\ge0.63\log_2m$. Also
$\LB_C(\frac12)=\frac{(\rho+1)/2}{(\rho-1)/M_{m,1/2}+1}\ge\min(\rho+1,M_{m,1/2})/4$: if $M_{m,1/2}\ge\rho-1$ the
denominator is at most $2$, and otherwise it is less than $2(\rho-1)/M_{m,1/2}$. Hence the ratio is at least
$\min(\rho+1,0.63\log_2m)/4$. For fixed $p$, $\Pr[M>g]\to1$ for every $g$ as $m\to\infty$, so $\Mmp\to\infty$ and
$\LB_C(p)\to(\rho-1)p+1$.

\textit{The role of $\tau\ge1$.} With $\tau=0$ and the slot order of the model, a lease bought at a step slot is eligible
for that step, which the algorithm has already observed; under public information it can avoid the sites hit at that
slot, and $\Exp[\NL+\NF]\ge pU$ fails. The model's convention that every revocable contract has $\tau_k$ of at least
one slot provides $\tau\ge1$.
\end{IEEEproof}

\begin{IEEEproof}[Proof of (c)]
\textit{Coverage.} A lease bought at $s\ge\bar t_j$ at a site $x$ that is unmarked at $s$ can be announced only at
some $r\in R_x$ with $r\ge s+\tau\ge\bar t_j+\tau$, so $r\ge r_x$, and it lives at least until $r_x+H>r_x$. At $r_x$
Marking moves at once, so its current lease is alive until it moves. At the last mark $\bar t'_j$, the current site is
among the sites marked at $\bar t'_j$, because it was unmarked just before; either its lease is announced at
$\bar t'_j$ and dies at $\bar t'_j+H=\bar t_{j+1}$, or it is still in its guaranteed period, $s+\tau>\bar t'_j$, and
lives past $s+D>\bar t_{j+1}$. So the client is covered in every slot.

\textit{Cost of Marking.} The holding intervals are disjoint and cover $[0,T)$, and a lease costs at most
$\btilde+aD$ plus $a$ per slot held, so $\ALG\le N_A(\btilde+aD)+aT$ with $N_A$ leases.

\textit{Expected number of leases.} The lender is oblivious, so the marking order is fixed by $\omega$. By induction,
the current site is uniform over the unmarked sites: initially it is uniform over all sites; when $i$ of the $w$
unmarked sites are marked at one slot, the current site is among them with probability $i/w$ and is then placed
uniformly on the remaining unmarked sites, and otherwise it is uniform on them already. Such an event causes a move
with probability $i/w\le\sum_{l=0}^{i-1}1/(w-l)$. Excluding the final event of a phase, which marks every remaining
site and causes no move, these sums telescope to at most $\sum_{w'=2}^{m}1/w'=\hm-1$, so a phase has at most $\hm$
expected leases. At most $\Phi+1$ phases start, so $\Exp[N_A]\le\hm(\Phi+1)$.

\textit{The optimum.} A lease of any plan bought at $s\le\bar t_j$ at site $\ell$ is announced no later than $r_\ell$,
because $r_\ell\in R_\ell$ and $r_\ell\ge\bar t_j+\tau\ge s+\tau$; it dies by $r_\ell+H\le\bar t_{j+1}$. So in each
complete phase the optimum buys a lease in $(\bar t_j,\bar t_{j+1}]$ or falls back at $\bar t_{j+1}$. These intervals
are disjoint, and by~\eqref{eq:s-b-family}, $\OPTsw\ge\Phi\btilde+aT$. Each phase lasts at least $\tau+H=D$ slots, so
$T\ge\Phi D$ and $\OPTsw\ge\Phi(\btilde+aD)$; and $\OPTsw\ge\btilde+aD$ because $T\ge D$ and some lease or $T$ fallback
slots are needed.

\textit{Combination.}
$\Exp[\ALG]\le\hm(\Phi+1)(\btilde+aD)+aT\le\hm\bigl(\OPTsw+\OPTsw\bigr)+\OPTsw=(2\hm+1)\OPTsw$.
\end{IEEEproof}

\textit{The order on the family.} Write $c_T$ for the worst ratio $\Exp[\ALG]/\OPTsw$ of an algorithm over the lenders
of a class at horizon $T$, and compare algorithms by $\limsup_{T\to\infty}c_T$. Upper bounds: RR-renew has
$c_T\le\min(\rho(1+D/T),2m+D/T)\le(1+D/T)\min(\rho,2m)$ against every lender under either reclaim information, by (a)
and $aD/\OPTsw\le D/T$. With public information against oblivious lenders, run Marking if $2\hm+1<\rho$ and RR-renew
otherwise; then $c_T\le(1+D/T)\min(\rho,2\hm+1)$, and $2\hm+1\le3+2\ln m\le3(1+\ln m)$. Lower bounds: against adaptive
lenders under either reclaim information, Theorem~\ref{thm:lower}(a), whose proof needs only $q\ge\btilde+a$ and holds
for every $m\ge1$, gives $c_T\ge\LB_T\to\rho m/(m+\rho-1)\ge\min(\rho,m)/2$, since $m+\rho-1\le2\max(\rho,m)$. Against
oblivious lenders under private information, Theorem~\ref{thm:lower}(c) gives $\min(\rho,m)/4$ for $m\ge3$ at the
horizons that are multiples of $vD$, and for $m\le2$, $\min(\rho,m)\le2\le2c_T$. Against oblivious lenders under public
information with $\tau\ge1$, (b) and $c_T\ge1$ give
$\limsup c_T\ge\max\bigl(1,\min(\rho+1,0.63\log_2m)/4\bigr)\ge\min(\rho,1+\log_2m)/13$, because for $m\ge2$,
$0.63\log_2m\ge0.315(1+\log_2m)$, and for $m=1$ the right side is at most $1$. So the best ratio is
$\Theta(\min(\rho,m))$ in the first two cases and $\Theta(\min(\rho,1+\log m))$ in the third, and against oblivious
lenders a public reclaim signal is worth a factor $\Theta(\min(\rho,m)/\min(\rho,1+\log m))$ on the family.

\textit{Numerical results on the family.} We conjecture that RR-renew is asymptotically exactly
$\rho m/(m+\rho-1)$-competitive on the family, an optimal deterministic algorithm against adaptive lenders; this is
verified numerically, as an adversarial local search at a horizon of \val{sb.coa.local.T} slots finds ratios at most
\val{sb.coa.local.excess} above $\rho m/(m+\rho-1)$, and an exhaustive search of small settings at horizons of at most
\val{sb.coa.exh.T} slots at most \val{sb.coa.exh.excess} above it, consistent with the factor $1+D/T$ of (a). In small
games on the family ($D=1$, $m\le3$, $T\le6$) solved exactly by a sequence-form LP, the randomized value against
oblivious lenders lies between \val{sb.o1g.ratio.lo} and \val{sb.o1g.ratio.hi} times the deterministic value. Public
information is never worse than private: public observations determine private ones, so a private-information
algorithm can run under public information.

\begin{suppconjecture}[General core]\label{conj:s-core-upper}
On the multi-site core, against $\OPTsw$, some online algorithm is $O(\min(\rho,m))$-competitive times a polylogarithmic
covering factor under private reclaim information, and some online algorithm is $O(\min(\rho,1+\log m))$-competitive
times a polylogarithmic covering factor against oblivious lenders under public reclaim information.
\end{suppconjecture}

On the core only the bound $\max(2,\rho)\,\alphaN$ of Theorem~\ref{thm:reduction}(d) is proven, and on
phase-predictable demand the additive bound of Proposition~\ref{prop:s-add-upper}.

\subsection{Insurance and Sharing Are Necessary}
\label{sec:s-b-necessary}

Two propositions motivate the protected contracts of the model and its single platform: without protected contracts
even an offline plan can pay a factor that grows with $\rho$ (Proposition~\ref{prop:insurance}), and siloed borrowers
can pay $b$ times the shared optimum, which a platform acting for many borrowers avoids
(Proposition~\ref{prop:sharing}).

\begin{suppproposition}[Insurance is necessary]\label{prop:insurance}
On the multi-site core, consider one site, one always-active client, a revocable contract $(\tau_1,H_1,a_1)$ with
$\rho_1=1+\btilde/(a_1D_1)$ and $C_1=\btilde+a_1D_1$, a protected contract $(\tau_2=T, 0,a_2)$, a fallback price
$q\ge C_1/D_1$ and an oblivious lender that announces in every slot. Every algorithm that buys only revocable leases,
even offline, pays at least $(T/D_1)C_1$, while $\OPT\le\btilde+a_2T$; the ratio tends to $a_1\rho_1/a_2$ as
$T\to\infty$. On the same instance A2 stays within $\alphaN\OPTeager$ (Theorem~\ref{thm:reduction}(d)), which does not
depend on $\rho_1$.
\end{suppproposition}

\begin{IEEEproof}
Both contracts carry the loading cost $\btilde$, and $D_1=\tau_1+H_1$. The lender announces in every slot, so it is the
eager lender $\omega_{\mathrm{all}}$, and a revocable lease bought at $s$ is announced at $s+\tau_1$ and lives at most
on $[s,s+D_1)$. Let a plan that buys only revocable leases buy $\NL$ of them and fall back in $\NF$ slots. Every slot is
covered, so $\NL D_1+\NF\ge T$, and with $q\ge C_1/D_1$ the plan pays at least
$\NL C_1+q\NF\ge(C_1/D_1)(\NL D_1+\NF)\ge(T/D_1)C_1$. This holds for every such plan, offline included. The protected
lease bought at slot $0$ has guaranteed period $\tau_2=T$, so it is never announced within the horizon; it serves every
slot at cost $\btilde+a_2D_2=\btilde+a_2T$, so $\OPT\le\btilde+a_2T$. With $\btilde=(\rho_1-1)a_1D_1$,
\[
\frac{(T/D_1)(\btilde+a_1D_1)}{\btilde+a_2T}\ \xrightarrow{T\to\infty}\ \frac{\btilde+a_1D_1}{a_2D_1}=
\frac{a_1\rho_1}{a_2}.
\]
Since the lender is $\omega_{\mathrm{all}}$, $\OPT=\OPTeager$ on this instance, and Theorem~\ref{thm:reduction}(d)
gives A2 the ratio $\alphaN$, which does not depend on $\rho_1$. Both hypotheses are needed: with $q<C_1/D_1$ falling
back in every slot costs less than $(T/D_1)C_1$, and with $\tau_2>T$ the protected lease prepays beyond the horizon,
so the bound on $\OPT$ fails (checked numerically; Supplement~\ref{sec:s-v-programs}).
\end{IEEEproof}

A planning rule that ignores notice loses in a similar way, against the same lender. This remark compares with an
artificial class of algorithms, so it is not a lower bound for all algorithms.

\begin{suppproposition}[Algorithms that ignore notice]\label{prop:s-notice-oblivious}
Call an algorithm notice-oblivious if it relies on a lease of contract $k$ bought at $s$ only during $[s,s+\tau_k)$,
that is, it plans as if $H_k=0$. On one site with one always-active client, $\delta=0$, one contract $(\tau,H,a)$ with
$\tau\ge1$ and $C=\btilde+aD$, $q\ge C/\tau$ and the lender $\omega_{\mathrm{all}}$, every notice-oblivious algorithm
pays at least $(T/\tau)C$, while $(T/D)C\le\OPTeager\le\lceil T/D\rceil C$; the ratio of the best notice-oblivious
algorithm to $\OPTeager$ tends to $D/\tau=1+H/\tau$ as $T\to\infty$.
\end{suppproposition}

\begin{IEEEproof}
A notice-oblivious plan covers each slot by a lease bought in the $\tau$ slots before it, or by fallback. With $\NL$
leases and $\NF$ fallback slots, $\NL\tau+\NF\ge T$, and the cost is at least
$\NL C+q\NF\ge(C/\tau)(\NL\tau+\NF)\ge(T/\tau)C$. Buying a lease every $\tau$ slots attains $\lceil T/\tau\rceil C$.
Under $\omega_{\mathrm{all}}$ leases bought at $0,D,2D,\dots$ live exactly $D$ slots each and cover the horizon at cost
$\lceil T/D\rceil C$, and $\OPTeager\ge\LPtr\ge(T/D)C$ by Lemma~\ref{lem:s-lptr}, whose argument needs only
$q\ge C/D$, implied by $q\ge C/\tau$. So the best notice-oblivious ratio lies between $(T/\tau)/\lceil T/D\rceil$ and
$\lceil T/\tau\rceil/(T/D)$, and both tend to $D/\tau$.
\end{IEEEproof}

\begin{suppproposition}[Sharing is necessary]\label{prop:sharing}
On the multi-site core:
\textup{(a)} Let $b$ borrowers each own one always-active client of the same LLM, co-located at one site with zero
routing cost, with one protected contract $(T, 0,a)$ and $qT\ge\btilde+aT$. Every siloed plan, in
which each borrower's requests are served only by leases bought for that borrower, costs at least
$b(\btilde+aT)=b\cdot\OPT$, even offline.
\textup{(b)} On every instance with $b$ borrowers, the siloed optimum is at most $b$ times the shared optimum.
\end{suppproposition}

\begin{IEEEproof}
\textit{(a)} The protected contract is $(T, 0,a)$, as stated: a lease is never announced within the horizon and costs
at least $\btilde+aT$, its prepaid window. A plan for one borrower that buys at
least one lease therefore costs at least $\btilde+aT$, and a plan that buys none falls back in all $T$ slots, at cost
$qT\ge\btilde+aT$. In a siloed plan each borrower's client is served only by leases bought for that borrower or by
fallback, so each of the $b$ borrowers pays at least $\btilde+aT$, and the siloed plan costs at least
$b(\btilde+aT)$, offline as well; buying one lease per borrower at slot $0$ attains it. A shared plan pays at least
$\btilde+aT$ by the same argument, and one lease bought at slot $0$ serves all $b$ co-located clients, since replicas
are uncapacitated and routing is free; so $\OPT=\btilde+aT$ and the best siloed plan costs $b\cdot\OPT$. Without
$qT\ge\btilde+aT$, falling back for every client is optimal in both cases and the ratio is $1$.

\textit{(b)} Fix an instance with $b$ borrowers and a schedule $\omega$ (for an adaptive lender, the realized one), and
take an optimal shared plan $\mathcal P$ for $(\sigma,\omega)$. For each borrower $i$, let $\mathcal P_i$ buy a copy of
every lease of $\mathcal P$, of the same type, at the same site and slot, released at the same slot, and route each
request of borrower $i$ exactly as $\mathcal P$ does, to the copy of the lease that $\mathcal P$ uses or to fallback.
The copies can be bought because the multi-site core has no site capacities. A copy bought at $s$ at site $\ell$ under
contract $k$ is announced at the first $r\in R_\ell$ with $r\ge s+\tau_k$, the same slot as the original, so it lives
exactly as long, and every request of borrower $i$ meets a live replica wherever $\mathcal P$ routes it. The plans
$\mathcal P_i$ together form a siloed plan. Its lease cost is $b$ times that of $\mathcal P$, and its routing and
fallback costs add up to those of $\mathcal P$, so it costs at most $b\cdot\mathrm{cost}(\mathcal P)$. Hence the siloed
optimum is at most $b$ times the shared optimum, under every schedule, and in particular for $\OPTeager$. The instance
of (a) attains the factor. The argument needs unlimited supply: under site capacities the copies may not be available.
\end{IEEEproof}

\subsection{Special Cases of the Multi-Site Core}
\label{sec:s-b-embeddings}

Section~\ref{sec:model} uses that the multi-site core contains three classical problems, so that their lower bounds
apply. In each case the fallback must be priced high enough to be dominated, and the prices $a_{\ell k}=0$ must be
allowed, as the multi-site core allows.

\begin{suppproposition}[Embeddings]\label{prop:s-embeddings}
On the multi-site core under the eager lender $\omega_{\mathrm{all}}$, so against $\OPTeager$:
\textup{(i)} with $m=n=1$, $\delta=0$, $K$ contracts with $H_k=0$ and $q\ge\min_kC_k$, where $C_k$ is the up-front
cost of contract $k$, every parking-permit instance with permit lengths $D_k$ and costs $C_k$ is an instance of the
core;
\textup{(ii)} with $K=1$, $\tau_1\ge T$, $a_{\ell1}=0$, metric routing costs $\delta$, every client active in exactly
one slot and $q\ge\max_c\min_\ell(\btilde_\ell+\delta_{c\ell})$ or $q=\infty$, where $\btilde_\ell$ is the loading cost
at $\ell$, every instance of online facility location with opening costs $\btilde_\ell$ is an instance of the core;
\textup{(iii)} as in (ii) with $\delta\in\{0,\infty\}$, every instance of online weighted set cover is an instance of
the core, with the sites as sets of weight $\btilde_\ell$ and the clients as elements.
In each case every online algorithm for the multi-site core gives an online algorithm for the special problem whose cost is
no larger on every instance of it, and the offline optima are equal; so every lower bound on the competitive ratio of the
special problem holds for the multi-site core against $\OPTeager$.
\end{suppproposition}

\begin{IEEEproof}
\textit{The fallback.} In each case a fallback can be replaced, online and at no higher cost, by a purchase at the same
slot: in (i) of the cheapest lease, at cost $\min_kC_k\le q$; in (ii) and (iii) of a lease at a site $\ell$ that
minimizes $\btilde_\ell+\delta_{c\ell}$ (in (iii) among the sites with $\delta_{c\ell}=0$), with the request routed
there, at cost at most $q$. A plan without fallback is a solution of the special problem, so this replacement maps every
online algorithm and every plan of the core to one of the special problem at no higher cost, and every solution of the
special problem is a core plan; hence the optima are equal.

\textit{(i) Parking permit.} With $H_k=0$, a lease of contract $k$ bought at $s$ is announced at $s+\tau_k$ under
$\omega_{\mathrm{all}}$ and dies at $s+D_k$: it is a permit valid on $[s,s+D_k)$ at cost $C_k$, and the client's active
slots are the driving days, each of which must be covered. Any permit lengths $D_k$ and costs $C_k$ arise, for example
with $\tau_k=D_k$ and any split of $C_k$ into a nonnegative loading cost and rent.

\textit{(ii) Online facility location.} With $\tau_1\ge T$, a lease is never announced within the horizon, so it stays
live until $T$; with rent $0$ it costs its loading cost $\btilde_\ell$ once. It is an open facility at $\ell$. Each
client is active in one slot, its arrival, and its request is routed at that slot to a live replica at cost
$\delta_{c\ell}$: it is assigned to an open facility at its distance. Any metric, opening costs and arrival order arise.

\textit{(iii) Online weighted set cover.} With $\delta\in\{0,\infty\}$, a client can be served at $\ell$ exactly when
$\delta_{c\ell}=0$, that is, when the set $\ell$ contains the element $c$; a lease opens the set at weight $\btilde_\ell$
for the rest of the horizon, and each arriving element must be covered by an open set.
\end{IEEEproof}

The inherited lower bounds are, for parking permit, $\Omega(K)$ for deterministic and $\Omega(\log K)$ for randomized
algorithms~\cite[Thms.~3.2, 5.6]{supp-meyerson2005parking}; for online facility location, $\Omega(\log n/\log\log n)$ for
randomized algorithms against an oblivious adversary~\cite[Thm.~1]{supp-fotakis2008competitive}; and for online set cover, the
bounds reported in~\cite{supp-markarian2023online}.

\providecommand{\LPtr}{\mathrm{LP}_{\mathrm{tr}}}
\providecommand{\LPal}{\mathrm{LP}_{\mathrm{al}}}
\providecommand{\Fct}{\mathcal F_{ct}}
\providecommand{\lhs}{\mathrm{lhs}}
\providecommand{\Dmax}{D_{\max}}

\subsection{A Polynomial Fractional Step and Unknown Request Bounds}
\label{sec:s-alg-poly}

The loop of A2 in Section~\ref{sec:s-b-reduction} raises, on each request, the most violated constraint
of~\eqref{eq:s-b-P} until that constraint holds, and the only bound proven on its number of iterations per request
is $2^{\lvert\Fct\rvert}$. This subsection
shows that Theorem~\ref{thm:reduction}(d) holds for every raise in a class that contains the loop
(Proposition~\ref{prop:s-alg-admissible}), gives a raise in the class that processes a request with $O((mK)^2)$
operations and one root of a convex function of one variable (Proposition~\ref{prop:s-alg-tied}), and replaces the
a-priori bound $N$ of the rounding by a bound on the requests in one guaranteed window, or by no bound at all
(Proposition~\ref{prop:s-alg-requests}).

\textit{Admissible raises.} Fix a request $(c,t)$ after A2's initialization in Section~\ref{sec:s-b-reduction}. For
$A\subseteq\Fct$ let
\[
\lhs_A:=\sum_{F\in A}x_F+\sum_{F\in\Fct\setminus A}y_{ctF}+f_{ct}
\]
be the left side of the $A$-constraint of $(c,t)$ in~\eqref{eq:s-b-P}. A variable $v$ lies in this constraint, written
$v\in A$, if $v=x_F$ with $F\in A$, $v=y_{ctF}$ with $F\notin A$, or $v=f_{ct}$; so every constraint of $(c,t)$ has
exactly $\lvert\Fct\rvert+1\le d$ variables. Put
\[
\lhs^\ast_{ct}:=\sum_{F\in\Fct}\min(x_F,y_{ctF})+f_{ct}=\min_{A\subseteq\Fct}\lhs_A ,
\]
the minimum being attained at $A=\{F:x_F\le y_{ctF}\}$; every constraint of $(c,t)$ holds if and only if
$\lhs^\ast_{ct}\ge1$. A raise rule processes $(c,t)$ in pieces while $\lhs^\ast_{ct}<1$. A piece fixes weights
$\pi_A\ge0$ on the subsets $A\subseteq\Fct$ with $\sum_A\pi_A=1$ and runs a parameter $\zeta$ from $\zeta_0$ to
$\zeta_1$: each dual $Y_{ct,A}$ rises at rate $dY_{ct,A}/d\zeta=\pi_A$, each variable $v$ of the constraints of
$(c,t)$ follows
\begin{equation}\label{eq:s-alg-rate}
\frac{dv}{d\zeta}=\frac{(v+1/d)\,\pi_v}{c_v},\qquad\pi_v:=\sum_{A\ni v}\pi_A ,
\end{equation}
read as $dv/d\zeta=0$ when $\pi_v=0$, and every other variable stays. The rule is admissible if it meets three
conditions: (I) the weights of a piece and its end are a function of $(c,t)$, the costs and the current values of the
variables; (II) every constraint with $\pi_A>0$ is violated, $\lhs_A<1$, for all $\zeta\in[\zeta_0,\zeta_1)$; and
(III) $\lhs^\ast_{ct}\ge1$ after finitely many pieces. The loop of Section~\ref{sec:s-b-reduction} is admissible: an
iteration is a piece with $\pi_A=1$ on $A=\{F:x_F\le y_{ctF}\}$, so $\pi_v=1$ exactly for $v\in V$
and~\eqref{eq:s-alg-rate} is its update; its constraint is violated until the iteration ends with that constraint
holding with equality; and there are at most $2^{\lvert\Fct\rvert}$ iterations.

\begin{suppproposition}[Theorem~\ref{thm:reduction}(d) for every admissible raise]\label{prop:s-alg-admissible}
On the multi-site core, let A2 process each request with an admissible raise rule in place of its loop, with its
initialization and its rounding unchanged. Then:
\textup{(i)} every variable stays in $[0,1]$, and every variable $v$ with $c_v>0$ satisfies
$v+1/d=\frac1d\exp(Y_v/c_v)$ at all times, where $Y_v$ is the total dual raised so far on the constraints that
contain $v$;
\textup{(ii)} the fractional solution costs at most $2\ln(mK+2)\,\LPal\le4\ln(mK+2)\,\OPTeager(\sigma)$;
\textup{(iii)} the integral bound of Theorem~\ref{thm:reduction}(d) holds: if the demand is oblivious and $N\ge2$ is
known in advance, then $\Exp[\ALG]\le\alphaN\OPTeager(\sigma)\le\max(2,\rho)\,\alphaN\OPTsw$ for every lender,
adaptive included.
\end{suppproposition}

\begin{IEEEproof}
\textit{(i)} By~\eqref{eq:s-alg-rate} no variable decreases. Every variable starts at $0$, or at $1$ by the
initialization of a request: $y_{ctF}$ if $\delta_{c\ell_F}=0$, $f_{ct}$ if $q=0$, and $x_F$ if $C_F=0$, at the first
request with $F$ among its candidates. If $\pi_v>0$ during a piece, then $v$ lies in a constraint with $\pi_A>0$,
which has $\lhs_A<1$ on $[\zeta_0,\zeta_1)$ by condition (II); its terms are nonnegative, so $v<1$ there, and
$v\le1$ at $\zeta_1$ by continuity. So every variable stays in $[0,1]$, and a variable equal to $1$ has $\pi_v=0$
and stays. After the initialization of $(c,t)$, every variable of cost $0$ that lies in a constraint of $(c,t)$
equals $1$: $y_{ctF}$ with $\delta_{c\ell_F}=0$, $x_F$ with $C_F=0$ and $F\in\Fct$, and $f_{ct}$ if $q=0$. Hence every
variable
with $\pi_v>0$ has $c_v>0$, so~\eqref{eq:s-alg-rate} is defined, and a variable of cost $0$ lies in no constraint
with $\pi_A>0$ and has $Y_v=0$. Now let $c_v>0$. Then $v=0$ and $Y_v=0$ before the first request whose constraints
contain $v$. During a piece, the duals of the constraints that contain $v$ rise at total rate $\pi_v$, so
$dY_v/d\zeta=\pi_v$ and, by~\eqref{eq:s-alg-rate}, $d\ln(v+1/d)/d\zeta=\pi_v/c_v$. Outside the pieces of the requests
whose constraints contain $v$, neither $v$ nor $Y_v$ changes. Hence $\ln(v+1/d)-Y_v/c_v$ stays equal to its initial
value $\ln(1/d)$.

\textit{(ii)} While a piece runs, the fractional cost $P$ rises at rate
\[
\sum_vc_v\frac{dv}{d\zeta}=\sum_v\Bigl(v+\frac1d\Bigr)\pi_v=\sum_A\pi_A\sum_{v\in A}\Bigl(v+\frac1d\Bigr)
=\sum_A\pi_A\Bigl(\lhs_A+\frac{\lvert\Fct\rvert+1}{d}\Bigr)<2 ,
\]
by condition (II), $\sum_A\pi_A=1$ and $\lvert\Fct\rvert+1\le mK+1=d$, while the dual objective $\sum Y$ rises at
rate $\sum_A\pi_A=1$. The initialization costs nothing, so $P\le2\sum Y$. By (i), $Y_v=c_v\ln(1+dv)\le c_v\ln(1+d)$ if
$c_v>0$, and $Y_v=0$ if $c_v=0$; so $Y/\ln(1+d)$ satisfies every constraint $\sum_{(ct,A)\ni v}Y_{ct,A}\le c_v$ of the
dual of~\eqref{eq:s-b-P}. The optimum of~\eqref{eq:s-b-P} is $\LPal$, so weak duality gives
$\sum Y\le\ln(1+d)\,\LPal$, and with $1+d=mK+2$ and Lemmas~\ref{lem:s-align} and~\ref{lem:s-lptr}(i),
\[
P\ \le\ 2\ln(mK+2)\,\LPal\ \le\ 4\ln(mK+2)\,\LPtr\ \le\ 4\ln(mK+2)\,\OPTeager(\sigma).
\]

\textit{(iii)} The proof of the integral bound in Section~\ref{sec:s-b-reduction} uses the fractional step only
through five facts: the final values satisfy $x_F\le1$; $x_F$ rises only while a request with $F$ among its
candidates is processed, that is, at a slot of $F$'s window; after the step of $(c,t)$,
$\sum_{F\in\Fct}\min(x_F,y_{ctF})+f_{ct}\ge1$; under oblivious demand the fractional run is a function of $\sigma$
alone and is independent of the thresholds; and the bound on $P$. These are, in order, part (i), the fact that $x_F$
lies only in the constraints of the requests with $F$ among their candidates, conditions (III) and (I), and part
(ii). The rounding, the integral bound, the paragraph on any lender and the factor $2$ of
Section~\ref{sec:s-b-reduction} then hold as written there.
\end{IEEEproof}

\textit{The tied raise.} On request $(c,t)$, while $\lhs^\ast_{ct}<1$, the tied raise splits the candidates into
\[
\mathcal F^<:=\{F\in\Fct:x_F<y_{ctF}\},\qquad\mathcal F^>:=\{F\in\Fct:x_F>y_{ctF}\},\qquad
\mathcal F^=:=\{F\in\Fct:x_F=y_{ctF}\},
\]
and gives each tied column $F\in\mathcal F^=$ the share $\lambda_F:=C_F/(C_F+\delta_{c\ell_F})$; a tied column has
$x_F=y_{ctF}\le\lhs^\ast_{ct}<1$, so neither of its costs is $0$ (a variable of cost $0$ equals $1$ after the
initialization) and $0<\lambda_F<1$. Likewise $x_F<y_{ctF}\le1$ on $\mathcal F^<$ and $y_{ctF}<x_F\le1$ on
$\mathcal F^>$, as every variable lies in $[0,1]$ (Proposition~\ref{prop:s-alg-admissible}(i), with part (a) below
applied piece by piece), so $C_F>0$ on $\mathcal F^<$ and $\delta_{c\ell_F}>0$ on $\mathcal F^>$. A piece raises
the constraints
\[
A(u):=\mathcal F^<\cup\{F\in\mathcal F^=:u<\lambda_F\},\qquad u\in[0,1),
\]
with $\pi_A$ the length of $\{u\in[0,1):A(u)=A\}$, so at most $\lvert\mathcal F^=\rvert+1$ constraints carry weight;
the piece ends at the first $\zeta$ at which $\lhs^\ast_{ct}=1$ or the split changes, and the next piece recomputes the
split. Then $\pi_{x_F}$ is $1$ on $\mathcal F^<$, $\lambda_F$ on $\mathcal F^=$ and $0$ on $\mathcal F^>$,
$\pi_{y_{ctF}}=1-\pi_{x_F}$ and $\pi_{f_{ct}}=1$, and~\eqref{eq:s-alg-rate} raises $x_F$ on $\mathcal F^<$ at rate
$(x_F+1/d)/C_F$, $y_{ctF}$ on $\mathcal F^>$ at rate $(y_{ctF}+1/d)/\delta_{c\ell_F}$, $f_{ct}$ at rate
$(f_{ct}+1/d)/q$, and both variables of a tied column at the common rate $(x_F+1/d)/(C_F+\delta_{c\ell_F})$, since
$\lambda_F/C_F=1/(C_F+\delta_{c\ell_F})=(1-\lambda_F)/\delta_{c\ell_F}$. The tied raise thus raises the smaller variable
of every column, and a tied pair as one variable of cost $C_F+\delta_{c\ell_F}$.

\begin{suppproposition}[Tied raise]\label{prop:s-alg-tied}
On the multi-site core, on every request $(c,t)$:
\textup{(a)} while a piece of the tied raise runs, every constraint with $\pi_A>0$ has $\lhs_A=\lhs^\ast_{ct}<1$, so
the tied raise raises only most violated constraints, all violated by the same value, and it is admissible;
\textup{(b)} every column with $\delta_{c\ell_F}>0$ has $y_{ctF}\le x_F$ throughout, $\mathcal F^<$ does not change,
no column leaves $\mathcal F^=$, and the request ends after at most $\lvert\mathcal F^>\rvert+1\le\lvert\Fct\rvert+1$
pieces, with $\mathcal F^>$ taken at its start; every variable $v$ with $c_v>0$ keeps $v+1/d=\frac1d\exp(Y_v/c_v)$,
and Theorem~\ref{thm:reduction}(d), with its fractional bound and its rounding, holds for A2 with the tied raise;
\textup{(c)} counting arithmetic operations, comparisons, $\exp$ and $\ln$ as one operation each, the fractional step
of the request takes
$O(\lvert\Fct\rvert^2)\subseteq O((mK)^2)$ operations and the solution of one equation $\lhs^\ast_{ct}(\zeta)=1$, in
which $\lhs^\ast_{ct}$, as a function of $\zeta$ in the last piece, is a constant plus positive multiples of at most
$\lvert\Fct\rvert+1$ increasing exponentials, so strictly increasing and convex, on an interval of length at most
$q\ln(mK+2)$, known in closed form, at whose ends $\lhs^\ast_{ct}-1$ is negative and nonnegative.
\end{suppproposition}

\begin{IEEEproof}
\textit{(a)} For $A=A(u)$, $\mathcal F^<\subseteq A$ and $\mathcal F^>\cap A=\emptyset$, so
\[
\lhs_A=\sum_{F\in\mathcal F^<}x_F+\sum_{F\in\mathcal F^=\cap A}x_F+\sum_{F\in\mathcal F^=\setminus A}y_{ctF}
+\sum_{F\in\mathcal F^>}y_{ctF}+f_{ct}=\lhs^\ast_{ct},
\]
because $x_F$ is the smaller variable on $\mathcal F^<\cup\mathcal F^=$ and $y_{ctF}$ on $\mathcal F^>\cup\mathcal F^=$.
During a piece the two variables of a tied column follow the same equation from the same value, so they stay equal,
and, as the variables are continuous in $\zeta$, the strict inequalities that define $\mathcal F^<$ and
$\mathcal F^>$ hold until the first $\zeta$, if any, at which a column of $\mathcal F^<\cup\mathcal F^>$ ties. So the
split stays the one fixed at $\zeta_0$ on $[\zeta_0,\zeta_1)$, where $\zeta_1$ is the least of that $\zeta$ and the
first $\zeta$ with $\lhs^\ast_{ct}=1$. It is finite: $\pi_{f_{ct}}=1$, so $f_{ct}$ follows
$df_{ct}/d\zeta=(f_{ct}+1/d)/q$ and reaches $1$, and with it $\lhs^\ast_{ct}$, by $\zeta_0+q\ln(1+d)$ unless the piece
ends earlier. On $[\zeta_0,\zeta_1)$ every constraint with weight thus has $\lhs_A=\lhs^\ast_{ct}<1$, which is
condition (II). Condition (I) holds because the split and the shares are functions of the current values and the
costs, and condition (III) follows from (b).

\textit{(b)} Write $\delta_F:=\delta_{c\ell_F}$. Let $\delta_F>0$. The initialization sets $y_{ctF}=0\le x_F$. During
a piece $y_{ctF}$ moves only if $F\in\mathcal F^>$, where $x_F$ stays and the piece ends at the latest when
$y_{ctF}$ reaches $x_F$, or if $F\in\mathcal F^=$, where the two stay equal by (a). So $y_{ctF}\le x_F$ throughout,
and $F$ is never in $\mathcal F^<$. Once tied, $F$ stays tied: within a piece by (a), and a new piece recomputes the
split from equal values. Let $\delta_F=0$. Then $y_{ctF}=1$ and $x_F=\min(x_F,y_{ctF})\le\lhs^\ast_{ct}<1$ while the
request runs, so $F\in\mathcal F^<$ throughout. Hence $\mathcal F^<$ does not change during the request,
$\mathcal F^=$ only grows, and every change of the split moves columns from $\mathcal F^>$ to $\mathcal F^=$. A piece
ends with $\lhs^\ast_{ct}=1$, which ends the request, or with such a move, and a column moves at most once; so there are
at most $\lvert\mathcal F^>\rvert+1$ pieces. By (a) the tied raise is admissible, and
Proposition~\ref{prop:s-alg-admissible} gives the invariant, the fractional bound and the integral bound.

\textit{(c)} In a piece that starts at $\zeta_0$ the weights are constant, so by~\eqref{eq:s-alg-rate} every moving
variable has the closed form $v(\zeta)=(v(\zeta_0)+1/d)\,e^{(\zeta-\zeta_0)/\bar c_v}-1/d$, where the effective cost
$\bar c_v$ is $C_F$ for $x_F$ on $\mathcal F^<$, $\delta_F$ for $y_{ctF}$ on $\mathcal F^>$, $C_F+\delta_F$ for both
variables on $\mathcal F^=$, and $q$ for $f_{ct}$. The smaller variable of each column is one of the moving variables,
so with $w_F:=\min(x_F,y_{ctF})$ at $\zeta_0$ and $\bar c_F$ its effective cost, put, for all $\zeta\ge\zeta_0$,
\[
\overline{\lhs}(\zeta):=\sum_{F\in\Fct}\Bigl[\Bigl(w_F+\frac1d\Bigr)e^{(\zeta-\zeta_0)/\bar c_F}-\frac1d\Bigr]
+\Bigl(f_{ct}(\zeta_0)+\frac1d\Bigr)e^{(\zeta-\zeta_0)/q}-\frac1d ,
\]
a constant plus positive multiples of increasing exponentials, which is strictly increasing and convex. Under the
weights of the piece, $\lhs^\ast_{ct}=\overline{\lhs}$ as long as no column of $\mathcal F^<\cup\mathcal F^>$ ties. A column
$F\in\mathcal F^>$ ties at $\zeta_0+\Delta_F$ with $\Delta_F:=\delta_F\ln\bigl((x_F+1/d)/(y_{ctF}(\zeta_0)+1/d)\bigr)$,
in closed form, as $x_F$ stays meanwhile; a column of $\mathcal F^<$ has $y_{ctF}=1$ by (b), so it can tie only
where its own term, and with it $\overline{\lhs}$, reaches $1$. $f_{ct}$ alone reaches $1$ at $\zeta_0+\Delta_f$ with
$\Delta_f:=q\ln\bigl((1+1/d)/(f_{ct}(\zeta_0)+1/d)\bigr)\le q\ln(1+d)$, so $\overline{\lhs}(\zeta_0+\Delta_f)\ge1$, the
other terms of $\overline{\lhs}$ being nonnegative. Let $\Delta$ be the least of $\Delta_f$ and the $\Delta_F$ for
$F\in\mathcal F^>$. If $\overline{\lhs}(\zeta_0+\Delta)<1$, then $\Delta<\Delta_f$, $\lhs^\ast_{ct}=\overline{\lhs}<1$ on
$[\zeta_0,\zeta_0+\Delta]$, and the piece ends at $\zeta_0+\Delta$ by a tie; it takes $O(\lvert\Fct\rvert)$
operations: the split, the $\Delta_F$, their minimum, one evaluation of $\overline{\lhs}$ and the new values. Otherwise
$\overline{\lhs}(\zeta_0)<1\le\overline{\lhs}(\zeta_0+\Delta)$, and the request ends in this piece at the solution of
$\overline{\lhs}(\zeta)=1$ in $(\zeta_0,\zeta_0+\Delta]$, an interval of length at most $q\ln(1+d)=q\ln(mK+2)$, before
which no column ties, followed by $O(\lvert\Fct\rvert)$ operations for the final values. With the
initialization, which takes $O(\lvert\Fct\rvert)$ operations, and at most $\lvert\Fct\rvert+1$ pieces by (b), the
request takes $O(\lvert\Fct\rvert^2)$ operations and one such solution, and $\lvert\Fct\rvert\le mK$.
\end{IEEEproof}

The primal-dual evaluated in Section~\ref{sec:evaluation} runs A2's multiplicative loop of
Section~\ref{sec:s-b-reduction} with a numerical termination tolerance and an iteration cap per request. When $S$
follows $\FB$, Theorem~\ref{thm:additive}'s bound does not depend on the primal-dual, which enters it only through the
online condition $C_{\FB}(t)\le\gamma'C_{\PD}(t)$, with $C_{\FB}(0)\le C_{\PD}(0)$ at slot $0$, under which $S$ follows
$\FB$ (Section~\ref{sec:sublet-guarantees}).

\textit{Request bounds.} The rounding of Theorem~\ref{thm:reduction}(d) uses $\bar r=\lceil2\ln N\rceil$ for a bound
$N$ on the number of requests known in advance, and its proof charges every fix-up the whole optimum. Charging a
fix-up instead to the lease of an eager optimum that serves the request replaces $N$ by a bound on the requests in
one guaranteed window, and doubling removes the bound. Let $\Dmax:=\max_kD_k$, number the requests $1,2,\dots$ in the
order in which A2 processes them, let $\mathcal W_n$ be the largest number of requests among the first $n$ that lie
in one interval of $\Dmax$ consecutive slots, and put $W_\sigma:=\max\{2,\mathcal W_{\lvert\sigma\rvert}\}$ and
$N_\sigma:=\max\{2,\lvert\sigma\rvert\}$, so $W_\sigma\le N_\sigma$. For $n\ge2$ write
\[
\alpha_n:=4\lceil2\ln n\rceil\ln(mK+2)+1,\qquad
\alpha'_n:=4\lceil4\ln n\rceil\ln(mK+2)+\lceil\log_2\log_2n\rceil+1 ,
\]
so $\alphaN$ is $\alpha_n$ at $n=N$; both are nondecreasing in $n$. In both roundings below, after the fractional step
of each request $(c,t)$, A2 opens every column $F\in\Fct$ that is not yet open and whose $x_F$ exceeds its current
threshold, by buying a lease of $F$'s type at slot $t$, and then serves $(c,t)$ by the rule of
Section~\ref{sec:s-b-reduction} with the current thresholds. With fixed thresholds this opens the same columns at the
same slots as the rule there, since $x_F$ changes only during the steps of the requests with $F$ among their
candidates.

\textit{The doubling rounding.} Put $N_i:=2^{2^i}$ and $\bar r_i:=\lceil2\ln N_i\rceil$ for $i\ge0$, give every
aligned column $F$ uniform variables $U_{F,1},U_{F,2},\dots$ on $[0,1]$, all independent, and let
$\vartheta^{(i)}_F:=\min_{h\le\bar r_i}U_{F,h}$. Request $n$ belongs to phase $i(n):=\min\{i\ge0:\mathcal W_n\le
N_i\}$ and uses the thresholds $\vartheta^{(i(n))}_F$. The phase is known when request $n$ is processed, since
$\mathcal W_n$ depends only on the first $n$ requests; it never decreases, and a column's threshold never increases
from one phase to the next.

\begin{suppproposition}[Request bounds]\label{prop:s-alg-requests}
On the multi-site core with oblivious demand, let A2 use any admissible raise rule.
\textup{(a)} If an integer $n_W\ge2$ that bounds the number of requests in every interval of $\Dmax$ consecutive
slots is known in advance, A2 with $\bar r=\lceil2\ln n_W\rceil$ has $\Exp[\ALG]\le\alpha_{n_W}\OPTeager(\sigma)$.
\textup{(b)} With the doubling rounding, which uses no bound on the requests,
$\Exp[\ALG]\le\alpha'_{W_\sigma}\OPTeager(\sigma)\le\alpha'_{N_\sigma}\OPTeager(\sigma)$.
In both cases A2's cost is the same under every lender, and $\Exp[\ALG]\le\max(2,\rho)\,\alpha_{n_W}\OPTsw$,
respectively $\Exp[\ALG]\le\max(2,\rho)\,\alpha'_{W_\sigma}\OPTsw$, for every lender, adaptive included.
\end{suppproposition}

\begin{IEEEproof}
\textit{Charging the fix-ups.} Fix an optimal plan for $(\sigma,\omega_{\mathrm{all}})$, of cost $\OPTeager(\sigma)$.
Under $\omega_{\mathrm{all}}$ a lease $L$ of type $(\ell,j,k)$ bought at $s$ serves at most on $[s,s+D_k)$ and costs
exactly $C_L:=C_{\ell jk}$. The plan serves each request $n=(c,u)$ by fallback, at cost $q$, or routes it, at cost
$\delta_n:=\delta_{c\ell}<\infty$, to a lease $L(n)$ of a type $(\ell,j_c,k)$ alive at $u$. Let $\sigma_L$ be the set
of requests routed to $L$. They lie in $[s,s+D_k)$, inside one interval of $\Dmax$ consecutive slots, and
$\OPTeager(\sigma)=\sum_LC_L+\sum_{n\text{ routed}}\delta_n+q\,\lvert\{n\text{ falling back}\}\rvert$. A fix-up of
request $n=(c,u)$ costs at most $\min\{q,\min_{F\in\mathcal F_{cu}}(C_F+\delta_{c\ell_F})\}$, which is at most
$C_{L(n)}+\delta_n$ if $n$ is routed, since the aligned column of $L(n)$'s type among $n$'s candidates costs
$C_{L(n)}$ at routing cost $\delta_n$, and at most $q$ otherwise. Hence, if request $n$ has a fix-up with probability
at most $p_n$, the expected fix-up cost is at most
\begin{equation}\label{eq:s-alg-fixup}
\sum_LC_L\sum_{n\in\sigma_L}p_n+\sum_{n\text{ routed}}\delta_n\,p_n+\sum_{n\text{ falling back}}q\,p_n .
\end{equation}

\textit{The other costs.} As in Section~\ref{sec:s-b-reduction}, and using only the facts listed in the proof of
Proposition~\ref{prop:s-alg-admissible}(iii): a column that is opened only if its final value $x_F$ exceeds a
threshold that is the minimum of $r$ uniforms is opened with probability at most $rx_F$; and a request $(c,t)$ served
with thresholds of $r\ge2$ uniforms pays fallback at most $2qf_{ct}\le rqf_{ct}$ and routing at most
$r\sum_F\delta_{c\ell_F}y_{ctF}$ in expectation, and it has a fix-up with probability at most
$\prod_F(1-w_F)^r\le e^{-r/2}$, where $w_F=\min(x_F,y_{ctF})$ after its fractional step.

\textit{(a)} With $\bar r=\lceil2\ln n_W\rceil\ge2$, the openings, fallbacks and routings cost at most $\bar rP$ in
expectation, and $p_n\le e^{-\bar r/2}\le1/n_W$ for every request $n$. As $\lvert\sigma_L\rvert\le n_W$ and $n_W\ge1$,
\eqref{eq:s-alg-fixup} is at most $\OPTeager(\sigma)$, so $\Exp[\ALG]\le\bar rP+\OPTeager(\sigma)\le
\alpha_{n_W}\OPTeager(\sigma)$ by Proposition~\ref{prop:s-alg-admissible}(ii).

\textit{(b)} Let $I:=i(\lvert\sigma\rvert)$, the last phase; under oblivious demand it is deterministic, and so is the
fractional run. A column opened at request $n$ has $x_F>\vartheta^{(i(n))}_F\ge\vartheta^{(I)}_F$ then, and $x_F$ only
grows, so it is opened only if its final $x_F$ exceeds $\vartheta^{(I)}_F$, which has probability at most
$\bar r_Ix_F$. A request of phase $i$ pays fallback at most $2qf_{ct}\le\bar r_Iqf_{ct}$, as $\bar r_I\ge\bar r_0=2$,
and routing at most $\bar r_i\sum_F\delta_{c\ell_F}y_{ctF}\le\bar r_I\sum_F\delta_{c\ell_F}y_{ctF}$ in expectation. So
these costs are at most $\bar r_IP$ in expectation. Request $n$ has a fix-up with probability
$p_n\le e^{-\bar r_{i(n)}/2}\le1/N_{i(n)}$. For a lease $L$ of the plan and a phase $i$, at most $N_i$ requests of
$\sigma_L$ belong to phase $i$: if $n'$ is the last of them, the requests of $\sigma_L$ among the first $n'$ lie in
one interval of $\Dmax$ consecutive slots, so they number at most $\mathcal W_{n'}\le N_{i(n')}=N_i$. Hence
$\sum_{n\in\sigma_L}p_n\le\sum_{i=0}^IN_i/N_i=I+1$, while $p_n\le1/N_0<1$ in the other two sums
of~\eqref{eq:s-alg-fixup}, which is therefore at most $(I+1)\OPTeager(\sigma)$. With
Proposition~\ref{prop:s-alg-admissible}(ii),
\[
\Exp[\ALG]\ \le\ \bigl(4\,\bar r_I\ln(mK+2)+I+1\bigr)\,\OPTeager(\sigma).
\]
If $\mathcal W_{\lvert\sigma\rvert}\le2$, then $I=0$, $\bar r_0=2\le\lceil4\ln W_\sigma\rceil$ and $I+1=1\le
\lceil\log_2\log_2W_\sigma\rceil+1$. Otherwise $I\ge1$ and $N_{I-1}<\mathcal W_{\lvert\sigma\rvert}=W_\sigma$; then
$N_I=N_{I-1}^2<W_\sigma^2$, so $\bar r_I\le\lceil4\ln W_\sigma\rceil$, and $2^{I-1}<\log_2W_\sigma$, so
$I-1<\log_2\log_2W_\sigma$ and $I\le\lceil\log_2\log_2W_\sigma\rceil$. This gives the factor $\alpha'_{W_\sigma}$,
and $\alpha'_{W_\sigma}\le\alpha'_{N_\sigma}$.

\textit{Any lender.} A2 observes nothing about $\omega$. A request is routed only to a column among its candidates,
whose lease was bought at a slot of the column's window no later than the request's slot and serves with certainty to
the window's end, or to the lease of its fix-up, bought at its slot, so A2 relies only on guaranteed coverage and its
cost is the same under every lender. The factors $\alpha_{n_W}$ and $\alpha'_{W_\sigma}$ depend only on $\sigma$, so,
as in the proof of Theorem~\ref{thm:reduction}(c), Theorem~\ref{thm:reduction}(b) applied to every realized schedule
gives the factor $\max(2,\rho)$.
\end{IEEEproof}

Part (a) with $n_W=N$ is the rounding of Theorem~\ref{thm:reduction}(d), since an interval holds at most all
requests. A client has at most one request per slot, so when the number $n$ of clients is known in advance,
$n_W:=\max\{2,n\Dmax\}$ is known in advance, and the factor $\alpha_{n_W}$ does not depend on the horizon. Since
$\lceil4x\rceil\le2\lceil2x\rceil$, $\alpha'_n\le2\alpha_n+\lceil\log_2\log_2n\rceil-1$: doubling costs at most about a
factor $2$ and needs no knowledge of the demand.

\textit{The experts of Section~\ref{sec:sublet}.} With either rounding of Proposition~\ref{prop:s-alg-requests}, the
expert $\PD$ of Section~\ref{sec:sublet-guard} stays eager, by the argument of Section~\ref{sec:s-guard-core}, and the
doubling rounding needs no bound $N$. Its practical service rule pays per request at most the rule analyzed above,
which opens the same columns, so~\eqref{eq:s-guard-pd} holds with $\alpha_{n_W}$ for a bound $n_W$ known in
advance, or with $\alpha'_{W_\sigma}$ and no bound known in advance, in place of $\alphaN$. The proofs of
Corollaries~\ref{cor:ratio} and~\ref{cor:learning} and of Corollary~\ref{cor:s-alg-learning} use $\PD$ only through its
eagerness, through the fact that $C_{\PD}(T)$ depends only on the demand and $\PD$'s coins, and
through~\eqref{eq:s-guard-pd} with a factor at least $1$, so they hold with either factor in place of $\alphaN$.

\providecommand{\Dmax}{D_{\max}}
\providecommand{\Dmin}{D_{\min}}
\providecommand{\LR}{\mathrm{LR}}
\providecommand{\cLR}{c_{\mathrm{LR}}}
\providecommand{\serv}{\mathrm{serv}}

\subsection{Phase-Predictable Demand: Revocation and Covering Add}
\label{sec:s-add}

Theorem~\ref{thm:reduction}(d) bounds A2 by $\max(2,\rho)\,\alphaN$ against $\OPTsw$, the product of the revocation
factor and the covering factor. This subsection shows that on a class of demand that contains Theorem~\ref{thm:lower}'s
instances and set-cover instances that carry the covering lower bounds the two losses add: a learn-then-replay
algorithm is $O(\alphaN+\rho)$-competitive against every lender (Proposition~\ref{prop:s-add-upper}), and the lower
bounds of both kinds hold on the class (Proposition~\ref{prop:s-add-lower}).

\textit{Phases.} We work on the multi-site core of Section~\ref{sec:s-b-setting} with oblivious demand and a known
bound $N\ge2$ on the number of requests, and write $\Dmin:=\min_kD_k$ and $\Dmax:=\max_kD_k$ over the offered
contracts. Fix phase starts $0=p_0<p_1<\dots<p_{\Phi-1}<p_\Phi:=T$ and a segment length $D_0$ with
$1\le D_0\le\Dmin$. Phase $i$ is $[p_i,p_{i+1})$, its segment is $\mathcal G_i:=[p_i,\min(p_i+D_0,p_{i+1}))$ and its
rest is $\mathcal R_i:=[p_i+D_0,p_{i+1})$, empty if the phase has at most $D_0$ slots; the segments and the rests
partition $[T]$. Let
\[
P:=\min_{0\le i<\Phi-1}(p_{i+1}-p_i)\qquad(P:=\infty\text{ if }\Phi=1),
\]
the shortest phase other than the last, and assume $P\ge D_0$. Write $\sigma^{\mathrm s}$ for the requests in the
segments and $\sigma^{\mathrm r}_i$ for those in $\mathcal R_i$.

\begin{suppdefinition}[Phase-predictable demand]\label{def:s-add-class}
The demand is phase-predictable for $(p,D_0)$ if, for every phase $i$, the requests $\sigma^{\mathrm r}_i$ of its rest
are a function, known to the algorithm, of the requests in $[0,p_i+D_0)$. It is phase-persistent if every client that
is active in phase $i$ becomes active at a slot $t_c\in\mathcal G_i$ and stays active until the phase ends:
$A_c\cap[p_i,p_{i+1})\in\{\emptyset,[t_c,p_{i+1})\}$ with $t_c<p_i+D_0$.
\end{suppdefinition}

Phase-persistent demand is phase-predictable, with $\sigma^{\mathrm r}_i$ the pairs $(c,t)$ with $c$ active in
$\mathcal G_i$ and $t\in\mathcal R_i$; it is the leading example of the class, clients that arrive in the first window
of a phase and stay until the phase ends. The algorithm knows the phase starts, $D_0$ and the map of the definition;
it knows nothing about $\omega$. The single-LLM family $\Fam(m,\rho,\tau,H)$, with its one always-active client, is
phase-persistent with one phase ($\Phi=1$, $P=\infty$, $D_0=D$) for every horizon, and with any phase starts; the
set-cover reduction of Proposition~\ref{prop:s-add-lower}(b) is phase-persistent with one phase or with phases of at
least $D$ slots.

\textit{Learn-then-replay} (LR). \emph{Segment step.} Run A2 (Section~\ref{sec:s-b-reduction}) online on the
requests of $\sigma^{\mathrm s}$ only, in their slots; every lease of A2 is used only inside its aligned window and
released at its end. \emph{Rest step.} At slot $p_i+D_0$, the first slot of $\mathcal R_i$, compute
$\sigma^{\mathrm r}_i$ and an optimal plan for $\OPTeager(\sigma^{\mathrm r}_i)$ among the plans whose leases start at
or after $p_i+D_0$; buy each of its leases at its start slot, release it $D_k$ slots later, and route and fall back as
the plan does. More generally, the segment step may be any online algorithm for the segment requests that uses a lease only
inside its guaranteed window and has $\Exp[\mathrm{cost}]\le\alpha\,\OPTeager(\sigma^{\mathrm s})$ for every
$\sigma^{\mathrm s}$; A2 has $\alpha=\alphaN$ by Theorem~\ref{thm:reduction}(d).

\begin{supplemma}[Learn-then-replay is lender-free]\label{lem:s-add-lr}
On the multi-site core, let the demand be phase-predictable for $(p,D_0)$ with $D_0\le\Dmin$ and $P\ge D_0$.
\textup{(a)} LR's plan is feasible under every lender. \textup{(b)} Its cost does not depend on $\omega$, and
\[
\Exp[\LR]\le\Xi(\sigma):=\alphaN\,\OPTeager(\sigma^{\mathrm s})+\sum_i\OPTeager(\sigma^{\mathrm r}_i).
\]
\textup{(c)} For every $i$, some optimal plan for $\OPTeager(\sigma^{\mathrm r}_i)$ has all its leases starting at or
after $p_i+D_0$.
\end{supplemma}

\begin{IEEEproof}
(c) Take an optimal plan for $(\sigma^{\mathrm r}_i,\omega_{\mathrm{all}})$ and drop its leases that serve no request.
A lease of type $(\ell,j,k)$ bought at $s<p_i+D_0$ serves only requests at slots in $[p_i+D_0,s+D_k)$; bought at
$s'=p_i+D_0$ instead, it covers $[s',s'+D_k)\supseteq[s',s+D_k)$ under $\omega_{\mathrm{all}}$ at the same cost
$C_{\ell jk}$.
(a) A2 buys a lease of the type of an aligned column $F$ at a slot inside $F$'s window and uses it only inside that
window, and a fix-up lease only in its purchase slot (Section~\ref{sec:s-b-reduction}, (d), the rounding). A rest lease
bought at $s$ is used on $[s,s+D_k)$. By the first fact of Section~\ref{sec:s-b-setting}, each lease lives at least
$D_k$ slots under every $\omega$, so every request is routed to a live replica.
(b) Every lease is released by the end of its guaranteed window, so it costs exactly $C_{\ell jk}$; routing and
fallback costs do not depend on $\omega$, and LR observes nothing about $\omega$. Its cost is therefore a function of
$\sigma$ and of A2's thresholds. A2 runs on the oblivious $\sigma^{\mathrm s}$ with a request bound
$N\ge\lvert\sigma^{\mathrm s}\rvert$, and $\alphaN$ is nondecreasing in $N$, so Theorem~\ref{thm:reduction}(d) gives
$\Exp[\mathrm{A2}(\sigma^{\mathrm s})]\le\alphaN\OPTeager(\sigma^{\mathrm s})$. By (c), the rest plans cost
$\sum_i\OPTeager(\sigma^{\mathrm r}_i)$.
\end{IEEEproof}

\textit{Coefficients.} For a usable triple $(\ell,j,k)$ write $r=\rho_{\ell jk}$ and $D=D_k$, and put
\[
\begin{aligned}
\chi^{\mathrm s}_{\ell jk}&:=\min\Bigl\{1+\frac{D_0+rD}{P},\ \max\Bigl(1,\ \frac{2rD}{P+(r-1)D-D_0},\
\frac{rD}{P}\Bigr)\Bigr\},\\
\chi^{\mathrm r}_{\ell jk}&:=\max\Bigl(1+\frac{D_0}{D},\ r\Bigr)+\mathbf 1[D\ge D_0+2]\,(D-1-D_0)\Bigl(\frac2D+
\frac rP\Bigr),
\end{aligned}
\]
with $\chi^{\mathrm s}_{\ell jk}:=1$ and $r/P:=0$ if $P=\infty$, and the middle term of the maximum read as $+\infty$
when its denominator is $0$, that is, when $r=1$ and $P=D_0$ (the minimum is then the first bound). For $\alpha\ge1$
let
\[
\cLR(\alpha):=\max_{(\ell,j,k)\text{ usable}}\bigl(\alpha\,\chi^{\mathrm s}_{\ell jk}+\chi^{\mathrm r}_{\ell jk}\bigr),
\]
and $\cLR(\alpha):=\alpha$ if no triple is usable, when every plan falls back everywhere. The second argument of the
minimum in $\chi^{\mathrm s}$ is $1$ once $P\ge(r+1)D+D_0$; the first is the smaller one for some small $r$ and $P$.

\begin{suppproposition}[Additive price on phase-predictable demand]\label{prop:s-add-upper}
On the multi-site core with oblivious demand and a known $N\ge2$, let the demand be phase-predictable for $(p,D_0)$
with $D_0\le\Dmin$ and $P\ge D_0$, and let $\rho<\infty$. For every demand $\sigma$ in the class and every lender
$\omega$, adaptive included, under private or public reclaim information:
\textup{(a)} $\Exp[\LR]\le\Xi(\sigma)\le\cLR(\alphaN)\,\OPTsw$, where $\Xi(\sigma)$ does not depend on $\omega$, so
LR is $\cLR(\alphaN)$-competitive against adaptive lenders. More precisely, for every plan $\mathcal P$ feasible for
$(\sigma,\omega)$, $\Xi(\sigma)\le\max\bigl(\alphaN,\max_{L\in\mathcal P}(\alphaN\chi^{\mathrm s}_L+\chi^{\mathrm
r}_L)\bigr)\,\mathrm{cost}(\mathcal P)$, with $\chi_L$ evaluated at $L$'s triple and the inner maximum $0$ if
$\mathcal P$ has no lease. The same holds with $\alphaN$ replaced by the ratio $\alpha$ of any segment algorithm as
above.
\textup{(b)} If $P\ge\rho\Dmax$, then $\cLR(\alphaN)\le3\alphaN+\max(2,\rho)+3$, and if moreover $\rho\ge2$,
$\cLR(\alphaN)\le\frac{\rho}{\rho-1}\alphaN+\rho+3\le2\alphaN+\rho+3$.
\textup{(c)} If $P\ge(\rho+1)\Dmax+D_0$, then $\chi^{\mathrm s}_{\ell jk}=1$ for every triple and
$\cLR(\alphaN)<\alphaN+\max(2,\rho)+3$.
\textup{(d)} In (b) and (c) the additive $3$ is $0$ if every offered contract has $D_k\le D_0+1$, for example at
$D_0=\Dmin$ with one contract or with equal windows. As $P\to\infty$ with the menu fixed, $\cLR(\alphaN)$ tends to
$\max_{(\ell,j,k)}\bigl(\alphaN+\max(1+D_0/D_k,\rho_{\ell jk})+2(D_k-1-D_0)^+/D_k\bigr)$, which is at most
$\alphaN+\max(2,\rho)$ with one contract and $D_0\ge D-1$.
\end{suppproposition}

Theorem~\ref{thm:reduction}(d) guarantees A2, run on all of $\sigma$, the factor $\max(2,\rho)\,\alphaN$. On the
class, Proposition~\ref{prop:s-add-upper} replaces the product by a sum.

\begin{IEEEproof}
Fix $\sigma$ in the class and a realized schedule $\omega$, and let $\mathcal P$ be a plan feasible for
$(\sigma,\omega)$. As in the proof of Theorem~\ref{thm:reduction}(b), we drop the leases that serve no request, so all
remaining leases are of usable triples, and take each lease $L$ of $\mathcal P$, of type $(\ell,j,k)$ and bought at
$s_L$, to be held for $D'_L\ge D_k$ slots, since the window is prepaid and the lease lives that long unless released.
It is live on $[s_L,e_L)$ with $e_L=\min(s_L+D'_L,T)$ (if $s_L+D_k>T$, we take $D'_L=D_k$). Write $D=D_k$,
$a=g_ja_{\ell k}$ and $\rho_L=\rho_{\ell jk}$. A triple with $\btilde_{j\ell k}=a=0$ costs nothing and satisfies every
bound below trivially, and $a=0<\btilde_{j\ell k}$ is excluded by $\rho<\infty$, so let $a>0$. Then
$C_L:=C_{\ell jk}=\rho_LaD$, $\btilde_{j\ell k}=(\rho_L-1)aD$ by~\eqref{eq:rho}, and the lease costs
$\hat C_L:=(\rho_L-1)aD+aD'_L\ge C_L$. For an interval $I$ of the partition into segments and rests, the piece of $L$
in $I$ is $J_{L,I}:=[s_L,e_L)\cap I$.

\textit{Step 1 (split plans).} Build $\mathcal P^{\mathrm s}$: for every lease $L$ and every segment $\mathcal G_i$
that $L$ meets, one lease of $L$'s type at the first slot of $J_{L,\mathcal G_i}$; since $\lvert J_{L,\mathcal
G_i}\rvert\le D_0\le\Dmin\le D$, it covers the piece under $\omega_{\mathrm{all}}$. Build $\mathcal P^{\mathrm r}_i$:
for every $L$ that meets $\mathcal R_i$, $\lceil\lvert J_{L,\mathcal R_i}\rvert/D\rceil$ back-to-back leases of $L$'s
type from the first slot of the piece, which is at least $p_i+D_0$; they cover the piece under
$\omega_{\mathrm{all}}$. Keep $\mathcal P$'s routing and fallback for every request. A request $(c,t)$ that
$\mathcal P$ routes, fully or in part, to site $\ell$ uses a replica of $j_c$ on a lease $L$ live at $t$; $t$ lies in
exactly one interval $I$, hence in the piece $J_{L,I}$, which the replacement covers at the same site. So
$\mathcal P^{\mathrm s}$ is feasible for $(\sigma^{\mathrm s},\omega_{\mathrm{all}})$ and $\mathcal P^{\mathrm r}_i$
for $(\sigma^{\mathrm r}_i,\omega_{\mathrm{all}})$, with leases that start in $\mathcal R_i$, at the same routing and
fallback costs, and
\begin{equation}\label{eq:s-add-split}
\OPTeager(\sigma^{\mathrm s})\le\sum_Ln^{\mathrm s}_LC_L+\serv_{\mathcal P}(\sigma^{\mathrm s}),\qquad
\sum_i\OPTeager(\sigma^{\mathrm r}_i)\le\sum_Ln^{\mathrm r}_LC_L+\serv_{\mathcal P}(\sigma^{\mathrm r}),
\end{equation}
where $n^{\mathrm s}_L$ is the number of segments that $L$ meets, $n^{\mathrm r}_L:=\sum_{i:\,L\text{ meets
}\mathcal R_i}\lceil\lvert J_{L,\mathcal R_i}\rvert/D\rceil$, $\sigma^{\mathrm r}:=\bigcup_i\sigma^{\mathrm r}_i$,
and $\serv_{\mathcal P}(\cdot)$ is $\mathcal P$'s routing and fallback cost on those requests.

\textit{Step 2 (segments).} (i) $n^{\mathrm s}_L\le\lceil(D'_L+D_0)/P\rceil$, and $n^{\mathrm s}_L\le1$ if
$P=\infty$. (ii) $n^{\mathrm s}_LC_L\le\chi^{\mathrm s}_L\hat C_L$.
For (i), the segments that $L$ meets have consecutive indices $i\le i'$. Meeting $\mathcal G_i$ needs $s_L<p_i+D_0$,
meeting $\mathcal G_{i'}$ needs $e_L>p_{i'}$, and the phases $i,\dots,i'-1$ are not the last, so
$p_{i'}-p_i\ge(i'-i)P$. Hence $(i'-i)P<e_L-s_L+D_0\le D'_L+D_0$, that is, $n^{\mathrm s}_L-1<x:=(D'_L+D_0)/P$, which
gives $n^{\mathrm s}_L\le\lceil x\rceil$. With $\Phi=1$ there is one segment.
For (ii), the first bound: by (i), $n^{\mathrm s}_L<1+(D'_L+D_0)/P$, so, with $C_L\le\hat C_L$ and $aD'_L\le\hat C_L$,
$n^{\mathrm s}_LC_L\le C_L+(\rho_LD/P)\,aD'_L+(D_0/P)\,C_L\le(1+D_0/P+\rho_LD/P)\,\hat C_L$. The second bound: if
$n:=n^{\mathrm s}_L\le1$, then $nC_L\le\hat C_L$. If $n\ge2$, (i) gives $D'_L>(n-1)P-D_0$, so
$\hat C_L>a\bigl((\rho_L-1)D+(n-1)P-D_0\bigr)$, and
\[
\frac{nC_L}{\hat C_L}<h(n):=\frac{n\rho_LD}{nP+\zeta},\qquad \zeta:=(\rho_L-1)D-P-D_0 .
\]
For $n\ge2$ the denominator is at least $P+(\rho_L-1)D-D_0\ge0$. It is $0$ only when $\rho_L=1$ and $P=D_0$, where the
second bound is $+\infty$ and the minimum is the first. Otherwise it is positive, and $h$ is a M\"obius function of $n$
whose derivative has the sign of $\zeta$, so $h$ is monotone on $n\ge2$ and $\sup_{n\ge2}h(n)\le\max\bigl(h(2),
\lim_{n\to\infty}h(n)\bigr)=\max\bigl(2\rho_LD/(P+(\rho_L-1)D-D_0),\ \rho_LD/P\bigr)$. Both bounds hold, so their
minimum $\chi^{\mathrm s}_L$ does.

\textit{Step 3 (rests).} Let $n^\circ_L$ be the number of nonempty rests that $L$ meets. (i) $n^\circ_L<2+(D'_L-D_0)/P$,
and $n^\circ_L\le1$ if $P=\infty$. (ii) $n^{\mathrm r}_L\le(D'_L+D_0)/D+n^\circ_L(D-1-D_0)/D$. (iii)
$n^{\mathrm r}_LC_L\le\chi^{\mathrm r}_L\hat C_L$.
For (i), if the first and the last rest that $L$ meets are $\mathcal R_i$ and $\mathcal R_{i'}$, meeting $\mathcal R_i$
needs $s_L<p_{i+1}$ and meeting $\mathcal R_{i'}$ needs $e_L>p_{i'}+D_0$; the phases $i+1,\dots,i'-1$ are not the last,
so $(i'-i-1)P\le p_{i'}-p_{i+1}<D'_L-D_0$, and $n^\circ_L\le i'-i+1$.
For (ii), if $n^\circ_L=0$, then $n^{\mathrm r}_L=0$. Otherwise let $J_1,\dots,J_{n^\circ_L}$ be the pieces in time
order. Between two consecutive pieces, in $\mathcal R_i$ and in the next nonempty rest $\mathcal R_{i''}$ that $L$
meets, the life of $L$ contains the whole segment $\mathcal G_{i''}$, which has $D_0$ slots because
$\mathcal R_{i''}\ne\emptyset$. So $\sum_b\lvert J_b\rvert\le D'_L-(n^\circ_L-1)D_0$, and with $\lceil y/D\rceil\le
(y+D-1)/D$ for integers $y\ge1$,
\[
n^{\mathrm r}_L\le\frac{D'_L-(n^\circ_L-1)D_0+n^\circ_L(D-1)}{D}=\frac{D'_L+D_0}{D}+n^\circ_L\frac{D-1-D_0}{D}.
\]
For (iii), the first term gives $\frac{D'_L+D_0}{D}\cdot\frac{C_L}{\hat C_L}=\frac{\rho_L(D'_L+D_0)}{(\rho_L-1)D+D'_L}
=:\Upsilon(D'_L)$, a M\"obius function of $D'_L$ on $D'_L\ge D$ with $\Upsilon(D)=1+D_0/D$ and limit $\rho_L$, so
$\Upsilon\le\max(1+D_0/D,\rho_L)$. If $D\le D_0+1$, the second term is at most $0$. If $D\ge D_0+2$, by (i),
\[
n^\circ_L\frac{D-1-D_0}{D}\cdot\frac{C_L}{\hat C_L}\le\Bigl(2+\frac{D'_L}{P}\Bigr)(D-1-D_0)\frac{\rho_L}{(\rho_L-1)D+
D'_L}\le\frac{2(D-1-D_0)}{D}+\frac{\rho_L(D-1-D_0)}{P},
\]
using $\rho_LD\le(\rho_L-1)D+D'_L$ and $D'_L\le(\rho_L-1)D+D'_L$. This is the replacement of the proof of
Theorem~\ref{thm:reduction}(b) applied piece by piece: with $D\le D_0+1$ and one rest, (ii) gives
$n^{\mathrm r}_L\le\lceil D'_L/D\rceil$ and (iii) is the bound $f(n)\le\max(2,\rho_L)$ there.

\textit{Step 4 (summing).} By Lemma~\ref{lem:s-add-lr}(b), \eqref{eq:s-add-split} and Steps 2(ii) and 3(iii),
\[
\Exp[\LR]\le\Xi(\sigma)\le\sum_L\bigl(\alphaN\chi^{\mathrm s}_L+\chi^{\mathrm r}_L\bigr)\hat C_L+
\alphaN\serv_{\mathcal P}(\sigma^{\mathrm s})+\serv_{\mathcal P}(\sigma^{\mathrm r})\le\cLR(\alphaN)\,
\mathrm{cost}(\mathcal P),
\]
since $\cLR(\alphaN)\ge\alphaN\chi^{\mathrm s}_L+\chi^{\mathrm r}_L$ for every lease, $\cLR(\alphaN)\ge\alphaN+1$ as
both coefficients are at least $1$, and $\mathrm{cost}(\mathcal P)=\sum_L\hat C_L+\serv_{\mathcal P}(\sigma)$; the
middle expression is also at most $\max\bigl(\alphaN,\max_L(\alphaN\chi^{\mathrm s}_L+\chi^{\mathrm
r}_L)\bigr)\,\mathrm{cost}(\mathcal P)$, the plan-wise form of (a). If no triple is usable, $\mathcal P$ has no lease
and $\Xi(\sigma)\le\alphaN\,\mathrm{cost}(\mathcal P)=\cLR(\alphaN)\,\mathrm{cost}(\mathcal P)$. With $\mathcal P$
optimal, $\Xi(\sigma)\le\cLR(\alphaN)\,\OPTsw$ for every realized $\omega$. Since $\Xi(\sigma)$ does not depend on
$\omega$, an adaptive lender gives $\Exp[\LR-\cLR(\alphaN)\OPTsw]\le\Xi(\sigma)-\cLR(\alphaN)\Exp[\OPTsw]\le0$, which is
the criterion of Section~\ref{sec:model-benchmarks} for adaptive lenders. Nothing used A2 beyond guaranteed coverage and
its ratio against $\OPTeager$, so the form with any $\alpha$ follows in the same way. This proves (a).

(b) Let $P\ge\rho\Dmax$ and fix a triple, with $\rho_L\le\rho$ and $D_0\le D\le\Dmax$. The first bound gives
$\chi^{\mathrm s}_L\le1+D_0/(\rho\Dmax)+\rho_LD/(\rho\Dmax)\le1+1/\rho+1\le3$. If $\rho\ge2$, then
$P+(\rho_L-1)D-D_0\ge\rho D+(\rho_L-1)D-D=(\rho+\rho_L-2)D>0$, so $2\rho_LD/(P+(\rho_L-1)D-D_0)\le2\rho_L/(\rho+
\rho_L-2)\le2\rho/(2\rho-2)=\rho/(\rho-1)$, because $x\mapsto2x/(\rho+x-2)$ is nondecreasing for $\rho\ge2$; and
$\rho_LD/P\le1$. So $\chi^{\mathrm s}_L\le\rho/(\rho-1)$. For $\chi^{\mathrm r}_L$: $\max(1+D_0/D,\rho_L)\le
\max(2,\rho)$, and if $D\ge D_0+2$, then $2(D-1-D_0)/D<2$ and $\rho_L(D-1-D_0)/P<\rho\Dmax/P\le1$. Hence
$\chi^{\mathrm r}_L<\max(2,\rho)+3$, and both forms of (b) follow, with $\rho/(\rho-1)\le2$ for $\rho\ge2$.

(c) If $P\ge(\rho+1)\Dmax+D_0$, then $2\rho_LD/(P+(\rho_L-1)D-D_0)\le2\rho_LD/((\rho+1)D+(\rho_L-1)D)=2\rho_L/(\rho+
\rho_L)\le1$ and $\rho_LD/P\le1$, so the second bound gives $\chi^{\mathrm s}_L\le1$, and $\chi^{\mathrm s}_L=1$ as the
first bound is at least $1$. The bound on $\chi^{\mathrm r}_L$ is as in (b), now with $\rho_L(D-1-D_0)/P<\rho/(\rho+1)$.

(d) If every $D_k\le D_0+1$, the indicator in $\chi^{\mathrm r}$ is $0$ and $\chi^{\mathrm r}_L\le\max(2,\rho)$. The
limit follows from $\chi^{\mathrm s}\to1$ and $\rho/P\to0$; with one contract and $D_0\ge D-1$ it is
$\alphaN+\max(1+D_0/D,\rho)\le\alphaN+\max(2,\rho)$.
\end{IEEEproof}

\textit{What the proof uses.} The inequality $\Xi(\sigma)\le\cLR(\alphaN)\OPTsw$ holds for every demand and every
partition with $D_0\le\Dmin$ and $P\ge D_0$; phase-predictability is used only so that LR can compute
$\sigma^{\mathrm r}_i$ at $p_i+D_0$, and persistence only to put the lower-bound instances in the class
(Proposition~\ref{prop:s-add-lower}). An optimal lease held for $v$ windows gains the factor $v\rho/(\rho+v-2)$ over
the eager optimum (proof of Theorem~\ref{thm:reduction}(b)); on phase-persistent demand the demand it serves is revealed
in its first window, so LR pays the covering loss $\alphaN$ once per phase, while A2 on all of $\sigma$ pays it in every
aligned window. With $P=D_0=D$ (contiguous segments, empty rests) LR is A2 on all of $\sigma$, and the bound of (a) is
of the order of Theorem~\ref{thm:reduction}(d)'s product.

\textit{Computation.} The rest step of LR solves an offline instance of non-metric facility leasing, which contains
weighted set cover (Proposition~\ref{prop:s-embeddings}(iii)), so LR is not a polynomial-time algorithm;
Proposition~\ref{prop:s-add-upper} is a statement about the information available online. With an offline
$\beta'$-approximation in the rest step, the bound holds with $\chi^{\mathrm r}$ multiplied by $\beta'$.

\begin{suppproposition}[Lower bounds on the class]\label{prop:s-add-lower}
\textup{(a)} \emph{Revocation.} The family $\Fam(m,\rho,\tau,H)$ is phase-persistent with one phase, for every
horizon. Hence on phase-persistent demand, with no condition on $P$, Theorems~\ref{thm:lower}(a)--(c)
and~\ref{thm:public}(b) hold under their hypotheses: for $m\ge2$ and $q\ge\btilde+aD$, every algorithm has
$\ALG/\OPTsw\ge\LB_T$ on every run against the adaptive lender of Theorem~\ref{thm:lower}(a), whose limit is at least
$\rho/2$ for $m\ge\rho-1$; for $m\ge3$, private reclaim information and the assumptions of Theorem~\ref{thm:lower}(c)
(one notice per lease, no cheap probes, lenders that always sell, per-site coupling), every randomized algorithm faces
an oblivious lender with ratio at least $\LB_A(v)$, and $\max_v\LB_A(v)\ge\min(\rho,m)/4$; and under public reclaim
information with $\tau\ge1$ the bound $\LB_C(p)$ of Theorem~\ref{thm:public}(b) holds.
\textup{(b)} \emph{Covering.} Let $\Lambda_{\mathrm{SC}}$ be a lower bound on the competitive ratio of online
unweighted set cover with $m$ sets and $n_{\mathrm e}$ elements that arrive one at a time, for deterministic
algorithms or for randomized algorithms against an oblivious adversary. For every $\rho\ge1$, every window $D\ge
n_{\mathrm e}$ and every phase length $P_0\ge D$, there is a phase-persistent instance of the multi-site core with one
phase of $T=P_0$ slots, one contract with window $D$ ($D_0=\Dmin=\Dmax=D$), $m$ sites, exposure $\rho$ at every site
and $q=\rho aD$, on which every online algorithm of the same kind has, under the lender that never announces,
\[
\frac{\Exp[\ALG]}{\OPTsw}\ \ge\ \Lambda_{\mathrm{SC}}\cdot\frac{\rho D}{(\rho-1)D+P_0}.
\]
The same holds with $\Phi$ phases of $P_0$ slots each, for every $\Phi\ge1$, on $\Phi m$ sites (a fresh copy of the
$m$ sets in each phase). For integer $\rho$, $P_0=(\rho+2)D$ meets the condition of
Proposition~\ref{prop:s-add-upper}(c) and gives the factor $\rho/(2\rho+1)\ge1/3$; $P_0=\rho D$, the condition of
(b), gives $\rho/(2\rho-1)\ge1/2$; and $P_0=D$ gives $1$.
\end{suppproposition}

\begin{IEEEproof}
(a) $\Fam(m,\rho,\tau,H)$ has one client, active on $[0,T)$; with $\Phi=1$ and $D_0=D$ it arrives at slot
$0\in\mathcal G_0$ and stays to the end of the only phase. The statements are those of Theorems~\ref{thm:lower}
and~\ref{thm:public}(b), whose hypotheses do not involve the phases.

(b) The sites are the sets; there is one LLM with $g=1$ and one contract with $\tau+H=D$, rent $a>0$ and loading cost
$\btilde=(\rho-1)aD$ at every site, so $C=\rho aD$. Element $e$ becomes client $c_e$ with $\delta_{c_e\ell}=0$ if
$e\in\ell$ and $\delta_{c_e\ell}=\infty$ otherwise, active on $[t_e,T)$, where $t_e<D$ is its position in the arrival
order; the slots are distinct as $D\ge n_{\mathrm e}$. This demand is phase-persistent with one phase. Given an online
algorithm $\mathcal A$ for the core, define an online set-cover algorithm: when element $e$ arrives, run $\mathcal A$
through slot $t_e$ and output as the cover every site at which $\mathcal A$ has bought a lease by then, plus, if no
such site contains $e$, one set that contains $e$. This is a valid online cover. If no site leased by $t_e$ contains
$e$, the whole request $(c_e,t_e)$ falls back, at cost $q$, since every share routed elsewhere would cost
$\delta=\infty$; with fractional routing, a partial fallback leaves a share routed to a leased site that contains $e$.
Each lease costs at least $C$ and each such fallback $q=C$, so the cover has at most $\mathrm{cost}(\mathcal A)/C$ sets,
and some input sequence (for randomized algorithms, some sequence fixed in advance) gives
$\Exp[\mathrm{cost}(\mathcal A)]\ge C\,\Lambda_{\mathrm{SC}}\,\mathrm{SC}^\ast$, where $\mathrm{SC}^\ast$ is the
size of an optimal cover. A randomized $\mathcal A$ gives a randomized cover algorithm, and oblivious demand is an
oblivious set-cover adversary. Under the lender that never announces, one lease at each site of an optimal cover,
held from slot $0$ to $T$, serves every request, so $\OPTsw\le\mathrm{SC}^\ast\bigl((\rho-1)aD+aT\bigr)$; dividing
gives the bound. With $\Phi$ phases on fresh copies of the sets, element $e$ of copy $i$ is active on
$[p_i+t_e,p_{i+1})$, and a lease at a site of one copy serves no element of another, so the reduction applies phase by
phase, each lease counted in the cover of its own copy. A deterministic $\mathcal A$ faces, in each phase, the
set-cover adversary's sequence against the cover algorithm that $\mathcal A$ induces given the earlier phases, the
demand being fixed in advance by simulating $\mathcal A$. For a randomized $\mathcal A$, with the sequences of the
earlier phases fixed, $\mathcal A$ induces a randomized online cover algorithm on copy $i$, mixing over its random
state after the earlier phases, against which the oblivious adversary's sequence for copy $i$ is chosen; the whole
demand is again fixed in advance. Either way $\Exp[\ALG]\ge C\,\Lambda_{\mathrm{SC}}\sum_i\mathrm{SC}^\ast_i$, while
$\OPTsw\le\sum_i\mathrm{SC}^\ast_i\bigl((\rho-1)aD+aP_0\bigr)$. The factors follow from $(\rho-1)D+P_0$ equal to
$(2\rho+1)D$, $(2\rho-1)D$ and $\rho D$.
\end{IEEEproof}

\textit{Which covering bounds enter.} The online set-cover lower bounds of~\cite{supp-markarian2023online} are for
deterministic algorithms and for polynomial-time randomized algorithms (assuming $\mathrm{BPP}\ne\mathrm{NP}$); both
enter (b), and neither constrains a randomized algorithm without a time bound, such as LR. The randomized
facility-location bound $\Omega(\log n/\log\log n)$~\cite[Thm.~1]{supp-fotakis2008competitive} enters on phase-predictable
demand (one phase with $T=D$ and $\tau\ge T$, clients active in single slots), but not on phase-persistent demand. The
parking-permit bounds~\cite{supp-meyerson2005parking} do not enter the class.

\textit{The price on the class.} With one contract, $D_0=D$ and every phase but the last at least $(\rho+2)D$ slots
long, Proposition~\ref{prop:s-add-upper}(c) and (d) give LR, which is randomized and not polynomial-time, a ratio of at
most $\alphaN+\max(2,\rho)$ against every lender. On this class Proposition~\ref{prop:s-add-lower} gives the lower
bound $\LB_T$, whose limit is at least $\rho/2$ for $m\ge\rho-1$, for all algorithms, and $\Lambda_{\mathrm{SC}}/3$ for
the algorithms that $\Lambda_{\mathrm{SC}}$ constrains. Up to these algorithm classes and the known gap between
$\alphaN=O(\log N\log mK)$ and the covering bounds, the price of revocation and covering on the class is the sum of the
two losses for $m\ge\rho$, not their product.

\textit{Numerical checks.} The programs of Supplement~\ref{sec:s-v-programs} run LR on \val{sbadd.chk.inst}
instances under six lenders (\val{sbadd.chk.pairs} instance and lender pairs) and, in the audit's own program, on
\val{sbadd.aud.inst} further instances with an adversarial search, and find no violation of
Lemma~\ref{lem:s-add-lr} or Propositions~\ref{prop:s-add-upper} and~\ref{prop:s-add-lower}(b); an independent
adversarial review of the proofs found no wrong step.

\textit{What stays open.} By Proposition~\ref{prop:s-add-upper}, a family on which every algorithm has ratio
$\Omega(\rho\cdot\alphaN)$ is not phase-predictable with phases of at least $\rho\Dmax$ slots: it needs demand that the first window of a phase does not determine, such as arrivals or
departures during the phase, or phases shorter than $\rho\Dmax$. Whether such demand forces the product on the
multi-site core is open; we state no conjecture.

\providecommand{\ehat}{\hat e}
\providecommand{\muhat}{\hat\mu}
\providecommand{\INS}{\mathrm{INS}}
\providecommand{\tailf}{\mathrm{tail}}
\section{Proofs for Section~\ref{sec:singlesite}}
\label{sec:s-proofs-site}

This part proves the results of Section~\ref{sec:singlesite}, Theorem~\ref{thm:notice} and
Corollary~\ref{cor:rule}, and states and proves Proposition~\ref{prop:por} on insurance and the price of
revocability, which Section~\ref{sec:singlesite} and the insurance test of critical-ratio renting cite. It also gives
the bounds on the offline optimum, the dominance lemma, the deterministic Bahncard bound, the threshold without a
protected tier, and the results that we establish numerically or state as conjectures, among them the thresholds
under a cheaper switch into protection. Supplement~\ref{sec:s-v-programs} names the folders of the programs of its numerical checks.

\subsection{Model, Conventions and Notation}
\label{sec:s-site-model}

We work in the single-site core of Section~\ref{sec:singlesite}. One site serves one LLM to a demand of rate one on
$[0,x)$ and zero afterwards; the demand end $x\in(0,\infty)$ is never announced. Prices are in units of the fallback
cost $q_j$ per unit time (Section~\ref{sec:model}), so that money and time share one unit: a revocable lease costs
$\alpha\in[0,1)$ per unit time, a protected lease $\alpha_p\in(\alpha,1]$, a load commit $\btilde$ and a stranding
$\mu\ge0$. The revocable supply of the site ends at a window end $e\in[H,\infty]$, announced at $r=e-H$; $e=\infty$
means that no announcement comes. The adversary fixes $(x,e)$ in advance. Costs accrue as follows.
\begin{enumerate}
\item Demand that no warm replica serves is on fallback and costs $1$ per unit time.
\item A revocable lease bought at $s<e$ costs $\btilde$ at $s$ and then $\alpha$ per unit time until it ends at
$\max(e,s+\tau)$, which is $e$ when $\tau=0$. At most one revocable lease is bought per episode; for $\tau=0$ this
loses nothing, since a second lease bought before $e$ also ends at $e$. Under site-window semantics the announced end
binds every lease on the site, so a lease bought after the announcement lives less than $H$.
\item A protected lease bought at $s$ costs $\btilde$ at $s$ and then $\alpha_p$ per unit time; it is never reclaimed
and is held until the demand ends.
\item A purchase from fallback serves from its purchase time; its load delay is part of $\btilde$.
\item A pre-warm commits a protected replacement at a time $d\ge r$ and pays $\btilde$ at $d$, as a fresh load does
(switch cost $\btilde$); the replacement takes over at $d+\lambda$, and protected rent starts at the takeover.
\item If the demand is still on when a revocable lease ends and has not been handed to a warm protected replica, the
platform pays $\mu$ and the demand moves to fallback. Moving live demand to fallback voluntarily also costs $\mu$.
\end{enumerate}
Costs are counted up to $x$, and a commit at $d$ is paid if and only if $d<x$. The platform observes the
announcement whether or not it holds a lease. $\ALG(x,e)$ is the cost of a deterministic online algorithm and
$\OPT(x,e)$ that of a schedule that knows $(x,e)$ and uses the same menu and costs. The ratio of an algorithm is the
supremum of $\ALG(x,e)/\OPT(x,e)$ over the instances with notice $H$, and $\CR^*(H)$ is the infimum of the ratio over
deterministic algorithms. We write $x=s^+$ for a demand that ends just after $s$ (a limit from above) and $x=s^-$ for
one that ends just before $s$.

The notation is that of Section~\ref{sec:singlesite}: $s_0=\btilde/(1-\alpha)$, $\chi=(2-\alpha)\alpha_p-\alpha$,
$\ewait=(2-\alpha)\btilde/(1-\alpha)^2$, $\Hbar(e)=e-s_0$ for $e\le\ewait$ and $\Hbar(e)=e$ otherwise, and the
thresholds $\ecold$, $\ewarm$, $\Hstarmu$ of Theorem~\ref{thm:notice}, with $y/0=+\infty$ for $y>0$ and $-\infty$ for
$y\le0$. The function $\Hbar$ is nondecreasing. The proofs use the identities
\begin{equation}
\label{eq:s-site-id}
(1-\alpha)s_0=\btilde,\qquad \btilde+\alpha s_0=s_0,\qquad (2-\alpha)s_0=s_0+\btilde,\qquad
1-(2-\alpha)\alpha=(1-\alpha)^2,
\end{equation}
and $\ewait-s_0=\btilde/(1-\alpha)^2$. Under (C$'$) we have $\chi\ge1-\alpha>0$, since $(2-\alpha)\alpha_p\ge1$, and
$\alpha_p/\alpha>2-\alpha$, since $\alpha_p>\alpha(2-\alpha)$.

\subsection{Bounds on the Optimum, Dominance and the Bahncard Bound}
\label{sec:s-site-lemmas}

\begin{supplemma}[Bounds on the offline optimum]
\label{lem:s-site-opt}
In the single-site core: (a) $\OPT(x,e)\ge\min(x,\btilde+\alpha x)$. (b) If $\tau=0$ and $x>e$, then
$\OPT(x,e)\ge\min\{O_1,O_2,O_3,O_4\}$, where
\begin{equation}
\label{eq:s-site-opt}
O_1=x,\qquad O_2=\btilde+\alpha e+\mu+(x-e),\qquad O_3=2\btilde+\alpha e+\alpha_p(x-e),\qquad
O_4=\btilde+\alpha_p x,
\end{equation}
with equality when $e\ge\lambda$.
\end{supplemma}

\begin{IEEEproof}
(a) A schedule without a lease costs $x$. Otherwise it pays at least one $\btilde$, and every unit of demand costs at
least $\alpha$ per unit time, since $\alpha<\alpha_p$ and $\alpha<1$.

(b) Sort the schedules by the leases they buy. Without a lease the cost is $x=O_1$. With a protected lease only, it is
at least $\btilde+\alpha_px=O_4$, since fallback costs $1\ge\alpha_p$. With a revocable and a protected lease there
are two commits, the revocable time $t_r$ is at most $e$ because no revocable supply exists after $e$, and the rest
of the demand costs at least $\alpha_p$ per unit time; as $\alpha<\alpha_p$, the cost is at least
$2\btilde+\alpha t_r+\alpha_p(x-t_r)\ge O_3$. With a revocable lease and no protected one there is one commit, the
revocable time is at most $e$, the rest is on fallback, and since $x>e$ the demand leaves the replica while it is
still on, which costs $\mu$; the cost is at least $O_2$. When $e\ge\lambda$, each $O_i$ is the cost of a feasible
schedule: no lease; a revocable lease from time $0$ with a cold reclaim at $e$; a revocable lease from time $0$ with
a pre-warm committed at $e-\lambda\ge0$, so that the protected replica takes over at $e$; a protected lease from time
$0$. Hence equality holds.
\end{IEEEproof}

A brute-force optimum over all schedules on a grid confirms Lemma~\ref{lem:s-site-opt}(b) on \val{sc.l1.n} random
instances with zero violation. When
$e<\lambda$, $\OPT$ cannot pre-warm and chooses among a cold reclaim, a cold reclaim followed by protection, and
protection from the start. Under (C$'$) the second option is never strictly best: it needs
$\lambda>e>(\btilde+\mu)/(\alpha_p-\alpha)\ge s_0$, against $\lambda\le s_0$.

\begin{supplemma}[Dominance]
\label{lem:s-site-dominance}
In the single-site core with $\tau=0$, every deterministic algorithm can be replaced by one that costs no more on
every instance and in which (i) live demand is never moved to fallback voluntarily; (ii) after a notice that ends a
held revocable lease at $e$, a pre-warm is committed at $e-\lambda$ or not at all; (iii) after a cold reclaim, the
only remaining decision is when to buy protection.
\end{supplemma}

\begin{IEEEproof}
Each item replaces a schedule by one that differs on one interval of time and costs no more for every demand end.
(i) A voluntary move pays $\mu$ and then $1$ per unit time on fallback; keeping the replica until its lease ends pays
$\alpha<1$ per unit time and at most the same $\mu$ at the end of the lease, and nothing if the demand ends first.
(ii) A commit at $d<e-\lambda$ lets the protected replica take over at $d+\lambda<e$, so it pays $\alpha_p-\alpha>0$
more per unit time on $[d+\lambda,e)$, and it pays $\btilde$ for every demand end in $(d,e-\lambda]$, where a commit
at $e-\lambda$ pays nothing. A commit at $d>e-\lambda$ takes over after $e$, so the demand is stranded at $e$ as in a
cold reclaim; a cold reclaim followed by protection bought at $\max(d,e)$ pays the same $\mu$ and the same $\btilde$,
the latter for fewer demand ends, and its protected replica serves from its purchase (item 4 of
Section~\ref{sec:s-site-model}) instead of after a load. (iii) After a cold reclaim at $e$ no revocable supply is
left, so the demand is on fallback or on a protected lease, and by (i) a protected lease is kept once bought; the
plan is therefore the time at which protection is bought.
\end{IEEEproof}

For $\tau>0$ the list is incomplete if a second revocable lease is allowed (one bought just before $e$ runs past $e$),
which is why the core allows one revocable lease per episode and why the results that use
Lemma~\ref{lem:s-site-dominance} are stated for $\tau=0$. With these reductions a deterministic algorithm is a plan
before any notice together with a plan after each possible notice, and the exact solver of the game enumerates all such
strategies on a time grid, including planned upgrades to a protected lease before a notice; every exact value below
comes from it or from the audit's independent variants of it (Supplement~\ref{sec:s-v-programs}).

\begin{supplemma}[Deterministic Bahncard bound]
\label{lem:s-site-bahncard}
In the single-site core, for every $\tau\ge0$, every deterministic algorithm has ratio at least $2-\alpha$.
\end{supplemma}

\begin{IEEEproof}
The argument is the deterministic lower bound for the Bahncard problem~\cite{supp-fleischer2001bahncard}: with $e=\infty$
a lease is a card that costs $\btilde$, never expires and discounts service from $1$ to $\alpha$. Take $e=\infty$. If
the algorithm never buys a lease, $x\to\infty$ gives the ratio $x/(\btilde+\alpha x)\to1/\alpha\ge2-\alpha$, since
$1-(2-\alpha)\alpha=(1-\alpha)^2\ge0$. Otherwise let $s$ be its first purchase, revocable or protected. At $x=s^+$ it
has paid at least $s+\btilde$, while $\OPT\le\min(s,\btilde+\alpha s)$, so its ratio is at least
\begin{equation}
\label{eq:s-site-f1}
F_{\mathrm I}(s)=\frac{s+\btilde}{\min(s,\btilde+\alpha s)}.
\end{equation}
For $s\le s_0$ the minimum is $s$ and $F_{\mathrm I}(s)=1+\btilde/s\ge1+\btilde/s_0=2-\alpha$. For $s\ge s_0$,
$F_{\mathrm I}(s)=(s+\btilde)/(\btilde+\alpha s)$, whose derivative has the sign of $(1-\alpha)\btilde>0$, and
$F_{\mathrm I}(s_0)=(s_0+\btilde)/s_0=2-\alpha$ by~\eqref{eq:s-site-id}. The instance never ends a lease, so the bound holds for
every $\tau$, with or without a second revocable lease.
\end{IEEEproof}

The proof also shows that $F_{\mathrm I}$ decreases on $(0,s_0]$, increases on $[s_0,\infty)$ and attains $2-\alpha$ only at
$s_0$. We call the instance of the proof, no reclaim and a demand that ends just after the first purchase, adversary~I.

\subsection{Insurance and the Price of Revocability}
\label{sec:s-site-por}

Theorem~\ref{thm:notice} gives the notice at which an algorithm that reacts to notices attains the ratio
$2-\alpha$. The alternative is to insure up front, buying protection before any notice. Proposition~\ref{prop:por} gives the exact
ratio of insurance and a lower bound on the best reactive ratio; their comparison is the insurance test of
critical-ratio renting (Section~\ref{sec:s-guard-a9}). The price of revocability $\PoR(H):=\CR^*(H)/(2-\alpha)$ is the
premium over a lease never reclaimed.

\begin{suppproposition}[Insurance and the price of revocability]\label{prop:por}
In the single-site core with $\tau=0$, let $\CRins=\max\{2-\alpha,\alpha_p/\alpha\}$ and let $\CRreact(H)$ be the
best ratio of deterministic algorithms that never insure before a notice. (a) Every deterministic algorithm that
buys protection before its first notice and holds it until the demand ends has ratio at least $\CRins$; buying
protection at $s_0$ attains $\CRins$ for all $\mu$, $H$, $\lambda$. (b) $\CR^*(H)=\min\{\CRins,\CRreact(H)\}$, and
$\CR^*(H)=2-\alpha$ if $\alpha_p\le\alpha(2-\alpha)$. (c) $\CRreact(H)\ge\LBreact(H)$, the value of adversaries~I
and~II against such algorithms. With $\bar\mu=\mu$ if $H<\lambda$ and $\bar\mu=\min(\mu,\btilde)$ otherwise, if
$H(1-\alpha)<\btilde+\bar\mu$, then $\LBreact(H)\ge\max\{2-\alpha,(s^\ast+\btilde)/(\btilde+\alpha s^\ast)\}$,
where $s^\ast$ is the positive root of
\begin{equation}\label{eq:singlesite-por}
\begin{aligned}
&(1-\alpha)s^2+\bigl(H(1-\alpha^2)-\alpha(\btilde+\bar\mu)\bigr)s\\
&\qquad+\btilde\bigl(H(1-\alpha)-\btilde-\bar\mu\bigr)=0.
\end{aligned}
\end{equation}
\end{suppproposition}

Parts (a) and (b) give the exact ratio of insurance, and part (c) bounds the reactive algorithms by adversaries~I
and~II. Call a deterministic algorithm \emph{insuring} if, on the instance without an
announcement ($e=\infty$), it commits to protection at some finite time, and \emph{reactive} otherwise. Before a
notice an algorithm behaves as on that instance, so a reactive algorithm never insures before a notice, an insuring
one does so whenever its notice comes after its commit, and $\CRreact$ is the best ratio of reactive algorithms.

\begin{IEEEproof}
(a) Let an algorithm commit to protection at time $t$ on the instance $e=\infty$ and hold it until the demand ends.
With $x\to\infty$ it pays at least $\alpha_p(x-t)$, while $\OPT\le\btilde+\alpha x$, so its ratio is at least
$\alpha_p/\alpha$; with Lemma~\ref{lem:s-site-bahncard} it is at least $\CRins$. The algorithm $\INS$ buys
protection at $s_0$. Its cost does not depend on $e$: $x$ for $x\le s_0$ and $s_0+\btilde+\alpha_p(x-s_0)$ for
$x>s_0$. By Lemma~\ref{lem:s-site-opt}(a), $\OPT\ge\min(x,\btilde+\alpha x)$, which is $x$ for $x\le s_0$ and
$\btilde+\alpha x$ for $x\ge s_0$. The ratio is $1$ for $x\le s_0$; for $x>s_0$ it is
$(s_0+\btilde+\alpha_p(x-s_0))/(\btilde+\alpha x)$, a linear-fractional and hence monotone function of $x$, whose
supremum is its value at $x=s_0^+$, $(s_0+\btilde)/(\btilde+\alpha s_0)=2-\alpha$ by~\eqref{eq:s-site-id}, or its
limit $\alpha_p/\alpha$ as $x\to\infty$. Both are attained with $e=\infty$, where $\OPT=\min(x,\btilde+\alpha x)$.
So the ratio of $\INS$ is exactly $\CRins$, for all $\mu$, $H$ and $\lambda$.

(b) Every deterministic algorithm is insuring or reactive. Insuring algorithms have ratio at least $\CRins$ by (a),
and $\INS$ attains it; the best reactive ratio is $\CRreact(H)$. Hence $\CR^*(H)=\min\{\CRins,\CRreact(H)\}$. If
$\alpha_p\le\alpha(2-\alpha)$, then $\alpha_p/\alpha\le2-\alpha$ and $\CRins=2-\alpha$, so $\CR^*(H)\le2-\alpha$, and
Lemma~\ref{lem:s-site-bahncard} gives equality.

(c) Fix a reactive algorithm and let $s\in(0,\infty]$ be its revocable purchase time on the instance without an
announcement ($s=\infty$ if it buys none). With $\tau=0$ a lease ends at $e$. Adversary~I ($e=\infty$, $x=s^+$)
gives the ratio $F_{\mathrm I}(s)$ of~\eqref{eq:s-site-f1}. Adversary~II announces right after the purchase, at $s^+$, with
window end $e=s+H$. From $s^+$ on the algorithm knows $e$ and nothing else, so by Lemma~\ref{lem:s-site-dominance} it
either commits a pre-warm at $y=e-\lambda$, which needs $H\ge\lambda$, or goes cold at $e$ and buys protection at
$e+\theta$ for some $\theta\in[0,\infty]$. Against the commit, the demand end $x=y^+$ costs it
$s+\btilde+\alpha(y-s)+\btilde$, while $\OPT$, not yet reclaimed, pays $\min(y,\btilde+\alpha y)$, and $x=e^+$ costs
it $s+2\btilde+\alpha H$. Against the cold reaction every demand end $x=e+t$, $t>0$, is available, at cost
$s+\btilde+\alpha H+\mu+\tailf_\theta(t)$, where $\tailf_\theta(t)=t$ for $t\le\theta$ and
$\tailf_\theta(t)=\theta+\btilde+\alpha_p(t-\theta)$ for $t>\theta$. Hence the algorithm's ratio is at least
$\max\{F_{\mathrm I}(s),F_{\mathrm{II}}(s)\}$, with
\begin{equation}
\label{eq:s-site-f2}
F_{\mathrm{II}}(s)=\min\biggl\{\inf_{\theta\ge0}\sup_{t>0}\frac{s+\btilde+\alpha H+\mu+\tailf_\theta(t)}{\OPT(e+t,e)},\
\max\Bigl\{\frac{s+2\btilde+\alpha(H-\lambda)}{\min(y,\btilde+\alpha y)},
\frac{s+2\btilde+\alpha H}{\OPT(e^+,e)}\Bigr\}\biggr\},
\end{equation}
where the second (warm) term exists only if $H\ge\lambda$ and its first entry only if $\lambda>0$. The value of adversaries~I
and~II against reactive algorithms is $\LBreact(H)=\inf_{s>0}\max\{F_{\mathrm I}(s),F_{\mathrm{II}}(s)\}$. An algorithm that
buys nothing before a notice has ratio at least $1/\alpha$ ($e=\infty$, $x\to\infty$). As
$\max\{F_{\mathrm I}(s),F_{\mathrm{II}}(s)\}\to1/\alpha$ for $s\to\infty$, we have $1/\alpha\ge\LBreact(H)$, so this case is covered. Hence
$\CRreact(H)\ge\LBreact(H)$, and by (b) $\CR^*(H)\ge\min\{\CRins,\LBreact(H)\}$.

For the closed form, $F_{\mathrm I}(s)\ge \underline F_{\mathrm I}(s):=(s+\btilde)/(\btilde+\alpha s)$, which increases in $s$, and
$F_{\mathrm{II}}(s)\ge \underline F_{\mathrm{II}}(s):=(s+\btilde+\alpha H+\bar\mu)/(s+H)$: at $x=e^+$ the cold reaction pays at least
$s+\btilde+\alpha H+\mu$, the warm one, available only if $H\ge\lambda$, pays $s+2\btilde+\alpha H$, both are at least
$s+\btilde+\alpha H+\bar\mu$, and $\OPT(e^+,e)\le e=s+H$. The derivative of $\underline F_{\mathrm{II}}$ has the sign of
$H(1-\alpha)-\btilde-\bar\mu$, so $\underline F_{\mathrm{II}}$ decreases when $H(1-\alpha)<\btilde+\bar\mu$. Clearing denominators,
\begin{equation}
(s+H)(\btilde+\alpha s)\bigl(\underline F_{\mathrm I}(s)-\underline F_{\mathrm{II}}(s)\bigr)=(1-\alpha)s^2+\bigl(H(1-\alpha^2)-\alpha(\btilde+\bar\mu)\bigr)s
+\btilde\bigl(H(1-\alpha)-\btilde-\bar\mu\bigr),
\end{equation}
the quadratic of Proposition~\ref{prop:por}. Its leading coefficient is positive and its constant term negative, so
it has one positive root $s^\ast$, with $\underline F_{\mathrm I}<\underline F_{\mathrm{II}}$ on $(0,s^\ast)$ and $\underline F_{\mathrm I}>\underline F_{\mathrm{II}}$ beyond. Hence
$\max\{\underline F_{\mathrm I}(s),\underline F_{\mathrm{II}}(s)\}\ge \underline F_{\mathrm{II}}(s^\ast)=\underline F_{\mathrm I}(s^\ast)$ for $s\le s^\ast$, as $\underline F_{\mathrm{II}}$ decreases, and for $s\ge s^\ast$, as
$\underline F_{\mathrm I}$ increases. With $\LBreact(H)\ge\inf_sF_{\mathrm I}(s)=2-\alpha$ (Lemma~\ref{lem:s-site-bahncard}) this gives
$\LBreact(H)\ge\max\{2-\alpha,(s^\ast+\btilde)/(\btilde+\alpha s^\ast)\}$.
\end{IEEEproof}

Parts (a) and (b) use only the instance $e=\infty$ and Lemma~\ref{lem:s-site-opt}(a), so they hold for every
$\tau\ge0$. The value $\bar\mu=\mu$ cannot replace $\min(\mu,\btilde)$ once $H\ge\lambda>0$, because the pre-warm can
be cheaper than the cold reaction: at $\alpha=0.1$, $\alpha_p=0.5363$, $\mu=4\btilde$ and $\lambda=H=0.1\btilde$ the
expression with $\mu$ gives \val{sc.p8.ma.quad}, but buying at $s_0$ and pre-warming gives
$\max\{F_{\mathrm I},F_{\mathrm{II}}\}=3-2\alpha=\val{sc.p8.ma.warm}$ (part D of the audit's re-check, listed in Supplement~\ref{sec:s-v-programs}).

\emph{Numerical checks.} On the parameter scan of the theory check (\val{sc.p8.scan.rows} points; programs in
Supplement~\ref{sec:s-v-programs}), the best plan that insures before a notice differs from $\CRins$ by grid error
only, and plans that insure first and switch back to a revocable lease later did not lower $\CR^*$ at any point that
the audit checked, numerical evidence for holding insurance to the end of the demand. On the \val{sc.p8.tau0.rows}
points with $\tau=0$, $\min\{\CRins,\LBreact\}$ is within grid error of the exact value at \val{sc.p8.tau0.tight} of
them (tolerance \val{sc.p8.tol}); the others are rows where the known-window adversary~III of the proof of
Theorem~\ref{thm:notice} binds, rows with $\alpha=0$, $\lambda>0$ and $\mu=4\btilde$, and rows in the middle price band
of Section~\ref{sec:s-site-numerical}.

\emph{The price of revocability.} The lower bound of part (c) is proven, and its tabulated values are certified by two
independent interval-arithmetic computations over adversaries~I--III that need no grid over the algorithm's choices. At
the default prices with switch cost $\btilde$ they certify $\PoR(0)\ge\val{ss.por.h0.mua}$, $\val{ss.por.h0.mub}$ and
$\val{ss.por.h0.muc}$ for $\mu/\btilde=\val{ss.mu.a}$, $\val{ss.mu.b}$ and $\val{ss.mu.c}$, and
$\PoR(0)\ge\val{ss.por.h0.mud}$ for $\mu=2\btilde$, $\lambda>0$. At $\alpha=0.3$, $\alpha_p=0.7$ and $H=0$ they give
\val{sc.p8.a3.rig.a} for $\mu=0.5\btilde$, \val{sc.p8.a3.rig.c} for $\mu=\btilde$ and \val{sc.p8.a3.rig.d} for
$\mu=2\btilde$ with $\lambda>0$, so $\PoR(0)\ge\val{sc.p8.a3.por.a}$, \val{sc.p8.a3.por.c} and \val{sc.p8.a3.por.d}.
In the theory check's table at $\alpha=0.3$ the exact game agrees with $\min\{\CRins,\LBreact\}$ within grid error in
every cell, so there $\CR^*$ equals the closed form of Proposition~\ref{prop:por}(c) (verified numerically); in general
this equality is a conjecture. At the default prices the closed form is not tight in the row $\mu=2\btilde$,
$\lambda>0$, where $\OPT$'s pre-warm branch $O_3$ of Lemma~\ref{lem:s-site-opt} binds; the certified values there come
from the interval bounds.

\emph{When insurance binds.} With switch cost $\btilde$ at the default prices, where $\alpha_p/\alpha=\val{ss.crins}$,
the exact game insures up front in \val{ss.ninsure} of the \val{ss.ncells} cells with $\mu\le2\btilde$. Bisection of
the interval bound against $\CRins$ certifies that up-front insurance is optimal at $H=0$ and $\lambda>0$ for
$\mu\ge\val{sc.p8.cross.cert}\,\btilde$, and longer notice moves the crossover up. Section~\ref{sec:eval-site} measures
on the lender traces' reclaim episodes how the ratio and the total cost vary with $H$ and where insuring up front pays.

\subsection{The Notice Phase Transition: Proof of Theorem~\ref{thm:notice}}
\label{sec:s-site-notice}

\begin{restated}{Theorem}{thm:notice}[Notice phase transition]
In the single-site core under (C$'$), with switch cost $\btilde$ and site-window semantics, $\CR^*(H)=2-\alpha$ if
and only if $H\ge\Hstarmu$, where
\begin{equation*}\tag{\ref{eq:singlesite-thresholds}}
\begin{aligned}
\Hstarmu&=\min\bigl\{\Hbar(\ecold),\ \max\{\lambda,\Hbar(\ewarm)\}\bigr\},\\
\ecold&=\max\Bigl\{s_0+\tfrac{\mu}{2(1-\alpha)},\ \tfrac{\mu-2(1-\alpha)\btilde}{\alpha(1-\alpha)},\
  \tfrac{\mu+\alpha\btilde}{\chi}\Bigr\},\\
\ewarm&=\max\Bigl\{s_0+\tfrac{\btilde}{2(1-\alpha)},\ \tfrac{(1+\alpha)\btilde}{\chi},\\
&\qquad\qquad\mathbf{1}[\lambda>0]\Bigl(\lambda+\tfrac{(1+\alpha)\btilde}{\alpha(1-\alpha)}\Bigr)\Bigr\},
\end{aligned}
\end{equation*}
with $y/0=+\infty$ for $y>0$ and $-\infty$ for $y\le0$. $\Hstarmu=\infty$ is possible.
\end{restated}

The value $2-\alpha$ of Theorem~\ref{thm:notice} is the deterministic Bahncard bound of
Lemma~\ref{lem:s-site-bahncard}~\cite{supp-fleischer2001bahncard}; the theorem says when a reclaim adds nothing to it.

\begin{IEEEproof}
\emph{The algorithm $\ALGstar$.} Let the reaction that attains $\Hstarmu$ be cold if
$\Hbar(\ecold)\le\max\{\lambda,\Hbar(\ewarm)\}$ and warm otherwise; let $\ehat$ be its threshold ($\ecold$ or
$\ewarm$) and $\muhat$ its reclaim charge ($\mu$ for cold, $\btilde$ for warm). $\ALGstar$ acts as follows.
\begin{enumerate}
\item While no notice has come, it buys a revocable lease at $s_0$.
\item After a notice with window end $e\ge\ehat$, it holds the revocable lease, or buys it at $s_0$, and reacts at
$e$: cold (it pays $\mu$ and stays on fallback) or warm (it commits a pre-warm at $e-\lambda$).
\item After a notice with $e<\ehat$, it never buys a revocable lease, stays on fallback until $w=\max(e,s_0)$ and buys
protection at $w$.
\end{enumerate}
Let $H\ge\Hstarmu$. Then $H\ge\Hbar(\ehat)$, and if the reaction is warm, $H\ge\lambda$, so the commit at $e-\lambda$
comes after the notice. Every notice that arrives after $s_0$ falls under item 2: if $\ehat\le\ewait$, then
$\Hbar(\ehat)=\ehat-s_0$ and a notice at $r>s_0$ has $e=r+H>s_0+H\ge\ehat$; otherwise $\Hbar(\ehat)=\ehat$ and $e\ge
H\ge\ehat$. So item 3 occurs only when $\ehat\le\ewait$ and the notice precedes $s_0$.

\emph{Sufficiency.} We show $\ALGstar\le(2-\alpha)\OPT$ on every instance; with Lemma~\ref{lem:s-site-bahncard} this
gives $\CR^*(H)=2-\alpha$.

\emph{Case A: the demand ends before a reclaim matters.} Under items 1 and 2 with $x\le e$ (and $x\le e-\lambda$ for
a warm reaction with $\lambda>0$), $\ALGstar$ pays the ski-rental cost: $x$ for $x\le s_0$ and
$s_0+\btilde+\alpha(x-s_0)$ for $x>s_0$. Its ratio to $\min(x,\btilde+\alpha x)\le\OPT$
(Lemma~\ref{lem:s-site-opt}(a)) is $1$ for $x\le s_0$ and decreases in $x$ from $2-\alpha$ at $x=s_0$. Under item 3
with $x\le w$ it pays $x$: the ratio is $1$ for $x\le s_0$, and for $s_0<x\le e<\ehat\le\ewait$ it is
$x/(\btilde+\alpha x)$, which is at most $2-\alpha$ because $x(1-\alpha)^2\le(2-\alpha)\btilde$ is $x\le\ewait$.

\emph{Case B: $\ALGstar$ holds the revocable lease on $[s_0,e)$ and $x=e+t$, $t>0$.} It pays
$s_0+\btilde+\alpha(e-s_0)+\muhat+\tailf(t)=2\btilde+\alpha e+\muhat+\tailf(t)$, with $\tailf(t)=t$ (cold) or $\tailf(t)=\alpha_pt$
(warm). By Lemma~\ref{lem:s-site-opt}(b) it suffices that $(2-\alpha)O_i-\ALGstar\ge0$ for $i=1,\dots,4$ and all
$t>0$. Each difference is affine in $t$, so we check $t=0$ and the slope.
\begin{itemize}
\item $(2-\alpha)O_1-\ALGstar=2(1-\alpha)e-2\btilde-\muhat+\bigl((2-\alpha)t-\tailf(t)\bigr)$. The slope is at least
$1-\alpha$, and the value at $t=0$ is nonnegative if and only if $e\ge s_0+\muhat/(2(1-\alpha))$.
\item $(2-\alpha)O_2-\ALGstar=-\alpha\btilde+(1-\alpha)\alpha e+\bigl((2-\alpha)\mu-\muhat\bigr)
+\bigl((2-\alpha)t-\tailf(t)\bigr)\ge0$, because $e\ge s_0$ gives $(1-\alpha)\alpha e\ge\alpha\btilde$ and
$\muhat\le(2-\alpha)\mu$. The last inequality is clear for cold. The warm reaction attains $\Hstarmu$ only if
$\mu>\btilde$: for $\mu\le\btilde$, each term of $\ecold$ is at most the corresponding term of $\ewarm$, except the
second, which is below $s_0$ because $(\mu-2(1-\alpha)\btilde)/(\alpha(1-\alpha))\le(2\alpha-1)\btilde/(\alpha(1-\alpha))
<\btilde/(1-\alpha)$ for every $\alpha<1$; so $\ecold\le\ewarm$, $\Hbar(\ecold)\le\Hbar(\ewarm)$, and ties go to cold.
\item Cold: $(2-\alpha)O_3-\ALGstar=2(1-\alpha)\btilde+(1-\alpha)\alpha e-\mu+\bigl((2-\alpha)\alpha_p-1\bigr)t$. The
slope is nonnegative by (C$'$), and the value at $t=0$ is nonnegative if and only if
$e\ge(\mu-2(1-\alpha)\btilde)/(\alpha(1-\alpha))$. Warm: $(2-\alpha)O_3-\ALGstar=(1-2\alpha)\btilde+(1-\alpha)\alpha
e+(1-\alpha)\alpha_pt\ge(1-\alpha)\btilde>0$, using $e\ge s_0$.
\item $(2-\alpha)O_4-\ALGstar=\chi e-\alpha\btilde-\muhat+\bigl((2-\alpha)\alpha_pt-\tailf(t)\bigr)$. The slope is
$(2-\alpha)\alpha_p-1\ge0$ (cold) or $(1-\alpha)\alpha_p\ge0$ (warm), and the value at $t=0$ is nonnegative if and
only if $e\ge(\muhat+\alpha\btilde)/\chi$.
\end{itemize}
For the warm reaction with $\lambda>0$ the demand may also end in $(e-\lambda,e]$, after the commit. Then $\ALGstar$
pays $s_0+\btilde+\alpha(x-s_0)+\btilde=3\btilde+\alpha x$, and $\OPT\ge\min(x,\btilde+\alpha x)$. The ratio falls
in $x$, and at $x=(e-\lambda)^+$ it is at most $2-\alpha$ if and only if $e-\lambda\ge3\btilde/(2(1-\alpha))$ and
$e-\lambda\ge(1+\alpha)\btilde/(\alpha(1-\alpha))$; the second implies the first. With $\muhat=\mu$ the conditions
together read $e\ge\ecold$, and with $\muhat=\btilde$ they read $e\ge\ewarm$: in both cases $e\ge\ehat$, which item 2
guarantees. Since $\ehat\ge s_0$, the uses of $e\ge s_0$ above are justified.

\emph{Case C: item 3 with $x>w$.} $\ALGstar$ pays $w+\btilde+\alpha_p(x-w)$. As $x>w\ge e$,
Lemma~\ref{lem:s-site-opt}(b) applies; every $O_i$ grows at rate at least $\alpha_p$ in $x$, and
$(2-\alpha)\alpha_p\ge\alpha_p$, so it suffices to check $x=w$.
\begin{itemize}
\item If $e\le s_0$, then $w=s_0$ and $\ALGstar$ pays $s_0+\btilde=(2-\alpha)s_0$, while at $x=s_0$ we have
$O_1=s_0$, $O_2=s_0+\mu+\btilde-(1-\alpha)e\ge s_0+\mu$, $O_3\ge2\btilde+\alpha s_0>s_0$ (as $\alpha_p\ge\alpha$) and
$O_4=\btilde+\alpha_ps_0\ge s_0$.
\item If $s_0<e<\ehat$, then $w=e$ and $\ALGstar$ pays $e+\btilde$. Against $O_1$: $e+\btilde\le(2-\alpha)e$ as $e\ge
s_0$. Against $O_3$: $e+\btilde\le(2-\alpha)(2\btilde+\alpha e)$ if and only if $e\le(3-2\alpha)\btilde/(1-\alpha)^2$,
which holds since $e<\ehat\le\ewait$. Against $O_4$: $e+\btilde\le(2-\alpha)(\btilde+\alpha_pe)$ holds since
$(2-\alpha)\alpha_p\ge1$. Against $O_2$: $e+\btilde\le(2-\alpha)(\btilde+\alpha e+\mu)$ if and only if $e\le
e_B:=((1-\alpha)\btilde+(2-\alpha)\mu)/(1-\alpha)^2$. If $\mu\ge\btilde/(2-\alpha)$, then $e_B\ge\ewait>e$. Otherwise
$\mu<\btilde$, so the reaction is cold (Case B) and $\ehat=\ecold$, and every term of $\ecold$ is at most $e_B$:
$s_0+\mu/(2(1-\alpha))\le e_B$ directly; the second term is below $s_0$ (Case B); and
$(\mu+\alpha\btilde)/\chi\le(\mu+\alpha\btilde)/(1-\alpha)\le e_B$, because
$e_B-(\mu+\alpha\btilde)/(1-\alpha)=(\btilde(1-\alpha)^2+\mu)/(1-\alpha)^2\ge0$. Hence $e<\ecold\le e_B$.
\end{itemize}
So $\ALGstar$ has ratio at most $2-\alpha$. No step uses $\alpha\le\frac{1}{2}$.

\emph{Necessity.} Let $H<\Hstarmu$, and suppose that an algorithm has ratio $2-\alpha$; by
Lemma~\ref{lem:s-site-dominance} we may assume that its plans after a notice have the form stated there.

Step 1. While no notice has come, it buys a revocable lease at exactly $s_0$: never buying gives $1/\alpha>2-\alpha$,
a first purchase at $s\ne s_0$ gives $F_{\mathrm I}(s)>2-\alpha$ under adversary~I, and insuring gives at least $\alpha_p/\alpha>2-\alpha$
by Proposition~\ref{prop:por}(a).

Step 2. Suppose it holds the lease bought at $s_0$ when a notice with window end $e\ge s_0$ arrives; then $e\ge\lambda$
by (C$'$), so $\OPT$'s pre-warm exists and Lemma~\ref{lem:s-site-opt}(b) holds with equality. Its ratio at $x=e^+$,
and after a commit with $\lambda>0$ also at $x=(e-\lambda)^+$, is at most $2-\alpha$ only if the reaction is cold and
$e\ge\ecold$, or $H\ge\lambda$, the reaction is warm and $e\ge\ewarm$: the inequalities of Case B at $t=0$ and the
commit condition are then comparisons with the costs of actual schedules of $\OPT$. (The converse needs more, for
example $(2-\alpha)\mu\ge\btilde$ for warm, and is not used.) Adversary~II announces right after the purchase, with
$e=s_0+H$, so $s_0+H\ge e_{\min}$, where $e_{\min}=\min\{\ecold,\ewarm\}$ if $H\ge\lambda$ and $e_{\min}=\ecold$
otherwise.

Step 3. Adversary~III (known window) announces at $r=e-H<s_0$ a window end $e>\ewait$, so the algorithm holds nothing
and knows $e$. Staying on fallback until $e$ gives the ratio $e/(\btilde+\alpha e)>2-\alpha$ at $x=e^-$, because
$e>\ewait$; a first purchase at $u\ne s_0$ gives more than $2-\alpha$ at $x=u^+$; protection at $s_0$ gives, at
$x=e^-$, the ratio $2-\alpha+(\alpha_p-(2-\alpha)\alpha)(e-s_0)/(\btilde+\alpha e)>2-\alpha$. So it buys a revocable
lease at $s_0$, and Step 2 applies to it: $e\ge e_{\min}$ for every $e\in(\ewait,s_0+H)$ with $e\ge H$.

If $e_{\min}\le\ewait$, Step 2 gives $H\ge e_{\min}-s_0=\Hbar(e_{\min})$. Otherwise, if $H<e_{\min}$, every $e$ in
$(\max\{H,\ewait\},\min\{s_0+H,e_{\min}\})$ violates Step 3, and this interval is nonempty because $s_0+H\ge
e_{\min}>\ewait$ by Step 2; hence $H\ge e_{\min}=\Hbar(e_{\min})$. In both cases $H\ge\Hbar(e_{\min})$. If
$H\ge\lambda$, this reads $H\ge\min\{\Hbar(\ecold),\Hbar(\ewarm)\}$ and, with $H\ge\lambda$, gives
$H\ge\min\{\Hbar(\ecold),\max\{\lambda,\Hbar(\ewarm)\}\}=\Hstarmu$; if $H<\lambda$, it reads
$H\ge\Hbar(\ecold)\ge\Hstarmu$. Either way $H\ge\Hstarmu$, a contradiction.

\emph{Uniform gap.} The steps show that no algorithm has ratio exactly $2-\alpha$. Since $\CR^*(H)$ is an infimum, we
also need $\CR^*(H)\ge2-\alpha+\varpi$ for some $\varpi>0$. Fix $H<\Hstarmu$. Each violation above is strict, and each ratio
used is continuous in the algorithm's purchase time. (a) Never buying before a notice gives $1/\alpha$, and insuring
first gives at least $\alpha_p/\alpha$; both exceed $2-\alpha$ by a fixed amount. (b) If $e_{\min}\le\ewait$, use adversary~II
with window end $e=\max\{s,s_0\}+H$, announced right after the purchase at $s$. At $s=s_0$ every reaction exceeds
$2-\alpha$ by some $\varpi_2>0$: the binding inequality of Case B is linear in $e$ with positive slope, or, for the second
term of $\ecold$ at $\alpha=0$, independent of $e$, and $e<e_{\min}$. The algorithm's costs are affine in $s$, so
there is $\delta>0$ such that every reaction still exceeds $2-\alpha+\varpi_2/2$ when $|s-s_0|<\delta$. If
$|s-s_0|\ge\delta$, adversary~I gives at least $\min\{F_{\mathrm I}(s_0-\delta),F_{\mathrm I}(s_0+\delta)\}>2-\alpha$. (c) Otherwise fix one
window end $e^\dagger$ in the nonempty interval above and use adversary~III with $\delta<s_0+H-e^\dagger$, so that the notice
precedes any purchase in $(s_0-\delta,s_0+\delta)$. Waiting until $e^\dagger$ and buying protection at $u$ give ratios
above $2-\alpha$ by a fixed amount near $u=s_0$. A revocable purchase at $u$ with $|u-s_0|\ge\delta$ is excluded by adversary~I
as in (b), and one with $|u-s_0|<\delta$ by the continuity argument of (b) at window end $e^\dagger<e_{\min}$. So
$\varpi=\min\{1/\alpha-(2-\alpha),\ \alpha_p/\alpha-(2-\alpha),\ \varpi_2/2\text{ (or its analogue under adversary~III)},\
F_{\mathrm I}(s_0\pm\delta)-(2-\alpha)\}>0$, and $\CR^*(H)\ge2-\alpha+\varpi$.
\end{IEEEproof}

\emph{Two regimes.} If the better reaction's threshold $\ehat$ is at most $\ewait$, a short window announced early can
be sat out on fallback, only the reclaim right after the purchase matters, and $\Hstarmu=\ehat-s_0$. Otherwise the
adversary announces a window too long to sit out and too short to recover from, and the notice must cover the whole
window: $\Hstarmu=\ehat$. This known-window regime comes from site-window semantics
(Section~\ref{sec:s-site-numerical}). $\Hstarmu=\infty$ occurs, for example, at $\alpha=0$, $\lambda>0$ and
$\mu>2\btilde$, where no notice restores $2-\alpha$.

\emph{Numerical verification.} Theorem~\ref{thm:notice} is also verified numerically. The exact game at grid step
$0.1$ reproduces $\Hstarmu$ rounded up to the grid in every case of its grid, which covers both reactions and both
regimes. $\ALGstar$, simulated independently of the game solver and coded again and evaluated exactly in $x$, never
exceeds $2-\alpha$ at $H\ge\Hstarmu$ beyond rounding and exceeds it just below $\Hstarmu$. An interval lower bound over
all deterministic algorithms with adversaries~I, II and~III, which does not use Lemma~\ref{lem:s-site-dominance}, puts
$\CR^*(H)$ above $2-\alpha$ below the threshold in each of its cases with finite $\Hstarmu$.

\subsection{Closed Forms and the Design Rule: Proof of Corollary~\ref{cor:rule}}
\label{sec:s-site-rule}

\begin{restated}{Corollary}{cor:rule}[Design rule]
In the single-site core under (C), with switch cost $\btilde$ and site-window semantics: (a) if $\mu\le\btilde$,
$\Hstarmu=\mu/(2(1-\alpha))$ for every $\lambda$; (b) if $\lambda=0$, $\Hstarmu=\min(\mu,\btilde)/(2(1-\alpha))$; (c)
if $\lambda>0$ and $\mu\le2\btilde$, $\Hstarmu=\mu/(2(1-\alpha))$ provided $(\mu+\alpha\btilde)/\chi\le
s_0+\mu/(2(1-\alpha))$, which holds for $\mu\le2(1-\alpha)\btilde$ and at $\mu=2\btilde$ reads
$\alpha_p\ge(2+\alpha-\alpha^2)/(2(2-\alpha))$. In physical units, with $\mu$, $\btilde$ in currency per replica,
$q_j$, $g_ja_{\ell k}$ the fallback cost and the rent of a fully used replica per unit time, and the proviso of (c)
for $\lambda>0$,
\begin{equation*}\tag{\ref{eq:singlesite-rule}}
\Hstarmu=\frac{1}{2(q_j-g_ja_{\ell k})}\cdot\begin{cases}\mu, & \lambda>0,\ \mu\le2\btilde,\\
\min(\mu,\btilde), & \lambda=0.\end{cases}
\end{equation*}
\end{restated}

Corollary~\ref{cor:rule} gives the closed forms of $\Hstarmu$ and the design rule in physical units. Condition (C) adds
$\alpha\le\frac{1}{2}$ to (C$'$); only this proof uses it.

\begin{IEEEproof}
Under (C) four facts hold.
\begin{enumerate}
\item[(i)] $s_0+\mu/(2(1-\alpha))\ge(\mu-2(1-\alpha)\btilde)/(\alpha(1-\alpha))$ if and only if $\mu\le2\btilde$:
multiplied by $\alpha(1-\alpha)$, the inequality reads $(2-\alpha)\btilde\ge(2-\alpha)\mu/2$; at $\alpha=0$ the right
side is $-\infty$ exactly when $\mu\le2\btilde$.
\item[(ii)] $s_0+\mu/(2(1-\alpha))\le\ewait$ if and only if $\mu\le2\btilde/(1-\alpha)$, since
$\ewait-s_0=\btilde/(1-\alpha)^2$.
\item[(iii)] Since $\chi\ge1-\alpha$, $(\mu+\alpha\btilde)/\chi\le(\mu+\alpha\btilde)/(1-\alpha)\le
s_0+\mu/(2(1-\alpha))$ when $\mu\le2(1-\alpha)\btilde$.
\item[(iv)] $(1+\alpha)\btilde/\chi\le(1+\alpha)s_0\le s_0+\btilde/(2(1-\alpha))$, the last step because
$(1+\alpha)s_0=s_0+\alpha\btilde/(1-\alpha)$ and $\alpha\le\frac{1}{2}$.
\end{enumerate}
In general $\Hbar(\ecold)\ge\ecold-s_0\ge\mu/(2(1-\alpha))$. For $\mu\le\btilde$ we have $\mu\le2(1-\alpha)\btilde$,
so (i) and (iii) give $\ecold=s_0+\mu/(2(1-\alpha))$, which is at most $\ewait$ by (ii); then
$\Hbar(\ecold)=\mu/(2(1-\alpha))$. For $\lambda=0$, (iv) gives $\ewarm=s_0+\btilde/(2(1-\alpha))$, which is at most
$\ewait$ by (ii) with $\mu=\btilde$, so $\Hbar(\ewarm)=\btilde/(2(1-\alpha))$.

(a) Let $\mu\le\btilde$. Then $\Hbar(\ecold)=\mu/(2(1-\alpha))$, while $\max\{\lambda,\Hbar(\ewarm)\}\ge\ewarm-s_0\ge
\btilde/(2(1-\alpha))\ge\mu/(2(1-\alpha))$. So $\Hstarmu=\mu/(2(1-\alpha))$ for every $\lambda$, and $\alpha_p$ enters
only through (C).

(b) Let $\lambda=0$. Then $\Hstarmu=\min\{\Hbar(\ecold),\btilde/(2(1-\alpha))\}$. For $\mu\le\btilde$ this is
$\mu/(2(1-\alpha))$ by (a); for $\mu>\btilde$ it is $\btilde/(2(1-\alpha))$, since
$\Hbar(\ecold)\ge\mu/(2(1-\alpha))>\btilde/(2(1-\alpha))$. In both cases $\Hstarmu=\min(\mu,\btilde)/(2(1-\alpha))$.

(c) Let $\lambda>0$, $\mu\le2\btilde$ and $(\mu+\alpha\btilde)/\chi\le s_0+\mu/(2(1-\alpha))$. By (i) and this
proviso, $\ecold=s_0+\mu/(2(1-\alpha))$, which is at most $\ewait$ by (ii), so
$\Hbar(\ecold)=\mu/(2(1-\alpha))\le\mu\le2\btilde$, using $\alpha\le\frac{1}{2}$. The warm threshold has
$\Hbar(\ewarm)\ge\ewarm-s_0\ge\lambda+(1+\alpha)\btilde/(\alpha(1-\alpha))-s_0=\lambda+\btilde/(\alpha(1-\alpha))
\ge4\btilde$, as $\alpha(1-\alpha)\le\frac{1}{4}$. Hence $\Hstarmu=\mu/(2(1-\alpha))$. The proviso holds for
$\mu\le2(1-\alpha)\btilde$ by (iii). At $\mu=2\btilde$ it reads $(2+\alpha)\btilde/\chi\le2\btilde/(1-\alpha)$, that
is, $(2+\alpha)(1-\alpha)+2\alpha\le2(2-\alpha)\alpha_p$, or $\alpha_p\ge(2+\alpha-\alpha^2)/(2(2-\alpha))$.

Physical units. A cost in currency per replica divided by $q_j$ is a time, and $\alpha=g_ja_{\ell k}/q_j$. The
threshold $\mu/(2(1-\alpha))$ of the normalized core is therefore $(\mu/q_j)/(2(1-g_ja_{\ell k}/q_j))=
\mu/(2(q_j-g_ja_{\ell k}))$ in physical units, and likewise for $\min(\mu,\btilde)$. The conditions are (C), in
which $\lambda\le s_0$ reads $\lambda\le\btilde/(q_j-g_ja_{\ell k})$, and, for $\lambda>0$, the proviso of (c).
\end{IEEEproof}

\emph{The proviso is needed.} Without it the closed form of (c) is wrong. At $\alpha=1/3$, $\alpha_p=0.6$,
$\mu=2\btilde$ and $\lambda=0.5\btilde$, (C) holds but the proviso, which needs $\alpha_p\ge2/3$, fails. The closed
form gives $1.5\btilde$, while Theorem~\ref{thm:notice} gives $\Hstarmu=2\btilde$, set by the $\chi$ term of
$\ecold$. The exact game gives $\CR=\val{sc.c7.ex.exact}$ at $H=1.5\btilde$ and \val{sc.c7.ex.exact2} at
$H=1.95\btilde$, against $2-\alpha=5/3$, and the interval bound over all
deterministic algorithms certifies $\CR^*(1.5\btilde)\ge\val{sc.c7.ex.rig}$. At the
default prices the proviso at $\mu=2\btilde$ needs $\alpha_p\ge\val{sc.c7.proviso}$ and holds.

\emph{Why the load time drops out.} Covering a pre-warm commit needs notice of at least
$\lambda+\btilde/(\alpha(1-\alpha))\ge4\btilde$, so for $\mu\le2\btilde$ (with the proviso) the stranding cost is better
absorbed cold and $\mu$, not $\lambda$, sets the threshold; with a cheaper switch the pre-warm pays and $\lambda$ enters
$\Hstarmu$ (Section~\ref{sec:s-site-switch}).

\emph{Priced notice.} If notice $H$ costs $a(H)$ per GPU and unit time, the rule reads $H=\mu/(2(q_j-g_ja(H)))$; this
use of the rule is a heuristic, since an $\OPT$ that may buy a cheaper contract with shorter notice is not analyzed.

\begin{suppcorollary}[Threshold without a protected tier]
\label{cor:s-site-rrl}
In the single-site core without a protected tier, with $\tau=0$ and site-window semantics, for every
$\alpha\in[0,1)$ and $\mu\ge0$, the optimal deterministic ratio is $2-\alpha$ if and only if
$H\ge\Hbar\bigl(s_0+\mu/(2(1-\alpha))\bigr)$. At $\alpha=0$ the condition is $H\ge\mu/2$ for $\mu\le2\btilde$ and
$H\ge\btilde+\mu/2$ for $\mu>2\btilde$.
\end{suppcorollary}

\begin{IEEEproof}
The proof of Theorem~\ref{thm:notice} applies with the cold reaction, no protected lease anywhere, and staying on
fallback in place of buying protection in item 3 of $\ALGstar$. Lemma~\ref{lem:s-site-opt}(b) then has only the
branches $O_1$ and $O_2$, both attained. In Case B the $O_2$ inequality holds as before, so the only condition is
$e\ge s_0+\mu/(2(1-\alpha))$, which takes the place of $\ehat$. In Case C, $\ALGstar$ pays $x$; for $x\le e$ the ratio
is at most $2-\alpha$ because $e\le\ewait$, and for $x>e$ the ratio against $O_1$ is $1$, while
$(2-\alpha)O_2-x$ grows at rate $1-\alpha$ and is nonnegative at $x=e$, since $e(1-\alpha)^2\le(2-\alpha)\btilde
\le(2-\alpha)(\btilde+\mu)$. So Case C needs only $e\le\ewait$. Necessity is Steps 1 to 3 with the protected options
removed: in Step 1 the alternatives are never buying and buying at $s\ne s_0$, and in Step 3 staying on fallback
until $e$ and buying at $u\ne s_0$. No condition on $\alpha$ or $\mu$ is used. At $\alpha=0$, $s_0=\btilde$ and
$\ewait=2\btilde$, and $s_0+\mu/2\le\ewait$ if and only if $\mu\le2\btilde$, which gives the two forms.
\end{IEEEproof}

Without a protected tier the threshold at $\alpha=0$ is $\mu/2$ for $\mu\le2\btilde$. With a protected tier and
$\lambda=0$ it drops to $\min(\mu,\btilde)/2$ (Corollary~\ref{cor:rule}(b)), because the platform can then pre-warm
into protection at once; for $\lambda>0$ and $\mu\le2\btilde$ it stays at $\mu/2$ (Corollary~\ref{cor:rule}(c)). The
exact game reproduces Corollary~\ref{cor:s-site-rrl} rounded up to the grid of step $0.1$ in every case with
$\alpha\in\{0,1/3,1/2\}$ and $\mu/\btilde\in\{0.5,1,2,3,4,6\}$;
this is a numerical verification. The cases with $\mu>2\btilde/(1-\alpha)$ are known windows and depend on
site-window semantics.

\subsection{Results Established Numerically}
\label{sec:s-site-numerical}

\emph{Slow loading.} With $\tau=0$, $\lambda>0$ and no notice, the protected tier lowers $\OPT$'s reclaim cost to
$\min(\mu,\btilde)$ through a pre-warm but not the algorithm's, which cannot pre-warm when $H<\lambda$, so it can raise
the optimal ratio. At $\alpha=0$, $\alpha_p=0.5$, $H=0$ and $\mu=4\btilde$, the bound $\LBreact$ of
Proposition~\ref{prop:por}(c) (which holds without a protected tier with $\bar\mu=\mu$) is certified by interval
arithmetic at \val{sc.p7.cert.menu} with the protected tier and $\lambda=0.5\btilde$ and at \val{sc.p7.cert.rrl}
without it, and the exact game gives \val{sc.p7.ex.menu} and \val{sc.p7.ex.rrl}, so the lower bounds are tight up to
grid error (verified numerically); the comparison is between ratios, since the two benchmarks differ.

\emph{Guaranteed period and notice.} In the core's model a lease bought at $s$ ends at $\max(e,s+\tau)$, so the
guaranteed period and the notice overlap: on the scan $\CR(H=0,\tau=\btilde)=\CR(H=\btilde,\tau=0)$ in
\val{sc.p9.eq} of \val{sc.p9.n} parameter combinations, and in the other \val{sc.p9.exc}, all with $\mu=4\btilde$ and
$\lambda>0$, the reaction is a pre-warm, which needs notice and cannot use the guaranteed period (verified
numerically). We conjecture that the cold reaction's ratio depends on $(H,\tau)$ only through $\max(H,\tau)$. The
statement does not transfer to the contracts of Section~\ref{sec:model}, which give their notice after the guaranteed
period and allow more than one revocable lease.

\emph{Per-lease notice.} The known-window values (the regime $\Hstarmu=\ehat$ of Theorem~\ref{thm:notice}, and
Corollary~\ref{cor:s-site-rrl} for $\mu>2\btilde/(1-\alpha)$) are specific to site-window semantics. If each lease
instead lives at least $H$ after its purchase, as under the reclaim rule of Section~\ref{sec:model}, the values move in
both directions: for the menu at $\alpha=1/3$, $\alpha_p=0.8$, $\mu=3\btilde$ and $\lambda=0.5\btilde$ the ratio is
$2-\alpha$ already at $H=5\btilde$, where site-window semantics need $H=6.5\btilde$, while without a protected tier at
$\alpha=0$ and $\mu=4\btilde$ per-lease notice gives \val{sc.p9.pl.rrl} at $H=3\btilde$, against \val{sc.p9.pl.sw}.

\emph{The middle price band.} If $\alpha(2-\alpha)<\alpha_p<1/(2-\alpha)$, insuring up front is too dear but $\OPT$'s
pre-warm into protection is strong, and the threshold rises far above $\mu/(2(1-\alpha))$: at $\alpha=0.2$,
$\alpha_p=0.45$, $\lambda=0.5\btilde$ and $\mu=0.5\btilde$, where $\mu/(2(1-\alpha))=0.3125\btilde$, the exact game at
grid step $0.05$ gives \val{sc.p10.h0} at $H=0$ and \val{sc.p10.h15} at $H=1.5\btilde$, still above $2-\alpha=1.8$. So
the condition $(2-\alpha)\alpha_p\ge1$ of (C$'$) is not an artifact of the proof; this example is verified numerically.

\emph{Randomized algorithms.} The randomized game against an oblivious adversary is solved as a
sequence-form linear program on a time grid. Its values are verified numerically on that grid; we have no closed form and no Yao-type
lower-bound proof. Randomization lowers the ratio by about a fifth, for example to \val{sc.r11.rand} from the
deterministic \val{sc.r11.det} on the same grid for the menu at $\alpha=0.3$, $\alpha_p=0.7$, $\mu=\btilde$,
$\lambda=0$ and $H=0$ (grid step $0.1$). The randomized ratio also stops improving at a finite notice, at its value
without reclaims (\val{sc.r11.pl0} at $\alpha=0$ and \val{sc.r11.pl3} at $\alpha=0.3$ on this grid; the optimal
randomized ratio for a card that never expires is $\mathrm e/(\mathrm e-1+\alpha)$~\cite{supp-fleischer2001bahncard}), but it gets there
later than the deterministic ratio. Without a protected tier at $\alpha=0$ and $\mu=\btilde$, at grid step $0.05$,
the LP value is \val{sc.r11.f05} at the deterministic threshold $H=0.5\btilde$, \val{sc.r11.f06} at $H=0.6\btilde$ and
\val{sc.r11.f075} at $H=0.75\btilde$ and $H=\btilde$. We conjecture that the
randomized notice threshold exceeds the deterministic one. When insurance is cheap ($\alpha_p\le\alpha(2-\alpha)$,
where the deterministic optimum insures), the randomized optimum mixes: at $\alpha=0.3$, $\mu=2\btilde$,
$\lambda=0.5\btilde$ and $H=0$ it insures up front with probability \val{sc.r11.mix.p1} for $\alpha_p=0.4$ and
\val{sc.r11.mix.p2} for $\alpha_p=0.5$, and otherwise leases revocably, reaching \val{sc.r11.mix.v1} and
\val{sc.r11.mix.v2}.

\subsection{A Cheaper Switch into Protection}
\label{sec:s-site-switch}

Theorem~\ref{thm:notice} and Corollary~\ref{cor:rule} charge a switch into protection the full $\btilde$. This is
exact when $\btilde$ is dominated by one-off fees and transfer cost. When $\btilde$ includes the fallback cost of the
load delay, a switch, during which the old replica keeps serving, should cost less: without one-off load charges, a
pre-warm into a protected replacement costs $\val{ss.bw}\,\btilde$ at the default prices. Let a switch from a
revocable to a protected lease cost $\beta_w$, for the platform and for $\OPT$, while a fresh load still costs $\btilde$. Substituting $\beta_w$ in $\OPT$'s pre-warm branch, which
becomes $O_3=\btilde+\beta_w+\alpha e+\alpha_p(x-e)$, and in the warm terms of Theorem~\ref{thm:notice} gives the
following thresholds.

\begin{suppconjecture}[Thresholds under a cheaper switch]
\label{conj:s-site-switch}
In the single-site core under (C$'$), with site-window semantics and a switch into protection that costs
$\beta_w\in(0,\btilde]$ for the platform and for $\OPT$ while a fresh load costs $\btilde$, $\CR^*(H)=2-\alpha$ if
and only if $H\ge\min\{\Hbar(\ecold),\max\{\lambda,\Hbar(\ewarm)\}\}$, where
\begin{equation}
\begin{aligned}
\ecold&=\max\Bigl\{s_0+\tfrac{\mu}{2(1-\alpha)},\ \tfrac{\mu+\alpha\btilde-(2-\alpha)\beta_w}{\alpha(1-\alpha)},\
\tfrac{\mu+\alpha\btilde}{\chi}\Bigr\},\\
\ewarm&=\max\Bigl\{s_0+\tfrac{\beta_w}{2(1-\alpha)},\ \tfrac{\alpha\btilde+\beta_w}{\chi},\
\mathbf{1}[\lambda>0]\Bigl(\lambda+\tfrac{\alpha\btilde+\beta_w}{\alpha(1-\alpha)}\Bigr)\Bigr\}.
\end{aligned}
\end{equation}
\end{suppconjecture}

At $\beta_w=\btilde$ these are the thresholds of Theorem~\ref{thm:notice}. The conjecture is verified numerically: an
exact game with this one change (grid step $0.05$; at $\beta_w=\btilde$ it reproduces the exact solver's values)
matches the formula, rounded up to the grid, at all \val{sc.sw.agree} of \val{sc.sw.agree.n} points of a grid at
$\alpha=1/3$ and $\alpha_p=0.8$, and at all \val{ss.sw.npoints} points at the default prices (part G of the audit's
re-check). The range of Corollary~\ref{cor:rule}(c), on which $\Hstarmu=\mu/(2(1-\alpha))$ does not depend on
$\lambda$, becomes $\mu\le2\beta_w$; at the default switch $\beta_w=\val{ss.bw}\,\btilde$ this boundary is
$\mu=2\beta_w\approx\val{ss.sw.boundary}\,\btilde$. A cheaper switch strengthens $\OPT$, whose reclaim cost becomes
$\min(\mu,\beta_w)$, and makes the online pre-warm cheaper; for small $\beta_w$ the pre-warm sets the threshold, which
then grows with $\lambda$.

The conjecture is not proved: $\ALGstar$ with thresholds recomputed for $\beta_w$ fails in its wait branch (at
$\alpha=1/3$, $\alpha_p=0.8$, $\beta_w=0.2\btilde$, $\lambda=0.25\btilde$ and $e=2.45\btilde$ its ratio is
\val{sc.sw.algfail}$\,>2-\alpha$, although the exact game reaches $2-\alpha$ at the substituted threshold), so a proof
needs a different algorithm, and we claim no ratio for $\ALGstar$ at a switch cost below $\btilde$.

\emph{Insurance under the cheaper switch.} The certified smallest $\mu$ at which up-front insurance binds at $H=0$
falls from $\val{sc.p8.cross.cert}\,\btilde$ with switch cost $\btilde$ to $\val{sc.sw.cross.cert}\,\btilde$ at the
default switch. The certification by interval arithmetic rests on one modeling step that is argued, not proved: the
bound uses the structure of Lemma~\ref{lem:s-site-dominance}, which is proven only for switch cost $\btilde$.

\providecommand{\ahat}{\hat a}
\providecommand{\FP}{\mathrm{FP}}
\providecommand{\Lad}{\mathrm{Lad}}
\providecommand{\Bud}{\mathrm{Bud}}
\providecommand{\rhs}{\mathrm{rhs}}
\providecommand{\tol}{\mathrm{tol}}
\providecommand{\mumax}{\mu^{\max}}
\providecommand{\capr}{\mathrm{cap}}
\providecommand{\fl}{\mathrm{fl}}
\providecommand{\ufl}{\mathfrak u}
\providecommand{\xlo}{\underline{x}}
\providecommand{\xhi}{\overline{x}}
\providecommand{\Kz}{\mathrm{K0}}
\providecommand{\vsf}{\varphi_{\mathrm{sf}}}
\providecommand{\kfl}{k_{\mathrm{fl}}}
\providecommand{\flim}{\mathrm{lim}}

\section{Proofs for Section~\ref{sec:sublet}}
\label{sec:s-proofs-guard}

This part proves the results of Section~\ref{sec:sublet}; each main-text result is recalled with its number before its
proof, and the results that appear only here carry S-numbers. Sections~\ref{sec:s-guard-core}
to~\ref{sec:s-guard-envelope} prove the results on the multi-site core, Section~\ref{sec:s-guard-full} states the
guard's results in the simulator and proves them by their exact forms in Section~\ref{sec:s-fm}, which also proves
Theorem~\ref{thm:additive}, and Sections~\ref{sec:s-guard-learning} to~\ref{sec:s-tradeoff} treat the
learning-augmented variant, critical-ratio renting, advice plans and the trade-off between robustness and consistency.
We use the main text's notation, with $\PD$ the rounded primal-dual expert, $\Comb_{\gamma'}$ the doubling
combination, $\Sigma$ the stranding bound of T0g, $\epsilon(t)$ the slack of a test and $\btilde$ the loading cost of a
lease of the multi-site core.

\subsection{The Multi-Site Core: Eager Experts and the Online Allowance}
\label{sec:s-guard-core}

\textit{Conventions.} We refine the multi-site core of Section~\ref{sec:model}. Slots are $0,\dots,T-1$, and per-slot
costs vanish at slots $t\ge T$, so the curves $C_X(T)$ below and $\ALG(T)$ are totals; $B(T):=B(T-1)$. $\ALG(t)$ is
the platform's real cost (purchases, rent and service) through slot $t$, with $\ALG(-1)=0$ and $\ALG:=\ALG(T)$.
Within slot $t$: (1) the announcements and the requests of slot $t$ are revealed, under private reclaim information
only the announcements of held leases; (2) the platform releases leases, at no cost, and buys leases; (3) each
request $(c,t)$ is served at cost $\min\{q,\min_\ell\delta_{c\ell}\}$, the inner minimum over the sites $\ell$ of the
leases of LLM $j_c$ alive at $t$. An adaptive lender may also announce at $t$ after step (2). A lease held after step
(2) that is alive at $t$ and past its prepaid window, $t\ge s+D_k$ for a lease bought at slot $s$, pays rent
$g_ja_{\ell k}$ for slot $t$. Min-cost routing is optimal slot by slot on the uncapacitated core, so a policy's
choices are its purchases and releases. Lenders always sell at the static prices $C_{\ell jk}$, and every
contract-compliant lender keeps a lease bought at $s$ alive on $[s,s+D_k)$, since an announcement at $r\ge s+\tau_k$
ends it at $r+H_k\ge s+D_k$; every $D_k\ge1$. The clients, with their LLMs and routing costs, are known in advance,
their activity is revealed online, and $N\ge2$ is known. We write $n(u)$ for the number of requests at slot $u$, so
$|\sigma|=\sum_un(u)$, and for $\gamma'>1$ put $c(\gamma'):=\gamma'+\gamma'^2/(\gamma'-1)$, which is
$3+2\sqrt2\approx5.83$ at its minimizer $\gamma'=1+1/\sqrt2$.

\textit{Eager experts.} An online algorithm $X$ is eager if at every slot $u$ it (i) buys a finite multiset
$P_X(u)$ of new leases, each lease $p$ of a type $(\ell_p,j_p,k_p)$ at the price $C_p:=C_{\ell_pj_pk_p}$, bought at
slot $s_p$; (ii) keeps a live set $L_X(u)$ with $L_X(-1)=\emptyset$, $P_X(u)\subseteq L_X(u)\subseteq L_X(u-1)\cup
P_X(u)$ and $u<s_p+D_{k_p}$ for every $p\in L_X(u)$; (iii) charges itself $c_X(u):=\sum_{p\in P_X(u)}C_p+v_X(u)$,
where the service charge $v_X(u)$ is at least $\sum_{(c,u)}\min\{q,\min_{p\in L_X(u),\,j_p=j_c}\delta_{c\ell_p}\}$,
the sum over the requests of slot $u$; and (iv) makes these choices from the demand revealed through $u$, the public
data (menus, prices, routing costs and $N$), advice fixed in advance, such as a prediction, and its own coins only.
Its curve is $C_X(t):=\sum_{u\le t}c_X(u)$, with $C_X(-1)=0$, and $W_X(t):=\sum_{p\in L_X(t)\setminus P_X(t)}C_p$ is
the price of its live leases bought before $t$. By (iv), $P_X(t)$, $L_X(t)$ and $C_X(t)$ are known at slot $t$ before
the platform acts, under private and public information and whether or not the platform follows $X$; given the demand
sequence, they depend neither on the lender nor on the platform's actions. An eager algorithm thus counts on a lease
only inside its guaranteed window and charges itself no rent.

\textit{Examples.} All-fallback $\FB$ has $P_{\FB}=L_{\FB}=\emptyset$ and $v_{\FB}(u)=q\,n(u)$, so
$C_{\FB}(T)=q|\sigma|$. The rounded primal-dual expert $\PD$ is the algorithm A2 of Theorem~\ref{thm:reduction}(d)
(Section~\ref{sec:s-proofs-rev}) with the practical service rule. A2 opens a column, a lease type with an aligned
window of length $D_k$, when the column's fractional value crosses its random threshold, or by a fix-up for a request
that no open column covers; the practical rule serves each request at the least of $q$, the routing cost to an open
column whose window contains the request's slot, and a fix-up. $P_{\PD}(u)$ is the set of columns opened at $u$,
$L_{\PD}(u)$ the set of opened columns whose window contains $u$, and $v_{\PD}(u)$ the practical rule's service
cost at $u$. Item (ii) holds because a column $(\ell,j,k,s)$ is opened only by a request inside its window, at a slot
$t_0\ge s$, so every slot $u$ of its window has $u<s+D_k\le t_0+D_k$. Item (iii) holds because each request is charged
$q$ or the routing cost to an opened column whose window contains its slot, and a column opened by a fix-up is a
purchase of that slot; a request served before a later opening in the same slot pays more than the bound, not less.
Item (iv) holds because the fractional run and the thresholds depend only on the demand and $\PD$'s coins. Per
request, the practical rule pays the least of $q$, the routing cost to an opened column and a fix-up, while the rule
analyzed in the proof of Theorem~\ref{thm:reduction}(d) pays one of these, and every column opened by a threshold is
opened for both; so $C_{\PD}(T)$ is pathwise at most the analyzed rule's cost, and with $\bar r=\lceil2\ln N\rceil$
and oblivious demand
\begin{equation}\label{eq:s-guard-pd}
\Exp[C_{\PD}(T)]\le\alphaN\OPTeager(\sigma).
\end{equation}

Lemma~\ref{lem:safe} says that an eager expert can be copied at any slot and then tracked at its own increments.

\begin{restated}{Lemma}{lem:safe}[Eager experts are safe]
Let $X$ be eager. On the multi-site core, for every lender, under private or public reclaim information, at every slot
$t$ and whatever the platform holds: (a) $X$'s live leases bought before $t$ cost at most $C_X(t-1)$; (b) if the
platform buys at $t$ a copy of each live lease of $X$ and from then on $X$'s purchases, and releases every lease once
its guaranteed window has passed, it pays no rent, always holds a live lease of each type that $X$ holds, and pays at most the price in (a) plus
$C_X(T)-C_X(t-1)$ over slots $t,\dots,T-1$.
\end{restated}

\begin{IEEEproof}
Part (a) reads $W_X(t)\le C_X(t-1)$. Part (b) concerns the plan that (1) buys at $t$ one new lease of the type of each
$p\in L_X(t)$, at the price $\sum_{p\in L_X(t)}C_p=W_X(t)+\sum_{p\in P_X(t)}C_p$; (2) at each $u>t$ buys one new lease
of the type of each $p\in P_X(u)$; and (3) releases each lease bought under (1) or (2) at its purchase slot plus
$D_k$, and every other lease it holds at the first slot $u\ge t$ with $u\ge s+D_k$, where $s$ is that lease's
purchase slot. We show that this plan holds at every $u\ge t$ an alive lease of the type of each $p\in L_X(u)$, pays no
rent at any slot $u\ge t$, and pays at most $\sum_{p\in L_X(t)}C_p+v_X(t)$ at slot $t$ and at most $c_X(u)$ at
every $u>t$.

(a) Every $p\in L_X(t)\setminus P_X(t)$ lies in $L_X(t-1)$ by item (ii), and by induction down to
$L_X(-1)=\emptyset$ it lies in $P_X(s_p)$ for some $s_p<t$. The sets $P_X(u)$ consist of new leases, so they are
disjoint, and $C_X(t-1)\ge\sum_{u<t}\sum_{p\in P_X(u)}C_p$ because $v_X\ge0$. Hence $W_X(t)\le C_X(t-1)$.

(b) \emph{Coverage.} Fix $u\ge t$ and $p\in L_X(u)$. If $p\in P_X(v)$ for some $v\in(t,u]$, the plan bought a lease
of $p$'s type at $v=s_p$ under (2); it is alive at $u$, because $u<s_p+D_{k_p}$ by item (ii) and coverage is
guaranteed on $[s_p,s_p+D_{k_p})$, and it is released only at $s_p+D_{k_p}>u$. Otherwise item (ii), applied at
$u,u-1,\dots,t+1$, gives $p\in L_X(t)$, and $s_p\le t$ by the argument of (a). Its copy was bought at $t$ and is alive
on $[t,t+D_{k_p})$, which contains $u$ because $u<s_p+D_{k_p}\le t+D_{k_p}$; it is released at $t+D_{k_p}>u$.

\emph{Rent.} A lease held at a slot $u\ge t$ was either bought under (1) or (2), and then $u$ is before its purchase
slot plus $D_k$, or held from before $t$, and then $u<s+D_k$ by rule (3), which releases such a lease already at
$u=t$ if its window has passed. No lease is held past its prepaid window, so no rent is paid.

\emph{Cost.} At $u>t$ the plan pays $\sum_{p\in P_X(u)}C_p$ at the static prices, no rent, and, by min-cost routing
over a set of alive leases that contains one of the type of each $p\in L_X(u)$, at most $\min\{q,\min_{p\in
L_X(u),\,j_p=j_c}\delta_{c\ell_p}\}$ for each request $(c,u)$, hence at most $v_X(u)$ in all. At $u=t$ the
purchases are the copies. Finally $\sum_{p\in L_X(t)}C_p+v_X(t)=W_X(t)+c_X(t)$, and adding $c_X(u)$ for $u>t$
bounds the cost over $[t,T-1]$ by $W_X(t)+C_X(T)-C_X(t-1)$, the price in (a) plus $C_X(T)-C_X(t-1)$.
\end{IEEEproof}

The doubling combination of two eager experts bounds the combined curve at every slot, which
Corollaries~\ref{cor:ratio} and~\ref{cor:learning} need. Its part (ii) cuts the horizon, not the demand, after the
slot it bounds.

\begin{suppproposition}[Combination of eager experts]\label{prop:s-guard-comb}
On the multi-site core, let $X$ and $Y$ be eager and $\gamma'>1$. The doubling combination $\Comb_{\gamma'}(X,Y)$ follows
at slot $0$ the one of lower curve, $X$ on a tie ((ii) and (iii) hold for either start); while it follows $Z$, write $\bar Z$ for the other. If $C_Z(t)>\gamma'C_{\bar Z}(t)$ at
a slot $t$, it switches at $t$: it buys one new lease of the type of each $p\in L_{\bar Z}(t)$, charges
$\sum_{p\in L_{\bar Z}(t)}C_p+v_{\bar Z}(t)$, and from $t+1$ until the next switch charges $c_{\bar Z}(u)$ and
buys $P_{\bar Z}(u)$. Its live set after a switch at $t_i$ is $L_{\bar Z}(u)$ with each lease bought at or before
$t_i$ replaced by its copy; before the first switch it is the live set of the expert followed. Then (i) the
combination is eager; (ii) its curve satisfies $C(t)\le\cgp\min\{C_X(t),C_Y(t)\}$ at every slot $t$; (iii) executing
it as in Lemma~\ref{lem:safe}(b) from slot $0$ costs at most $C(T)$, for every lender.
\end{suppproposition}

\begin{IEEEproof}
(i) Items (i), (iii) and (iv) of the definition are immediate: the copies have the types and sites of the originals,
the service charged is $v_{\bar Z}$, and the switches depend only on the two curves. Item (ii): at a switch slot
$t_i$ the purchases are the copies and $L(t_i)=P(t_i)$. At $u>t_i$ in the same phase, $L(u)$ is the image of
$L_{\bar Z}(u)\subseteq L_{\bar Z}(u-1)\cup P_{\bar Z}(u)$, so $L(u)\subseteq L(u-1)\cup P(u)$. A copy of $p\in
L_{\bar Z}(t_i)$ stays in $L(u)$ only while $p\in L_{\bar Z}(u)$, so $u<s_p+D_{k_p}\le t_i+D_{k_p}$. Leases of
earlier phases leave the live set at the switch, which item (ii) allows.

(ii) Fix a slot $t$ and cut the horizon after $t$. The switches at slots $\le t$ depend only on the curves of $X$ and
$Y$ at slots $\le t$, so the switch slots up to $t$ and the curves of $X$, $Y$ and of the combination at slots $\le t$
are those of the full run, and the argument below uses nothing after $t$. Cutting the demand after $t$ instead would
not do: an expert that buys without demand, such as the prediction-following expert $\FP$ of
Section~\ref{sec:s-guard-learning}, keeps buying after $t$, and the rule's total on the cut demand can exceed $C(t)$.
Let phase $i$ follow $X_i$ on $[t_i,t_{i+1})\cap[0,t]$, with $t_0=0$, and let $h$ be the phase that contains $t$, so
$t_h\le t<t_{h+1}$, with $t_{h+1}:=t+1$ if there is no later switch. Put $\xi_i:=C_{X_{i+1}}(t_{i+1})$ for $i<h$ and
$\xi^\ast:=\min\{C_X(t),C_Y(t)\}$.

\emph{Phase cost.} Phase $i<h$ charges at most $C_{X_i}(t_{i+1}-1)$: for $i\ge1$ the switch charge is
$W_{X_i}(t_i)+c_{X_i}(t_i)\le C_{X_i}(t_i)$ by Lemma~\ref{lem:safe}(a), and the later charges are $X_i$'s increments;
phase $0$ charges $C_{X_0}(t_1-1)$, which is $0$ if $t_1=0$, a switch at slot $0$ that leaves phase $0$ empty.

\emph{No switch inside a phase.} At every $u\in[t_i,t_{i+1})\cap[0,t]$, $C_{X_i}(u)\le\gamma'C_{X_{i+1}}(u)$. For
$u>t_i$, and for $u=t_0=0$, this is the rule. At $u=t_i$ with $i\ge1$ it follows from the switch condition
$C_{X_i}(t_i)<C_{X_{i-1}}(t_i)/\gamma'$, from $\gamma'>1$ and from $X_{i+1}=X_{i-1}$, since the two experts alternate.
As curves are nondecreasing, phase $i<h$ costs at most $\gamma'C_{X_{i+1}}(t_{i+1}-1)\le\gamma'\xi_i$.

\emph{Growth.} $\xi_{i+1}=C_{X_i}(t_{i+2})\ge C_{X_i}(t_{i+1})>\gamma'\xi_i$, the last step being the switch at
$t_{i+1}$.

\emph{Last phase.} By the same two arguments it costs at most $\min\{C_{X_h}(t),\gamma'C_{\bar X_h}(t)\}\le
\gamma'\xi^\ast$ through slot $t$, where $\bar X_h$ is the other expert. If $h=0$ this is the whole cost. If $h\ge1$,
also $\xi_{h-1}=C_{X_h}(t_h)\le C_{X_h}(t)$ and $\xi_{h-1}<C_{\bar X_h}(t_h)/\gamma'\le C_{\bar X_h}(t)$, so
$\xi_{h-1}\le\xi^\ast$.

\emph{Sum} ($h\ge1$). By growth, $\sum_{i<h}\gamma'\xi_i\le\gamma'\xi_{h-1}\sum_{v\ge0}\gamma'^{-v}
=\frac{\gamma'^2}{\gamma'-1}\xi_{h-1}\le\frac{\gamma'^2}{\gamma'-1}\xi^\ast$. With the last phase the total is at most
$\cgp\xi^\ast$.

(iii) By (i) and Lemma~\ref{lem:safe}(b) with $t=0$, where $L(0)=P(0)$, the cost is at most
$\sum_{p\in P(0)}C_p+v(0)+\sum_{u>0}c(u)=C(T)$, with $v$ and $c$ the combination's service charge and
increments.
\end{IEEEproof}

With $X=\FP$ and $Y=\PD$, parts (ii) and (iii) give the integral learning-augmented bound of
Corollary~\ref{cor:learning}. The safe expert of Algorithm~1, $\Comb_{\gamma'}(\FB,\PD)$, is that combination with
an empty prediction, since $\FB$ is $\FP$ with an empty prediction. It starts with the expert of lower curve at slot
$0$, $\FB$ on a tie, so it follows $\FB$ at every slot exactly when $C_{\FB}(0)\le C_{\PD}(0)$ and
$C_{\FB}(t)\le\gamma'C_{\PD}(t)$ at every slot $t$.

The online allowance underlies the per-LLM allowance $\min\{B_0,\kappa\Bon\}$.

\begin{supplemma}[Online allowance]\label{lem:s-guard-bon}
On the multi-site core, with the clients known in advance, let $n_j(t)$ be the number of requests of LLM $j$ at slots
$\le t$ and $C^{\min}_j:=\min\{C_{\ell jk}:k\in[K],\ \delta_{c\ell}<\infty\text{ for some client $c$ of $j$}\}$, or
$+\infty$ if no site is usable for $j$. Then $\Bon(t):=\sum_j\min\{q\,n_j(t),C^{\min}_j\}$ is nondecreasing and known
at slot $t$ before the platform acts, under private and public reclaim information, and for every schedule $\omega$
\[
\Bon(T)\le\min\{q|\sigma|,\OPTsw\}\le\min\{q|\sigma|,\OPTeager(\sigma)\}.
\]
For constants $B_0\in[0,\infty]$ and $\kappa\ge0$, the capped allowance $\min\{B_0,\kappa\Bon(t)\}$ is nondecreasing,
known at slot $t$, zero before slot $0$, and at most $\kappa\Bon(t)$.
\end{supplemma}

\begin{IEEEproof}
$n_j(t)$ is nondecreasing and known after step (1) of slot $t$, and $C^{\min}_j$ uses only the menus, the prices and
the clients' routing costs, which are known in advance. $\sum_j\min\{q\,n_j(T),C^{\min}_j\}\le q\sum_jn_j(T)=q|\sigma|$.
Fix $\omega$ and a plan feasible for $(\sigma,\omega)$. For each LLM $j$, either the plan buys a lease of $j$ at a site
usable by some client of $j$, which costs at least $C^{\min}_j$ up front, or no request of $j$ can be routed to a
replica and all $n_j(T)$ of them fall back, at cost $q\,n_j(T)$. A lease carries one LLM, fallback is charged per
request, and all other costs are nonnegative, so the plan costs at least $\sum_j\min\{q\,n_j(T),C^{\min}_j\}$. Applied
to an optimal plan for $(\sigma,\omega)$, this is the first inequality; the second is Theorem~\ref{thm:reduction}(a).
The minimum of a constant and a nondecreasing function is nondecreasing, and $\Bon(-1)=0$.
\end{IEEEproof}

\subsection{The Per-Group Online Lower Bound}
\label{sec:s-guard-lb}

\textit{Groups.} For an LLM $j$, a pair $(c,\ell)$ is a usable arc of $j$ if $j_c=j$ and $\delta_{c\ell}<q$ ($q_j$ in
the full model). A group $\Gamma$ of $j$ is a connected component, with at least one site, of the bipartite graph on the
clients of $j$ and the sites whose edges are the usable arcs of $j$; $j_\Gamma:=j$, $\mathcal C_\Gamma$ is its set of
clients and $\mathcal S_\Gamma$ its set of sites. Three properties are used: (G-i) distinct groups have disjoint client
sets, and groups of one LLM have disjoint site sets; (G-ii) every usable arc of a client of $\Gamma$ ends in
$\mathcal S_\Gamma$, since a component contains every neighbor of its vertices; (G-iii) the groups depend only on the
clients' LLMs, the routing costs and $q$ (the $q_j$), which are known in advance. A client without a usable arc is in
no group. In the simulator the usable arcs are exactly the arcs that routing may use.

\textit{Core form.} For a group $\Gamma$ with $j=j_\Gamma$, $r_\Gamma:=\min\{g_ja_{\ell k}:\ell\in\mathcal
S_\Gamma,\ k\text{ offered at }\ell\}$ is the cheapest rent per slot of a lease that can serve $\Gamma$,
$\btilde_\Gamma:=\min\{\btilde_{j\ell k}:\ell\in\mathcal S_\Gamma,\ k\text{ offered at }\ell\}$, and $n_\Gamma(u)$ is
the number of requests of clients of $\Gamma$ at slot $u$; $\LBprime_\Gamma(t)$ is the group's term
of~\eqref{eq:sublet-lb}, $\LBprime(t)=\sum_\Gamma\LBprime_\Gamma(t)$, $\LBprime(-1):=0$ and
$\LBprime(T):=\LBprime(T-1)$.

\textit{Full-model form.} We use the simulator's units (Section~\ref{sec:s-model}). Slot $t$ of $\Delta_s$ minutes
holds the $\vsf:=\Delta_s/\Delta_f$ routing intervals $f=t\vsf,\dots,f_t$ of $\Delta_f$ minutes, with
$f_t:=(t+1)\vsf-1$; $d_c(f)\ge0$ is the demand of client $c$ in interval $f$ in replica loads, that is, in units of one replica's full
load, and $d_\Gamma(f):=\sum_{c\in\mathcal C_\Gamma}d_c(f)$. Prices $a_{\ell k}$ are per GPU-hour, finite and positive
exactly for the contracts on $\ell$'s menu, and every menu is nonempty; $q_j$ and $\delta_{c\ell}$ are per
replica-load-hour; $\taupay_k\ge0$ is the minimum billed term in minutes; and the load time $\lambda_{j\ell}\ge0$, in
minutes, is applied in whole milliseconds, $\lambda^{\mathrm{ms}}_{j\ell}$. Put $\zeta_k:=\taupay_k/(\lceil
\taupay_k/\Delta_f\rceil\Delta_f)$ if $\taupay_k>0$ and $\zeta_k:=1$ otherwise, so $\zeta_k\in(0,1]$, with
$\zeta_k=1$ iff $\Delta_f$ divides $\taupay_k$; $\Theta_{j\ell}:=\lceil\lambda^{\mathrm{ms}}_{j\ell}/(60000\Delta_f)
\rceil$, the number of intervals in which a replica of $j$ loaded at $\ell$ is loading; and $\bar\lambda_{j\ell}:=
\min\{\lambda_{j\ell},\Theta_{j\ell}\Delta_f\}$. So $\bar\lambda_{j\ell}=\lambda_{j\ell}$ unless the load time lies
above a multiple of the routing interval by at most half a millisecond, where the two differ by at most $1/120000$
minute. For a group $\Gamma$ with $j=j_\Gamma$, $r_\Gamma:=\min\{\zeta_kg_ja_{\ell k}:\ell\in\mathcal S_\Gamma,\ k\text{
on }\ell\text{'s menu}\}$, per replica-hour, with $0<r_\Gamma<\infty$ when $g_j\ge1$, and the entry cost is
$\hat\beta_\Gamma:=\min_{\ell\in\mathcal S_\Gamma}\beta_{j\ell}+r_\Gamma\min_{\ell\in\mathcal S_\Gamma}
\bar\lambda_{j\ell}/60$, with $\beta_{j\ell}$ the one-off load charge. With replica capacity, for integers $n\ge0$ let
$F_{\Gamma,f}(n):=n\,r_\Gamma+q_j(d_\Gamma(f)-n)^+$, with least minimizer $n^\circ_{\Gamma,f}:=\lfloor d_\Gamma(f)
\rfloor+[q_j(d_\Gamma(f)-\lfloor d_\Gamma(f)\rfloor)>r_\Gamma]$ if $r_\Gamma<q_j$ and $n^\circ_{\Gamma,f}:=0$ if
$r_\Gamma\ge q_j$ (shown in the proof), and
\begin{equation}\label{eq:s-guard-lbcap}
\Xi_{\Gamma,v}(t):=v\,\hat\beta_\Gamma+\frac{\Delta_f}{60}\sum_{f\le f_t}F_{\Gamma,f}\bigl(\min\{v,n^\circ_{\Gamma,f}\}
\bigr),\qquad\LBprime_\Gamma(t):=\min_{v\in\mathbb Z_{\ge0}}\Xi_{\Gamma,v}(t).
\end{equation}
With uncapacitated replicas,
\begin{equation}\label{eq:s-guard-lbunc}
\LBprime_\Gamma(t):=\min\Bigl\{\frac{\Delta_f}{60}\sum_{f\le f_t}q_jd_\Gamma(f),\ \hat\beta_\Gamma+\frac{\Delta_f}{60}
\sum_{f\le f_t}\min\{r_\Gamma,q_jd_\Gamma(f)\}\Bigr\}.
\end{equation}
Again $\LBprime(t):=\sum_\Gamma\LBprime_\Gamma(t)$, $\LBprime(-1):=0$ and $\LBprime(T):=\LBprime(T-1)$. On a core
instance (Section~\ref{sec:s-guard-proj}) $\zeta_k=1$, $\bar\lambda\equiv0$ and $\hat\beta_\Gamma=\btilde_\Gamma$, the
usable arcs are the core's, $r_\Gamma\Delta_f/60$ is the core's $r_\Gamma$ and $q_jd_\Gamma(f)\Delta_f/60=q\,
n_\Gamma(f)$, so the full-model form is the core form.

\begin{restated}{Lemma}{lem:onlinelb}[Per-group online lower bound]
Let the clients be known in advance and loading costs be nonnegative. (a) $\LBprime$ is nonnegative, nondecreasing,
zero before slot $0$, and known at slot $t$ under private or public information, so $\min\{U,\LBprime\}$ is an
allowance for every nondecreasing online $U\ge0$. (b) On the multi-site core, $\LBprime(T)\le\min\{q|\sigma|,\OPTsw\}\le
\min\{q|\sigma|,\OPTeager(\sigma)\}$ for every $\omega$. (c) In the full model in exact arithmetic (Supplement
Definition~\ref{def:s-fm-model}), with $\LBprime$ in its full-model form (Supplement~\ref{sec:s-guard-lb}),
$\ALG(t)\ge\LBprime(t)$ at every slot of every run, whatever the policy and the lender, and every plan for $\omega$
costs at least $\LBprime(T)$; hence $\LBprime(T)\le\OPTmin(\sigma)\le\OPTsw$ for every $\omega$.
\end{restated}

Part (b) of Lemma~\ref{lem:onlinelb} is the counterpart of Lemma~\ref{lem:s-guard-bon} for the per-group bound, and
its full-model form is defined above.

\begin{IEEEproof}
(a) \emph{Core.} $r_\Gamma$, $\btilde_\Gamma$ and the groups use only data known in advance (G-iii), and
$n_\Gamma(u)$ for $u\le t$ is known after step (1) of slot $t$. Each of the two expressions in $\LBprime_\Gamma(t)$
is a constant $\ge0$ plus a sum over $u\le t$ of terms $\ge0$, so it is nonnegative and nondecreasing in $t$, and so is
their minimum; at $t=-1$ the first expression is $0$.
\emph{Full model, with replica capacity.} $F_{\Gamma,f}\ge0$ and $\hat\beta_\Gamma\ge0$ (as $\beta\ge0$, $r_\Gamma>0$
and $\bar\lambda\ge0$), so each $\Xi_{\Gamma,v}$ is nonnegative and nondecreasing in $t$ and depends only on
$d_\Gamma(f)$ for $f\le f_t$ and on data known in advance. For $v\ge M_t:=\max_{f\le f_t}n^\circ_{\Gamma,f}$,
$\Xi_{\Gamma,v}(t)=\Xi_{\Gamma,M_t}(t)+(v-M_t)\hat\beta_\Gamma$, which is nondecreasing in $v$, so the minimum over
$\mathbb Z_{\ge0}$ is attained in $\{0,\dots,M_t\}$, and every range of $v$ that contains $\{0,\dots,M_t\}$ gives the
same value. A pointwise minimum of nondecreasing functions is nondecreasing, and $\Xi_{\Gamma,0}(-1)=0$.
\emph{Full model, uncapacitated.} As on the core, with $\hat\beta_\Gamma\ge0$.
\emph{Information.} In the simulator the demand of every interval of slot $t$ is revealed before the platform acts at
$t$, and the public data hold the clients' LLMs and routing costs, $q_j$, $g_j$, the menus, prices and contracts, the
load times, the loading charges and whether replicas are capacitated; neither depends on the information model. In
floating point a sum of nonnegative terms never decreases and rounding is monotone.
\emph{The allowance.} The minimum of two nonnegative nondecreasing functions known at slot $t$ is again one, with
value $0$ before slot $0$, and $\min\{U,\LBprime\}\le\LBprime$ by definition.

(b) Fix $\omega$, a plan feasible for $(\sigma,\omega)$ and a group $\Gamma$ with $j=j_\Gamma$. Call a lease live at
$u$ if it is held after step (2) of slot $u$ and alive at $u$; its live slots form an interval $[s,s')$ that starts at
its purchase slot $s$. Let $\mathcal L_\Gamma$ be the plan's leases of LLM $j$ at sites of $\mathcal S_\Gamma$ and
$\nu_\Gamma(u)$ the number of them live at $u$.
\emph{Lease charges.} A lease $(\ell,j,k)$ with live slots $[s,s')$ pays $C_{\ell jk}=\btilde_{j\ell k}+g_ja_{\ell
k}D_k$ up front and rent $g_ja_{\ell k}$ for each live slot $\ge s+D_k$, so it pays at least $\btilde_{j\ell
k}+g_ja_{\ell k}(s'-s)$, with equality if $s'\ge s+D_k$. For $\ell\in\mathcal S_\Gamma$ this is at least
$\btilde_\Gamma+r_\Gamma(s'-s)$, so the leases of $\mathcal L_\Gamma$ pay at least $|\mathcal L_\Gamma|\btilde_\Gamma+
r_\Gamma\sum_u\nu_\Gamma(u)$.
\emph{Service.} A request $(c,u)$ with $c\in\mathcal C_\Gamma$ pays $\min\{q,\min\delta_{c\ell}\}$, the inner minimum
over the sites of the live leases of $j$ at $u$. If $\nu_\Gamma(u)=0$, all these sites lie outside $\mathcal S_\Gamma$,
where $\delta_{c\ell}\ge q$ by (G-ii), so the request pays $q$.
\emph{Per group.} If $\mathcal L_\Gamma=\emptyset$, the requests of $\Gamma$ pay $q\sum_un_\Gamma(u)$. Otherwise the
leases of $\mathcal L_\Gamma$ and the requests of $\Gamma$ pay at least $\btilde_\Gamma+\sum_u\bigl(r_\Gamma\nu_\Gamma(u)
+q\,n_\Gamma(u)[\nu_\Gamma(u)=0]\bigr)\ge\btilde_\Gamma+\sum_u\min\{r_\Gamma,q\,n_\Gamma(u)\}$. Both are at least
$\LBprime_\Gamma(T)$.
\emph{Sum.} A lease carries one LLM at one site, so by (G-i) it lies in $\mathcal L_\Gamma$ for at most one group, a
request belongs to at most one group, and every other cost is nonnegative. So the plan costs at least
$\sum_\Gamma\LBprime_\Gamma(T)=\LBprime(T)$; apply this to an optimal plan for $(\sigma,\omega)$. The first expression
of every group gives $\LBprime(T)\le q\sum_\Gamma\sum_un_\Gamma(u)\le q|\sigma|$, by (G-i). The second inequality of
(b) is Theorem~\ref{thm:reduction}(a).

(c) In the full model in exact arithmetic, where $\OPTsw=\OPT(\sigma,\omega)$, (c) is Lemma~\ref{lem:s-fm-lb}(b)
and (c) (Section~\ref{sec:s-fm-sound}). For the form above, with millisecond load times and $\bar\lambda_{j\ell}=
\min\{\lambda_{j\ell},\Theta_{j\ell}\Delta_f\}$, the same proof applies (Section~\ref{sec:s-v-impl}).
\end{IEEEproof}

\textit{Sublet's cap $\Wk$.} Sublet takes $U=\Wk$ in Lemma~\ref{lem:onlinelb}(a), with
\[
\Wk(t):=\sum_\Gamma p_\Gamma\Bigl\lceil\max_{f\le f_t}d_\Gamma(f)-10^{-9}\Bigr\rceil,\qquad
p_\Gamma:=\min_{\ell\in\mathcal S_\Gamma}\Bigl(\btilde_{j\ell k^\ast(\ell)}+\frac{g_ja_{\ell
k^\ast(\ell)}\taupay_{k^\ast(\ell)}}{60}\Bigr),
\]
where $j=j_\Gamma$, $k^\ast(\ell)$ is the cheapest revocable contract offered at $\ell$ (ties broken by the shorter
minimum billed term, then the longer notice), the minimum runs over the sites where it is defined, and a group with no
such site is left out. $\Wk\ge0$, because $\btilde\ge0$; it is nondecreasing, a running maximum with a monotone
rounding and nonnegative weights; and it is known at slot $t$, since it reads the public data and the demand through
$f_t$. So $B=\min\{\Wk,\LBprime\}$, the per-group allowance, is an allowance with $B\le\LBprime$. $\Wk$ is not a lower bound on the optimum: for
example, with uncapacitated replicas one replica serves a group whose peak exceeds one replica load.

\subsection{The Envelope, the Ratio and the Need for the Cap}
\label{sec:s-guard-envelope}

\textit{The guard on the multi-site core.} On the multi-site core the guard is Algorithm~1 without projection. Its
parameters are an inner policy $E$, whose actions $A_E(t)$ at slot $t$ (purchases and releases) are computed from
what the platform has observed through step (1) of slot $t$, nothing else about $E$ being used; an eager safe expert
$S$; $\gamma>0$; an allowance $B(t)\ge0$, nondecreasing, known at slot $t$ before the platform acts, with $B(-1)=0$;
and a test value $\ahat(t)$ computed at slot $t$ before the platform acts. In mode E, the initial mode, $E$ proposes
$A_E(t)$ and $S$ processes slot $t$, which gives $\CS(t)$; if $\ahat(t)\le\gamma\CS(t)+B(t)$, the platform executes
$A_E(t)$. Otherwise the guard aborts: it sets $t_a:=t$, discards $A_E(t)$, and from slot $t_a$ on acts as in
Lemma~\ref{lem:safe}(b) with $X=S$ and $t=t_a$, the leases inherited from $E$ being the other leases of its release
rule (3). There is no return to mode E. Running $S$ does not change $E$'s draws: the two use independent streams or
identical copies of one generator, and $E$ may even read $S$'s realized choices.

\textit{Tests.} A test is sound if $\ALG(t)\le\ahat(t)$ for every lender whenever $A_E(t)$ is executed. On the core,
T0g sets
\[
\ahat(t):=\ALG(t-1)+\sum_{p\text{ bought in }A_E(t)}C_p+\sum_Lg_{j_L}a_{\ell_Lk_L}+\sum_{(c,t)}\min\bigl\{q,\
\min_{L'}\delta_{c\ell_{L'}}\bigr\},
\]
where $L$ runs over the leases held after $A_E(t)$ that are past their prepaid window, and $L'$ over the leases of LLM
$j_c$ held after $A_E(t)$ that are inside it, $t<s_{L'}+D_{k_{L'}}$, those bought at $t$ included. Purchases cost
exactly their prices, the rent of slot $t$ is at most the second sum, since dead leases pay none, and every lease $L'$
is alive at $t$ for every compliant lender, also one that announces at $t$ after the platform acts, so min-cost routing
costs at most the last sum: T0g is sound. Charging every request $q$ instead, the coarser test T0, is
also sound. The purchase-only test T1, $\ahat(t):=\ALG(t-1)+\sum_{p\text{ bought in }A_E(t)}C_p$, checks the slot's
rent and service one slot late and is not sound. For a slot $t$ executed in mode E put
$\epsilon(t):=\max\{0,\ALG(t)-\ahat(t)\}$, with $\epsilon(-1):=0$ and $\bar\epsilon:=\max_t\epsilon(t)$. A sound test
has $\epsilon\equiv0$; under T1, $\epsilon(t)$ is the rent and service paid at $t$. The guard reads only the platform's
own bill and holdings, the demand and $S$, and needs no reclaim information, so it runs under private reclaim
information.

\begin{restated}{Theorem}{thm:envelope}[Envelope]
On the multi-site core, for the one-way guard around every inner policy $E$, every eager $S$, $\gamma>0$, allowance and
sound test, for every lender,
oblivious or adaptive, under private or public information, pathwise: (a) without an abort the run is $E$'s alone and
$\ALG\le\gamma\CS(T)+B(T)$; (b) in every case
\begin{equation*}\tag{\ref{eq:sublet-envelope}}
\ALG\le(1+\gamma)\,\CS(T)+B(T),
\end{equation*}
and this bound is attained.
\end{restated}

\begin{IEEEproof}
We prove, for every test value computed before the platform acts, sound or not, and pathwise (for every realization of
all coins and every demand sequence): (a$'$) without an abort, the run is $E$'s alone and $\ALG\le\gamma\CS(T)+B(T)+
\epsilon(T-1)$; (b$'$) with an abort at $t_a$,
\begin{equation}\label{eq:s-guard-g2b}
\ALG\le\CS(T)+(\gamma-1)\CS(t_a-1)+W_S(t_a)+B(t_a-1)+\epsilon(t_a-1)\le(1+\gamma)\CS(T)+B(T)+\epsilon(t_a-1).
\end{equation}
So $\ALG\le(1+\gamma)\CS(T)+B(T)+\bar\epsilon$ in every case. A sound test has $\epsilon\equiv0$, which gives (a) and
the bound of (b).

(a$'$) By induction over slots. In mode E the platform executes exactly $E$'s actions, so it holds exactly $E$'s leases
and receives exactly $E$'s observations, under private information the notices of $E$'s leases and under public
information every announcement, and an adaptive lender sees $E$'s realized actions. Running $S$ changes neither the
platform's actions nor $E$'s coins, so $E$'s proposal at the next slot is $E$'s own action, and the whole run
(actions, observations and realized schedule) is the run of $E$ alone against the same lender. Every executed slot has
$\ahat(t)\le\gamma\CS(t)+B(t)$ and, by the definition of $\epsilon$, $\ALG(t)\le\ahat(t)+\epsilon(t)$. Take $t=T-1$.

(b$'$) If $t_a\ge1$, slot $t_a-1$ was executed in mode E, so $\ALG(t_a-1)\le\gamma\CS(t_a-1)+B(t_a-1)+
\epsilon(t_a-1)$; for $t_a=0$ both sides are $0$. From $t_a$ on the platform follows Lemma~\ref{lem:safe}(b) with
$X=S$ and $t=t_a$, which holds whatever the platform holds at $t_a$, so its cost over $[t_a,T-1]$ is at most
$W_S(t_a)+\CS(T)-\CS(t_a-1)$. Adding the two parts gives the first inequality of~\eqref{eq:s-guard-g2b}. The second uses
$W_S(t_a)\le\CS(t_a-1)$ (Lemma~\ref{lem:safe}(a)), so that $(\gamma-1)\CS(t_a-1)+W_S(t_a)\le\gamma\CS(t_a-1)\le
\gamma\CS(T)$, and $B(t_a-1)\le B(T)$.

\emph{The bound is attained.} Fix $\gamma>0$ and put $C_0:=\max\{110,20/\gamma\}$, which is $110$ for
$\gamma\ge2/11$. Take $T=10$, one LLM, one client active in every slot, $q=10$, one contract with $\tau=10$ and
$H=0$, $g=a=1$, a site $0$ with $\delta=0$ and lease price $C_0$, and a site $1$ that the client cannot use, with lease
price $\gamma C_0-10$, whose loading cost $\gamma C_0-20$ is nonnegative. Let $S$ be the eager expert that buys one
lease at site $0$ at slot $0$, so $\CS(t)=C_0$ at every $t$, let $E$ buy one site-$1$ lease at slots $0$ and $1$, and
let $B=0$. Under T0g, $\ahat(0)=(\gamma C_0-10)+10=\gamma\CS(0)$, since the request of slot $0$ falls back, so slot
$0$ is executed at cost $\gamma C_0$. At slot $1$, $\ahat(1)=2\gamma C_0>\gamma\CS(1)$; the guard aborts, buys the
site-$0$ copy for $W_S(1)=C_0$, and serves every later request at $\delta=0$. No lease outlives its window, so for
every lender $\ALG=(1+\gamma)C_0=(1+\gamma)\CS(T)+B(T)$, which is also the first right-hand side of~\eqref{eq:s-guard-g2b}.
The envelope cannot be improved for this rule.
\end{IEEEproof}

\begin{restated}{Corollary}{cor:ratio}[Ratio]
On the multi-site core with oblivious demand, a sound test and $S=\Comb_{\gamma'}(\FB,\PD)$, for the one-way guard
around every inner policy, $\gamma>0$ and lender: (a) if $B\le\kappa\Bon$, then
\begin{equation*}\tag{\ref{eq:sublet-ratio}}
\Exp[\ALG]\le\bigl((1+\gamma)\cgp+\kappa\bigr)\min\{q|\sigma|,\alphaN\OPTeager\},
\end{equation*}
about $21.66$ times the minimum at $\gamma=1$, $\kappa=10$, $\gamma'=1+1/\sqrt2$; (b) if $B\le\LBprime$, as for
Sublet, (a) holds with $1$ for $\kappa$: about $12.66$ times the minimum.
\end{restated}

\begin{IEEEproof}
$\PD$ has $\bar r=\lceil2\ln N\rceil$, as in Theorem~\ref{thm:reduction}(d). Let $\Lambda:=\Bon$ in (a) and
$\Lambda:=\LBprime$ in (b), where $\kappa=1$; the allowance condition reads $B(t)\le\kappa\Lambda(t)$ at every $t$.

\emph{Pathwise envelope.} Under a sound test $\epsilon\equiv0$, and the proof uses the test only through this. Part
(a$'$) and the first inequality of~\eqref{eq:s-guard-g2b} bound $\ALG$ by $(1+\gamma)\CS(T)+B(t')$ with $t'=T-1$ or
$t'=t_a-1$, since $(\gamma-1)\CS(t_a-1)+W_S(t_a)\le\gamma\CS(T)$. And $B(t')\le\kappa\Lambda(t')\le\kappa\Lambda(T)$,
since $\Lambda$ is nondecreasing (Lemma~\ref{lem:s-guard-bon}; Lemma~\ref{lem:onlinelb}(a)) and $\Lambda(T)=\Lambda(T-1)$.
So $\ALG\le(1+\gamma)\CS(T)+\kappa\Lambda(T)$.

\emph{The safe expert.} $S$ is eager by Proposition~\ref{prop:s-guard-comb}(i), and Proposition~\ref{prop:s-guard-comb}(ii) with
$X=\FB$ and $Y=\PD$ gives $\CS(T)\le\cgp\min\{q|\sigma|,C_{\PD}(T)\}$ pathwise.

\emph{Expectation.} $C_{\PD}(T)$ depends only on the demand and $\PD$'s coins, not on the lender, on $E$ or on the
abort; by the coin convention $E$ may share or read these coins, which leaves their law unchanged. As $q|\sigma|$ is
deterministic and the minimum is concave, $\Exp[\min\{q|\sigma|,C_{\PD}(T)\}]\le\min\{q|\sigma|,\Exp[C_{\PD}(T)]\}\le
\min\{q|\sigma|,\alphaN\OPTeager(\sigma)\}$ by~\eqref{eq:s-guard-pd}.

\emph{The allowance term.} Under oblivious demand $\Lambda(T)$ is deterministic: $\Bon(T)$ and $\LBprime(T)$ are
functions of $\sigma$ and of data known in advance. By Lemma~\ref{lem:s-guard-bon} and Lemma~\ref{lem:onlinelb}(b),
$\Lambda(T)\le\min\{q|\sigma|,\OPTeager(\sigma)\}\le\min\{q|\sigma|,\alphaN\OPTeager(\sigma)\}$, as $\alphaN\ge1$.
Adding the two terms gives~\eqref{eq:sublet-ratio}, with $\kappa$ in (a) and with $1$ in (b). At $\gamma=1$ and
$\gamma'=1+1/\sqrt2$, $(1+\gamma)\cgp=2(3+2\sqrt2)=6+4\sqrt2$, so the constant is $16+4\sqrt2\approx21.66$ at
$\kappa=10$ and $7+4\sqrt2\approx12.66$ at $\kappa=1$.
\end{IEEEproof}

By Theorem~\ref{thm:reduction}(b), $\OPTeager(\sigma)\le\max(2,\rho)\OPTsw$ pathwise for every $\omega$, so both
bounds hold against $\OPTsw$ with the extra factor $\max(2,\rho)$; the allowance term needs no factor, since
$\Lambda(T)\le\OPTsw$ directly. For Algorithm~1 in the simulator, Lemma~\ref{lem:projection}(e) and
Lemma~\ref{lem:s-guard-coremode} carry the corollary to core instances under a lender that sells and ends no lease
inside its guaranteed window; in the full model in exact arithmetic, Lemmas~\ref{lem:s-fm-coremode}
and~\ref{lem:s-fm-proj}(c) do, for every inner policy.

\begin{restated}{Proposition}{prop:needed}[A lower-bound cap and a sound test are needed]
On the multi-site core there are instances $I_n$ with one site, $n\ge2$ co-located clients and two slots, with
$\OPTeager=3$, on which for every eager $S$ and $\gamma>0$: (a) under the per-client constant allowance and T0g or T1,
an inner policy makes $\ALG\ge3n$; (b) under T1 and any allowance, one makes $\ALG\ge2n$.
\end{restated}

\begin{IEEEproof}
$I_n$ has one site, one LLM, one contract with $\tau=H=1$, so $D=2$, $g=a=\btilde=1$, so $C=3$, $q=2$, $n\ge2$
co-located clients with $\delta=0$, and $T=2$. In both scenarios below $\OPTeager=3$: one lease bought at the first
active slot covers both slots that can be active, serves every client at $\delta=0$ and costs $3$; a plan that buys a
lease pays at least $3$, and a plan that buys none pays all-fallback, $2n\ge4$ in (a) and $4n$ in (b).
(a) The per-client constant allowance is $B_0=3n$, the price of one fresh lease per client. Let every client be active
at slot $1$ only, and let $E$ buy $n$ leases at slot $0$ and nothing else. At slot $0$ there is no request and no lease
past its window, so under T0g, T0 and T1, $\ahat(0)=3n\le\gamma\CS(0)+3n$: the purchases are executed, and
$\ALG\ge3n$ whatever happens at slot $1$.
(b) Under T1 with any allowance, let every client be active at slots $0$ and $1$, and let $E$ never buy. Then
$\ahat(0)=\ALG(-1)+0=0\le\gamma\CS(0)+B(0)$, so slot $0$ is executed and its $n$ requests fall back at cost $2n$.
\end{IEEEproof}

The cap has a cost: with the capped allowance, or with $\min\{U,\LBprime\}$, $B(t)=0$ before the first request, and
$\CS(t)=0$ there for $S\in\{\FB,\PD,\Comb_{\gamma'}(\FB,\PD)\}$, which buy only when they process a request; every
$C_p>0$, so under any of the three tests the guard aborts an inner policy that buys before the first request. On the
multi-site core an optimal plan never needs such purchases; where loading takes time and pre-warming pays, it may.

\subsection{The Guard in the Simulator}
\label{sec:s-guard-full}

Section~\ref{sec:s-fm} defines the full model, test T0g and Algorithm~1 in exact arithmetic
(Definitions~\ref{def:s-fm-model} and~\ref{def:s-fm-guard}) and proves the guard's results there. This subsection
states the simulator's versions of these results, the implementation statements on which the evaluation's runs rest,
and proves each by its exact form: the engine, T0g, the safe expert and the allowances implement
Definitions~\ref{def:s-fm-model} and~\ref{def:s-fm-guard} with the representation choices of
Section~\ref{sec:s-v-impl}, and Section~\ref{sec:s-v-tol} adds the routing LP's tolerance and the guard's two
tolerances: the test tolerance $\tol(t):=10^{-12}\max\{1,|\gamma\CS(t)+B(t)|\}$ per executed slot and the wind-down's
tie tolerance $10^{-12}\max\{1,|Q(u)|\}$ per adaptive slot $u$. T0g's value $\ahat_Y(t)$ of a list $Y$ with its terms
$p_Y(t)$, $\rent_Y(t)$, $G_Y(t)$ and $\Sigma_Y(t)$ (Eq.~\eqref{eq:s-fm-t0g}), its bound and robust forms, the reserve
$R_Y(t)$, the coefficient $\mumax_j$, the adaptive and release wind-downs and the slot's all-fallback cost $Q(t)$ are
those of Definitions~\ref{def:s-fm-model} and~\ref{def:s-fm-guard}; $\ahat(t)$, $R(t)$ and $\Sigma(t)$ denote the
executed list's values.

\textit{Conditions.} T0g's bound rests on three conditions. C1: the inner policy does not act in routing intervals.
C2: every purchase that the test counts is accepted. The bound replicates the simulator's capacity check in list
order, and under a lender that refuses purchases at a site under reclaim it counts a purchase only at a protected site
or, under public information, at a site not announced at $t$; so the sale-rule hypothesis, that the guard is given the
lender's sale rule or the lender sells, ensures C2. C3: no lease ends inside a slot except at its announced end or by
the platform; the lender announces, and ends leases without notice, only at slot starts, so C3 holds in every run.
T0g checks C2 and C3 online at the next slot and is in its bound form at $t$ while C1 holds and no online check has
failed; otherwise, and for a list that names a lease or replica created by the same list, it uses its robust form,
which needs none of C1--C3. In the full model C3 holds in every run and C2 is the hypothesis that the guard's sale rule
is the lender's (Definition~\ref{def:s-fm-guard}(\ref{s-fm:cond})); Lemma~\ref{lem:s-fm-t0g}(a) uses C2 only to have
every counted purchase accepted (proof of Lemma~\ref{lem:s-fm-coremode}).

\begin{supplemma}[T0g is sound]\label{lem:s-guard-t0g}
In the simulator as built, let a list $Y$ be executed at slot $t$ and evaluated by T0g in its bound form from the
state committed for the list executed at $t-1$. Under C1--C3, $\ALG(t)\le\ahat_Y(t)$ for every lender, up to the
routing LP's tolerance. The robust form gives the same bound without C1--C3.
\end{supplemma}

\begin{IEEEproof}
With the routing LP solved exactly, this is Lemma~\ref{lem:s-fm-t0g}(a) and (b) for the engine's instance: the engine
applies the rules of Definition~\ref{def:s-fm-model}, its T0g is that of
Definition~\ref{def:s-fm-guard}(\ref{s-fm:test}) (Section~\ref{sec:s-v-impl}), and part (a) uses C2 only to have every
counted purchase accepted, which is C2 here. The LP's tolerance enters through $G$ and $\Sigma$, as
Section~\ref{sec:s-v-tol} states.
\end{IEEEproof}

\begin{supptheorem}[The guard in the simulator]\label{thm:fullmodel}
In the simulator as built, under C1--C3, let Algorithm~1, with or without projection, use T0g with the reserve and the
adaptive or the release wind-down, any $\gamma>0$ and any online nondecreasing allowance. For every lender, oblivious or adaptive, even one
that ends leases without notice, pathwise up to the routing LP's tolerance, the guard's tolerances and rounding:
(a) without an abort, $\ALG(T)\le\gamma\CS(T)+B(T)-R(T-1)$; (b) with an abort at $t_a$ after which $S$ follows $\FB$
at every slot,
\begin{equation}\label{eq:sublet-fullmodel}
\begin{split}
\ALG(T)\le{}&\CS(T)+(\gamma-1)\CS(t_a-1)+B(t_a-1)\\
&-\bigl[R(t_a-1)-\Phi(t_a)\bigr],
\end{split}
\end{equation}
where the wind-down cost $\Phi(t_a)$, the cost from $t_a$ on above all-fallback, is at most $R(t_a-1)$.
\end{supptheorem}

\begin{IEEEproof}
With the routing LP solved exactly and without the guard's two tolerances, this is Theorem~\ref{thm:s-fm-guard} for
the engine's instance: the safe expert, whose $\PD$ runs as a shadow before an abort, and the allowances meet
Definition~\ref{def:s-fm-guard}(\ref{s-fm:safe}) and~(\ref{s-fm:allow}) (Section~\ref{sec:s-v-impl}), C3 holds in
every run of the engine, and that proof uses C2 only through Lemma~\ref{lem:s-fm-t0g}(a), which needs only that every
counted purchase is accepted, the C2 of the simulator.
Section~\ref{sec:s-v-tol} adds the test tolerance per executed slot and the tie tolerance per adaptive slot to steps
(i) and (iii) of that proof, and the LP's tolerance and the rounding of the code.
\end{IEEEproof}

With $\gamma=1$, $S$ following $\FB$ at every slot and $B=\min\{U,\LBprime\}$, Sublet's being $U=\Wk$, parts (a) and
(b) give $\ALG(T)\le\CS(T)+B(T)$, since $R\ge0$, $\Phi(t_a)\le R(t_a-1)$ and $B$ is nondecreasing, and
Lemma~\ref{lem:onlinelb}(c) bounds $B(T)$ by $\min\{U(T),\OPTsw\}$ for the realized schedule. So such a run, with or
without projection, costs at most the all-fallback bill plus $\min\{\Wk(T),\OPTsw\}$, up to the same tolerances.
Theorem~\ref{thm:additive} is this bound in the full model, against $\OPTmin(\sigma)$.

\textit{The case that remains open.} If $S$ follows $\PD$ at some slot after the abort, the guard holds
$\PD$'s leases, and their execution in the simulator is not bounded by $\PD$'s accounting: copies bought cold wait for
their load times, capacity layering and the capacity pre-check, which refuses a purchase that exceeds a site's free GPUs
(Supplement~\ref{sec:s-lender}), can drop purchases, and $\PD$'s own leases strand load
and may pay rent past their windows.

\begin{suppconjecture}[Safe expert on the primal-dual expert]\label{conj:s-guard-pd}
In the simulator as built, under C1--C3, let Algorithm~1, with or without projection, use T0g with the reserve and the
adaptive or the release wind-down, any $\gamma>0$ and any online nondecreasing allowance. For every lender, if the guard aborts at $t_a$ and
$S$ follows $\PD$ at some slot $u\ge t_a$, then, up to the tolerances of Theorem~\ref{thm:fullmodel},
$\ALG(T)\le\CS(T)+(\gamma-1)\CS(t_a-1)+W_S(t_a)+B(t_a-1)$: the bound of Theorem~\ref{thm:fullmodel}(b) without its
reserve term, plus the price $W_S(t_a)$ of $S$'s live leases at $t_a$, which is the first bound
of~\eqref{eq:s-guard-g2b} with $\epsilon\equiv0$.
\end{suppconjecture}

\textit{The per-run certificate.} Every guarded run reports a certificate (Supplement~\ref{sec:s-v-checks}) that
checks Theorem~\ref{thm:fullmodel} run by run, and Conjecture~\ref{conj:s-guard-pd} in the runs where $S$ follows
$\PD$ after an abort, which no proof covers. Section~\ref{sec:s-fig-guard} reports where it held.

\subsubsection{Naive Spend Caps}
\label{sec:s-naive-caps}

Let $C_{\FB}(t):=\sum_{u\le t}Q(u)$ be the all-fallback bill through slot $t$. With $\gamma=1$, the safe expert on
all-fallback at every slot and a constant allowance $B\equiv X$, Theorem~\ref{thm:fullmodel} keeps every run at
$\ALG(T)\le C_{\FB}(T)+X$ under C1--C3, up to its tolerances. A spend cap promises the same line with a simpler rule:
stop spending once the cost so far crosses it. Proposition~\ref{prop:s-naive-caps} shows that such caps exceed the line
by an amount that no function of $X$ bounds, and that the terms of the guard's test and its release K0 close these
gaps; Proposition~\ref{prop:needed} showed that the per-client allowance and test T1 do not bound the ratio to
$\OPTeager$.

\textit{The caps.} Around an inner policy $E$, write $p_E(t)$ and $\rent_E(t)$ for $p_Y(t)$ and $\rent_Y(t)$
of~\eqref{eq:s-fm-t0g} at $Y=A_E(t)$. A spend cap with constant allowance $X\ge0$ executes $A_E(t)$ unless it binds.
The paid count binds at $t$ if and only if $\ALG(t-1)>C_{\FB}(t-1)+X$. The slot count binds if and only if
$\ALG(t-1)+p_E(t)+\rent_E(t)>C_{\FB}(t)+X$: it prices the slot's purchases and rent against the line through slot $t$
and the slot's routing and fallback at $0$, so it is the test of Algorithm~1 with $S$ on all-fallback, $\gamma=1$ and
$B\equiv X$ without $G_Y(t)+\Sigma_Y(t)+R_Y(t)$. When a cap binds it reacts in one of two ways: stop drops the purchases
of $A_E(t)$, executes the rest and tests again at $t+1$; latch releases every held lease once and acts no more.
Algorithm~1 reacts instead by its ladder, whose last candidate K0 releases every lease, or by an abort and the
wind-down. The four caps (paid or slot, stop or latch) run, like the examples below, on exports of core instances in
the simulator, with one routing interval per slot, load time $0$, a client's load one unit per slot and no stranding
charge unless one is named.

\textit{Instances.} $I_n$ is the instance of Proposition~\ref{prop:needed} with every client active at slot $1$ only.
$J_T$ has one site, one LLM, one contract with $\tau=1$ and $H=0$, $g=a=1$ and $\btilde=0$ (a lease costs $1$ and then
rents at $1$ per slot), $q=2$, one client active at slot $0$ only, a horizon $T\ge3$ and a lender that never
announces. $K_{n,\mu}$ has one site, one LLM, one contract with $\tau=1$ and $H=0$, $g=1$, $a=n$ and $\btilde=0$ (a
lease costs $n=Q(0)$), $q=1$, $n$ clients with $\delta=0$ active in every slot of $T=3$, uncapacitated replicas, the
eager lender and the stranding charge $\mu^{\mathrm{fb}}=\mu>0$, every other stranding coefficient $0$. $U_n$ has two
sites, one LLM, one contract with $\tau=1$ and $H=0$, $g=1$, $\btilde=0$, rent $1$ at site $0$ and $n$ at site $1$,
$q=1$, $n$ clients active at slot $0$ with $\delta=0$ to site $0$ and $\delta=\infty$ to site $1$, and $T=1$.

\begin{suppproposition}[Naive spend caps]\label{prop:s-naive-caps}
For every constant $X\ge0$:
\textup{(a)} \emph{The paid caps miss the slot's purchases.} On $I_n$, with an inner policy that buys $n$ leases at
slot $0$, both paid caps pay $\ALG(T)\ge3n$, while $C_{\FB}(T)=2n$ and $\OPTeager=3$; so
$\ALG(T)-C_{\FB}(T)-X\ge n-X$ and $\ALG/\OPTeager\ge n$.
\textup{(b)} \emph{The stop caps have no release.} On $J_T$, with an inner policy that buys one lease at slot $0$ and
never releases it, both stop caps pay $\ALG(T)=T$, while $C_{\FB}(T)=2$; the excess $T-2-X$ grows linearly in $T$.
\textup{(c)} \emph{All four caps miss stranding and the reserve.} On $K_{n,\mu}$, with an inner policy that buys one
lease at slot $0$, every cap pays $\ALG(T)=C_{\FB}(T)+n\mu$; the excess $n\mu-X$ is unbounded in $n$.
\textup{(d)} \emph{All four caps miss the slot's service.} On $U_n$, with an inner policy that buys at slot $0$ one
lease at site $1$, which no client can use, every cap pays $\ALG(T)=2n$, while $C_{\FB}(T)=n$ and $\OPTeager=1$; the
excess $n-X$ is unbounded in $n$.
Hence no cap of the four has an excess over $C_{\FB}(T)+X$ bounded by a function of $X$ alone. Parts (a), (b) and (d)
hold on the multi-site core, (d) without stranding or a reclaim.
\end{suppproposition}

\begin{IEEEproof}
(a) $C_{\FB}(T)=2n$, the $n$ requests of slot $1$ at $q=2$, and $\OPTeager=3$ as in the proof of
Proposition~\ref{prop:needed}. At slot $0$, $\ALG(-1)=0\le C_{\FB}(-1)+X$, so a paid cap does not bind and the $n$
purchases are executed, at $3n$. Paid-stop: $E$ acts no more, and the leases serve slot $1$ within their prepaid
window, so $\ALG(T)=3n$. Paid-latch: at slot $1$ it binds if and only if $3n>X$; then it releases the leases, slot $1$
falls back and $\ALG(T)=5n$; otherwise $\ALG(T)=3n$. A slot cap binds at slot $0$ if and only if
$3n>C_{\FB}(0)+X=X$, since $p_E(0)=3n$ and $Q(0)=0$, and then pays $2n$.

(b) $C_{\FB}(T)=2$. At slot $0$ neither stop cap binds: paid, $0\le X$; slot, $0+1+0\le Q(0)+X=2+X$. The lease is
bought, $\ALG(0)=1$, and serves slot $0$. At every later slot $E$ proposes nothing; a stop cap that binds drops no
purchase and releases nothing, so the lease rents at $1$ per slot to the horizon and $\ALG(T)=1+(T-1)=T$. The latch
caps release it: paid binds at the first $t$ with $\ALG(t-1)=t>2+X$ and pays $\min(T,\lfloor X\rfloor+3)$, at most $1$
above the line; slot binds at the first $t\ge1$ with $t+1>2+X$ and pays $\min(T,\lfloor X\rfloor+2)\le C_{\FB}(T)+X$.

(c) $Q(t)=n$ and $C_{\FB}(T)=3n$. At slot $0$ no cap binds: paid, $0\le X$; slot, $0+p_E(0)+0=n\le Q(0)+X$. The
purchase costs $n$ and the replica serves every client, so $\ALG(0)=n=C_{\FB}(0)$. The eager lender announces the
lease at $s+\tau=1$ with notice $H=0$, so it dies at the start of slot $1$. From then on the platform holds no lease
and $E$ proposes nothing, so whether a cap binds at slot $1$ or $2$ changes nothing. Slot $1$ pays fallback $n$ and
stranding: the persisting load $\min\{d_c(0),d_c(1)\}=1$ of each client was served at slot $0$ and is not at slot $1$, so
$\dst_c(1)=1$ and the charge is $n\mu$. Slot $2$ pays $n$ without stranding, as nothing was served at slot $1$. So
$\ALG(T)=3n+n\mu=C_{\FB}(T)+n\mu$ for all four caps. Algorithm~1 at $B\equiv X$ adds the reserve $R(0)=\mu n$, the
stranding of the first interval of slot $1$ if every replica were gone there, to slot $0$'s test:
$\ahat(0)+R(0)=n+n\mu>C_{\FB}(0)+X=n+X$ whenever $n\mu>X$, so it does not buy and pays $C_{\FB}(T)$.

(d) $Q(0)=n$ and $C_{\FB}(T)=n$. $\OPTeager=1$: one lease at site $0$ serves all $n$ clients, and $n\ge1$. At slot $0$
no cap binds: paid, $0\le X$; slot, $0+p_E(0)+\rent_E(0)=n+0\le C_{\FB}(-1)+Q(0)+X=n+X$, the lease's prepaid window
covering slot $0$. The lease is bought at $n$ and serves no client, so slot $0$ also pays fallback $n$, and
$\ALG(T)=2n$ for all four caps. Algorithm~1 at $B\equiv X$ prices the slot's service by $G(0)=Q(0)=n$, since the lease
serves nobody, so $\ahat(0)=2n>C_{\FB}(0)+X=n+X$ whenever $n>X$: it drops the purchase and pays $C_{\FB}(T)$; otherwise
it pays $2n\le C_{\FB}(T)+X$.
\end{IEEEproof}

So a cap without one of the terms of Algorithm~1's test, the slot's purchases $p_Y(t)$, its rent $\rent_Y(t)$,
its routing and fallback $G_Y(t)$, its stranding $\Sigma_Y(t)$ and the reserve $R_Y(t)$, or without its last candidate
K0, does not keep its line: paid-stop fails all four parts, slot-stop fails (b), (c) and (d), slot-latch (c) and (d),
and paid-latch (a), (c) and (d).

\textit{Numerical check.} The program of Section~\ref{sec:s-v-programs} computes (a), (b) and (d) in exact arithmetic
on the multi-site core and runs all four instances through the simulator with the four caps around a scripted inner
policy, for $n\in\{4,64,1024\}$, $T\in\{5,50,500\}$ and allowances $X\in\{0,3,30\}$ in (a), $\{0,1,2\}$ in (b) and
$\{0,5,50\}$ in (c) and (d), with $\mu=1/2$ in (c). It also runs Algorithm~1 with projection, its safe expert on
all-fallback and the constant allowance $X$, which stays at or below $C_{\FB}(T)+X$ on every instance and allowance.
All \val{sd.cap.checks} checks hold.

\subsubsection{Core Instances, Projection and No Abort}
\label{sec:s-guard-proj}
\label{sec:s-guard-noabort}

A core instance exports an instance of the multi-site core to the simulator: one routing interval per slot
($\Delta_s=\Delta_f$), minimum billed terms $\taupay_k=D_k$, prices, $q$ and $\delta$ converted to hourly rates, load
times $0$, uncapacitated replicas, every stranding coefficient $0$, unlimited site capacity, and a one-replica purchase
of type $(\ell,j,k)$ priced at the core's $C_{\ell jk}$, which is also $\PD$'s column cost. These are the properties of
a core instance of Section~\ref{sec:s-fm-proj} that the proofs there use, and on it $\Sigma\equiv R\equiv0$. An inner
policy meets (BR) if it does not act in routing intervals and its lists hold only releases and one-replica purchases at
full admission; critical-ratio renting meets (BR) and hypothesis (D) of Section~\ref{sec:s-v-impl}
(Section~\ref{sec:s-guard-a9}). $\Proj(E)$ is the projected policy and K0 the last list of the ladder of
Definition~\ref{def:s-fm-proj}; K0 releases every held lease.

\begin{supplemma}[The simulator's guard on core instances]\label{lem:s-guard-coremode}
On core instances, under a lender that sells every lease and ends no lease inside its guaranteed window, let Algorithm~1
without projection use T0g, any of the simulator's wind-downs, any safe expert of the simulator ($\FB$, $\PD$ or
$\Comb_{\gamma'}(\FB,\PD)$), any inner policy, any $\gamma>0$ and any allowance. If it aborts at $t_a$, its cost over
slots $t_a,\dots,T-1$ is at most $W_S(t_a)+\CS(T)-\CS(t_a-1)+10^{-12}\sum_u\max\{1,|Q(u)|\}$, the sum over the slots $u$
at which the adaptive wind-down chooses among K0, K1 and K2. Hence the bounds of Theorem~\ref{thm:envelope}, with the
first inequality of~\eqref{eq:s-guard-g2b}, and, under its hypotheses, those of Corollary~\ref{cor:ratio} hold for it with
this term added and up to the numerical tolerances of Theorem~\ref{thm:fullmodel} (the routing LP's tolerance, the test
tolerance $\tol(t)$ per executed slot, and rounding), for every inner policy.
\end{supplemma}

\begin{IEEEproof}
With the routing LP solved exactly and without the guard's two tolerances, this is Lemma~\ref{lem:s-fm-coremode} for
the engine's core instance, whose safe experts and wind-downs are those of that lemma (Section~\ref{sec:s-v-impl}). The
tie tolerance lets the adaptive wind-down execute a candidate $K^\ast$ with $\beta(K^\ast)\le\beta(\Kz)+10^{-12}
\max\{1,|Q(u)|\}$, which adds this term to the step of mode S at each adaptive slot $u$; the test tolerance and rounding
enter as Section~\ref{sec:s-v-tol} states.
\end{IEEEproof}

\begin{supplemma}[Projection in the simulator]\label{lem:projection}
In the simulator as built, let $E$ return equal lists on equal observations and coins, and let $\Proj(E)$ hold
copies of $E$, $S$, the test and the allowance and propose the first passing list of Algorithm~1's ladder, or
$A_E(t)$. In exact arithmetic, on every run: (a) Algorithm~1 around $E$ and Algorithm~1 without projection around
$\Proj(E)$ execute equal lists at every slot; (b) they abort at the same slot or never; (c) $\Proj(E)$ is online, with
a copy of $S$'s coins, and proposes only actions of $A_E(t)$ and releases; (d) it acts in routing intervals if and only if $E$
does; (e) hence Theorem~\ref{thm:fullmodel} holds for Algorithm~1 around $E$ under C1--C3, and, on core instances under a
lender that sells and ends no lease inside its guaranteed window, for an $E$ meeting C1 whose lists hold only releases
and one-replica purchases at full admission, so do Theorem~\ref{thm:envelope}, with $\Proj(E)$ for $E$ in its part
(a), and Corollary~\ref{cor:ratio}, up to the wind-down tie tolerance and the test's tolerance; (f) if floating point is deterministic, (a) and
(b) hold bit for bit for the code.
\end{supplemma}

\begin{IEEEproof}
In exact arithmetic, parts (a) and (b) are Lemma~\ref{lem:s-fm-proj}(b), and parts (c) and (d) are
Lemma~\ref{lem:s-fm-proj}(a), applied to the engine's runs with $\Proj(E)$ as Definition~\ref{def:s-fm-proj} states it;
the hypothesis on $E$ is (D) of Section~\ref{sec:s-v-impl}, and facts (F-i) to (F-viii) of Section~\ref{sec:s-v-bit}
make each component of the code the function of its arguments that the definition uses. (e) Theorem~\ref{thm:fullmodel}
covers Algorithm~1 with projection. On core instances under a lender that sells and ends no lease inside its
guaranteed window, by (a) and (b) the run is that of Algorithm~1 without projection around $\Proj(E)$, to which
Lemma~\ref{lem:s-guard-coremode} applies, as in the proof of Lemma~\ref{lem:s-fm-proj}(c). (f) is proved in
Section~\ref{sec:s-v-bit}.
\end{IEEEproof}

For a slot $u$ executed in mode E, $\epsilon(u):=\max\{0,\ALG(u)-\ahat(u)\}$; a list $Y$ passes at $t$ if
$\ahat_Y(t)+R_Y(t)\le\gamma\CS(t)+B(t)+\tol(t)$; and $S$ follows $\FB$ at $t$ if the combination follows $\FB$ after its
step at $t$. The instance class of the next proposition contains every instance that the simulator builds from a
configuration or from the multi-site core.

\begin{suppproposition}[No abort in the simulator]\label{prop:noabort}
In the simulator as built, let Algorithm~1 use T0g with the reserve, $\gamma\ge1$ and either allowance, with
well-formed inner lists, on an instance with nonnegative stranding coefficients, loading charges, fallback prices and
demand. Let every slot before $t$ execute a list, T0g be in its bound form at $t$ and $S$ follow $\FB$ at $t$, and let
$\epsilon(t-1)=\max\{0,\ALG(t-1)-\hat a(t-1)\}$. In exact arithmetic: (a) K0 has no purchase, rent or reserve, its
routing bound is $Q(t)$, and $\Sigma_{\mathrm{K0}}(t)\le R(t-1)$; (b) up to the test's tolerance,
$\hat a_{\mathrm{K0}}(t)+R_{\mathrm{K0}}(t)\le\gamma\CS(t)+B(t)+\epsilon(t-1)$; (c) if $\epsilon(t-1)=0$, K0 passes,
so no abort occurs at $t$. (d) In floating point, under three hypotheses stated in Section~\ref{sec:s-v-float}, K0
fails only by at most $\epsilon(t-1)$ plus an explicit rounding term. In exact arithmetic, with the sale-rule hypothesis and an exact
routing LP, T0g is sound for every executed list, so $\epsilon\equiv0$ and a run in which $S$ always follows $\FB$
and T0g stays in its bound form never aborts.
\end{suppproposition}

\begin{IEEEproof}
With the routing LP solved exactly, (a) and (b) are parts (a) and (b) of Proposition~\ref{prop:s-fm-noabort}, whose
proofs use C1 and C2 only to put T0g in its bound form at $t$, a hypothesis here, and to show $\epsilon(t-1)=0$, which
(b) keeps as a term. With the test's tolerance, the first bracket of~\eqref{eq:s-fm-k0margin} is at least
$-\tol(t-1)-\epsilon(t-1)$, and $\tol(t-1)\le\tol(t)$ (Section~\ref{sec:s-v-tol}); so (b) holds with $\tol(t)$ added.
(c) If $\epsilon(t-1)=0$, K0 passes by (b), and Algorithm~1 executes the first passing list of its ladder, as in part
(c) of Proposition~\ref{prop:s-fm-noabort}. The last claim: a run in which T0g stays in its bound form meets C1, since
T0g is in its robust form at every slot where C1 fails, and under the sale-rule hypothesis every counted purchase is
accepted, the only use of C2 in Lemma~\ref{lem:s-fm-t0g}(a); so the premise of Proposition~\ref{prop:s-fm-noabort},
$\epsilon\equiv0$, and its last claim hold. Part (d) is stated and proved in Section~\ref{sec:s-v-float}.
\end{IEEEproof}

\subsection{The Learning-Augmented Variant}
\label{sec:s-guard-learning}

\textit{Following a prediction.} A prediction is a predicted demand $\hat\sigma$ with a predicted plan $\hat P$, a set of
columns with any start, here $\hat P=\OPTeager(\hat\sigma)$; reclaims are not predicted, since the notice is the
supply-side information. $\FP$ buys $\hat P$'s columns at their start, whether or not demand arrives, and serves each
actual request $(c,u)$ at $\min\{q,\min_{F\in\hat P,\,F\ni(c,u)}\delta_{c\ell_F}\}$, the routing cost to the nearest
predicted column whose window contains $u$, or fallback. $P_{\FP}(u)$ is the set of predicted columns that start at $u$
and $L_{\FP}(u)$ the set of those whose window contains $u$; the prediction is advice fixed in advance, so $\FP$ is
eager, and $\FB$ is $\FP$ with an empty prediction. Its total is the cost of $\hat P$ completed on $\sigma$,
\[
C_{\FP}(T)=\sum_{F\in\hat P}C_F+\sum_{(c,u)\in\sigma}\min\Bigl\{q,\min_{F\in\hat P,\,F\ni(c,u)}\delta_{c\ell_F}\Bigr\},
\]
and $\eta=|\sigma\triangle\hat\sigma|$ counts the mispredicted requests.

\begin{suppcorollary}[Learning-augmented variant]\label{cor:learning}
On the multi-site core with oblivious demand, $\Comb_{\gamma'}(\mathrm{FP},\PD)$ at $\gamma'=1+1/\sqrt2$, executed as in
Lemma~\ref{lem:safe}(b), has for every lender and every realized schedule $\omega$
\begin{equation}\label{eq:sublet-learning}
\begin{split}
\Exp[\ALG]&\le\cgp\min\bigl\{C_{\mathrm{FP}}(T),\,\Exp[C_{\PD}(T)]\bigr\}\\
&\le\cgp\min\bigl\{\OPTeager+q\eta,\,\alphaN\OPTeager\bigr\}\\
&\le\cgp\max(2,\rho)\,\min\bigl\{\OPTsw+q\eta,\\
&\hphantom{{}\le\cgp\max(2,\rho)\,\min\bigl\{}\alphaN\OPTsw\bigr\}.
\end{split}
\end{equation}
\end{suppcorollary}

\begin{IEEEproof}
This is Corollary~\ref{cor:s-alg-learning} (Section~\ref{sec:s-alg-advice}) for the eager-optimal plan
$\hat P=\OPTeager(\hat\sigma)$, which is fixed in advance and has $\varkappa=1$ by Lemma~\ref{lem:s-alg-advice}(b);
$C_{\FP}(T)$ is then deterministic, and the first, third and fourth lines of~\eqref{eq:s-alg-learning} are the three
lines of~\eqref{eq:sublet-learning}.
\end{IEEEproof}

\subsection{Critical-Ratio Renting}
\label{sec:s-guard-a9}

Critical-ratio renting is a heuristic with no ratio guarantee: each of its rules is motivated by a
result about one isolated decision, and no ratio is claimed for the composite policy on the full model. It acts once per
slot, issues only releases and purchases of one replica at full admission, never acts in routing intervals and draws
no random number, so it meets hypothesis (D) of Section~\ref{sec:s-v-impl} and (BR) of
Section~\ref{sec:s-guard-proj}, and its run does not depend
on the policy seed. It reads the public data, the demand of the slot in which it acts, revealed at the slot's start, and
its own observations under private reclaim information (the notices and ends of its own leases and the results of its
actions); under public information it ignores other sites' announcements. Every threshold is a function of the public
data; nothing is fitted. Prices in this subsection are per slot, as in Section~\ref{sec:model}. Demand $d_c(f)$ is in
replica loads, and $\varsigma_{c\ell}:=g_ja_{\ell\bar k}+\kappa_j
\delta_{c\ell}$ is the rent and routing cost per slot of a fully loaded replica of client $c$'s LLM $j$ at site $\ell$
under the base contract $\bar k=\bar k(\ell,j)$ below; $q_j=q\kappa_j$.

\textit{Contracts, commitment and insurance} (set at reset). At each site, a dominance filter keeps the revocable
contracts that no other revocable contract of the site dominates in price, guaranteed period, notice and minimum
billed term. The notice rule keeps, per site, LLM and guaranteed period, the contracts with the shortest notice that
reaches $\max\{\Hstarmu,\Hstarbeta\}$, or those with the longest notice if none does. The base contract $\bar k(\ell,j)$
is the cheapest of these, ties broken by the shorter minimum billed term, then the longer notice. Site $\ell$ is usable
for client $c$ if $\delta_{c\ell}<\infty$ and $\varsigma_{c\ell}<q_j$. A purchase for a demand layer that has stayed
within the client's kept count for $\mathrm{age}\ge1$ consecutive slots, the current one included, may use a revocable
contract whose billed term exceeds the site's shortest billed term by at most $\mathrm{age}$ slots; among these it buys the cheapest
contract that the notice rule keeps, or, if there is none, the one with the longest notice. At reset a client with a
usable site and a usable protected site is insured if $\CRins\le2-\alpha$ or $\CRins<\LBreact$
(Proposition~\ref{prop:por}), both evaluated at its cheapest usable site with the base contract and at its cheapest
usable protected site; an insured client buys only the cheapest protected contract at its usable protected sites. The notice rule is a design rule: its $\Hstarmu$ part rests on
Theorem~\ref{thm:notice}, which charges a switch the full $\btilde$ (Section~\ref{sec:singlesite}), and it applies the
single-site threshold at a guaranteed period of one slot as an approximation. The ratio $\max(2-\alpha,\alpha_p/\alpha)$
of Proposition~\ref{prop:por} is proven in the single-site core for insurance held to the end of the demand, while its
use here, with release by the rule below and several sites, is heuristic, with $\LBreact$ read from a grid. The
commitment rule is a rent-or-buy on the extra billed term.

\textit{Target.} With $\ell_c$ the usable site of least $\varsigma_{c\ell}$, ties broken by the site's index,
and $\bar k=\bar k(\ell_c,j)$, or the protected site and contract of an insured client, the client's break-even
utilization is $\theta_c$ of~\eqref{eq:sublet-target}: a replica that serves a fraction $x$ of a full load saves
$x\kappa_j(q-\delta_{c\ell_c})$ of fallback net of routing per slot and costs $g_ja_{\ell_c\bar k}$ in rent. Demand
layer $i\ge1$ has utilization $x_{c,i}(t):=\frac1\vsf\sum_f\min\{1,(d_c(f)-(i-1))^+\}$ over the intervals $f$ of slot
$t$, and the client keeps $y^\star_c(t)$ replicas, the number of layers $i\le\lceil\max_fd_c(f)\rceil$ with
$x_{c,i}(t)\ge\theta_c$, up to a tolerance of $10^{-12}$, and $0$ if the slot has no demand; with uncapacitated
replicas, $y^\star_c(t)=1$ iff the slot's mean demand reaches $\theta_c$. This is the revealed-slot analogue of
RetroRenting's hindsight test~\cite{supp-narayana2020retrorenting}.

\textit{Release.} If the client holds $h_c(t)\le y^\star_c(t)$ counted leases, it keeps them and clears its
accumulators. Otherwise, for the surplus layers $i=y^\star_c(t)+1,\dots,h_c(t)$ in order, it adds the slot's waste
$(\theta_c-x_{c,i}(t))^+\kappa_j(q-\delta_{c\ell_c})$ to an accumulator $w_{c,i}$, and keeps layer $i$ while $w_{c,i}$
is below the stranding charge $\mumax_j\min\{1,(d_c(f^\ast)-(i-1))^+\}$ of the load that a release at the slot's start
would strand, $f^\ast$ being the last interval of slot $t-1$; the first layer that fails ends the scan, and the
accumulators of the layers above the kept count or up to $y^\star_c(t)$ are cleared. It releases the counted leases above the kept count, the highest rent
rate first, then the latest start; a release decided inside a lease's prepaid window waits for the first slot at or after its end
and is cancelled if the lease is needed again. The rule is a deterministic ski rental against the stranding charge,
per surplus layer.

\textit{Notice.} A lease $L$ announced at $r$ and ending at $\eL$ counts toward $h_c$ until its pre-warm slot
$r^{\mathrm{pw}}_L$, the latest slot from which a replacement, loaded at the client's largest load time over its usable
sites, is warm by $\eL$, or $r$ if there is none; from then on it is neither counted nor released and serves until its
end, so the target's deficit buys the replacement at $r^{\mathrm{pw}}_L$. On core instances $r^{\mathrm{pw}}_L$ is the
slot of $\eL$, RR-renew's timing. Before $r^{\mathrm{pw}}_L$ a noticed lease may be released as surplus.

\textit{Sites.} An own notice at site $\ell$, or an end of an own lease at $\ell$ by the lender without an
earlier notice, marks $\ell$ with excess $0$, the time of the hit and the budget $\max_j\upsilon_{\ell j}$, where
$\upsilon_{\ell j}:=\btilde_{j\ell\bar k}+[H_{\bar k}<\lambda_{j\ell}]\mu^{\mathrm{fb}}_j$ is one more revocation
loss of LLM $j$ at $\ell$. A purchase of an uninsured client goes to the usable site, not refused in the slot and with
GPUs available, of least rent and routing cost plus the loading cost $\btilde_{j\ell\bar k}$ amortized over the base
contract's billed term, a marked site adding $\upsilon_{\ell j}$ of the client's LLM to the loading cost; ties go
to the least recently hit site, never-hit sites first, then to the lower index. If every usable
site of the client is marked, the marks are cleared and a phase ends. At every slot, each counted lease of a client at
a site $\ell'$ adds $(\varsigma_{c\ell'}-\varsigma_{c\ell})$ per slot to the excess of every marked site $\ell$ usable
for the client with $\varsigma_{c\ell}<\varsigma_{c\ell'}$, and a mark expires when its excess reaches its budget. A
lease that the guard releases is neither a death nor a mark. On sites with equal prices, load times and contracts no
excess accrues and the keys tie, so the rule re-buys at the least recently hit site: RR-renew, whose bound on the
single-LLM family is Theorem~\ref{thm:public}(a). That critical-ratio renting equals RR-renew there is measured, not
proven: by the simulator's tests (Section~\ref{sec:s-v-programs}) and on all \val{ev.h4.pairs} counted pairs of the confirmation's runs on the
lower-bound families (H4, Section~\ref{sec:eval-e2e}). Elsewhere the rule is heuristic.

\providecommand{\FP}{\mathrm{FP}}
\providecommand{\LPtr}{\mathrm{LP}_{\mathrm{tr}}}

\subsection{Following an Advice Plan}
\label{sec:s-alg-advice}

Corollary~\ref{cor:learning} follows a plan of cost $\OPTeager(\hat\sigma)$. This subsection lets $\FP$ follow any
plan fixed in advance, bounds its cost by the plan's own cost on the prediction (Lemma~\ref{lem:s-alg-advice}), gives a
plan computed in polynomial time within a factor $\lceil2\ln\hat N\rceil+1$ of $\OPTeager(\hat\sigma)$ in expectation
(Proposition~\ref{prop:s-alg-lpplan}), and states the learning-augmented variant for every such plan
(Corollary~\ref{cor:s-alg-learning}).

\textit{Advice plans.} An advice plan $\hat P$ is a finite set of columns $F=(\ell_F,j_F,k_F,s_F)$ with any start
$s_F\in[T]$, each of price $C_F:=C_{\ell_Fj_Fk_F}$, fixed before slot $0$ from the prediction $\hat\sigma$, the public
data and coins of its own, which are independent of the demand. A column covers a request $(c,u)$, written
$F\ni(c,u)$, if $j_F=j_c$ and $s_F\le u<s_F+D_{k_F}$. The cost of $\hat P$ completed on a demand $\sigma'$ is
\begin{equation}\label{eq:s-alg-plancost}
c(\hat P;\sigma'):=\sum_{F\in\hat P}C_F+\sum_{(c,u)\in\sigma'}\min\Bigl\{q,\min_{F\in\hat P,\,F\ni(c,u)}
\delta_{c\ell_F}\Bigr\}.
\end{equation}
$\FP$ follows $\hat P$ as in Section~\ref{sec:s-guard-learning}: it buys each column's lease at the column's start and
serves each actual request at the cost of the request's term in~\eqref{eq:s-alg-plancost}, so
$C_{\FP}(T)=c(\hat P;\sigma)$, and it is eager, since $\hat P$ is advice fixed in advance. For $\varkappa\ge1$, $\hat P$
is $\varkappa$-approximate for $\hat\sigma$ if $\Exp[c(\hat P;\hat\sigma)]\le\varkappa\,\OPTeager(\hat\sigma)$, the
expectation being over the coins of $\hat P$; a plan computed without coins is $\varkappa$-approximate if
$c(\hat P;\hat\sigma)\le\varkappa\,\OPTeager(\hat\sigma)$.

\begin{supplemma}[Advice error]\label{lem:s-alg-advice}
On the multi-site core, for every advice plan $\hat P$ and all demands $\sigma$ and $\hat\sigma$, with
$\eta=\lvert\sigma\triangle\hat\sigma\rvert$:
\textup{(a)} $C_{\FP}(T)=c(\hat P;\sigma)\le c(\hat P;\hat\sigma)+q\lvert\sigma\setminus\hat\sigma\rvert\le
c(\hat P;\hat\sigma)+q\eta$;
\textup{(b)} $\OPTeager(\sigma')=\min_{P'}c(P';\sigma')$ for every demand $\sigma'$, the minimum over all finite sets
$P'$ of columns;
\textup{(c)} if $\hat P$ is $\varkappa$-approximate for $\hat\sigma$, then
$\Exp[C_{\FP}(T)]\le\varkappa\,\OPTeager(\hat\sigma)+q\lvert\sigma\setminus\hat\sigma\rvert\le
\varkappa\bigl(\OPTeager(\sigma)+q\eta\bigr)$.
\end{supplemma}

By (b), an eager-optimal plan for $\hat\sigma$ is $1$-approximate.

\begin{IEEEproof}
\textit{(a)} The two sides of the first inequality share the column prices. A request of $\sigma\cap\hat\sigma$
contributes the same term to both, a request of $\sigma\setminus\hat\sigma$ contributes at most $q$ to the left side,
and a request of $\hat\sigma\setminus\sigma$ contributes a nonnegative term to the right side. The second inequality
holds because $\lvert\sigma\setminus\hat\sigma\rvert\le\eta$.

\textit{(b)} Under $\omega_{\mathrm{all}}$ a lease of type $(\ell,j,k)$ bought at $s$ is announced at $s+\tau_k$ and
dies at $s+D_k$, so it serves at most on $[s,s+D_k)$ and costs exactly its prepaid price $C_{\ell jk}$. A plan feasible
for $(\sigma',\omega_{\mathrm{all}})$ therefore consists of leases, each a column of its type and purchase slot, and
of a routing of each request to a lease alive at its slot or to fallback. The set $P'$ of its columns has
$c(P';\sigma')$ at most the plan's cost, since~\eqref{eq:s-alg-plancost} charges each column once and each request the
cheapest of fallback and its covering columns. Conversely, buying the lease of each column of a finite set $P'$ at the
column's start and serving each request at the cost of its term in~\eqref{eq:s-alg-plancost} is a plan feasible for
$(\sigma',\omega_{\mathrm{all}})$ of cost $c(P';\sigma')$. As $\OPTeager(\sigma')=\mathrm{OPT}(\sigma',
\omega_{\mathrm{all}})$, the claim follows.

\textit{(c)} By (a) and the definition, $\Exp[C_{\FP}(T)]\le\Exp[c(\hat P;\hat\sigma)]+q\lvert\sigma\setminus
\hat\sigma\rvert\le\varkappa\,\OPTeager(\hat\sigma)+q\lvert\sigma\setminus\hat\sigma\rvert$. An optimal plan for
$(\sigma,\omega_{\mathrm{all}})$ that also falls back on the requests of $\hat\sigma\setminus\sigma$ is feasible for
$(\hat\sigma,\omega_{\mathrm{all}})$, so $\OPTeager(\hat\sigma)\le\OPTeager(\sigma)+q\lvert\hat\sigma\setminus
\sigma\rvert$. Since $\varkappa\ge1$,
\[
\varkappa\,\OPTeager(\hat\sigma)+q\lvert\sigma\setminus\hat\sigma\rvert\ \le\ \varkappa\bigl(\OPTeager(\sigma)
+q\lvert\hat\sigma\setminus\sigma\rvert+q\lvert\sigma\setminus\hat\sigma\rvert\bigr)=\varkappa\bigl(\OPTeager(\sigma)
+q\eta\bigr).
\]
\end{IEEEproof}

\textit{The LP plan.} Let $\hat N:=\max\{2,\lvert\hat\sigma\rvert\}$ and $\bar r:=\lceil2\ln\hat N\rceil$, which is at
least $2$. The LP plan (i) computes an optimal solution $(x,z,f)$ of $\LPtr$ of~\eqref{eq:s-b-lptr} for the demand
$\hat\sigma$; (ii) splits each $z_{ct\ell}$ into $y_{ctF}\le x_F$ over the columns $F$ at site $\ell$ that cover
$(c,t)$, with $\sum_Fy_{ctF}=z_{ct\ell}$, which the coverage constraint of $\LPtr$ allows; (iii) draws for every column
$F$ an independent threshold $\vartheta_F$, the minimum of $\bar r$ independent uniform variables on $[0,1]$, and puts
every column with $x_F>\vartheta_F$ into $\hat P$; and (iv) for every request $(c,t)$ of $\hat\sigma$ with
$f_{ct}<\frac12$ and no column $F$ with $y_{ctF}>\vartheta_F$, adds to $\hat P$ the column $(\ell,j_c,k,t)$ of least
$C_{\ell j_ck}+\delta_{c\ell}$ if this least value is below $q$. This is the rounding of A2 in
Section~\ref{sec:s-b-reduction}, applied offline to an optimal solution of $\LPtr$ over all columns instead of the
online fractional solution on aligned columns.

\begin{suppproposition}[A polynomial advice plan]\label{prop:s-alg-lpplan}
On the multi-site core, with rational data, an infinite price or routing cost removing its variables, the LP plan is
computed in time polynomial in $m$, $K$, $T$, the number of LLMs, the number of clients and the encoding length of the
data, counting the draw of a uniform variable as one operation, and it is $(\lceil2\ln\hat N\rceil+1)$-approximate for
$\hat\sigma$:
$\Exp[c(\hat P;\hat\sigma)]\le(\lceil2\ln\hat N\rceil+1)\,\OPTeager(\hat\sigma)$.
\end{suppproposition}

\begin{IEEEproof}
\textit{Time.} $\LPtr$ for $\hat\sigma$ has one variable per column, at most $m\lvert\Jset\rvert KT$ of them, one
routing variable per request and site and one fallback variable per request, with $\lvert\hat\sigma\rvert$ at most the
number of clients times $T$, and at most $(m+1)\lvert\hat\sigma\rvert$ constraints besides nonnegativity; its
coefficients are $0$, $\pm1$ and the data. A linear program with rational data is solved exactly, with an optimal
solution, in time polynomial in the numbers of its variables and constraints and the encoding length of its
coefficients. For a request $(c,t)$ and a site $\ell$, the columns that cover $(c,t)$ at $\ell$ are those with start
$s\in(t-D_k,t]$, at most $KT$ of them, so the split of step (ii) takes $O(KT)$ operations per request and site;
step (iii) draws $\bar r=O(\log\hat N)$ uniforms per column, and step (iv) takes a minimum over at most $mK$ types
per request.

\textit{Cost.} The cost $c(\hat P;\hat\sigma)$ is at most the sum of the following charges: each column with
$x_F>\vartheta_F$ its price; each request of step (iv) the price of the column added for it plus its routing cost to
that column, or $q$ if no column is added; and every other request $(c,t)$ of $\hat\sigma$ the value $q$ if
$f_{ct}\ge\frac12$, and otherwise the least $\delta_{c\ell_F}$ over the columns $F$ with $y_{ctF}>\vartheta_F$, which
belong to $\hat P$ because $x_F\ge y_{ctF}$. Indeed~\eqref{eq:s-alg-plancost} charges each column of $\hat P$ once and
each request at most what is charged here. For $y\ge0$, $\Pr[\vartheta_F<y]\le\min\{1,\bar ry\}\le\bar ry$ and
$\Pr[\vartheta_F\ge y]\le e^{-\bar ry}$, the latter because $\Pr[\vartheta_F\ge y]=(1-y)^{\bar r}\le e^{-\bar ry}$
for $y\le1$ and $\Pr[\vartheta_F\ge y]=0$ for $y>1$. So the columns of step (iii) cost at most $\bar r\sum_FC_Fx_F$
in expectation. A request with $f_{ct}\ge\frac12$ is charged at most $q\le2qf_{ct}\le\bar rqf_{ct}$. A request routed
to a column of step (iii) is charged at most
$\sum_F\delta_{c\ell_F}\mathbf 1[\vartheta_F<y_{ctF}]$, of expectation at most
$\bar r\sum_F\delta_{c\ell_F}y_{ctF}=\bar r\sum_\ell\delta_{c\ell}z_{ct\ell}$. A request of step (iv) is charged at most
$\min\{q,\min_{\ell,k}(C_{\ell j_ck}+\delta_{c\ell})\}\le\OPTeager(\hat\sigma)$, since an optimal plan for
$(\hat\sigma,\omega_{\mathrm{all}})$ serves $(c,t)$ by fallback or by a lease of some type $(\ell,j_c,k)$. If
$f_{ct}<\frac12$, then $\sum_Fy_{ctF}=\sum_\ell z_{ct\ell}>\frac12$ by the first constraint of $\LPtr$, and by the
independence of the thresholds the request enters step (iv) with probability at most
$\prod_Fe^{-\bar ry_{ctF}}\le e^{-\bar r/2}\le1/\hat N\le1/\lvert\hat\sigma\rvert$. Summing over the requests of
$\hat\sigma$,
\[
\Exp[c(\hat P;\hat\sigma)]\ \le\ \bar r\,\LPtr(\hat\sigma)+\OPTeager(\hat\sigma)
\ \le\ (\bar r+1)\,\OPTeager(\hat\sigma),
\]
by Lemma~\ref{lem:s-lptr}(i).
\end{IEEEproof}

\begin{suppcorollary}[Learning-augmented variant with an advice plan]\label{cor:s-alg-learning}
On the multi-site core with oblivious demand and $N\ge2$ known in advance, let $\hat P$ be an advice plan that is
$\varkappa$-approximate for the prediction $\hat\sigma$, $\varkappa\ge1$, and let
$\eta=\lvert\sigma\triangle\hat\sigma\rvert$.
Then $\Comb_{\gamma'}(\FP,\PD)$ at $\gamma'=1+1/\sqrt2$, executed as in Lemma~\ref{lem:safe}(b), has for every lender
and every realized schedule $\omega$
\begin{equation}\label{eq:s-alg-learning}
\begin{split}
\Exp[\ALG]&\le\cgp\min\bigl\{\Exp[C_{\FP}(T)],\,\Exp[C_{\PD}(T)]\bigr\}\\
&\le\cgp\min\bigl\{\Exp[c(\hat P;\hat\sigma)]+q\lvert\sigma\setminus\hat\sigma\rvert,\,\alphaN\OPTeager(\sigma)\bigr\}\\
&\le\cgp\min\bigl\{\varkappa\bigl(\OPTeager(\sigma)+q\eta\bigr),\,\alphaN\OPTeager(\sigma)\bigr\}\\
&\le\cgp\max(2,\rho)\,\min\bigl\{\varkappa\bigl(\OPTsw+q\eta\bigr),\,\alphaN\OPTsw\bigr\}.
\end{split}
\end{equation}
For an eager-optimal plan, $\varkappa=1$; for the LP plan of Proposition~\ref{prop:s-alg-lpplan}, computed in polynomial
time, $\varkappa=\lceil2\ln\hat N\rceil+1$.
\end{suppcorollary}

\begin{IEEEproof}
$\FP$ is eager because $\hat P$ is advice fixed in advance, and $\PD$ is eager with~\eqref{eq:s-guard-pd}, since
$N\ge2$ is known in advance. By Proposition~\ref{prop:s-guard-comb}(iii) the combination, executed as in
Lemma~\ref{lem:safe}(b), costs at most its curve $C(T)$ for every lender, and by
Proposition~\ref{prop:s-guard-comb}(ii), pathwise, that is, for every realization of the coins of $\hat P$ and of
$\PD$,
\[
C(T)\le\cgp\min\{C_{\FP}(T),C_{\PD}(T)\}.
\]
As $\Exp[\min\{X,Y\}]\le\min\{\Exp[X],\Exp[Y]\}$, this gives the first line. Lemma~\ref{lem:s-alg-advice}(a) gives
$\Exp[C_{\FP}(T)]\le\Exp[c(\hat P;\hat\sigma)]+q\lvert\sigma\setminus\hat\sigma\rvert$, and~\eqref{eq:s-guard-pd} gives
$\Exp[C_{\PD}(T)]\le\alphaN\OPTeager(\sigma)$: the second line. Lemma~\ref{lem:s-alg-advice}(c) gives the third.
Every expert and every switch of the combination counts on a lease only inside its guaranteed window, so the cost
does not depend on $\omega$, and neither does $\OPTeager(\sigma)$. Theorem~\ref{thm:reduction}(b) gives
$\OPTeager(\sigma)\le\max(2,\rho)\,\OPTsw$ for every realized $\omega$, pathwise, so also when an adaptive lender's
$\omega$ depends on the coins. Inserting this into both terms of the minimum and using
$\varkappa q\eta\le\max(2,\rho)\,\varkappa q\eta$ gives the fourth line. The values of $\varkappa$ are
Lemma~\ref{lem:s-alg-advice}(b) and Proposition~\ref{prop:s-alg-lpplan}.
\end{IEEEproof}

The first two lines of~\eqref{eq:s-alg-learning} need no property of $\hat P$: they bound the combination by the
plan's own cost on the prediction, so they hold for every plan fixed in advance, for example one that a solver computes
under a time limit.

\providecommand{\Eins}{E_{\mathrm{ins}}}
\providecommand{\Afund}{A_{\mathrm f}}
\providecommand{\Bfund}{B_{\mathrm f}}
\providecommand{\ahat}{\hat a}

\subsection{Robustness, Consistency and a Funded Allowance}
\label{sec:s-tradeoff}

Theorem~\ref{thm:envelope}(a) is a consistency statement on an event: if every list of the inner policy $E$ passes the
test, the run is $E$'s. This subsection shows that a robustness guarantee of the envelope's form costs a factor against
an inner policy that buys protection up front, for every online algorithm and not only for Algorithm~1, and what an
allowance funded in advance changes. We use the conventions of Section~\ref{sec:s-guard-core}.

\textit{The family $J$.} For prices $P>q>0$ and a horizon $T\ge2$, $J=J(P,q,T)$ is the instance of the multi-site core
with one site, one LLM, one client with routing cost $0$, fallback price $q$, $N=T$, and one protected contract with
$\tau=T$ and $H=0$, so $D=T$, whose lease price $\btilde+gaT$ is $P$ (for example $g=1$, $a=P/(2T)$ and
$\btilde=P/2$). Its demands are $\sigma_L$, $L\in\{1,\dots,T\}$: the client is active at slots $0,\dots,L-1$ and at no
later slot, so $|\sigma_L|=L$. A lease of $J$ bought at slot $s$ can be announced only at a slot $r\ge s+T$, after the
horizon; so it is alive through slot $T-1$ and pays no rent, every lender acts on $J$ as the eager lender does, and no
reclaim is ever observed. A plan that buys no lease pays $qL$ on $\sigma_L$, a plan that buys a lease pays at least $P$,
and one lease bought at slot $0$ serves every request at cost $0$; hence $\OPT(\sigma_L,\omega)=\OPTeager(\sigma_L)=
\min\{qL,P\}$ for every $\omega$. The inner policy $\Eins$ buys one lease at slot $0$ and nothing else: it insures up
front, as the plan that bounds $\OPT$ in Proposition~\ref{prop:insurance} does, and $\ALG_{\Eins}(\sigma_L)=P$ for every $L$ and every
lender, so $\Eins$ is optimal on $\sigma_L$ exactly when $qL\ge P$. An online algorithm on $J$ decides at slot $t$ from
the public data, which are the same for every $\sigma_L$ and may include $\Eins$'s proposals (they are fixed in
advance), from the requests of slots $\le t$ and from its own coins, whose law does not depend on the demand. For
constants $r,r',\Afund\ge0$, consider the guarantee
\begin{equation}\label{eq:s-tradeoff-robust}
\ALG_{\mathcal A}(\sigma_L,\omega)\le r\,q|\sigma_L|+r'\,\OPT(\sigma_L,\omega)+\Afund\qquad\text{for every }
L\in\{1,\dots,T\}\text{ and every }\omega.
\end{equation}
A guarantee of this form on every instance of the multi-site core and for every lender implies it on $J$. We write
$\hat r:=r+r'$.

\begin{suppproposition}[Robustness-consistency trade-off]\label{prop:s-tradeoff-bound}
On $J(P,q,T)$, let $\hat r=r+r'>1$ and $qT\ge\hat rP/(\hat r-1)$.
(a) If an online algorithm $\mathcal A$ meets~\eqref{eq:s-tradeoff-robust} for every realization of its coins, in
particular if it is deterministic and meets it, then pathwise
\[
\ALG_{\mathcal A}(\sigma_T)\ge P+\frac{(P-\Afund-\hat rq)^+}{\hat r-1}.
\]
For $\Afund=0$ this is at least $\frac{\hat r}{\hat r-1}(P-q)=\bigl(1+\frac1{r+r'-1}\bigr)\bigl(1-\frac
qP\bigr)\ALG_{\Eins}(\sigma_T)$; so for every $\varepsilon>0$, $\ALG_{\mathcal A}(\sigma_T)\ge\bigl(1+\frac1{r+r'-1}-
\varepsilon\bigr)\ALG_{\Eins}(\sigma_T)$ once $P/q\ge\hat r/((\hat r-1)\varepsilon)$.
(b) If $\mathcal A$ meets~\eqref{eq:s-tradeoff-robust} in expectation, with $\Exp[\ALG_{\mathcal A}(\sigma_L,\omega)]$ on
its left side, then
\[
\Exp[\ALG_{\mathcal A}(\sigma_T)]\ge\hat r\ln\frac{\hat r}{\hat r-1}\,(P-q)-\hat rq-\frac{\Afund}{\hat r-1}.
\]
(c) If $r\ge1$ and $r'\ge1$, the deterministic online algorithm that buys one lease at slot $s^\ast:=\bigl\lceil(P-\Afund-
\hat rq)^+/((\hat r-1)q)\bigr\rceil$ if the client is active at $s^\ast$, and nothing else, meets~\eqref{eq:s-tradeoff-robust}
and pays at most the bound of (a) plus $q$ on $\sigma_T$.
(d) On the multi-site core, under a sound test and an allowance $B\le\LBprime$, Algorithm~1 without projection has
$\ALG\le r\,q|\sigma|+r'\,\OPTsw$ on every instance, for every inner policy, lender and realization of the coins,
(i) with $r=\max\{1,\gamma\}$ and $r'=1$ if $S=\FB$, and (ii) with $r=(1+\gamma)\cgp$ and $r'=1$ if
$S=\Comb_{\gamma'}(\FB,\PD)$; with $B\le\kappa\Bon$ instead, $r'=\kappa$. Hence, with $B\le\LBprime$, on $J(P,q,T)$
with $qT\ge2P$, around
$\Eins$ it pays on $\sigma_T$ at least $2(P-q)$ in case (i) with $\gamma\le1$, and at least $(5/2-\sqrt2)(P-q)$ in
case (ii) with $\gamma=1$ and $\gamma'=1+1/\sqrt2$.
\end{suppproposition}

\begin{IEEEproof}
In (a) and (c) fix a realization of the coins. Let $s\in\{0,\dots,T-1\}\cup\{\infty\}$ be the first slot at which
$\mathcal A$ buys a lease on $\sigma_T$, with $s=\infty$ if it buys none.

\emph{Runs on the family.} For every $L$, the run on $\sigma_L$ agrees with the run on $\sigma_T$ through slot $L-1$:
the two demands agree on the slots before $L$, the public data and the coins are the same, no reclaim is observed, and
lenders sell. Hence on $\sigma_L$, if $s<L$, the requests of slots $0,\dots,s-1$ find no lease and fall back, and the
lease bought at $s$ costs $P$; if $s\ge L$, no request finds a lease. As every cost is nonnegative,
\begin{equation}\label{eq:s-tradeoff-runs}
\ALG_{\mathcal A}(\sigma_L)\ge\phi_L(s),\qquad\phi_L(u):=qu+P\ \text{ if }u<L,\qquad\phi_L(u):=qL\ \text{ if }u\ge L,
\end{equation}
with $u=\infty$ in the second case. Since $\OPT(\sigma_L,\omega)\le q|\sigma_L|=qL$, \eqref{eq:s-tradeoff-robust}
implies $\ALG_{\mathcal A}(\sigma_L)\le\hat rqL+\Afund$; parts (a) and (b) use it only in this form.

(a) If $s<T$, \eqref{eq:s-tradeoff-runs} and this form at $L=s+1\le T$ give $qs+P\le\hat rq(s+1)+\Afund$, that is,
$(\hat r-1)qs\ge P-\Afund-\hat rq$. With $qs\ge0$ and \eqref{eq:s-tradeoff-runs} at $L=T$,
$\ALG_{\mathcal A}(\sigma_T)\ge qs+P\ge P+(P-\Afund-\hat rq)^+/(\hat r-1)$. If $s=\infty$, then
$\ALG_{\mathcal A}(\sigma_T)\ge qT\ge\hat rP/(\hat r-1)=P+P/(\hat r-1)$, which is at least the same bound. For
$\Afund=0$, the bound is at least $P+(P-\hat rq)/(\hat r-1)=\hat r(P-q)/(\hat r-1)$, and $\ALG_{\Eins}(\sigma_T)=P$;
the last claim holds since $\hat rq/((\hat r-1)P)\le\varepsilon$ under its condition. (If $\hat r\le1$ and
$P>q+\Afund$, the same step gives $P\le q+\Afund$ for every $s<T$, a contradiction; then $\mathcal A$ buys no lease on
$\sigma_T$ and pays $qT$.)

(b) Now $s$ is random; let $\pi_u:=\Pr[s=u]$ for $u\in\{0,\dots,T-1,\infty\}$. By~\eqref{eq:s-tradeoff-runs} for
every realization, $\Exp[\ALG_{\mathcal A}(\sigma_L)]\ge\sum_u\pi_u\phi_L(u)$, so $\sum_u\pi_u\phi_L(u)\le\hat
rqL+\Afund$ for every $L$. Put $\vartheta:=P/(P-q)>1$, let $M$ be the largest integer with $\vartheta^M\le\hat
r/(\hat r-1)$, and give the lengths $L=1,\dots,M$ the weights $\nu_L:=\vartheta^{M-L}q/(P-q)$, with $\nu_L:=0$ for $L>M$ and tails
$\bar\nu_k:=\sum_{L=k}^M\nu_L$, so $\bar\nu_k=\vartheta^{M-k+1}-1$ for $1\le k\le M+1$, a geometric sum since
$\vartheta-1=q/(P-q)$, and $\bar\nu_k=0$ for $k>M$.
As $\ln\vartheta\ge q/P$ and $\ln(1+x)<x$ for $x>0$, $M\le(P/q)\ln(\hat r/(\hat r-1))<(P/q)/(\hat r-1)\le T-P/q<T-1$.
For $u\in\{0,\dots,T-1,\infty\}$ put $\bar\phi(u):=\phi_T(u)+\sum_{L=1}^M\nu_L\phi_L(u)$. For $u\le T-2$, the
difference $\phi_L(u+1)-\phi_L(u)$ is $q$ for $L>u+1$, $q-P$ for $L=u+1$ and $0$ for $L\le u$, so
\[
\bar\phi(u+1)-\bar\phi(u)=q\,(1+\bar\nu_{u+2})-(P-q)\,\nu_{u+1},
\]
which is $q\vartheta^{M-u-1}-q\vartheta^{M-u-1}=0$ for $u<M$ and $q$ for $u\ge M$. Hence $\bar\phi(u)=\bar\phi(0)=
P(1+\bar\nu_1)=P\vartheta^M$ for $u\le M$, $\bar\phi$ is nondecreasing on $\{M,\dots,T-1\}$, and
$\bar\phi(\infty)\ge qT\ge\hat rP/(\hat r-1)\ge P\vartheta^M$; so $\sum_u\pi_u\bar\phi(u)\ge P\vartheta^M$. With
$\sum_L\nu_L=\bar\nu_1=\vartheta^M-1$ and $\sum_LL\nu_L=\sum_{k=1}^M\bar\nu_k=\frac{\vartheta}{\vartheta-1}
(\vartheta^M-1)-M=\frac Pq(\vartheta^M-1)-M$,
\[
\begin{split}
\Exp[\ALG_{\mathcal A}(\sigma_T)]&\ge\sum_u\pi_u\phi_T(u)=\sum_u\pi_u\bar\phi(u)-\sum_{L=1}^M\nu_L\sum_u\pi_u\phi_L(u)
\ge P\vartheta^M-\sum_{L=1}^M\nu_L\bigl(\hat rqL+\Afund\bigr)\\
&=\hat rP-(\hat r-1)P\vartheta^M+\hat rqM-\Afund(\vartheta^M-1)\ge\hat rqM-\frac{\Afund}{\hat r-1},
\end{split}
\]
the last step by $\vartheta^M\le\hat r/(\hat r-1)$. Finally $M\ge\ln(\hat r/(\hat r-1))/\ln\vartheta-1$ and
$\ln\vartheta=\ln(1+q/(P-q))\le q/(P-q)$, so $qM\ge(P-q)\ln(\hat r/(\hat r-1))-q$, which gives (b).

(c) The algorithm is online, since whether the client is active at slot $s^\ast$ is revealed at $s^\ast$. As
$qT\ge P+P/(\hat r-1)$ and $P>q$, $s^\ast\le P/((\hat r-1)q)+1<T$. On $\sigma_L$ with $L\le s^\ast$ it buys nothing
and pays $qL\le rqL$. On $\sigma_L$ with $L>s^\ast$ it pays $qs^\ast+P$, while the right side
of~\eqref{eq:s-tradeoff-robust} is nondecreasing in $L$; at $L=s^\ast+1$ it equals $\hat rq(s^\ast+1)+\Afund\ge
qs^\ast+P$ if $q(s^\ast+1)\le P$, by the choice of $s^\ast$, and it is at least $q(s^\ast+1)+P>qs^\ast+P$ otherwise,
by $r,r'\ge1$. On $\sigma_T$ it pays $qs^\ast+P\le P+(P-\Afund-\hat rq)^+/(\hat r-1)+q$.

(d) A sound test has $\epsilon\equiv0$ in the proof of Theorem~\ref{thm:envelope}, whose bounds hold for every
realization of the coins. (i) With $S=\FB$, $W_S\equiv0$ and $\CS(T)=q|\sigma|$. Without an abort,
Theorem~\ref{thm:envelope}(a) gives $\ALG\le\gamma q|\sigma|+B(T)$; with an abort at $t_a$, the first bound
of~\eqref{eq:s-guard-g2b} gives $\ALG\le q|\sigma|+(\gamma-1)\CS(t_a-1)+B(t_a-1)\le\max\{1,\gamma\}q|\sigma|+B(T)$,
as $\CS(t_a-1)\le q|\sigma|$ and $B$ is nondecreasing. (ii) Theorem~\ref{thm:envelope}(b) and
Proposition~\ref{prop:s-guard-comb}(ii) with $X=\FB$ and $Y=\PD$ give $\ALG\le(1+\gamma)\cgp q|\sigma|+B(T)$. In both
cases $B(T)\le\LBprime(T)\le\OPTsw$ for every $\omega$ by Lemma~\ref{lem:onlinelb}(b), or $B(T)\le\kappa\Bon(T)\le
\kappa\OPTsw$ by Lemma~\ref{lem:s-guard-bon}. $J$ is an instance of the multi-site core, so (a) applies around
$\Eins$, with $\hat r=2$ in case (i) for $\gamma\le1$, and with $\hat r=1+2(3+2\sqrt2)=7+4\sqrt2$ in case (ii) at
$\gamma=1$ and $\gamma'=1+1/\sqrt2$, where $\hat r/(\hat r-1)=1+1/(6+4\sqrt2)=5/2-\sqrt2$. Both have $\hat r/(\hat
r-1)\le2$, so $qT\ge2P$ meets the condition on $T$.
\end{IEEEproof}

\textit{Consistency of guards.} With $\Afund=0$, the guarantee~\eqref{eq:s-tradeoff-robust} costs a factor
$(r+r')/(r+r'-1)$ against the inner policy that insures up front, and for $r,r'\ge1$ part (c) shows that $J$ forces no
more. So, for $\hat r>1$, no guard, a rule $G$ that turns every inner policy $E$ into an online algorithm $G(E)$, can meet
\eqref{eq:s-tradeoff-robust} with $\Afund=0$ around $\Eins$ on every $J(P,q,T)$ for every realization of its coins and
also be consistent with every inner policy in the sense $\Exp[\ALG_{G(E)}]\le c\,\Exp[\ALG_E]+d$, with constants
$c<(r+r')/(r+r'-1)$ and $d$: on $J(P,q,T)$ with $qT\ge\hat rP/(\hat r-1)$, part (a) gives $\hat r(P-q)/(\hat
r-1)\le cP+d$ for every $P>q$, which fails for large $P/q$. The form
$r=r'=1$ is that of the additive bound that Theorem~\ref{thm:additive} gives in the full model at $\gamma=1$ when $S$
follows $\FB$, and a guard with it on every $J(P,q,T)$ is at best $2$-consistent. The envelope's form at Sublet's parameters, case (ii) of (d), forces only
$5/2-\sqrt2\approx1.086$, and part (c) attains this factor on $J$, up to $q$, by delaying the purchase. Both forms hold
pathwise, so part (a) applies to Algorithm~1 although $\PD$ draws coins. For a guarantee that holds only in expectation,
part (b) gives the weaker lower bound $\hat r\ln(\hat r/(\hat r-1))$ in the limit, $2\ln2\approx1.386$ at $\hat r=2$
and about $1.042$ at $\hat r=7+4\sqrt2$; whether it is attained on $J$ is not shown here.

\textit{Ski rental.} $J$ is ski rental: renting is the fallback at $q$ per active slot and buying is the lease at
$P$. Every $r'$-robust algorithm in the sense of Wei and Zhang~\cite{supp-wei2020optimal} meets~\eqref{eq:s-tradeoff-robust}
with $r=0$ and $\Afund=0$, and given the prediction that the demand is $\sigma_T$, which $\Eins$ follows, its consistency
is at least $\ALG(\sigma_T)/\OPT(\sigma_T)$. As $P/q\to\infty$, parts (a) and (b) then give a consistency of at least
$1+1/(r'-1)$ for deterministic and $r'\ln(1+1/(r'-1))$ for randomized algorithms, the values of their two ski-rental
trade-offs~\cite[Thms.~1.1 and~1.2]{supp-wei2020optimal}: with $\psi=1/(r'-1)$, a $(1+\psi)$-consistent deterministic
algorithm, $\psi\in(0,1)$, is at least $(1+1/\psi)$-robust, and an $r'$-robust randomized one has consistency at least
$r'\ln(1+1/(r'-1))$. The
term $r\,q|\sigma|$ enters only through $\hat r=r+r'$: on $J$ the binding demands are the short ones, where
$\OPT=q|\sigma|$, so a guarantee relative to the all-fallback bill weighs as much as one relative to the optimum.

\textit{A funded allowance.} The allowances of Corollary~\ref{cor:ratio} vanish before the first request
(Lemma~\ref{lem:s-guard-bon} and~\eqref{eq:sublet-lb}), so under each of the three tests and with
$S\in\{\FB,\PD,\Comb_{\gamma'}(\FB,\PD)\}$ the guard aborts an inner policy that buys before the first request
(Section~\ref{sec:s-guard-envelope}, after Proposition~\ref{prop:needed}). A funded allowance adds a constant
$\Afund\ge0$ fixed in advance: $\Bfund(t):=B(t)+\Afund$ for $t\ge0$ and $\Bfund(-1):=0$.

\begin{suppproposition}[Funded allowance]\label{prop:s-tradeoff-funded}
On the multi-site core, let $B$ be an allowance and $\Afund\ge0$ a constant fixed in advance.
(a) $\Bfund$ is an allowance. Theorem~\ref{thm:envelope} holds with $\Bfund$: for every inner policy, eager $S$,
$\gamma>0$, sound test and lender, pathwise, $\ALG\le\gamma\CS(T)+B(T)+\Afund$ without an abort and
$\ALG\le(1+\gamma)\CS(T)+B(T)+\Afund$ in every case. In the simulator, if $B$ is an online nondecreasing allowance, so
is $\Bfund$, and Theorem~\ref{thm:fullmodel}, which allows every such allowance, holds with $\Bfund$ in place of $B$.
(b) Under the hypotheses of Corollary~\ref{cor:ratio}, if $B\le\kappa\Bon$, then
$\Exp[\ALG]\le\bigl((1+\gamma)\cgp+\kappa\bigr)\min\{q|\sigma|,\alphaN\OPTeager\}+\Afund$, and if $B\le\LBprime$, the
same holds with $1$ for $\kappa$.
(c) The term $\Afund$ cannot be absorbed into the factor. Let $0<C\le\Afund$ and $q>0$, and take the instance of the
multi-site core with one site, one LLM, one client with routing cost $0$, fallback price $q$, one contract with $\tau=2$,
$H=0$ and lease price $C$, $T=N=2$, and the client active at slot $1$ only. For every $\gamma>0$,
$S\in\{\FB,\PD,\Comb_{\gamma'}(\FB,\PD)\}$, allowance $B\le\kappa\Bon$ or $B\le\LBprime$, and test T0g, T0 or T1, the
inner policy that buys $\lfloor\Afund/C\rfloor$ leases at slot $0$ and nothing else makes $\ALG\ge\Afund/2$, while
$q|\sigma|=q$ and $\OPTeager\le q$; so $\ALG>c\min\{q|\sigma|,\alphaN\OPTeager\}$ for every constant $c>0$ once
$q<\Afund/(2c)$.
(d) On $J(P,q,T)$, let Algorithm~1 without projection run around $\Eins$ with T0g, any eager $S$, any $\gamma>0$ and
the allowance $\Bfund$. It aborts if and only if $P>\gamma\CS(0)+B(0)+\Afund$, and then at slot $0$; otherwise
$\ALG(\sigma_L)=P=\ALG_{\Eins}(\sigma_L)$ for every $L$ and every lender. In particular it never aborts if
$\Afund\ge P$, and with $S=\FB$ an abort leaves $\ALG(\sigma_L)=qL$.
\end{suppproposition}

\begin{IEEEproof}
(a) $\Bfund$ is nonnegative, zero before slot $0$ and known at slot $t$ before the platform acts, since $\Afund$ is fixed
in advance; it is nondecreasing, since $B$ is and $\Bfund(0)=B(0)+\Afund\ge0=\Bfund(-1)$. These are the properties of an
allowance that the guard and the proofs of Theorems~\ref{thm:envelope} and~\ref{thm:fullmodel} use. With
$\Bfund(T)=B(T)+\Afund$, Theorem~\ref{thm:envelope} gives the two bounds.

(b) The proof of Corollary~\ref{cor:ratio} bounds $\ALG$ pathwise by $(1+\gamma)\CS(T)+\Bfund(t')$ with $t'=T-1$ or
$t'=t_a-1$, and $\Bfund(t')\le B(t')+\Afund\le\kappa\Lambda(T)+\Afund$, with $\Lambda=\Bon$, or $\Lambda=\LBprime$ and $1$
for $\kappa$. The constant $\Afund$ passes through the expectation, and the rest of that proof is unchanged.

(c) Slot $0$ has no request. So $\CS(0)=0$: $\FB$, $\PD$ and $\Comb_{\gamma'}(\FB,\PD)$ buy only when they process a
request (Section~\ref{sec:s-guard-envelope}, after Proposition~\ref{prop:needed}), and they charge no service at a slot
without requests. Also $B(0)=0$, as $\Bon(0)=\LBprime(0)=0$. With $k:=\lfloor\Afund/C\rfloor\ge1$, the list buys $k$
leases, which are inside their windows, and slot $0$ has no request, so T0g, T0 and T1 all give
$\ahat(0)=kC\le\Afund=\gamma\CS(0)+\Bfund(0)$. The purchases are executed, so $\ALG\ge kC\ge\Afund/2$, as $\lfloor
x\rfloor\ge x/2$ for $x\ge1$. The only request is at slot $1$, so $q|\sigma|=q$, and the plan that falls back on it
costs $q$, so $\OPTeager\le q$.

(d) Under T0g at slot $0$, $\Eins$'s list buys the lease, which is inside its window and serves the request of slot
$0$ at cost $0$, so $\ahat(0)=P$, and slot $0$ passes if and only if $P\le\gamma\CS(0)+\Bfund(0)$. If it passes, then by
induction every slot $t\ge1$ has the empty list, $\ALG(t-1)=P$, no rent and only requests served at cost $0$, so
$\ahat(t)=P\le\gamma\CS(0)+\Bfund(0)\le\gamma\CS(t)+\Bfund(t)$, as the curve $\CS$ and the allowance are
nondecreasing; no slot aborts, and $\ALG(\sigma_L)=P$. If slot $0$ fails, the guard aborts at $t_a=0$ and acts as in
Lemma~\ref{lem:safe}(b) with $X=S$ and $t=0$; with $S=\FB$ it buys nothing, holds nothing, and every request falls
back.
\end{IEEEproof}

On $J$, a funded allowance with $\Afund\ge P$ makes the guard consistent with $\Eins$, $\ALG=\ALG_{\Eins}$, at the
price of the additive term: on $\sigma_1$ the guard pays $P$ against $\OPT=q$. Part (a) of
Proposition~\ref{prop:s-tradeoff-bound} with this $\Afund$ allows exactly this, since its bound is $P$ once
$\Afund\ge P-\hat rq$. With $\gamma=1$, $S$ following $\FB$ at every slot and $B=\min\{U,\LBprime\}$, the additive
bound of Theorem~\ref{thm:additive}, whose proof applies Theorem~\ref{thm:s-fm-guard} to any allowance, becomes with
$\Bfund$ in place of $B$ the all-fallback bill plus $\min\{U(T),\OPTmin(\sigma)\}+\Afund$, under the same
conditions: $\Bfund(t_a-1)\le B(T)+\Afund$ also at $t_a=0$.

\providecommand{\ahat}{\hat a}
\providecommand{\rhs}{\mathrm{rhs}}
\providecommand{\capr}{\mathrm{cap}}
\providecommand{\Kz}{\mathrm{K0}}
\providecommand{\vsf}{\varphi_{\mathrm{sf}}}
\providecommand{\xlo}{\underline{x}}
\providecommand{\xhi}{\overline{x}}
\providecommand{\Bud}{\mathrm{Bud}}
\providecommand{\Lad}{\mathrm{Lad}}
\providecommand{\mumax}{\mu^{\max}}
\providecommand{\adm}{\mathrm{adm}}
\providecommand{\OPTmin}{\mathrm{OPT}_{\min}}

\subsection{The Full Model in Exact Arithmetic}
\label{sec:s-fm}

This subsection defines the full model of Section~\ref{sec:model} and Supplement~\ref{sec:s-model} as a mathematical
object and proves for it, in exact arithmetic, Theorem~\ref{thm:additive} of Section~\ref{sec:sublet}, restated in
Section~\ref{sec:s-fm-bound}, with the results it rests on: the soundness of test T0g (Lemma~\ref{lem:s-fm-t0g}), the
per-group lower bound (Lemma~\ref{lem:s-fm-lb}, part (c) of Lemma~\ref{lem:onlinelb}), the guard's bound
(Theorem~\ref{thm:s-fm-guard}), no abort while the safe expert follows all-fallback
(Proposition~\ref{prop:s-fm-noabort}), and projection (Definition~\ref{def:s-fm-proj}, Lemmas~\ref{lem:s-fm-coremode}
and~\ref{lem:s-fm-proj}). The subsection is self-contained: Definitions~\ref{def:s-fm-model}
and~\ref{def:s-fm-guard} state the model, test T0g and Algorithm~1 in full, and each proof rests only on them, on the
other results of this subsection and on results of the main text and of Sections~\ref{sec:s-guard-core}
to~\ref{sec:s-guard-envelope}. Table~\ref{tab:s-map-results} gives the exact form here of each simulator statement of
Section~\ref{sec:s-guard-full}, which proves them by reference to the results here, and Supplement~\ref{sec:s-v} gives the code-level
differences (integer minutes, millisecond load times, the LP solver, two tolerances, double precision), on which
nothing here depends.

\subsubsection{The Model}
\label{sec:s-fm-model}

\begin{suppdefinition}[The full model]\label{def:s-fm-model}
An instance consists of the public data (i)--(iv) and of the demand. A run is determined by the instance, the lender
(v), the platform's policy (x), its coins and the routing rule (viii), by the following rules.
\begin{enumerate}
\renewcommand{\theenumi}{\roman{enumi}}\renewcommand{\labelenumi}{(\theenumi)}
\item\label{s-fm:time} \emph{Time.} Integers $T\ge1$ and $\vsf\ge1$ and a length $\Delta_f>0$ in minutes;
$\Delta_s:=\vsf\Delta_f$. Slot $t\in\{0,\dots,T-1\}$ covers the minutes $[t\Delta_s,(t+1)\Delta_s)$ and holds the
routing intervals $f=t\vsf,\dots,f_t:=(t+1)\vsf-1$; interval $f$ covers $[f\Delta_f,(f+1)\Delta_f)$.
\item\label{s-fm:sites} \emph{Sites and contracts.} A finite set $\Lset$ of sites. Site $\ell$ has a capacity $\bar
u_\ell\in\mathbb Z_{\ge0}\cup\{\infty\}$ in GPUs and a nonempty menu $\mathcal K_\ell$ of contracts, each
$k\in\mathcal K_\ell$ at a price $a_{\ell k}\in(0,\infty)$ per GPU-hour. A contract $k$ has a minimum billed term
$\taupay_k\ge0$ in minutes and is protected or revocable; a revocable contract has a guaranteed period
$\tau_k\in\mathbb Z_{\ge1}$ in slots, a notice $H_k\ge0$ in minutes and the guaranteed window $D_k:=\tau_k\Delta_s+H_k$
in minutes. A site whose menu holds only protected contracts is a protected site.
\item\label{s-fm:llms} \emph{LLMs and replicas.} A finite set $\Jset$ of LLMs. LLM $j$ has $g_j\in\mathbb Z_{\ge1}$
GPUs per replica, a fallback price $q_j\ge0$ per replica-load-hour, stranding coefficients $\mu^{\mathrm{kv}}_j,
\mu^{\mathrm{fl}}_j,\mu^{\mathrm{fb}}_j,\pi_j\ge0$ and a drain time $T^{\mathrm{dr}}_j\ge0$; $W^{\mathrm{fb}}\ge0$ is the fallback
warm-up in minutes. Each pair $(j,\ell)$ has a load time $\lambda_{j\ell}\ge0$ in minutes, with
$\Theta_{j\ell}:=\lceil\lambda_{j\ell}/\Delta_f\rceil$, and a load charge $\beta_{j\ell}\ge0$. Replicas are either
capacitated, a warm replica serving at most its admission in replica loads, or uncapacitated.
\item\label{s-fm:clients} \emph{Clients and demand.} A finite set of clients, known in advance; client $c$ requests LLM
$j_c$ and has routing costs $\delta_{c\ell}\in[0,\infty]$ per replica-load-hour. The arc $(c,\ell)$ is usable if
$\delta_{c\ell}<q_{j_c}$. The demand $\sigma=(d_c(f))$, with $d_c(f)\in[0,\infty)$ in replica loads and $d_c(-1):=0$,
is oblivious: fixed in advance and revealed slot by slot by (\ref{s-fm:info}).
\item\label{s-fm:lender} \emph{Lender.} At the start of each slot $t$, before the platform observes, the lender chooses
(a) the sites $\ell$ with $t\in R_\ell$, never a protected site, and (b) a set of the platform's leases that end without
notice at minute $t\Delta_s$. Its choices may depend on its own coins and on the whole history through slot $t-1$
(adaptive) or be fixed in advance (oblivious). A lease $L$ of a revocable contract $k$ bought at slot $s_L$ at site
$\ell$ is announced at the first slot $r\ge s_L+\tau_k$ with $r\in R_\ell$ at which it is still held, and its death
minute is then $r\Delta_s+H_k$ (per-site coupling and notice after commitment); a protected lease is never announced.
The lender's sale rule, \emph{sell} or \emph{refuse}, is fixed for the run and acts through (\ref{s-fm:act}). A lender
that ends no lease without notice is contract-compliant, and its announcement sets $\omega=(R_\ell)_\ell$ form a
schedule: a family of subsets of $\{0,\dots,T-1\}$, empty at protected sites.
\item\label{s-fm:act} \emph{Actions.} At slot $t$ the platform issues a finite list of actions, applied in list order at
minute $t\Delta_s$. Each action names only objects that exist at its position in the list: leases alive in interval
$t\vsf$ and leases created earlier in the list, in both cases not released earlier in the list, and replicas on such
leases that were created before slot $t$ or earlier in the list and were unloaded neither before slot $t$ nor earlier in
the list (lists are well formed).
Buy$(\ell,k,j,n,v)$, with $k\in\mathcal K_\ell$, an integer $n\ge1$ and $v\in[0,1]$, is refused if the GPUs of the
platform's leases at $\ell$ alive in interval $t\vsf$, less those that the list released and plus those that its
accepted purchases bought earlier, plus $ng_j$, exceed $\bar u_\ell$, or if the sale rule is refuse and $t\in R_\ell$.
Otherwise it creates a lease $L$ of $u_L:=ng_j$ GPUs at $\ell$ under $k$ with start slot $s_L:=t$ and $n$ replicas of
$j$ on $L$, each with admission $v$. A refused purchase creates nothing and costs nothing.
Release$(L)$ ends $L$ at minute $t\Delta_s$.
Load$(L,j)$ is accepted if the replicas that exist on $L$ at its position in the list, those created earlier in the
list included and those unloaded earlier excluded, leave at least $g_j$ of its $u_L$ GPUs free; it then creates a
replica of $j$ on $L$ with admission $1$, and otherwise creates nothing.
Unload$(\iota)$ ends the replica $\iota$ at minute $t\Delta_s$.
Drain$(\iota,m)$ with $m\ge t\Delta_s$ and SetAdmission$(\iota,v)$ with $v\in[0,1]$ change admissions by
(\ref{s-fm:life}). In routing interval $f$ the platform may issue Drain$(\iota,m)$ with $m\ge f\Delta_f$ and
SetAdmission$(\iota,v)$ on replicas that exist, and on nothing else.
\item\label{s-fm:life} \emph{Lease life, billing and replicas.} The end minute of a lease $L$ is the least of its death
minute, if it is announced, its release minute, the minute of its end without notice and $T\Delta_s$; $L$ is alive in
interval $f$ iff $s_L\Delta_s\le f\Delta_f$ and $(f+1)\Delta_f$ is at most its end minute. $L$ is charged
$u_La_{\ell k}\taupay_k/60$ at slot $s_L$, and the rent $u_La_{\ell k}\Delta_f/60$ for each interval $f$ in which it
is alive with $f\Delta_f\ge s_L\Delta_s+\taupay_k$, booked at slot $\lfloor f/\vsf\rfloor$. A replica $\iota$ of LLM $j$
created at slot $t_\iota$ on a lease $L$ at site $\ell$ is charged $\beta_{j\ell}$ at $t_\iota$. It exists in the
intervals $f\ge t_\iota\vsf$ in which $L$ is alive and that precede the first interval of the slot of its unload, if
any; it is warm in $f$ iff it exists in $f$ and $f\ge t_\iota\vsf+\Theta_{j\ell}$. Its admission $\adm_\iota(f)\in[0,1]$
is the value of the last change that has taken effect by interval $f$, changes that take effect in the same interval
counting in the order of their issue: the initial admission takes effect at $t_\iota\vsf$; a SetAdmission issued at
slot $t$, or at interval $f'$, takes effect at $t\vsf$, or at $f'+1$; a Drain$(\iota,m)$ issued at slot $t$, or at
interval $f'$, sets $0$ from the first interval $f''\ge t\vsf$, or $f''\ge f'+1$, with $f''\Delta_f\ge m$, and cancels
every Drain of $\iota$ issued earlier that has not taken effect at its issue. The admitting capacity is
$\capr_\iota(f):=\adm_\iota(f)$ if $\iota$ is warm in $f$ and $0$ otherwise, and $\capr_{j\ell}(f)$ is the sum of
$\capr_\iota(f)$ over the replicas of $j$ on leases at $\ell$.
\item\label{s-fm:route} \emph{Routing.} In each interval $f$ and for each LLM $j$, the routed loads $x_{c\ell}(f)$ of
the clients of $j$ form an optimal solution of the linear program
\begin{equation}\label{eq:s-fm-lp}
\min\sum_{c:\,j_c=j}\sum_\ell(\delta_{c\ell}-q_j)\,x_{c\ell}\quad\text{s.t.}\quad\sum_\ell x_{c\ell}\le d_c(f),\quad
\sum_{c:\,j_c=j}x_{c\ell}\le\capr_{j\ell}(f),\quad x\ge0,
\end{equation}
with $x_{c\ell}=0$ unless $(c,\ell)$ is usable and $\capr_{j\ell}(f)>0$; with uncapacitated replicas the capacity
rows are dropped. The program is feasible ($x=0$) and bounded, so it has optimal solutions; a routing rule, a function
of the history and of the program, picks one. The fallback load is $b_c(f):=d_c(f)-x_c(f)$, with
$x_c(f):=\sum_\ell x_{c\ell}(f)$, and $x(-1):=0$.
\item\label{s-fm:cost} \emph{Costs.} $\mathrm{cost}(t)$ is the sum of the charges that (\ref{s-fm:life}) books at slot
$t$ and, over the intervals $f$ of $t$, of the routing and fallback cost $\frac{\Delta_f}{60}\sum_c\bigl(\sum_\ell
\delta_{c\ell}x_{c\ell}(f)+q_{j_c}b_c(f)\bigr)$ and of the stranding charge~\eqref{eq:s-strand-charge} of every client,
with the moved and stranded loads~\eqref{eq:s-moved} of the routing and the lead time $h_j(f)\in[0,\infty]$ of
Section~\ref{sec:s-stranding}, which is $\infty$ when no replica of $j$ has $\capr_\iota(f)<\capr_\iota(f-1)$.
$\ALG(t):=\sum_{u\le t}\mathrm{cost}(u)$, with $\ALG(-1):=0$, $\ALG(T):=\ALG(T-1)$ and $\ALG:=\ALG(T)$.
$Q(t):=\frac{\Delta_f}{60}\sum_cq_{j_c}\sum_fd_c(f)$, the inner sum over the intervals of slot $t$, is the slot's
all-fallback cost, and $\sum_tQ(t)$ is the all-fallback bill.
\item\label{s-fm:info} \emph{Information and policies.} The public data are (\ref{s-fm:time})--(\ref{s-fm:clients})
without the demand, together with the information model. At slot $t$, after the lender's choices of slot $t$, the
platform observes $o_t$: the demands of the intervals of slot $t$; its leases alive in interval $t\vsf$, each with its
site, contract, GPUs, start slot and, if announced, its death minute, and the replicas on them with their LLM, creation
slot, admission in force at $t\vsf$ and pending drain; the leases that ended at a minute at most $t\Delta_s$ and were
not reported before, with end minute and cause; for each action of the list of slot $t-1$, whether it was accepted, the
reason of a refusal and the identifiers of the objects it created; the routed and fallback loads of slot $t-1$; and
$\ALG(t-1)$. Under public reclaim information it also observes, for every site, whether $t\in R_\ell$. In routing
interval $f$ it observes the routed loads, admitting capacities and fallback loads of $f$, and in the first interval of
a slot the outcomes of that slot's list. A policy has parameters fixed before the run, among them whether it acts in
routing intervals, and coins, drawn independently of the demand; it maps the public data, its parameters, its coins
and its observations so far to a well-formed list at each slot and, if it acts in routing intervals, to drains and
admission changes at each routing interval; a policy that does not act in routing intervals issues no action there.
It is deterministic given its coins.
\item\label{s-fm:plans} \emph{Plans and benchmarks.} Fix a schedule $\omega$. A plan for $\omega$ is a finite set of
leases, each with a site, a contract of the site's menu, a start slot, a release slot or none and a number of GPUs,
whose deaths $\omega$ determines by (\ref{s-fm:lender}), together with replicas, each with an LLM, a creation slot in
whose first interval its lease is alive, an end and admissions in $[0,1]$; it obeys (\ref{s-fm:life}) and the GPU rule
that in every interval the replicas that exist on a lease use at most its GPUs, $g_j$ each, and it is subject to no site
capacity and no refusal. A routing for the plan is a family $x_{c\ell}(f)$ with (R-i) $x\ge0$ and $\sum_\ell
x_{c\ell}(f)\le d_c(f)$; (R-ii) $x_{c\ell}(f)=0$ unless $(c,\ell)$ is usable; and (R-iii) with capacitated replicas
$\sum_{c:\,j_c=j}x_{c\ell}(f)\le\capr_{j\ell}(f)$, and with uncapacitated replicas $x_{c\ell}(f)=0$ whenever
$\capr_{j_c\ell}(f)=0$. Its ledger is the sum of the charges of (\ref{s-fm:life}) and (\ref{s-fm:cost}) with any
fallback loads $b_c(f)\ge d_c(f)-\sum_\ell x_{c\ell}(f)$ and any nonnegative stranding charges. $\OPT(\sigma,\omega)$
is the infimum of the ledger over the plans for $\omega$ and their routings, and $\OPTmin(\sigma):=\min_\omega
\OPT(\sigma,\omega)$, the minimum over the finitely many schedules.
\end{enumerate}
\end{suppdefinition}

Against a contract-compliant lender, a run's accepted leases, with
its replicas that exist in some interval, and its routing form a plan for the realized schedule $\omega$ with a routing
that meets (R-i)--(R-iii), since an optimal solution of~\eqref{eq:s-fm-lp} is feasible for them and site capacities and
refusals only restrict plans; its ledger is at most $\ALG$, the replicas left out adding only their load charges. So
$\OPT(\sigma,\omega)\le\ALG$ for that $\omega$, and $\OPTmin(\sigma)\le\OPT(\sigma,\omega)$ for every $\omega$.
Below, an item number without a definition's number, such as (\ref{s-fm:act}), refers to
Definition~\ref{def:s-fm-model}.

\begin{suppdefinition}[Algorithm~1 in the full model]\label{def:s-fm-guard}
Fix an instance, an inner policy $E$, $\gamma>0$, a safe expert $S$, an allowance $B$, a wind-down rule and the sale
rule given to the guard. The coins are $E$'s and $S$'s, $\xi_E$ and $\xi_S$, drawn independently of the demand; they may
be equal, and $E$ may read $\xi_S$, as the coin convention of Section~\ref{sec:s-guard-envelope} allows.
\begin{enumerate}
\renewcommand{\theenumi}{\roman{enumi}}\renewcommand{\labelenumi}{(\theenumi)}
\item\label{s-fm:safe} \emph{Safe expert.} At every slot $t$, $S$ follows $\FB$ or $\PD$ and has a finite live set of
columns, each a lease type $(\ell,j,k)$ of one replica with a start slot and a price, and an accounted cost
$\CS(t)\ge0$, nondecreasing, with $\CS(-1)=0$ and $\CS(T):=\CS(T-1)$. At every slot before the abort, if there is
one, its mode, live set and $\CS(t)$ are functions of the public data, its parameters, the demands through slot $t$
and $\xi_S$ only; from the abort on they may also depend on the outcomes of the purchases that the guard makes for it.
While $S$ follows $\FB$ at $t$, its live set is empty, it buys nothing and $\CS(t)-\CS(t-1)=Q(t)$. $W_S(t)$ is the
price of its live columns bought before $t$. The doubling combination $\Comb_{\gamma'}(\FB,\PD)$ of
Proposition~\ref{prop:s-guard-comb} (Section~\ref{sec:s-guard-core}) has these properties for every accounting of $\PD$ with nonnegative increments that has
the same dependence: its increments are nonnegative, its switches depend only on the two curves, and it adds $\FB$'s
increment $Q(t)$ while it follows $\FB$ and at a switch to $\FB$, whose live set is empty.
\item\label{s-fm:allow} \emph{Allowance.} $B(t)\ge0$ is nondecreasing, with $B(-1)=0$ and $B(T):=B(T-1)$, and is a
function of the public data, the parameters and the observations $o_0,\dots,o_t$.
\item\label{s-fm:test} \emph{Test.} Test T0g evaluates a list $Y$ of actions proposed at slot $t$, which
Definition~\ref{def:s-fm-model}(\ref{s-fm:act}) would apply in list order at minute $t\Delta_s$. It reads the public
data, the guard's sale rule, whether the inner policy acts in routing intervals (a parameter of it, by
(\ref{s-fm:info})), $o_t$, $Y$ and T0g's state: its form, which includes the sale rule under which it counts purchases, and the evaluation that the guard
committed at slot $t-1$. Every rule that it reads is one of Definition~\ref{def:s-fm-model}; $x_c(f)$ is that of
(\ref{s-fm:route}), $z_{c\ell}(f):=x_{c\ell}(f)/d_c(f)$ ($0$ if $d_c(f)=0$), $\bar z_c(f):=\sum_\ell z_{c\ell}(f)$ and
$\hat d_c(f):=\min\{d_c(f-1),d_c(f)\}$, the moved and stranded loads $\dmv_c(f)$ and $\dst_c(f)$ are those
of~\eqref{eq:s-moved}, and
\[
\mumax_j:=\mu^{\mathrm{kv}}_j+\mu^{\mathrm{fl}}_j[T^{\mathrm{dr}}_j>0]+\mu^{\mathrm{fb}}_j+\pi_jW^{\mathrm{fb}}.
\]
By~\eqref{eq:s-strand-charge}, whose $\mu^{\mathrm{fl}}$ term is $0$ where $T^{\mathrm{dr}}_j=0$, and since
$\dst_c(f)\le\dmv_c(f)$, a unit of moved load of LLM $j$ costs at most $\mumax_j$ at any lead time, and only
$\mu^{\mathrm{kv}}_j+\mu^{\mathrm{fb}}_j$ when no replica of $j$ loses capacity at $f$.

\emph{Value.} T0g's value, its bound on the platform's cost through slot $t$ if $Y$ is executed
(Lemma~\ref{lem:s-fm-t0g}), is
\begin{equation}\label{eq:s-fm-t0g}
\ahat_Y(t):=\ALG(t-1)+p_Y(t)+\rent_Y(t)+G_Y(t)+\Sigma_Y(t),
\end{equation}
with $\ALG(t-1)$ from $o_t$. $p_Y(t)$ is the price of $Y$'s purchases and Loads: for each purchase, the billed term
$u_La_{\ell k}\taupay_k/60$ of the lease $L$ of $u_L=ng_j$ GPUs that it would create, plus $\beta_{j\ell}$ per replica
that a purchase or Load of $Y$ would create, where a Load onto a lease that the same list buys is priced at the
largest $\beta_{j\ell}$ over the sites of the list's earlier purchases. $\rent_Y(t)$ charges each lease $L$ held
after $Y$ (the leases of $o_t$ and those that $Y$'s purchases would create, less those that $Y$ releases), of contract $k$ at
site $\ell$, its rent $u_La_{\ell k}/60$ per minute for the minutes of slot $t$ between the end
$s_L\Delta_s+\taupay_k$ of its billed term and its death minute, if it is announced. The bound on the slot's routing
and fallback is $G_Y(t):=\sum_fG_Y(f)\Delta_f/60$, and that on its stranding is $\Sigma_Y(t):=\sum_f\Sigma_Y(f)$, both
sums over the intervals $f$ of slot $t$; they rest on the following bounds on the replicas' admitting capacities.

\emph{Counted actions and capacity bounds.} T0g counts a Load of $Y$ if Definition~\ref{def:s-fm-model}(\ref{s-fm:act})
accepts it, which it decides from $o_t$ and the earlier actions of $Y$. A purchase of $Y$ at site $\ell$ is uncertain if
T0g counts under the refusing sale rule, $\ell$ is not protected, and either $t\in R_\ell$ or the reclaim information is
not public; T0g counts every other purchase that the capacity rule of Definition~\ref{def:s-fm-model}(\ref{s-fm:act})
accepts, which it repeats in list order from the GPUs
of the leases of $o_t$ at $\ell$, less those that $Y$'s earlier releases end and plus those of $Y$'s earlier purchases
at $\ell$ that the rule accepts. T0g counts under the guard's sale rule, and under the refusing rule from the slot at
which an online check finds a counted purchase refused for the sale rule. The replicas that exist after $Y$ are the
replicas of $o_t$ that $Y$ does not unload, on leases that it does not release, and those that $Y$'s purchases and
Loads would create, except a Load onto a lease that a later release of $Y$ ends. For each of them and every interval $f$ of
$t$, T0g computes $\mathrm{lo}(f)\le\mathrm{hi}(f)$, bounds on its admitting capacity $\capr_\iota(f)$: both are its
admission in force at $f$ by (\ref{s-fm:life}), from the admission in force at $t\vsf$ and the pending drain in $o_t$,
or the initial admission of a new replica, followed by $Y$'s admission changes and drains in list order, if the
replica is warm at $f$ by (\ref{s-fm:life}) and its lease is alive in $f$, and $0$ otherwise; a lease not announced by
$t$ counts as alive in every interval of $t$, and an announced lease in the intervals that end by its death minute. A
replica is counted, with $\mathrm{lo}=\mathrm{hi}$, unless a purchase or Load that T0g does not count creates it, in
which case $\mathrm{lo}:=0$, or an action makes its admission unknown, in which case $\mathrm{lo}:=0$ and
$\mathrm{hi}:=1$. Per LLM $j$ and site $\ell$, $\capr^{\mathrm s}_{j\ell}(f)$ sums $\mathrm{lo}(f)$ over the replicas
of $j$ at $\ell$ on leases surely alive in $f$ (protected; inside the guaranteed window, $(f+1)\Delta_f\le
s_L\Delta_s+D_k$; or announced with death minute at least $(f+1)\Delta_f$), the leases bought at $t$ included;
$\capr^{\mathrm{lo}}_{j\ell}(f)$ sums $\mathrm{lo}(f)$ over all replicas of $j$ at $\ell$; and
$\capr^{\mathrm{hi}}_{j\ell}(f)$ sums $\mathrm{hi}(f)$, whose support $\mathcal
S^{\mathrm{hi}}_j(f):=\{\ell:\capr^{\mathrm{hi}}_{j\ell}(f)>0\}$ contains every site at which LLM $j$ can admit load
at $f$.

\emph{Routing and stranding bounds.} $G_Y(f)$ is the cost per hour of the greedy assignment that, per LLM $j$, takes
the usable arcs $(c,\ell)$ of the clients of $j$ with $\capr^{\mathrm s}_{j\ell}(f)>0$ in increasing $\delta_{c\ell}$
(ties by client, then site), each carrying the least of the client's residual demand and the site's residual capacity,
and sends the rest to fallback: $\sum\delta_{c\ell}x_{c\ell}+q_j\cdot(\text{unserved demand})$. With uncapacitated
replicas each client goes wholly to its cheapest such site. The stranding bound is
\begin{equation}\label{eq:s-fm-sigma}
\Sigma_Y(f):=\sum_c\Bigl[\bigl(\mu^{\mathrm{kv}}_j+\mu^{\mathrm{fl}}_j[T^{\mathrm{dr}}_j>0]\mathbf 1^{\downarrow}_j(f)\bigr)
\bar m_c(f)+\bigl(\mu^{\mathrm{fb}}_j+\pi_jW^{\mathrm{fb}}\mathbf 1^{\downarrow}_j(f)\bigr)\bigl(\bar m_c(f)-\xlo_c(f)\bigr)^+\Bigr],
\quad j=j_c,
\end{equation}
with $\bar m_c(f):=\min\{\hat d_c(f),\xhi_c(f-1)\}$, and $\mathbf 1^{\downarrow}_j(f):=1$ if some replica of $j$ has
$\mathrm{hi}(f-1)>\mathrm{lo}(f)$ (for the first interval of $t$: if $\mathcal S^{\mathrm{hi}}_j$ at the last interval
of $t-1$ is not empty), and $\mathbf 1^{\downarrow}_j(f):=0$ otherwise. The upper bound on $c$'s served load is
\begin{equation}\label{eq:s-fm-xhi}
\xhi_c(f):=\min\Bigl\{d_c(f),\Bigl(\sum_\ell\capr^{\mathrm{hi}}_{j\ell}(f)-\sum_{c'}\xlo_{c'}(f)\Bigr)^+\Bigr\},
\end{equation}
the first sum over $c$'s usable arcs and the second over the other clients $c'$ of $j$ whose usable arcs to sites of
$\mathcal S^{\mathrm{hi}}_j(f)$ all end at sites to which $c$ has a usable arc; with uncapacitated replicas,
$\xhi_c(f):=d_c(f)$ if $c$ has a usable arc to a site of $\mathcal S^{\mathrm{hi}}_j(f)$ and $0$ otherwise. So
$\xhi\ge0$. The lower bound is $\xlo_c(f):=0$ if $d_c(f)=0$; else $\xlo_c(f):=d_c(f)$ if (i) replicas are
uncapacitated and $c$ has a usable arc to a site with $\capr^{\mathrm{lo}}_{j\ell}(f)>0$, or (ii) $c$ has a usable arc
to a site with $\capr^{\mathrm{lo}}_{j\ell}(f)>0$, $\capr^{\mathrm{lo}}_j(f)=\capr^{\mathrm{hi}}_j(f)$, and the
assignment of every client to its cheapest site with $\capr^{\mathrm{lo}}>0$ fits $\capr^{\mathrm{lo}}$, so that $c$
is among the clients that this assignment serves; else (iii) $\xlo_c(f):=\min\{d_c(f),(\sum_\ell
\capr^{\mathrm{lo}}_{j\ell}(f)-\sum_{c'}d_{c'}(f))^+\}$, the first sum over $c$'s usable arcs and the second over
$c$'s competitors, the other clients $c'$ of $j$ with $d_{c'}(f)>0$ and a usable arc to a site $\ell\in\mathcal
S^{\mathrm{hi}}_j(f)$ to which $c$ has a usable arc with $\delta_{c'\ell}\le\delta_{c\ell}$. At the first interval of
$t$, every quantity at $f-1$ is the one that the evaluation of the list executed at $t-1$ computed and the guard
committed.

\emph{Forms.} T0g is in its robust form at every slot if the inner policy acts in routing intervals, and otherwise
from the slot at which an online check switches it to that form; before that slot it is in its bound form. A list's
evaluation is in the robust form if T0g is or if the list names a lease or replica created by the same list, and in
the bound form otherwise. The robust form sets
\begin{equation}\label{eq:s-fm-robust}
G_Y(t)+\Sigma_Y(t):=Q(t)+\sum_f\sum_c\hat d_c(f)\,[c\text{ has a usable arc}]\,\mumax_{j_c},
\end{equation}
the sum over the intervals $f$ of $t$, which needs none of the conditions C1--C3 below; like $\mumax_j$, it charges
$\mu^{\mathrm{fl}}_j$ only where $T^{\mathrm{dr}}_j>0$.

\emph{Commit and online checks.} The guard commits the evaluation of every list that it executes in mode E and at an
adaptive slot of the wind-down: the demand, $\capr^{\mathrm{hi}}$ and $\xlo$ of the slot's last interval, the counted
actions, and for each lease of $o_t$ that carries a counted replica the end minute of the last interval of slot $t$ in
which such a replica has $\mathrm{lo}>0$. After a list evaluated in the robust form the committed values are
$\xhi_c=d_c[c\text{ has a usable arc}]$ and $\xlo\equiv0$, with the support $\mathcal S^{\mathrm{hi}}_j$ of every LLM
equal to every site. At slot $t+1$, if the guard committed an evaluation at $t$, T0g compares the outcomes and the
ended leases of $o_{t+1}$ with it: a counted purchase refused for the sale rule starts the counting under the refusing
rule, and a counted purchase or Load refused for another reason, or a lease that ended before the minute that the
commit recorded for it, switches T0g to its robust form for the rest of the run.

\emph{Reserve and test.} With $f_t$ the last interval of slot $t$,
\begin{equation}\label{eq:s-fm-reserve}
R_Y(t):=\sum_c\mumax_{j_c}\xhi_c(f_t),
\end{equation}
with $\xhi_c(f_t):=d_c(f_t)[c\text{ has a usable arc}]$ in the robust form, so $R_Y(t)\ge0$; it bounds the stranding
of the first interval of slot $t+1$ for every list executed there that leaves no replica serving (proof of
Theorem~\ref{thm:s-fm-guard}). $\rhs(t):=\gamma\CS(t)+B(t)$, and $Y$ passes at $t$ iff $\ahat_Y(t)+R_Y(t)\le\rhs(t)$.
\item\label{s-fm:modeE} \emph{Mode E}, the initial mode. At slot $t$, $E$ computes $A_E(t)$ from $o_t$, whose outcomes
of slot $t-1$ are remapped by the remap of Definition~\ref{def:s-fm-proj} if slot $t-1$ was projected, and $S$ steps.
With projection the guard evaluates the lists of the ladder $\Lad(o_t,A_E(t))$ of Definition~\ref{def:s-fm-proj} in
order and executes the first that passes; without projection the ladder is $(A_E(t))$. It commits the executed list's
evaluation and sets $\Bud(t+1):=R_Y(t)$ for the executed list $Y$. The slot is projected if $Y$ is not the ladder's
first entry, and the guard then holds $Y$'s source map. If no list passes, the guard aborts: $t_a:=t$, $A_E(t)$ is
discarded and mode S starts at $t$. In the routing intervals of a slot executed as $A_E(t)$ the guard issues $E$'s
actions; after a projected slot it gives $E$, in the slot's first interval, the remapped outcomes of the executed list,
and issues only those of $E$'s drains and admission changes that name a replica existing after the executed list.
\item\label{s-fm:modeS} \emph{Mode S}, from $t_a$ on. The guard never reads $E$ and issues no routing-interval action.
At each slot $u\ge t_a$, $S$ steps; the platform buys at $t_a$ one lease of one replica at admission $1$ per live
column of $S$, and at each later slot $S$'s purchases ($\PD$'s opened columns while $S$ follows $\PD$, the copies at a
switch to $\PD$), each released at the end of its window in $\PD$'s accounting or of its billed term, whichever is
later; and it winds down the inner policy's leases $\mathcal H_u$ that it holds. The \emph{release} wind-down releases
$\mathcal H_{t_a}$ at $t_a$. The \emph{keep} wind-down releases each lease of $\mathcal H_u$ at the first slot at or after the end of its
billed term, at $t_a$ if that slot has passed. The \emph{adaptive} wind-down, at a slot $u$ at which T0g is in its bound
form and $S$ follows $\FB$, buys nothing and holds no lease of its own, evaluates the release lists of K1 (keep the
leases of $\mathcal H_u$ that pay no rent in slot $u$), K0 (keep none) and K2 (keep all), in this order, by
\[
\beta(K):=G_K(u)+\Sigma_K(u)+\rent_K(u)-Q(u)+R_K(u),
\]
a later candidate replacing the current one only if its $\beta$ is strictly smaller, executes the resulting $K^\ast$,
commits its evaluation and sets $\Bud(u+1):=R_{K^\ast}(u)$; at every other slot it releases $\mathcal H_u$, which is K0.
$\Bud(t_a)$ is $R(t_a-1)$, set at slot $t_a-1$, and $0$ if $t_a=0$.
\item\label{s-fm:cond} \emph{Conditions.} C1: the inner policy ($E$ with projection, the policy run inside without it)
does not act in routing intervals, so it issues no action there. C2: the guard's sale rule is the lender's. C3: no lease
ends inside a slot except at its announced death minute or by a release. C3 holds in every run of the model, since the
lender announces and ends leases without notice only at slot starts, by (\ref{s-fm:lender}), and releases take effect at
slot starts, by (\ref{s-fm:act}); C1 and C2 are assumptions.
\end{enumerate}
For a slot $t$ executed in mode E, $\ahat(t)$, $R(t)$ and $\Sigma(t)$ are the executed list's values and
$\epsilon(t):=\max\{0,\ALG(t)-\ahat(t)\}$; $R(-1):=0$ and $\epsilon(-1):=0$.
\end{suppdefinition}

Item (\ref{s-fm:test}) states test T0g in full, and the results below read T0g only from it. The definition is
Algorithm~1 as the simulator implements it (Supplement~\ref{sec:s-v-impl}), with two changes for exact arithmetic: the
test has no tolerance, and the adaptive wind-down prefers a later candidate only when it is strictly cheaper; the
simulator's guard also commits at an adaptive slot only when $K^\ast$ keeps a lease.

\subsubsection{Soundness of T0g and the Per-Group Lower Bound}
\label{sec:s-fm-sound}

\begin{supplemma}[T0g in the full model]\label{lem:s-fm-t0g}
In the full model, in exact arithmetic, let a list $Y$ be executed at slot $t$ and evaluated by T0g from the state
committed for the list executed at $t-1$, under any lender. (a) If $Y$'s evaluation is in the bound form and C1--C3
hold, then $\ALG(t)\le\ahat_Y(t)$, and $\xlo_c(f)\le x_c(f)\le\xhi_c(f)$ for every client $c$ and every interval $f$ of
slot $t$, with $Y$'s bounds. (b) If it is in the robust form, then $\ALG(t)\le\ahat_Y(t)$ and $x_c(f)\le\xhi_c(f)$,
without C1--C3. (c) Under C1 and C2, no online check of T0g fails in any run, so T0g is in its bound form at every
slot.
\end{supplemma}

\begin{IEEEproof}
We prove (a) and (b) in four steps, (i)--(iv), with the rules of Definition~\ref{def:s-fm-model} and T0g as
Definition~\ref{def:s-fm-guard}(\ref{s-fm:test}) states it, and then (c). By (\ref{s-fm:life}) and (\ref{s-fm:cost}),
$\ALG(t)-\ALG(t-1)=\mathrm{cost}(t)$ is the slot's purchases and loading, rent, routing, fallback and stranding.

(i) \emph{Purchases, loading and rent.} Purchases and loading are charged only for accepted purchases and Loads, at
the prices that $p_Y(t)$ adds for every purchase and Load of $Y$. A Load onto a lease not held at $t$ is accepted only
on a lease that an earlier purchase of the list bought, so its charge is at most the largest $\beta_{j\ell}$ over the
sites of those purchases. A lease pays rent only in an alive interval past its billed term, so the rent is at most
$\rent_Y(t)$; a released lease pays none.

(ii) \emph{Routing and fallback.} By (\ref{s-fm:route}) the routing of interval $f$ is an optimal solution
of~\eqref{eq:s-fm-lp}, so by (\ref{s-fm:cost}) the routing and fallback cost of $f$ is $\Delta_f/60$ times the optimum
of $\sum(\delta_{c\ell}-q_j)x_{c\ell}+\sum q_jd_c(f)$ over $x\ge0$ with client rows at most $d_c(f)$, site rows at most
the admitting capacity $\capr_{j\ell}(f)$ and only usable arcs, $\delta_{c\ell}<q_j$, to sites with
$\capr_{j\ell}(f)>0$; with uncapacitated replicas each client is served at its cheapest admitting site. Under C1--C3,
$\capr^{\mathrm s}(f)\le\capr^{\mathrm{lo}}(f)\le\capr(f)\le\capr^{\mathrm{hi}}(f)$, which follows from
(\ref{s-fm:act}) and (\ref{s-fm:life}). Under C1 no action of a routing interval of slot $t$ changes an admission, so
the admission in force at each interval of $t$ is fixed at the slot's start by $o_t$ and the changes of $Y$ in list
order. Under C3 a lease not announced by $t$ is alive in every interval of $t$, and an announced lease exactly in the
intervals that end by its death minute. Every counted replica exists: a counted purchase is accepted, by C2 and because
T0g repeats the capacity rule of (\ref{s-fm:act}) in list order (see the proof of (c)), and a counted Load is accepted
by its definition. So $\mathrm{lo}(f)=\capr_\iota(f)=\mathrm{hi}(f)$ for every counted replica $\iota$ that exists after
$Y$, and $0=\mathrm{lo}(f)\le\capr_\iota(f)\le\mathrm{hi}(f)$ for a replica of an uncertain purchase or of unknown
admission; summing gives the inequalities. The greedy assignment is feasible for the program above, so
$G_Y(f)\Delta_f/60$ is at least the routing and fallback cost of $f$.

(iii) \emph{Stranding.} For stranding, $\hat d_c(f)\bar z_c(f-1)\le\min\{\hat d_c(f),x_c(f-1)\}$: if $d_c(f)\ge
d_c(f-1)$ the left side is $x_c(f-1)\le d_c(f-1)=\hat d_c(f)$, and otherwise it is $d_c(f)x_c(f-1)/d_c(f-1)$. So,
by~\eqref{eq:s-moved}, $\dmv_c(f)\le\hat d_c(f)\bar z_c(f-1)\le\bar m_c(f)$ once $x_c(f-1)\le\xhi_c(f-1)$, and
$\dst_c(f)=(\hat d_c(f)\bar z_c(f-1)-x_c(f))^+\le(\bar m_c(f)-\xlo_c(f))^+$ once $x_c(f)\ge\xlo_c(f)$. In the
charge~\eqref{eq:s-strand-charge}, whose coefficients are nonnegative by
Definition~\ref{def:s-fm-model}(\ref{s-fm:llms}), the factors of
$\mu^{\mathrm{fl}}_j$ and $\pi_j$ are at most $1$ and $W^{\mathrm{fb}}$, since $h_j(f)\in[0,\infty]$, and $0$ when no replica of
$j$ loses capacity at $f$, since $h_j(f)=\infty$ then, both by (\ref{s-fm:cost}); its $\mu^{\mathrm{fl}}$ term is $0$
where $T^{\mathrm{dr}}_j=0$. A drop at $f$ needs $\capr_\iota(f)<\capr_\iota(f-1)$ for
some replica $\iota$ of $j$, which $\mathrm{hi}(f-1)\le\mathrm{lo}(f)$ excludes, so $\mathbf 1^{\downarrow}_j(f)=0$ only
where there is no drop.

It remains to show the bounds on $x$ at every interval $f$ of $t$ for every optimal solution of~\eqref{eq:s-fm-lp}, so
that they hold for whichever solution the routing rule picks. An admitting site of $c$ on which $c$ could place one more
unit is saturated whenever $c$ is not fully served, since that unit would lower the objective by $q_j-\delta_{c\ell}>0$;
and a client $c'$ with $x_{c'\ell}>0$ there has $\delta_{c'\ell}\le\delta_{c\ell}$, since moving a unit at $\ell$ from
$c'$ to $c$ changes the objective by $\delta_{c\ell}-\delta_{c'\ell}\ge0$. Hence, if $x_c(f)<d_c(f)$, the capacity of
$c$'s arcs is filled by $c$ and its competitors, $\sum_\ell\capr^{\mathrm{lo}}_{j\ell}(f)\le\sum_\ell\capr_{j\ell}(f)
\le x_c(f)+\sum_{c'}d_{c'}(f)$, which is case (iii) of $\xlo_c$; case (i) is the rule for uncapacitated replicas; and in
case (ii), where the cheapest-site assignment fits, every unit of every client attains its least cost per unit, so an
optimal routing serves every client with an admitting arc fully. For $\xhi_c$: the capacity of $c$'s arcs at $f$ also
carries the load $x_{c'}(f)\ge\xlo_{c'}(f)$ of every client $c'$ that has no admitting arc outside $c$'s arcs; the
positive part in $\xhi_c$ changes nothing, since $x_c(f)\ge0$.

At the first interval of $t$ the bounds at $f-1=t\vsf-1$ are those that the guard committed for the list $Y'$ executed
at $t-1$, by the hypothesis, and the steps above need them to hold for the run there: $x_c(t\vsf-1)\le\xhi_c(t\vsf-1)$
for every client, and $\capr_\iota(t\vsf-1)\le\mathrm{hi}(t\vsf-1)$ for every replica, so that no replica of $j$ admits
load at $t\vsf-1$ if $\mathcal S^{\mathrm{hi}}_j$ of that interval is empty. If $Y'$'s evaluation is in the robust
form, its committed values (Definition~\ref{def:s-fm-guard}(\ref{s-fm:test})) give both: routing uses only usable arcs,
so $x_c\le d_c[c\text{ has a usable arc}]$, and $\mathcal S^{\mathrm{hi}}_j$ holds every site. Otherwise the
inequalities of step (ii) and the bounds on $x$ above, applied at slot $t-1$ to $Y'$, give both: they use only that slot's
admissions, lease lives, counted actions and routing, under C1--C3 (in mode S the guard issues no routing-interval
action), and not the state committed before it. At $t=0$ there is nothing to show, since $d_c(-1)=0$ and $x(-1)=0$. So
the slot's stranding is at most $\Sigma_Y(t)$.

(iv) \emph{The sum and the robust form.} Summing steps (i)--(iii) gives, by~\eqref{eq:s-fm-t0g},
$\ALG(t)\le\ahat_Y(t)$, and step (iii) gives
$\xlo_c(f)\le x_c(f)\le\xhi_c(f)$ at every interval $f$ of $t$; this is (a). For (b): in the robust form, $Q(t)$ bounds
routing and fallback whatever the capacities, routing uses only arcs with $\delta_{c\ell}<q_j$, the moved and stranded
loads are at most $\hat d_c(f)$, the $\mu^{\mathrm{fl}}$ term of the charge is $0$ where $T^{\mathrm{dr}}_j=0$, and a
client without a usable arc is never served, so the robust value, with~\eqref{eq:s-fm-robust}, bounds the slot's cost
without C1--C3; its purchase term is $p_Y(t)$, which prices a Load onto a lease of the same list. The same facts
give $x_c(f)\le d_c(f)[c\text{ has a usable arc}]$, the robust $\xhi_c(f)$, since a client without a usable arc is never
routed.

(c) T0g is in its bound form at a slot unless C1 fails or an online check has failed at or before that slot. A check
fails at slot $t+1$ only if a counted purchase or Load of the list committed at $t$ was refused, or a lease ended before
the minute recorded for it. Under C2, T0g counts a purchase only if (\ref{s-fm:act}) accepts it: it repeats the
capacity rule in list order, and under the refusing rule it counts a purchase only at a protected site, never announced
by (\ref{s-fm:lender}), or, under public information, at a site with $t\notin R_\ell$. A purchase whose outcome T0g
leaves uncertain lies at a site where it leaves every purchase uncertain, so that outcome changes the capacity rule of
no counted purchase. A counted Load is accepted by its definition. The minute recorded for a lease is the end of an
interval of slot $t$ in which T0g counts the lease alive, so it is at most $(t+1)\Delta_s$ and, if the lease is
announced by $t$, at most its death minute. By (\ref{s-fm:lender}) and (\ref{s-fm:act}) the lease ends otherwise only at
the death minute $r\Delta_s+H_k$ of an announcement at a slot $r\ge t+1$, or by a release or an end without notice at
the start of a slot after $t$, none of which is before minute $(t+1)\Delta_s$. So no check fails, and under C1 T0g stays
in its bound form.
\end{IEEEproof}

\textit{The per-group lower bound in the model.} Lemma~\ref{lem:s-fm-lb} uses $\LBprime$ in the full-model form of
Section~\ref{sec:s-guard-lb} with $\Theta_{j\ell}$ of (\ref{s-fm:llms}) and $\bar\lambda_{j\ell}:=\lambda_{j\ell}$,
which reads as follows in the model. For an LLM $j$, a pair $(c,\ell)$ is a usable arc of $j$ if $j_c=j$ and
$\delta_{c\ell}<q_j$, that is, if $c$ requests $j$ and $(c,\ell)$ is usable by (\ref{s-fm:clients}). A group $\Gamma$
of $j$ is a connected component, with at least one site, of the bipartite graph on the clients of $j$ and the sites
whose edges are the usable arcs of $j$; $j_\Gamma:=j$, $\mathcal C_\Gamma$ is its set of clients and $\mathcal
S_\Gamma$ its set of sites. Three properties are used: (G-i) distinct groups have disjoint client sets, and groups of
one LLM have disjoint site sets; (G-ii) every usable arc of a client of $\Gamma$ ends in $\mathcal S_\Gamma$, since a
component contains every neighbor of its vertices; (G-iii) the groups depend only on the clients' LLMs, the routing
costs and the $q_j$, which are public data. A client without a usable arc is in no group. Put $d_\Gamma(f):=\sum_{c\in
\mathcal C_\Gamma}d_c(f)$, in replica loads; $\zeta_k:=\taupay_k/(\lceil\taupay_k/\Delta_f\rceil\Delta_f)$ if
$\taupay_k>0$ and $\zeta_k:=1$ otherwise, so $\zeta_k\in(0,1]$, with $\zeta_k=1$ iff $\Delta_f$ divides $\taupay_k$.
For a group $\Gamma$ with $j=j_\Gamma$, $r_\Gamma:=\min\{\zeta_kg_ja_{\ell k}:\ell\in\mathcal S_\Gamma,\ k\in\mathcal K_\ell\}$,
per replica-hour, with $0<r_\Gamma<\infty$, since $g_j\ge1$ and every menu is nonempty with prices in $(0,\infty)$,
and the entry cost is $\hat\beta_\Gamma:=\min_{\ell\in\mathcal S_\Gamma}\beta_{j\ell}+r_\Gamma\min_{\ell\in\mathcal
S_\Gamma}\bar\lambda_{j\ell}/60$. With capacitated replicas, for integers $n\ge0$ let $F_{\Gamma,f}(n):=n\,r_\Gamma+
q_j(d_\Gamma(f)-n)^+$, with least minimizer $n^\circ_{\Gamma,f}:=\lfloor d_\Gamma(f)\rfloor+[q_j(d_\Gamma(f)-\lfloor
d_\Gamma(f)\rfloor)>r_\Gamma]$ if $r_\Gamma<q_j$ and $n^\circ_{\Gamma,f}:=0$ if $r_\Gamma\ge q_j$ (shown in the proof
of Lemma~\ref{lem:s-fm-lb}), and, with $f_t$ the last interval of slot $t$,
\begin{equation}\label{eq:s-fm-lbcap}
\Xi_{\Gamma,v}(t):=v\,\hat\beta_\Gamma+\frac{\Delta_f}{60}\sum_{f\le f_t}F_{\Gamma,f}\bigl(\min\{v,n^\circ_{\Gamma,f}\}
\bigr),\qquad\LBprime_\Gamma(t):=\min_{v\in\mathbb Z_{\ge0}}\Xi_{\Gamma,v}(t).
\end{equation}
With uncapacitated replicas,
\begin{equation}\label{eq:s-fm-lbunc}
\LBprime_\Gamma(t):=\min\Bigl\{\frac{\Delta_f}{60}\sum_{f\le f_t}q_jd_\Gamma(f),\ \hat\beta_\Gamma+\frac{\Delta_f}{60}
\sum_{f\le f_t}\min\{r_\Gamma,q_jd_\Gamma(f)\}\Bigr\}.
\end{equation}
In both cases $\LBprime(t):=\sum_\Gamma\LBprime_\Gamma(t)$, $\LBprime(-1):=0$ and $\LBprime(T):=\LBprime(T-1)$.

\begin{supplemma}[Per-group lower bound in the full model]\label{lem:s-fm-lb}
In the full model, let $\LBprime$ be the full-model form above,~\eqref{eq:s-fm-lbcap}
with capacitated and~\eqref{eq:s-fm-lbunc} with uncapacitated replicas, with $\Theta_{j\ell}$ of
(\ref{s-fm:llms}) and $\bar\lambda_{j\ell}:=\lambda_{j\ell}$. (a) $\LBprime$ is nonnegative, nondecreasing, zero before
slot $0$ and a function of the public data and the demands through slot $t$, so $\min\{U,\LBprime\}$ is an allowance
for every nonnegative nondecreasing $U$ known at slot $t$. (b) In every run, whatever the policy and the lender, also
one that ends leases without notice, $\ALG(t)\ge\LBprime(t)$ at every slot $t$. (c) For every schedule $\omega$, every
plan for $\omega$ with every routing that meets (R-i)--(R-iii) has a ledger of at least $\LBprime(T)$. Hence
$\LBprime(T)\le\OPTmin(\sigma)\le\OPT(\sigma,\omega)$ for every $\omega$, and $\LBprime(T)\le\sum_tQ(t)$.
\end{supplemma}

\begin{IEEEproof}
The argument uses, from Definition~\ref{def:s-fm-model}, that the clients are known in advance, that fallback prices,
load charges and stranding coefficients are nonnegative and that $g_j\ge1$, and $\LBprime$ as~\eqref{eq:s-fm-lbcap}
and~\eqref{eq:s-fm-lbunc} define it.

(a) \emph{With capacitated replicas.} $F_{\Gamma,f}\ge0$ and $\hat\beta_\Gamma\ge0$ (as $\beta\ge0$, $r_\Gamma>0$ and
$\bar\lambda=\lambda\ge0$), so each $\Xi_{\Gamma,v}$ is nonnegative and nondecreasing in $t$ and depends only on
$d_\Gamma(f)$ for $f\le f_t$ and on public data. For $v\ge M_t:=\max_{f\le f_t}n^\circ_{\Gamma,f}$,
$\Xi_{\Gamma,v}(t)=\Xi_{\Gamma,M_t}(t)+(v-M_t)\hat\beta_\Gamma$, which is nondecreasing in $v$, so the minimum over
$\mathbb Z_{\ge0}$ is attained in $\{0,\dots,M_t\}$, and every range of $v$ that contains $\{0,\dots,M_t\}$ gives the
same value. A pointwise minimum of nondecreasing functions is nondecreasing, and $\Xi_{\Gamma,0}(-1)=0$.
\emph{With uncapacitated replicas.} Each of the two expressions in~\eqref{eq:s-fm-lbunc} is a constant $\ge0$ ($0$ or
$\hat\beta_\Gamma\ge0$) plus a sum over $f\le f_t$ of terms $\ge0$, so it is nonnegative and nondecreasing in $t$, and
so is their minimum; at $t=-1$ the first expression is $0$.
\emph{Information.} By (\ref{s-fm:info}) the demands of the intervals of slot $t$ are in $o_t$, and the public data
hold the clients' LLMs and routing costs, $q_j$, $g_j$, the menus, prices and contracts, the load times, the load
charges and whether replicas are capacitated; neither depends on the information model. With (G-iii), $\LBprime(t)$ is
thus a function of the public data and the demands through slot $t$.
\emph{The allowance.} The minimum of two nonnegative nondecreasing functions known at slot $t$ is again one, with
value $0$ before slot $0$, and $\min\{U,\LBprime\}\le\LBprime$ by definition; so $\min\{U,\LBprime\}$ is an allowance
as in Definition~\ref{def:s-fm-guard}(\ref{s-fm:allow}).

(b) and (c). Fix a run, under any policy and any lender, also one that ends leases without notice, or a schedule
$\omega$, a plan for $\omega$ and a routing for it that meets (R-i)--(R-iii); and fix a slot $t$. For a plan, $\ALG(t)$
stands for its ledger through slot $t$. Every charge used below is booked at or before slot $t$, so it is part of
$\ALG(t)$. In a run, a refused purchase creates no lease and costs nothing, by
Definition~\ref{def:s-fm-model}(\ref{s-fm:act}), so the leases charged
are the accepted ones, and they and their replicas obey (\ref{s-fm:life}); its routing, an optimal, hence feasible,
solution of~\eqref{eq:s-fm-lp} with $x_{c\ell}(f)=0$ unless $(c,\ell)$ is usable and $\capr_{j\ell}(f)>0$, meets
(R-i)--(R-iii), with $b_c(f)=d_c(f)-x_c(f)$, by (\ref{s-fm:route}). A plan obeys (\ref{s-fm:life}) and the GPU rule by
(\ref{s-fm:plans}).

\emph{(i) A lease pays $\zeta_k$ times its GPU-time.} Let $L$ be a lease of $u_L$ GPUs at site $\ell$ with contract
$k$, bought at slot $s$, and $A_L$ its alive intervals. By (\ref{s-fm:life}), $L$ is alive exactly in the intervals $f$
with $s\Delta_s\le f\Delta_f$ and $(f+1)\Delta_f$ at most its end minute, so $A_L$ is an interval that starts at
$s\vsf$. $L$ pays $u_La_{\ell k}\taupay_k/60$ at slot $s$ and $u_La_{\ell k}\Delta_f/60$ for each $f\in A_L$ with
$f\Delta_f\ge s\Delta_s+\taupay_k$, that is $f\ge s\vsf+\lceil\taupay_k/\Delta_f\rceil$, booked at slot $\lfloor
f/\vsf\rfloor$. The other intervals of $A_L$ number at most $\lceil\taupay_k/\Delta_f\rceil$, and $u_La_{\ell
k}\taupay_k/60=\zeta_ku_La_{\ell k}\frac{\Delta_f}{60}\lceil\taupay_k/\Delta_f\rceil$ (both $0$ if $\taupay_k=0$). If
$A_L$ meets $[0,f_t]$, then $s\le t$. With $\zeta_k\le1$ for the rent-bearing intervals, the charges of $L$ booked
through slot $t$ are at least $\zeta_ku_La_{\ell k}\frac{\Delta_f}{60}|A_L\cap[0,f_t]|$.

\emph{(ii) Split among replicas.} By (\ref{s-fm:life}), a replica $\iota$ of LLM $j_\iota$ on $L$, created at slot
$t_\iota$, exists in the intervals $X_\iota$: those $f\ge t_\iota\vsf$ in which $L$ is alive and that precede the first
interval of the slot of its unload (in a plan, its end), if any. So $X_\iota\subseteq A_L$ is an interval. A purchase
creates its replicas on its own lease, a Load names a lease alive in interval $t\vsf$ of its slot $t$ or bought earlier
in the list, by Definition~\ref{def:s-fm-model}(\ref{s-fm:act}), and a plan's replica has a creation slot in whose
first interval its lease is alive, by (\ref{s-fm:plans}); so $s\le t_\iota$, and $X_\iota$, if not empty, starts at
$t_\iota\vsf$. At every interval the replicas that exist on $L$ use at most $u_L$ GPUs. For a plan this is the GPU
rule of (\ref{s-fm:plans}). For a run it follows from Definition~\ref{def:s-fm-model}(\ref{s-fm:act}): a purchase of $n$ replicas creates a lease of $ng_j$ GPUs with those
replicas; a Load is refused unless the replicas that exist on $L$ at its position in the list, those created earlier in
the same list included and those unloaded earlier excluded, leave $g_j$ GPUs free; an Unload ends its replica at the
slot's start; and replicas are created only by purchases and Loads, which only a slot's list can issue, since the
actions of routing intervals only drain or change admissions. So the replicas that exist on $L$ in an interval of slot
$u$ existed at the start of $u$ after the slot's actions, where they use at most $u_L$ GPUs, by induction over the
slots and over the action list. Splitting the bound of step (i) interval by interval, the charges of $L$ through slot $t$
are at least $\sum_{\iota\text{ on }L}\zeta_kg_{j_\iota}a_{\ell k}\frac{\Delta_f}{60}|X_\iota\cap[0,f_t]|$; call the
term of $\iota$ its share. Each replica also pays its load charge $\beta_{j_\iota\ell}$ at its creation slot, by
(\ref{s-fm:life}).

\emph{(iii) A warm replica paid its entry cost.} Let $\iota$ be a replica of $j=j_\Gamma$ on a lease at
$\ell\in\mathcal S_\Gamma$ with contract $k$, created at slot $t_\iota$ and warm in some interval $\le f_t$. By
(\ref{s-fm:life}), $\iota$ is warm in $f$ iff $f\in X_\iota$ and $f\ge w_\iota:=t_\iota\vsf+\Theta_{j\ell}$. As
$X_\iota$ is an interval that starts at $t_\iota\vsf$ and contains an interval $\ge w_\iota$, it contains the
$\Theta_{j\ell}$ loading intervals $[t_\iota\vsf,w_\iota)$, all $\le f_t$; also $t_\iota\le t$. Their share is
$\zeta_kg_ja_{\ell k}\Theta_{j\ell}\Delta_f/60\ge r_\Gamma\lambda_{j\ell}/60=r_\Gamma\bar\lambda_{j\ell}/60$, since
$\Theta_{j\ell}\Delta_f\ge\lambda_{j\ell}$ by Definition~\ref{def:s-fm-model}(\ref{s-fm:llms}). With $\beta_{j\ell}\ge\min_{\ell'\in\mathcal
S_\Gamma}\beta_{j\ell'}$ and $\bar\lambda_{j\ell}\ge\min_{\ell'\in\mathcal S_\Gamma}\bar\lambda_{j\ell'}$, the load
charge of $\iota$ plus its share is at least $\hat\beta_\Gamma+r_\Gamma\frac{\Delta_f}{60}\,\#\{f\le f_t:\iota\text{
warm in }f\}$.

\emph{(iv) Fallback.} Let $y_\Gamma(f)$ be the number of replicas of $j_\Gamma$ at sites of $\mathcal S_\Gamma$ that
are warm in $f$, and $x_\Gamma(f):=\sum_{c\in\mathcal C_\Gamma}\sum_\ell x_{c\ell}(f)$. By (R-ii) and (G-ii),
$x_{c\ell}(f)>0$ with $c\in\mathcal C_\Gamma$ implies $\ell\in\mathcal S_\Gamma$. The fallback charge of the clients
of $\Gamma$ at $f$ is $\frac{\Delta_f}{60}\sum_{c\in\mathcal C_\Gamma}q_jb_c(f)\ge\frac{\Delta_f}{60}q_j(d_\Gamma(f)-
x_\Gamma(f))$, booked at slot $\lfloor f/\vsf\rfloor$. With capacitated replicas, by (R-iii) with admissions in
$[0,1]$, $x_\Gamma(f)$ is at most $\sum_{\ell\in\mathcal S_\Gamma}\capr_{j\ell}(f)$, which is at most $y_\Gamma(f)$,
and $x_\Gamma(f)\le d_\Gamma(f)$ by (R-i), so the charge is at least $\frac{\Delta_f}{60}q_j(d_\Gamma(f)-
y_\Gamma(f))^+$. With uncapacitated replicas, if $y_\Gamma(f)=0$, then $\capr_{j\ell}(f)=0$ for every
$\ell\in\mathcal S_\Gamma$, so $x_\Gamma(f)=0$ by (R-iii), and the charge is at least $\frac{\Delta_f}{60}q_j
d_\Gamma(f)$. Write $\Pi_\Gamma(f):=q_j(d_\Gamma(f)-y_\Gamma(f))^+$ with capacitated replicas and
$\Pi_\Gamma(f):=q_jd_\Gamma(f)[y_\Gamma(f)=0]$ with uncapacitated ones; the charge is at least
$\frac{\Delta_f}{60}\Pi_\Gamma(f)$.

\emph{(v) Per group.} Let $V_\Gamma(t)$ be the number of replicas of $j_\Gamma$ at sites of $\mathcal S_\Gamma$ that
are warm in at least one interval $\le f_t$; then $y_\Gamma(f)\le V_\Gamma(t)$ for every $f\le f_t$. Adding step (iii) over
these replicas, each warm interval of each replica counted once, and step (iv) over $f\le f_t$, the charges attributed to
$\Gamma$ through slot $t$ are at least
\[
V_\Gamma(t)\,\hat\beta_\Gamma+\frac{\Delta_f}{60}\sum_{f\le f_t}\bigl(r_\Gamma\,y_\Gamma(f)+\Pi_\Gamma(f)\bigr).
\]
With capacitated replicas the summand is $F_{\Gamma,f}(y_\Gamma(f))$. For integers $n\ge0$, $F_{\Gamma,f}(n+1)-
F_{\Gamma,f}(n)=r_\Gamma-q_j\min\{1,(d_\Gamma(f)-n)^+\}$, which is nondecreasing in $n$. If $r_\Gamma\ge q_j$ it is
$\ge0$ for every $n$. If $r_\Gamma<q_j$, it equals $r_\Gamma-q_j<0$ for $n\le\lfloor d_\Gamma(f)\rfloor-1$, equals
$r_\Gamma-q_j(d_\Gamma(f)-\lfloor d_\Gamma(f)\rfloor)$ at $n=\lfloor d_\Gamma(f)\rfloor$, and equals $r_\Gamma>0$ for
$n>d_\Gamma(f)$; so it is negative exactly for $n<n^\circ_{\Gamma,f}$. In both cases $F_{\Gamma,f}$ decreases on
$\{0,\dots,n^\circ_{\Gamma,f}\}$ and does not decrease after it, so $n^\circ_{\Gamma,f}$ is its least minimizer and
$\min_{0\le n\le v}F_{\Gamma,f}(n)=F_{\Gamma,f}(\min\{v,n^\circ_{\Gamma,f}\})$ for every integer $v\ge0$. With
$v=V_\Gamma(t)\ge y_\Gamma(f)$, the charges of $\Gamma$ are at least $\Xi_{\Gamma,V_\Gamma(t)}(t)\ge\LBprime_\Gamma(t)$.
With uncapacitated replicas, if $V_\Gamma(t)=0$, then $y_\Gamma\equiv0$ on $[0,f_t]$ and the fallback alone is at least
$\frac{\Delta_f}{60}\sum_{f\le f_t}q_jd_\Gamma(f)\ge\LBprime_\Gamma(t)$; if $V_\Gamma(t)\ge1$, then
$V_\Gamma(t)\hat\beta_\Gamma\ge\hat\beta_\Gamma$, and each summand is at least $\min\{r_\Gamma,q_jd_\Gamma(f)\}$ (it is
at least $r_\Gamma$ if $y_\Gamma(f)\ge1$ and equals $q_jd_\Gamma(f)$ otherwise), so the charges are at least
$\LBprime_\Gamma(t)$. No relation between $r_\Gamma$ and $q_j$ is used here.

\emph{(vi) Sum over groups.} The shares are disjoint parts of the lease charges, load charges are per replica, and a
replica has one LLM and one site, so by (G-i) it is attributed to at most one group; within one replica the loading
intervals of step (iii) and its warm intervals are disjoint. Fallback is per client, and a client is in at most one group.
Every charge not attributed is nonnegative: the rest of each lease's charges, the load charges and shares of the other
replicas, routing ($\delta\ge0$), the fallback of clients in no group, and stranding (in a run nonnegative
coefficients times nonnegative loads, and in a plan's ledger nonnegative by (\ref{s-fm:plans})). So
$\ALG(t)\ge\sum_\Gamma\LBprime_\Gamma(t)=\LBprime(t)$.

Steps (i)--(vi) use the rules of (\ref{s-fm:life}) for lease life, billing and warm-up, the GPU rule, (R-i)--(R-iii)
and that a refused purchase creates no lease; they use neither the announcement rule nor the policy, the information
model or the lender's announcements, refusals and ends without notice. So $\ALG(t)\ge\LBprime(t)$ at every slot of
every run, whatever the policy and the lender, which is (b); and the ledger of every plan for $\omega$ with every
routing that meets (R-i)--(R-iii), the sum of its charges through slot $T-1$, is at least $\LBprime(T-1)=\LBprime(T)$,
which is the first claim of (c). $\OPT(\sigma,\omega)$ is an infimum of such ledgers, so $\LBprime(T)\le
\OPT(\sigma,\omega)$ for every schedule, and taking the minimum over the schedules gives $\LBprime(T)\le\OPTmin(\sigma)$.
Finally, the first expression of every group, the branch $v=0$ of~\eqref{eq:s-fm-lbcap} with capacitated replicas and
the first expression of~\eqref{eq:s-fm-lbunc} with uncapacitated ones, gives at $t=T-1$ the bound $\LBprime(T)\le
\frac{\Delta_f}{60}\sum_{c,f}q_{j_c}d_c(f)=\sum_tQ(t)$, the all-fallback bill.
\end{IEEEproof}

\subsubsection{The Guard's Bound and Sublet's Additive Bound}
\label{sec:s-fm-bound}

\begin{supptheorem}[The guard in the full model]\label{thm:s-fm-guard}
In the full model, in exact arithmetic, let Algorithm~1 of Definition~\ref{def:s-fm-guard}, with or without projection,
use T0g with the reserve, the adaptive or the release wind-down, any $\gamma>0$, any allowance and a safe expert as in
Definition~\ref{def:s-fm-guard}(\ref{s-fm:safe}), and let C1 and C2 hold. For every lender, oblivious or adaptive,
even one that ends leases without notice, pathwise: (a) without an abort, $\ALG(T)\le\gamma\CS(T)+B(T)-R(T-1)$; (b) with
an abort at $t_a$ after which $S$ follows $\FB$ at every slot,
\begin{equation}\label{eq:s-fm-bound}
\ALG(T)\le\CS(T)+(\gamma-1)\CS(t_a-1)+B(t_a-1)-\bigl[R(t_a-1)-\Phi(t_a)\bigr],
\end{equation}
where $\Phi(t_a):=\sum_{u\ge t_a}\bigl(\mathrm{cost}(u)-Q(u)\bigr)$, the cost from $t_a$ on above all-fallback, is at
most $R(t_a-1)$.
\end{supptheorem}

\begin{IEEEproof}
The proof uses the executed list only through its passing the test with its own evaluation and through the guard's
committing that evaluation and setting the budget to its reserve, so it covers Algorithm~1 with and without
projection; it holds for the adaptive and for the release wind-down.

(i) \emph{Mode E.} A list $Y$ that the guard executes at slot $t$ in mode E passes, $\ahat_Y(t)+R_Y(t)\le\rhs(t)=
\gamma\CS(t)+B(t)$, by items (\ref{s-fm:test}) and (\ref{s-fm:modeE}) of Definition~\ref{def:s-fm-guard}. It is evaluated from
the state committed at $t-1$, which by Definition~\ref{def:s-fm-guard}(\ref{s-fm:test}) is the evaluation of the list
executed at $t-1$; C1 and C2 hold by hypothesis, and C3 holds in every run of the model, by
Definition~\ref{def:s-fm-guard}(\ref{s-fm:cond}). So $\ALG(t)\le\ahat_Y(t)$, by Lemma~\ref{lem:s-fm-t0g}(a) if $Y$'s
evaluation is in the bound form and by Lemma~\ref{lem:s-fm-t0g}(b) if it is in the robust form. Hence
\begin{equation}\label{eq:s-fm-emode}
\ALG(t)+R(t)\le\gamma\CS(t)+B(t)
\end{equation}
at every slot $t$ executed in mode E, and (a) is its case $t=T-1$, since $\ALG$, $\CS$ and $B$ take at $T$ their
values at $T-1$.

(ii) \emph{Slots on all-fallback.} While $S$ follows $\FB$ at a slot $u$, it buys nothing, its live set is empty and
$c_S(u):=\CS(u)-\CS(u-1)=Q(u)$, by Definition~\ref{def:s-fm-guard}(\ref{s-fm:safe}); for $\Comb_{\gamma'}(\FB,\PD)$ the
definition states that the combination adds $\FB$'s increment while it follows $\FB$ and at a switch to $\FB$, whose
live set is empty. A slot at which the platform holds no replica has routing $0$ and fallback $Q(u)$, by
(\ref{s-fm:route}) and (\ref{s-fm:cost}); with replicas, routing plus fallback is at most $Q(u)$, since
by~\eqref{eq:s-fm-lp} a routed unit uses a usable arc and costs $\delta_{c\ell}<q_j$ in place of $q_j$.

(iii) \emph{The wind-down.} Let $\Phi(u):=\sum_{v\ge u}(\mathrm{cost}(v)-Q(v))$, the sum over the slots
$v=u,\dots,T-1$, so $\Phi(T)=0$. We claim $\Phi(u)\le\Bud(u)$ at every slot $u\ge t_a$ of the wind-down. Since $S$
follows $\FB$ at every slot from $t_a$ on, it has no live column and buys nothing, by step (ii), so by
Definition~\ref{def:s-fm-guard}(\ref{s-fm:modeS}) the guard buys nothing from $t_a$ on and holds no lease of its own.
For a slot $u$ let $f_0:=u\vsf$ be its first interval. A wind-down slot that is not of the first kind below holds inner
leases and keeps some of them, which only an adaptive slot whose $K^\ast$ keeps a lease does; so for every wind-down
slot $u$ that the induction uses, the list executed at $u-1$ is the mode-E list if $u=t_a$ and otherwise the $K^\ast$
of slot $u-1$, and its evaluation was committed. By items (\ref{s-fm:modeE}) and
(\ref{s-fm:modeS}) of Definition~\ref{def:s-fm-guard}, $\Bud(u)$ is that list's reserve~\eqref{eq:s-fm-reserve}, $\sum_c\mumax_{j_c}\xhi_c(f_0-1)$
with the committed $\xhi$, and $\Bud(0)=0$ if $t_a=0$.

First, at a slot $u$ at which no inner lease is held, or all of $\mathcal H_u$ are released (K0, by either rule), the platform
holds no lease after the slot's list, since the guard holds none of its own and a release ends its lease at minute
$u\Delta_s$ by (\ref{s-fm:act}); so from the first interval $f_0$ on every replica is gone, by (\ref{s-fm:life}). A lease
that the lender ends at the slot's start, at an announced death or without notice, is gone from $f_0$ too. So at every
slot $v\ge u$ nothing is bought or loaded, routing is $0$, fallback $Q(v)$ and rent $0$, and stranding occurs only at
$f_0$, where no load is served: by~\eqref{eq:s-moved}, $\dmv_c(f_0)=\hat d_c(f_0)\bar z_c(f_0-1)\le x_c(f_0-1)$, and
$\dst_c(f_0)$ is at most the same. By~\eqref{eq:s-strand-charge} the factors of $\mu^{\mathrm{fl}}_j$ and $\pi_j$ are
at most $1$ and $W^{\mathrm{fb}}$ for every lead time, and the $\mu^{\mathrm{fl}}$ term is $0$ where $T^{\mathrm{dr}}_j=0$, so a
unit of moved load costs at most $\mumax_j$ (Definition~\ref{def:s-fm-guard}(\ref{s-fm:test})). So
$\Phi(u)\le\sum_c\mumax_{j_c}x_c(f_0-1)\le\sum_c\mumax_{j_c}\xhi_c(f_0-1)=\Bud(u)$, since $x_c(f_0-1)\le
\xhi_c(f_0-1)$ for the list executed at $u-1$: this is Lemma~\ref{lem:s-fm-t0g}(a) or (b) at $u-1$, which applies to
the mode-E list at $u=t_a$ as in step (i) and to the $K^\ast$ of slot $u-1$ as in the second case below. If $u=t_a=0$, then
$x(-1)=0$, so $\Phi(0)\le0=\Bud(0)$.

Second, at an adaptive slot $u$ with $K^\ast$ not empty, nothing is bought and $K^\ast$ has no purchase or Load, so the
slot's cost is its rent, routing, fallback and stranding, at most $\rent_{K^\ast}(u)+G_{K^\ast}(u)+\Sigma_{K^\ast}(u)$
by Lemma~\ref{lem:s-fm-t0g}(a) for the executed list. The lemma applies: $K^\ast$ is evaluated from the state committed
for the list executed at $u-1$; C1 and C2 hold by hypothesis (in mode S the guard issues no routing-interval action,
and the adaptive slot has no purchase), and C3 holds in the model; T0g is in its bound form by the slot's condition; and $K^\ast$ names only leases of
$o_u$, so its evaluation is in the bound form. And $\Phi(u+1)\le\Bud(u+1)=R_{K^\ast}(u)$ by the claim at $u+1$, whose
bound at the last interval of $u$ is the one that $R_{K^\ast}(u)$ uses. So
\[
\Phi(u)=\mathrm{cost}(u)-Q(u)+\Phi(u+1)\le\beta(K^\ast)\le\beta(\Kz)\le\Bud(u).
\]
The middle inequality holds since the candidates are evaluated in the order K1, K0, K2 and a later one replaces the
current one only when strictly cheaper, so $\beta(K^\ast)=\min\{\beta(\mathrm{K1}),\beta(\Kz),\beta(\mathrm{K2})\}$.
For the last one, K0 leaves no replica, so $G_{\Kz}(u)=Q(u)$, its rent and reserve are $0$, and $\Sigma_{\Kz}(u)$ is
the term of $f_0$ in~\eqref{eq:s-fm-sigma},
\[
\sum_c\Bigl[\bigl(\mu^{\mathrm{kv}}_j+\mu^{\mathrm{fl}}_j[T^{\mathrm{dr}}_j>0]\mathbf 1^{\downarrow}_j(f_0)\bigr)\bar
m_c(f_0)+\bigl(\mu^{\mathrm{fb}}_j+\pi_jW^{\mathrm{fb}}\mathbf 1^{\downarrow}_j(f_0)\bigr)\bar m_c(f_0)\Bigr],\quad j=j_c,
\]
with $\bar m_c(f_0)\le\xhi_c(f_0-1)$ and $\xlo\equiv0$, computed from the state from which the budget was computed; the
later intervals $f$ of $u$ add nothing, since the capacities and lower bounds of $f-1$ are $0$, hence $\xhi_c(f-1)=0$
(by~\eqref{eq:s-fm-xhi}, and with uncapacitated replicas since $\mathcal S^{\mathrm{hi}}_j(f-1)$ is empty) and
$\bar m_c(f)=0$. So $\beta(\Kz)=\Sigma_{\Kz}(u)\le\sum_c\mumax_{j_c}\xhi_c(f_0-1)=\Bud(u)$.

The induction runs backward: with $u^\ast$ the first wind-down slot of the first kind, or $T$, where $\Phi(T)=0$, the
first case gives the claim at $u^\ast$, and the second carries it from $u+1$ to $u$ for $u=u^\ast-1,\dots,t_a$; only
the chain of budgets runs forward. The first case includes a slot at which the kept leases have all died at the slot's
start.

(iv) By~\eqref{eq:s-fm-emode} at $t_a-1$ and step (ii), $\ALG(T)=\ALG(t_a-1)+\sum_{u\ge t_a}Q(u)+\Phi(t_a)\le[\gamma\CS(t_a-1)+B(t_a-1)-
R(t_a-1)]+[\CS(T)-\CS(t_a-1)]+\Phi(t_a)$, which is~\eqref{eq:s-fm-bound}; at $t_a=0$ the first bracket and
$\ALG(-1)$ are $0$. And $\Phi(t_a)\le\Bud(t_a)=R(t_a-1)$ by step (iii).
\end{IEEEproof}

The keep wind-down is not covered: it would need a reserve for the stranding of every interval up to the end of the
inner leases' billed terms, with demand not yet observed, and for their rent.

\begin{restated}{Theorem}{thm:additive}[Sublet in the full model]
In the full model in exact arithmetic (Supplement Definition~\ref{def:s-fm-model}), let Algorithm~1, with or without
projection, use T0g with the reserve and the adaptive or the release wind-down, $\gamma=1$, $S=\Comb_{\gamma'}(\FB,\PD)$
and $B=\min\{U,\LBprime\}$, with $\LBprime$ in its full-model form and $U\ge0$ nondecreasing and known online (Sublet:
$U=\Wk$). Under C1 and C2, for every lender, oblivious or adaptive, even one that ends leases without notice: (a) if the
guard does not abort, or aborts and $S$ follows $\FB$ at every slot from then on,
\begin{equation*}\tag{\ref{eq:sublet-additive}}
\ALG(T)\le\CS(T)+\min\{U(T),\OPTmin(\sigma)\};
\end{equation*}
(b) if $S$ follows $\FB$ at every slot, $\CS(T)$ is the all-fallback bill, and with projection the guard never aborts.
\end{restated}

\begin{IEEEproof}
$S=\Comb_{\gamma'}(\FB,\PD)$ meets Definition~\ref{def:s-fm-guard}(\ref{s-fm:safe}).
$B$ is an allowance by Lemma~\ref{lem:s-fm-lb}(a). (a) Without an abort, Theorem~\ref{thm:s-fm-guard}(a) gives
$\ALG(T)\le\CS(T)+B(T)-R(T-1)\le\CS(T)+B(T)$, since $R\ge0$. With an abort, Theorem~\ref{thm:s-fm-guard}(b) gives
$\ALG(T)\le\CS(T)+B(t_a-1)-[R(t_a-1)-\Phi(t_a)]\le\CS(T)+B(T)$, since $\Phi(t_a)\le R(t_a-1)$ and $B$ is nondecreasing.
And $B(T)\le\min\{U(T),\LBprime(T)\}\le\min\{U(T),\OPTmin(\sigma)\}$ by Lemma~\ref{lem:s-fm-lb}(c). (b) By
Definition~\ref{def:s-fm-guard}(\ref{s-fm:safe}), $\CS(t)-\CS(t-1)=Q(t)$ at every slot, and $\CS(-1)=0$. The last
claim of (b) is the last claim of Proposition~\ref{prop:s-fm-noabort}.
\end{IEEEproof}

The bound is additive, not a ratio, and the realized schedule does not enter it: $\OPTmin(\sigma)$ is the least optimum
over all contract-compliant lenders, and it bounds the allowance term also against a lender that ends leases without
notice. Whether a bound of this form holds when $S$ follows $\PD$ at some slot after an abort is open. In its exact
form, in the model of Definition~\ref{def:s-fm-model} with Algorithm~1 and its hypotheses as in
Theorem~\ref{thm:s-fm-guard}, C1 and C2 included, the open case is the bound
$\ALG(T)\le\CS(T)+(\gamma-1)\CS(t_a-1)+W_S(t_a)+B(t_a-1)$ for every lender when the guard aborts at $t_a$ and $S$
follows $\PD$ at some slot $u\ge t_a$; Conjecture~\ref{conj:s-guard-pd} states this bound for the simulator.

\subsubsection{No Abort While the Safe Expert Follows All-Fallback}
\label{sec:s-fm-noabort}

\begin{suppproposition}[No abort while $S$ follows $\FB$, in the full model]\label{prop:s-fm-noabort}
In the full model, in exact arithmetic, let Algorithm~1 with projection use T0g with the reserve, $\gamma\ge1$, any
allowance and a safe expert as in Definition~\ref{def:s-fm-guard}(\ref{s-fm:safe}), and let C1 and C2 hold. Let every
slot before $t$ execute a list and $S$ follow $\FB$ at $t$. Then (a) K0 has no purchase, rent or reserve, its routing
bound is $Q(t)$, and $\Sigma_{\Kz}(t)\le R(t-1)$; (b) $\ahat_{\Kz}(t)+R_{\Kz}(t)\le\gamma\CS(t)+B(t)+\epsilon(t-1)$;
(c) $\epsilon(t-1)=0$, so K0 passes and no abort occurs at $t$. Hence a run in which $S$ follows $\FB$ at every slot
never aborts.
\end{suppproposition}

\begin{IEEEproof}
The proof uses the rules of Definition~\ref{def:s-fm-model}, Algorithm~1 as Definition~\ref{def:s-fm-guard} states it
and its ladder as Definition~\ref{def:s-fm-proj} states it. By Lemma~\ref{lem:s-fm-t0g}(c), under C1 and C2 T0g is in
its bound form at every slot, in particular at $t$.

\emph{The premise: T0g is sound for every executed list.} At every slot $u$ that Algorithm~1 executes in mode E,
whichever list of its ladder it executes, $\ALG(u)\le\ahat(u)$, that is $\epsilon(u)=0$. Lemma~\ref{lem:s-fm-t0g}
bounds $\ALG(u)$ by $\ahat_Y(u)$ for the list $Y$ executed at $u$, and its hypotheses on that list are two: the
platform executes it, and T0g evaluates it from the state committed for the list executed at $u-1$ (the demand,
$\capr^{\mathrm{hi}}$ and $\xlo$ of the last interval, and the counted actions and recorded minutes that the online
checks compare with $o_u$). It uses nothing about which policy proposed the list. Algorithm~1 evaluates every list of
the ladder from the state committed at $u-1$ and commits only the executed list's evaluation
(Definition~\ref{def:s-fm-guard}(\ref{s-fm:test}) and (\ref{s-fm:modeE})); the outcomes in $o_u$ are those of the
actions of the list executed at $u-1$, indexed by their positions in that list, under which the commit recorded the
counted actions. So the lemma applies to the executed list, be it $A_E(u)$, P1, P0 or K0. C1 and C2 hold by
hypothesis, and C3 holds in every run of the model (Definition~\ref{def:s-fm-guard}(\ref{s-fm:cond})); so part (a) of
the lemma applies when the list's evaluation is in the bound form, and part (b), which needs none of C1--C3 and whose
purchase term prices a Load onto a lease of the same list, when it is in the robust form, which by part (c) happens
only for a list that names a lease or replica created by the same list.

\emph{K0 is evaluated in its bound form and leaves no replica.} T0g is in its bound form at $t$, and K0 names only
leases of $o_t$, so its evaluation is in the bound form (Definition~\ref{def:s-fm-guard}(\ref{s-fm:test})). Each
release of K0 names a lease of $o_t$ that the list has not released before, since K0 holds one release per lease of
$o_t$, so the evaluation removes that lease and its replicas. K0 holds no other action, so no replica and no counted
action remain, and the evaluation has $\capr^{\mathrm s}=\capr^{\mathrm{lo}}=
\capr^{\mathrm{hi}}=0$ at every interval of $t$.

(a) \emph{Purchases and rent.} $p_{\Kz}(t)$ adds only for purchases and Loads, and $\rent_{\Kz}(t)$ only for the leases
that the list's purchases create and for the leases of $o_t$ that it does not release; K0 has no purchase or Load and
releases every lease of $o_t$, so both are $0$. \emph{Routing.} Fix an interval $f$ of $t$ and an LLM $j$. With
$\capr^{\mathrm s}\equiv0$ the greedy assignment takes no arc, so its cost per hour is $q_j\sum_{c:\,j_c=j}d_c(f)$,
also when no client of $j$ has demand, since demand is nonnegative; summing $\Delta_f/60$ times this over $f$ and $j$
gives $Q(t)$, by (\ref{s-fm:cost}). \emph{Stranding.} If no stranding coefficient is positive, $\Sigma_{\Kz}(t)=0$.
Otherwise, at the first interval $f_0=t\vsf$ the bound~\eqref{eq:s-fm-sigma} reads at $f_0-1$ the demand,
$\capr^{\mathrm{hi}}$ and $\xlo$ of the last interval of $t-1$ that the guard committed. With no replica,
$\xlo_c(f_0)=0$, and $\bar m_c(f_0)=\min\{\hat d_c(f_0),\xhi_c(f_0-1)\}\in[0,\xhi_c(f_0-1)]$, so the interval adds
\[
\bigl(\mu^{\mathrm{kv}}_j+\mu^{\mathrm{fl}}_j[T^{\mathrm{dr}}_j>0]\mathbf 1^{\downarrow}_j(f_0)\bigr)\bar m_c(f_0)+
\bigl(\mu^{\mathrm{fb}}_j+\pi_jW^{\mathrm{fb}}\mathbf 1^{\downarrow}_j(f_0)\bigr)\bar m_c(f_0)\le\mumax_j\xhi_c(f_0-1),\quad j=j_c,
\]
for each client $c$, by the nonnegative coefficients and $\mathbf 1^{\downarrow}_j(f_0)\le1$, with $\mu^{\mathrm{fl}}_j$
masked where $T^{\mathrm{dr}}_j=0$ as in $\mumax_j$. At the later intervals $f$ of $t$ the capacities and lower bounds
of $f-1$ are $0$, hence $\xhi_c(f-1)=0$ (by~\eqref{eq:s-fm-xhi}, and with uncapacitated replicas since
$\mathcal S^{\mathrm{hi}}_j(f-1)$ is empty), $\bar m_c(f)=0$ and nothing is added. Hence
$\Sigma_{\Kz}(t)\le\sum_c\mumax_{j_c}\xhi_c(f_0-1)$. At $t-1$ the guard committed the evaluation of the list it
executed, whose reserve~\eqref{eq:s-fm-reserve} is $R(t-1)=\sum_c\mumax_{j_c}\xhi_c(f_0-1)$, computed from the same
committed values, and nothing changes these values before $t$: the online checks of slot $t$ only compare $o_t$ with
them, the evaluations of the ladder's lists only read them, and the guard commits once per executed slot. So
$\Sigma_{\Kz}(t)\le R(t-1)$. If the list executed at $t-1$ was evaluated in its robust form, because it named a lease
or replica created by the same list, both sides read the committed $\xhi_c(f_0-1)=d_c(f_0-1)[c\text{ has a usable arc}]$ and the
inequality holds unchanged; at $t=0$, $\hat d_c(0)=0$, since $d_c(-1)=0$, so $\Sigma_{\Kz}(0)=0=R(-1)$.
\emph{Reserve.} K0's evaluation has $\capr^{\mathrm{hi}}=\xlo=0$ at the last interval $f_t$ of $t$, so $\xhi_c(f_t)=0$
(by~\eqref{eq:s-fm-xhi}, and with uncapacitated replicas since $\mathcal S^{\mathrm{hi}}_j(f_t)$ is empty) and
$R_{\Kz}(t)=0$. This proves (a).

\emph{$c_S(t)=Q(t)$.} Put $c_S(t):=\CS(t)-\CS(t-1)$. While $S$ follows $\FB$ at $t$, it buys nothing and
$c_S(t)=Q(t)$, by Definition~\ref{def:s-fm-guard}(\ref{s-fm:safe}); for $S=\Comb_{\gamma'}(\FB,\PD)$ this is the
property stated there, that the combination adds $\FB$'s increment $Q(t)$ while it follows $\FB$ and at a switch to
$\FB$, whose live set is empty.

(b) By (a), $\ahat_{\Kz}(t)+R_{\Kz}(t)=\ALG(t-1)+G_{\Kz}(t)+\Sigma_{\Kz}(t)$, and, as $\CS(t)=\CS(t-1)+Q(t)$,
$\rhs(t)=\rhs(t-1)+\gamma Q(t)+B(t)-B(t-1)$. Subtracting,
\begin{multline}\label{eq:s-fm-k0margin}
\rhs(t)-\ahat_{\Kz}(t)-R_{\Kz}(t)=\bigl[\rhs(t-1)-\ALG(t-1)-R(t-1)\bigr]+\bigl[R(t-1)-\Sigma_{\Kz}(t)\bigr]\\
+(\gamma-1)Q(t)+\bigl[B(t)-B(t-1)\bigr]+\bigl[Q(t)-G_{\Kz}(t)\bigr].
\end{multline}
For $t\ge1$, slot $t-1$ was executed, so its list passed, $\ahat(t-1)+R(t-1)\le\rhs(t-1)$, and
$\ALG(t-1)\le\ahat(t-1)+\epsilon(t-1)$ by the definition of $\epsilon$; so the first bracket is at least
$-\epsilon(t-1)$. At $t=0$ it is $0$, since $\CS(-1)$, $B(-1)$, $\ALG(-1)$ and $R(-1)$ are $0$. This step uses only
the guard's own test at $t-1$, not Theorem~\ref{thm:s-fm-guard} or Lemma~\ref{lem:s-fm-proj}. The second bracket is
nonnegative by (a); the third because $\gamma\ge1$ and $Q\ge0$; the fourth because the allowance is nondecreasing, by
Definition~\ref{def:s-fm-guard}(\ref{s-fm:allow}); and the fifth is $0$ by (a). So $\ahat_{\Kz}(t)+R_{\Kz}(t)\le
\rhs(t)+\epsilon(t-1)$, which is (b).

(c) $\epsilon(t-1)=0$ by the premise if $t\ge1$, since slot $t-1$ was executed in mode E, and by definition if $t=0$.
With (b), $\ahat_{\Kz}(t)+R_{\Kz}(t)\le\rhs(t)$, so K0 passes. K0 is the ladder's last entry and every list of the
ladder is well formed ($A_E(t)$ is, by (\ref{s-fm:info}); P1 and P0 keep, in its order, its actions that name objects
of $o_t$, and P1 also its first purchases, which name nothing, and they drop only actions that end no object of $o_t$;
K0 releases each lease of $o_t$ once), so some list of the ladder passes; Algorithm~1 executes the first that does, which may come before K0, and it
does not abort at $t$.

\emph{The last claim.} By induction over $t$: at each slot $t$ every slot before $t$ executes a list, by the induction
hypothesis, and $S$ follows $\FB$ at $t$, by the run's assumption, so (c) applies, and slot $t$ executes a list.
\end{IEEEproof}

The floating-point form of part (b) is a statement about the code; Supplement~\ref{sec:s-v-float} states and proves
it.

\subsubsection{Projection}
\label{sec:s-fm-proj}

\begin{suppdefinition}[Projection]\label{def:s-fm-proj}
\emph{The ladder.} Let $o$ be the observation of a slot $t$ and $A=(a_0,\dots,a_{n-1})$ a list of actions proposed at
$t$. An action names an object of $o$ iff it releases or loads a lease of $o$, or unloads, drains or sets the admission
of a replica of $o$ on such a lease; a purchase names none. Let $I_B$ be the increasing list of the indices of the
purchases, $n_b:=|I_B|$, and $I^-$ the increasing list of the indices of the actions that are not purchases and name an
object of $o$. For an index set $I$, $A[I]$ is the sublist of $A$ at $I$, in $A$'s order, with the source map that
sends its $p$-th position to the $p$-th smallest element of $I$. The ladder $\Lad(o,A)$ is the sequence of lists, each
with its source map: $A$, with the identity map; if $n_b\ge2$, for each $n'\in\{n_b-1,\lfloor n_b/2\rfloor,\lfloor
n_b/4\rfloor,1\}\setminus\{0,n_b\}$ in decreasing order, P1$_{n'}:=A[I_B^{\le n'}\cup I^-]$, with $I_B^{\le n'}$ the
first $n'$ elements of $I_B$; if $|I^-|<n$, P0 $:=A[I^-]$; and K0, which for each lease of $o$, in increasing order of
its identifier, takes the first release of that lease in $A$, with its index as source, or, if $A$ has none, a new
release, with no source. This is the ladder of Algorithm~1 with projection
(Definition~\ref{def:s-fm-guard}(\ref{s-fm:modeE})): P1 and P0 keep $A$'s actions on objects of $o$, and P0 is in the
ladder only when it differs from $A$.

\emph{The remap.} For a list $X$ of $\Lad(o,A)$ with source map $s_X$, the dropped actions are the pairs $(i,a_i)$
whose index $i$ is not in the image of $s_X$. On the outcomes of $X$ that the platform observes by (\ref{s-fm:info}),
the remap keeps each outcome whose position has a source, with the source as its index, adds an outcome ``refused by
the guard'' for each dropped action, and sorts by index; this is what $E$ observes after a projected slot.

\emph{The projected policy.} Let $E$ be an inner policy, and fix $\gamma$, the safe expert $S$ with its coins $\xi_S$,
the allowance and the sale rule of Algorithm~1. $\Proj(E)$ is the policy with parameters $\gamma$, the allowance rule, the sale rule and $E$'s
parameters, coins $(\xi_E,\xi_S)$, and three components of its own: $E$, a copy $S'$ of $S$ run on $\xi_S$, and its own
state of T0g, whose form it reads from $E$'s parameter. It acts in routing intervals if and only if $E$ does. At slot
$t$ it
\begin{enumerate}
\renewcommand{\theenumi}{\alph{enumi}}\renewcommand{\labelenumi}{(\theenumi)}
\item gives $E$ the observation $o_t$, with the outcomes of slot $t-1$ remapped by the remap above if it holds a map,
and lets $A:=A_E(t)$ be $E$'s list;
\item steps $S'$ on the demands of slot $t$ and computes $B(t)$ and $\rhs(t)=\gamma C_{S'}(t)+B(t)$;
\item runs T0g's online checks on $o_t$ and evaluates the lists of the ladder $\Lad(o_t,A)$ in order from its own
committed state, and proposes the first list $Y$ with $\ahat_Y(t)+R_Y(t)\le\rhs(t)$, or $A$ if none passes;
\item commits the proposed list's evaluation as its state, and holds $Y$'s source map if a list $Y$ other than the
ladder's first entry passed, and no map otherwise.
\end{enumerate}
In the routing intervals of slot $t$ it issues $E$'s actions if it holds no map; if it holds one, it gives $E$, in the
slot's first interval, the remapped outcomes of the proposed list, and issues only those of $E$'s drains and admission
changes that name a replica existing after the proposed list.
\end{suppdefinition}

\textit{Core instances.} A core instance is an instance of the full model with $\vsf=1$, only revocable contracts,
every notice $H_k$ a multiple of $\Delta_s$, $\taupay_k=D_k$ for every contract, load times $0$, uncapacitated replicas,
every stranding coefficient $0$, unlimited site capacities, one fallback price $q_j=60q/\Delta_s$ and demand
$d_c(t)\in\{0,1\}$; a contract with $\tau_k\ge T$, the core's protected contract, is never announced within the
horizon. It is the instance of the multi-site core with per-slot prices $g_ja_{\ell k}\Delta_s/60$, fallback
price $q$ per request, routing costs $\delta_{c\ell}\Delta_s/60$, activity sets $A_c=\{t:d_c(t)=1\}$ and loading cost
$\btilde_{j\ell k}=\beta_{j\ell}$, so that a purchase of one replica of type $(\ell,j,k)$ costs the core's
$C_{\ell jk}$; every instance of the multi-site core whose loading cost does not depend on the contract is one. On a
core instance $\Sigma\equiv R\equiv0$, and the safe experts $\FB$, $\PD$ and $\Comb_{\gamma'}(\FB,\PD)$ of
Section~\ref{sec:s-guard-core} meet Definition~\ref{def:s-fm-guard}(\ref{s-fm:safe}).

\begin{supplemma}[The guard on core instances]\label{lem:s-fm-coremode}
On core instances, in exact arithmetic, under a lender that sells and ends no lease inside its guaranteed window, let
Algorithm~1 without projection use T0g, any wind-down of Definition~\ref{def:s-fm-guard}(\ref{s-fm:modeS}), a safe
expert $S\in\{\FB,\PD,\Comb_{\gamma'}(\FB,\PD)\}$ of the multi-site core, any inner policy, any $\gamma>0$ and any
allowance. If it aborts at $t_a$, its cost over the slots $t_a,\dots,T-1$ is at most $W_S(t_a)+\CS(T)-\CS(t_a-1)$.
Hence the bounds of Theorem~\ref{thm:envelope}, with the first inequality of~\eqref{eq:s-guard-g2b}, and, under its
hypotheses, those of Corollary~\ref{cor:ratio} hold for it, for every inner policy.
\end{supplemma}

\begin{IEEEproof}
The proof uses the rules of Definition~\ref{def:s-fm-model}, Algorithm~1 as Definition~\ref{def:s-fm-guard} states it
and the core instances above: on a core instance every stranding coefficient is $0$, so $\Sigma\equiv R\equiv0$, and
site capacities are unlimited.

\emph{Mode E.} With $R\equiv0$, Algorithm~1 without projection executes the inner policy's list in mode E exactly as
the guard of Section~\ref{sec:s-guard-envelope} executes $A_E(t)$, with T0g's value $\ahat(t)$, computed at slot $t$
before the platform acts, as its test value: it executes $A_E(t)$ if $\ahat(t)\le\gamma\CS(t)+B(t)$ and otherwise
aborts and discards it (Definition~\ref{def:s-fm-guard}(\ref{s-fm:modeE})). This test is sound. The executed list is
evaluated from the state committed for the list executed at $t-1$, since the guard commits only the executed list's
evaluation, and C3 holds in every run of the model (Definition~\ref{def:s-fm-guard}(\ref{s-fm:cond})); so the test
value bounds $\ALG(t)$, by Lemma~\ref{lem:s-fm-t0g}(a) when the list's evaluation is in the bound form, which
happens only where C1 holds, since T0g is in its robust form at every slot where C1 fails, and by
Lemma~\ref{lem:s-fm-t0g}(b) otherwise, for instance where C1 fails. Part (a) applies whatever sale rule the guard is given: its proof uses C2 only to have every counted purchase
accepted, and here every purchase is accepted, since the lender sells and site capacities are unlimited. So
$\ALG(t)\le\ahat(t)\le\gamma\CS(t)+B(t)$ at every executed slot, and the proof of Theorem~\ref{thm:envelope}(a)
applies.

\emph{Mode S.} Fix $u\ge t_a$. At an adaptive slot at which inner leases are held, T0g is in its bound form and $S$
follows $\FB$ at $u$, buys nothing and holds no lease of its own, and the guard executes $K^\ast$ with
$\beta(K^\ast)=\min\{\beta(\mathrm{K1}),\beta(\Kz),\beta(\mathrm{K2})\}\le\beta(\Kz)$, since a later candidate replaces
the current one only when its $\beta$ is strictly smaller (Definition~\ref{def:s-fm-guard}(\ref{s-fm:modeS})). K0
releases every held lease and leaves no replica, so $G_{\Kz}(u)=Q(u)$, its rent is $0$ and, with no stranding,
$\Sigma_{\Kz}(u)=R_{\Kz}(u)=0$; hence $\beta(\Kz)=0$. The executed list is $K^\ast$, which has no purchase or Load, and
Lemma~\ref{lem:s-fm-t0g}(a) applies to it: C1 holds, since T0g is in its bound form, and in mode S the guard issues no
routing-interval action; $K^\ast$ has no purchase, and C2 is not needed, as in mode E above, since every purchase is
accepted; C3 holds in the model; $K^\ast$ names only leases of $o_u$, so its
evaluation is in the bound form; and it is evaluated from the state committed for the list executed at $u-1$, the
mode-E list if $u=t_a$ and otherwise the $K^\ast$ of slot $u-1$, since under the adaptive wind-down only an adaptive
slot keeps inner leases. So $\mathrm{cost}(u)\le\rent_{K^\ast}(u)+G_{K^\ast}(u)=\beta(K^\ast)+Q(u)\le Q(u)$. As $S$
follows $\FB$, $c_S(u)=Q(u)$ (Definition~\ref{def:s-fm-guard}(\ref{s-fm:safe})), so $\mathrm{cost}(u)\le c_S(u)$,
with no added term.

At every other slot, every inherited lease held at $u$ is released at $u$ or is inside its window: the release
wind-down releases them all at $t_a$; the adaptive one outside the slots above releases them all (K0); and the keep
wind-down releases each at the first slot at or after the end of its billed term, which on a core instance, where
$\taupay_k=D_k$, is the slot $s+D_k/\Delta_s$ for a lease bought at slot $s$, and at $t_a$ if that slot has passed,
which is rule $(3)$ of Lemma~\ref{lem:safe}(b). The platform's other leases are $S$'s
(Definition~\ref{def:s-fm-guard}(\ref{s-fm:modeS})): the copies of $S$'s live columns bought at $t_a$, the copies of
$\PD$'s live columns bought at a switch of the combination to $\PD$, and $\PD$'s opened columns bought at their opening
slot while $S$ follows $\PD$, each a purchase of one replica at admission $1$ at the core's price $C_{\ell jk}$,
accepted by the selling lender, since site capacities are unlimited, and released at the later of the end of its
column's window in $\PD$'s accounting and the end of its billed term; on a core instance $\taupay_k=D_k$, and the window
of a live or opened column, of length $D_k$, contains the purchase slot, so this is the slot $t_0+D_k/\Delta_s$ for a
purchase at $t_0$. These are rules $(1)$--$(3)$ of Lemma~\ref{lem:safe}(b), restarted at each
switch to $\PD$ as in Proposition~\ref{prop:s-guard-comb}. So no lease pays rent at $u$, the purchases at $u$ are those
that $c_S(u)$ charges, and, since the lender ends no lease inside its guaranteed window, the platform holds an alive
lease of the type of each column of $S$'s live set at $u$; by the cost step of the proof of Lemma~\ref{lem:safe}(b),
$\mathrm{cost}(u)\le c_S(u)$, plus $W_S(t_a)$ at $u=t_a$. Inherited leases kept inside their window only add
coverage.

Summing over $u\ge t_a$ gives the cost bound, since $\CS(T)=\CS(T-1)$. With mode E as above, the proofs of
Theorem~\ref{thm:envelope} and Corollary~\ref{cor:ratio} go through with this bound in place of
Lemma~\ref{lem:safe}(b); none of their steps uses a numerical tolerance. Mode S never reads the inner policy, so the
argument puts no condition on it, and it uses the model's prices and release slots on core instances and
Lemma~\ref{lem:safe}(b), not Conjecture~\ref{conj:s-guard-pd}.
\end{IEEEproof}

\begin{supplemma}[Projection]\label{lem:s-fm-proj}
In the full model, in exact arithmetic, let $E$ be an inner policy and $\Proj(E)$ as in Definition~\ref{def:s-fm-proj}.
(a) $\Proj(E)$ is a policy: its list at slot $t$, and its actions in the routing intervals of $t$, are functions of the
public data, its parameters, the observations through slot $t$ (through the interval) and the coins $\xi_E$ and
$\xi_S$; it proposes only actions of $A_E(t)$ and releases of held leases; it acts in routing intervals if and only if
$E$ does, and it issues an action in a routing interval only if $E$ issues it there. (b) For every lender, every routing
rule and every draw of the coins, Algorithm~1 with projection around $E$ and Algorithm~1 without projection around
$\Proj(E)$, with the same $\gamma$, $S$, allowance, wind-down and sale rule, execute equal lists at every slot and
routing interval, have equal ledgers, and abort at the same slot or never. (c) Hence, on core instances under a lender
that sells and ends no lease inside its guaranteed window, Algorithm~1 with projection around $E$ meets the bounds of
Theorem~\ref{thm:envelope}, with $\Proj(E)$ in place of $E$ in its part (a), and, under its hypotheses, those of
Corollary~\ref{cor:ratio}. If $E$ meets C1 and its lists hold only releases and purchases of one replica at admission
$1$, as critical-ratio renting's do, then $\Proj(E)$ is a policy of the multi-site core.
\end{supplemma}

\begin{IEEEproof}
(b) Call the two runs $1$, Algorithm~1 with projection around $E$, and $0$, Algorithm~1 without projection around
$\Proj(E)$; they have the same instance, lender, routing rule and coins. For a slot $t$ let $I(t)$ state: (I-a) the two
runs have equal histories through the routing intervals of slot $t-1$ (observations, lists, routing-interval actions,
routings and ledgers), so the lender, a function of the history and its coins, makes equal choices at $t$, and $o_t$ is
equal in both; (I-b) the two guards are in the same mode, with the same abort slot if any, equal states of T0g (form and
committed evaluation), equal budgets and, in mode S, equal wind-down states; (I-c) run~$1$'s map equals the map of
$\Proj(E)$ in run~$0$; (I-d) the instance of $E$ in run~$1$ and the instance inside $\Proj(E)$ in run~$0$ have received
equal inputs; (I-e) if neither run has aborted before $t$, the state of $S'$ is that of run~$0$'s $S$ and $\Proj(E)$'s
state of T0g is run~$0$'s guard's. $I(0)$ holds, since nothing has happened yet and both start from the same parameters
and coins.

Assume $I(t)$ with both guards in mode E. By (I-a) and (I-c), $E$ receives $o_t$ with equal remapped outcomes in both
runs, and by (I-d) it has received equal inputs before; it is deterministic given $\xi_E$, so it returns the same list
$A$ in both. $S$ in run~$1$, $S$ in run~$0$ and $S'$ are functions of the public data, the demands through $t$ and
$\xi_S$ (Definition~\ref{def:s-fm-guard}(\ref{s-fm:safe})), so their curves agree, and $B(t)$ is the same function of
equal observations; so the three values of $\rhs(t)$ are equal. T0g's online checks read $o_t$ and the committed state,
and its value and reserve for a list are functions of the public data, the sale rule, whether the inner policy acts in
routing intervals, $o_t$, T0g's state and the list (Definition~\ref{def:s-fm-guard}(\ref{s-fm:test})); the inner policy
is $E$ in run~$1$ and $\Proj(E)$ in run~$0$, and $\Proj(E)$ reads the form from $E$'s parameter too, so the three
evaluators read the same parameter. By (I-b) and (I-e) every list of $\Lad(o_t,A)$ has the same $\ahat+R$ in
run~$1$'s guard and in $\Proj(E)$. If a list passes, run~$1$ executes the first passing list $X$, and
$\Proj(E)$ proposes $X$; run~$0$'s guard evaluates $X$ from its committed state, equal to $\Proj(E)$'s, so $X$ passes
and is executed. Both runs commit $X$'s evaluation and set the budget to $R_X(t)$, run~$1$ and $\Proj(E)$ hold the same
map, and $\Proj(E)$ commits the same evaluation. If no list passes, run~$1$ aborts at $t$; $\Proj(E)$ proposes $A$, the
ladder's first entry, which failed, and run~$0$'s guard evaluates $A$ from the same state, so it fails and run~$0$
aborts at $t$; both discard $A$. The routing intervals of $t$ follow by induction over the intervals: at each interval
the two runs are in equal states, so the routing rule picks the same routing and the interval's observation is equal;
after an executed list both runs give $E$ the same inputs and apply the rule of
Definition~\ref{def:s-fm-guard}(\ref{s-fm:modeE}), which Definition~\ref{def:s-fm-proj} repeats, to equal data, so
they issue equal actions, and after an abort neither issues any. So the ledgers agree, and $I(t+1)$ holds.

Assume $I(t)$ with both guards in mode S. Mode S reads only the guard's own state, $S$, the observations and the public
data, never the inner policy (Definition~\ref{def:s-fm-guard}(\ref{s-fm:modeS})), so the two guards issue equal lists
and no routing-interval action, and $I(t+1)$ holds; (I-e) is not needed, since $\Proj(E)$ is no longer called. By
induction $I(t)$ holds at every slot, which is (b).

(a) By induction on $t$. $E$'s list is a function of $\xi_E$ and of $E$'s inputs, which are the observations with the
outcomes remapped by maps that are functions of earlier observations and earlier lists of $E$ and of $\Proj(E)$. $S'$
is a function of the public data, the demands through $t$ and $\xi_S$; $B(t)$ of the public data, the parameters and
$o_0,\dots,o_t$; and $\Proj(E)$'s state of T0g of the public data, the sale rule, the observations and the evaluations
of its earlier proposals. So its list at $t$ is a function of the public data, its parameters, $o_0,\dots,o_t$, the
earlier routing-interval observations and the coins, and the same holds in the routing intervals. Every list of
$\Lad(o_t,A)$ consists of actions of $A$ and releases of leases held in $o_t$ (Definition~\ref{def:s-fm-proj}), and in a
routing interval $\Proj(E)$ issues only actions of $E$; whether it acts in routing intervals is $E$'s parameter, by
Definition~\ref{def:s-fm-proj}.

(c) By (b) the run of Algorithm~1 with projection around $E$ is the run of Algorithm~1 without projection around
$\Proj(E)$, an inner policy by (a); Lemma~\ref{lem:s-fm-coremode} gives the bounds of Theorem~\ref{thm:envelope} for the
latter, and they are statements about the run ($\ALG$, $\CS$, $B$), so they hold for the former; in part (a) of
Theorem~\ref{thm:envelope} the run is $\Proj(E)$'s alone. For Corollary~\ref{cor:ratio}: $\Proj(E)$ reads $\xi_S$ only
through its copy $S'$ and changes neither $\xi_S$ nor the guard's $S$, so $C_{\PD}(T)$ is the same function of the
demand and $\xi_S$ as without $E$, with the same law, as the coin convention of Section~\ref{sec:s-guard-envelope}
requires. Last, by (a), $\Proj(E)$'s lists consist of actions of $E$ and releases, so they hold only releases and
purchases of one replica at admission $1$ when $E$'s do, and $\Proj(E)$ acts in no routing interval when $E$ meets C1;
on a core instance such a policy chooses only purchases and releases, as a policy of the multi-site core does.
\end{IEEEproof}

In part (a) of Theorem~\ref{thm:envelope}, ``the run is $E$'s alone'' becomes ``the run is $\Proj(E)$'s alone''. A
run of Algorithm~1 with projection without an abort is $E$'s alone exactly when no slot is projected: if none is, every
slot executes $A_E(t)$, $E$ receives its outcomes without a remap and the guard issues $E$'s routing-interval actions,
so the rules of Definition~\ref{def:s-fm-model} give $E$'s run alone; if one is, the first projected slot executes,
after a history equal to $E$'s alone, a list whose contents differ from $A_E(t)$ (P1 and P0 are shorter, and a K0 with
the contents of $A_E(t)$ fails as $A_E(t)$ did). The price of the guard, Algorithm~1's cost minus $E$'s cost alone,
has no proven bound.

\providecommand{\ahat}{\hat a}
\providecommand{\rhs}{\mathrm{rhs}}
\providecommand{\tol}{\mathrm{tol}}
\providecommand{\capr}{\mathrm{cap}}
\providecommand{\Kz}{\mathrm{K0}}
\providecommand{\vsf}{\varphi_{\mathrm{sf}}}
\providecommand{\xlo}{\underline{x}}
\providecommand{\xhi}{\overline{x}}
\providecommand{\Bud}{\mathrm{Bud}}
\providecommand{\mumax}{\mu^{\max}}
\providecommand{\fl}{\mathrm{fl}}
\providecommand{\ufl}{\mathfrak u}
\providecommand{\kfl}{k_{\mathrm{fl}}}
\providecommand{\flim}{\mathrm{lim}}

\subsection{Verification of the Simulator}
\label{sec:s-v}

Supplement~\ref{sec:s-fm} proves the full-model results for the model of Definition~\ref{def:s-fm-model}, in exact
arithmetic. The evaluation runs a simulator that implements this model in double precision, with a numerical solver
for the routing program and two tolerances in the guard. This subsection states what the simulator implements
(Section~\ref{sec:s-v-impl}), what its tolerances do to the bounds (Section~\ref{sec:s-v-tol}), what the no-abort
property becomes in floating point (Section~\ref{sec:s-v-float}), why the two guards of the projection identity give
the same run bit for bit (Section~\ref{sec:s-v-bit}), and which per-run certificate and numerical checks compare the
code with the model (Section~\ref{sec:s-v-checks}). These are statements about the code. The checks below support them
and do not replace the proofs of Supplement~\ref{sec:s-fm}, which use none of them. Section~\ref{sec:s-v-programs}
names the programs of the theory checks and the audit reports that the other parts of this supplement cite. Programs
are named by their paths in the public repository \url{https://github.com/yebof/sublet}, relative to its root.

\subsubsection{What the Simulator Implements}
\label{sec:s-v-impl}

\textit{The engine.} The engine applies the rules of Definition~\ref{def:s-fm-model} with three representation choices.
(a) Time is counted in integer minutes: $\Delta_s$, $\Delta_f$, every notice $H_k$, every minimum billed term
$\taupay_k$ and every drain minute are integers (Section~\ref{sec:s-time}). (b) Load times are applied in whole
milliseconds, $\lambda^{\mathrm{ms}}_{j\ell}$, the nearest integer to $60000\lambda_{j\ell}$: a replica created at slot
$t$ is warm from interval $\lceil(60000\,t\Delta_s+\lambda^{\mathrm{ms}}_{j\ell})/(60000\Delta_f)\rceil=t\vsf+
\Theta^{\mathrm{ms}}_{j\ell}$ on, with
$\Theta^{\mathrm{ms}}_{j\ell}:=\lceil\lambda^{\mathrm{ms}}_{j\ell}/(60000\Delta_f) \rceil$, so the engine runs the model
with the load times $\lambda^{\mathrm{ms}}_{j\ell}/60000$. (c) The routing program~\eqref{eq:s-fm-lp} of each interval
and LLM is solved by HiGHS through SciPy, except where an exact shortcut applies (no usable admitting arc; one client or
one site, solved greedily; and the case in which sending every client wholly to its cheapest usable admitting site
exceeds no capacity, which is then optimal); the solver's solution is rescaled onto the rows, and it is optimal up to
the solver's tolerances. With uncapacitated replicas each client goes wholly to its cheapest usable admitting site. The
lender's announcements and its ends of leases at buffer violations (the stress variant of Section~\ref{sec:s-lender})
act at slot starts, before the observation, as Definition~\ref{def:s-fm-model}(\ref{s-fm:lender}) requires, so C3 holds
in every run of the engine; its refusals act on the purchases of the slot's list, as in (\ref{s-fm:act}), and a purchase
is checked against the GPUs of the leases at its site that are alive in the slot's first interval, less those that the
list released and plus those that its accepted purchases bought earlier. The engine also has an option that drains the
replicas of an announced lease by itself; it is not part of the model, and the configuration of the end-to-end instance
switches it off. With its invariant checks on, the engine checks its records against the rules of
Definition~\ref{def:s-fm-model} during or after the run; the engine's tests and several of the audit scripts below run
with these checks on and require that none fails.

\textit{The per-group lower bound.} The engine's $\LBprime$ uses $\bar\lambda_{j\ell}:=\min\{\lambda_{j\ell},
\Theta^{\mathrm{ms}}_{j\ell}\Delta_f\}$ (Section~\ref{sec:s-guard-lb}), which differs from $\lambda_{j\ell}$ by at most
$1/120000$ minute. The proof of Lemma~\ref{lem:s-fm-lb} uses the load time only in its step (iii), through $\Theta\Delta_f\ge\bar\lambda$; this holds for $\Theta^{\mathrm{ms}}$ and this
$\bar\lambda$, so Lemma~\ref{lem:s-fm-lb}(b) and (c) hold for the engine's instance and this $\LBprime$ in exact
arithmetic with the routing program solved exactly. With the solver, (R-i)--(R-iii) hold for the engine's routing up to
its tolerance.

\textit{Policies and the guard.} A policy receives the public data at reset, the observation of
Definition~\ref{def:s-fm-model}(\ref{s-fm:info}) at each slot and, if it sets the flag \url{wants_fast}, which the
engine reads after the reset, the observations of the routing intervals; C1 is that the inner policy's flag is false.
Algorithm~1 is \url{ProjectedGuarded} (with projection) and \url{Guarded} (without) in \url{code/sim/sublet/algos/guard.py};
T0g is \url{T0gBound}, the per-group allowance \url{OnlineLB} in \url{code/sim/sublet/algos/online_lb.py}, and the safe expert
\url{SafeExpert}, with $\PD$ the primal-dual expert on the full menu with the simulator's capacity layering, run as a
shadow before an abort: it buys nothing and receives no purchase result, so before an abort it is a function of the
public data, its parameters, the demand and its generator, as Definition~\ref{def:s-fm-guard}(\ref{s-fm:safe})
requires. After an abort the refusals and pre-check drops of its purchases are passed back to it, so that $\CS$ is
then the curve of the trajectory executed; the definition allows this, and it matters only where $S$ follows $\PD$
after the abort, which Theorem~\ref{thm:s-fm-guard} does not cover. The T0g of \url{T0gBound} is the T0g of
Definition~\ref{def:s-fm-guard}(\ref{s-fm:test}). The run driver passes
the lender's sale rule to the guard, so C2 holds in the runs it builds; a guard built without the rule presumes that the
lender sells every purchase until it first refuses one as unavailable, and at that slot $\epsilon$ can be positive
(\url{code/sim/tests/test_guard.py::test_t0g_refuse_first_refusal}).

\textit{Determinism hypotheses.} Two hypotheses on the code enter Sections~\ref{sec:s-v-float}
and~\ref{sec:s-v-bit}. (D) Two instances of the inner policy constructed alike, reset with public data of equal contents
and generators in equal states, set equal routing-interval flags and, given call sequences whose arguments have equal
contents, return outputs of equal contents; contents include the order of entries, and an action object in a result
must be, for each instance, the object that this instance returned at the corresponding earlier call. (F) Every
operation of the simulator and of the guard, with the libraries they call, returns equal values on arguments of equal
contents, shape, type and memory layout, whatever their addresses. In exact arithmetic (F) holds by definition; for the
code it is a property of the numerical libraries, deterministic floating point, which is not proved. Critical-ratio
renting meets (D): at its default parameters it draws no random number, and its lists depend only on the contents of
its observations.

\subsubsection{Tolerances}
\label{sec:s-v-tol}

\textit{The guard's tolerances.} The code's test passes a list $Y$ at slot $t$ iff $\ahat_Y(t)+R_Y(t)\le\rhs(t)+
\tol(t)$, with $\tol(t):=10^{-12}\max\{1,|\rhs(t)|\}$ (the constant \url{GUARD_TOL}); its check that the allowance
never decreases tolerates a decrease from $B(t-1)$ of up to $10^{-12}\max\{1,|B(t-1)|\}$, which the allowances of the
code never use, since they are nondecreasing in double precision on instances with nonnegative loading charges and
fallback prices (Section~\ref{sec:s-v-float}). The adaptive wind-down
replaces an earlier candidate by a later one only if the later one is cheaper by more than $10^{-12}\max\{1,|Q(u)|\}$
(the constant \url{WD_TIE}). The model has neither (Definition~\ref{def:s-fm-guard}).

\textit{What the tolerances do.} With the routing program solved exactly and both tolerances in force, the proofs of
Supplement~\ref{sec:s-fm} give the bounds with the tolerances added. In step (i) of the proof of
Theorem~\ref{thm:s-fm-guard}, an executed list gives $\ALG(t)+R(t)\le\rhs(t)+\tol(t)$; in its step (iii),
$\beta(K^\ast)\le\beta(\Kz)+10^{-12}\max\{1,|Q(u)|\}$ at an adaptive slot $u$, and the backward induction adds these
terms. So Theorem~\ref{thm:s-fm-guard}(a) holds with $\tol(T-1)$ added, and (b) with $\tol(t_a-1)$ added and with
$\Phi(t_a)\le R(t_a-1)+10^{-12}\sum_u\max\{1,|Q(u)|\}$, the sum over the adaptive slots $u\ge t_a$ ($\tol(-1):=0$);
Lemma~\ref{lem:s-fm-coremode} holds with the same sum and the test tolerance per executed slot added. In
Proposition~\ref{prop:s-fm-noabort}(b) the first bracket of~\eqref{eq:s-fm-k0margin} is at least
$-\tol(t-1)-\epsilon(t-1)$, and $\tol(t-1)\le\tol(t)$, since $\rhs$ is nondecreasing and $\rhs(t-1)\ge0$; so K0 passes
the test with its tolerance whenever $\epsilon(t-1)=0$. These are the forms that Theorem~\ref{thm:fullmodel},
Lemma~\ref{lem:s-guard-coremode} and Proposition~\ref{prop:noabort}(b) state for the simulator.

\textit{The routing program's tolerance.} The engine books routing, fallback and stranding from the solver's solution.
The solution enters the bound of T0g twice: through $G$, which bounds the cost of an optimal solution, and through
$\Sigma$, whose bounds $\xlo_c$ and $\xhi_c$ rest on the optimality of the routing. A solution slightly short of optimal
can therefore give a cost above $G$ at its interval and stranding above $\Sigma$ at its interval and, through $\xhi_c$,
at the next one, which may be the first interval of the next slot. In the code, $\epsilon(u)$ at an executed slot is at
most this tolerance plus the rounding of the computations of $\ALG(u)$ and $\ahat(u)$, under C2. So, for the code,
Theorem~\ref{thm:fullmodel} and Lemma~\ref{lem:s-guard-coremode} hold up to this tolerance, the test and tie
tolerances above, the floating-point differences between $G_{\Kz}(u)$ and $Q(u)$ (summation order) and between
$\Sigma_{\Kz}(u)$ and $\Bud(u)$ (association), and the rounding of the sums in each comparison, and
Lemma~\ref{lem:onlinelb}(c) up to this tolerance. These are implementation statements, checked by the certificate and
the checks of Section~\ref{sec:s-v-checks}, not theorems.

\subsubsection{The No-Abort Property in Floating Point}
\label{sec:s-v-float}

The code compares double-precision values, rounding to nearest, so the identity~\eqref{eq:s-fm-k0margin} holds in the
code only up to five sources of rounding: $G_{\Kz}(t)$ against $Q(t)$, the same exact sum computed per interval and LLM
and per client; $\Sigma_{\Kz}(t)$ against $R(t-1)$, computed from the same values $\xhi_c$ but associated differently;
the additions in $\CS(t)=\CS(t-1)+Q(t)$, in $\ahat_{\Kz}(t)$ and in $\rhs(t)$; the comparison's own rounding at $t-1$
and at $t$; and $\epsilon(t-1)$, which carries the rounding of $\ALG(t-1)$ and $\ahat(t-1)$ and the routing program's
tolerance. The tolerance $\tol$ does not absorb these: if the list executed at $t-1$ passed within rounding of its limit
and the nonnegative brackets vanish ($\gamma=1$, a constant allowance, $\Sigma_{\Kz}(t)=R(t-1)$), K0 sits at the same
edge at $t$, and rounding decides whether it passes.

\textit{The clause} (Proposition~\ref{prop:noabort}(d)). Let the hypotheses of Proposition~\ref{prop:noabort} hold for
the code at slot $t$. Put $\ufl:=2^{-53}$ and $\kfl:=n+\vsf(J+1)+2$ for $n$ clients and $J$ LLMs, let the instance have
$\kfl\le10^{13}$, and assume (H-i) the computed $\CS(t-1)$ is nonnegative; (H-ii) no computation below overflows; and
(H-iii) the two reductions that can round in the computation of $\xhi_c$ return equal values at its call for the reserve
at $t-1$ and its call in the evaluation at $t$. If K0 fails at $t$, then
\begin{equation}\label{eq:s-v-pbound}
0<\mathcal X(t)\le\epsilon(t-1)+(11+5\kfl)\,\ufl\,\ahat_{\Kz}(t),
\end{equation}
where $\mathcal X(t)$ is K0's computed excess over the code's limit, defined below, and the earlier slots are those that
the code's own comparisons executed. An abort at $t$ requires K0 to fail. The clause needs neither $\epsilon(t-1)=0$ nor
C2; under C2, $\epsilon(t-1)$ is at most the routing program's tolerance plus the rounding of the computations of
$\ALG(t-1)$ and $\ahat(t-1)$ (Section~\ref{sec:s-v-tol}).

\begin{IEEEproof}[Proof of the clause]
In this proof every symbol denotes the double-precision value that the code computes, and arithmetic between these
values is exact. The code computes $\bar c(t):=\fl(\gamma\CS(t))$, $\rhs(t):=\fl(\bar c(t)+B(t))$,
$\tol(t):=\fl(10^{-12}\max\{1,|\rhs(t)|\})$ and $\flim(t):=\fl(\rhs(t)+\tol(t))$; for the list executed at $t-1$,
$a^+(t-1):=\fl(\ahat(t-1)+R(t-1))\le\flim(t-1)$; and for K0, $\ahat_{\Kz}(t)=\fl(\ALG(t-1)+\fl(G_{\Kz}(t)+
\Sigma_{\Kz}(t)))$, whose purchase, rent and reserve terms are exactly $0$, since the steps of
Proposition~\ref{prop:noabort}(a) that give them are exact in floating point. K0 fails iff
$\mathcal X(t):=\ahat_{\Kz}(t)-\flim(t)>0$. With the rounding terms
$\varrho_a:=\ahat_{\Kz}(t)-\ALG(t-1)-G_{\Kz}(t)-\Sigma_{\Kz}(t)$, $\varrho_+:=\ahat(t-1)+R(t-1)-a^+(t-1)$,
$\varrho_{\flim}(v):=\flim(v)-\rhs(v)-\tol(v)$, $\varrho_C:=\CS(t)-\CS(t-1)-Q(t)$, $\varrho_{\rhs}(v):=\rhs(v)-\bar
c(v)- B(v)$ and $\varrho_c(v):=\bar c(v)-\gamma\CS(v)$, the identity~\eqref{eq:s-fm-k0margin} becomes, exactly,
\begin{multline*}
\mathcal X(t)=[\ALG(t-1)-\ahat(t-1)]+[a^+(t-1)-\flim(t-1)]+[\tol(t-1)-\tol(t)]-(\gamma-1)Q(t)-[B(t)-B(t-1)]\\
+[\Sigma_{\Kz}(t)-R(t-1)]+[G_{\Kz}(t)-Q(t)]+\varrho_a+\varrho_++\varrho_{\flim}(t-1)-\varrho_{\flim}(t)-\gamma\varrho_C\\
-\varrho_{\rhs}(t)+\varrho_{\rhs}(t-1)-\varrho_c(t)+\varrho_c(t-1),
\end{multline*}
as substituting the definitions shows. At $t=0$ every term of slot $t-1$ is $0$.

\emph{Signs.} The first bracket is at most $\epsilon(t-1)$, and the second at most $0$, since slot $t-1$'s list passed
the code's comparison. Both allowances are nonnegative and nondecreasing in double precision. At the per-LLM allowance,
$B$ is $B_0$ or $\min\{B_0,\kappa\Bon(t)\}$ with $\Bon=\sum_j\min\{F_j,C^{\min}_j\}$, where $F_j$ adds nonnegative
fallback costs and $C^{\min}_j\ge0$, and every operation involved is monotone. At the per-group allowance, every term
that the online evaluator adds to a running sum is a rounded product or sum of nonnegative values, so its running sums
never decrease; with replica capacity each candidate $\Xi_{\Gamma,v}$ is nondecreasing, and the candidates for $v$
above the old maximum $M$ start from copies of the sum at $M$ with $\fl(v\hat\beta_\Gamma)\ge\fl(M\hat\beta_\Gamma)$,
so the minimum never decreases; without capacity the bound is the minimum of two such sums; $\Wk$'s group terms are
$p_\Gamma$ times a rounded running maximum, with $p_\Gamma\ge0$; the group terms are added in a fixed order from $0$;
and $B$ is the minimum of two nondecreasing nonnegative values. The guard's check tolerates a decrease of $B$ only
beyond $10^{-12}\max\{1,|B|\}$, far more than the rounding term of the clause, so the clause takes the monotonicity from
the allowance itself. Rounding is monotone, so $\CS(t)\ge\CS(t-1)$, as $Q\ge0$, and $\rhs(t)\ge\rhs(t-1)$. Also
$\rhs(t-1)\ge-1$: $\rhs(-1)=0$, and for $t\ge1$ slot $t-1$'s list passed, so $0\le a^+(t-1)\le\flim(t-1)$, while
$\rhs(t-1)<-1$ would give $\tol(t-1)<|\rhs(t-1)|$ and so $\flim(t-1)<0$. Hence $\max\{1,|\rhs(t-1)|\}\le\max\{1,
|\rhs(t)|\}$, and the third bracket is at most $0$. The fourth and fifth terms are at most $0$, by $\gamma\ge1$ and the
monotone allowance.

\emph{Single roundings.} In double precision without overflow, and for now without underflow in a product or quotient,
a computed result differs from the exact result of its operands by at most $\ufl$ times its own magnitude, and rounding
is monotone. Every value below is nonnegative: $a^+(t-1)$, $B$, $Q$ and K0's terms are, and so are $\CS$, $\bar c$,
$\rhs$ and $\flim$ at $t-1$ and $t$ by (H-i), since $\CS(t)\ge\CS(t-1)$ and $B\ge0$. Every computed increment of $\CS$
is nonnegative except possibly a switch increment of $S$ to $\PD$, whose exact value is at least $\PD$'s increment and
which can fall below $0$ only by the rounding of its sums; with $S=\FB$, (H-i) holds always. So
$|\varrho_a|\le2\ufl\,\ahat_{\Kz}(t)$; $|\varrho_+|\le\ufl\,a^+(t-1)$; $|\varrho_{\flim}(v)|\le\ufl\,\flim(v)$;
$|\varrho_C|\le\ufl\,\CS(t)$, a single addition, which at a switch to $\FB$ adds $0$ and $Q(t)$ exactly;
$|\varrho_{\rhs}(v)|\le\ufl\,\rhs(v)$; and $|\varrho_c(v)|\le\ufl\,\bar c(v)$, which is $0$ for $\gamma=1$.

\emph{The two double computations.} $\Sigma_{\Kz}(t)-R(t-1)\le2.1\,\kfl\,\ufl\,R(t-1)$ and $|G_{\Kz}(t)-Q(t)|\le2.1\,
\kfl\,\ufl\,Q(t)$. Let $\Sigma^{\mathrm{ex}}$, $R^{\mathrm{ex}}$, $G^{\mathrm{ex}}$, $Q^{\mathrm{ex}}$ be the exact
values on the computed inputs. Then $\Sigma^{\mathrm{ex}}\le R^{\mathrm{ex}}$ by Proposition~\ref{prop:noabort}(a),
which applies because both use the same values $\xhi_c$ and the same coefficients, and
$G^{\mathrm{ex}}=Q^{\mathrm{ex}}$. The two values $\xhi_c$ come from two calls of the same computation, at $t-1$ with
the committed demand of the last interval and at $t$ with a view of equal values but another memory layout, so (F) does
not apply to the calls; it applies inside them. The computation reads the demand only through a gather, an exact copy
into a new array, and elementwise minima, which are exact; its elementwise operations are correctly rounded element by
element whatever the layout; a product of $0/1$ matrices is exact; and its two reductions that can round act on arrays
built in the same way from the same committed objects, so by (H-iii) they return equal values. All terms are
nonnegative, and each elementary product passes through at most $\kfl$ roundings: in $\Sigma_{\Kz}$, one coefficient
sum, the product, the sum of two products, at most $n-1$ in the sum over the clients of an LLM and $J-1$ in the
accumulation over LLMs; in $R(t-1)$, three coefficient sums, the product, $n-1$ and $J-1$; in $G_{\Kz}$, $n-1$ in the
sum over clients, the products by $q_j$ and $\Delta_f$, the division by $60$ and $\vsf J-1$ in the accumulation over
pairs of interval and LLM; in $Q$, $\vsf-1$ in the sum over intervals, three products and $n-1$ in the sum over clients.
The largest count, $n+\vsf J+2$, is at most $\kfl$. A product of at most $\kfl$ factors $1+\delta$ with
$|\delta|\le\ufl$ lies within $g:=\kfl\ufl/(1-\kfl\ufl)$ of $1$, so each computation lies within $g$ of its exact value,
relative to that value, and for $\kfl\ufl\le1/100$
\[
\Sigma_{\Kz}(t)-R(t-1)\le g\bigl(\Sigma^{\mathrm{ex}}+R^{\mathrm{ex}}\bigr)\le2g\,R^{\mathrm{ex}}\le\frac{2g}{1-g}
R(t-1)\le2.1\,\kfl\,\ufl\,R(t-1),
\]
and the same holds for $G_{\Kz}$ against $Q$.

\emph{Sum.} So $\mathcal X(t)\le\epsilon(t-1)+\Omega(t)$, with
\[
\Omega(t):=\ufl\bigl[2\ahat_{\Kz}(t)+a^+(t-1)+\flim(t-1)+\flim(t)+\gamma\CS(t)+\bar c(t)+\bar c(t-1)+\rhs(t)+\rhs(t-1)
\bigr]+2.1\,\kfl\,\ufl\bigl[R(t-1)+Q(t)\bigr].
\]
If K0 fails, then $\ahat_{\Kz}(t)>\flim(t)$, and by monotone rounding $a^+(t-1)\le\flim(t-1)\le\flim(t)$; $\bar c(v)\le
\rhs(v)\le\flim(t)$; $\gamma\CS(t)\le(1+\ufl)\bar c(t)$; $R(t-1)\le a^+(t-1)/(1-\ufl)$; and $Q(t)\le1.03\,
\ahat_{\Kz}(t)$, from the bound on $|G_{\Kz}-Q|$ and $G_{\Kz}\le\fl(G_{\Kz}+\Sigma_{\Kz})\le\ahat_{\Kz}(t)$. So
$\Omega(t)\le(10.01+4.3\kfl)\,\ufl\,\ahat_{\Kz}(t)$, which is $(11+5\kfl)\,\ufl\,\ahat_{\Kz}(t)$ less a slack of
$(0.99+0.7\kfl)\,\ufl\,\ahat_{\Kz}(t)$. Without underflow this proves~\eqref{eq:s-v-pbound}.

\emph{Underflow.} A product or quotient that underflows errs by at most $2^{-1075}$ beyond its relative error, and an
addition with a subnormal result is exact. After their shared inputs, the computations that enter $\mathcal X(t)$ have
fewer than $10\kfl$ products and quotients (three per pair of interval and LLM in $G_{\Kz}$, three per client in $Q$, at
most five per client in $\Sigma_{\Kz}$ and $R(t-1)$, and $\bar c(t)$, $\bar c(t-1)$), and an underflow error is
afterwards multiplied only by $\Delta_f$ and $1/60$ and carried through additions, so all of them change the bound by
less than $10\kfl(2+\Delta_f/60)2^{-1074}$. With $\CS(t-1),B\ge0$, $\rhs(t)\ge0$, so $\flim(t)\ge\tol(t)\ge(1-\ufl)
10^{-12}$, and a failing K0 has $\ahat_{\Kz}(t)>0.99\cdot10^{-12}$. The slack is then above $0.7\kfl\ufl\cdot0.99\cdot
10^{-12}$, more than $10^{281}$ times that change on every grid with $\Delta_f\le10^{13}$ minutes.
So~\eqref{eq:s-v-pbound} holds with underflow too; only the intermediate bounds on $\Sigma_{\Kz}(t)-R(t-1)$ and
$|G_{\Kz}(t)-Q(t)|$ may fail, by that absolute amount.
\end{IEEEproof}

\textit{Deciding an abort from one run.} A run is deterministic given its instance, lender, seeds and software, so an
instrumented rerun reproduces an aborting run bit for bit. It can evaluate the identity and~\eqref{eq:s-v-pbound} in
exact rational arithmetic on the logged double-precision values, and attribute an abort under the proposition's
hypotheses to rounding, to the routing program's tolerance (which also reaches the stranding booked at an interval
whose program, or the previous interval's, was solved inexactly) or to a refusal of a purchase without C2. This is a
procedure, not a result. It is implemented in \url{code/sim/audit/x9_prop_p.py} and checked on an emulated inexact solver by
\url{code/sim/audit/x14_prop_p_lp_lb.py}.

\textit{Checks.} On the multi-site core, \url{code/theory_checks/c3/check_guard.py} runs Algorithm~1 in exact rational arithmetic and in
double precision on the same grid of instances, safe experts, tests, allowances and lenders: the executed lists and the
abort slots of the double-precision runs equal those of the exact runs in every run of its main grid, no run aborts at
a slot at which $S$ follows $\FB$, and K0 passes at every such slot; on an edge scan built to place the test at its
limit, double precision aborts in some runs that exact arithmetic does not, and the procedure above classifies each of
these aborts as a rounding abort. In the simulator, \url{code/sim/audit/x9_prop_p.py} recomputes, in exact rational arithmetic on
the double-precision inputs, K0's terms and the identity~\eqref{eq:s-fm-k0margin} at every slot of
Proposition~\ref{prop:noabort}'s hypotheses, around random inner policies that issue every action type, under the
simulator's lender modes with and without refusals and at both allowances, and evaluates~\eqref{eq:s-v-pbound} at every
abort by the procedure above; \url{code/sim/audit/x14_prop_p_lp_lb.py} checks the double-precision monotonicity
of the per-group allowance and that a negative loading charge breaks it; and
\url{code/sim/tests/test_guard_projection.py::test_proposition_p_quick} checks K0's terms and that no run aborts. None of these
found a violation, and Table~\ref{tab:e7v2-h3} shows that no projecting run of the confirmation in which $S$ followed
$\FB$ at every slot and T0g stayed in its bound form aborted.

\subsubsection{The Projection Identity for the Code}
\label{sec:s-v-bit}

\textit{The statement} (Lemma~\ref{lem:projection}(f)). Let the inner policy meet (D) and the code meet (F). Then the
code's Algorithm~1 with projection around $E$ and its Algorithm~1 without projection around the code's $\Proj(E)$, with
the same parameters, sale rule and allowance rule, return lists of equal contents at every slot and routing interval,
book equal ledgers, record equal reports once the four entries on the projection are left out, and abort at the same
slot or never, bit for bit.

\textit{The argument.} The proof of Lemma~\ref{lem:s-fm-proj}(b) is an induction in which every step equates two values
that are the same function of equal arguments. For the code, each such step equates two values computed by the same code
on arguments of equal contents; (F) turns this into bit-for-bit equality once the arguments also have equal shape, type
and memory layout, and the following facts of the code make every component a function of the arguments it is given.
(F-i) The simulator passes the policy's generator only at reset and reads the routing-interval flag after it; it builds
each observation with new arrays, whose outcomes carry the previous list's action objects with their indices; it calls
the policy in a routing interval only if the flag is set, accepts only drains and admission changes there, and does not
read that observation afterwards; and the lender draws from its own stream. So for a fixed instance, lender and seed the
trajectory is a function of the lists the policy returns. (F-ii) The inner policy receives a private copy of each
observation, of equal contents, so its writes reach neither the original nor another copy. (F-iii) The safe expert draws
only from the generator it is built with, and before an abort only its step is called, which reads the slot index and
the demand. (F-iv) The constants of T0g's evaluator depend only on the public data, the flag and the sale rule; its
begin step reads only the slot index, the outcomes and the ended leases; its evaluation returns a new record and changes
no state; its record step appends to logs that neither begin nor evaluation reads; and its commit stores the evaluation
for the next slot. (F-v) The purchase and rent terms are functions of the public data, the observation's contents and
the list. (F-vi) The test converts its operands to floats and passes a list iff $\ahat+R\le\rhs+\tol$; it raises an
error after an abort, for a slot that does not increase, for a decrease of $B$ beyond its tolerance and for an invalid
reserve. (F-vii) Algorithm~1 without projection gives the inner policy and the safe expert separate deep copies of the
generator and builds its evaluator of T0g after the inner policy's reset; in mode E it computes, in order, the bill so
far, the inner list on a private copy, the safe expert's step, $B(t)$, the slot's terms, $Q(t)$, begin, evaluation and
record, $R$ and $\ahat$, and the test; mode S never reads the inner policy. (F-viii) Algorithm~1 with projection resets
as without it and holds no map; in mode E it computes as $\Proj(E)$ does, with its own safe expert and evaluator on the
simulator's observation, and with no passing list it records $A_E(t)$'s failing step and aborts; at the per-group
allowance both guards build their own online evaluator of $\LBprime$ and step it first at every slot, in every mode.

$\Proj(E)$ as the tests implement it resets $E$ with a deep copy of a deep copy of the policy generator and builds $S'$
from another,
so $E$ and the three safe experts receive generators in equal states; it performs Algorithm~1's operations in the same
order, with the same floating-point conversions. The arrays of the two runs are built by the same code, except that
$S'$, the evaluator inside $\Proj(E)$ and its slot's terms read the private copy of the observation where Algorithm~1
with projection reads the observation itself; the copy has the original's shape, type and order, and its containers
keep the original's order, so the two differ only in their addresses, which (F) allows. Two consistency checks of
Algorithm~1 with projection, which raise if a selected list then fails the test or a failing list then passes it, never
fire, since the same comparison is made twice on equal operands.

\textit{Checks.} (F) is not proved. That the code meets the statement is checked by
\url{code/sim/tests/test_guard_projection.py::test_remark_r_identity}, which compares the two runs at both allowances, with inner
policies that issue every action type, an inner policy that acts in routing intervals, forced aborts and core instances
under oblivious and adaptive lenders; and by \url{code/sim/tests/test_guard_projection.py::test_remark_r_coverage}, on the paths
that the first test leaves unobserved, around an inner policy whose draws depend on every field of the outcomes it
receives and on their order, with lists of many purchases. Between them the two tests cover aborts right after
projected slots.
\url{code/sim/audit/x15_mutations.py} applies each mutation of its list to Algorithm~1 with projection in a temporary
copy of the code and finds every one caught by this test file.
\url{code/sim/tests/test_guard_projection.py::test_no_projection_equals_a8} checks that a run with no projected slot before its
abort equals the run of Algorithm~1 without projection.

\subsubsection{The Per-Run Certificate and the Checks}
\label{sec:s-v-checks}

\textit{The per-run certificate.} Every guarded run reports a certificate computed from the ledger and the guard's
records, with the relative tolerance $10^{-9}\max\{1,|\ALG(T)|,\max_t\CS(t)\}$. It recomputes $\epsilon(t)$ at every
executed slot, which Lemma~\ref{lem:s-fm-t0g} makes $0$ in the model, and checks: $\ALG(t)+R(t)\le\gamma\CS(t)+B(t)+
\epsilon(t)$ at every executed slot; $\ALG(T)\le\gamma\CS(T)+B(T)+\epsilon(T-1)$ without an abort, and with an abort at
$t_a$ the bound of Conjecture~\ref{conj:s-guard-pd} plus $\epsilon(t_a-1)$; and, when $S$ follows $\FB$ at every slot
from $t_a$ on under the adaptive or the release wind-down, the case that Theorem~\ref{thm:s-fm-guard}(b) proves, that
the wind-down cost, the cost after $t_a$ above $W_S(t_a)+\CS(T)-\CS(t_a-1)$, is at most the budget $R(t_a-1)$. The
certificate thus checks Theorem~\ref{thm:s-fm-guard} run by run for the code, and Conjecture~\ref{conj:s-guard-pd} in
the runs where $S$ follows $\PD$ after an abort. It held in all \val{ev.h3.runs} guarded runs of the confirmation
(Section~\ref{sec:eval-e2e}), in all \val{ev.g.cert.full} guarded full-model runs and \val{ev.g.cert.core} runs of core
instances of the guard study (Section~\ref{sec:s-fig-guard}), in all \val{ev.fam.runs} guarded runs on the
lower-bound and insurance families, and in all \val{sf3.cert.lag} guarded runs with demand one slot late
(Table~\ref{tab:s-lag-v2-guard}), all \val{sf3.cert.oos} guarded held-out runs (Section~\ref{sec:s-oos}), all
\val{sf3.cert.sens} of Sublet's sensitivity runs (Section~\ref{sec:s-sens}) and all \val{sf3.cert.e7r} guarded runs of
the baseline study under the trace and the six further stress lenders (Section~\ref{sec:s-x4}), counted from the
guard records of these runs' summaries.

\textit{Tests, audit scripts and theory checks.} The tests \url{code/sim/tests/test_guard.py} and
\url{code/sim/tests/test_online_lb.py} check T0g against an independent oracle and against the core's test,
$\ALG(t)\le\ahat(t)$ at every executed slot and the reserve at forced aborts on whole days under several lenders, and
$\LBprime$ against engine runs and the optimum of the benchmark MILP. The audit scripts in \url{code/sim/audit/}
(\url{x1_load_same_list.py} to \url{x15_mutations.py} and \url{identity.py}, each run in its own memory-capped scope and
exiting with an error on a violation of its claim) search for counterexamples to T0g's soundness,
Theorem~\ref{thm:fullmodel} and the wind-down claim $\Phi\le\Bud$ under forced and natural aborts and under lenders that
end leases at buffer violations; show that the bound $\Phi(t_a)\le R(t_a-1)$ of Theorem~\ref{thm:s-fm-guard}(b) is
attained; check Lemma~\ref{lem:onlinelb}(c) pathwise, the built allowance against two oracles and
Lemma~\ref{lem:s-guard-coremode} with $S$ following $\PD$ after the abort; and include \url{x9_prop_p.py},
\url{x14_prop_p_lp_lb.py} and \url{x15_mutations.py} of Sections~\ref{sec:s-v-float} and~\ref{sec:s-v-bit}. Every
script reported no violation in its recorded run. On the multi-site core, \url{code/theory_checks/c3/check_guard.py}
checks the results of Section~\ref{sec:sublet-guarantees} independently of the simulator and reports no violation, and
\url{code/theory_checks/c3/check_g5p.py} finds the per-group bound, in its form with the factor $\zeta_k$ of
Section~\ref{sec:s-guard-lb}, never above the benchmark MILP's optima on engine instances or the exact optima of the
lower-bound families; the violations that it lists belong to two other forms that it also evaluates, without
$\zeta_k$ or with a shortcut for uncapacitated replicas, each outside the conditions under which those forms hold.

\subsubsection{The Programs of the Theory Checks and the Audit Reports}
\label{sec:s-v-programs}

\textit{Theory checks.} The numerical checks that Supplements~\ref{sec:s-proofs-rev}, \ref{sec:s-proofs-site}
and~\ref{sec:s-proofs-guard} cite, besides those of Sections~\ref{sec:s-v-float} to~\ref{sec:s-v-checks}, are programs of
the public repository. Those of Supplement~\ref{sec:s-proofs-rev} are in \url{code/theory_checks/c3/o1/},
\url{code/theory_checks/c3/audit/} and, for Supplement~\ref{sec:s-add}, \url{code/theory_checks/c3/ms8/}, each with
the audit's programs in its folder \url{audit/}. Those of Supplement~\ref{sec:s-proofs-site} are in
\url{code/theory_checks/c2/} and, written by its audit, \url{code/theory_checks/c2/audit/}, among them the re-check
\url{recheck_c2.py}, whose output has the parts A to J that the text cites by letter. Those of
Supplement~\ref{sec:s-proofs-guard} are the tests of critical-ratio renting, \url{code/sim/tests/test_a9.py}, and the
check of the naive spend caps, \url{code/theory_checks/c3/ms8/check_naive_cap.py}. Each program writes its output into
the folder \url{out/} next to it, and a number that the text quotes from a check is computed from that output.

\textit{Audit reports.} Table~\ref{tab:s-map-results} calls a result audited when an independent adversarial review of
its proof upholds it. Six reports cover the audited results: the results of Section~\ref{sec:revocation} on the
multi-site core and the learning-augmented results of Section~\ref{sec:sublet}; Theorems~\ref{thm:lower}(b), (c)
and~\ref{thm:public}; Section~\ref{sec:singlesite}; the guard of Section~\ref{sec:sublet}, on the multi-site core and
in the simulator; Supplements~\ref{sec:s-alg-poly}, \ref{sec:s-alg-advice}, \ref{sec:s-tradeoff} and~\ref{sec:s-fm};
and Supplement~\ref{sec:s-add}. The public repository contains the simulator and the theory checks in \url{code/sim/} and \url{code/theory_checks/}.

\providecommand{\Pcl}{\mathcal P}
\section{Benchmarks, Setup and Pre-Registration}
\label{sec:s-setup}

This part gives, on the model of Supplement~\ref{sec:s-model}, the offline benchmarks with their proofs, the reporting
rules, the validation, the seeds and grids, the baselines (Section~\ref{sec:s-baselines}), the further runs
(Section~\ref{sec:s-further-runs}) and the pre-registration of the confirmation (Section~\ref{sec:s-prereg}).

\subsection{The Plan Class and the Cohort MILP}
\label{sec:s-milp}

\emph{Benchmark grid and plan class.} The benchmarks work on a grid of bench slots $t=0,\dots,T_b-1$ of length
$\Delta_b\in\{\Delta_s,\Delta_f\}$ (Section~\ref{sec:s-time}); the decision slots $\mathcal D$ are the bench slots
that start a slow slot. They optimize over the plan class $\Pcl$: every lease carries replicas of one LLM, all loaded
at purchase and never reloaded, and leases are released at decision slots only, also inside the billed term. The
simulator also allows several LLMs on one lease and loads onto a held lease, which $\Pcl$ excludes, so a policy that
uses them can cost less than the $\Pcl$ optimum. In the evaluation $\OPTsw$ therefore means $\OPT_{\Pcl}(\sigma,\omega)$,
and a run whose ratio to it is below $1-10^{-6}$ is flagged. A benchmark takes the run's realized schedule $\omega$
and, for a run that refused purchases on unavailable layers, the same refused starts.

\emph{Data.} The bench triples $\mathcal U$ are the usable triples $u=(\ell,j,k)$ of Section~\ref{sec:model} with some client $c$ of
$j$ with $\delta_{c\ell}<q_j$. For $u\in\mathcal U$ and a decision slot $s$: $e_u(s)$ is the bench slot in which a
lease bought at $s$ dies by the rules of Section~\ref{sec:s-time} ($T_b$ if it is never announced);
$\Lambda_u=\lceil\lambda_{j\ell}/\Delta_b\rceil$ is the loading length and $P_u=\lceil\taupay_k/\Delta_b\rceil$ the
billed length, in bench slots, and $A_u=\max(P_u,\Lambda_u)$ the forced length. The starts are
$\mathcal S_u=\{s\in\mathcal D: e_u(s)>s+\Lambda_u\}$, since a lease that dies before its replica is warm serves
nothing. The loading region $F_u(s)=[s,s+\Lambda_u)$ admits no release (a lease released before its replica is warm
serves nothing, so not buying it is no worse), and the hold region $G_u(s)=[s+\Lambda_u,\min(s+A_u,e_u(s)))$ lies inside
the billed term, where holding costs no rent. Under per-site announcements the starts of $u$ that share their death
die together; they form a cohort $Q$, and $\mathcal Q_u$ is the partition of $\mathcal S_u$ into cohorts. A cohort has
the death $e_Q$ and the extension region $X_Q=[\min_{s\in Q}(s+A_u),e_Q)$. The rent per bench slot is
$\bar a_u=g_ja_{\ell k}\Delta_b/60$ (prices per GPU-hour, slots in minutes), and the purchase charge
$C_u(s)=\beta_{j\ell}+g_ja_{\ell k}\taupay_k/60+\bar a_u\,\lvert\{t\in F_u(s):t\ge s+P_u\}\rvert$ includes the rent
of loading slots beyond the billed term. Demand $d_c(t)$ is the mean over the routing intervals of a bench slot, in replica
loads (one warm replica serves one load), with $\hat d_c(t)=\min(d_c(t-1),d_c(t))$; fallback and routing cost
$q_{j_c}$ and $\delta_{c\ell}$ per replica load and hour. The routing pairs $\mathcal Z$ are the $(c,\ell,t)$ with
$d_c(t)>0$, $\delta_{c\ell}<q_{j_c}$ and a bench triple of $j_c$ at $\ell$.

\emph{Variables.} Integer start variables $n_u(s)\ge0$, $s\in\mathcal S_u$, count the one-replica leases bought at
$s$; integer hold variables $y_u(s,t)\ge0$, $t\in G_u(s)$, count those of them still held (cost $0$); integer
extension pools $x_Q(t)\ge0$, $t\in X_Q$, count the leases of cohort $Q$ held past their forced length; continuous
$z_{c\ell}(t)\in[0,1]$ on $\mathcal Z$ are routed fractions, and continuous $\dmv_{c\ell}(t)\ge0$ (if
$\mu^{\mathrm{kv}}_{j_c}>0$) and $\dst_c(t)\ge0$ (if $\mu^{\mathrm{fb}}_{j_c}>0$) are moved and stranded loads. With
$\mathrm{held}_u(s)=y_u(s,s+A_u-1)$ if $G_u(s)\ne\emptyset$ and $n_u(s)$ otherwise, the inflow of a cohort is
$\mathrm{in}_Q(t)=\sum_{s\in Q:\,s+A_u=t}\mathrm{held}_u(s)$, and
\begin{equation*}
\mathrm{alive}_u(t)=\sum_{s:\,t\in F_u(s)}n_u(s)+\mathrm{warm}_u(t),\qquad
\mathrm{warm}_u(t)=\sum_{s:\,t\in G_u(s)}y_u(s,t)+\sum_{Q\in\mathcal Q_u:\,t\in X_Q}x_Q(t),
\end{equation*}
$Y_{j\ell}(t)=\sum_k\mathrm{warm}_{(\ell,j,k)}(t)$ and $\bar z_c(t)=\sum_\ell z_{c\ell}(t)$.

\emph{Constraints.}
\begin{enumerate}
\item \emph{Hold:} $y_u(s,t)\le y_u(s,t-1)$ for $t\in G_u(s)\cap\mathcal D$ and $y_u(s,t)=y_u(s,t-1)$ for
$t\in G_u(s)\setminus\mathcal D$, with $y_u(s,s+\Lambda_u-1):=n_u(s)$.
\item \emph{Extension:} $x_Q(t)\le x_Q(t-1)+\mathrm{in}_Q(t)$ for $t\in X_Q\cap\mathcal D$ and equality for
$t\in X_Q\setminus\mathcal D$, with $x_Q:=0$ before $X_Q$; the drop to $0$ at $e_Q$ is the death.
\item \emph{Service:} $\bar z_c(t)\le1$ for every $(c,t)$ with $d_c(t)>0$.
\item \emph{Replica capacity:} $\sum_{c:\,j_c=j}d_c(t)z_{c\ell}(t)\le Y_{j\ell}(t)$.
\item \emph{Site capacity:} $\sum_{(\ell,j,k)\in\mathcal U}g_j\,\mathrm{alive}_{(\ell,j,k)}(t)\le\mathrm{cap}_\ell$ at
every site of finite capacity.
\item \emph{Moved and stranded load:} $\dmv_{c\ell}(t)\ge\hat d_c(t)z_{c\ell}(t-1)-d_c(t)z_{c\ell}(t)$ and
$\dst_c(t)\ge\hat d_c(t)\bar z_c(t-1)-d_c(t)\bar z_c(t)$.
\end{enumerate}
\emph{Objective.}
\begin{equation}\label{eq:s-milp-obj}
\min\ \sum_{u,s}C_u(s)n_u(s)+\sum_{u,Q,t}\bar a_ux_Q(t)
+\sum_{(c,\ell,t)\in\mathcal Z}\bigl(\delta_{c\ell}-q_{j_c}\bigr)d_c(t)\tfrac{\Delta_b}{60}z_{c\ell}(t)
+\sum_{c,t}q_{j_c}d_c(t)\tfrac{\Delta_b}{60}+\sum\mu^{\mathrm{kv}}_{j_c}\dmv_{c\ell}(t)+\sum\mu^{\mathrm{fb}}_{j_c}\dst_c(t).
\end{equation}
The optimum pays no $\mu^{\mathrm{fl}}$ or $\pi_j$: it knows every reclaim, so every move is planned
(Section~\ref{sec:s-stranding}). The moved and stranded loads are exact because they have positive cost and appear in
no other constraint. The builder omits the hold variables, i.e., sets $y_u(s,t)=n_u(s)$, where the site's capacity is
unlimited and $s+A_u$ is a decision slot or $s+A_u\ge e_u(s)$: holding is then free and never worse, and a release at
$s+A_u$ is a release from the pool. The objective of a plan equals the simulator's ledger of the same plan and routing
on the same grid: billed term and loading in $C_u(s)$, rent in $C_u(s)$ and $\bar a_ux_Q$, routing and fallback in the
$z$ terms, and the two stranding terms. The LP bound relaxes the integrality of $n$, $y$, $x$ and of the hold pools below.

\begin{suppproposition}[Cohort MILP and its LP]
\label{prop:s-lpbound}
\textup{(a)} On the benchmark model above, with finite site capacities too, $\mathrm{LP}\le\mathrm{MILP}=
\OPT_{\Pcl}(\sigma,\omega)$. \textup{(b)} If the benchmark grid is the routing grid, $\Delta_b=\Delta_f$, every
simulator run of a policy whose plans lie in $\Pcl$, under its realized schedule $\omega$ and with buffer violations
absorbed, costs at least $\mathrm{LP}$.
\end{suppproposition}

\begin{IEEEproof}
(a) The LP is a relaxation, so $\mathrm{LP}\le\mathrm{MILP}$. A feasible $(n,y,x)$ is a plan of $\Pcl$: release
$y_u(s,t-1)-y_u(s,t)$ leases of start $s$ at $t$, a decision slot by the hold constraint; within a cohort all leases
die together, so the leases in extension are interchangeable, and $x_Q(t-1)+\mathrm{in}_Q(t)-x_Q(t)$ of them are
released at $t$, again a decision slot. Conversely, every plan of $\Pcl$ maps to a feasible solution that costs no
more: a lease released at or before $s+\Lambda_u$ is dropped (it never serves, its charge is nonnegative, and dropping
it only frees capacity); a release at a decision slot of $G_u(s)$ is a drop of $y$; a later release is a release from
the pool. Costs agree term by term with the ledger. Hence $\mathrm{MILP}=\OPT_{\Pcl}(\sigma,\omega)$.

(b) The run's leases form a plan of $\Pcl$ on the bench grid: purchases and releases happen at slow-slot starts, the
decision slots. A lease with $n$ replicas counts as $n$ one-replica leases with the same start, death and billing,
since GPUs and charges are additive. By the converse map of (a) this plan, with the simulator's routing, gives a
feasible solution whose objective is at most the run's cost minus its $\mu^{\mathrm{fl}}$ and $\pi_j$ terms, which are
nonnegative: dropped leases cost at least $0$, drains only lower capacity, and the stranding terms follow from the
routing by the formulas of the moved and stranded loads. The site capacity holds because the simulator accepts a
purchase only if the site's GPUs after it fit, and alive counts only fall between slow-slot starts. So the run costs at
least $\OPT_{\Pcl}(\sigma,\omega)\ge\mathrm{LP}$.
\end{IEEEproof}

The hold variables are needed: a model that forces every lease alive through $[s,\min(s+A_u,e_u(s)))$ is not
$\OPT_{\Pcl}$, and its LP can exceed a simulator run, because with finite capacity a plan can release a lease inside
its billed term to free GPUs for another LLM, and on the routing grid a release at the last decision slot before
$s+A_u$ avoids rent until the next decision slot. Ratios to the LP bound are therefore upper bounds on the ratio to
$\OPTsw$ for runs on the benchmark's grid with violations absorbed. The truncated-column LP of
Section~\ref{sec:revocation-reduction} is not used: it is not a lower bound on $\OPTsw$.

\emph{Hold pools.} The build replaces the hold and extension variables of a triple that needs hold variables by one
hold pool per cohort: $p_Q(t)\in\mathbb Z_{\ge0}$ for $t\in[P^0_Q,e_Q)$, $P^0_Q=\min_{s\in Q}(s+\Lambda_u)$, counts the
cohort's leases held at $t$, each entering when its replica turns warm, with
$p_Q(t)\le p_Q(t-1)+\sum_{s\in Q:\,s+\Lambda_u=t}n_u(s)$ at decision slots and equality otherwise. Let
$F_Q(t)=\sum_{s\in Q:\,s+\Lambda_u\le t<s+A_u}n_u(s)$ count the members inside their rent-free hold region and
$A^0_Q=\min_{s\in Q}(s+A_u)$. A continuous rent variable $\nu_Q(t)\ge p_Q(t)-F_Q(t)$, $\nu_Q(t)\ge0$, of cost $\bar a_u$
prices the rent-bearing slots $t\in[A^0_Q,e_Q)$ at which some member is inside its hold region; at the other
rent-bearing slots of $[A^0_Q,e_Q)$ the pool itself costs $\bar a_u$. Then $\mathrm{warm}_u(t)=\sum_Qp_Q(t)$ for such a
triple.

\begin{suppproposition}[Hold pools]
\label{prop:s-holdpool}
With every triple that needs hold variables written with hold pools, the MILP and the LP have the optima of the model
with per-start hold variables. Proposition~\ref{prop:s-lpbound} and Proposition~\ref{prop:s-eagerbench} below hold for
both forms.
\end{suppproposition}

\begin{IEEEproof}
Within a cohort all leases die together and are equally warm, and a later start stays rent-free longer, so releasing
the earliest start first is optimal: the held leases are then the latest arrivals, and the rent-bearing count at $t$ is
$(p_Q(t)-F_Q(t))^+$, which the rent variable prices. The first-in, first-out split of an integral or fractional pool
solution is a solution of the per-start model with $y$ and $x$ of the same cost, and aggregating a per-start solution
gives a pool solution of no larger cost. So the two forms have the same MILP and LP optima, and every statement proven
for one holds for the other.
\end{IEEEproof}

\emph{Core mode.} The same builder accepts an instance of the multi-site core of Section~\ref{sec:model} and solves it
with the core's conventions: decisions at every slot, no load time, forced length and billed term equal to the window
$D_k$ in core slots, purchase charge $C_{\ell jk}=\btilde_{j\ell k}+g_ja_{\ell k}D_k$ charged in full also when the
window is cut by $T$, rent $g_ja_{\ell k}$ per slot, deaths capped at $T$, $n_u(s)\in\{0,1\}$, no capacities and hence no
hold variables, and unit requests: for every request $e=(c,t)$ with $t\in A_c$ the variables $z_{e\ell}\in[0,1]$, for
$\delta_{c\ell}<\infty$ and a usable pair $(\ell,j_c)$, and $f_e\in[0,1]$, with $\sum_\ell z_{e\ell}+f_e\ge1$ and
$z_{e\ell}\le\sum_k\mathrm{alive}_{(\ell,j_c,k)}(t)$, at cost $\sum Cn+\sum\bar a x+\sum\delta_{c\ell}z_{e\ell}+
q\sum f_e$. The reference is the column MILP of $\OPTsw$ on the multi-site core used by the theory checks: binaries $o(s)$ per $(\ell,j,k,s)$ and $h(s,t)$ for
$t\in[s+D_k,\min(e(s),T))$ with $h(s,t)\le h(s,t-1)$ and $h(s,s+D_k)\le o(s)$, coverage $z_{e\ell}\le\sum(o+h)$ over the
leases covering $(\ell,j_c,t)$, and the same costs.

\begin{suppproposition}[Core mode]
\label{prop:s-coremode}
On every instance of the multi-site core and every lender schedule $\omega=(R_\ell)_\ell$, the cohort MILP in core mode
and the column MILP of $\OPTsw$ have the same optimal value.
\end{suppproposition}

\begin{IEEEproof}
Both maps below keep alive counts, coverage and cost, so the optima are equal. Given $(o,h)$, set $n=o$ and
$x_Q(t)=\sum_{s\in Q}h(s,t)$: the members of $Q$ share the death $e_Q$, so $x_Q$ lives on $X_Q$, and the contiguity of
$h$ is the extension constraint. Given $(n,x)$ with $n\in\{0,1\}$, at each $t$ let the lease whose forced region ends at
$t$ join its cohort's extended set and remove $x_Q(t-1)+\mathrm{in}_Q(t)-x_Q(t)$ arbitrary members; each lease's
extension is then an interval of $[s+D_k,e(s))$, so $h$ is contiguous.
\end{IEEEproof}

\begin{suppcorollary}[Core mode under the eager lender]
\label{cor:s-coreeager}
On every instance of the multi-site core, the cohort MILP in core mode under $\omega_{\mathrm{all}}$ equals
$\OPTeager(\sigma)$, the any-start truncated-column MILP of the multi-site core.
\end{suppcorollary}

\begin{IEEEproof}
Under $\omega_{\mathrm{all}}$ every lease lives exactly $D_k$, so the column MILP of $\OPT(\sigma,\omega_{\mathrm{all}})$
has no hold variables and is that of $\OPTeager$; apply Proposition~\ref{prop:s-coremode}.
\end{IEEEproof}

On an instance imported from the multi-site core with infinite replica capacity, no load time, no stranding, prepaid
billing, unlimited capacity, demand in $\{0,1\}$ and one unit per replica, the full model is the core-mode model with
$z$ indexed by $(c,\ell,t)$ in place of $(e,\ell)$ and $f_e=1-\bar z_c(t)$; that the two optima are equal is a
conjecture, checked by a test on random core instances; a test also checks Proposition~\ref{prop:s-coremode} on $20$
random core instances at four announcement rates.

\subsection{The Eager Optimum and the Merged Relaxation}
\label{sec:s-eager}

$\OPTeager$ is the cohort MILP under the eager schedule, with the run's refused starts if it refused purchases (the
eager sets are announcement sets, not unavailability). Under the eager schedule and prepaid billing every cohort of a
revocable contract dies
by $s+A_u$, so its extension region is empty, and a protected contract's starts form one cohort that never dies.

\begin{suppproposition}[The eager optimum on the benchmark grid]
\label{prop:s-eagerbench}
On the benchmark model with its hold variables or hold pools, if every death under $\omega_{\mathrm{all}}$ falls on a
decision slot, then $\OPTeager(\sigma)\ge\OPT_{\Pcl}(\sigma,\omega)$ for every schedule $\omega$, with the same refused
starts on both sides. The condition holds on the slow grid, and on the routing grid when every $H_k$ is a multiple of
$\Delta_s$.
\end{suppproposition}

\begin{IEEEproof}
Keep the purchases of a plan feasible under $\omega_{\mathrm{all}}$, and release each lease under $\omega$ at the slot
$e^{\mathrm{all}}_u(s)$ where it died under $\omega_{\mathrm{all}}$. That slot is a decision slot by the condition, and
it comes after the replica is warm ($e^{\mathrm{all}}_u(s)>s+\Lambda_u$), in the lease's hold region or in its pool.
The lease is alive there under $\omega$, since its first announcement at or after $s+\tau_k$ is no earlier than
$s+\tau_k$. Alive and warm counts, packing and rent are then unchanged, so the plan costs the same under $\omega$.
\end{IEEEproof}

The condition is needed: with notices that end inside a slow slot, the routing-grid eager MILP gives
$\OPT(\sigma,\omega_{\mathrm{all}})$ only, not an upper bound on $\OPTsw$.

\emph{Merged relaxation.} For a realized schedule $\omega$, the merged relaxation merges each maximal run of
consecutive layer sites of one lender whose announcement sets under $\omega$ are identical and whose other attributes
are identical (lender, menu and prices, load times and charges, region, group and every client's routing cost) into
one site of summed capacity, with the run's common set $\omega_m$; protected and synthetic sites are kept. Under the
eager schedule every revocable set is the whole horizon, so all layer sites of a lender merge.

\begin{suppproposition}[Merged relaxation]
\label{prop:s-merged}
$\OPT_{\Pcl}(\mathrm{inst}_m,\omega_m)\le\OPT_{\Pcl}(\mathrm{inst},\omega)$, where $\mathrm{inst}_m$ is the merged
instance; likewise for $\OPTeager$ under the eager schedule and for the LP bound.
\end{suppproposition}

\begin{IEEEproof}
Map a plan of $\Pcl$ on $(\mathrm{inst},\omega)$ to $(\mathrm{inst}_m,\omega_m)$ by moving each lease to the merged
site that contains its layer. There its announcements fall at the same slots, since the sets of the run are identical
and announcements are per site, so every lease keeps its announcement and its death; the merged capacity is the sum of
the run's capacities, so the site capacity holds; prices, load times, charges and routing costs are equal, so the
lease, loading, routing, fallback and stranded-load terms are equal. The moved-load term can only fall: it counts
persisting load that leaves a site, and a move between two layers of one run is no move on $\mathrm{inst}_m$. On the
variables of the MILP the map sums the start, pool and routing variables of the run's sites (the run's cohorts
coincide, since their deaths do), which also maps fractional solutions of the LP; service,
replica capacity, site capacity and the stranded load are preserved by summation, and the moved load by
$(\sum_ia_i)^+\le\sum_ia_i^+$.
\end{IEEEproof}

The optima need not be equal: a lender's layers can pack more replicas when merged, and with $\mu^{\mathrm{kv}}>0$ a
move between merged layers is free. A ratio to a merged bound is at least the ratio to the unmerged bound, so it is
still an upper bound on the ratio to $\OPTsw$ under the conditions of Proposition~\ref{prop:s-lpbound}(b); the gap-day
ratios of Table~\ref{tab:e7v2-gap} use such a merged bound.

\subsection{The Single-Site Dynamic Program}
\label{sec:s-dp}

The single-site dynamic program computes the benchmark of the single-site evaluation, the optimum over the plans
described below (equal to the MILP's optimum if the conjecture below holds), on its instances: one replica's worth
of on/off demand at one revocable site, with notice, guaranteed periods $\tau_k\ge1$ slot, any billing, load time with
pre-warming, a protected option and stranding.

\emph{Domain.} One client and one LLM; among the sites with $\delta_{c\ell}<q_j$, at most one offers revocable
contracts and any number offer only protected ones, all with the same routing cost; demand on the benchmark grid in
$\{0,\bar d\}$ with $0<\bar d\le1$ replica load; $\mu^{\mathrm{kv}}=0$; every usable site has unlimited capacity or at
least $(N_Q+2)g_j$ GPUs, with $N_Q$ below. $\mu^{\mathrm{fb}}$, $\lambda>0$, every billing mode and every schedule are
allowed. An option $o=(\ell,k)$ is an offered pair at a usable site, with loading length $\Lambda_o$, billed length
$P_o$, forced length $A_o=\max(P_o,\Lambda_o)$ and death table $e_o(s)$, as in Section~\ref{sec:s-milp}.

\emph{State and transitions.} The state at the start of bench slot $t$ is the serving lease, always warm, as its
option and its age, or as ``old'' once its age reaches $Y_o=\max(A_o,\lceil D_k/\Delta_b\rceil)$; the leases still
loading that were bought at the last $N_Q=\lceil\max_o\Lambda_o/\varphi_b\rceil$ decision slots, at most one per site
and slot ($\varphi_b=\Delta_s/\Delta_b$); and whether demand was served in slot $t-1$. In slot $t$ the serving lease
dies if its death has come; a lease whose replica turns warm may take over (the other retires and is released at the
next decision slot); at a decision slot the platform may release the serving lease and buy options, at most one per
site, each with $e_o(t)>t+\Lambda_o$; it chooses whether to serve; and it pays service or fallback, the stranded-load
charge $\mu^{\mathrm{fb}}(\hat d(t)\iota_{t-1}-d(t)\iota_t)^+$ with the served flags $\iota_{t-1},\iota_t\in\{0,1\}$, rent
and purchase charges. The stage cost equals the simulator's ledger for the same plan. A backward recursion gives the
optimum and a forward pass the plan. With $Y=\sum_o(Y_o-\Lambda_o+1)$ and $O_\ell$ the options at site $\ell$, there are
$2(1+Y)\prod_\ell(1+\lvert O_\ell\rvert)^{N_Q}$ states. An old lease needs no start time, by the next two lemmas.

\begin{supplemma}[Old leases share their death]
\label{lem:s-olddeath}
For one option $o=(\ell,k)$ with $k$ revocable, let two leases start at slow slots $s_1<s_2$, and suppose both are
alive in bench slot $t$ and $t\Delta_b-s_i\Delta_s\ge D_k$ for $i=1,2$. Then they have the same announcement slot and
the same death.
\end{supplemma}

\begin{IEEEproof}
If the first lease is never announced, no element of $R_\ell$ is at least $s_1+\tau_k$, so the second is never
announced either. If the second is never announced but the first is, at some $r_1<s_2+\tau_k$, then the first dies at
$r_1\Delta_s+H_k<s_2\Delta_s+D_k\le t\Delta_b$, so it is not alive in slot $t$. Hence either both are never announced,
and both live to the horizon, or both are announced. In the second case let $r_i$ be the first element of $R_\ell$ that
is at least $s_i+\tau_k$. Alive in slot $t$ means $(t+1)\Delta_b\le r_i\Delta_s+H_k$, so $r_i\Delta_s>t\Delta_b-H_k\ge
s_i\Delta_s+\tau_k\Delta_s$, i.e., $r_i>s_i+\tau_k$. Since $r_2\in R_\ell$ and $r_2\ge s_2+\tau_k>s_1+\tau_k$, the
minimality of $r_1$ gives $r_1\le r_2$. Since $r_1\Delta_s>t\Delta_b-H_k\ge s_2\Delta_s+\tau_k\Delta_s$, we have
$r_1\ge s_2+\tau_k$, and the minimality of $r_2$ gives $r_2\le r_1$.
\end{IEEEproof}

So a lease older than $Y_o$ bench slots dies at $e_o(s^\ast(t))$, where $s^\ast(t)$ is the latest decision slot with
$t-s^\ast\ge Y_o$; $e_o$ is non-decreasing in the start, so if the lease from $s^\ast$ is dead at $t$, every older one
is too. The death step of slot $t$ applies this to a lease known to be alive in slot $t-1$, not in slot $t$, which the
lemma does not cover; the next lemma does.

\begin{supplemma}[The death step]
\label{lem:s-deathstep}
For a revocable option $o=(\ell,k)$ and a bench slot $t$, let $s^\ast$ be the latest decision slot with
$t-s^\ast\ge Y_o$ in bench slots. Every lease of option $o$ bought at a decision slot $s_0\le s^\ast$ that is alive in
bench slot $t-1$ has the announcement of a lease bought at $s^\ast$, so it dies at $e_o(s^\ast)$; both are never
announced if $R_\ell$ has no element at or after the end of the guaranteed period of the lease bought at $s_0$.
\end{supplemma}

\begin{IEEEproof}
Write $s_0$ and $s^\ast$ also for their slow slots and let $r_0$ be the announcement of the lease bought at $s_0$. From
$t-s^\ast\ge Y_o\ge\lceil D_k/\Delta_b\rceil$ in bench slots, $t\Delta_b\ge s^\ast\Delta_s+D_k$. If $r_0<s^\ast+\tau_k$,
its death $r_0\Delta_s+H_k<s^\ast\Delta_s+D_k\le t\Delta_b$, so it is dead in slot $t-1$, a contradiction. Hence
$r_0\ge s^\ast+\tau_k$. The first element $r^\ast$ of $R_\ell$ that is at least $s^\ast+\tau_k$ is also at least
$s_0+\tau_k$, so $r_0\le r^\ast$ by the minimality of $r_0$, and $r^\ast\le r_0$ by the minimality of $r^\ast$. So
$r_0=r^\ast$. If $R_\ell$ has no element at or after $s_0+\tau_k$, it has none at or after $s^\ast+\tau_k$ either.
\end{IEEEproof}

\emph{Relation to the MILP.} The dynamic program considers plans with one replica per lease in which at most one warm
lease serves at a time and serves all of the demand or none of it, a lease starts to serve when its replica turns warm
or never, and at most one lease per site is bought at a decision slot; several leases may load at once. A state with a
single loading replacement is not enough: when warm lives are shorter than the load time, the optimum can hold a
serving lease and two loading replacements. That this class loses nothing on the domain, i.e., that the dynamic program
equals the MILP on the same grid, is a conjecture. Every check so far agrees with it: the tests against
the MILP pass, and in all \val{se.e2.episodes} episodes of the single-site evaluation the online cost was at least the
program's value up to a relative $10^{-9}$ (\val{se.e2.below} below), as it must be if the program is optimal. Since the program solves a restriction of $\Pcl$, its value is in any case an upper bound on
$\OPT_{\Pcl}$. The same holds just outside the domain.

\begin{suppproposition}[The dynamic program outside its domain]
\label{prop:s-dpoutside}
If the only domain conditions that fail are a second revocable site, unequal routing costs, or demand in $(0,1]$
replica loads that is not on/off, and the demand never exceeds one replica load, then the value of the dynamic program
is an upper bound on $\OPT_{\Pcl}(\sigma,\omega)$.
\end{suppproposition}

\begin{IEEEproof}
The optimal plan of the dynamic program, with all served demand on its serving lease, is a feasible solution of the
cohort model of Section~\ref{sec:s-milp}: the capacity condition of the domain still holds, so the site capacity never
binds for its at most $N_Q+2$ live leases per site, and one replica carries the demand. Its objective there is the
program's value, since $\mu^{\mathrm{kv}}=0$. So $\OPT_{\Pcl}$, the MILP's optimum, is at most that value.
\end{IEEEproof}

With more than one client or LLM, demand above one replica load, $\mu^{\mathrm{kv}}>0$ or smaller capacities, the
program's value can lie below $\OPT_{\Pcl}$, because it neither counts GPUs nor charges $\mu^{\mathrm{kv}}$ nor checks
replica capacity; the program then refuses to run. The single-site evaluation applies the program per demand layer:
a borrower's overflow is cut into on/off layers of one replica, each paired with the lender layer that holds it, and
the sum over layers is its benchmark.

\subsection{Reporting Rules}
\label{sec:s-rules}

\emph{Grid and validity.} Ratios to the MILP or the LP are reported only for runs on the benchmark's grid with buffer
violations absorbed. Every multi-site run whose ratio to $\OPTsw$ or to the LP is reported routes on the slow grid, $\Delta_f=\Delta_s$, so that the run and the benchmark share one model and
Proposition~\ref{prop:s-lpbound}(b) applies; the single-site evaluation's dynamic program works on the runs' own
routing grid (Section~\ref{sec:s-dp}). A run with routing every minute and the slow-grid model bound each other
in neither direction, and a run whose violations become reclaims has no valid $\omega$; neither reports a ratio.

\emph{Lower bound at the time limit.} Each MILP runs with a time limit of \val{sa.cfg.tlimit}~s and a relative
gap of $10^{-4}$, inside a hard wall-clock limit of $360$~s that kills the job; a killed MILP leaves the LP. On the
benchmark instance of the revocation-loss study the slow-grid MILPs stop at the limit with relative gaps from
\val{se.gap.lo} to \val{se.gap.hi}, and the LP lies well below the MILP's dual bound (\val{se.e1.lp} against
\val{se.e1.dual}~USD at one day, incumbent \val{se.e1.inc}~USD). A run therefore reports $\ALG/\LB$ with
$\LB=\max(\mathrm{LP},\text{MILP dual bound})$, an upper bound on $\ALG/\OPTsw$, together with the ratio to the
incumbent and the gap; a ratio is exact only where the gap is at most $10^{-4}$. A ratio of two benchmarks at their
limits, $\OPTeager/\OPTsw$, is reported as the ratio of the incumbents with the bracket
$[\LB_{\mathrm{e}}/\mathrm{inc}_\omega,\ \mathrm{inc}_{\mathrm{e}}/\LB_\omega]$, which contains the true ratio, and
is exact only when both gaps are at most $10^{-4}$. A model above \val{se.maxvars} variables or above the memory
budget runs only alone.

\emph{Aggregation.} Medians over runs carry \val{sf.ci} percentile-bootstrap intervals of the median with
\val{se.boot.b} resamples; ratios of expectations, $\Exp[\ALG]/\Exp[\OPT]$, carry bootstrap intervals that resample runs. The
confirmation's statistics over weeks are those of its registration (Section~\ref{sec:s-prereg}). An interval over
weeks describes their spread; over four weeks the interval of a median lies within the range of the four values, and
we read it as that range.

\subsection{Validation and Reproductions}
\label{sec:s-validation}

Before any experiment, the simulator reproduces the independent theory checks, which implement the theory's
algorithms and benchmarks outside the simulator, in six groups of checks. Benchmarks: the cohort MILP against the
column MILPs of $\OPTsw$ and $\OPTeager$ on random core instances, also imported into the full model
(Proposition~\ref{prop:s-coremode}, Corollary~\ref{cor:s-coreeager} and the conjecture after it), and the dynamic
program against the MILP on single-site instances. Primal-dual: the vectorized algorithm against the reference
implementation, to $10^{-9}$, in candidate lists, raise counts and per-request values on the reference families,
tie-heavy families and the learning-augmented variant, and the inline rounding against the reference rounding. Lender
modes: the safe-site and i.i.d.-step schedules against the reference draws, and the adaptive lender against the
reference adaptive adversary. Offline values: the optimum on the single-LLM family and the revocable-only, siloed and
parking-permit optima. Single-site rule: ALG$^\ast$'s reaction rule and the insuring rule in a harness against the
exact single-site game, instance by instance. Ledger: in every run no lease dies before $s+D_k$, every demand minute is
served or on fallback exactly once, and the components add up to the total. Eight reproductions then regenerate the
ratios of the theory families with the simulator's policies from the reference instances and random draws: R1, the
fractional, analyzed and practical costs of Theorem~\ref{thm:reduction}(d); R2, the adaptive lower bound of
Theorem~\ref{thm:lower}(a); R3, revocable-only over the full menu (Proposition~\ref{prop:insurance}); R4,
notice-oblivious (Proposition~\ref{prop:s-notice-oblivious}); R5, siloed over shared (Proposition~\ref{prop:sharing});
R6, renewal; R7, the learning-augmented variant (Corollary~\ref{cor:learning}); and R8, RR-renew and Marking on the
single-LLM family (Theorem~\ref{thm:public}). Per-run values match the reference outputs to $10^{-9}$ relative and text
outputs line by line at print precision. The test suite passes in full at the manuscript's code version:
\val{se.tests.quick} tests of the quick suite and \val{se.tests.repro} tests that compare the reproductions with their
references. One check is numerical only: that renewal costs at most twice the accounted cost is numerically verified on
the instances of the theory checks' benchmark study, with no proof, and the test asserts it on exactly those instances.

\subsection{Seeds and Grids}
\label{sec:s-grids}

Table~\ref{tab:s-grids} lists the instance, the grid and the seeds of every experiment. A config seed fixes the time
alignment, i.e., the offsets into the lender and demand series, and the random parts of the instance (the regions of
the lenders and the load scenario of each); a policy seed fixes a policy's random draws; a lender seed fixes the draws
of a random schedule. The headline stranding cost is $\mu/\btilde=1$; the sweep $\mu/\btilde\in\{0.2,0.5,2\}$ runs on
the full grids of the single-site experiments and at the default point of the others. The confirmation ran its six parts
once, with \val{se.conf.runs} runs and \val{se.conf.notok} that did not finish; the guard study ran \val{se.e11.runs} runs.

\begin{footnotesize}
\begin{longtable}{@{}>{\raggedright\arraybackslash}p{0.12\textwidth}>{\raggedright\arraybackslash}p{0.34\textwidth}>{\raggedright\arraybackslash}p{0.3\textwidth}>{\raggedright\arraybackslash}p{0.17\textwidth}@{}}
\caption{Instances, grids and seeds of the experiments (IDs as in Table~\ref{tab:s-map-experiments}).}\label{tab:s-grids}\\
\toprule
Experiment & Instance and horizon & Grid & Seeds \\
\midrule
\endfirsthead
\toprule
Experiment & Instance and horizon & Grid & Seeds \\
\midrule
\endhead
\bottomrule
\endfoot
E1(a), Fig.~\ref{fig:notice}(b) & calibration only: every (tier, load scenario, lender, contract), \val{lend.rho.n} points & -- & -- \\
E1(b), Fig.~\ref{fig:loss}(a)(b) & one day, slow grid; four trace lenders with two layer sites each, two protected sites, LLMs M and L, four clients & $\rho\in\{1.5,2,4,8,16\}$ through a transfer fee; trace, eager and adaptive lenders & config $1$--$4$ $\times$ policy $0$--$2$ \\
E2, Fig.~\ref{fig:site}(a)(b) & tier M, one lender per run (the MaaS clusters and spot pools), one week, routing every minute; eight one-replica demand layers per borrower series, five series & $H\in\{0,1,2,5,10,15,30,60,120,240\}$~min, $\tau=1$ slot; load at the slower a5 rate & config $1$--$4$ under the trace lender at $\mu/\btilde=1$, config $1$ otherwise \\
E6(a), Fig.~\ref{fig:site}(c) & as E2, MaaS lenders & $\alpha_p/\alpha\in\{1.1,1.25,1.5,1.65,1.7,1.75,2,2.5,3\}$ & as E2 \\
E3 & one day, slow grid; E1(b)'s lenders, one region, LLM M & $b\in\{1,2,4,8,16,32\}$ borrowers, $1/8$ replica per client & alignments $1$--$4$ $\times$ policy $0$--$2$; confirmation: config $301$--$304$, policy $0$ \\
E5 & all lenders, one week, routing every minute & five correlation levels; short and long notice menus & alignments $1$--$4$ $\times$ policy $0$--$2$; confirmation: config $301$--$304$ \\
E7, Fig.~\ref{fig:savings}, Table~\ref{tab:e7} & all lenders, five regions, three tiers, full menu, one week, routing every minute & main: seven lender modes, \val{se.conf.main.runs} runs; seeds: \val{se.conf.seeds.runs} runs; second: further lenders and lagged demand, \val{se.conf.second.runs} runs; gap: the first day of weeks $301$--$304$, slow grid, reduced menu, merged LP & weeks = config $301$--$316$, lender seed = config seed, policy $0$; seeds part: policy $1$, $2$ on weeks $301$--$304$ \\
E7, development grid & as E7 & the trace lender and the stress lenders; \val{se.conf.grid.runs} runs & alignments $1$--$4$ $\times$ policy $0$--$2$ \\
E8 & the Azure conversation week replayed per second through the fluid runs' placements & smoothing $\{5,15,60\}$~min, three tiers; with a queue, waiting limits $W\in\{0,\val{sf3.q.w1},\val{sf3.q.wstar},\val{sf3.q.w10}\}$~s & alignments $1$--$4$, policy $0$ \\
E9 & one day; full and reduced menus & offered layers per lender $V\in\{1,2,4,8,16,32,64\}$ & alignments $1$--$4$, each timed job alone \\
E10(a), Figs.~\ref{fig:loss}(c), \ref{fig:public} & single-LLM family & $m\in\{2,4,8,16,32,64\}$, $\rho\in\{4,16,64\}$; adaptive ($T=16mD$), safe-site at the maximizing phase length, i.i.d.\ step at the maximizing $p$ ($T=3000$) & $30$ policy seeds, lender seed = policy seed \\
E10(b) & general core, one day, two LLMs, eight clients & $m\in\{2,4,8,16\}$, $\rho\in\{4,16\}$; safe-site and trace lenders & policy $0$--$9$ \\
E11, Fig.~\ref{fig:guard} & four one-day instances, routing every minute; the families of the theory lower bounds & instances: trace, eager, safe-site, i.i.d.\ at $p\in\{0.0124,0.05,0.2\}$, correlated, adaptive; families: adaptive, safe-site, i.i.d.\ at $p=0.5$, eager & instances: policy \val{se.e11.ps.lo}--\val{se.e11.ps.hi}; families: policy \val{se.e11.fam.ps.lo}--\val{se.e11.fam.ps.hi}, lender seed = policy seed under the safe-site and i.i.d.\ lenders \\
Families (confirmation) & the families of E11 and fresh instances of them & as E11; \val{se.conf.fam.runs} runs & policy \val{sf2.fam.seed.lo}--\val{sf2.fam.seed.hi}; critical-ratio renting, its ablation without insurance and RR-renew once per instance (seed \val{sf2.fam.seed.lo}) under the adaptive and the eager lender \\
S1 & the end-to-end week & one register row at a time (Table~\ref{tab:s-register}) and the rows of Section~\ref{sec:s-further-runs} & weeks $301$--$304$ \\
\end{longtable}
\end{footnotesize}

\subsection{Baseline Specifications}
\label{sec:s-baselines}

This section specifies every policy that a figure or table of the paper runs, beyond Sublet and critical-ratio renting
(Section~\ref{sec:sublet-renting} and Supplement~\ref{sec:s-guard-a9}). Every policy sees only the public data and its
own observations, under private reclaim information unless stated, acts at every slot on the slot's demand as revealed
at its start (Supplement~\ref{sec:s-time}), and buys one replica per lease. $d^{\max}_c(t)$ and $\bar d_c(t)$ are the maximum
and the mean of client $c$'s demand over the routing intervals of slot $t$, in replica loads; $j=j_c$ is its LLM.

\emph{Shared rules.} (i)~Contract: $k^\ast(\ell)$ is the cheapest revocable contract offered at site $\ell$ (ties by
the shorter billed term, the longer notice, the index); a contract never announced within the horizon counts as
protected. The $\bar k$ rule buys instead critical-ratio renting's base contract $\bar k(\ell,j)$: within each
guaranteed period, it keeps among the undominated revocable contracts of $\ell$ those with the shortest notice that
reaches $\max\{\Hstarmu,\Hstarbeta\}$ for LLM $j$, or those with the longest notice if none reaches it, and
$\bar k(\ell,j)$ is the cheapest contract kept, with the ties of $k^\ast$. (ii)~Sites: site $\ell$ is usable
for client $c$ if $\delta_{c\ell}+g_ja_{\ell k}<q_j$ for its contract $k$, and its score is the rent and routing cost
$g_ja_{\ell k}+\delta_{c\ell}$; a purchase goes to the usable site of least score whose free capacity
fits, ties by a fixed site order. (iii)~Release: a release decided inside a lease's billed term waits until the term
ends, since releasing earlier saves nothing, and is cancelled if the lease is needed again. A baseline ignores notices
unless its rule says otherwise; after a death the deficit reappears and is bought again.

\emph{References.} All-fallback serves every request from fallback; its bill is the denominator of $r_0$, $W_0$ and
every other cost over all-fallback.
Provision for peak is an analytic cost with hindsight: own capacity at each borrower's peak overflow at the cheapest
protected price for the whole horizon, $\sum_b g_{j_b}(\mathrm{peak}_b-C^0_b)a_{\mathrm p}T$ in overflow accounting, with $\mathrm{peak}_b$ and $C^0_b$ the
borrower's peak smoothed demand and own capacity in replica loads (Supplement~\ref{sec:s-register}).

\emph{Greedy renting.} Per client $c$ at slot $t$ the target is $N_c(t)=\lceil d^{\max}_c(t)\rceil$ (with unbounded replica
capacity, $\mathbf 1[d^{\max}_c(t)>0]$). If $c$ holds fewer leases, it buys the deficit at the best usable sites with
$k^\ast$; if more, it releases the surplus, highest rent first, then latest start. \emph{Greedy, back-off} adds a site
back-off: when an own lease at $\ell$ ends by a reclaim or a buffer violation at slot $t$, $b_\ell\leftarrow1$ if
$\ell$ was never backed off or $t>u_\ell+2b_\ell$, else $b_\ell\leftarrow\min(2b_\ell,b_{\max})$, and
$u_\ell\leftarrow t+b_\ell$; purchases avoid $\ell$ while $t\le u_\ell$, with $b_{\max}$ one day.

\emph{Per-borrower ski rental} runs once per borrower, with no sharing, and sums the costs. Replica layer $v$ of client
$c$ is active while $d^{\max}_c(t)>v-1$; it counts the consecutive active slots $r_v$ and inactive slots $i_v$. A layer
without a lease buys at its best usable site $\ell$ once $r_v\Delta_s>s_0=\btilde_{j\ell k}/(q_j-g_ja_{\ell k})$, the
break-even time of the single-site core (prices per unit time), and releases once $i_v>0$; a reclaimed layer that is still active buys again
in the slot in which it observes the death.

\emph{SpotHedge-style}~\cite{supp-mao2025skyserve}. The clients of one LLM with the same set of usable sites form a pool,
one SpotHedge instance; its zones are the lenders with a usable site. The pool's target $N_{\mathrm{Tar}}$ starts at
$\lceil\sum_c\bar d_c(0)\rceil$ and moves to $N_{\mathrm{Can}}(t)=\lceil\sum_c\bar d_c(t)\rceil$ once
$N_{\mathrm{Can}}$ has stayed above it, or below it, for $10$~min; the pool runs $N_{\mathrm{Tar}}+\NExtra$ replicas. A
notice on a pool lease in zone $z$ moves $z$ from the active to the preempting zones, and all preempting zones become
active again when fewer than two active ones remain (SkyServe's Algorithm~1); a zone becomes active again when a pool
replica there turns warm, and a noticed lease no longer counts toward the target. Replicas are launched one at a time
in the cheapest active zone that holds none of the pool's replicas, else in the cheapest active zone, at a random
usable site there; a surplus is released from the most expensive zone first. Adaptations: zones are lenders, the
trigger is the notice, and the simulator's min-cost routing and fallback stand for SkyServe's load balancer and dynamic
fallback. The comparison runs $\NExtra=0$, its cheapest setting in the redundancy runs (Section~\ref{sec:s-redundancy}). The
spare variants run $\NExtra\in\{1,2\}$ per pool, also while $N_{\mathrm{Tar}}=0$, or per LLM with the $\bar k$ contract,
as SkyServe's per-service $\NExtra$: the LLM's $\NExtra$ spares go to its pools in decreasing $N_{\mathrm{Tar}}$, none
to a pool with $N_{\mathrm{Tar}}=0$.

\emph{CoCaR-style}~\cite{supp-qiu2026joint}. In windows of $W=60$~min it solves, at each window start $t_0$, the LP
relaxation of placement and routing over the window and rounds it: variables are new single-replica leases per (LLM,
site, contract) with contracts $k^\ast(\ell)$ and the cheapest protected contract of $\ell$, the number of held leases
kept (at least those inside their billed term), and the routed loads per client, site and slot. The cost is the
purchase charge $\beta_{j\ell}+g_ja_{\ell k}\max(W,\taupay_k)$, the rent of kept leases, routing and the fallback of
unserved demand; a new replica serves, in each slot, the share of the slot after it is warm, and site capacities bind.
The demand of the window is the previous window's realized slot means (slot $0$'s revealed mean in the first window).
Counts are rounded to $\lfloor n\rfloor$ plus a Bernoulli trial of the fraction, capacity overruns are repaired by
dropping the replica of least LP benefit, and the plan is executed at $t_0$; inside the window the policy does nothing.

\emph{RetroRenting-style}~\cite{supp-narayana2020retrorenting}. Per client a stack of instances $i=1,2,\dots$ each holds at
most one lease and sees the residual $x(t)=\min(\max(\bar d_c(t)-(i-1),0),1)$. At its site $\ell$ with contract $k$ the
gain of slot $t$ is $x(t)(1-\delta_{c\ell}/q_j)-g_ja_{\ell k}/q_j$ and the fetch cost $M=\btilde_{j\ell k}/(q_j\Delta_s)$,
both in units of one slot of fallback, and $P$ is the prefix sum of the gains. Not hosting, it fetches when $P(t-1)-\min_{t_e<s\le t-1}P(s-1)\ge M$, with
$t_e$ the last eviction; hosting, it evicts when $P(t-1)-\max_{t_f<s\le t-1}P(s-1)<-M$, with $t_f$ the last fetch
(RetroRenting's Algorithm~1). \emph{RetroRenting-style, lagged} applies this rule to the slots up to $t-1$ and acts at
$t$; \emph{RetroRenting-style} includes slot $t$. A death is a forced eviction, after which a fetch needs fresh
evidence. \emph{RetroRenting, $\tau\geq1$~h} is RetroRenting-style restricted to contracts whose guaranteed period is at
least one hour; a site without one is not usable.

\emph{Notice-layer policies.} \emph{Greedy + notice layer} is greedy renting's planning (the target $\lceil
d^{\max}_c(t)\rceil$, the surplus released at once) with the whole notice layer of critical-ratio renting: the $\bar k$
contract with its commitment rule, insurance, make-before-break and site marking. \emph{RetroRenting + notice layer} is
RetroRenting-style with the $\bar k$ contract and make-before-break adapted to the stacks: an instance whose lease receives a
notice detaches it at the latest slot at which a replacement with the largest load time of the LLM over the client's
usable sites is still warm by the lease's end, before it reads the slot's results, and buys the replacement at its
cheapest usable site without an own lease under notice (the cheapest usable site if each has one); the detached lease
serves until its death and is never released.

\emph{Guarded configurations.} \emph{Greedy + guard} is Algorithm~1 with projection around greedy renting, with
Sublet's guard parameters. The one-way configurations run Algorithm~1 without projection: \emph{Sublet, one-way} around
critical-ratio renting with Sublet's parameters; \emph{Greedy + one-way guard} and \emph{Lagged RetroRenting + one-way
guard} around greedy renting and RetroRenting-style, lagged, at the per-LLM allowance $\min\{B_0,\kappa\Bon\}$ with
$B_0$ one fresh replica per client and $\kappa=10$; and, labeled with its share, Lagged RetroRenting + one-way guard at
the constant allowance $B(t)=B_0$, \val{ev.ms4.share} of the run's own all-fallback bill. All use $\gamma=1$, the safe
expert $\Comb_{\gamma'}(\FB,\PD)$ and T0g.

\emph{Decomposition of critical-ratio renting.} \emph{Critical-ratio planning} is its target and release rules alone,
with $k^\ast$ and without make-before-break, site marking, the commitment rule and insurance. Each ablation removes one
rule: make-before-break; the commitment rule (always $\bar k$); insurance; the contract rule ($k^\ast$ wherever the rules
read $\bar k$, which also drops the commitment rule); site marking (the static site order).

\emph{Lagged demand.} A lagged variant acts at slot $t$ on the demand of slot $t-1$ (zeros at $t=0$; CoCaR-style's
later windows are causal already, and RetroRenting-style uses its lagged build); a guarded policy lags its inner
policy only, and the guard's test reads the realized slot, which it bounds.

\emph{Transplants, protected-only renting and MPC.} A transplant runs a primary baseline with the $\bar k$ contract in
place of $k^\ast$: greedy renting, ski rental, SpotHedge-style and RetroRenting-style buy $\bar k(\ell,j)$ and score sites
with it, and CoCaR-style takes the contract set $\{\bar k(\ell,j)$, the cheapest protected contract$\}$.
\emph{Protected-only renting} is critical-ratio renting with every client that has a usable protected site insured: it
buys only the cheapest protected contract at its usable protected sites, by score, with the insured threshold and the
release rule of critical-ratio renting, and never holds a revocable lease; a client without such a site is served by
fallback. Its runs therefore do not depend on the lender. \emph{MPC} is a receding-horizon LP on CoCaR-style's contract
sets: every slot it solves a multi-stage LP over the next $W=60$~min, with per-stage purchases, active and kept counts,
each purchase active through its billed term and serving its warm share, the noticed leases counted until their
deaths, routing aggregated per client and site region, and site capacities; it rounds the first stage to the nearest
integer and executes it. Its forecast holds the last revealed slot mean (persistence); the tuning grid adds an
exponential moving average with weight $0.5$, and the oracle forecast, the realized demand of the window at MPC's as-built
setting, gives a lookahead reference that no comparison set contains.

\emph{Tuned settings.} Greedy renting, ski rental, SpotHedge-style, CoCaR-style, RetroRenting-style and MPC each have
a grid of their existing knobs and the contract rule, the as-built setting first, $68$ configurations in all; the data
file \url{e7r_grid.csv} and the public registration list the grids. Rule T selects the configuration of
least median $r_0$ under L-tr over the tuning weeks, ties by grid order; rule W the configuration of least median
$W_0$, ties by the median $r_0$ under L-tr, then grid order; a configuration with a missing run is not eligible.
Sublet is not tuned.

\emph{Policies of the theory and of the supplementary figures.} A2 is the truncated-window primal-dual algorithm of
Theorem~\ref{thm:reduction}(d), with its fractional cost and two roundings ($\bar r=1$ and the theory $\bar r$); A3 is
A2 with renewal, a release timer and a reclaim handler, and ``A3, rotation'' re-buys after a reclaim at the next site of
a cyclic order, as RR-renew does; A4 is A3 with randomized marking for its site choice under public reclaim
information. The two-timescale PD plans in a slow loop with the primal-dual algorithm on truncated
windows, renewal, site rotation, the contract and notice rules and redundancy, and routes every interval, with a reclaim
handler; the PD heuristic is it with unit rounding and $k^\ast$. The round-robin re-buying of A3 and of the
two-timescale PD draws replacement sites that cost at most twice the cheapest (RR-renew uses every site), a design
choice that no run varies. RR-renew and Marking are the policies of
Theorem~\ref{thm:public}(a) and~(c), Marking under public reclaim information. ALG$^\ast$ is the single-site rule of
Theorem~\ref{thm:notice}, and Pre-warm and Always cold force one of its two reactions. Notice-oblivious runs ALG$^\ast$,
A2 or the two-timescale PD planning as if $H_k=0$, releasing a noticed lease at the notice; Revocable-only runs them
without the protected contracts.

\subsection{Further Runs}
\label{sec:s-further-runs}

The runs of this section extend the confirmation of Section~\ref{sec:s-prereg}. They were specified before any of
them ran, with the programs that analyze them and the program that selects the tuned settings fixed by their SHA-256
hashes; every part runs once from one code version; every option added for them defaults to the confirmation's
behavior, and the code at the defaults reproduces the earlier runs bit for bit. They change neither the confirmation's
hypotheses, nor its analysis, nor its outcomes. No parameter of a policy is chosen on the weeks 301--316: the tuned
settings are selected on the development weeks 113--116 and confirmed on 121--124, and every other setting is the
as-built one. No policy has lookahead except MPC with the oracle forecast, a labeled reference. Public copies of the
registrations are at \url{https://github.com/yebof/sublet}. Every analysis reports sign counts, medians and min--max
over weeks or cells, and no $p$-value, since the weeks are rotations of one series; margins are a baseline's cost minus
Sublet's, positive when Sublet costs less, with a missing run counted as a loss; and every policy, lender and cell is
reported in full, whatever the sign.

The studies are the following. Causal demand runs every policy of the comparison on the demand of the previous slot
(Section~\ref{sec:s-causal}). Held-out calibration calibrates the lenders on one window of their series and runs
on another (Section~\ref{sec:s-oos}); the demand's hour-of-week profile, each region's own capacity and the demand
scale are fitted on the earlier half of their series (Supplement~\ref{sec:s-register}), and each cell follows
held-out demand weeks. Sublet's sensitivity, redundancy with spares, the request-level
replay and scaling are reported in Sections~\ref{sec:s-sens} to~\ref{sec:s-scale}. Stronger baselines add the
transplants, protected-only renting, the spare variants, MPC and the tuned settings (Section~\ref{sec:s-x4}). The
stress regimes add six lenders (Section~\ref{sec:s-x5}); two of them are i.i.d.\ at $p=0.0005$ and $p=0.002$ per site
and slot, the 14.71\% and 45.61\% of spot requests that SpotLake saw interrupted within 24~h at high and at low
availability scores~\cite{supp-lee2022spotlake}, converted to a constant hazard per five-minute site-slot and rounded down
(a derived conversion), and the adaptive lender of Theorem~\ref{thm:lower}(a) enters $W_0^+$ through its equivalence
with the eager lender, since under per-site coupling and guaranteed periods of at least one slot both announce every
lease at the end of its guaranteed period. A second set of runs, specified and fixed in the same way and run once from
a later code version, adds spend caps (Section~\ref{sec:s-caps}) and the request-level replay with a queue
(Section~\ref{sec:s-replay-queue}).

\subsection{Pre-Registration of the Confirmation}
\label{sec:s-prereg}

The end-to-end confirmation of Section~\ref{sec:evaluation} was registered after a pilot on separate development weeks
and before any of its runs. The registration fixed the policies, the cells, the hypotheses with their thresholds and
consequences, the definitions, and the analysis program, identified by its SHA-256 hash
\begin{center}
\devcode{\val{spr.sha}};
\end{center}
every part of the confirmation checked this hash before it started and would have refused to run on another value.
The confirmation ran once, on \val{ev.weeks} fresh weeks: config seeds of the end-to-end benchmark that neither
development nor the pilot had run, that is, fresh offsets into the same one-week series. This subsection states the
registered content in the paper's names. Supplement~\ref{sec:s-confirmation} reports every part of the confirmation,
and Table~\ref{tab:ms5b-outcomes} the measured outcome of each hypothesis.

\emph{Policies.} Part main runs Sublet, critical-ratio renting alone, the seven primary baselines (Greedy renting;
Greedy, back-off; Per-borrower ski rental; SpotHedge-style with $\NExtra=0$; CoCaR-style; RetroRenting-style;
RetroRenting-style, lagged), RetroRenting, $\tau\geq1$~h, the two notice-layer policies, Sublet, one-way, Greedy +
guard, Lagged RetroRenting + one-way guard ($B_0$ = \val{ev.ms4.share} of the all-fallback bill), critical-ratio
planning, the five ablations of critical-ratio renting and the two-timescale PD; Supplement~\ref{sec:s-baselines}
specifies each. Sublet is Algorithm~1 with projection around critical-ratio renting at the per-group allowance
$\min\{\Wk,\LBprime\}$, which the pilot selected. Table~\ref{tab:s-prereg-tags} lists the lender modes, whose tags the
tables of Supplement~\ref{sec:s-confirmation} print.

\begin{table}[t]
\centering
\caption{The lender modes of the confirmation and their tags.}
\label{tab:s-prereg-tags}
\footnotesize
\begin{tabular}{@{}>{\raggedright\arraybackslash}p{0.16\textwidth}>{\raggedright\arraybackslash}p{0.78\textwidth}@{}}
\toprule
Tag & Lender \\
\midrule
L-tr & the trace lender \\
L-eg, L-ss, L-co & the eager lender; the safe-site lender; the correlated lender with all lenders in one group \\
L-iid-$p$ & the i.i.d.\ lender that announces a reclaim with probability $p$ per site and slot \\
L-hon & the honoring lender: no announcement, refusal or buffer violation, so every lease lives until the platform
releases it or the horizon ends \\
L-vr, L-rf, L-ad & the trace lender with buffer violations as reclaims without notice; the trace lender refusing
purchases on unavailable layers; the adaptive lender of Theorem~\ref{thm:lower}(a) \\
\bottomrule
\end{tabular}
\end{table}

\subsubsection{Cells}
\label{sec:s-prereg-cells}

The confirmation runs every cell below once and reports it in full, losses included.
(a)~\emph{Primary:} config seeds 301--316 of the end-to-end benchmark (the weeks 301--316), lender seed equal to the
config seed, policy seed 0, under L-tr, L-eg, L-ss, L-co, L-iid-0.05, L-iid-0.2 and L-hon, every policy of part main;
policy seeds 1--2 on weeks 301--304 for Sublet, Greedy renting and RetroRenting-style. Critical-ratio renting has no
random draw, so its seeds 1--2 would repeat seed 0 and are not run.
(b)~\emph{Secondary, weeks 301--304:} L-vr, L-rf and L-ad; the P99.9 lease buffer under L-tr; the i.i.d.\ lender at
$p\in\{0.1,0.34,0.5,0.8,1\}$ ($p=0.05$ and $0.2$ are in (a), and $p=0$ is L-hon), for Sublet, critical-ratio renting,
Greedy renting, Greedy, back-off, SpotHedge-style with $\NExtra=0$, CoCaR-style, RetroRenting-style, RetroRenting,
$\tau\geq1$~h, the two notice-layer policies, Greedy + guard and Lagged RetroRenting + one-way guard; demand lagged by
one slot for critical-ratio renting, Sublet (its inner policy lagged) and Greedy renting, with RetroRenting-style,
lagged beside them; the short and long menus of the redundancy study at its config seeds 301--304 under the trace
lender and one shock group of all lenders, for Sublet, critical-ratio renting, SpotHedge-style with $\NExtra=0$, both
RetroRenting-style rules and Lagged RetroRenting + one-way guard; and the gap days, the first day of each of the weeks
301--304 on the reduced menu, with the merged LP bound.
(c)~\emph{Sharing:} config seeds 301--304, $b\in\{1,2,4,8,16,32\}$ borrowers, $u=8$ client units per replica,
$\mu=\btilde$, shared and siloed, with the shared LP bound per cell and MILP brackets.
(d)~\emph{Families:} critical-ratio renting, its ablation without insurance, Sublet, Greedy + one-way guard, Lagged
RetroRenting + one-way guard, Greedy + guard, RR-renew and Marking, on the guard study's family instances at policy seeds 13--22, and on fresh instances disjoint from those, from the pilot's and from the theory
checks': F1, the family of Theorem~\ref{thm:lower}(a) under its adaptive lender, at
$(m,\rho)\in\{5,10\}\times\{7,24\}$ with $(\tau,H,T)=(3,2,72)$; F2, the same family under the safe-site lender and the
i.i.d.\ lender at $p=0.5$ with paired seeds, and under the eager lender, at the same $(m,\rho)$ with
$(\tau,H,T)=(3,2,144)$; F3, the insurance instance of Proposition~\ref{prop:insurance}, at $\beta\in\{4,24\}$ and
$T=96$; policy seeds 13--22 and exact OPT. Under the adaptive and the eager lender the lender seed is fixed at 0, so a
policy without random draws gives one run per instance whatever the policy seed; it is counted once per instance, and
on the guard study's instances under these lenders its runs repeat the pilot's and are not counted.
(e)~\emph{Continuity:} the end-to-end development grid and the guard study's held-out cells, labeled development-exposed.

\subsubsection{Hypotheses}
\label{sec:s-prereg-hyp}

Table~\ref{tab:s-prereg-hyp} states the hypotheses with the values that the pilot determined (H4's wording, H5's
kind and H6's threshold). Sublet in every hypothesis is the policy above.

\begingroup\footnotesize
\begin{longtable}{@{}>{\raggedright\arraybackslash}p{0.05\textwidth}>{\raggedright\arraybackslash}p{0.14\textwidth}>{\raggedright\arraybackslash}p{0.75\textwidth}@{}}
\caption{The registered hypotheses.}
\label{tab:s-prereg-hyp}\\
\toprule
ID & Kind & Statement and threshold \\
\midrule
\endfirsthead
\toprule
ID & Kind & Statement and threshold (continued) \\
\midrule
\endhead
\bottomrule
\endlastfoot
H1 & primary, trace & On the 16 weeks (L-tr, policy seed 0) Sublet's $r_0$ is below the per-week minimum over the
primary baselines in at least 12 of 16 weeks (one-sided sign test, $p=0.0384$, descriptive under the dependence
below), and the median paired margin over that minimum is at least 0.02 of the all-fallback bill with a week-bootstrap
95\% interval above 0. \\
\addlinespace
H2 & primary, robustness & Per week, Sublet's $W_0<1$ in 16 of 16 weeks and below the $W_0$ of every primary
baseline in 16 of 16 weeks; the median of Sublet's $W_0$ is at most 0.85. \\
\addlinespace
H2b & secondary, robust competitors & Sublet's $W_0$ is below that of RetroRenting, $\tau\geq1$~h, Greedy + guard
and the two notice-layer policies in 16 of 16 weeks. The paper says that Sublet has a lower worst case than every
baseline only if H2 and H2b both hold; with H2 alone it names the primary baselines. \\
\addlinespace
H3 & primary, certificate & In every guarded run of the confirmation (Algorithm~1 with and without projection, in
every experiment) the per-run certificate holds, with $\mathrm{ALG}(t)+R(t)\le\gamma C_S(t)+B(t)$ plus its tolerance at every
executed slot, from the ledger; no run of Algorithm~1 with projection in which $S$ follows FB at every slot and T0g
stays in its bound form aborts. Aborts, switches of $S$, robust-form slots, projected slots, dropped actions and uses of
the candidate K0 are reported. \\
\addlinespace
H4 & primary, families & On every F1 and F2 run that cell (d) counts (the fresh instances, and the guard study's
instances under the safe-site and the i.i.d.\ lender), critical-ratio renting equals RR-renew in total cost and
purchase count, and Sublet projects in no such run. F3 is reported against Greedy + one-way guard, Lagged
RetroRenting + one-way guard and critical-ratio renting alone, with no criterion. The deployed policy equals RR-renew
on F1 and F2. \\
\addlinespace
H5 & primary & On the sharing instances at config seeds 301--304, the median over the seeds of Sublet's ALG/LB is at
most that of Lagged RetroRenting + one-way guard ($B_0$ = \val{ev.ms4.share} of the all-fallback bill) at every $b$,
and the median over the seeds of Sublet's shared ALG/LB is below that of Sublet siloed at every $b\ge2$. \\
\addlinespace
H6 & secondary, price of the guard & The median of $r_0(\text{Sublet})-r_0(\text{critical-ratio renting})$ over the
trace and stress week runs of cell (a) is at most 0.01 of the all-fallback bill. \\
\end{longtable}
\endgroup

\emph{Consequences.} If H1 fails while H2 holds, the headline becomes robust savings at trace parity: the paper names
for each week the primary baselines with $W_0>1$ and places Sublet's trace cost within the measured band of
greedy renting and RetroRenting-style; if H2 fails, the claim of saving under every lender is dropped and the share of
weeks and lenders with $W_0<1$ is reported. A certificate or envelope violation in H3 is a bug or a wrong proof: the run
is traced, and until it is resolved the paper claims no certificate for that class of runs; an abort while $S$ follows
FB and T0g is in its bound form refutes Proposition~\ref{prop:noabort}, and the aborts are reported. If critical-ratio
renting differs from RR-renew on a run that H4 counts, the identity is not claimed, Theorem~\ref{thm:public}(a) is cited
for RR-renew only, and the family results of critical-ratio renting are reported as measured; if Sublet projects on a
counted run, H4 states the identity for critical-ratio renting and the number of runs in which Sublet projects. If H5
fails, the sharing claim leaves the main text and the sharing study is reported as measured. A failed H2b or H6 is
reported as measured.

\subsubsection{Definitions}
\label{sec:s-prereg-def}

Per week $w$ and policy $p$, $r_0(w,p)$ is the run's cost over the all-fallback bill under L-tr and $W_0(w,p)$ the
largest $r_0$ over the five stress lenders (L-eg, L-ss, L-co, L-iid-0.05, L-iid-0.2). The revocation cost is
$\mathrm{RC}(w,p,M)=r_0(w,p,M)-r_0(w,p,\text{L-hon})$ for the same week, policy and policy seed: what the lender's
announcements, refusals and violations add to the policy's bill, its reactions included. Under L-tr it includes the
refusals of purchases in announced bands; it can be negative when the policy's path under L-hon is worse, and it is
reported as measured. The stress-intensity curve plots $r_0$ against the i.i.d.\ lender's $p$ over the grid of (a) and
(b), with each policy's first $p$ at which $r_0>1$.

\emph{Statistics.} Per week the paired difference is $\Delta_w=r_0(w,\text{best})-r_0(w,\text{Sublet})$, with best
the per-week minimum over the comparison set. A one-sided sign test (12 of 16 gives $p=2517/65536=0.0384$), the median
of $\Delta_w$ with a week-bootstrap 95\% percentile interval (10,000 resamples of the 16 weeks, seed 20261031) and the
one-sided Wilcoxon signed-rank test are reported.

\emph{Dependence.} Every week covers the same availability and demand series, rotated, so the tests and intervals
are descriptive summaries of the 16 weeks, and every week's result is shown.

\emph{Missing runs.} A run that crashes, is killed for memory or time, or has an invariant failure is rerun once with
the same seeds and code. If it fails again, the week counts as a loss for Sublet in every hypothesis that uses that run,
whichever policy's run is missing, and the failure is reported.

\emph{Deviations and clarifications.} The pilot fixed the registered rules stated above. The registration also
lists, each with its reason, seven deviations from the design it was registered on (H3's abort clause, the rule by
which an abort refutes Proposition~\ref{prop:noabort}, the runs that H3's endpoint selects, the allowance of the
guarded comparison rows, RetroRenting + notice layer as built, empty demand in critical-ratio renting, and the
hypotheses of Proposition~\ref{prop:noabort}) and clarifications of details that the design left open; the public
copy of the registration at \url{https://github.com/yebof/sublet} (file \url{design/sublet_v2_prereg.md}) gives them
in full. In H3's consequence an abort refutes Proposition~\ref{prop:noabort} only by a failure of its bound with $C_S\ge0$
before the abort and every logged value finite, or of its premise, T0g's soundness under the sale-rule hypothesis,
beyond the LP-explained bookings, while rounding and routing-LP aborts still count as aborts in H3's endpoint. Before the
confirmation an independent audit of the guard found no wrong step in the proofs of Lemma~\ref{lem:onlinelb},
Corollary~\ref{cor:ratio} at the per-group allowance, Lemma~\ref{lem:projection} and
Proposition~\ref{prop:noabort}.

\FloatBarrier
\section{Additional Figures and Tables}
\label{sec:s-figures}

This section gives the supplementary figures and tables of the evaluation (Section~\ref{sec:evaluation}), grouped by
what they measure, and names experiments and policies as Supplement~\ref{sec:s-baselines} does; where a figure or a table prints an experiment's ID,
Table~\ref{tab:s-map-experiments} maps it. Three conventions recur. The all-fallback bill is the cost of serving every
request from fallback, and every ``cost / all-fallback'' is a cost over it. Lagged RetroRenting + one-way guard ($B_0$ = \val{ev.ms4.share} of the
all-fallback bill), drawn and printed with this suffix, is Algorithm~1 without projection around the lagged
RetroRenting-style rule, with $\gamma=1$ and the constant allowance $B(t)=B_0$, a share of the run's own all-fallback
bill (Supplement~\ref{sec:s-baselines}); with a constant allowance Corollary~\ref{cor:ratio} gives it no ratio, while
Theorems~\ref{thm:envelope} and~\ref{thm:fullmodel} cover its runs. Without this suffix, ``Lagged RetroRenting +
one-way guard'', ``Greedy + one-way guard'' and ``PD heuristic + one-way guard'' run at the per-LLM allowance
$\min\{B_0,\kappa\Bon\}$, with $B_0$ one fresh replica per client and $\kappa=10$. Intervals are \val{sf.ci} percentile-bootstrap intervals of the median unless a caption says otherwise.

\FloatBarrier
\subsection{The Revocation Loss and Public Reclaim Information}
\label{sec:s-fig-loss}

\begin{figure}[!htbp]
\centering
\includegraphics[trim=0 6.4pt 0 3.4pt,clip]{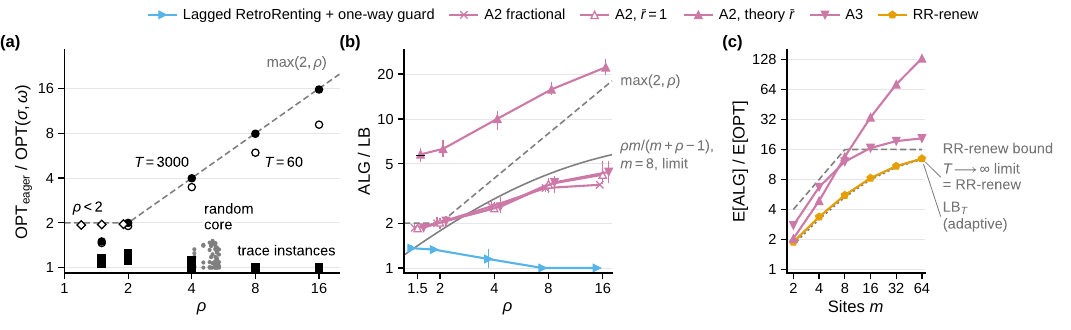}
\caption{The revocation loss. (a)~$\OPTeager/\OPTsw$ on the tight instance of Theorem~\ref{thm:reduction}(b)
($T=\val{ev.l.t60}$ and \val{ev.l.t3000} slots), an instance with $\rho<2$, random core instances (grey dots) and
one-day trace instances (squares); dashed: $\max(2,\rho)$. (b)~ALG/LB under the adaptive lender on the trace
instances; the guarded rule is not Sublet; A2 with $\bar r=1$ and A3 agree within \val{ev.l.a3.a2r1}; grey: the limit
of $\LB_T$ at $m=\val{ev.l.lim.m}$; ticks: ALG over the MILP's incumbent where it differs by over one percent.
(c)~$\Exp[\ALG]/\Exp[\OPT]$ at $\rho=\val{ev.l.rho}$ under the lender of Theorem~\ref{thm:lower}(a),
$T=\val{ev.l.cT}\,mD$; dotted: $\LB_T$; RR-renew's bound: Theorem~\ref{thm:public}(a).}
\label{fig:loss}
\end{figure}

\begin{figure}[!htbp]
\centering
\begin{minipage}[c]{0.49\textwidth}
\centering
\includegraphics[trim=0 7.1pt 0 8.5pt,clip]{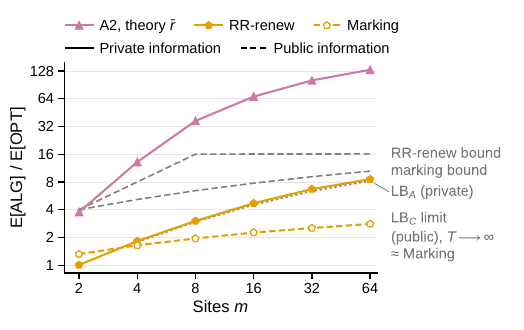}
\end{minipage}\hfill
\begin{minipage}[c]{0.49\textwidth}
\caption{Private against public reclaim information at $\rho=\val{ev.l.rho}$, each class under the oblivious lender of
its own lower bound; \val{ev.l.seeds} runs per point, i.i.d.\ runs at $T=\val{ev.l.tiid}$. $\LB_A$:
Theorem~\ref{thm:lower}(c); $\LB_C$: the limit of Theorem~\ref{thm:public}(b), within \val{ev.l.mark.lim} of Marking;
RR-renew and Marking bounds: Theorem~\ref{thm:public}(a), (c).}
\label{fig:public}
\end{minipage}
\end{figure}

The runs of this subsection measure the revocation loss on one-day trace instances, the value of public reclaim
information on the single-LLM family $\Fam(m,\rho,2,1)$ of Section~\ref{sec:revocation-lower}, and the same question
on general core instances with several LLMs. Figs.~\ref{fig:loss} and~\ref{fig:public}, which
Section~\ref{sec:eval-loss} summarizes, give the main results. In
Fig.~\ref{fig:loss}(b), on these instances, which leave the multi-site core, Lagged RetroRenting + one-way guard
costs a median \val{ev.l.bl5g.lo} times LB at $\rho=\val{ev.l.rho.lo}$ and \val{ev.l.bl5g.hi} in every run from
$\rho=\val{ev.l.rho.8}$ on, where serving all demand on fallback is optimal; its certificate held in all
\val{ev.l.cert} runs, and in the \val{ev.l.cert.b} aborted ones the safe expert followed $\FB$ after the abort. The
instance with $\rho<2$ of Fig.~\ref{fig:loss}(a) reaches \val{ev.l.small}. Under a common lender, the value of public
information depends on the lender: at $m=\val{ev.l.mmax}$ the best private policy costs \val{ev.l.vpi.ss} times the
best public one under the safe-site lender and \val{ev.l.vpi.iid} times under the i.i.d.-step lender.

\begin{figure}[!htbp]
\centering
\includegraphics[trim=0 7.1pt 0 3.4pt,clip]{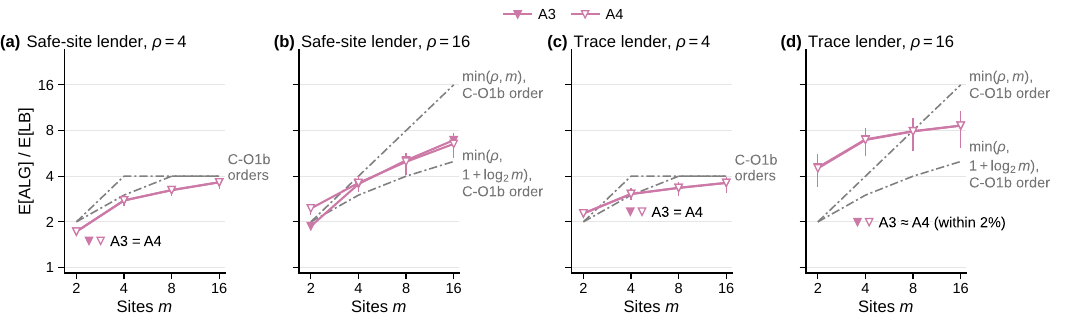}
\caption{A3 (private) against A4 (public reclaim information) on general core instances: one day of $T=288$ slots,
$m$ synthetic sites, two LLMs, eight on/off clients from one borrower's trace overflow, one contract with $\tau=2$ and
$H=1$, $\rho$ set by the loading cost. $\Exp[\ALG]/\Exp[\LB]$, LB the MILP's dual bound, with bootstrap intervals
over \val{sf.e10b.runs} seeds per point (\val{sf.e10b.empty} without overflow). (a),~(b)~Safe-site and (c),~(d)~trace
schedule. Grey (``C-O1b''): the orders $\min(\rho,m)$ and $\min(\rho,1+\log_2m)$ of
Conjecture~\ref{conj:s-core-upper}, not bounds.}
\label{fig:s-sf_e10b}
\end{figure}

Fig.~\ref{fig:s-sf_e10b} leaves the family. On general core instances A4, which reads public reclaim information,
equals A3 at $\rho=4$ under both lenders and lies within \val{sf.e10b.agree} of it under the trace lender at
$\rho=16$. Under the safe-site lender at $\rho=16$ it costs more at $m=2$ (\val{sf.e10b.a4.m2} against
\val{sf.e10b.a3.m2}, disjoint intervals), and from $m=4$ on each ratio lies inside the other's interval.
No ratio grows faster in $m$ than the order $\min(\rho,m)$. These runs are evidence on, not a test of, the conjecture that the
orders of Theorem~\ref{thm:public} extend to the multi-site core (Conjecture~\ref{conj:s-core-upper}):
the instances are small and LB is a MILP dual bound.

\FloatBarrier
\subsection{One Site}
\label{sec:s-fig-site}

The single-site study measures the value and the price of notice at one site, on reclaim episodes of the lender
traces (Fig.~\ref{fig:site}, Section~\ref{sec:singlesite}). A further study measures when protection pays.

\begin{figure}[!htbp]
\centering
\includegraphics[trim=0 5.3pt 0 0.6pt,clip]{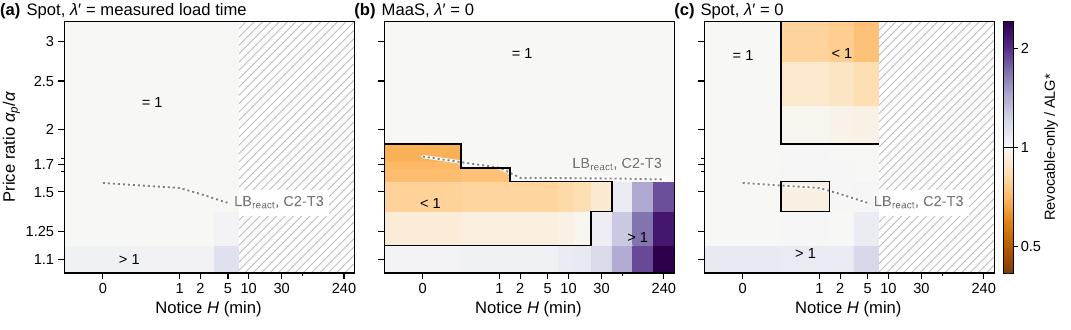}
\caption{When protection pays (as Fig.~\ref{fig:site}(c), $\mu=\btilde$): revocable-only leasing's cost over
ALG$^\ast$, the median over (lender, series, alignment) triples of the layer-summed ratio, against $H$ and
$\alpha_p/\alpha$; above $1$ insuring pays. (a)~Spot pools at the measured load time $\lambda'$ of the protected site;
(b)~MaaS clusters and (c)~spot pools at $\lambda'=0$. Hatched: fewer than two spot pools. Step line: ratio $1$ (within
half a percent below counts as $1$). Dotted (``C2-T3''): the price ratio below which $\LBreact$ of
Proposition~\ref{prop:por}(c) certifies insuring up front as the worst-case choice ($\tau=0$).}
\label{fig:s-sf_e6a}
\end{figure}

Fig.~\ref{fig:s-sf_e6a} and the data files \url{e6a_cells.csv} (every cell with a value) and
\url{e6a_cells_summary.csv} (per lender group, $\lambda'$ and $\mu/\btilde$, the cells above, at and below $1$) extend
Fig.~\ref{fig:site}(c), which shows the MaaS lenders with the measured load time at the protected site. On the spot pools with that load time, revocable-only leasing never
costs less than ALG$^\ast$ (ratio at least $1$ in every cell). With an instant protected load ($\lambda'=0$), the MaaS
lenders show the pattern of Fig.~\ref{fig:site}(c): insuring pays at long notice and price ratios up to $1.5$ and
costs more at short notice, while on the spot pools it costs more at price ratios of $2$ and above.

\FloatBarrier
\subsection{The Guard}
\label{sec:s-fig-guard}

\begin{figure}[!htbp]
\centering
\includegraphics[trim=0 5.3pt 0 6.5pt,clip]{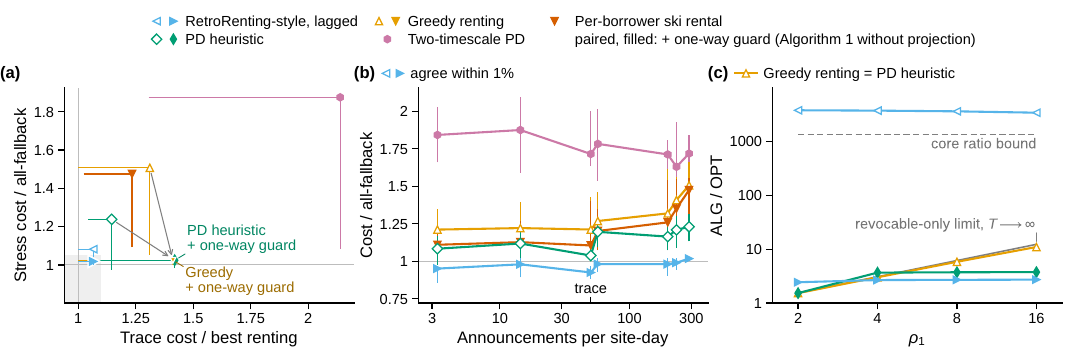}
\caption{The guard alone: Algorithm~1 without projection around three inner policies on four one-day instances
($\alpha\approx\val{model.alpha.default}$, \val{model.route.min}-min routing). (a)~Medians over held-out seeds at the
worst instance, whiskers to the best; shaded: the pre-set criteria. (b)~The spot-pool instance, medians over all runs
per lender at its announcement rate; the lagged rule and its guarded version agree within \val{sf.g.b.agree} and are
drawn once. (c)~The insurance family, eager lender, $T=\val{sf.g.f3.T}$ slots; greedy renting and the PD heuristic
coincide; dashed: the bound of Corollary~\ref{cor:ratio}; grey: the revocable-only limit. Only the guarded runs carry
a guarantee.}
\label{fig:guard}
\end{figure}

The guard study measures the guard alone: Algorithm~1 without projection at the per-LLM allowance $\min\{B_0,\kappa\Bon\}$ around
three inner policies, lagged RetroRenting-style renting, the PD heuristic and greedy renting, on four one-day instances
under the trace and the stress lenders and on the exact core families. The instances are I1, a reference instance of
six revocable and two protected sites with four on/off clients; I2, the one-day trace instance of
Fig.~\ref{fig:loss}(b); I3, an instance of the MaaS clusters with protected pools and fifteen clients; and I4,
the spot-pool instance of Fig.~\ref{fig:guard}(b). The families are F1, $\Fam(m,\rho,2,1)$ under the adaptive lender
of Theorem~\ref{thm:lower}(a); F2, the same family with $T=96$ under the oblivious lenders of
Theorems~\ref{thm:lower}(c) and~\ref{thm:public}(b); and F3, the insurance instance of
Proposition~\ref{prop:insurance}.

Around lagged RetroRenting-style renting, the guard keeps the median trace cost and cuts the worst stress cost from
\val{sf.g.bl5.y} to \val{sf.g.bl5g.y} (Fig.~\ref{fig:guard}), within the pre-set criteria of Fig.~\ref{fig:guard}(a):
the trace criterion, trace cost at most \val{sf.g.crit.x} times the best renting baseline, and the stress criterion,
stress cost at most \val{sf.g.crit.y}. At the
worst instance the lagged rule costs \val{sf.g.bl5g.x} times the best renting baseline with and without the guard, and
the median ratio of the guarded to the unguarded cost is at most \val{sf.g.price} on every instance. The PD heuristic
and greedy renting reach worst stress costs of \val{sf.g.a7.y} and \val{sf.g.bl1.y}; the guard brings both to
\val{sf.g.guarded.y}, at worst trace costs of \val{sf.g.a7g.x} and \val{sf.g.bl1g.x}: the guard bounds the worst case,
and the inner policy sets the trace cost. On the insurance family the guard aborts the lagged rule and its safe expert
follows $\PD$, which cuts the ratio to OPT from \val{sf.g.c.bl5.lo}--\val{sf.g.c.bl5.hi} to
\val{sf.g.c.bl5g.lo}--\val{sf.g.c.bl5g.hi}. Per instance, each guarded inner policy has
a worst stress cost of at most \val{sf.e11.w0g.max} times the all-fallback bill, against up to \val{sf.e11.w0.a6.max}
for the two-timescale PD and \val{sf.e11.w0.bl1.max} for greedy renting without a guard, and the guarded lagged rule's
cost rises toward the all-fallback bill as the announcements per site-day grow.

\begin{figure}[!htbp]
\centering
\includegraphics[trim=0 5.3pt 0 1.2pt,clip]{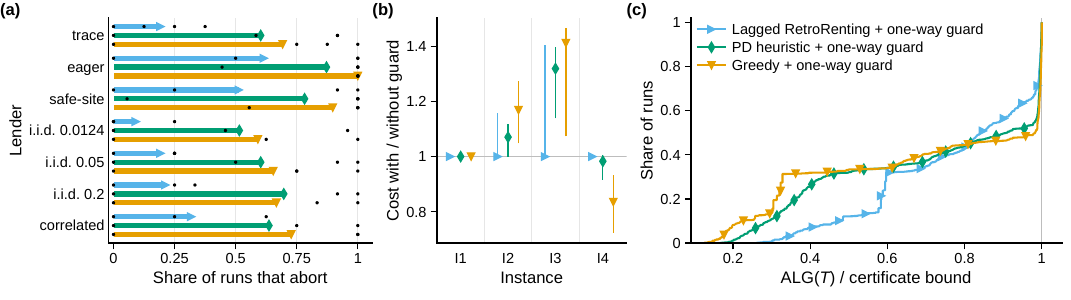}
\caption{The one-way guard (Algorithm~1 without projection) around three inner policies at the per-LLM allowance
$\min\{B_0,\kappa\Bon\}$, on I1--I4 and the exact core families of the guard study. (a)~Share of runs that abort per
lender: a bar over the instances (weighted by runs) and a dot per instance; ``i.i.d.~$p$'': announcements i.i.d.\ per
site and slot with probability $p$; ``correlated'': shocks that hit all lenders at once. (b)~Trace lender: median over
the cells of the guarded cost over the inner policy's, with its interval. (c)~Distribution of $\ALG(T)$ over the
certificate bound in the \val{sf.e11.cert.n} runs of each configuration: \val{sf.e11.cert.nfull} full-model runs
(Theorem~\ref{thm:fullmodel}; proven where all-fallback follows an abort, conjectured otherwise) and
\val{sf.e11.cert.ncore} core runs (Theorem~\ref{thm:envelope}). Markers stop at $0.99$; \val{sf.e11.at.bl5g},
\val{sf.e11.at.a7g} and \val{sf.e11.at.bl1g} of the runs (legend order) lie within one percent of the bound.}
\label{fig:s-sf_e11_guard}
\end{figure}

\textit{The per-run certificate.} Every guarded run reports a certificate that checks, from the ledger, the envelope
$\ALG(t)+R(t)\le\gamma\CS(t)+B(t)$ at every executed slot and, after an abort at $t_a$, the bound of
Theorem~\ref{thm:fullmodel}(b) without its reserve term, plus the price of $S$'s live leases at $t_a$, the form that
Conjecture~\ref{conj:s-guard-pd} states for a safe expert that follows $\PD$. It held in all \val{sf.g.cert.full}
guarded full-model runs on these four instances and their variants (the three guarded policies and two variants of the
safe expert), every aborted one in the case of Theorem~\ref{thm:fullmodel}(b), with $S$ on $\FB$ after the abort, and in all \val{sf.g.cert.core} runs of core instances, with a largest
ratio of $\ALG(T)$ to its bound of \val{sf.e11.cert.max} (Fig.~\ref{fig:s-sf_e11_guard}(c)). On core instances, for a
lender that sells every lease and ends none inside its guaranteed window, Theorem~\ref{thm:envelope} covers a safe
expert that follows $\PD$ (Lemma~\ref{lem:s-guard-coremode}), and Lemma~\ref{lem:projection}(e) carries it to Sublet.
The certificate also held in all \val{sf.g.fam.runs} guarded runs of the confirmation on the lower-bound and insurance
families of Section~\ref{sec:revocation}, which are core instances.

Fig.~\ref{fig:s-sf_e11_guard} shows how often the guard aborts and what it costs. The guarded lagged rule aborts in
\val{sf.e11.abort.bl5g.tr} of its runs under the trace lender and in \val{sf.e11.abort.bl5g.eg} under the eager
lender; under the trace lender the guarded cost is between \val{sf.e11.price.min} and \val{sf.e11.price.max} times the
inner policy's.

The scope runs of the same study, on the slow grid with its LP bound, at lower price ratios $\alpha$ and with a longer
notice in the default menu, are in the data file \url{e11_scope.csv}, and the headroom $h$ between LB and the
all-fallback bill with each policy's cost over LB in \url{e11_headroom.csv}.

\FloatBarrier
\subsection{The Confirmation in Full}
\label{sec:s-confirmation}

This subsection reports the pre-registered confirmation (Section~\ref{sec:s-prereg}) in full: every result that the
pre-registration reports with no threshold, its long tables as data files, and the counts behind the hypotheses
H1--H6 and H2b, whose outcomes Section~\ref{sec:eval-e2e} states and Table~\ref{tab:ms5b-outcomes} lists. The confirmation ran in six parts,
which the captions name: \emph{main}, the \val{sf2.weeks} weeks 301--316 under the trace lender, the five stress
lenders and the honoring lender at policy seed 0; \emph{seeds}, policy seeds 1 and 2 on weeks 301--304;
\emph{second}, the boundary conditions on weeks 301--304; \emph{e3}, the instances of the sharing study; \emph{fam}, the
lower-bound families; and \emph{grid}, continuity runs on cells that development had studied, labeled
development-exposed. The policies carry the names of Table~\ref{tab:policies} and of Supplement~\ref{sec:s-baselines}, which specifies
each, and
Table~\ref{tab:s-prereg-tags} gives the tags of the lender modes. As in
Section~\ref{sec:evaluation}, $\rzero$ is a run's cost over the all-fallback bill in overflow accounting, under the
trace lender unless a lender is named, and $\Wzero$ the largest $\rzero$ over the five stress lenders. Intervals over the \val{sf2.weeks} weeks
are \val{ev.ci.level} week-bootstrap percentile intervals (\val{sf2.boot.B} resamples, seed \val{sf2.boot.seed}); over
four weeks, days or config seeds the interval of a median lies within the range of the four values
(Section~\ref{sec:s-rules}), and the captions give that range. The weeks are rotations of one series, so the intervals
and tests are descriptive.

\begin{figure}[!htbp]
\centering
\includegraphics[trim=0 5.3pt 0 0.6pt,clip]{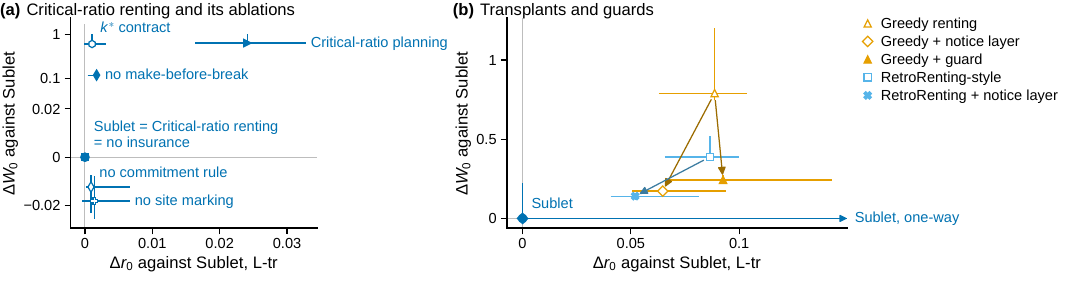}
\caption{Part main (weeks 301--316, policy seed 0): ablations of critical-ratio renting, Sublet's inner policy, and
transplants of its notice layer. Per week, the difference from Sublet of $\rzero$ under the trace lender L-tr
($\Delta\rzero$) and of $\Wzero$ ($\Delta\Wzero$); medians over the \val{sf2.weeks} weeks with \val{ev.ci.level}
week-bootstrap intervals; Sublet is the origin, positive is worse. (a)~$\Delta\Wzero$ linear within $\pm0.02$,
logarithmic beyond. Critical-ratio planning: the planning rule alone, with the baselines' contract choice $k^\ast$;
``$k^\ast$ contract'': only the contract rule replaced, which drops the commitment rule. Without the commitment rule
or site marking, $\Wzero$ is lower (median $\Delta\Wzero$ \val{sf2.dec.nocommit.dw} and \val{sf2.dec.static.dw},
intervals below $0$) at a median $\Delta\rzero$ of \val{sf2.dec.nocommit.dr} and \val{sf2.dec.static.dr}. (b)~Arrows
run from the base policy to its transplant; the notice layer is critical-ratio renting's (for RetroRenting, its
contract rule and make-before-break), and Greedy + guard is greedy renting inside Sublet's guard. Sublet, one-way
aborts in every run of \val{sf2.dec.ow.nweeks} weeks (\val{sf2.dec.ow.aborted} of \val{sf2.dec.ow.runs} runs), at
$\Delta\rzero$ \val{sf2.dec.ow.dr.lo}--\val{sf2.dec.ow.dr.hi} and $\Delta\Wzero$
\val{sf2.dec.ow.dw.lo}--\val{sf2.dec.ow.dw.hi}, right of the drawn range; in the other \val{sf2.dec.ow.rest} weeks it
equals Sublet, and its interval on $\Delta\rzero$ reaches \val{sf2.dec.ow.clip} (arrow).}
\label{fig:s-sf_e7_decomp}
\end{figure}

\textit{Pre-registered outcomes and the weeks of part main.} H1, H2, H3, H4 and H6 hold; H2b and H5 fail and are
reported as measured, as their registered consequences require. H2b fails because Sublet's $\Wzero$ is below that of
every policy of its set (RetroRenting, $\tau\geq1$~h; Greedy + guard; and the two notice-layer policies) in
\val{sf2.h2b.below} of \val{sf2.h2b.n} weeks only: in weeks \val{sf2.h2b.w1}, \val{sf2.h2b.w2} and \val{sf2.h2b.w3},
RetroRenting, $\tau\geq1$~h, has the lower $\Wzero$. The paper therefore claims a lower worst case only against the
primary baselines. H5 fails at $b=\val{sf2.h5.b}$ (Table~\ref{tab:e3-v2}), and the paper claims no measured sharing gain
for any policy. H3 holds on all \val{sf2.h3.runs} guarded runs: every certificate held, no envelope was violated, and
of the \val{sf2.h3.aborts} aborts (\val{sf2.h3.oneway} of them in the rows without projection) none is in a run of
Algorithm~1 in which $S$ follows $\FB$ at every slot and T0g stays in its bound form. Fig.~\ref{fig:s-sf_e7_decomp}
decomposes Sublet's result on part main. The data file \url{e7v2_weeks.csv} gives every policy's $\rzero$ and $\Wzero$
in every week; Table~\ref{tab:e7v2-h3} H3's counts by part and policy; and Table~\ref{tab:ms5b-outcomes} each hypothesis
with its registered criterion and measured values. In the per-week Pareto front of $\rzero$ and $\Wzero$
(\url{e7v2_pareto.csv}), Sublet is absent in weeks \val{sf2.pf.w1}, \val{sf2.pf.w2} and \val{sf2.pf.w3}, each time
dominated only by its inner policy, critical-ratio renting, by at most \val{sf2.pf.dr0} in $\rzero$ and
\val{sf2.pf.dw0} in $\Wzero$. At policy seeds 1 and 2 (part seeds, \url{e7v2_seeds.csv}) every value of Sublet equals
its value at policy seed 0; the largest difference from policy seed 0 is greedy renting's, \val{sf2.seeds.bl1.diff}.
\url{e7v2_table3_intervals.csv} gives the medians behind Table~\ref{tab:e7} with their intervals; \url{e7v2_rc.csv}
the median revocation cost RC per policy and lender, with its interval and the medians of the fallback and stranding
totals and of the share of fallback after reclaims; and \url{e7v2_rc_runs.csv} these values for each of the
\val{sf2.rc.rows} runs.

\textit{Economics of part main.}\label{sec:s-econ} The economics of Section~\ref{sec:eval-e2e} are medians of
Sublet's per-week values under the trace lender at policy seed 0; the ranges below are the least and the largest value
over the \val{sf2.weeks} weeks. In total accounting, the overflow bill plus the borrowers' own capacity, Sublet's
saving over all-fallback is a median \val{ev.econ.total.saving}\% of the all-fallback total
(\val{sf2.econ.total.min}--\val{sf2.econ.total.max}\%), or \val{ev.econ.usd.saving}~USD per week
(\val{sf2.econ.usd.min}--\val{sf2.econ.usd.max}), the same in both accountings. The borrowers' own capacity is a
median \val{ev.own.usd}~USD per week (\val{sf2.econ.own.min}--\val{sf2.econ.own.max}), the same for every policy.
Sublet's margin over the week's cheapest primary baseline, that baseline's total minus Sublet's, is a median
\val{ev.econ.usd.margin}~USD per week (\val{sf2.econ.margin.usd.min}--\val{sf2.econ.margin.usd.max}), or
\val{ev.econ.pct.margin}\% of that baseline's total (\val{sf2.econ.margin.pct.min}--\val{sf2.econ.margin.pct.max}\%),
and positive in all \val{ev.econ.margin.pos} weeks; the cheapest primary baseline is Greedy, back-off in
\val{sf2.econ.cheap.bo} weeks and RetroRenting-style in \val{sf2.econ.cheap.rr}. In each of Sublet's
\val{sf2.bpeak.runs} guarded week runs (parts main, seeds, second and grid), $B(T)=\Wk(T)$, between
\val{sublet.bpeak.lo} and \val{sublet.bpeak.hi}~USD (\val{sf2.bpeak.main.lo}--\val{sf2.bpeak.main.hi}~USD in part
main) and at most \val{sublet.bpeak.share} of the run's all-fallback bill.

\textit{Run populations.}\label{sec:s-runpop} The counts of guarded runs that Sections~\ref{sec:sublet-guarantees}
and~\ref{sec:evaluation} print are these. A policy's week runs in part main, and its runs with demand one slot late
(Section~\ref{sec:s-causal}), are the \val{ev.weeks} weeks under the seven lenders of the confirmation (the trace lender, the five stress lenders and the
honoring lender), \val{sublet.oneway.runs} runs. H6's \val{ev.h6.n} runs are Sublet's week runs of part main under the
trace and the five stress lenders, each paired with critical-ratio renting's. The \val{sublet.fb.runs} guarded week
runs on the confirmation weeks are the week rows of parts main, seeds and second in Table~\ref{tab:e7v2-h3}:
\val{sf2.pop.main} in part main (Sublet; Sublet, one-way; Greedy + guard; and Lagged RetroRenting + one-way guard at
$B_0$ = \val{ev.ms4.share} of the all-fallback bill), \val{sf2.pop.seeds} in part seeds (Sublet) and
\val{sf2.pop.second} in part second (Sublet, Greedy + guard, the same configuration of Lagged RetroRenting + one-way
guard, and Sublet, lagged). The \val{sublet.fb.further} guarded runs of the lagged-demand and held-out-calibration
experiments are Sublet's and Greedy + guard's: \val{sf2.pop.lag} lagged runs (Table~\ref{tab:s-lag-v2-guard}) and
\val{sf2.pop.oos} held-out runs, in both arms of both folds (Section~\ref{sec:s-oos}). With the \val{sf3.cert.e7r}
guarded runs of the baseline study, Sublet's and Greedy + guard's under the trace lender and the six further stress
lenders (Section~\ref{sec:s-x4}), they are the \val{sublet.fb.further.all} further guarded runs of
Section~\ref{sec:sublet-guarantees}. Sublet's \val{ev7.fb.sens}
sensitivity runs are \val{sf2.pop.sens.sweep} of the sweep under the trace lender and \val{sf2.pop.sens.w0} under the
stress lenders at the load scenarios and transfer fees (Section~\ref{sec:s-sens}).

\FloatBarrier %
\begingroup\footnotesize\setlength{\tabcolsep}{3.0pt}
\begin{longtable}{@{}lp{0.55in}p{2.45in}p{2.45in}l@{}}
\caption{Pre-registered outcomes of the confirmation: each hypothesis with its kind, its criterion as registered (the thresholds of the frozen analysis), the measured values and the outcome, read from the analysis output (the analysis script's sha256 dde0835e12643e95\ldots). The weeks are rotations of one series; the tests are descriptive.}\label{tab:ms5b-outcomes}\\
\toprule
 & Kind & Criterion & Measured & Outcome \\
\midrule\endfirsthead
\multicolumn{5}{@{}l}{Table~\thetable, continued}\\[2pt]
\toprule
 & Kind & Criterion & Measured & Outcome \\
\midrule\endhead
\bottomrule\endlastfoot
H1 & primary & \raggedright Sublet's L-tr $r_0$ below the per-week minimum over H1's set (Greedy renting; Greedy, back-off; Per-borrower ski rental; SpotHedge-style, $N_{\mathrm{Extra}}=0$; CoCaR-style; RetroRenting-style, lagged; and RetroRenting-style) in at least 12 of 16 weeks (one-sided sign test), and the median paired margin at least 0.02 of the all-fallback bill with a week-bootstrap 95\% interval above 0 & \raggedright 16 of 16 weeks; median margin 0.0521 [0.0385, 0.0798]; sign test $p=1.5\times10^{-5}$; Wilcoxon $p=1.5\times10^{-5}$ & holds \tabularnewline
\midrule
H2 & primary & \raggedright Sublet's $W_0<1$ in 16 of 16 weeks and below the $W_0$ of every policy of H1's set in 16 of 16 weeks; the median of Sublet's $W_0$ at most 0.85 & \raggedright below 1 in 16 of 16 weeks, below H1's set in 16 of 16; median $W_0$ 0.770 & holds \tabularnewline
\midrule
H2b & secondary & \raggedright Sublet's $W_0$ below that of RetroRenting, $\tau\geq1$ h; Greedy + guard; Greedy + notice layer; and RetroRenting + notice layer in 16 of 16 weeks & \raggedright below the set in 13 of 16 weeks; not in weeks 302 (RetroRenting, $\tau\geq1$ h: 0.735 against 0.781); 307 (RetroRenting, $\tau\geq1$ h: 0.734 against 0.783); 309 (RetroRenting, $\tau\geq1$ h: 0.691 against 0.708) & fails \tabularnewline
\midrule
H3 & primary & \raggedright In every guarded run of the confirmation the certificate holds, with the envelope $\mathrm{ALG}(t)+R(t)\le\gamma C_S(t)+B(t)$ + tolerance at every executed slot; no projecting run in which $S$ follows FB at every slot and T0g stays in bound form aborts & \raggedright 4,962 guarded runs: 0 certificates not held, 0 envelope violations, 0 such aborts (578 aborts in all, 471 in the one-way rows); 0 missing runs & holds \tabularnewline
\midrule
H4 & primary & \raggedright On every counted F1/F2 run, critical-ratio renting equals RR-renew in total cost and purchase count, and Sublet projects in no such run & \raggedright 328 counted pairs, 0 mismatches, 0 missing; Sublet projects in 0 counted runs & holds \tabularnewline
\midrule
H5 & primary & \raggedright On the sharing instances (config seeds 301, 302, 303, 304), the median over the seeds of Sublet's ALG/LB at most that of the legacy row, Lagged RetroRenting + one-way guard ($B_0=10\%$ of the all-fallback bill), at every $b$, and Sublet's shared median below its siloed one at every $b\ge2$ & \raggedright Sublet at most the legacy row at 5 of 6 values of $b$; not at $b=1$ (1.6710 against 1.6672); shared below siloed at 5 of the 5 values $b\ge2$ & fails \tabularnewline
\midrule
H6 & secondary & \raggedright The median of Sublet's $r_0$ minus critical-ratio renting's over the trace and stress week runs at most 0.01 of the all-fallback bill & \raggedright 0 (exactly; the median over 96 runs) & holds \tabularnewline
\end{longtable}
\endgroup

\begingroup\footnotesize\setlength{\tabcolsep}{2.6pt}
\begin{longtable}{@{}lp{2.8in}lrrrrrrr@{}}
\caption{H3's counts over every guarded run of the confirmation, by part, policy and runs (the job kind of the week parts; the sharing study's shared and siloed runs; the family of part fam): runs, certificates held, aborts, switches of $S$, projected slots, K0 uses and dropped Buys. No run had an envelope violation, an abort of a projecting run in which $S$ followed FB at every slot and T0g stayed in bound form, a robust-form slot or a dropped action other than a Buy (columns left out). The registered analysis counts 4,962 runs, 578 aborts (471 in the one-way rows), 16 runs with a switch of $S$, 0 with a robust-form slot, 168,147 projected slots, 1,487 K0 uses and 2,001,368 dropped Buys.}\label{tab:e7v2-h3}\\
\toprule
Part & Policy & Runs of & Runs & Held & Aborts & Switches & Proj.\ slots & K0 & Dropped Buys \\
\midrule\endfirsthead
\multicolumn{10}{@{}l}{Table~\thetable, continued}\\[2pt]
\toprule
Part & Policy & Runs of & Runs & Held & Aborts & Switches & Proj.\ slots & K0 & Dropped Buys \\
\midrule\endhead
\bottomrule\endlastfoot
main & \raggedright Sublet & week & 112 & 112 & 0 & 0 & 137 & 0 & 1,112 \tabularnewline*
 & \raggedright Sublet, one-way & week & 112 & 112 & 42 & 0 & 0 & 0 & 0 \tabularnewline*
 & \raggedright Greedy + guard & week & 112 & 112 & 0 & 0 & 84,224 & 474 & 1,333,674 \tabularnewline*
 & \raggedright Lagged RetroRenting + one-way guard ($B_0=10\%$ of the all-fallback bill) & week & 112 & 112 & 24 & 0 & 0 & 0 & 0 \tabularnewline
\midrule
seeds & \raggedright Sublet & week & 56 & 56 & 0 & 0 & 20 & 0 & 62 \tabularnewline
\midrule
second & \raggedright Sublet & e5 & 16 & 16 & 0 & 0 & 81 & 0 & 798 \tabularnewline*
 & \raggedright Sublet & gap & 4 & 4 & 0 & 0 & 3 & 0 & 39 \tabularnewline*
 & \raggedright Sublet & week & 36 & 36 & 0 & 0 & 24 & 1 & 164 \tabularnewline*
 & \raggedright Greedy + guard & gap & 4 & 4 & 0 & 0 & 62 & 4 & 286 \tabularnewline*
 & \raggedright Greedy + guard & week & 36 & 36 & 0 & 0 & 23,031 & 144 & 344,945 \tabularnewline*
 & \raggedright Lagged RetroRenting + one-way guard ($B_0=10\%$ of the all-fallback bill) & e5 & 16 & 16 & 1 & 0 & 0 & 0 & 0 \tabularnewline*
 & \raggedright Lagged RetroRenting + one-way guard ($B_0=10\%$ of the all-fallback bill) & gap & 4 & 4 & 0 & 0 & 0 & 0 & 0 \tabularnewline*
 & \raggedright Lagged RetroRenting + one-way guard ($B_0=10\%$ of the all-fallback bill) & week & 36 & 36 & 3 & 0 & 0 & 0 & 0 \tabularnewline*
 & \raggedright Sublet, lagged & week & 4 & 4 & 0 & 0 & 0 & 0 & 0 \tabularnewline
\midrule
e3 & \raggedright Sublet & shared & 24 & 24 & 0 & 0 & 273 & 0 & 1,241 \tabularnewline*
 & \raggedright Sublet & siloed & 236 & 236 & 0 & 0 & 2,738 & 0 & 5,742 \tabularnewline*
 & \raggedright Lagged RetroRenting + one-way guard ($B_0=10\%$ of the all-fallback bill) & shared & 24 & 24 & 0 & 0 & 0 & 0 & 0 \tabularnewline*
 & \raggedright Lagged RetroRenting + one-way guard ($B_0=10\%$ of the all-fallback bill) & siloed & 236 & 236 & 185 & 0 & 0 & 0 & 0 \tabularnewline
\midrule
fam & \raggedright Sublet & F1 & 130 & 130 & 0 & 4 & 0 & 0 & 0 \tabularnewline*
 & \raggedright Sublet & F2 & 480 & 480 & 0 & 0 & 0 & 0 & 0 \tabularnewline*
 & \raggedright Sublet & F3 & 100 & 100 & 39 & 0 & 0 & 0 & 0 \tabularnewline*
 & \raggedright Greedy + guard & F1 & 130 & 130 & 0 & 4 & 0 & 0 & 0 \tabularnewline*
 & \raggedright Greedy + guard & F2 & 480 & 480 & 0 & 0 & 0 & 0 & 0 \tabularnewline*
 & \raggedright Greedy + guard & F3 & 100 & 100 & 68 & 0 & 0 & 0 & 0 \tabularnewline*
 & \raggedright Greedy + one-way guard & F1 & 130 & 130 & 0 & 4 & 0 & 0 & 0 \tabularnewline*
 & \raggedright Greedy + one-way guard & F2 & 480 & 480 & 0 & 0 & 0 & 0 & 0 \tabularnewline*
 & \raggedright Greedy + one-way guard & F3 & 100 & 100 & 68 & 0 & 0 & 0 & 0 \tabularnewline*
 & \raggedright Lagged RetroRenting + one-way guard & F1 & 130 & 130 & 0 & 4 & 0 & 0 & 0 \tabularnewline*
 & \raggedright Lagged RetroRenting + one-way guard & F2 & 480 & 480 & 0 & 0 & 0 & 0 & 0 \tabularnewline*
 & \raggedright Lagged RetroRenting + one-way guard & F3 & 100 & 100 & 100 & 0 & 0 & 0 & 0 \tabularnewline
\midrule
grid & \raggedright Sublet & gap & 12 & 12 & 0 & 0 & 39 & 3 & 129 \tabularnewline*
 & \raggedright Sublet & q44 & 393 & 393 & 0 & 0 & 4,338 & 51 & 7,452 \tabularnewline*
 & \raggedright Sublet & week & 27 & 27 & 0 & 0 & 402 & 18 & 2,583 \tabularnewline*
 & \raggedright Sublet, one-way & gap & 12 & 12 & 12 & 0 & 0 & 0 & 0 \tabularnewline*
 & \raggedright Sublet, one-way & week & 27 & 27 & 27 & 0 & 0 & 0 & 0 \tabularnewline*
 & \raggedright Greedy + guard & gap & 12 & 12 & 0 & 0 & 237 & 8 & 829 \tabularnewline*
 & \raggedright Greedy + guard & q44 & 393 & 393 & 0 & 0 & 33,184 & 670 & 86,499 \tabularnewline*
 & \raggedright Greedy + guard & week & 27 & 27 & 0 & 0 & 19,354 & 114 & 215,813 \tabularnewline*
 & \raggedright Lagged RetroRenting + one-way guard ($B_0=10\%$ of the all-fallback bill) & gap & 12 & 12 & 0 & 0 & 0 & 0 & 0 \tabularnewline*
 & \raggedright Lagged RetroRenting + one-way guard ($B_0=10\%$ of the all-fallback bill) & week & 27 & 27 & 9 & 0 & 0 & 0 & 0 \tabularnewline
\midrule
all &  &  & 4,962 & 4,962 & 578 & 16 & 168,147 & 1,487 & 2,001,368 \tabularnewline
\end{longtable}
\endgroup

\begingroup\footnotesize\setlength{\tabcolsep}{3.0pt}
\begin{longtable}{@{}p{2.0in}rrrrrc@{}}
\caption{Gap days of part second (the first day of each of weeks 301--304, policy seed 0; one day of the reduced-menu instance on the slow grid, with the revocable contracts $(\tau,H)$ = (5, 5), (5, 60) and (60, 0)~min): cost over the merged LP lower bound, ALG/LB, an upper bound on each policy's gap, per day, with the median and the range over the days; all-fallback's from its cost over the bound.}\label{tab:e7v2-gap}\\
\toprule
Policy & 301 & 302 & 303 & 304 & Median & Range \\
\midrule\endfirsthead
\multicolumn{7}{@{}l}{Table~\thetable, continued}\\[2pt]
\toprule
Policy & 301 & 302 & 303 & 304 & Median & Range \\
\midrule\endhead
\bottomrule\endlastfoot
\raggedright Sublet & 1.392 & 1.211 & 1.352 & 1.303 & 1.328 & [1.211, 1.392] \tabularnewline*
\raggedright Critical-ratio renting & 1.392 & 1.207 & 1.350 & 1.306 & 1.328 & [1.207, 1.392] \tabularnewline*
\raggedright Greedy renting & 1.443 & 1.202 & 1.599 & 1.497 & 1.470 & [1.202, 1.599] \tabularnewline*
\raggedright Greedy, back-off & 1.412 & 1.190 & 1.594 & 1.495 & 1.453 & [1.190, 1.594] \tabularnewline*
\raggedright Greedy + notice layer & 1.489 & 1.197 & 1.630 & 1.486 & 1.488 & [1.197, 1.630] \tabularnewline*
\raggedright Greedy + guard & 1.437 & 1.206 & 1.597 & 1.517 & 1.477 & [1.206, 1.597] \tabularnewline*
\raggedright RetroRenting-style & 1.534 & 1.262 & 1.364 & 1.374 & 1.369 & [1.262, 1.534] \tabularnewline*
\raggedright RetroRenting, $\tau\geq1$ h & 1.994 & 1.451 & 1.578 & 1.476 & 1.527 & [1.451, 1.994] \tabularnewline*
\raggedright RetroRenting + notice layer & 1.808 & 1.375 & 1.353 & 1.444 & 1.409 & [1.353, 1.808] \tabularnewline*
\raggedright Lagged RetroRenting + one-way guard ($B_0=10\%$ of the all-fallback bill) & 1.737 & 1.399 & 1.550 & 1.516 & 1.533 & [1.399, 1.737] \tabularnewline*
\raggedright CoCaR-style & 2.071 & 1.728 & 2.240 & 1.918 & 1.994 & [1.728, 2.240] \tabularnewline*
\raggedright SpotHedge-style, $N_{\mathrm{Extra}}=0$ & 1.513 & 1.290 & 1.691 & 1.562 & 1.537 & [1.290, 1.691] \tabularnewline
\midrule
\raggedright All-fallback & 2.147 & 2.199 & 2.183 & 2.227 & 2.191 & [2.147, 2.227] \tabularnewline
\midrule
LP bound (USD) & 3,061 & 8,379 & 1,269 & 1,124 &  &  \tabularnewline
\end{longtable}
\endgroup

\textit{Stress intensity (parts main and second).} The \val{sf2.int.n} policies of part second run on weeks 301--304
under the i.i.d.\ lender with reclaim probability $p$ from $0$, the honoring lender, to $1$, at which every revocable
lease is announced at the end of its guaranteed period. Sublet's median stays below the all-fallback bill at every
$p$, at \val{sf2.int.sublet.p1} for $p=1$, and critical-ratio renting's lies within \val{sf2.int.a9gap} of it. The data file \url{e7v2_crossings.csv} gives each policy's first crossing of the all-fallback
bill in every week.

\textit{Boundary conditions (part second).} Table~\ref{tab:e7v2-gap} and the data files \url{e7v2_boundary.csv}, \url{e7v2_lag.csv} and \url{e7v2_e5.csv} report the secondary results of part second in full: lenders that turn buffer violations into
reclaims without notice, refuse purchases on unavailable layers, or announce adaptively; the P99.9 lease buffer;
demand lagged by one slot; the short and long menus of the redundancy study; and the gap days, on which ALG over the merged LP bound is
an upper bound on each policy's ratio to the offline optimum. No buffer violation occurred in the
\val{sf2.bnd.vr.runs} runs under L-vr, so L-vr equals the trace lender. Under the adaptive lender, which
announces every lease when its guaranteed period ends, Sublet's median cost is \val{sf2.bnd.ad.sublet} of the
all-fallback bill and greedy renting's \val{sf2.bnd.ad.bl1}.

\textit{Sharing (part e3), reported as measured.} Table~\ref{tab:e3-v2} gives the cost
over the shared lower bound of each policy, shared and siloed, on the one-day instances in which $b$ borrowers send
overflow of one LLM in one region. H5's first clause fails at $b=\val{sf2.h5.b}$: there Sublet's shared median is
\val{sf2.h5.sublet} times the bound, above the \val{sf2.h5.ms4} of Lagged RetroRenting + one-way guard ($B_0$ = \val{ev.ms4.share} of the all-fallback
bill). By H5's
registered consequence we claim no measured sharing gain for any policy (Section~\ref{sec:eval-e2e}). By MILP
brackets, the siloed optimum is a median \val{sf2.e3.opt.b2} times the
shared one at $b=\val{sf2.e3.b2}$ and \val{sf2.e3.opt.bmax} at $b=\val{sf2.e3.bmax}$, below the copy bound $b$ of
Proposition~\ref{prop:sharing}, a property of the instances.

\begin{table*}[t]
\caption{The sharing study on its confirmation instances, reported as measured: cost over the shared lower bound per policy and replica mode against the borrowers per LLM $b$ ($u=8$, $\mu/\tilde\beta=1$, one day), medians over 4 config seeds (301, 302, 303, 304) with, on the second line, the range over the seeds (the registered bootstrap's 95\% interval, equal to the range in every cell); siloed OPT over shared OPT (the median of the brackets' points, from the smallest lower to the largest upper end); and H5's two clauses as registered: (i) Sublet's shared median is at most that of the lagged RetroRenting-style rule in the one-way guard at $B_0=10\%$ of all-fallback, (ii) Sublet's shared median is below its siloed one (tested at $b\geq2$). H5 failed (clause (i) fails at $b=1$); by its registered consequence the sharing study is reported as measured, and the main text claims no measured sharing gain for any policy.}
\label{tab:e3-v2}
\centering\footnotesize
\setlength{\tabcolsep}{3.4pt}
\begin{tabular}{@{}>{\raggedright\arraybackslash}p{4.7cm}lrrrrrr@{}}
\toprule
Policy & Replicas & $b=1$ & $b=2$ & $b=4$ & $b=8$ & $b=16$ & $b=32$ \\
\midrule
Sublet & shared & 1.671 & 1.452 & 1.428 & 1.242 & 1.360 & 1.263 \\
 &  & [1.651, 1.680] & [1.425, 1.490] & [1.409, 1.439] & [1.210, 1.257] & [1.325, 1.369] & [1.230, 1.302] \\
 & siloed & 1.671 & 1.532 & 1.628 & 1.764 & 1.918 & 2.251 \\
 &  & [1.651, 1.680] & [1.517, 1.552] & [1.624, 1.643] & [1.751, 1.801] & [1.898, 1.937] & [2.231, 2.267] \\
\addlinespace[2pt]
Lagged RetroRenting + one-way guard & shared & 1.667 & 1.498 & 1.553 & 1.415 & 1.460 & 1.364 \\
($B_0=10\%$ of the all-fallback bill) &  & [1.643, 1.672] & [1.491, 1.499] & [1.544, 1.576] & [1.396, 1.428] & [1.456, 1.484] & [1.346, 1.378] \\
 & siloed & 1.667 & 1.570 & 1.581 & 1.847 & 1.918 & 2.087 \\
 &  & [1.643, 1.672] & [1.563, 1.584] & [1.577, 1.587] & [1.835, 1.852] & [1.914, 1.926] & [2.079, 2.095] \\
\addlinespace[2pt]
Critical-ratio renting & shared & 1.567 & 1.386 & 1.430 & 1.272 & 1.341 & 1.254 \\
 &  & [1.548, 1.579] & [1.366, 1.406] & [1.410, 1.441] & [1.243, 1.289] & [1.308, 1.351] & [1.221, 1.293] \\
 & siloed & 1.567 & 1.451 & 1.588 & 1.821 & 2.042 & 2.330 \\
 &  & [1.548, 1.579] & [1.446, 1.481] & [1.578, 1.606] & [1.805, 1.861] & [2.024, 2.061] & [2.303, 2.349] \\
\addlinespace[2pt]
RetroRenting-style & shared & 1.578 & 1.401 & 1.450 & 1.322 & 1.347 & 1.265 \\
 &  & [1.573, 1.595] & [1.396, 1.414] & [1.434, 1.474] & [1.308, 1.336] & [1.339, 1.357] & [1.260, 1.274] \\
 & siloed & 1.578 & 1.467 & 1.599 & 1.810 & 1.950 & 2.193 \\
 &  & [1.573, 1.595] & [1.458, 1.491] & [1.596, 1.600] & [1.802, 1.814] & [1.936, 1.964] & [2.189, 2.204] \\
\addlinespace[2pt]
Greedy renting & shared & 1.593 & 1.386 & 1.457 & 1.290 & 1.341 & 1.266 \\
 &  & [1.582, 1.610] & [1.360, 1.405] & [1.430, 1.471] & [1.287, 1.301] & [1.333, 1.357] & [1.243, 1.277] \\
 & siloed & 1.593 & 1.467 & 1.609 & 1.892 & 2.232 & 2.726 \\
 &  & [1.582, 1.610] & [1.461, 1.513] & [1.605, 1.617] & [1.885, 1.894] & [2.220, 2.244] & [2.715, 2.758] \\
\midrule
Siloed OPT / shared OPT &  & 1.000 & 1.040 & 1.078 & 1.214 & 1.313 & 1.497 \\
 &  & [0.998, 1.002] & [1.038, 1.050] & [1.074, 1.081] & [1.205, 1.223] & [1.306, 1.326] & [1.491, 1.514] \\
\midrule
\multicolumn{2}{@{}l}{H5 (i), reported as measured} & fails & holds & holds & holds & holds & holds \\
\multicolumn{2}{@{}l}{H5 (ii), reported as measured} & -- & holds & holds & holds & holds & holds \\
\bottomrule
\end{tabular}
\end{table*}

\textit{Lower-bound families (part fam).} Tables~\ref{tab:fam-v2-pairs}
and~\ref{tab:fam-v2-f3} and the data file \url{fam_v2_instances.csv} report the families of the lower bounds of Theorems~\ref{thm:lower}
and~\ref{thm:public} (F1, F2) and of Proposition~\ref{prop:insurance} (F3), on the guard study's family instances and on fresh
instances of the confirmation (Section~\ref{sec:s-prereg-cells}(d)). Critical-ratio renting equals RR-renew in total cost and purchase count on all
\val{sf2.fam.pairs} counted pairs of F1 and F2, and Sublet projects in none of them (H4). On F3, which H4 reports with
no criterion, critical-ratio renting alone has a mean ALG/OPT of \val{sf2.fam.f3.a9} and Sublet of
\val{sf2.fam.f3.sublet}: Sublet aborts in \val{sf2.fam.f3.ab.sublet} of its \val{sf2.fam.f3.runs} runs, in runs in
which $S$ does not follow $\FB$ at every slot, so Proposition~\ref{prop:noabort} does not exclude these aborts. In all
\val{sf2.fb.f3.pd} F3 runs $S$ starts on the primal-dual, whose curve at slot $0$ is below all-fallback's, and never
switches (Table~\ref{tab:e7v2-h3} counts switches); all \val{ev.fam.slot0} aborts are at slot $0$, where no list of
the ladder passes T0g. On F1, $S$ is off $\FB$ at some slot in \val{sf2.fb.f1.off} of Sublet's \val{sf2.fb.f1.runs} runs: it starts on
the primal-dual in \val{sf2.fb.f1.pd} and switches to it in \val{sf2.fb.f1.sw} (Table~\ref{tab:e7v2-h3} counts runs
with a switch); on F2 it stays on $\FB$ in all \val{sf2.fb.f2.runs}; Sublet aborts in neither (counts computed after
the registered analysis from the runs' records).

\begin{table}[t]
\caption{H4's pairs of critical-ratio renting and RR-renew on the families F1 and F2, by family, instance set (the guard study's family instances or the confirmation's fresh instances) and lender: the pairs (instance and policy seed), those with equal total cost and purchase count, whether H4 counts them (fresh instances, and the guard study's family instances under the safe-site and i.i.d. lenders; under the fixed adaptive and eager lenders the runs on the guard study's family instances of a policy without random draws repeat the pilot's runs), and Sublet's runs with a projected slot. 328 of the 328 counted pairs are equal and Sublet projects in 0 of them; H4 holds.}
\label{tab:fam-v2-pairs}
\centering\footnotesize
\setlength{\tabcolsep}{3.0pt}
\begin{tabular}{@{}lllrrrcr@{}}
\toprule
Family & Set & Lender & Inst. & Pairs & Equal & Counted & Sublet proj. \\
\midrule
F1 & guard study & adaptive & 9 & 9 & 9 & no & 0 \\
F1 & fresh & adaptive & 4 & 4 & 4 & yes & 0 \\
F2 & guard study & safe-site & 12 & 120 & 120 & yes & 0 \\
F2 & guard study & i.i.d. & 12 & 120 & 120 & yes & 0 \\
F2 & guard study & eager & 12 & 12 & 12 & no & 0 \\
F2 & fresh & safe-site & 4 & 40 & 40 & yes & 0 \\
F2 & fresh & i.i.d. & 4 & 40 & 40 & yes & 0 \\
F2 & fresh & eager & 4 & 4 & 4 & yes & 0 \\
\midrule
Counted &  &  &  & 328 & 328 &  & 0 \\
\bottomrule
\end{tabular}
\end{table}

\begin{table*}[t]
\caption{F3 (the insurance family of Proposition~\ref{prop:insurance}) under the eager lender: per instance ($\beta$, horizon $T$) the mean ALG/OPT over the policy seeds against the exact OPT, with the guarded policies' aborting runs in parentheses, and each policy's mean over all its F3 runs (the pre-registered analysis, H4); set: the guard study's family instances or the confirmation's fresh instances. No criterion (H4: reported against the guarded baselines and the inner policy alone).}
\label{tab:fam-v2-f3}
\centering\footnotesize
\setlength{\tabcolsep}{3.4pt}
\begin{tabular}{@{}llrrrrrr@{}}
\toprule
Instance & Set & \multicolumn{1}{>{\raggedleft\arraybackslash}p{1.55cm}}{Sublet} & \multicolumn{1}{>{\raggedleft\arraybackslash}p{1.55cm}}{Critical-ratio renting} & \multicolumn{1}{>{\raggedleft\arraybackslash}p{1.55cm}}{Critical-ratio renting, no insurance} & \multicolumn{1}{>{\raggedleft\arraybackslash}p{1.55cm}}{Greedy + guard} & \multicolumn{1}{>{\raggedleft\arraybackslash}p{1.55cm}}{Greedy + one-way guard} & \multicolumn{1}{>{\raggedleft\arraybackslash}p{1.55cm}}{Lagged RetroRenting + one-way guard} \\
\midrule
$\beta=2$, $T=48$ & guard study & 1.708 (5) & 1.000 & 1.491 & 1.491 (0) & 1.491 (0) & 2.404 (10) \\
$\beta=2$, $T=192$ & guard study & 2.006 (7) & 1.000 & 1.526 & 1.526 (0) & 1.526 (0) & 2.436 (10) \\
$\beta=4$, $T=96$ & fresh & 1.825 (5) & 1.000 & 2.236 & 2.236 (0) & 2.236 (0) & 2.626 (10) \\
$\beta=6$, $T=48$ & guard study & 1.468 (3) & 1.000 & 2.807 & 3.443 (8) & 3.443 (8) & 2.591 (10) \\
$\beta=6$, $T=192$ & guard study & 2.002 (6) & 1.000 & 3.005 & 3.685 (10) & 3.685 (10) & 2.684 (10) \\
$\beta=14$, $T=48$ & guard study & 1.335 (2) & 1.000 & 5.026 & 3.723 (10) & 3.723 (10) & 2.675 (10) \\
$\beta=14$, $T=192$ & guard study & 1.892 (5) & 1.000 & 5.827 & 3.756 (10) & 3.756 (10) & 2.724 (10) \\
$\beta=24$, $T=96$ & fresh & 1.332 (2) & 1.000 & 8.387 & 3.778 (10) & 3.778 (10) & 2.730 (10) \\
$\beta=30$, $T=48$ & guard study & 1.173 (1) & 1.000 & 8.312 & 3.701 (10) & 3.701 (10) & 2.662 (10) \\
$\beta=30$, $T=192$ & guard study & 1.492 (3) & 1.000 & 10.987 & 3.712 (10) & 3.712 (10) & 2.682 (10) \\
\midrule
Mean over the runs &  & 1.623 (39) & 1.000 & 4.960 & 3.105 (68) & 3.105 (68) & 2.621 (100) \\
Runs &  & 100 & 10 & 10 & 100 & 100 & 100 \\
\bottomrule
\end{tabular}
\end{table*}

\textit{Development-exposed continuity (part grid).} Part grid reruns the end-to-end benchmark at the
\val{sf2.grid.nalign} alignments and the held-out cells of the \val{sf2.grid.ninst} instances of the guard study
(Section~\ref{sec:s-prereg-cells}(e); every value is in the data files
\url{e7v2_grid.csv} and \url{e7v2_guard_study.csv}); both are
development-exposed and reported for continuity, not as confirmation results. The guard study's stress criterion, $\Wzero\leq\val{sf2.grid.S}$ on every instance, holds
for Sublet (largest $\Wzero$ \val{sf2.grid.sublet.w0}) and fails for critical-ratio renting without the guard
(\val{sf2.grid.a9.w0}); its trace criterion is not computable, since part grid runs no renting baseline on these cells.
Sublet, one-way aborts in all \val{sf2.grid.ow.aborted} of its \val{sf2.grid.ow.runs} grid runs, at the first slot
in \val{sf2.grid.ow.slot0}, and then follows all-fallback, so that its $\rzero$ and $\Wzero$ entries are $1$
to the printed precision. Over the
policy seeds, no $\rzero$ entry of the grid spans more than \val{sf2.grid.seedrange} (two-timescale PD).

\FloatBarrier
\subsection{Demand One Slot Late}
\label{sec:s-causal}

This subsection reports the causal runs of Section~\ref{sec:s-further-runs} in full. Sublet, critical-ratio renting,
the primary baselines and the notice-aware policies rerun the \val{sf3.lag.weeks} confirmation weeks (weeks 301--316,
policy seed 0) under the seven lenders of the confirmation, each policy planning on the previous slot's demand; the
guard of Sublet and of Greedy + guard still tests the realized slot, which it bounds. RetroRenting-style, lagged,
already plans on the previous slot, so its rows are the confirmation's. Before the lagged runs,
\val{sf3.lag.gate.eq} of \val{sf3.lag.gate.n} reruns of the confirmation's runs reproduced their costs exactly with
the code of the further runs. Sublet costs less than the cheapest lagged primary baseline in \val{sf3.lag.wins.r0} of
\val{sf3.lag.weeks} weeks and than the cheapest lagged notice-aware policy in \val{sf3.lag.na.wins.r0}, and its
$\Wzero$ is below that of every lagged primary baseline in \val{sf3.lag.wins.w0} weeks. Against the lagged
notice-aware policies its $\Wzero$ is lower in \val{sf3.lag.na.wins.w0} weeks; in the others RetroRenting,
$\tau\geq1$~h, lagged, has the lower $\Wzero$, as with the slot revealed (Section~\ref{sec:s-confirmation}).
Fig.~\ref{fig:savings}(b) draws the lagged per-week margin and Table~\ref{tab:s-lag-v2-guard} gives the guard. The data files give the trace cost, $\Wzero$ and RC with their change from the revealed slot
(\url{lag_v2_policies.csv}), the cost under every lender (\url{lag_v2_modes.csv}), the margins with their sign counts
(\url{lag_v2_margins.csv}) and every run's cost, lagged and revealed (\url{lag_v2_runs.csv}).

\begingroup\footnotesize\setlength{\tabcolsep}{2.4pt}
\begin{longtable}{@{}p{1.3in}lrrrrrrr@{}}
\caption{The guard of Sublet, lagged, and of greedy renting with the guard, inner policy lagged (the guard's test reads the realized slot), per lender and over all lenders, over the 16 confirmation weeks (weeks 301--316, policy seed 0): runs, runs with a projected slot (Projected), projected slots, K0 uses, aborts, certificates held and envelope violations (Env.). On the 72 runs of Sublet, lagged, with no projected slot and no abort, its $r_0$ equals that of critical-ratio renting, lagged, exactly in 72; the 40 runs that projected or aborted are left out. Before the lagged runs, 96 of 96 reruns of the confirmation's runs reproduced their $r_0$ exactly, at the commit of the lagged runs.}\label{tab:s-lag-v2-guard}\\
\toprule
Policy & Lender & Runs & Projected & Proj.\ slots & K0 & Aborts & Held & Env. \\
\midrule\endfirsthead
\multicolumn{9}{@{}l}{Table~\thetable, continued}\\[2pt]
\toprule
Policy & Lender & Runs & Projected & Proj.\ slots & K0 & Aborts & Held & Env. \\
\midrule\endhead
\bottomrule\endlastfoot
\raggedright Sublet, lagged & L-tr & 16 & 4 & 11 & 0 & 0 & 16 & 0 \tabularnewline*
 & L-eg & 16 & 8 & 386 & 4 & 0 & 16 & 0 \tabularnewline*
 & L-ss & 16 & 8 & 335 & 4 & 0 & 16 & 0 \tabularnewline*
 & L-iid-0.05 & 16 & 4 & 12 & 1 & 0 & 16 & 0 \tabularnewline*
 & L-iid-0.2 & 16 & 4 & 36 & 0 & 0 & 16 & 0 \tabularnewline*
 & L-co & 16 & 8 & 189 & 3 & 0 & 16 & 0 \tabularnewline*
 & L-hon & 16 & 4 & 10 & 0 & 0 & 16 & 0 \tabularnewline*
 & all & 112 & 40 & 979 & 12 & 0 & 112 & 0 \tabularnewline
\midrule
\raggedright Greedy + guard, & L-tr & 16 & 13 & 2,675 & 125 & 0 & 16 & 0 \tabularnewline*
\raggedright \quad inner lagged & L-eg & 16 & 16 & 25,102 & 0 & 0 & 16 & 0 \tabularnewline*
 & L-ss & 16 & 16 & 25,095 & 8 & 0 & 16 & 0 \tabularnewline*
 & L-iid-0.05 & 16 & 14 & 1,946 & 127 & 0 & 16 & 0 \tabularnewline*
 & L-iid-0.2 & 16 & 15 & 3,235 & 110 & 0 & 16 & 0 \tabularnewline*
 & L-co & 16 & 16 & 23,850 & 26 & 0 & 16 & 0 \tabularnewline*
 & L-hon & 16 & 14 & 2,335 & 167 & 0 & 16 & 0 \tabularnewline*
 & all & 112 & 104 & 84,238 & 563 & 0 & 112 & 0 \tabularnewline
\end{longtable}
\endgroup

\FloatBarrier
\subsection{Held-Out Calibration}
\label{sec:s-oos}

This subsection reports the out-of-sample runs of Section~\ref{sec:s-further-runs} in full. Each of two folds has
\val{sf3.oos.cells} three-day cells, and cell $k$, counted from $0$, takes the draws of confirmation week $301+k$ (policy seed 0). In the
forward fold the MaaS lenders are calibrated on days 1--4 of the trace week and evaluated on days 5--7; in the reverse
fold they are calibrated on days 4--7 and evaluated on days 1--3. In both folds the spot pools are calibrated on weeks
1--12 of their series and evaluated on a later three-day block per cell. Each cell's demand comes from held-out weeks
and is the same in both arms; the in-sample arm calibrates every lender on its whole series, the evaluated window
included, so that the difference between the arms isolates the lender calibration. Sublet, critical-ratio renting, the
primary baselines, the four notice-aware policies, critical-ratio planning and the ablation with the $k^\ast$ contract
run under L-tr, under L-vr (the trace lender with buffer violations as reclaims without notice), under the five stress
lenders and under L-hon.

Out of sample under L-tr, Sublet costs less than every primary baseline in \val{sf3.oos.fwd.wins} forward and
\val{sf3.oos.rev.wins} reverse cells of \val{sf3.oos.cells}, and its $\Wzero$ is below that of every primary baseline
in \val{sf3.oos.fwd.w0} and \val{sf3.oos.rev.w0} cells. With the confirmation's thresholds applied to the cells
(Table~\ref{tab:s-oos-rules}), the rule of H1 holds in both folds and both arms, under L-tr and under L-vr, and the
rules of H2 and H2b, which require every cell, do not. Sublet's out-of-sample $\Wzero$ is below the bill in
\val{sf3.oos.fwd.below1} and \val{sf3.oos.rev.below1} cells; in the other two, every primary baseline's $\Wzero$
exceeds the bill as well. Its $\Wzero$ is below that of every notice-aware policy in \val{sf3.oos.fwd.na} and
\val{sf3.oos.rev.na} cells; in the others RetroRenting, $\tau\geq1$~h, has the lower $\Wzero$, as in the confirmation
(Section~\ref{sec:s-confirmation}). Fig.~\ref{fig:robust}(b) draws the per-cell margins and
Table~\ref{tab:s-oos-rules} gives the confirmation's rules on the cells. The data files give the margins under every lender (\url{oos_margins.csv}), every
policy's costs and their change (\url{oos_policies.csv}), the buffer violations and reclaims per lender source
(\url{oos_sources.csv}) and every run's cost in both arms, with its difference from the confirmation's run of the same
week (\url{oos_runs.csv}).

\begingroup\footnotesize\setlength{\tabcolsep}{3.0pt}
\begin{longtable}{@{}p{1.55in}p{1.22in}p{1.22in}p{1.22in}p{1.22in}@{}}
\caption{The confirmation's registered rules for the trace cost and the worst case, applied descriptively to the out-of-sample folds over 16 cells (cells 0--15; policy seed 0) with the confirmation's thresholds; a rule is evaluated only on 16 cells. The margin is the least primary baseline minus Sublet, and a missing run is a loss.}\label{tab:s-oos-rules}\\
\toprule
Rule & Forward, out of sample & Forward, in sample & Reverse, out of sample & Reverse, in sample \\
\midrule\endfirsthead
\multicolumn{5}{@{}l}{Table~\thetable, continued}\\[2pt]
\toprule
Rule & Forward, out of sample & Forward, in sample & Reverse, out of sample & Reverse, in sample \\
\midrule\endhead
\bottomrule\endlastfoot
\raggedright Cost under L-tr: Sublet below every primary baseline in at least 12 of 16 cells, median margin at least 0.02 & \raggedright won 16 of 16; median 0.052 [0.005, 0.388]; met & \raggedright won 16 of 16; median 0.055 [0.002, 0.202]; met & \raggedright won 15 of 16; median 0.058 [$-$0.043, 0.309]; met & \raggedright won 16 of 16; median 0.051 [0.005, 0.291]; met \tabularnewline
\midrule
\raggedright Cost under L-vr: Sublet below every primary baseline in at least 12 of 16 cells, median margin at least 0.02 & \raggedright won 16 of 16; median 0.052 [0.004, 0.388]; met & \raggedright won 16 of 16; median 0.055 [0.002, 0.202]; met & \raggedright won 15 of 16; median 0.058 [$-$0.043, 0.305]; met & \raggedright won 16 of 16; median 0.051 [0.005, 0.291]; met \tabularnewline
\midrule
\raggedright $W_0$: below 1 and below every primary baseline in all 16 cells, median at most 0.85 & \raggedright below 1 in 14, below the set in 15 of 16; median 0.762 [0.645, 1.141]; not met & \raggedright below 1 in 13, below the set in 15 of 16; median 0.785 [0.628, 1.055]; not met & \raggedright below 1 in 14, below the set in 15 of 16; median 0.764 [0.644, 1.139]; not met & \raggedright below 1 in 13, below the set in 15 of 16; median 0.785 [0.628, 1.055]; not met \tabularnewline
\midrule
\raggedright $W_0$ below each of RetroRenting, $\tau\geq1$ h; Greedy + guard; Greedy + notice layer; and RetroRenting + notice layer in all 16 cells (per-policy counts in this order) & \raggedright below all in 14 of 16 (14, 16, 16, 16); not met & \raggedright below all in 13 of 16 (13, 16, 16, 16); not met & \raggedright below all in 13 of 16 (13, 16, 16, 16); not met & \raggedright below all in 13 of 16 (13, 16, 16, 16); not met \tabularnewline
\end{longtable}
\endgroup

\FloatBarrier
\subsection{Sensitivity of Sublet}
\label{sec:s-sens}

This subsection reports the sensitivity study of Section~\ref{sec:s-further-runs} in full: Sublet, critical-ratio
renting, Greedy, back-off and RetroRenting-style on weeks 301--304 under L-tr (policy seed 0), one assumption at a
time. One of the two baselines is the cheapest primary baseline in every week of the confirmation. At the default,
Sublet's median saving on these weeks is \val{sf3.s1.default}\%. Its cost is below that of both baselines in every
week at \val{sf3.s1.reg.hold} of the \val{sf3.s1.reg} settings, the default included, and under L-rf and L-vr;
counting the settings other than the default and the two lender variants, it does so at \val{sf3.s1.hold} of
\val{sf3.s1.points}. Fig.~\ref{fig:sens} draws the ten rows of widest range. In every row on LLMs and demand and in the
rows $V_\ell$, lease quantile, layer GPUs and buffer quantile, the demand scale is re-solved to keep the market
tightness at its default $0.5$ (in its own row, at the row's values); the rows L-rf and L-vr and the buffer quantile
$0.999$ reuse the confirmation's runs. At the load scenarios and transfer fees, Sublet's $\Wzero$
on weeks 301--302 is below the bill and below that of Greedy, back-off, RetroRenting-style and CoCaR-style at
\val{sf3.s1.w0.hold} of these \val{sf3.s1.w0.points} settings, the default included (data file \url{s1v2_w0.csv}). In
the confirmation's seed runs on these weeks, Sublet's cost does not change with the policy seed (data file \url{e7v2_seeds.csv}). In all \val{sf3.s1.fb} of Sublet's runs of this study $S$ follows $\FB$ at every slot
and the guard never aborts. In every run at or above the bill, under the trace lender in the rows $\alpha$, load
scenario, transfer fee, slow-loop slot and split of $\mu$ of the data file \url{s1v2_points.csv} and under the stress
lenders
at the transfer fees, the guard projects, and Theorem~\ref{thm:additive} bounds the cost by the bill plus $\Wk(T)$; at
the fee with $\rho=4$, Sublet's median $\Wzero$ on weeks 301--302 is \val{sf3.s1.fee4.w0} and critical-ratio
renting's \val{sf3.s1.fee4.w0a9} (counts computed after the registered analysis from the runs' records). The data file \url{s1v2_points.csv} gives
every setting's savings, the margin over the two baselines and the price of the guard, and \url{s1v2_runs.csv} every
run's cost.

\FloatBarrier
\subsection{Redundancy with Spares}
\label{sec:s-redundancy}

This subsection reports the redundancy study of Section~\ref{sec:s-further-runs} in full, on the redundancy instance
of Table~\ref{tab:s-grids} with its config seeds $301$--$304$ (policy seed 0): Sublet, critical-ratio renting,
Greedy, back-off and RetroRenting-style, and SpotHedge-style with $\NExtra=0$ and $2$ at $\mu=\btilde$. Sublet costs
less than every baseline of the cell in every config seed in \val{sf3.e5.hold} of \val{sf3.e5.cells} cells, and less
than both Greedy, back-off and RetroRenting-style in \val{sf3.e5.pair}: the cells of the short-notice menu except the
stranding ratio $\mu/\btilde=2$, where Greedy, back-off costs less in seed $301$. In the five cells of the long-notice
menu, RetroRenting-style is the cheapest baseline and costs less than Sublet in every seed but $301$. When one group
holds all lenders, every baseline costs more than the all-fallback cost in every seed of the short-notice menu. Two
spares per pool raise SpotHedge-style's cost in every cell and config seed (data file \url{e5v2_margins.csv}). The
data file \url{e5v2_costs.csv} gives every policy's cost per cell, and \url{e5v2_runs.csv} every run's cost.

\begin{figure}[!htbp]
\centering
\includegraphics[trim=0 5.3pt 0 5.9pt,clip]{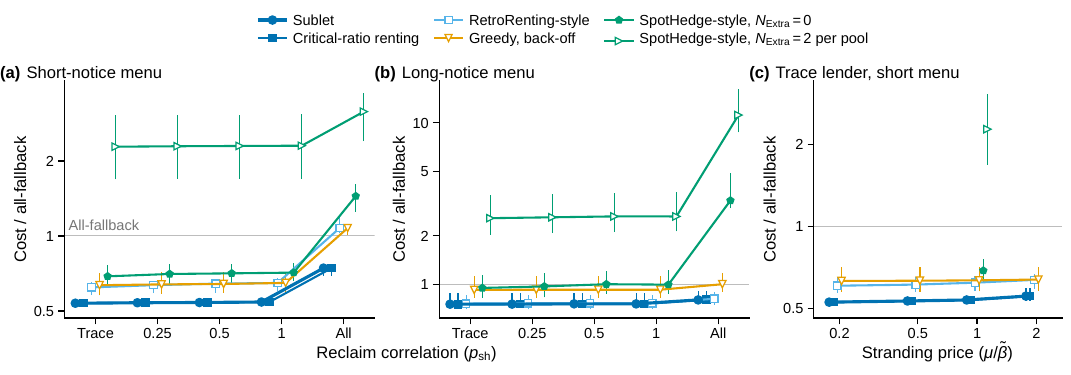}
\caption{Redundancy under correlated reclaims on config seeds $301$--$304$: cost over the all-fallback cost (overflow
accounting), the median over the seeds with min--max bars, logarithmic $y$ axes. (a)~The short-notice ($0$, $1$, $2$~min) and (b)~the
long-notice menu ($60$, $120$, $240$~min) at $\mu=\btilde$ against the correlation: the trace lender (Trace); a
reclaim repeated at each other lender of its group with probability $p_{\mathrm{sh}}$ ($0.25$ to $1$); one group of
all lenders at $p_{\mathrm{sh}}=1$ (All). (c)~The trace lender, short-notice menu, against $\mu/\btilde$
(SpotHedge-style at $\mu=\btilde$ only). SpotHedge-style keeps $\NExtra$ spare replicas per pool.}
\label{fig:s-sf_e5_v2}
\end{figure}

\FloatBarrier
\subsection{Request-Level Replay}
\label{sec:s-replay}

This subsection reports the request-level replay of Section~\ref{sec:s-further-runs} in full. The request-level
instance is one borrower's Azure 2024 conversation week at $\mu=\btilde$, run in the fluid model and replayed request by
request for Sublet, critical-ratio renting, RetroRenting-style and Greedy, back-off, per tier, smoothing window and
alignment (config and lender seed); the Mooncake hour (tier M) is replayed per window with and without prefix hits. The replay draws each trace request as copies, on average as many as the
demand scale; a replica serves at most \val{sa.a5.conc} concurrent sequences, its sequence slots, at its tier's TPOT,
and a copy holds one sequence slot for its weighted size times TPOT. On the request-level instance, the
fluid and replayed orders of the four policies agree in \val{sf3.e8.same} of \val{sf3.e8.cells} cells; the replay
reverses critical-ratio renting's order with Sublet in \val{sf3.e8.flip.a9} cells, RetroRenting-style's in
\val{sf3.e8.flip.rr} and Greedy, back-off's in \val{sf3.e8.flip.bo}. Sublet costs less than both baselines in
\val{sf3.e8.fluid} cells in the fluid model and in \val{sf3.e8.replay} replayed. On the Mooncake hour no order of the
four policies with Sublet reverses, with or without prefix hits; with prefix hits, the replay reverses the order of the
two-timescale PD and Sublet in \val{sf3.e8.flip.pd} of the \val{sf3.e8.mc.n} windows. The replay serves each copy at
once on a free sequence slot or on fallback, without a queue, from the borrower's own capacity first, so the copies that own
capacity serves are the same for every policy; bursts within a smoothing window raise the overflow, and with it the
all-fallback bill, to \val{sf3.e8.growth.lo}--\val{sf3.e8.growth.hi} times the fluid one. Over that replayed bill,
computed after the registered analysis from the stored replays, Sublet's cost is a median \val{sf3.e8.rep.sublet}
(\val{sf3.e8.rep.lo}--\val{sf3.e8.rep.hi}; \val{sf3.e8.fl.sublet} in the fluid model over the fluid bill),
RetroRenting-style's \val{sf3.e8.rep.rr} and Greedy, back-off's \val{sf3.e8.rep.bo}. The data files give the counts
of the orders and the relative errors per tier and window (\url{e8v2_tiers.csv}), the Mooncake hour
(\url{e8v2_mooncake.csv}) and every cell (\url{e8v2_cells.csv}).

\begin{figure}[!htbp]
\centering
\includegraphics[trim=0 6.9pt 0 3.3pt,clip]{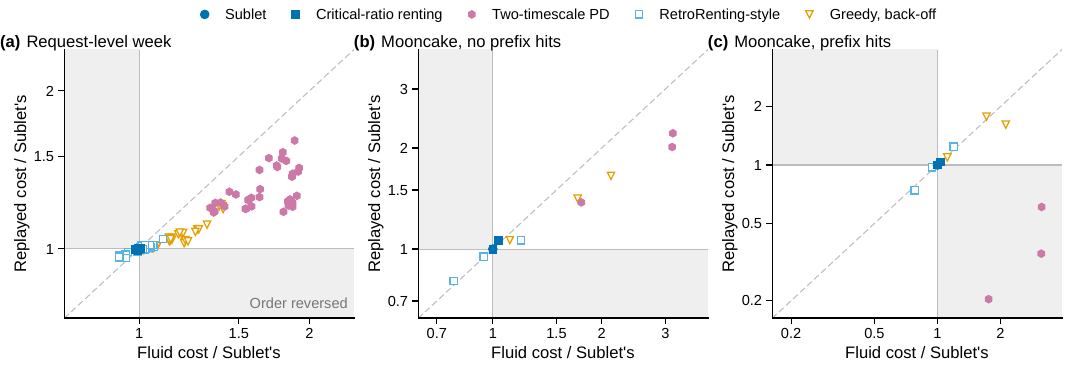}
\caption{Fidelity of the fluid routing model for Sublet and its baselines: each policy's cost over Sublet's in the
same cell (overflow accounting), in the fluid model ($x$) and replayed ($y$), logarithmic scales. (a)~The Azure 2024
conversation week at $\mu=\btilde$, one point per tier (S, M, L), smoothing window ($5$, $15$ and $60$~min) and
alignment ($1$--$4$); (b)~the Mooncake hour (tier M), one point per window, without and (c)~with prefix hits. Shaded
quadrants: the replay reverses a policy's order with Sublet; dashed diagonal: the ratio is unchanged.}
\label{fig:s-sf_e8_v2}
\end{figure}

\FloatBarrier
\subsection{Scaling}
\label{sec:s-scale}

This subsection reports the scaling study of Section~\ref{sec:s-further-runs} in full. Sublet and critical-ratio
renting, its inner policy, run one simulated day of the scaling instance (Table~\ref{tab:s-grids}) at every point of
its grid, from \val{sf3.e9.pairs.lo} to \val{sf3.e9.pairs.hi} sites $\times$ LLMs, at \val{sf3.e9.align} alignments,
\val{sf3.e9.runs} runs in all, each timed job alone on the host. The guard's overhead is Sublet's act time per
slow-loop slot minus critical-ratio renting's in the same alignment. At the full menu's largest point,
\val{sf3.e9.pairs.full} sites $\times$ LLMs, it is a median \val{sf3.e9.over}~s per five-minute slot, and
\val{sf3.e9.over.r}~s at the reduced menu's largest point. Sublet's mean act time per slot is at most
\val{sf3.e9.max}~s in any run, \val{sf3.e9.share} of the slot, and its peak memory at most \val{sf3.e9.mem}~MB. A timed
copy of Sublet splits the guard's time by part at one alignment per point; its runs equal the untimed runs bit for bit
at all \val{sf3.e9.split} points. At the full menu's largest point the guard takes \val{sf3.e9.guard}~s per slot in
that run, \val{sf3.e9.safe.share} of it the safe expert's step; the guard's test, the online lower bound, the
projection and the rest take \val{sf3.e9.own}~ms. The data files give every point (\url{e9v2_overhead.csv}), the
split (\url{e9v2_split.csv}) and every run (\url{e9v2_runs.csv}).

\FloatBarrier
\subsection{Stronger Baselines}
\label{sec:s-x4}

This subsection reports the baseline study of Section~\ref{sec:s-further-runs} in full. Besides the fifteen policies
of the held-out calibration, it runs the transplants of critical-ratio renting's base contract $\bar k$ onto five
primary baselines, protected-only renting, SpotHedge-style with one or two spares per pool (kept also while idle) or per
LLM (with $\bar k$), MPC, with the oracle forecast as a lookahead reference that no comparison set contains, and the settings that
the tuning rules T and W select (Section~\ref{sec:s-baselines}), on the \val{sf3.bl.weeks} confirmation weeks
(weeks 301--316, policy seed 0) under the seven lenders of the confirmation and the six of Section~\ref{sec:s-x5}; the oracle
reference runs under L-tr and L-hon only. The tuning grids ran on weeks 113--116 under L-tr and the five stress
lenders. Among the configurations with every run, rule T selects the one of least median $r_0$ under L-tr and rule W
the one of least median $\Wzero$ (Section~\ref{sec:s-baselines}); the selection program was registered with the
analysis before the runs. On weeks 121--124 every family's selections held against its as-built setting: the median
$r_0$ of rule T's selection and the median $\Wzero$ of rule W's are at most the as-built setting's (data file
\url{e7r_grid.csv}). Several selections are policies of the study: rule T selects Greedy, back-off for
greedy renting, the $\bar k$ transplant for ski rental and RetroRenting-style, and the as-built setting for
SpotHedge-style; rule W selects the $\bar k$ transplant for greedy renting and ski rental, and RetroRenting,
$\tau\geq1$~h, for RetroRenting-style; both rules select MPC with the $\bar k$ contract, which the tables call MPC.

Under the trace lender Sublet costs less than every baseline in every week: its margin over the least $r_0$ of all
baselines in the same week, MPC's in every week, has median \val{sf3.bl.all.r0.med}
(\val{sf3.bl.all.r0.min}--\val{sf3.bl.all.r0.max}). The base contract $\bar k$ bounds much of the worst case: the
transplants lower the primary baselines' $\Wzero$, greedy renting's from \val{sf3.bl.bl1.w0} to
\val{sf3.bl.bl1c2.w0} and ski rental's from \val{sf3.bl.bl2.w0} to \val{sf3.bl.bl2c2.w0}, and critical-ratio renting
with the $k^\ast$ contract keeps Sublet's trace cost (median \val{sf3.bl.kstar.r0}) while its $\Wzero$ rises to
\val{sf3.bl.kstar.w0}. Sublet still costs less than the best transplant in every week, by a median
\val{sf3.bl.c2.r0.med} on $r_0$ and \val{sf3.bl.c2.w0.med} on $\Wzero$ (at least \val{sf3.bl.c2.w0.min}), and less than
every setting of rule T in every week. Protected-only renting, which never holds a revocable lease, has median $r_0$
\val{sf3.bl.a9p.r0} (\val{sf3.bl.a9p.r0.lo}--\val{sf3.bl.a9p.r0.hi}): revocable leasing carries Sublet's saving, a
median margin of \val{sf3.bl.a9p.marg}, and with its revocation layer Sublet's $\Wzero$ is below protected-only
renting's in every week as well (median margin \val{sf3.bl.a9p.w0.med}). Spares raise SpotHedge-style's cost: its
median $r_0$ is \val{sf3.bl.sh0.r0} without spares, \val{sf3.bl.shllm1.r0} and \val{sf3.bl.shllm2.r0} with one and
two spares per LLM, and \val{sf3.bl.shpool1.r0} and \val{sf3.bl.shpool2.r0} with one and two per pool.

On the worst case, MPC at its tuned setting is the one baseline with a lower median $\Wzero$ than Sublet's,
\val{sf3.bl.mpc.w0} against \val{sf3.bl.sublet.w0}; Sublet's $\Wzero$ is lower in \val{sf3.bl.mpc.w0.wins} of the \val{sf3.bl.weeks} weeks, the
margins ranging from \val{sf3.bl.mpc.w0.min} to \val{sf3.bl.mpc.w0.max}. Over the least $\Wzero$ of all baselines per
week, MPC's or that of RetroRenting, $\tau\geq1$~h, Sublet's margin has median \val{sf3.bl.all.w0.med} and minimum
\val{sf3.bl.all.w0.min}. Both policies pay for their worst case under the trace lender, where Sublet costs less than
each in every week, by a median \val{sf3.bl.mpc.r0.med} and \val{sf3.bl.tau60.r0.med}; even with the oracle forecast,
MPC at its as-built setting costs more than Sublet in \val{sf3.bl.oracle.wins} of the \val{sf3.bl.weeks} weeks (median margin
\val{sf3.bl.oracle.med}). Sublet's cost also carries the bound of Theorem~\ref{thm:additive} under every lender, the
all-fallback bill plus $\Wk(T)$ when $S$ follows $\FB$, which no baseline without the guard has: in all
\val{sf3.cert.e7r} guarded runs of the study, Sublet's and Greedy + guard's under L-tr and the six new lenders, the
certificate holds, the guard never aborts, and $S$ follows $\FB$ at every slot in all \val{sf3.fb.e7r}. Fig.~\ref{fig:robust}(c)
draws the per-week margins. The data files give every policy's $r_0$, $\Wzero$, $W_0^+$ and RC (\url{e7r_tags.csv}), the
margins with their sign counts, over each policy and over the best member of each comparison set
(\url{e7r_margins.csv}), the tuning grids with the selection and its confirmation (\url{e7r_grid.csv}) and every run's
cost (\url{baseline_study_runs.csv}).

\FloatBarrier
\subsection{Stress Regimes}
\label{sec:s-x5}

This subsection reports the stress regimes of the baseline study in full. Six lenders join the seven of the
confirmation (Section~\ref{sec:s-prereg}): i.i.d.\ lenders at $p=\val{ev7.st.p.lo}$ and
$p=\val{ev7.st.p.mid}$ per site and slot, SpotLake's daily interruption shares at high and at low availability read
as a constant hazard, and at $p=\val{ev7.st.p.hi}$, MaaS's \val{lend.reclaims.maas.hi} reclaims per day; the regional
lender, in which each reclaim onset spreads to every other lender of its region with probability \val{ev7.st.reg.lo}
or $1$; and the peak-aligned trace lender, which moves each lender's daily slack minimum onto its region's borrower
peak. Every policy of Section~\ref{sec:s-x4} but MPC with the oracle forecast runs under all of them on weeks
301--316. $W_0^+$ is the largest $r_0$ over the five stress lenders of the confirmation and the six new ones; the
adaptive lender of Theorem~\ref{thm:lower}(a) enters it through its equivalence with the eager lender, and on the
confirmation's \val{sf3.st.ad.pairs} paired runs of the two their $r_0$ are equal.

The new lenders leave every policy's median worst case unchanged: each median $W_0^+$ equals the median $\Wzero$
(data file \url{e7r_tags.csv}), and Sublet's $W_0^+$ equals its $\Wzero$ in every week, reached under the eager lender
(data file \url{e7r_stress.csv}). Sublet's $r_0$ stays below the all-fallback bill under all thirteen lenders in every
week; its largest is \val{sf3.st.w0plus.max}. Under the i.i.d.\ lenders its median $r_0$ rises from \val{sf3.st.hon} at $p=0$
(L-hon) to \val{sf3.st.p0124} at $p=\val{ev7.st.p.hi}$ and \val{sf3.st.p2} at $p=\val{ev.iid.hi}$, where it is at most \val{sf3.st.p2.max} in
every week, and the median of every primary baseline and notice-aware policy lies above Sublet's at every $p$
(primary baselines: Fig.~\ref{fig:robust}(a); all policies: data file \url{e7r_modes.csv}). Reclaims correlated within a region raise Sublet's median $r_0$ from
\val{sf3.bl.sublet.r0} under L-tr to \val{sf3.st.reg05} at spreading probability \val{ev7.st.reg.lo} and
\val{sf3.st.reg1} at $1$,
and the peak-aligned lender to \val{sf3.st.pk}, against \val{sf3.st.bo.reg05}, \val{sf3.st.bo.reg1} and
\val{sf3.st.bo.pk} for Greedy, back-off, the primary baseline of least median under these three lenders.
Protected-only renting holds no revocable lease, and its $r_0$ is the same under every lender in every week.
The data files give every policy's $r_0$ under every lender (\url{e7r_modes.csv}) and the weeks by the least $p$ at
which a policy's $r_0$ exceeds the all-fallback bill and the lenders at which its $W_0^+$ is reached
(\url{e7r_stress.csv}).

\FloatBarrier
\subsection{Request-Level Replay with a Queue}
\label{sec:s-replay-queue}

This subsection reports the replay with a queue of Section~\ref{sec:s-further-runs} in full. It reruns the
request-level replay of Section~\ref{sec:s-replay} on its \val{sf3.q.cells} cells (tiers S, M and L, smoothing windows
of $5$, $15$ and $60$~min, alignments $1$--$4$, $\mu=\btilde$, the trace lender, policy seed 0) for Sublet,
critical-ratio renting, RetroRenting-style and Greedy, back-off, each through the placement of its fluid run, and for
the all-fallback bill, which serves on the borrower's own capacity and sends the rest to fallback. A request copy that
finds no free replica now waits in one FIFO queue for at most $W$ seconds before it falls back, with
$W\in\{0,\val{sf3.q.w1},\val{sf3.q.wstar},\val{sf3.q.w10}\}$ and the primary limit $W^\ast=\val{sf3.q.wstar}$~s
registered before the runs; waiting costs nothing, and a copy that waits longer than $W$ falls back at its full size.
At $W=0$ the replay is the earlier one: check Q-0 finds, for all \val{sf3.q.q0.eq} of the \val{sf3.q.q0.n} pairs of
a policy and a cell, the fluid and the replayed cost equal to those of Section~\ref{sec:s-replay} to a relative
$10^{-9}$. A copy
served by a replica has a time to first token (TTFT) of its wait plus its prefill time at the tier's prefill rate; a
fallback copy adds a fallback latency
$D_{\mathrm{fb}}\in\{\val{sf3.q.dfb.lo},\val{sf3.q.dfb},\val{sf3.q.dfb.hi}\}$~s and its wait, if it waited. Every
minute of a policy's run falls in the first minute class that applies: reclaim (from the notice of a lease that carries the
LLM to the end of the reload after the lease's death), load (while a replica of the LLM loads), overflow (the fluid
model sends demand beyond the borrower's own capacity to the platform) and base (none of these).

\begin{figure}[!htbp]
\centering
\includegraphics[trim=0 5.3pt 0 3.3pt,clip]{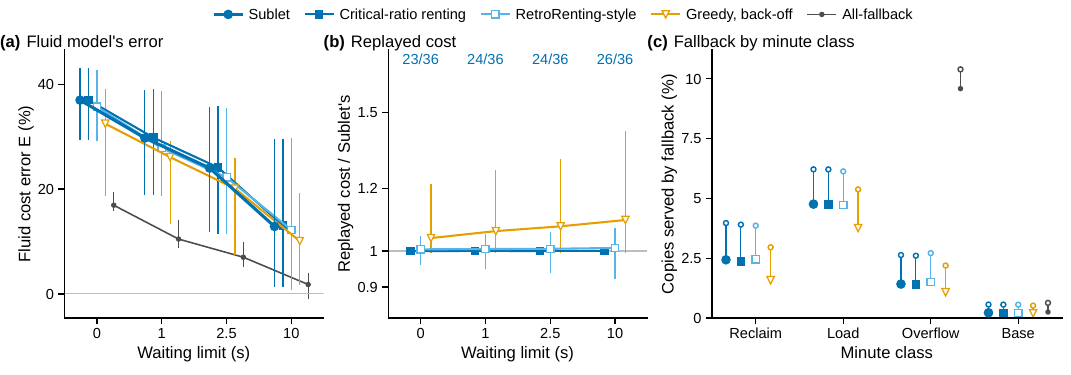}
\caption{The replay with a queue on the \val{sf3.q.cells} cells of the request-level instance: a copy that finds no
free replica waits up to $W$, then falls back; overflow accounting. (a)~The relative cost error $E$ against $W$: the median over the cells
(marker) and the interquartile range (bar); All-fallback: the bill's own error. (b)~Each policy's replayed cost over
Sublet's: median and min--max, logarithmic; above each $W$, the cells in which Sublet costs less than both RetroRenting-style and Greedy, back-off.
In (a) and (b) $W$ is ordinal and the policies are offset sideways. (c)~The share of copies served by fallback per
minute class, pooled over the tiers: the marker at $W^\ast=\val{sf3.q.wstar}$~s, an open dot at $W=0$; All-fallback
has only the overflow and base classes.}
\label{fig:s-sf_e8q}
\end{figure}

The registered reading Q-1 holds if Sublet's median $|E|$, the fluid model's relative cost error
$E=(C_{\mathrm{replay}}-C_{\mathrm{fluid}})/C_{\mathrm{replay}}$, is lower at $W^\ast$ than at $W=0$ and Sublet
costs less than both RetroRenting-style and Greedy, back-off in at least as many cells at $W^\ast$ as at $W=0$.
Q-1 holds: Sublet's median $|E|$ falls from \val{sf3.q.e.w0} at $W=0$ to \val{sf3.q.e.w1},
\val{sf3.q.e.ws} and \val{sf3.q.e.w10} at $W=\val{sf3.q.w1}$, \val{sf3.q.wstar} and \val{sf3.q.w10}~s, and it costs
less than both baselines in \val{sf3.q.wins.w0}, \val{sf3.q.wins.w1}, \val{sf3.q.wins.ws} and \val{sf3.q.wins.w10} of
the \val{sf3.q.cells} cells. The errors of the other policies fall alike: Greedy, back-off's from \val{sf3.q.e.bo.w0}
to \val{sf3.q.e.bo.ws} at $W^\ast$, RetroRenting-style's from \val{sf3.q.e.rr.w0} to \val{sf3.q.e.rr.ws}, and the
all-fallback bill's own error from \val{sf3.q.bill.w0} to \val{sf3.q.bill.ws}. Up to $W^\ast$ the replay costs more
than the fluid model in every cell and for every policy; at $W=\val{sf3.q.w10}$~s it costs less in
\val{sf3.q.neg.w10} cells for Sublet and \val{sf3.q.bill.neg.w10} for the bill, since a copy that waits is served by
capacity that frees within the minute, which the fluid model books as fallback. The fluid and replayed orders of the
four policies agree in \val{sf3.q.same.w0} cells at $W=0$, \val{sf3.q.same.ws} at $W^\ast$ and \val{sf3.q.same.w10}
at $W=\val{sf3.q.w10}$~s. Sublet's margin, the replayed cost of the cheaper baseline minus Sublet's in percentage
points of the replayed bill, has median \val{sf3.q.delta.w0} at $W=0$ and \val{sf3.q.delta.ws} at $W^\ast$
(\val{sf3.q.delta.ws.min} to \val{sf3.q.delta.ws.max} over the cells). Over the replayed bill, Sublet's median cost
is \val{sf3.q.r.sublet.w0} at $W=0$ and \val{sf3.q.r.sublet.ws} at $W^\ast$, critical-ratio renting's
\val{sf3.q.r.a9.w0} and \val{sf3.q.r.a9.ws}, Greedy, back-off's \val{sf3.q.r.bo.w0} and \val{sf3.q.r.bo.ws}, and
RetroRenting-style's \val{sf3.q.r.rr.w0} and \val{sf3.q.r.rr.ws}: critical-ratio renting's median lies below
Sublet's at both limits and, at $W^\ast$, RetroRenting-style's too, while Sublet costs less than both baselines in
\val{sf3.q.wins.ws} of the cells. In tier L it costs less than both in \val{sf3.q.wins.l.w0} of the \val{sf3.q.tier.n}
cells at $W=0$ and in \val{sf3.q.wins.l.ws} at $W^\ast$ (data file \url{e8q_costs.csv}).

The queue trades latency for cost (Q-2, descriptive). Pooled over the tiers, the share of Sublet's copies served by
fallback falls from $W=0$ to $W^\ast$ in every minute class. At $D_{\mathrm{fb}}=\val{sf3.q.dfb}$~s, the $99$th
percentile of Sublet's TTFT in tier S rises from \val{sf3.q.p99.s.w0} to \val{sf3.q.p99.s.ws}~s, and the share of its
copies within the tier's TTFT objective of \val{sf3.q.slo.s}~s changes from \val{sf3.q.att.s.w0} to
\val{sf3.q.att.s.ws}. A tier whose objective is shorter than $W^\ast$, here tier S, pays for the queue in latency;
tiers M and L keep their objectives in nearly every copy.

The decomposition Q-3 traces the fluid model's error to bursts that it smooths away, within the minute and within the
smoothing window: for Sublet, the median gap between the replayed and the fluid cost falls from
\val{sf3.q.d.gap.w0}~USD at $W=0$ to \val{sf3.q.d.gap.ws}~USD at $W^\ast$, as the extra fallback falls and stranding
rises. Warm capacity above the demand absorbs such bursts, and Greedy, back-off, which holds it in a median
\val{sf3.q.head.bo} of the minutes, has the smallest error of the four policies at every $W$. Fig.~\ref{fig:s-sf_e8q} gives the errors, the replayed costs and the fallback shares.
The data files give the costs, errors and margins per waiting limit and tier (\url{e8q_costs.csv}), the decomposition
(\url{e8q_decomp.csv}), every cell (\url{e8q_cells.csv}), and the fallback shares and the TTFT per tier, policy,
waiting limit, minute class and fallback latency (\url{e8q_latency.csv}), with their summary at $W^\ast$ and $W=0$
(\url{e8q_latency_table.csv}).

\FloatBarrier
\subsection{Spend Caps}
\label{sec:s-caps}

This subsection reports the spend-cap runs of Section~\ref{sec:s-further-runs} in full. A spend cap runs an inner
policy and stops spending once the cost so far crosses the all-fallback cost so far plus an allowance $X$, the rule a
platform would write first to keep a run under the bill plus a budget. Proposition~\ref{prop:s-naive-caps}
(Section~\ref{sec:s-naive-caps}) shows by example that a cap without one of the terms of Algorithm~1's test, or without
its release, exceeds that line by an amount no function of $X$ bounds; these runs measure what such caps do on the
instances of the evaluation. With $C_{\FB}(t)$ the all-fallback cost through slot $t$ and the allowance $X(t)$, the
paid caps' test binds at slot $t$ when $\ALG(t-1)>C_{\FB}(t-1)+X(t)$, and the slot-count cap's test when the cost so far plus the
purchases and rent of the inner policy's list for slot $t$ exceeds $C_{\FB}(t)+X(t)$. When the cap binds, the stop rule
drops the slot's purchases, executes the rest and tests again at the next slot; the latch rule releases every held lease
once and buys nothing more. Seven caps run: around critical-ratio renting, Sublet's inner policy, the paid stop cap at $X=B(t)$, Sublet's
online allowance (``cap $B(t)$''), its latched and its slot-count variant, and the paid stop cap at $X=0$ and at
$X(t)=\val{sf3.cap.x5}$ of $C_{\FB}(t-1)$ (``cap $0$'', ``cap $5\%$''); around greedy renting, the paid stop cap at
$X=B(t)$ and at $X=0$. A cap at $X=B(t)$ uses the series $B(t)$ of Sublet's run on the same instance. Part week runs
the caps on the \val{sf3.cap.weeks} confirmation weeks (weeks 301--316, policy seed 0) under the thirteen lenders of
Sections~\ref{sec:s-x4} and~\ref{sec:s-x5}: \val{sf3.cap.runs.week} runs, the caps' \val{sf3.cap.capruns.week} and
reruns of Sublet and critical-ratio renting under L-tr, with critical-ratio renting, greedy renting and Greedy + guard
read from the earlier studies as references. Part sens runs them at five points of the sensitivity study
(Section~\ref{sec:s-sens}): the transfer fees with $\rho=4$, $8$ and $16$, the slow-loop slot of $1$~min and cold
loads over a WAN of $1$~Gb/s, on weeks 301--304 under L-tr and weeks 301--302 under the five stress lenders,
\val{sf3.cap.runs.sens} runs, the caps' \val{sf3.cap.capruns.sens} among them. The reruns of Sublet and critical-ratio
renting, under L-tr on the confirmation weeks and at the transfer fee with $\rho=16$, equal the runs of the
confirmation and of the sensitivity study in all \val{sf3.cap.id.eq} of \val{sf3.cap.id.n} cases. Sublet's \val{sf3.cap.sublet.runs} runs (\val{sf3.cap.sublet.week} in part week,
\val{sf3.cap.sublet.sens} in part sens) are those of the confirmation, the baseline study and the sensitivity
study, except its runs at the slow-loop point under the stress lenders, which this study adds. Every run is measured against Sublet's bound
$C_{\FB}(T)+B(T)$, whatever the cap's own $X$: its final excess $(\ALG(T)-C_{\FB}(T)-B(T))/C_{\FB}(T)$ and its
run-time excess $\max_t(\ALG(t)-C_{\FB}(t)-B(t))/C_{\FB}(T)$. In every run the bill $C_{\FB}(T)$ equals that of the
all-fallback run, and $X(T)=B(T)$ for every cap at $X=B(t)$ (data file \url{cap_checks.csv}).

\begin{figure}[!htbp]
\centering
\includegraphics[trim=0 2.2pt 0 5.9pt,clip]{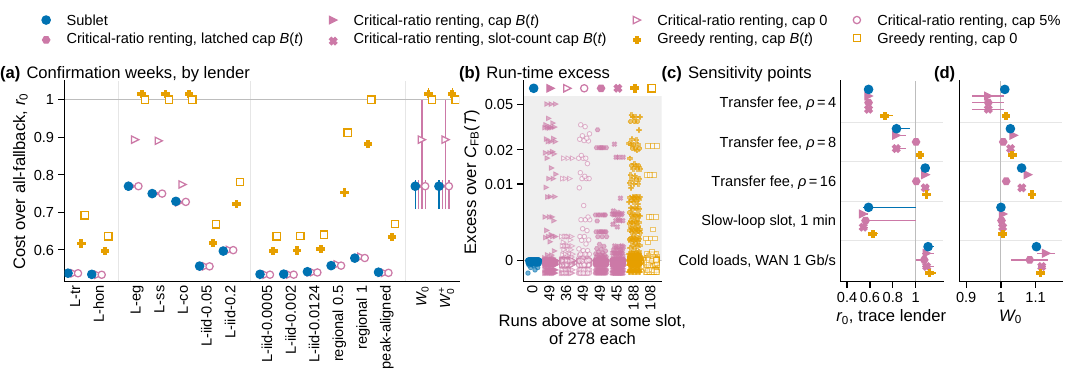}
\caption{Sublet against spend caps around critical-ratio renting and greedy renting (policy seed 0) at $X=B(t)$,
$0$ or $5\%$ of the all-fallback cost so far. (a)~Weeks 301--316: the median $r_0$ per lender and the median $\Wzero$
and $W_0^{+}$, with min--max bars. Critical-ratio renting's latched and slot-count caps appear in (b)--(d) only; its
cap $B(t)$ hides under Sublet's marker (within \val{sf3.cap.crb.min.abs} under L-tr), and its cap $0$ too, except
under L-eg, L-ss and L-co and in $\Wzero$ and $W_0^{+}$. (b)~Each run's run-time excess over $C_{\FB}(T)$ against
Sublet's bound $C_{\FB}+B$ in every column; linear within $\pm0.01$, logarithmic beyond; shaded: above the bound at
some slot (count under each column); for Sublet's runs from earlier studies, the guard's envelope. (c)~The median
$r_0$ under L-tr on weeks 301--304 and (d)~the median $\Wzero$ on weeks 301--302 at the five sensitivity points,
for Sublet and the caps at $X=B(t)$. Grey: all-fallback.}
\label{fig:s-sf_cap}
\end{figure}

The registered reading R1 asks whether some cap at $X=B(t)$ ends or runs above $C_{\FB}(T)+B(T)$ in some run, under
one of the eleven lenders of $W_0^+$ on the confirmation weeks or under any lender at $\rho=16$, while Sublet never
does. R1 holds: \val{sf3.cap.r1.n} of the \val{sf3.cap.r1.scope.all} runs of these caps in scope end above the bound after having been
above it at some slot. They are \val{sf3.cap.r1.gr} of the \val{sf3.cap.r1.scope} runs in scope of greedy renting's cap
$B(t)$, \val{sf3.cap.r1.crb} of critical-ratio renting's cap $B(t)$ and \val{sf3.cap.r1.slot} of its slot-count cap,
all of the last two at $\rho=16$. Their largest final excess and their largest run-time excess are
\val{sf3.cap.r1.final} and \val{sf3.cap.r1.runtime} of the bill, both of greedy renting's cap $B(t)$. The latched cap
ends below the bound in every run, but in scope its run-time excess reaches \val{sf3.cap.r1.latch.runtime}. Over all
runs of both parts, the runs above the bound at some slot number \val{sf3.cap.b.crb} of \val{sf3.cap.b.n} for
critical-ratio renting's cap $B(t)$, \val{sf3.cap.b.latch} for its latched cap, \val{sf3.cap.b.slot} for its
slot-count cap and \val{sf3.cap.b.grb} for greedy renting's cap $B(t)$ (Fig.~\ref{fig:s-sf_cap}(b)). None of Sublet's
\val{sf3.cap.sublet.runs} runs is above the bound at the end or at any slot, and in all of them $S$ follows $\FB$ at
every slot. On the
confirmation weeks greedy renting's cap $B(t)$ ends above the bound in \val{sf3.cap.gr.above} of its
\val{sf3.cap.gr.runs} runs, in all \val{sf3.cap.eg.grb.above} weeks under the eager lender: there greedy renting
alone has median $r_0$ \val{sf3.cap.eg.bl1}, its cap $B(t)$ \val{sf3.cap.eg.grb}, the guard around the same policy,
Greedy + guard, \val{sf3.cap.eg.gp}, and Sublet \val{sf3.cap.eg.sublet}. The cap removes most of greedy renting's loss
but not the excess, and its $\Wzero$ exceeds that of Greedy + guard in all \val{sf3.cap.gp.w0.wins} weeks and Sublet's
in all \val{sf3.cap.gr.w0.wins}, by a median \val{sf3.cap.gr.w0.med} over Sublet. Against Greedy + guard, greedy
renting's cap $0$ has the lower $\Wzero$ in all \val{sf3.cap.gr0.gp.w0.losses} weeks (median margin
\val{sf3.cap.gr0.gp.w0.med} of the bill), and its cap $B(t)$ the lower $r_0$ under L-tr in
\val{sf3.cap.grb.gp.tr.losses} weeks (median margin \val{sf3.cap.grb.gp.tr.med}) and the same in the other
\val{sf3.cap.grb.gp.tr.ties}; neither cap is bounded (Proposition~\ref{prop:s-naive-caps}). Around critical-ratio
renting the
three caps at $X=B(t)$ never bind on the confirmation weeks (data file \url{cap_binds.csv}) and run critical-ratio
renting unchanged: their $r_0$ under L-tr minus Sublet's ranges from \val{sf3.cap.crb.min} to \val{sf3.cap.crb.max},
and their $\Wzero$ minus Sublet's from \val{sf3.cap.crb.w0.min} to \val{sf3.cap.crb.w0.max}, lower than Sublet's in
\val{sf3.cap.crb.w0.losses} weeks, the same in \val{sf3.cap.crb.w0.ties} and higher in \val{sf3.cap.crb.w0.wins}. Their difference from
Sublet is the bound, which they break at $\rho=16$.

The registered reading R2 asks whether the cap $0$ around critical-ratio renting has a median $r_0$ under the five
stress lenders of at least \val{sf3.cap.r2.thr.cap} while Sublet's is at most \val{sf3.cap.r2.thr.sublet}.
R2 fails: over the \val{sf3.cap.r2.n} week-lender cells the cap's median is \val{sf3.cap.r2.cap} and
Sublet's \val{sf3.cap.r2.sublet}. The reading expected a cap with no allowance to give up most of the inner policy's
saving under stress; the stop cap tests again at every slot and resumes once the cost so far falls back under the
bill, so it keeps a median \val{sf3.cap.cr0.kept} of critical-ratio renting's saving under these lenders.
Per week, Sublet's $\Wzero$ is lower in \val{sf3.cap.cr0.w0.wins} of the \val{sf3.cap.weeks} weeks (median margin
\val{sf3.cap.cr0.w0.med}), the same in \val{sf3.cap.cr0.w0.ties} and higher in \val{sf3.cap.cr0.w0.losses}. Under L-tr
the cap $0$ costs more than Sublet in \val{sf3.cap.cr0.tr.wins} weeks, by up to \val{sf3.cap.cr0.tr.max}, the same in
\val{sf3.cap.cr0.tr.ties} and less in \val{sf3.cap.cr0.tr.losses}: in weeks~$306$ and~$313$ it stops early and forgoes
nearly all of the saving.

The reading R3 lists every cell, a week, lender and point with one run of a cap at policy seed 0, in which the cap's
$r_0$ is below Sublet's: \val{sf3.cap.r3.n} of the \val{sf3.cap.capruns} runs of a cap (per cap on the confirmation weeks, column Cheaper of the data file \url{cap_margins.csv}; every cell
in the data file \url{cap_runs.csv}). \val{sf3.cap.r3w} of them lie on the confirmation weeks, all with a
critical-ratio cap, with margins of at most \val{sf3.cap.r3w.max} of the bill (week~$316$ under L-iid-0.2). Since the caps at $X=B(t)$ run critical-ratio
renting unchanged there, their cells are the weeks and lenders in which critical-ratio renting alone costs less than
Sublet, by the price of the guard. The other \val{sf3.cap.r3s} cells lie at the five sensitivity points, and they hold
the large margins, up to \val{sf3.cap.r3.crb.max}. They are of two kinds. In the first, the inner policy saves and
Sublet ends at its bound. At the slow-loop slot of $1$~min in week~$301$ under L-tr, critical-ratio renting alone has
$r_0=\val{sf3.cap.s1.a9}$ and its cap $B(t)$ $\val{sf3.cap.s1.crb}$, while Sublet's $r_0$ is \val{sf3.cap.s1.sublet},
equal to its bound $1+B(T)/C_{\FB}(T)=\val{sf3.cap.s1.bound}$; this is the largest margin. At $\rho=4$ in week~$301$
under L-co, critical-ratio renting and its caps at $X=B(t)$ have $r_0=\val{sf3.cap.f4.crb}$ and Sublet
\val{sf3.cap.f4.sublet}, again its bound \val{sf3.cap.f4.bound}. Algorithm~1's test prices, before each slot, what the
lender can still impose (the routing and fallback of the slot, the stranding and the reserve for winding down), and in
these runs it projects the inner policy's list (Section~\ref{sec:s-sens}); a cap looks only at the cost so far and
keeps the list, and in these weeks the purchases that the test refused paid off for the inner policy. In the slow-loop run the cap
$B(t)$ is above the line $C_{\FB}(t)+B(t)$ at some slot (by \val{sf3.cap.s1.crb.rt}~USD), which Sublet never is. In
the second kind, the inner policy loses and the caps at $X=0$ and the latched cap stop near the bill: at $\rho=16$
critical-ratio renting alone has median $r_0$ \val{sf3.cap.f16.a9} under L-tr, its cap $0$ \val{sf3.cap.f16.cr0}, its
latched cap $B(t)$ \val{sf3.cap.f16.latch}, and Sublet, which may spend up to its allowance, \val{sf3.cap.f16.sublet}.
By
Proposition~\ref{prop:s-naive-caps}(c), a cap with no allowance is still not bounded by the bill.

Fig.~\ref{fig:s-sf_cap} gives each policy's costs by lender, every run's run-time excess and the sensitivity points.
The data files give the checks and the three readings (\url{cap_checks.csv}), the costs and excesses on the
confirmation weeks (\url{cap_costs.csv}), the paired margins with the cells of R3 (\url{cap_margins.csv}), the binds
and the share of the inner policy's saving that each cap keeps (\url{cap_binds.csv}), every policy and margin under
every lender (\url{cap_modes.csv} and \url{cap_mode_margins.csv}), the sensitivity points (\url{cap_sens.csv}) and
every run (\url{cap_runs.csv}).

\FloatBarrier

\refstepcounter{section}\label{sec:s-refs}
\renewcommand{\refname}{\thesectiondis\ \ References}

\end{document}